\documentclass[a4paper,11pt]{article}
\usepackage{jheppub} 
\usepackage{lineno}
\usepackage{float}
\usepackage{slashed}
\usepackage{xfrac,bigints}
\usepackage{physics}
\usepackage{subfigure}
\usepackage{booktabs} 
\usepackage{mathtools}
\usepackage{enumitem}
\usepackage[dvipsnames]{xcolor}
\usepackage{tikz-cd}
\usepackage{fontspec}
\usepackage{comment}
\usepackage{array}
\usepackage{mdframed}
\usepackage{tcolorbox}
\usepackage{graphicx}
\newmdtheoremenv{theo}{Theorem}
\definecolor{Lily's Periwinkle}{HTML}{8A94FF}
\def\tobar{\mathrel{\mkern3mu  \vcenter{\hbox{$\scriptscriptstyle+$}}%
                    \mkern-12mu{\to}}}

\usepackage{titlesec}

\titleformat{\paragraph}
{\normalfont\normalsize\bfseries} 
{\theparagraph}                   
{1em}                             
{}                                

\titlespacing*{\paragraph}
{0pt}                             
{3.25ex plus 1ex minus .2ex}      
{1.5ex plus .2ex}                 

\newfontfamily\junirunic{Junicode-Regular.otf}[Path=./, BoldFont=Junicode-SemiBold.otf, ItalicFont=Junicode-Italic.otf, BoldItalicFont=Junicode-SemiBoldItalic.otf]
\newcommand{\glueI}{\mathord{\vcenter{\hbox{\includegraphics[height=25ex]{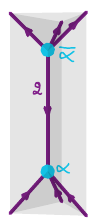}}}}}
\newcommand{\glueII}{\mathord{\vcenter{\hbox{\includegraphics[height=25ex]{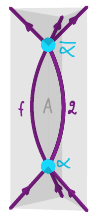}}}}}
\newcommand{\glueres}{\mathord{\vcenter{\hbox{\includegraphics[height=25ex]{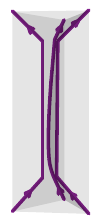}}}}}
\newcommand{\lhs}{\mathord{\vcenter{\hbox{\includegraphics[height=35ex]{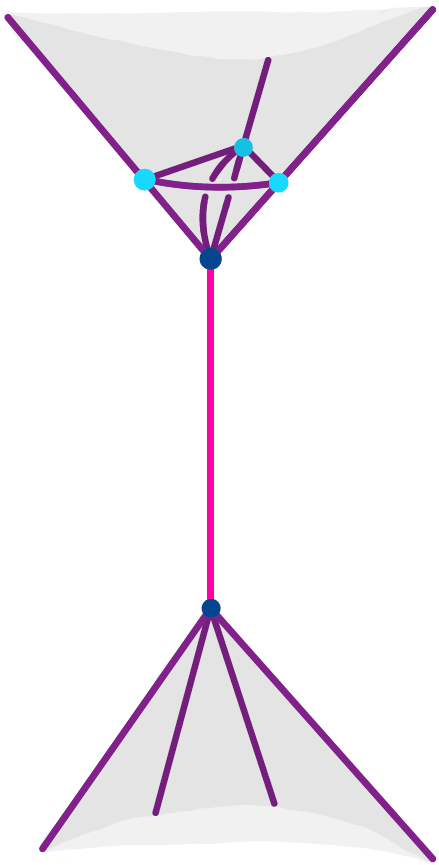}}}}}
\newcommand{\rhs}{\mathord{\vcenter{\hbox{\includegraphics[height=35ex]{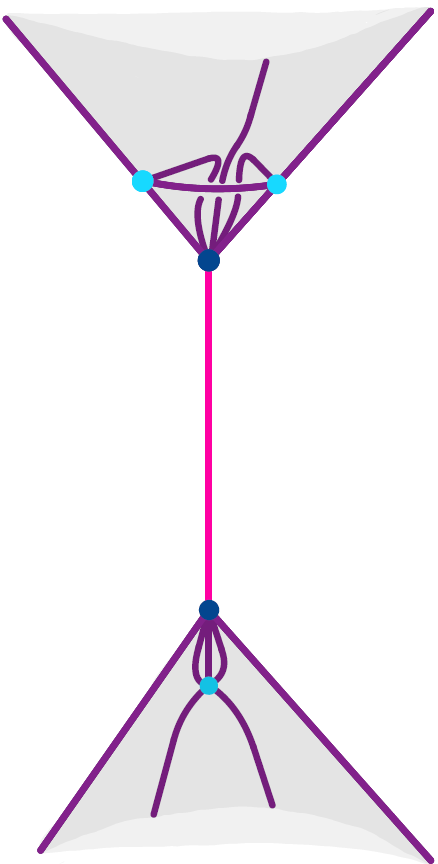}}}}}

\newcommand{\jrunes}[1]{{\junirunic #1}}

\newcommand{\raido}[0]{{\text{\jrunes{ᚱ}}}}

\newcommand{\berkanan}[0]{{\text{\jrunes{ᛒ}}}}

\newcommand{\dagaz}[0]{{\text{\jrunes{ᛞ}}}}

\makeatletter
\newcommand{\xRrightarrow}[2][]{\ext@arrow 0359\Rrightarrowfill@{#1}{#2}}
\newcommand{\Rrightarrowfill@}{\arrowfill@\equiv\equiv\Rrightarrow}
\newcommand{\xLleftarrow}[2][]{\ext@arrow 3095\Lleftarrowfill@{#1}{#2}}
\newcommand{\Lleftarrowfill@}{\arrowfill@\Lleftarrow\equiv\equiv}
\makeatother

\newcommand{\asymptwo}{{\mathrel{\rotatebox[origin=c]{90}{$\asymp$}}}}

\newcommand{\shiftedfillupsphere}{\mathord{\raisebox{-0.15\height}{\includegraphics[height=5ex]{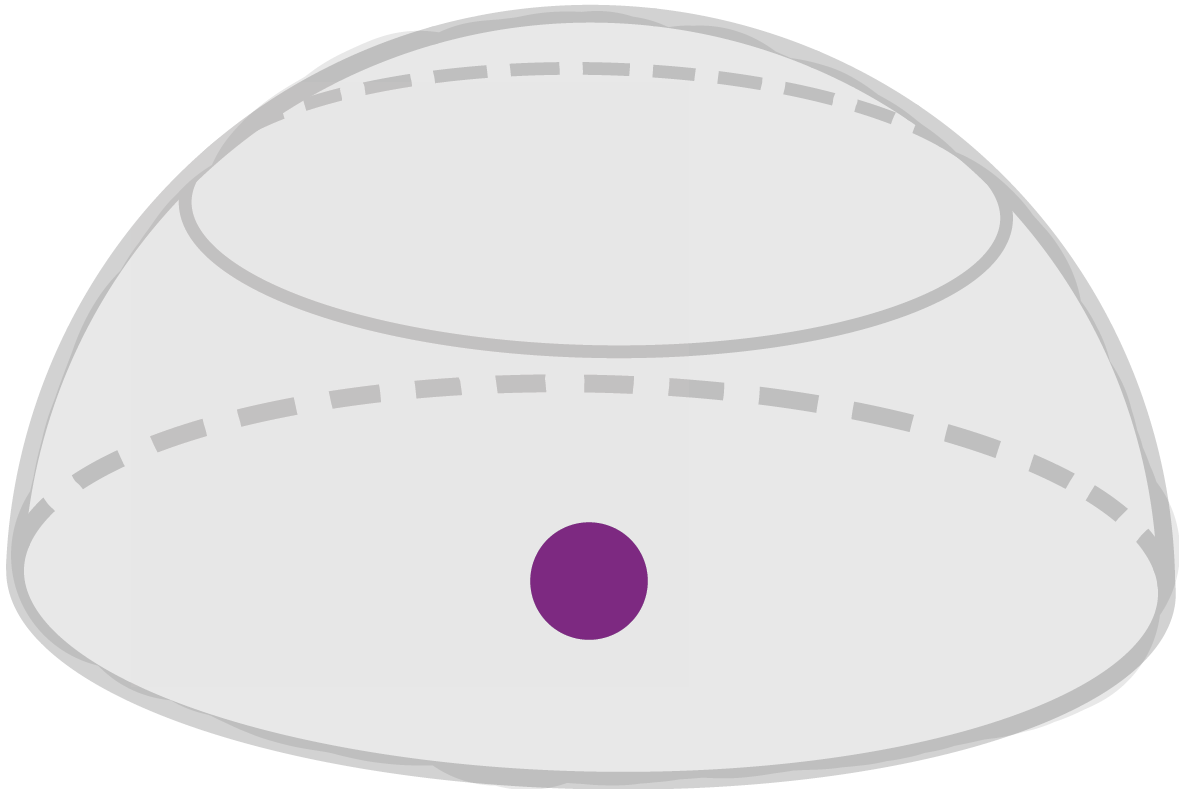}}}}
\newcommand{\shiftedfilldownsphere}{\mathord{\raisebox{-0.65\height}{\includegraphics[height=5ex]{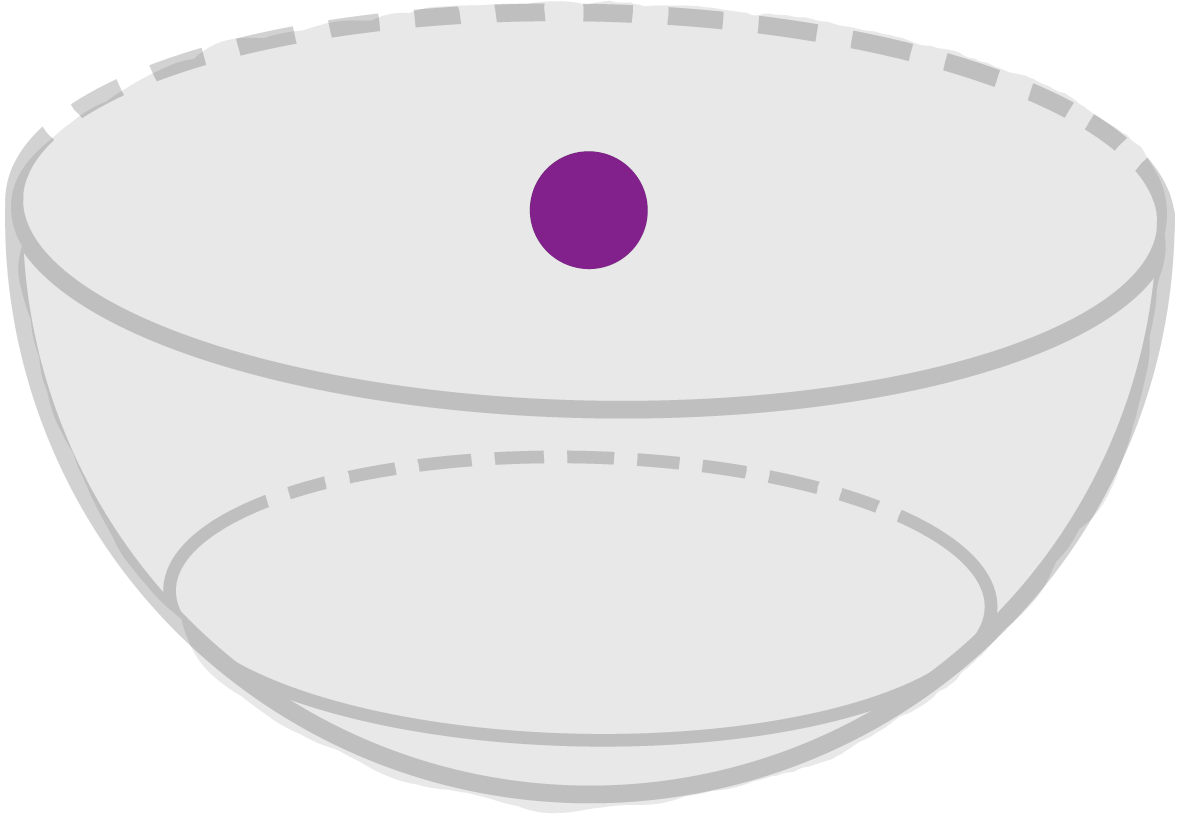}}}}

\newcommand{\leftcurve}{\mathord{\vcenter{\hbox{\includegraphics[height=10ex]{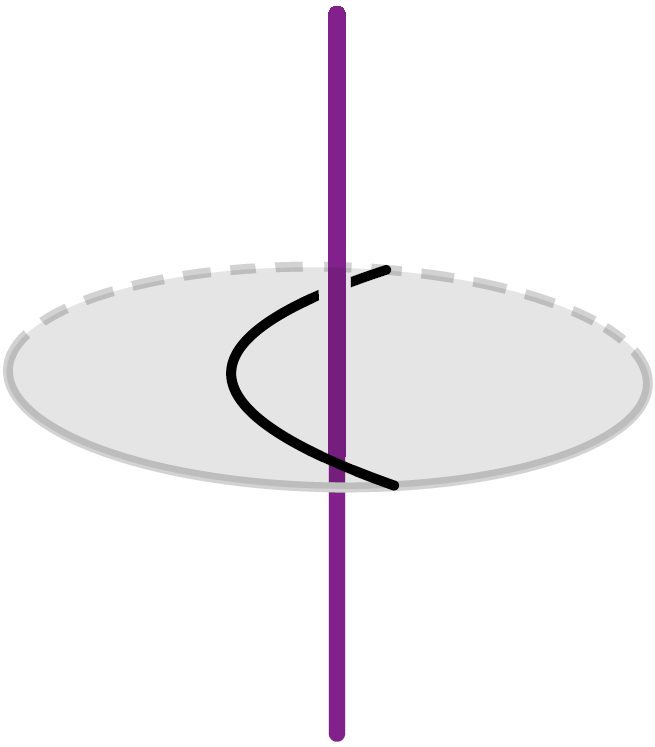}}}}}
\newcommand{\rightcurve}{\mathord{\vcenter{\hbox{\includegraphics[height=10ex]{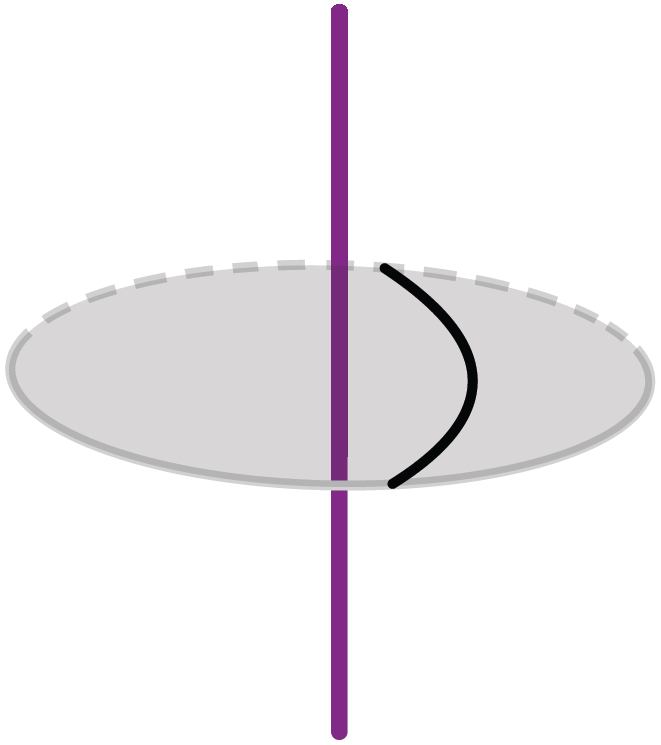}}}}}

\newcommand{\leftvertexblue}{\mathord{\vcenter{\hbox{\includegraphics[height=10ex]{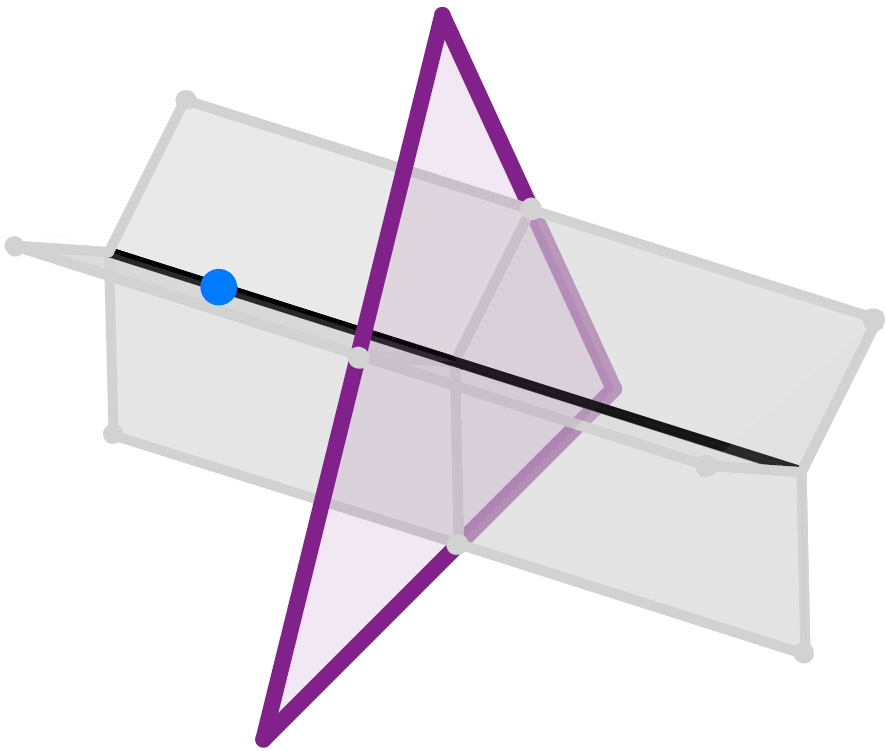}}}}}
\newcommand{\rightvertexblue}{\mathord{\vcenter{\hbox{\includegraphics[height=10ex]{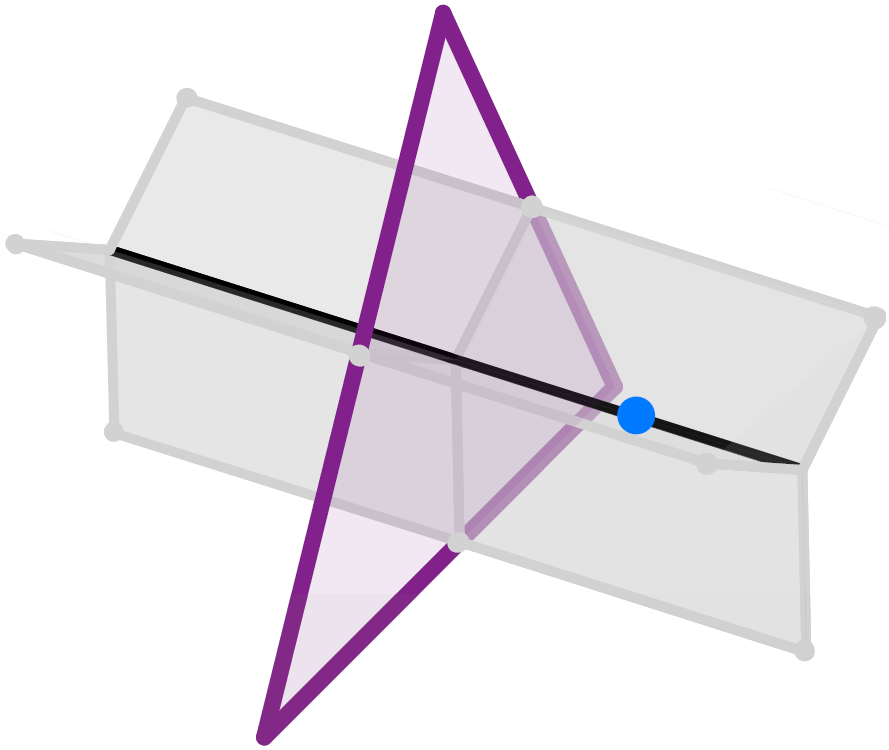}}}}}

\newcommand{\leftcollapse}{\mathord{\vcenter{\hbox{\includegraphics[height=20ex]{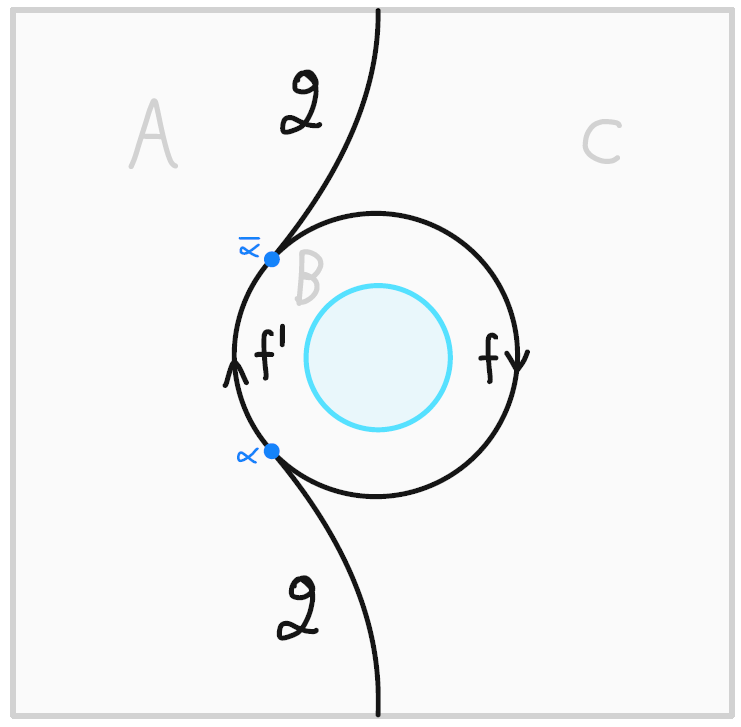}}}}}
\newcommand{\rightcollapse}{\mathord{\vcenter{\hbox{\includegraphics[height=20ex]{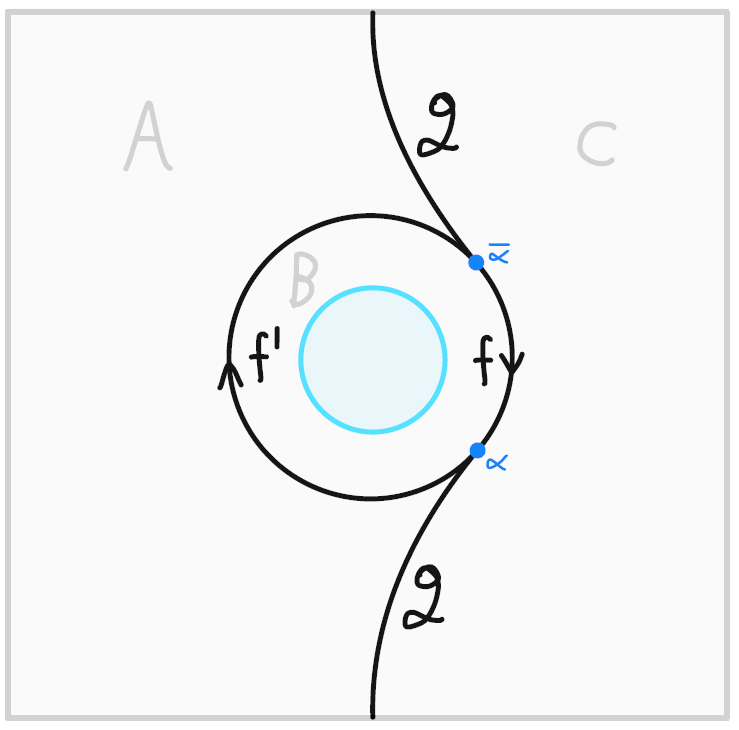}}}}}

\newcommand{\summedleftcurve}{\mathord{\vcenter{\hbox{\includegraphics[height=20ex]{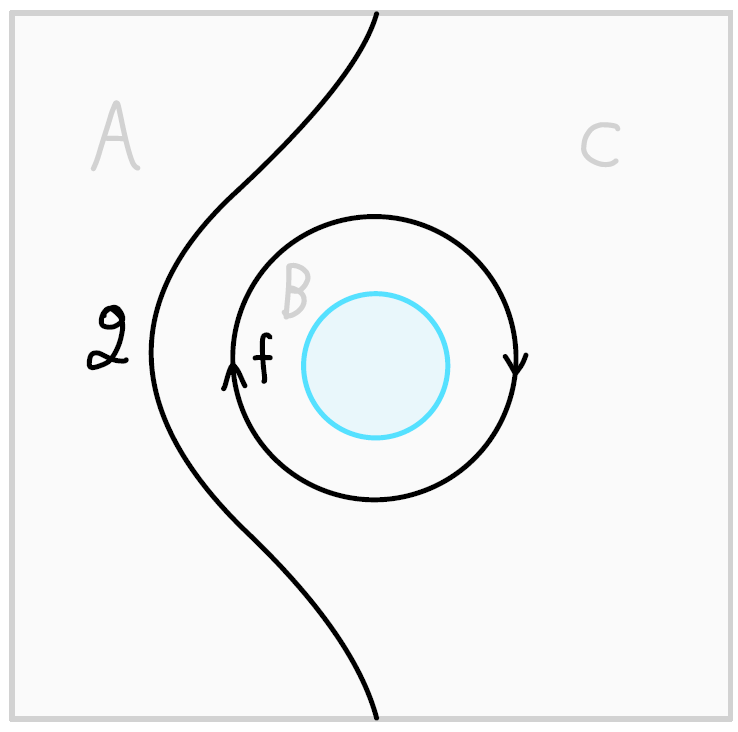}}}}}
\newcommand{\summedrightcurve}{\mathord{\vcenter{\hbox{\includegraphics[height=20ex]{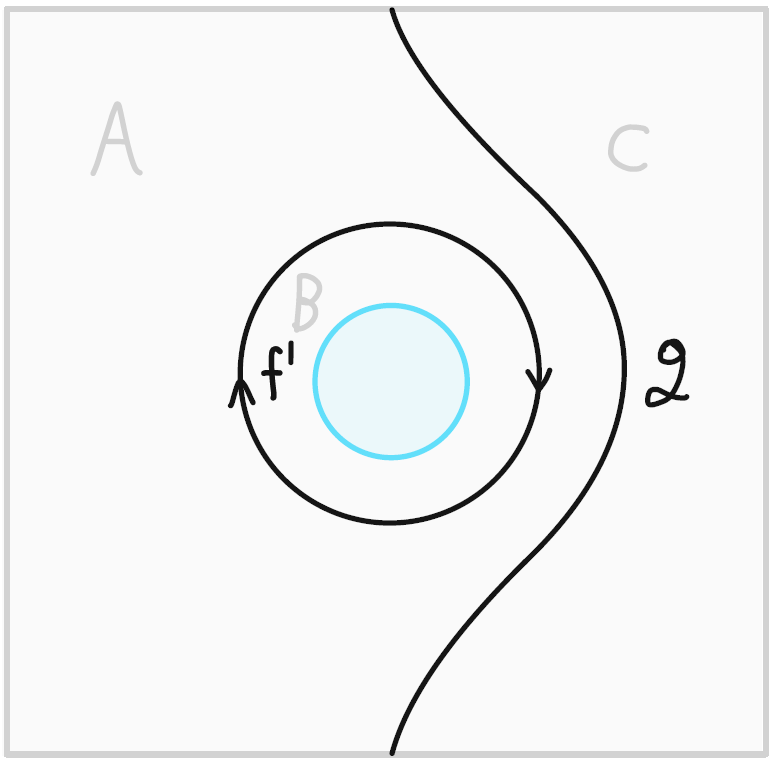}}}}}

\newcommand{\mempty}{\mathord{\vcenter{\hbox{\includegraphics[height=25ex]{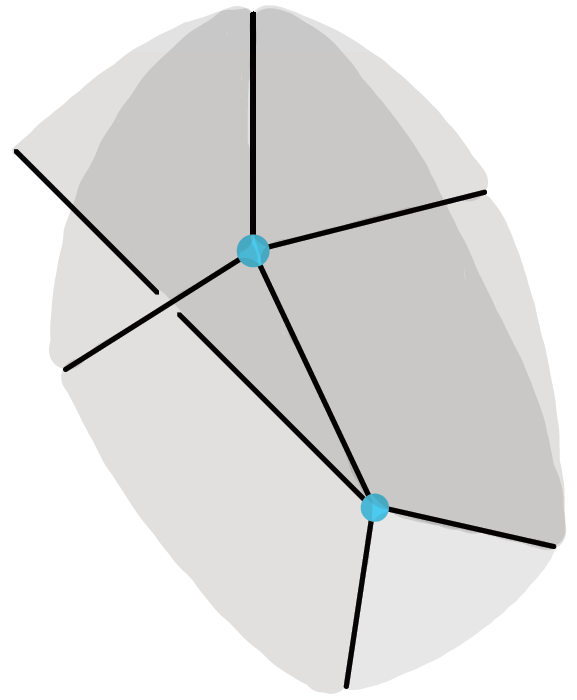}}}}}
\newcommand{\memball}{\mathord{\vcenter{\hbox{\includegraphics[height=25ex]{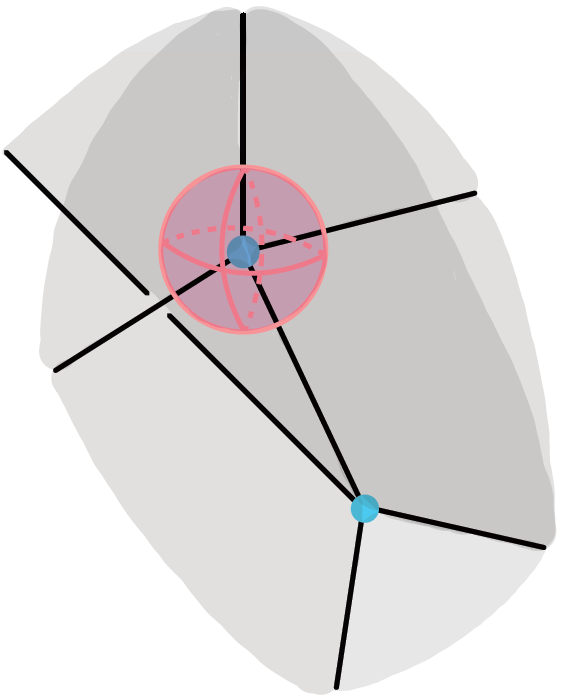}}}}}
\newcommand{\memballone}{\mathord{\vcenter{\hbox{\includegraphics[height=25ex]{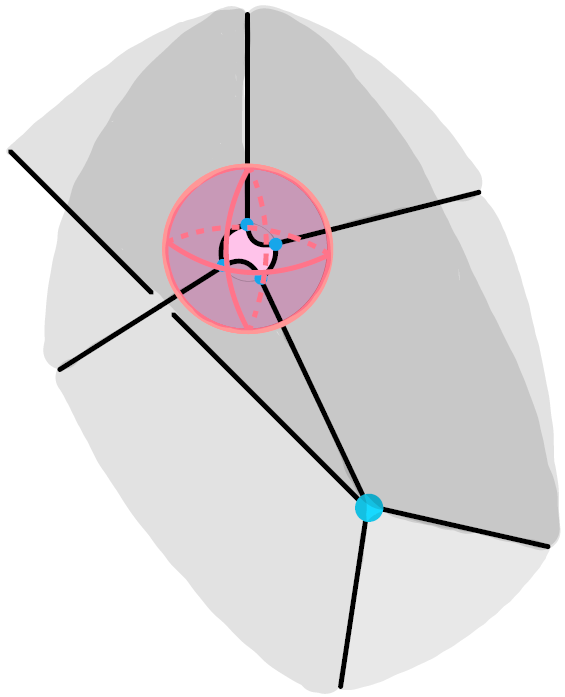}}}}}
\newcommand{\memballtwo}{\mathord{\vcenter{\hbox{\includegraphics[height=25ex]{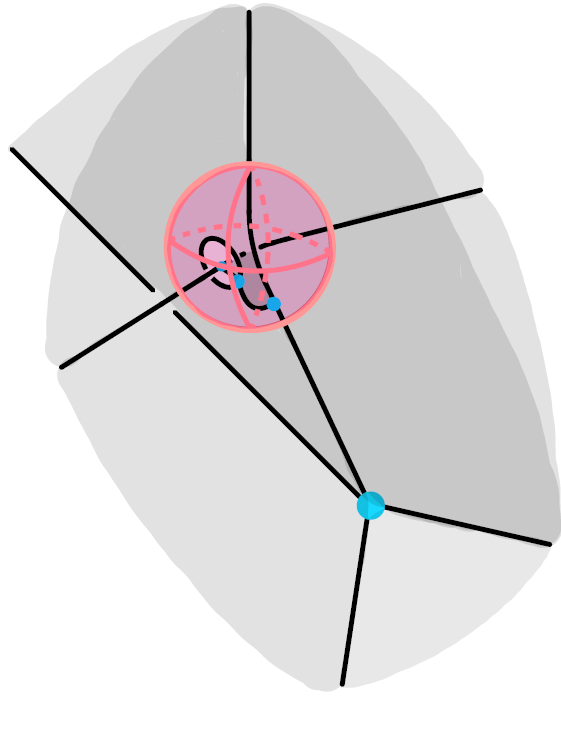}}}}}
\newcommand{\ballone}{\mathord{\vcenter{\hbox{\includegraphics[height=10ex]{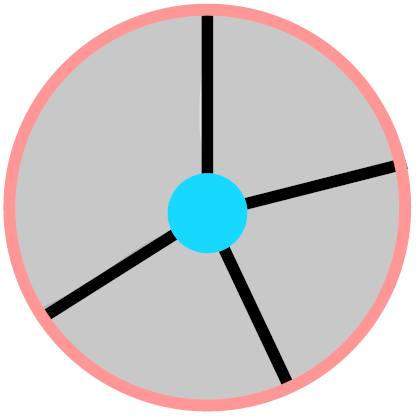}}}}}
\newcommand{\balltwo}{\mathord{\vcenter{\hbox{\includegraphics[height=10ex]{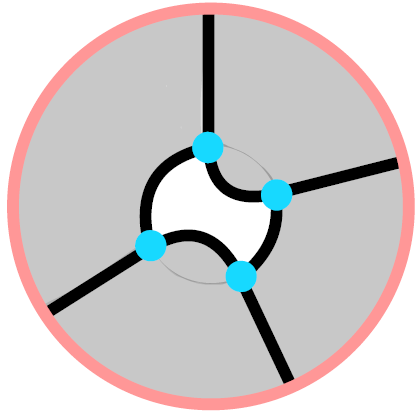}}}}}
\newcommand{\ballthree}{\mathord{\vcenter{\hbox{\includegraphics[height=10ex]{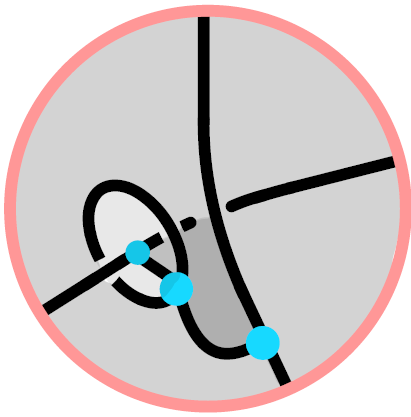}}}}}
\newcommand{\cylinone}{\mathord{\vcenter{\hbox{\includegraphics[height=10ex]{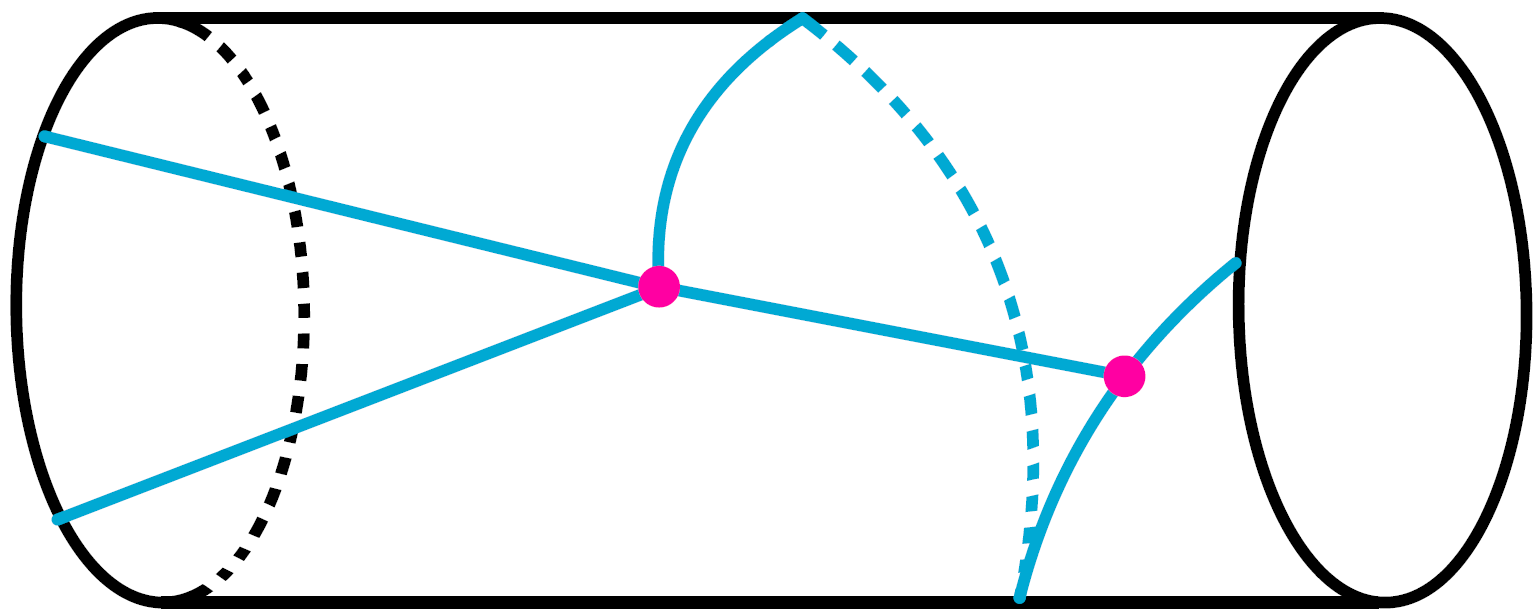}}}}}
\newcommand{\cylintwo}{\mathord{\vcenter{\hbox{\includegraphics[height=10ex]{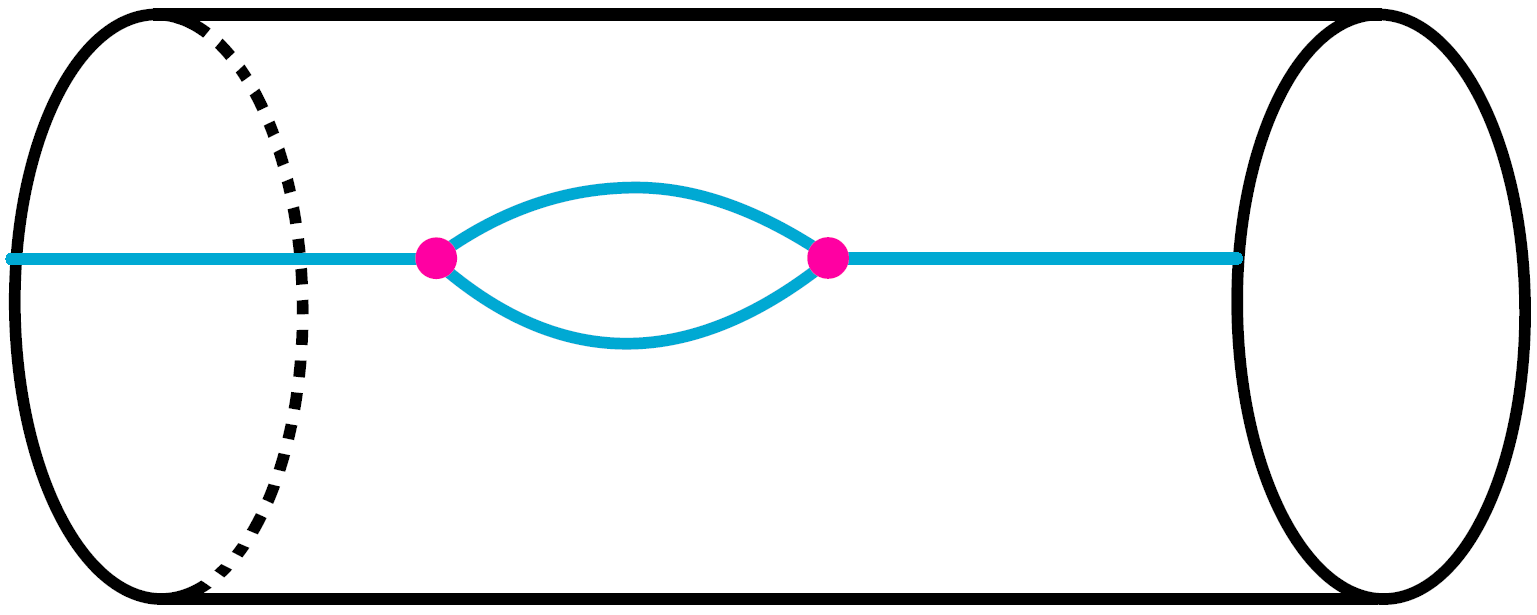}}}}}
\newcommand{\cylinthree}{\mathord{\vcenter{\hbox{\includegraphics[height=10ex]{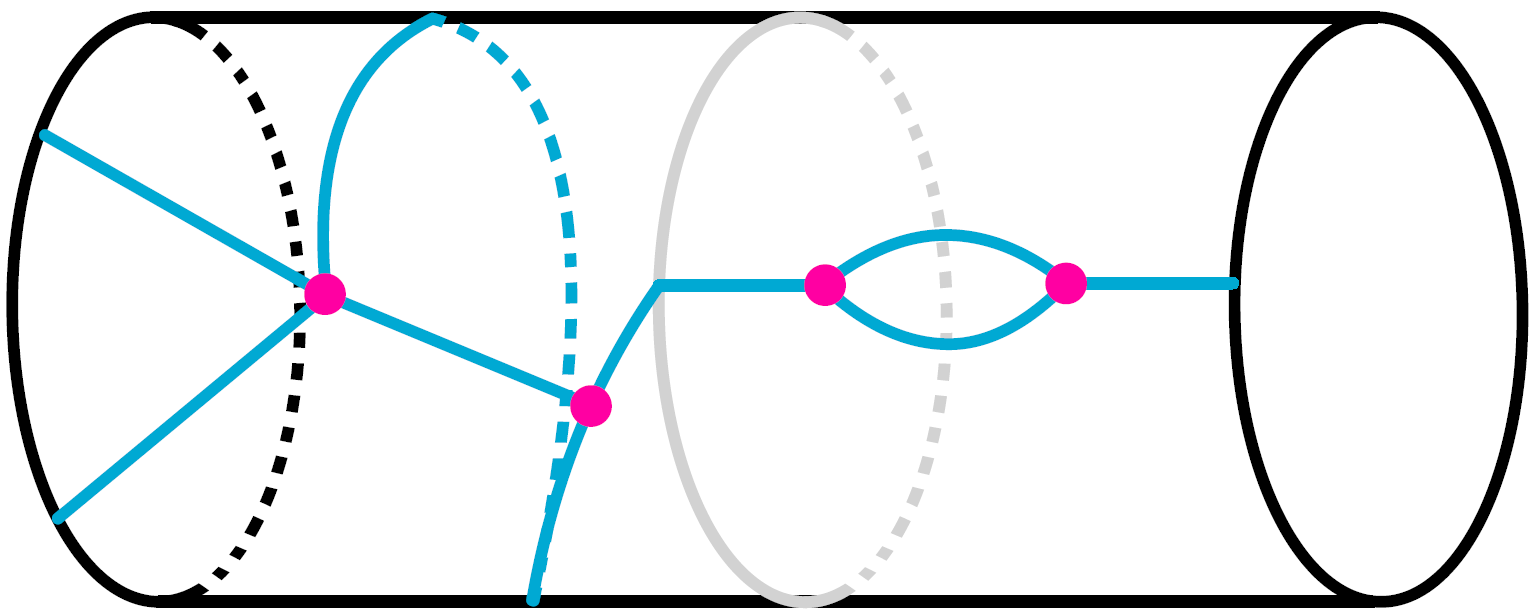}}}}}
\newcommand{\cylinfour}{\mathord{\vcenter{\hbox{\includegraphics[height=10ex]{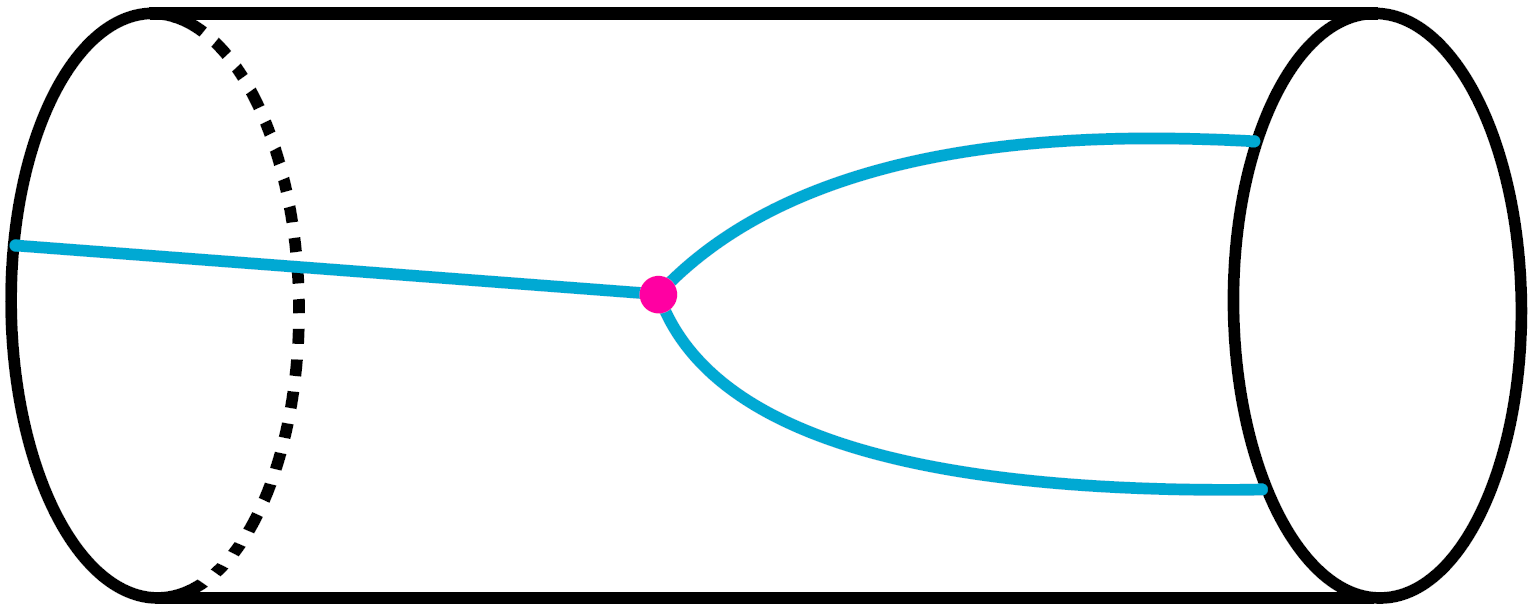}}}}}
\newcommand{\cylinfive}{\mathord{\vcenter{\hbox{\includegraphics[height=10ex]{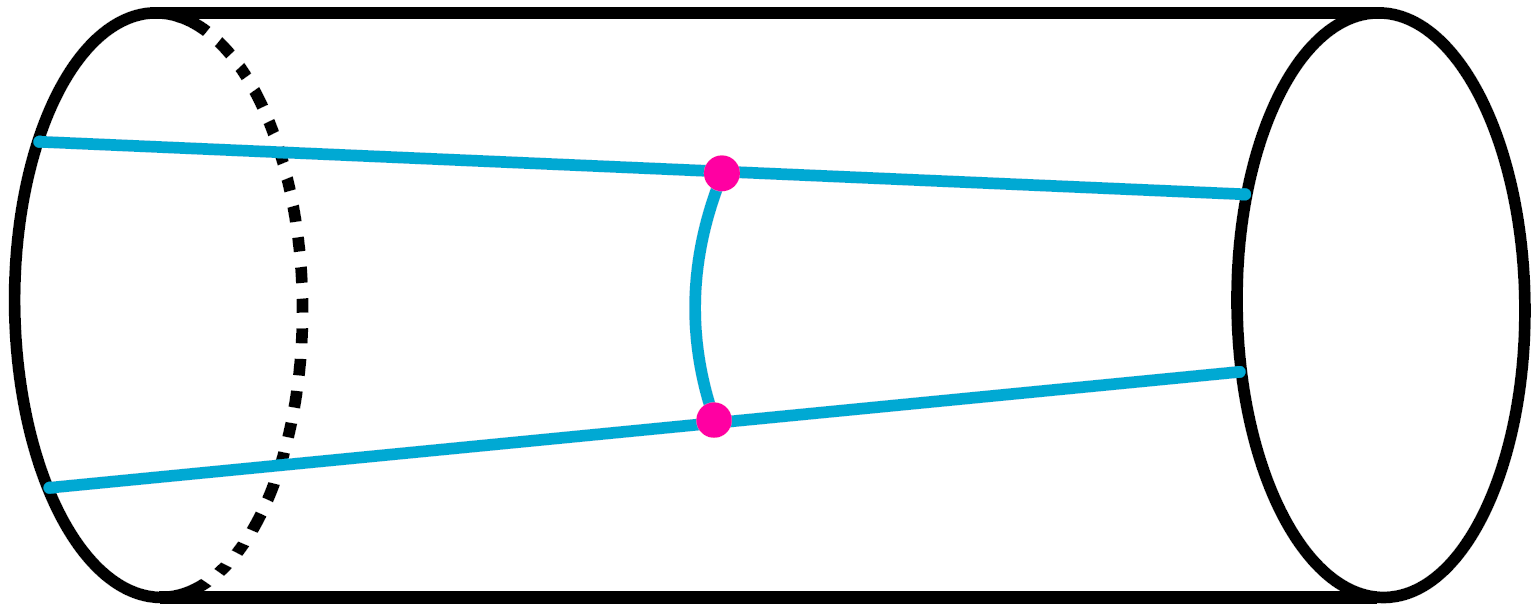}}}}}
\newcommand{\cylinsix}{\mathord{\vcenter{\hbox{\includegraphics[height=10ex]{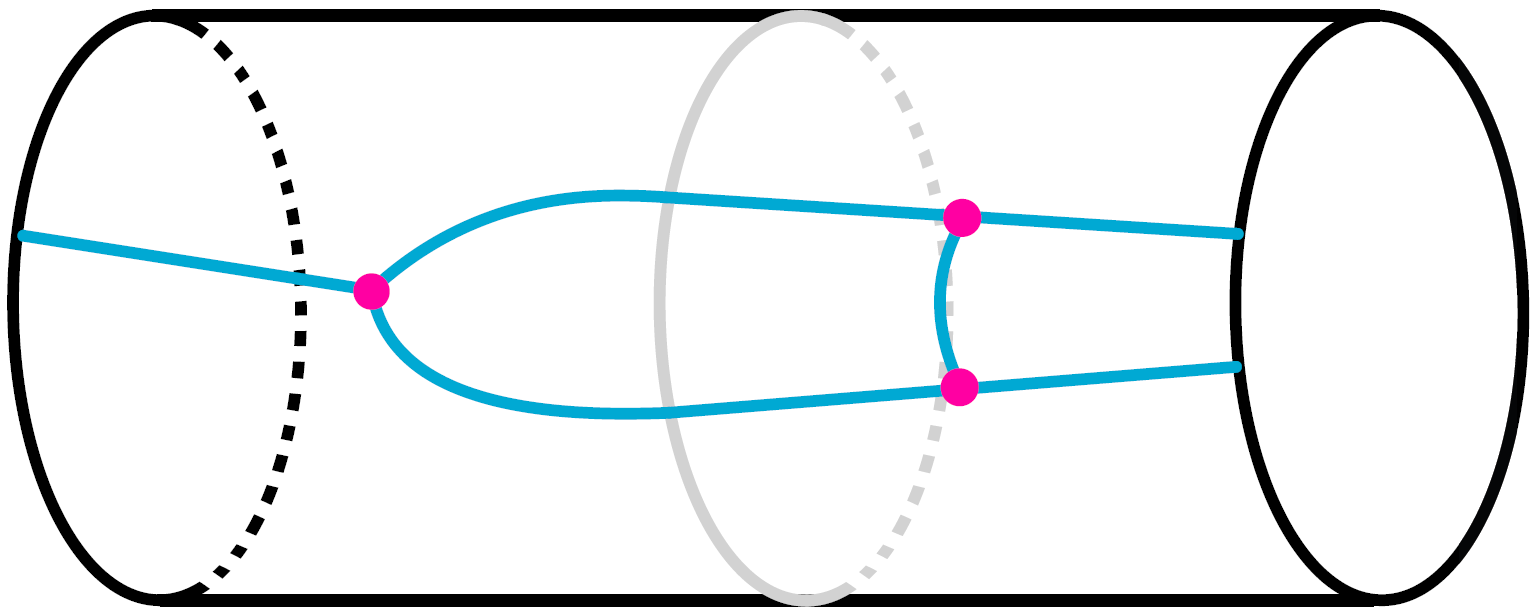}}}}}
\newcommand{\collarone}{\mathord{\vcenter{\hbox{\includegraphics[height=20ex]{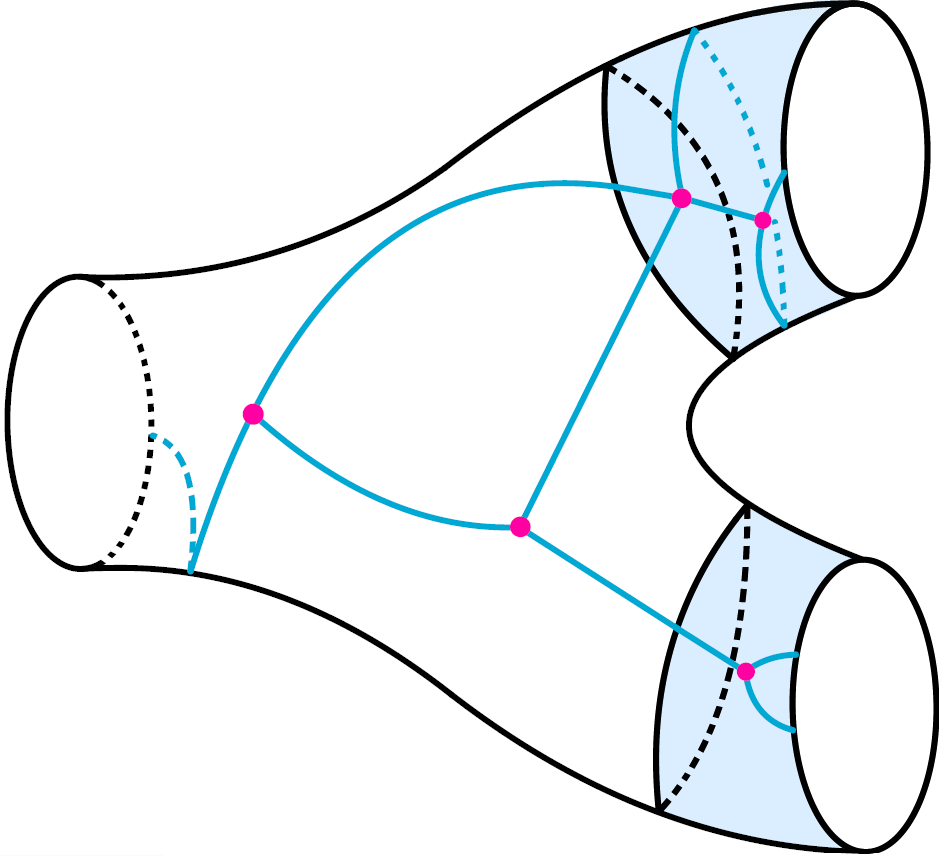}}}}}
\newcommand{\collartwo}{\mathord{\vcenter{\hbox{\includegraphics[height=20ex]{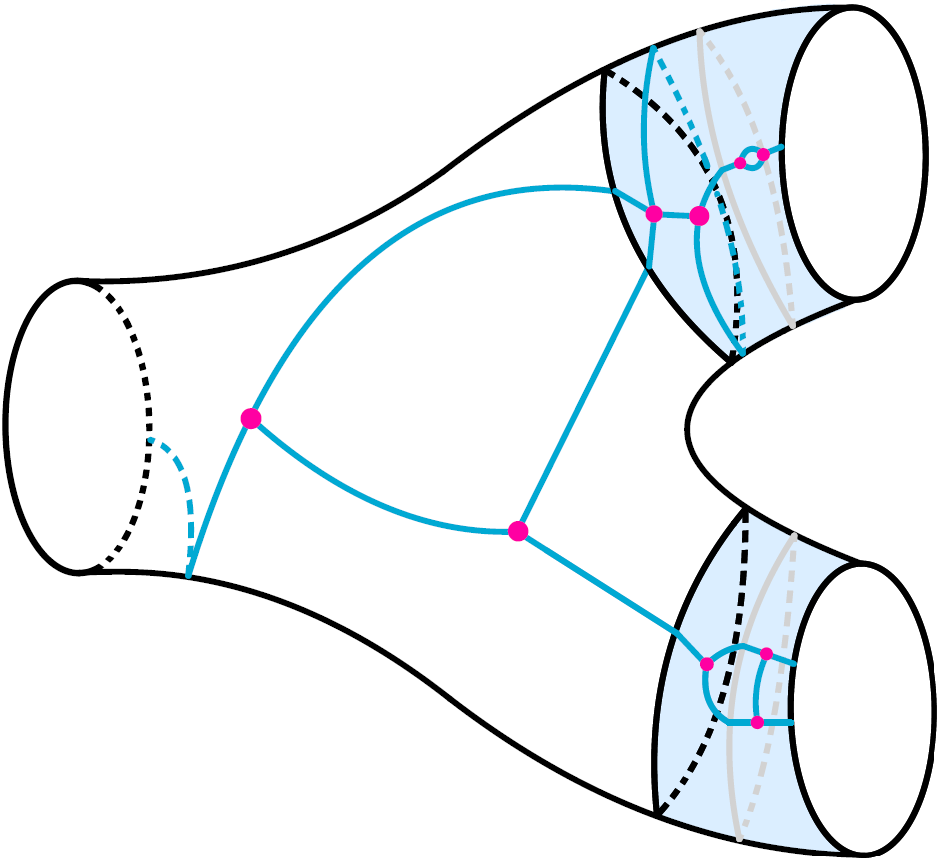}}}}}
\newcommand{\pairofcyls}{\mathord{\vcenter{\hbox{\includegraphics[height=20ex]{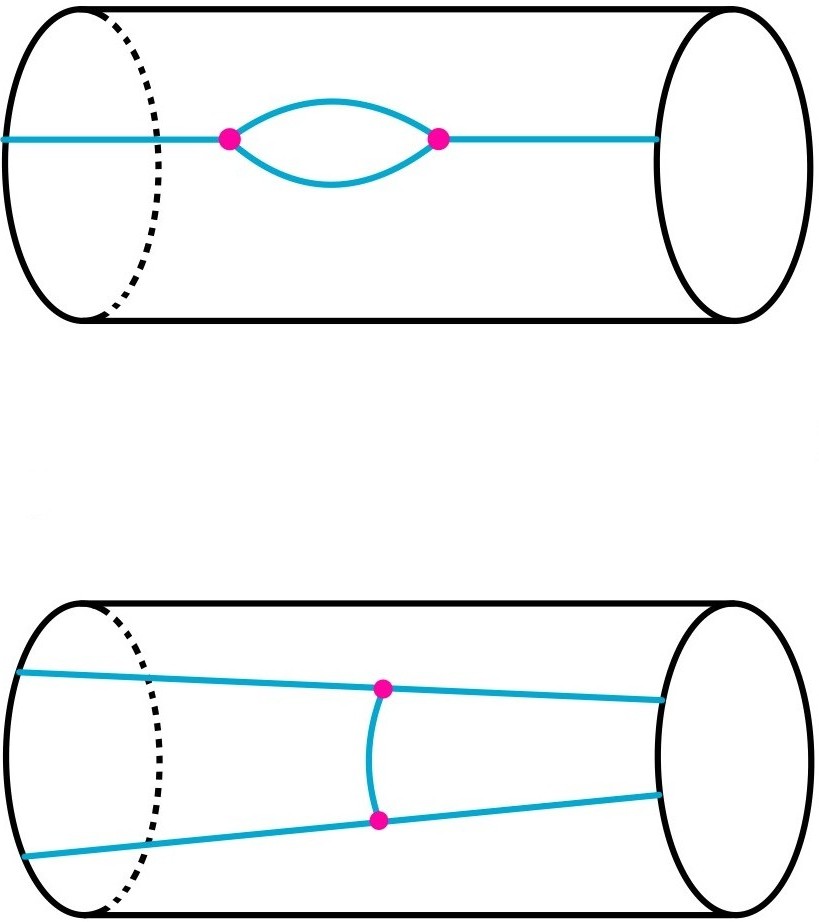}}}}}

\title{4D Topological Quantum Field Theory, part IV: (Twice) Extended theories}

\author[a]{Lily Reisch}
\affiliation[a]{School of Physics and Astronomy, Tel Aviv University, Israel}
\emailAdd{lilyrsch@gmail.com}

\abstract{%
We extend the TQFTs constructed earlier in this paper series (expected to yield all fully local 4D TQFTs in an appropriate sense, and whose path integral is the Douglas-Reutter state sum) into twice-extended TQFTs (i.e. 4-3-2-1 theories). We construct the trifunctor $\text{Bord}_{4,3,2,1}\to3\text{Vect}$ explicitly, describing every component. We provide a pair of independent constructions: a manifestly topological one (through higher skein theory), and a manifestly finite one (through combinatorial decompositions of manifolds), together with an explicit equivalence of the two at every layer of structure. To our knowledge, this is the first explicit construction of twice-extended TQFTs in globular higher category theory.

Through a higher state-operator correspondence, the extension data explicitly recovers the correlation functions of the observables internal to each theory. The extension develops new mathematical tools along the way, including a "higher excision" result (a 2-coend formula) for the gluing of skein 2-categories assigned to surfaces along boundary 1-manifolds. While we use 4D TQFTs as a concrete example, the methods of this paper should generalize directly to all cobordism tricategories $\text{Bord}_{n,n-1,n-2,n-3}$, and almost all of them generalize to non-semisimple settings as well.

Physically, the twice-extension allows us to encode a strong notion of locality, and to recover the physics on complicated manifolds by cutting them into smaller pieces and gluing local data. The boundaries may themselves be cut up, all the way down to codimension 3, where a single (braided) 2-category controls everything. Topologically, we obtain a plethora of new invariants of manifolds and isotopy classes of submanifolds in all dimensions from 1 to 4 (including categorified link invariants and higher representations of mapping class groups), and the cutting-and-gluing formulae allow us to understand the behavior of these invariants under surgery operations. We close with a sketch of a few future directions, envisioning a larger program.
}


\begin{document}
\maketitle

\section{Introduction and summary}

This paper is the fourth part of a six part series of independent papers that together tell a cohesive story. The six papers can be read independently, and we provide in \ref{roadmap} a summary of the general motivation, roadmap and goals. As for the introduction relevant to this specific paper, see \ref{intro to 4th paper}.

\subsection{The paper series and roadmap}\label{roadmap}

\subsubsection{General motivation}
In the last few decades, topological quantum field theories (TQFTs) rose to prominence as an important class of theories arising in many physical and mathematical contexts, becoming an active area of study. On the physical side, a TQFT is any kind of QFT that can be defined on a spacetime manifold without an a priori choice of geometry, a property sometimes referred to as "general covariance", "background independence" or "diffeomorphism invariance". In particular, if a QFT could reduce to general relativity in the classical limit it ought to have this property\footnote{Assuming diffeomorphism symmetry is not anomalous.}, hence QFT approaches to the problem of quantizing gravity should fit into the larger framework of background independent/topological quantum field theory\footnote{Note that one might have to consider "partially defined" TQFTs, meaning theories whose path integral is well defined only on certain classes of manifold.}. Other applications include the theories describing topological order in condensed matter physics, the SymTFT paradigm in which the generalized symmetries of any QFT are captured by the physics of a TQFT one dimension higher, and topological quantum error correction which encodes quantum information in the vacuum sector of lattice models for which that sector is a TQFT. Thus, the study of TQFT can be seen either as a study of quantum gravity, the study of generalized symmetries, the study of topological order or the study of topological quantum error correction, all of which fit into a single physical framework.

On the mathematical side, TQFTs can be seen as a nexus where low dimensional topology, homotopy theory, higher category theory and many branches of algebra meet. Concretely, a (fully extended/local) $n$-dimensional TQFT can be defined as a collection of invariants of manifolds in all dimensions up to $n$, beginning with numerical invariants of $n$-manifolds (physically coming from path integrals) and going up the categorification ladder as  we descend in dimension, assigning vector spaces to $(n-1)$-manifolds, (linear) 1-categories to $(n-2)$-manifolds and so forth. These invariants interact in many ways: for instance, an $n$-manifold with boundary yields a distinct number for each element in the vector space assigned to its boundary, an $(n-1)$-manifold with boundary yields a categorified representation of its boundary category, and so forth. From all of this structure we can extract representations of mapping class groups, invariants of isotopy classes of embedded manifolds (such as knot invariants) and many other algebraic invariants of interest to topologists and algebraists alike. By performing kinds of categorified summations over shared boundaries we can compute the behavior of these invariants under gluing and surgery operations, so besides yielding more sophisticated invariants the many layers of structure in a TQFT make these invariants much more computable.

From the point of view of homotopy theory and higher category theory, TQFTs are functors from the $n$-category (or $(\infty,n)$-category, depending on one's taste) of cobordisms into symmetric monoidal $n$-categories, with the target $n$-categories of physical interest being $n$-fold categorifications of the category of vector spaces, hence TQFTs can be seen as "higher representations" of the cobordism category. The category of cobordisms has a remarkably simple description first conjectured in \cite{BD95} and sketched in detail in \cite{Lur09} as the freely generated symmetric monoidal category on a single fully dualizable object, a celebrated result known as the "cobordism hypothesis". Since the target $n$-category $\mathcal{D}$ is often of a concrete algebraic nature, this allows for the abstract classification of TQFTs in various dimensions by identifying the fully dualizable objects of $\mathcal{D}$\footnote{Depending on tangential structures, one may also need to consider homotopy fixed points of certain canonical group actions.}.

\subsubsection{Dimension 3}
Focusing on specific dimensions\footnote{Wherever we say "$d$ dimensions", we mean $d$ spacetime dimensions.}, TQFTs in dimension 1 are essentially trivial (classified by finite dimensional vector spaces). The classification of TQFTs in dimension 2 can be arrived at without much difficulty (using the classification of surfaces, Morse theory, or via other approaches) and they are classified by commutative Frobenius algebras. This should not come as a surprise, as (compact) surfaces (possibly non-orientable and with boundary) have a simple topological classification, and the spatial ("1-0") part of these theories is 1 dimensional which allows only for disjoint unions of arcs and circles. On the other hand, in dimension 3 there is much to do, which can be traced back to the richness of 3D topology. Beginning with Witten's famous paper (\cite{Wit89}) linking TQFT to invariants of 3-manifolds and knots, the study of 3D TQFTs blossomed into a fairly mature field, with the two main explicit constructions of TQFTs being the Reshetikhin-Turaev (RT) and Turaev-Viro-Barrett-Westbury (TVBW) models (\cite{RT91,TV92,BW96}). These two very general constructions take as input an algebraic structure in the form of a 1-category (modular categories in the former case and spherical fusion categories in the latter) and explicitly reconstruct all of the physical data of a TQFT (state spaces, time evolutions, boundary conditions, observables, etc) from the algebraic data.

It is known that the RT and TVBW constructions describe "all 3D TQFTs", depending on one's precise assumptions. If one assumes a once-extended theory (a certain mild locality condition required by the physics), then \cite{BDSPV15} shows that all such theories are recovered by the RT construction. If one demands a full extension (a stronger locality condition expected from a physical theory), then TQFTs are abstractly classified by fully dualizable objects of 3Vect (an appropriate tricategory of "3-vector spaces"), and similarly fully local $n$-dimensional TQFTs should be classified by "$n$-vector spaces". Following \cite{BD95} (and motivated by \cite{Walker06}), $3$-vector spaces should be a well behaved class of linear 2-categories, for instance cocomplete ones. Full dualizability of linear $n$-categories is a highly constraining condition which should manifest as a kind of categorified semisimplicity, discussed extensively for linear 1-categories ("2-vector spaces") in \cite{BDSPV15}. In the latter case (of linear 1-categories) it is known that the bicategory of "2-vector spaces" agrees with another good candidate for $2\text{Vect}$, namely the Morita bicategory of algebras, bimodules and bimodule homomorphisms. Returning to the 3D case (which is a categorification of the above) it is known (see \cite{DR18}) that semisimple 2-categories reduce in a similar Morita fashion to (spherical) fusion 1-categories, which indeed form a Morita 3-category in which they are fully dualizable (see \cite{DSPS20}). While this is the main candidate for the target category appropriate for local 3-dimensional physics (or twice extended 4-dimensional physics), it has yet to be rigorously determined whether fully dualizable 2-categories must be semisimple in the sense of \cite{DR18} or perhaps satisfy a slightly weaker condition. Working with this Morita 3-category, it was shown in \cite{Walker21}'s framework (i.e. using disclike 3-categories) that the corresponding theories are indeed those described by the TVBW construction. In the traditional framework of tricategories it is not known yet, but a very close result is known - namely, if we take the endomorphism bicategory of a spherical fusion category in their Morita 3-category we obtain its Drinfeld center (which is a modular category by \cite{Mue03}), and the corresponding once-extended theory described by the RT construction indeed coincides with the TVBW construction (see \cite{BK10},\cite{Bal10a},\cite{Bal10b}).

The TVBW construction should then be an explicit construction of all fully local 3D theories, with the three main results being the abstract full dualizability result of \cite{DSPS20} (which focuses on the evaluation at the point), the explicit state sum formula described in \cite{TV92},\cite{BW96} (which describes the evaluation on a 3-manifold) and the construction of an actual TQFT connecting the two by \cite{BK10} (which describes the core data at all dimensions up to 3 and their interactions, with less emphasis on the 0-dimensional part).

\subsubsection{Dimension 4}
As for dimension 4, much less is known and the field is quite young. Our goal in this series of papers is to begin closing some of that gap. Ideally, we would like to have both an abstract classification of TQFTs in terms of some concrete algebraic structure as well as an explicit construction of the corresponding physical theories. Recall that we have two good candidate definitions for the target 4-category 4Vect of a physical TQFT: the 4-category of cocomplete linear 3-categories, and the Morita 4-category of fusion 2-categories, are expected to have equivalent fully dualizable subcategories (hence should describe the same topological theories). While the former notion and a kind of full dualizability condition on 3-categories are yet to be defined and studied, the latter has been studied by \cite{Dec24}, and it was indeed shown that every fusion 2-category is fully dualizable, with the spherical ones conjectured to yield oriented fully extended TQFTs whose top dimensional part (the path integral) reduces to the Douglas-Reutter state sum invariant on closed 4-manifolds.

In analogy with dimension 3, the Douglas-Reutter invariant is the analog of the TVBW invariant, and can be shown to be the universal\footnote{The universal state sum of \cite{Walker21} reduces to the Douglas-Reutter state sum only when the input 3-category has a single object, in which case its monoidal endomorphism 2-category is the input to the corresponding Douglas-Reutter state sum. However, in Walker's formalism one sums over equivalence classes of objects and objects are considered equivalent as soon as there is a nonzero morphism between them, hence on each connected component the object assigned to vertices/0-handles is uniform and one obtains the Douglas-Reutter state sum. Thus, the Douglas-Reutter state sum is universal up to a direct sum of TQFTs.}\footnote{Another view on the universality of the Douglas-Reutter state sum is from the orbifold construction of \cite{CM26}, which recovers the general input data to state sums as well as the corresponding Atiyah-Segal type theories from "first principles", i.e. directly from Pachner move invariance (see \cite{Pac90,Pac91,Casali95}). Unpublished work of \cite{CMM} shows that the orbifold construction indeed reduces to the Douglas-Reutter state sum in general.} semisimple construction in dimension 4\footnote{Note that while many state-sum constructions are known in dimension 4 (\cite{CY93},\cite{CKY97},\cite{Mac99},\cite{Cui19},\cite{BB18},...), as described in \cite{DR18} they are all special cases of the Douglas-Reutter invariant, except possibly the dichromatic state sum of \cite{BB18}. The latter was shown to be a special case of \cite{MMT25} in the case that the target of their pivotal functor is modular (and not just ribbon fusion), and we expect the results of papers III and IV in our paper series to allow the direct comparison of the two; \cite{MMT25} ask whether their invariant is a special case of the Douglas-Reutter invariant (and indeed it should be due to the latter's universality), hence the embedding of \cite{MMT25} in our theory should resolve the two conjectures, which we expect to be a short application of papers III and IV.} (describing the path integral itself, which is the evaluation on closed 4-manifolds), \cite{Dec24}'s full dualizability result of fusion 2-categories is the analog of \cite{DSPS20}'s result (concerning the abstract existence of certain TQFTs using their evaluation at the point), with an explicit TQFT construction missing from the literature. The next logical step is then to explicitly construct 4D TQFTs from spherical fusion 2-categories and study their physics, filling in particular the role of Balsam and Kirillov's work in closing up the 3D story. This is one of our main goals in this series, with further goals filling other missing gaps that were important in the 3D literature.

\subsubsection{Roadmap}

This paper is part of a six part series of independent papers that together tell a cohesive story, ordered logically rather than chronologically. Fix a fusion 2-category $\mathcal{C}$. In order, the six papers discuss the following aspects of this story:
\begin{enumerate}
    \item \textbf{Paper I (\cite{ReischI})} introduces a collection of invariants of pairs consisting of a closed 4-manifold together with a knotted surface embedded in the 4-manifold. The collection is indexed by a choice of half-braiding on $\mathcal{C}$ for each connected component of the surface link, hence controlled by the Drinfeld 2-center $\mathcal{Z(C)}$. The invariants are given by a generalization of the Douglas-Reutter state sum formula, imposing different local rules on the decorations and weights assigned to simplices in the vicinity of the knotted surface. Along the way, we reprove the Douglas-Reutter state sum's invariance using purely diagrammatic methods. Conceptually, this paper constructs the path integral in the presence of certain surface operators for the theories discussed in the series.
    \item \textbf{Paper II (\cite{ReischII})} extends the Douglas-Reutter state sum invariant to a functorial field theory in the sense of Atiyah, which amounts to introducing state spaces assigned to 3-manifolds and time evolution operators assigned to 4-cobordisms, extracted from a geometry-sensitive theory as its topological sector, or equivalently the ground state of a certain lattice model. We then provide an alternative, continuum description of the state spaces using a skein theory of surfaces ("membrane-net"), which is manifestly topological and highly reminiscent of non-invertible gauge theory, or from the lattice model point of view is the 4D version of Levin-Wen's string nets. We then develop a pair of categorifications of the Kirby color familiar from fusion 1-categories, and use them to establish a canonical isomorphism between the former and latter descriptions of the state spaces, which is the paper's main theorem.
    \item \textbf{Paper III (\cite{ReischIII})} computes the time evolution operators of paper II for elementary 4-cobordisms using the state sum, then extracts an equivalent description in terms of the membrane-net spaces, completing the alternative membrane-net description of the TQFTs developed in paper II.
    \item \textbf{Paper IV} extends both of the TQFTs of previous papers to a twice-extended TQFT (i.e. a trifunctor $\text{Bord}_{4,3,2,1}\to3\text{Vect}$) and shows that the two are equivalent as twice-extended TQFTs. The extensions are very explicit, with one being manifestly finite and amenable to computer implementation, with the second being manifestly topological. This establishes the locality of the field theories, and through a higher state-operator correspondence allows one to obtain all surface, line and point defects/operators and compute all of their correlation functions.
    \item \textbf{Paper V (\cite{ReischV})} constructs an equivalence of 2-categories between the 2-category assigned to the circle by the TQFTs from paper IV and the Drinfeld center $\mathcal{Z(C)}$.
    \item \textbf{Paper VI (\cite{ReischVI})} brings it all together. We show that the equivalence of paper V is an equivalence of braided 2-categories, then use it to obtain a description of the theories from papers II,III,IV in terms of a skein theory of surfaces in 4 dimensions. In particular, one sees in the process that the defects constructed in paper I cover all surface defects obtained through the higher state-operator correspondence of IV, hence provide a state-sum description for all of their correlation functions which allows one to compute them by hand or by computer implementation.
\end{enumerate}

\subsection{Introduction to paper IV}\label{intro to 4th paper}

In the previous papers, we defined the so-called "4-3" part of our TQFTs, known as an "Atiyah-style TQFT". This consists of constructing a space of states $\mathcal{H}(M)$ for the field theory on every closed 3-manifold $M$, as well as a time evolution map $U(C):\mathcal{H}(M)\to\mathcal{H}(M')$ for every \emph{4-cobordism} $C:M\to M'$ (essentially a slice of spacetime interpolating between $M$ and $M'$ with a given spacetime topology), then showing that they satisfy a few physically-motivated axioms. We gave two equivalent descriptions for this physical data: as the vacuum sector of a family of lattice models, and a continuum version using the skein theory of "membrane-nets".

However, this framework lacks two missing ingredients to truly describe a (topological) quantum field theory.
\begin{enumerate}
    \item Where are all the observables? The 4-3 part only describes the time evolution of states, which in terms of the path integral amounts to computing the raw partition function, while the full physical data of a TQFT is captured by path integrals with operator insertions, allowing for the computation of expectation values and correlation functions of measurable quantities.
    \item What about spatial locality? The 4-3 part only allows for a notion of causality (i.e. \emph{temporal} locality), by demanding that the decomposition of 4-cobordisms into consecutive pieces induces a corresponding decomposition of the time evolution maps. However, this feature is shared by any kind of quantum mechanical system defined on 3-manifolds, and what distinguishes quantum \emph{field theories} is that they are also \emph{spatially} local.
\end{enumerate}

An answer to the first question is provided by the framework of \emph{defect TQFT} (see e.g. \cite{Car18}), which replaces the input manifolds and cobordisms by manifolds/cobordisms with decorated stratifications, where the label decorating a stratification component of dimension $k$ specifies a choice of $k$-dimensional operator (say point, line and surface operators), with each such component known as a defect or observable insertion, and the usual Atiyah-Segal axioms are demanded on this new cobordism category. The spaces $\mathcal{H}(M)$ and linear maps $U(C)$ are then sensitive to the defect insertions, with the former's sensitivity encoding say specified field singularities or spaces of states in the presence of a charged source, while the latter's sensitivity encodes path integrals with corresponding operator insertions. As suggested by the graphical calculus of higher categories and observed in many physical contexts, the collection of defects/observables are naturally organized into the structure of a higher (fusion) category. This was shown systematically in \cite{CMS16}, who also provide a formal definition for defect TQFTs. In previous papers we showed how to define certain families of defects from half-braidings on a fusion 2-category and how to compute the path integral in their presence \cite{ReischI}, though we have not yet shown that they are the most general observables in any reasonable sense.

An answer to the second question is provided by the framework of \emph{extended TQFT}, which extends the algebraic assignments to manifolds of lower dimension. For instance, a \emph{once-extended TQFT} (or \emph{4-3-2 theory}) assigns algebraic data $\mathcal{C}(S)$ to surfaces $S$ which organizes the set of spatial boundary conditions lying on $S$. Given a 3-manifold $M$ with boundary $S$, we can now define for every boundary condition $B\in\mathcal{C}(S)$ its own space of states $\mathcal{H}(M,B)$. Similarly, we can now consider 4-cobordisms between 3-manifolds with boundary, known as \emph{cobordisms with corners}, where the boundaries are stretched into straight cylinders $S\times[0,1]$ with the boundary condition fixed as time evolves. Given such data, we could then consider not just a gluing of 4-cobordisms by summing over intermediate states (which amounts to composing the time evolution operators), but also a gluing of 3-manifolds by performing a kind of summation over boundary conditions on the boundary surfaces along which we glue. We could also consider a stronger notion of locality, where for instance 1-manifolds and surfaces with boundary are treated as well, resulting in a 4-3-2-1 theory. As well-known in string theory and worked out by the mathematical community, it turns out that the right algebraic structure $\mathcal{C}(S)$ capturing these (higher) boundary conditions on a codimension $k$ manifold is a \emph{$(k-1)$-category} (where $0$-categories are vector spaces and $(-1)$-categories are complex numbers), with the aforementioned summation operations given by the higher categorical notion of \emph{$(k-1)$-coends}.

We see that both missing ingredients lead us to consider higher categories, and as it turns out the higher categories arising from both are equivalent\footnote{One has to keep track of more structure than the bare higher categories for a true equivalence, as we will carefully formalize later.}: from each codimension $k+1$ operator $\mathcal{O}$ we can extract an object $B_\mathcal{O}$ of the $(3-k)$-category assigned to the $k$-sphere $S^k$ (i.e. a $(3-k)$-fold boundary condition) by placing an $\mathcal{O}$-labeled point at $D^{k+1}$'s origin and evaluating the extended TQFT with defects; conversely, we can define a codimension $k+1$ operator $\mathcal{O}_B$ from such a $(3-k)$-fold boundary condition $B\in\mathcal{C}(S^k)$ which acts by excising a tubular neighborhood of the submanifold $M$ on which $\mathcal{O}_B$ sits and imposing the ($(3-k)$-fold) boundary condition $B$\footnote{More precisely, since the boundary of the excised neighborhood locally looks like $m\times S^k$ with $m\subseteq M$ some small ball, we impose a boundary condition which is "uniform on the $M$ factor" and looks like $B$ on the $S^k$ factor.} on the new boundary surrounding the excised submanifold. The two constructions invert each other. We call this phenomenon \emph{the higher state-operator correspondence} and provide a short proof, though it is known by experts in many (equivalent) forms. Note that in the particular case of point operators, this recovers the usual state-operator correspondence. 

Thus, it truly suffices to understand the corresponding fully extended TQFTs in order to completely understand the physical data in a TQFT, though a more direct/explicit construction of defects is still highly desirable for the practical purposes of defining and computing topological invariants, as well as for obtaining a more concrete understanding of the observables of a theory. In a later paper we will construct an explicit equivalence of the (braided monoidal) 2-category assigned to the circle (the unique closed connected 1-manifold) and the Drinfeld 2-center of the input fusion 2-category, then use this equivalence to show that the class of defects constructed in the first paper from a triangulation indeed covers all observables internal to a given theory, providing an explicit algorithm for computing their correlation functions.

\textbf{4-3-2-1 theory vs full extension}

Since this paper only deals with the 4-3-2-1 part (providing the first explicit examples of twice extended TQFTs to the author's knowledge), one could ask what a full extension might provide that our twice extension might miss.

Computationally, there is a major difference between theories extended down to surfaces (or above) and theories extended down to 1-manifolds: there are infinitely many distinct diffeomorphism classes of closed connected surfaces, so in principle the former kind of theories require infinite data to specify. In the case of theories extended down to 1-manifolds however, there is a single closed connected 1-manifold, and the rest of the physics in such a theory can be computed from the data associated to elementary cobordisms (of which there are only $k+1$ in the case of $k$-cobordisms) and utilizing gluing identities coming from the TQFT's locality properties to compute the data associated to any manifold up to the top dimension of the theory. Further, all of the data assigned to elementary cobordisms can be expressed in terms of the circle category's structure, equipping it with a braided structure with duals instead of a plain category structure. Extending down to the point on the other hand doesn't provide much from a computational point of view or requires much extra data - we just have to specify the data assigned to the point (which should be the fusion 2-category itself) instead of the (braided) $2$-category assigned to the circle, and the new gluing formulae only serve to compute the latter from the former (gluing a pair of arcs to form a circle is the only nontrivial computation at the 1-dimensional level), which we do in the next paper using other methods. The existence of a full extension is mostly a condition to be satisfied rather than a useful tool from this point of view.

A full extension is of use for a different kind of purpose: defining domain walls between different theories. While defects of codimension $k\geq2$ are internal to a specific theory, adding codimension 1 operators (known in the physics literature as domain walls) and codimension 0 operators (which are just a choice of physical theory, with the physics in a region on which such an "operator" sits determined by the choice of "operator") allow one to consider multiple theories coupled along domain walls, which in the case of a domain wall between a theory and itself correspond instead to self-symmetries of the theory (for instance a domain wall could connect two equivalent gauge theories through a nontrivial automorphism of the gauge group). The algebraic data describing a domain wall between theories coming from fusion 2-categories $\mathcal{C,D}$ should be a \emph{bimodule 2-category} over the two of them, which are the 1-morphisms in the Morita 4-category of fusion 2-categories, and explicit formulas for the path integral in their presence should be given by a categorification of \cite{Meu22}'s graphical calculus. We postpone the discussion of interfaces between different theories for future work, choosing instead to focus on the physics \emph{internal to a given theory}, though we do observe a new duality phenomenon absent from dimensions lower than $4$: there exist many physically equivalent theories admitting no invertible domain wall interpolating between them, showing some of the new richness of dimension 4. This means there are 3 separate notions of duality or equivalence in dimension 4: equivalence of the fusion 2-categories (corresponding to equivalence of the microscopic degrees of freedom used to define the theories), Morita equivalence (existence of an invertible domain wall) and equivalence of functors (i.e. equivalence of all physical content), raising questions regarding the right notion of a "morphism between TQFTs" in dimension 4.

From a topological point of view, we note that the main interesting defects are those of codimension 2, since those are the only ones which can embed interestingly (i.e. form knots), so surface operators are of primary interest. These are mapped under the higher state-operator correspondence to the objects of the circle 2-category, making 4-3-2-1 theories the main focus from this point of view.

\subsection{Organization}
\begin{itemize}
    \item Section \ref{sec:summary} is a conceptual summary of this paper's main contents and some of our main results, being light on details and technicalities, aimed at mathematicians and physicists alike. It begins with the main contributions in \ref{contributions}, then a detailed explanation of each in \ref{Lengthy contributions}, then a quick review of the 4-3 theory from \cite{ReischII} in \ref{4-3 recap}, then the general framework of the 4-3-2 in \ref{4-3-2 theory} and finally the 4-3-2-1 theory (in less detail) in \ref{4-3-2-1}. The last three are mostly conceptual, while the "main contributions" aim to be more precise.
    \item Section \ref{sec:background} collects relevant background. It begins with section \ref{review} (appearing in our other papers identically up to typo corrections), which is an intuitive introduction to fusion 2-categories, the main algebraic structure feeding all of our constructions. The review is mostly aimed at physicists, describing one of the physical interpretations for the various pieces of data in a fusion 2-category. It proceeds to \ref{sec:cats}, which mentions relevant categorical ideas and reviews them in minimal detail, then describes the kinds of cobordism categories we use (almost always abstract cobordisms rather than embedded, and both a globular and an $n$-fold version that we call "pinched" and "unpinched"/"with corners"). The relevant content from \cite{ReischII,ReischIII} fills the rest of \ref{sec:background}.
    \item Sections \ref{The 2-functor},\ref{The 3-functor} follow the same structure: first we introduce the raw input data assigned to manifolds, then we review operations on manifolds that this data has to respect, then we assemble these into categorical structures and show that they satisfy various reasonable properties, and finally collect it all into a single 2-,3-functor. Section \ref{The 2-functor} serves as a detailed "warm up" to \ref{The 3-functor}, and we recommend reading the former before the latter (\ref{The 3-functor} indeed subsumes \ref{The 2-functor} but expands less on that which \ref{The 2-functor} covers in detail).
    \item Section \ref{Discussion} discusses a few research directions and sketches some of their main ideas, in preparation for a larger program that we hope to see carried out in the future.
    \item Appendix \ref{Higher state-operator} reviews defect TQFTs then proves the higher state-operator correspondence as explained in \ref{contributions}, \ref{Lengthy contributions}.
    \item Appendix \ref{contract} reviews diffeology, then proves a technical contractibility lemma used crucially in the proof that the combinatorial and membrane-net constructions yield equivalent theories.
    \item Appendix \ref{2-coends} shortly reviews background on 2-coends (mostly from \cite{Cor16, Car24, Law15, Lor21}) and their intuition, then computes a new\footnote{It should coincide with Walker's 2-coend description from his draft notes \cite{Walker06} once a comparison theorem between Disclike and globular $n$-categories will be formulated and proved, but note that while his generators-and-relations presentation is similar, his definition of a "Disclike" 2-coend includes only one of two universal properties that together fix the uniqueness of 2-coends in the traditional/globular setting.} generators-and-relations presentation for 2-coends that we refer to throughout section \ref{The 3-functor}.
\end{itemize}

\subsection{Summary of constructions, theorems and interesting phenomena}\label{sec:summary}

In this section we summarize the new contents of the paper, which include both explicit constructions, theorems obeyed by these constructions, and interesting complications that arise in the process.

\paragraph{Main contributions}\label{contributions}
For the experts, we quickly summarize here some of this paper's main contributions and novelties, how it compares to the literature, and to which settings we expect its methods to generalize. The physical picture is expanded on in the rest of the summary, and readers unfamiliar with the terms below can skip this section. Below is a concise version, and a more detailed version of each bullet is featured in \ref{Lengthy contributions}:

\begin{itemize}
    \item \textbf{Main theorem: twice extension} We extend the TQFTs of \cite{ReischII,ReischIII} to twice-extended TQFTs, providing a trifunctor $Z_3:\text{Bord}_{4,3,2,1}\to3\text{Vect}$ for each spherical (pre)fusion 2-category $\mathcal{C}$. We provide two constructions, both of which construct everything 2-profunctorially, followed by a free cocompletion of the 2-categories assigned to 1-manifolds and a left 2-Kan extension of the 2-profunctors into (cocontinuous) 2-functors. We show that (at the level of representables) the monoidal structure $\uplus$ of the source tricategory is taken to that of the target tricategory (i.e. $\boxtimes$) strictly, and so do the obvious symmetry morphisms, but don't prove the full symmetric monoidality of the trifunctor\footnote{Due to the lack of such a notion in the literature; while the definition of a monoidal tricategory had appeared in \cite{Hof11}, a theory of such tricategories and in particular a definition for a monoidal trifunctor is missing at the moment.}. The two extensions are fully explicit, detailing every component of $Z_3$ and how to compute it. To our knowledge, this is the first such explicit construction of a twice extended TQFT within traditional (globular) category theory.
    \item \textbf{Walker-style extension with traditional higher categories} One of our two extension constructions is a skein-theoretic extension, assigning skein modules of $\mathcal{C}$ to 3-manifolds (which we call "fabric modules") and cylinder higher categories to lower dimensional manifolds in a Walker-like fashion (which we call "surface skein selvage" categories, or SSS). Unlike Walker's framework, this description is done in traditional (i.e. globular) higher category theory, making it purely algebraic\footnote{Unlike the mixed topological-combinatorial notion of a disclike $n$-category.}, and somewhat more explicit (for instance, no elaborate colimit over ball decompositions appears). Due to this fact, the trifunctor coherences are a collection of nontrivial theorems and constructions, rather than a built-in property that \emph{defines} the theory\footnote{In which case existence is the nontrivial thing to prove.}.
    \item \textbf{Categorified excision of surface skein categories} Among the above nontrivial coherences, we prove that the SSS category assigned to the stitching of a pair of 2-manifolds along a shared boundary component is a 2-coend over the opposite cylinder/tube 2-category actions on each 2-manifold. This property is a kind of "categorified excision" result, generalizing the excision of skein categories associated with braided 1-categories (and acted upon by monoidal 1-categories) to the SSS categories associated with monoidal 2-categories (acted upon by 2-categories). The proof is Cerf theoretic, done through a careful classification of foam isotopy singularities in the presence of a distinguished hypersurface\footnote{Which we achieve by reducing to a collection of known singularity classifications in simpler scenarios.}, and should generalize to skein theoretic constructions based on braided 2-categories without much difficulty. 
    \item \textbf{A manifestly finite model for the twice-extension} Our second extension construction is a manifestly finite one, defining combinatorial analogs of the state spaces and cylinder categories through (finite) collections of decorations of (fixed) triangulations. Many technical challenges appear, some of which can be traced back to the fact that gluing a triangulated cylinder to another manifold changes the triangulation; for instance, one new complication is that we have to define composition in the cylinder 2-categories only profunctorially, lift to free cocompletions, show that it descends to the Cauchy completion and perform this restriction at the level of hom categories. Similar complications arise in the gluing of triangulated surfaces. Another issue is that there are no natural identity and unitor morphisms in the triangulated setting. To the author's knowledge, this is the first instance of such manifestly finite twice-extension, and indeed we could not find in the literature something reminiscent of most of the technical complications and their resolutions presented in this paper.
    \item \textbf{Equivalence of the two descriptions} We prove that the "membrane-net" and "combinatorial" constructions yield equivalent trifunctors. Besides the 4-3 part (which used the Douglas-Reutter state sum, though anything extending the combinatorial or membrane-net state spaces to an Atiyah-style TQFT could work), this is the only step that used semisimplicity.
    \item \textbf{Higher state-operator correspondence: making the physics folklore precise} We show that one can extract from each label of codimension $n-k$ operators/defect in an extended defect TQFT a corresponding object $B_\mathcal{O}$ in the $k$-category of boundary conditions/states that the TQFT assigns to $S^{n-k-1}$, and provide a recipe for recovering the defect TQFT evaluations from evaluations of the underlying TQFT (without defects) excising regions of the defects and labeling them by boundary conditions/states built from this. We do this for $k=0,1,2$, showing three somewhat distinct approaches, with the last one being systematic enough that we expect it to generalize straightforwardly to general cobordism tricategories (i.e. $\text{Bord}_{n,\dots,n-3}$, a generalization to twice-extended TQFTs in arbitrary dimension). A subtlety that arises in the process is that one has to keep track of a certain generalization of framings, with the "unframed" case admitting a more refined correspondence principle. The recovery of defect evaluations reconstructs a candidate defect TQFT from any such object $B_{\mathcal{O}}$ even without a priori knowledge of a defect TQFT realizing $\mathcal{O}$, and this reconstruction must coincide with the original defect TQFT, obtaining a "uniqueness" result. However, starting from some arbitrary $B$, the "reconstructed" theory may not satisfy the coherence laws of a trifunctor, and we do not check this reverse direction in general\footnote{For point and line operators this is the easy direction, and for surface operators it reduces to checking invariance under stratified Cerf-theoretic moves along the lines \cite{CS98}.} (the corresponding "existence" result). Instead, we will give an explicit defect TQFT reconstruction in \cite{ReischVI}.
    \item \textbf{Detailed sketch of a larger program} We sketch a larger program continuing this paper series in a few directions that are strongly related to this particular paper in the series (and to others in the series), expanded on in \ref{Discussion}. Some of the sketched directions include an approach to a full extension, domain walls between different theories (and a new duality phenomenon), smooth knot invariants that are invariant under stable diffeomorphisms, removing semisimplicity, categorified invariants of 3-manifolds and links therein, relations to factorization algebras/homology, and a notion of gauge theory for higher and non-invertible symmetries (including smooth and non-topological generalizations).
\end{itemize}

As a side contribution, we show that the space of embedded graphs in a surface that are Poincare dual to a given triangulation has the diffeological homotopy type of a point. Many smaller and technical contributions are spread throughout the paper.

\paragraph{Main contributions in more detail}\label{Lengthy contributions}

\begin{itemize}
    \item \textbf{Main theorem: twice extension} The main theorem (and construction) of this paper is an extension of the theories from \cite{ReischII,ReischIII} - or equivalently an extension of the Douglas-Reutter state sum - into a twice extended TQFT, i.e. a trifunctor $Z_3:\text{Bord}_{4,3,2,1}\to3\text{Vect}$. Our methods are somewhat agnostic to the specific chosen model for both the source and target categories, with a model of abstract (rather than embedded) cobordisms serving as the main example; and our main model for $3\text{Vect}$ consists of the cocomplete-cocontinuous subtricategory of the $2\text{Vect}$-enriched version of $\text{Bicat}$ or $2\text{Cat}$. The explicit constructions are implicitly profunctorial in nature, using (higher) left Kan extension along the (higher) Yoneda embedding to lift (higher) profunctors to genuine (higher) functors between (higher) linear presheaf categories. On representables, many coherence axioms and structure morphisms become strict (and we prove those key axioms that remain nontrivial and construct those structure morphisms that don't become equalities), including a strict identification of the monoidal structure $\uplus$ of the source with that of the target $\boxtimes$. We show that upon cocompleting the 2-categories assigned to 1-manifolds and left Kan extending the transfors assigned to higher manifolds, we indeed obtain a trifunctor in the algebraic sense of \cite{Gur06}. However, we cannot verify that it is symmetric or even monoidal, since a notion of monoidal trifunctors is yet to be defined in the literature\footnote{A definition for a monoidal tricategory, however, was given in \cite{Hof11}.}. Still, the strict identifications at the level of representables strongly suggest symmetric monoidality and should suffice for all practical/calculational purposes. We highlight two independent constructions for the extension (expanded on below), and show that they are equivalent at every categorical and topological level. Both constructions are extremely explicit, detailing a hands-on construction of every component of the trifunctor (as opposed to an abstract claim of existence from the cobordism hypothesis), and to the author's knowledge are the first explicit constructions of a twice extended TQFT within the setting of traditional (i.e. globular) category theory.
    \item \textbf{Walker-style extension with traditional higher categories} One of our two constructions for $Z_3$ is a skein-theoretic description that we call the \emph{membrane-net} picture, employing a method of extension inspired by \cite{Walker06}'s draft. In his well-known draft notes (and in \cite{MW12}), Walker defines a notion of "Disclike $n$-categories", whose very definition is topological (unlike traditional/globular higher categories, they are not a purely algebraic structure): the "shape" of morphisms is allowed to be any topological ball, not just a specific combinatorial model like the simplex or the globe, as in more algebraic approaches to higher categories. Walker then uses those Disclike $n$-categories to define fully extended TQFTs, assigning to a $k$-manifold a disclike category whose morphism spaces are colimits of morphism spaces assigned to ball decompositions of the $k$-manifold; in essence, Walker's Disclike $n$-categories are \emph{defined} to be the data of a fully extended TQFT. On the other hand, we directly describe the assignments to $k$-manifolds: to $3$-manifolds we assign the \emph{fabric module}, which is a free span of decorated foams that locally look like fusion 2-category 2-morphism diagrams modulo isotopies and local relations derived from the fusion 2-category, a surface analog of skein modules; to a $2$-manifold $S$ we assign linear categories ("surface skein selvage" 1-categories, or SSS for short) whose objects are decorated nets that locally look like 1-morphism diagrams, with morphism spaces being fabric modules on $S\times[0,1]$ with the source/target as fixed boundary conditions, and similarly assigning \emph{surface skein selvage 2-categories} (or "SSS 2-categories") to 1-manifolds. These invariants should be strongly related to Walker's. Our definition gives manifolds with boundary the structure of linear presheaves/profunctors over their boundary categories, and as described before we use higher cocompletions and Kan extensions to get a genuine trifunctor. In Walker's formalism our description of the invariants should be a theorem, whereas the coherences of our trifunctor are built into Walker's formalism (see the next contribution for more on that). While Walker's formalism is very well-suited for directly defining topological invariants\footnote{Though not necessarily for computing them, due to missing computational tools and formulae; this is a (vastly generalized) instance of the infamous difficulty of computing skein modules.}, it uses a non-standard definition of higher categories, and it is presently unknown whether they coincide with traditional higher category approaches or how to formulate the kind of "globular $n$-categories with full duality" that disclike $n$-categories should correspond to\footnote{Though a step in that direction was taken in \cite{Wes26}, which formulates and proves it for 1-,2-categories in the finite unitary case. \cite{AFR18} proves a related result, showing the equivalence of conceptually close objects on both sides, namely an equivalence between a model of $(\infty,n)$ categories based on framed stratified disks (an object that should be strongly related to the disclike constructions) and a differently flavored $(\infty,n)$-categorical notion of "globular categories", and their comparison is a kind of framed and duality-free analogue of the statement.}; as a result, the vast literature on higher category theory and the corresponding tools developed over the years is not available in the Disclike setting. Moreover, a traditional formulation is essential for showing that the theories abstractly invoked from the cobordism hypothesis in \cite{Dec24} (which are formulated within traditional category theory) indeed admit the Douglas-Reutter state sum as their top part, and for understanding what invariants the cobordism hypothesis actually assigns to manifolds; in other words, the framework in which we work is the setting in which the main works on TQFT classifications \cite{BD95,Lur09,Dec24}\footnote{While \cite{Lur09} uses $n$-fold Segal spaces, upon moving to homotopy 3-categories it should reduce to our tricategorical setting.} take place, allowing for direct comparison with the rest of the literature. Still, Walker's framework is full of beautiful ideas, and served as both a source of sanity checks for the membrane-net construction as well as a lens through which many folklore ideas in the TQFT literature could be understood precisely with a clear motivation. We note that this membrane-net method of extension did not use semisimplicity, with the theories of \cite{ReischII,ReischIII} mostly serving as a concrete example (more precisely, they were used as the 4-3 input, but this paper concerned the general passage from a known 4-3 theory to a 4-3-2-1 theory).
    \item \textbf{Categorified excision of skein 2-categories} As mentioned above, the coherences (and structure morphisms) of our trifunctor in the membrane-net construction are a theorem to prove, not an immediate property built into the definition of the higher categories themselves (unlike the Disclike approach). Among these coherences, of which there were many with varying levels of technical challenges involved, one stands out as the most useful and insightful result: \emph{the 2-coend formula}. This is a categorification of the familiar excision of factorization homology and skein 1-categories, allowing one to stitch the skein selvage categories assigned to surfaces by performing a 2-coend over the skein 2-categories assigned to their boundaries. The proof is Cerf theoretic, obtaining a generators-and-relations presentation for the 1-category assigned to the stitched surface, whose objects are pairs of objects on each surface and whose morphisms are generated by morphisms supported on each surface separately, together with morphisms depicting a movie in which a piece of the decorated net moves from one surface to the other through the stitching seam, subject to higher coherences. The same kind of formula should hold for skein modules of knotted surfaces in 4-manifolds obtained from braided 2-categories due to an analogous Cerf-theoretic argument, and due to its topological nature the argument is not sensitive to the kinds of decoration placed on foams; it should thus generalize to the non-semisimple setting directly. We also prove a 1-coend formula for the gluing of fabric modules assigned to 3-manifolds along a boundary surface, whose proof is a combination of elementary topological manipulations and careful linear algebra arguments. As another note on the coherences of the trifunctor in the membrane-net setting, while associativity of compositions does not hold on the nose, we provide a variant of our extension in which the decorated foams and nets are considered up to collar isotopies that are monotone in the collar coordinate (taking the quotient on objects of the skein selvage 1-categories and on the objects + 1-morphisms of the skein selvage 2-categories, not just on the fabric modules), obtaining an equivalent theory by a contractibility argument while imposing associativity strictly (at the level of representables).
    \item \textbf{A manifestly finite model for the twice-extension} One of the more original contributions of this paper is the second (independent) construction of $Z_3$, which we call the \emph{combinatorial} construction, whose distinguishing property is manifest finiteness (even amenable to direct computer implementation), and to our knowledge is the first of its kind\footnote{At least in the 4D and/or twice-extended setting}. The idea of the combinatorial version is to utilize triangulations to extract specific presentations then show independence of the triangulation in increasing levels of sophistication, where the "independence" is up to the appropriate notion of equivalence for each higher categorical component. The outline of the construction (and its key challenges) goes as follows. Given a triangulated 3-manifold $(M,\Delta)$ with boundary $\partial M=S$, one can define a space $H(M,\Delta)$ spanned by decorations of the edges, faces and volumes by objects, 1-morphisms and 2-morphisms of the fusion 2-category (respectively) with sources/targets inherited from the decorations on the boundary of a $k$-simplex, which is a direct sum over spaces with fixed decorations $B$ of the triangulation $\partial\Delta$ on the boundary $S$, i.e. $H(M,\Delta)=\bigoplus_B H(M,\Delta,B)$. We show that there is a canonical subspace $\mathcal{H}(M,\Delta,B)\subseteq H(M,\Delta,B)$ together with a projection $H(M,\Delta,B)\to\mathcal{H}(M,\Delta,B)$ and for any other $\Delta'$ on $M$ with $\partial \Delta'=\partial \Delta$ there is a canonical map $\tilde{U}_{\Delta'\Delta}:H(M,\Delta,B)\to H(M,\Delta',B)$ commuting with the projections and restricting to an isomorphism on the $\mathcal{H}(M,\Delta,B)$ spaces; in other words, the $\mathcal{H}$ spaces are explicitly constructed from finite data, with each triangulation providing a canonically equivalent presentation. The gluing of 3-manifolds $M_1,M_2$ along a shared boundary $S$ induces a gluing map $\bigotimes_i H(M_i,\Delta_i,B)\to H(M_1\cup_S M_2,\Delta_1\cup_S\Delta_2)$ on the $H$ spaces, which can be restricted to the corresponding $\mathcal{H}$ spaces and composed with the projector of $M_1\cup_S M_2$ to obtain a gluing map on the $\mathcal{H}$ spaces. We can then define cylinder 1-categories assigned to triangulated surfaces $(S,\Delta)$ whose objects are appropriate decorations of $\Delta$ and whose morphisms spaces are the $\mathcal{H}$ spaces of $S\times[0,1]$ with its two ends carrying corresponding decorations, and compositions performed via the glue maps along the middle copy of $S$. Note that to obtain a truly finite presentation for the cylinder 1-categories one must pick a specific triangulation $\Delta_\text{ext}$ on $S\times[0,1]$ restricting to $\Delta$ on both ends to realize the $\mathcal{H}$ spaces concretely, but then composition of morphisms lands in the cylinder with a larger triangulation $\Delta_\text{ext}\cup_S\Delta_\text{ext}$, so that we have to identify the result with a state in the $\mathcal{H}(S\times[0,1],\Delta_\text{ext},\dots)$ realization via the canonical identifications. The cylinder 1-categories of the boundary surfaces of a 3-manifold act on its $\mathcal{H}$ space by gluing the triangulated manifolds then identifying the resulting state with an element in the realization on the original triangulation of the 3-manifold via the canonical identification. We show that this structure satisfies the various necessary coherence axioms, including various associativity conditions (which are easier to prove), an excision-like result like the one described above ("the 1-coend formula"), and showing the existence of identity morphisms in the cylinder 1-categories (for which there is no natural candidate in general). 4-cobordism maps are defined on 4-cobordisms with corners by putting identity morphisms on the sides of the 4-cobordism, and we show that composition of 4-cobordisms is sent to a composition of linear maps despite the sides carrying a larger triangulation after composition. The above is a profunctorial construction, so to obtain a pseudofunctor $\text{Bord}_{4,3,2}\to 2\text{Vect}$ we must move to presheaf categories and left Kan extend transfors, and we show that the corresponding presheaf categories assigned to surfaces are indeed canonically independent of the triangulation. Extending one more dimension down, we could try a similar approach for adding boundaries to the triangulated surfaces (with fixed boundary decorations allowing for a generalization of the cylinder 1-categories) and assigning cylinder 2-categories to triangulated 1-manifolds $(L,\Delta)$ (together with a choice of triangulation $\Delta_\text{ext}$ on $L\times[0,1]$ and $\Delta_{\text{Ext}}$ on $L\times[0,1]^2$), but note that even in the initial profunctorial construction we encounter a more serious problem: given a triple of $(L,\Delta)$ decorations $\gamma_1,\gamma_2,\gamma_3$, stitching a pair of $(L\times[0,1],\Delta_\text{ext})$ cylinders along $\gamma_2$ (which carry corresponding cylinder 1-categories generalizing those of the once extension, regarded as the $\gamma_1,\gamma_2$ hom category and the $\gamma_2,\gamma_3$ hom category) defines a functor from the two hom categories to the cylinder 1-category assigned to $(L\times[0,1],\Delta_\text{ext}\cup_L\Delta_\text{ext})$ (with $\gamma_1,\gamma_3$ decorations at the boundaries), which is in general an inequivalent\footnote{Though equivalent in a linear variant of $\text{Prof}$, which is a significantly weaker condition.} 1-category than that assigned to $(L\times[0,1],\Delta_\text{ext})$, with the latter being the desired hom 1-category of $\gamma_1,\gamma_3$. We first resolve this issue by defining a linear representation $\dagaz_{\gamma_1,\gamma_2,\gamma_3}:\text{hom}(\gamma_1,\gamma_2)\times\text{hom}(\gamma_2,\gamma_3)\times\text{hom}(\gamma_1,\gamma_3)^\text{op}\to\text{Vect}$ and replacing the naive (cylinder 1-categorical) definition of the hom 1-categories of the 2-category assigned to $(L,\Delta,\Delta_\text{ext},\Delta_{\text{Ext}})$ by their free cocompletion and left Kan extending the $\dagaz$ representations to true composition functors. However, if we are to eventually free cocomplete the whole 2-category to obtain a trifunctor, this resolution will result in a much larger 2-category which is in general not equivalent to the corresponding construction in the membrane-net setting; to avoid this new problem, we restrict the free cocompleted hom 1-categories to the subcategory corresponding to a Cauchy (co)completion, then prove that the left Kan extensions of the $\dagaz$ representations descend to well defined functors on the Cauchy completions. A similar problem appears in defining the action of cylinder 2-categories assigned to a triangulated 1-manifold $(L,\Delta)$ on a triangulated surface $(S,\Delta)$ admitting it as a boundary component, requiring a generalization of the above trick to this setting, which requires the introduction of a more general $\raido$ representation. Together with a higher excision result analogous to the membrane-net picture ("the 2-coend formula"), we obtain a 2-profunctorial version of a twice extended TQFT, and by free cocompleting the resulting 2-categories and left 2-Kan extending along the bicategorical Yoneda embedding we obtain a trifunctor $Z_3:\text{Bord}_{4,3,2,1}\to 3\text{Vect}$ once we verify a large collection of coherence axioms. Similarly to the once-extended case, unitality is tricky to establish in the combinatorial setting, since there aren't natural choices of identity morphisms and unitors on every triangulation.
    \item \textbf{Comparison of the two models} After defining a pair of independent extensions (of quite a different nature), the natural question is how do they relate to each other. In \cite{ReischII} we have already shown that the state spaces are isomorphic and obtained in \cite{ReischIII} a description of the time evolution maps in the membrane-net setting that we showed coincides with the state-sum version, thus showing an equivalence of 4-3 theories. This paper upgrades it to a 4-3-2-1 equivalence, which means the algebras of point, line and surface observables are equivalent (see below), as well as all their correlation functions. In other words, we prove in this paper that the entire two trifunctors $Z_3:\text{Bord}_{4,3,2,1}\to3\text{Vect}$ are equivalent (i.e. an equivalence of twice-extended theories). Physically, the combinatorial version is a collection of gauge fixes w.r.t. changes of geometry (and one can see the corresponding Gauss law projectors directly, see \cite{ReischII}), while the membrane-net version is the manifestly gauge invariant quantization, so the equivalence can be seen as a very general manifestation of the principle that gauge fixing shouldn't affect the resulting physics. Instead of defining each theory separately then proving an equivalence theorem, we show the equivalences of the raw physical data as we construct each piece, developing them side by side whenever possible. For one, this allows us to see each property/coherence law/structure morphism through a pair of independent perspectives as it is introduced, for instance the 1-/2-categories assigned to closed 2-/1-manifolds in the 4-3-2/4-3-2-1 parts, the 2-functors $Z_3(S)$ assigned to surfaces, the pseudonatural transformations $Z_3(M)$ assigned to 3-manifolds, some gluing formulae ("the 1-coend formula"), and so on. On the flip side of the coin, in many instances we use the partially-established equivalence at each step to obtain an easier proof or construction on one side after proving/constructing it on the other side, mostly using the membrane-net version to make the combinatorial one more manageable (the reverse direction on the other hand was mostly prominent in the 4-3 part, so the two truly complement and benefit from each other, notably proving the finiteness of the membrane-net construction and the invariance of its candidate path integrals under handle slides+cancellations). For example, we leverage this equivalence for extracting identity states/boundary conditions and unitors from the membrane-net setting to the combinatorial one, resolve a few complications in gluing cobordisms with corners in the combinatorial setting, define many structure morphisms in the membrane-net setting as simple isotopies/canonical diffeomorphisms (various naturality morphisms, zipping modifications, etc) then transfer them to corresponding combinatorial data, and perhaps most importantly prove the 2-coend formulae using the highly geometric nature of foam isotopies. In practice, the equivalence of the two sides consists of showing that every boundary/seam foam (i.e. foam restrictions to 2-/1-manifolds) is equivalent (internally to the corresponding SSS category it lives in) to one that is Poincare dual to a given triangulation, then making use of contractibility of spaces of graphs subject to such conditions to conclude fully faithfulness of the induced functors. Semisimplicity enters at the former step, utilizing the great flexibility it allows us in molding the combinatorial shape of foams. One complication that arises is that prior to free 2-cocompletion (which is done on the 2-profunctorial "core" of both extensions to obtain a trifunctor), the combinatorial cylinder 2-categories have Cauchy completed hom categories and strictly associative compositions, requiring us to first tinker with the construction of the corresponding SSS 2-categories of the membrane-net setting through carefully checked equivalences to a strictly associative and Cauchy complete version, a collection of steps that require careful technical maneuvers. This is the only result that makes use of semisimplicity, raising the question of whether the analogous statement holds in non-semisimple generalizations.
    \item \textbf{Higher state-operator correspondence: making the physics folklore precise} The state-operator correspondence - one of the fundamental tools in conformal (and topological) quantum field theories - admits a higher generalization. Whereas the usual state-operator correspondence states that for each point/local operator in an $(n+1)$D theory there is a unique corresponding state in the $S^n$ state space and vice versa, the higher version states that for each $k$-dimensional operator (line operators, surface operators, etc) there is a "unique" corresponding $k$-fold boundary condition on $S^{n-k}$ and vice versa. To obtain the latter from the former, one roughly computes a path integral on $B^{n+1-k}$ with the origin carrying the operator, whereas to get the former from the latter one \emph{defines} a new $k$-dimensional operator $\mathcal{O}$ which alters the path integral in the presence of submanifolds carrying $\mathcal{O}$ by excising a region around them and placing the $k$-fold boundary condition on the normal sphere around each point. Rough versions of this idea are very popular in the physics literature (most prominently in the generalized symmetries genre, but generally ubiquitous in conformal and topological theories), but a precise statement remained somewhat elusive\footnote{The author of this paper is not aware of a paper doing something along those lines in the setting of this paper, though a conceptually close version was sketched in \cite{Lur09}}; for one, the choice of normal bundle trivialization is non-canonical in the simplest of cases, and when several operator-carrying submanifolds intersect and interact one must account for more complex spaces of identifications than a simple normal bundle trivialization; even once made precise, proving this higher state-operator correspondence is another matter. In this paper, we state and prove a version in 4D topological field theories that we expect to generalize straightforwardly to other dimensions and to CFTs: one can associate to each $k$-dimensional operator an object in the $k$-category of boundary conditions assigned to $S^{n-k}$ by the $k$-fold extended part of the TQFT, and one can recover an equivalent defect TQFT from this boundary condition assuming the boundary condition came from \emph{some} defect evaluation. In the other direction, one should show that every boundary condition is indeed realized by a defect TQFT, see the concise version.
\end{itemize}

\subsubsection{Lightning review of the 4-3 theory}\label{4-3 recap}

To provide context for the rest of the summary, we briefly recall the construction of 4-3 theories from (spherical pre)fusion 2-categories that we described in our previous papers. The structure we aimed at is an \emph{Atiyah-style TQFT}, often simply referred to as a TQFT or a 4-3 TQFT, which is formally a (symmetric monoidal) 1-functor $\text{Bord}_{4,3}\to\text{Vect}$. In detail, this means we assign to every closed 3-manifold $M$ a vector space $\mathcal{H}(M)$ which should be interpreted as the space of Schrodinger-picture quantum states, and to every 4-cobordism $C:M\to M'$ (i.e. a 4-manifold with boundary $\partial C=M\uplus (-M')$ that we interpret as a slice of spacetime interpolating between $M$ and $M'$, which are interpreted as the universe at an initial and final time, respectively) we assign a linear map $U(C):\mathcal{H}(M)\to\mathcal{H}(M')$ that we interpret as the time evolution operator. This algebraic data is required to satisfy a few physically motivated axioms known as the \emph{Atiyah-Segal axioms}, and together this provides a certain (very general) formulation of topological quantum field theory, efficiently describing only the physical data (states and time evolution rule) and not many of the unphysical aspects that typically go into a TQFT description, such as the specific field content or action (which can vary while describing the same physical theory). The Atiyah-Segal axioms are a bit too general, and miss two key components as explained in the introduction, so we will have to consider the more general notion of an "extended TQFT" instead of just a 4-3 theory, as expanded on in the rest of this summary.

\textbf{Causality} Among the Atiyah-Segal axioms, perhaps the most important demand is \emph{1-functoriality}, which physically corresponds to demanding \emph{causality}. Algebraically, this manifests as the demand $U(C'\circ C)=U(C')\circ U(C)$, where the l.h.s is a target-to-source gluing of the 4-cobordisms $M\xrightarrow{C}M'\xrightarrow{C'}M''$ to form a 4-cobordism $M\xrightarrow{C'\circ C}M''$ (which corresponds to combining spacetime slices to form a longer time evolution in which they occur consecutively), and the r.h.s is the composition of time evolution operators. All of our constructions manifestly satisfy this property.

We gave two explicit constructions for this $(\mathcal{H},U)$ data, which we called the \emph{combinatorial} and \emph{membrane-net} constructions, henceforth denoted $(\mathcal{H}^\text{comb},U^\text{comb})$ and $(\mathcal{H}^\text{mem},U^\text{mem})$ (respectively), both starting with the purely algebraic data of a fusion 2-category. The combinatorial version is a kind of lattice QFT whose vacuum sector is topological and its main advantage is that everything is very manifestly finite and computable though its topological nature is more sophisticated, while the membrane-net version is a skein-theoretic construction which is manifestly topological and very useful for general proofs though its finiteness and computability are somewhat less transparent. Both can be thought of as a notion of (topological) gauge theory for higher and non-invertible symmetry, where the combinatorial notion realizes a connection on a triangulation in a Dijkgraaf-Witten fashion and exhibits a gauge invariance by picking a representative out of each gauge orbit, while the membrane-net notion identifies equivalent connections by quotienting over all gauge transformations and changes of trivialization. The algebraic structure which plays the role of the gauge group in this higher and non-invertible setting is the fusion 2-category $\mathcal{C}$. We leave a third formulation which manifestly looks like the standard geometric definition of gauge theory for a future paper.

\paragraph{Combinatorial construction - conceptual idea}

In the combinatorial construction, we begin by picking a triangulation $\Delta$ on our closed 3-manifold and define a "geometric state space" $H^\text{comb}(M)$ as the space of superpositions of decorations of the triangulation components by various algebraic components derived from the (spherical pre)fusion 2-category $\mathcal{C}$, which can be thought of as placing a qudit at each triangulation component with dimension depending on the dimension of the triangulation component (and on the corresponding algebraic component of $\mathcal{C}$). A basis element of $H^\text{comb}(M)$ can also be thought of as a kind of lattice discretization of a field on $M$, though there is a large collection of different bases - none of which is more canonical than the other - which correspond to a different classical picture. Then, given a 4-cobordism $C:M_1\to M_2$ and triangulations $\Delta_i$ on $M_i$, we define for each pair of states $|\psi_i\rangle\in H^\text{comb}(M_i)$ a "path integral on $C$" by triangulating $C$ and performing a kind of weighted summation over all possible "discrete fields" on the triangulation, with the weights (i.e. the action) taken from $\mathcal{C}$'s structure. For a closed 4-manifold, this discrete path integral is precisely the state-sum pioneered by Douglas and Reutter, and it exhibits a remarkable property\footnote{While many proofs of this property make it seem like black magic, there exist very elementary procedures for obtaining a general state formula following the standard philosophy of quantum topology. One such derivation appears in \cite{Walker06}. In a sense, the state sum's invariance demands precisely the axioms of a fusion 2-category, hence it is the canonical algebraic structure for such constructions; this can be seen most transparently in (equivalent) definitions of $n$-categories based on simplicial sets, since in such formulations the associativity structure naturally labels components of simplicial complexes and the associativity coherence law comes directly from a Pachner move-like identity.}: its value is independent of the interior triangulation of $C$, hence only depends on the $\Delta_i, |\psi_i\rangle$ and $C$'s topology. We reproved this property using diagrammatic methods in an earlier paper, as well as a generalization incorporating surface defects. Note that instead of a discretization of a field theory, one can see this as an application of the fact that all $4$-simplices are equivalent from the point of view of a topological field theory, hence any path integral computation can be recovered from a finite set of calculations done on the 4-simplex by decomposing $C$ into simplices and performing each path integration separately with matching boundary conditions. The above procedure can be seen as the implementation of this idea, and the fusion 2-category can be seen as a neat organization of the aforementioned 4-simplex data.

To get rid of the $\Delta_i$ dependence, we defined a canonical subspace $\mathcal{H}^\text{comb}(M,\Delta)\hookrightarrow H^\text{comb}(M,\Delta)$ together with canonical identifications $\mathcal{H}^\text{comb}(M,\Delta)\xrightarrow{\cong}\mathcal{H}^\text{comb}(M,\Delta')$ for any pair of triangulations $\Delta,\Delta'$ on a 3-manifold $M$, s.t. the path integral is entirely supported on $|\psi\rangle$s inside the $\mathcal{H}^\text{comb}$ subspaces, and the canonical identifications preserve the path integral so that we can completely drop $\Delta$ from the notation once we restrict to the $\mathcal{H}^\text{comb}$ subspaces. We also found a canonical projection $H^\text{comb}\to\mathcal{H}^\text{comb}$, as well as a Hamiltonian on the $H^\text{comb}$ spaces whose ground state is precisely $\mathcal{H}^\text{comb}$. The Hamiltonian is a sum of commuting projectors, each of which implements a kind of "local Gauss law" for a kind of "lattice gauge theory", and the product of all these projectors is the $H^\text{comb}\to\mathcal{H}^\text{comb}$ projection.

\paragraph{Membrane-net construction - conceptual idea}

In the membrane-net construction, we don't introduce any auxiliary combinatorial or geometric structure. To define the space of membrane-nets $\mathcal{H}^\text{mem}(M)$ on a manifold $M$, we first look at the set of \emph{foams} on $M$, which are essentially a collection of embedded sheets in $M$ that meet along a collection of embedded wires which meet along a collection of point junctions/vertices. Each component of a foam is decorated by a different component of $\mathcal{C}$'s algebraic structure. One can think of a foam as decomposing $M$ into chambers in which we trivialize a "$\mathcal{C}$-principal bundle" (possibly with a "connection"), with the sheet decorations corresponding to (possibly non-invertible) transition functions, and the wires/vertices encode "higher transition functions" which relate the algebraic data on the sheets/wires that end on them. We define $H^\text{mem}(M)$ to be the space of all formal superpositions of foams, which is a very infinite dimensional space whose construction uses only $M$'s topology.

Then, we define a certain quotient of $H^\text{mem}(M)$ by identifying foams related by isotopies (corresponding to a deformation of the trivialization) and by certain local moves which change both the topological structure of the foam as well as its algebraic decorations (which correspond to higher, non-invertible gauge transformations between different trivializations), inspired by skein theory. This quotient is denoted $\mathcal{H}^\text{mem}(M)$, and its elements (which are equivalence classes of foams) are known as \emph{membrane-nets}. Note that $\mathcal{H}^\text{mem}(M)$ is a topological invariant of $M$, and inherits some interesting structure such as a canonical action of the mapping class group (by simply applying a diffeomorphism on the underlying foams), and for a certain class of fusion 2-categories recovers the well-known skein modules assigned to modular (or more generally ribbon fusion) categories, which are very powerful topological invariants by themselves.

For each triangulation $\Delta$, there is a canonical injection $H^\text{comb}(M,\Delta)\to H^\text{mem}(M)$ which replaces $\Delta$'s edges, faces and tetrahedra by their Poincare duals (sheets, wires and vertices, respectively) and decorates them according to the decorations of the triangulation, in general resulting in a superposition of foams. In an earlier paper, we have shown that precomposing with the canonical inclusion and postcomposing with the quotient map yields an isomorphism:
\begin{equation}
    \mathcal{H}^\text{comb}(M)\overset{\iota_\Delta}{\hookrightarrow}H^\text{comb}(M,\Delta)\to H^\text{mem}(M)\xrightarrow{q}\mathcal{H}^\text{mem}(M)
\end{equation}
hence $\mathcal{H}^\text{comb}(M)\cong\mathcal{H}^\text{mem}(M)$.

As for the path integral/time evolution in the membrane-net version, we can extract time evolution maps by pulling back the corresponding maps from the combinatorial setting through the canonical isomorphism, which involves an arbitrary choice of triangulation and can be a bit computationally intensive (besides the state-sum computations being difficult, one also has to apply the inverse isomorphism $\mathcal{H}^\text{mem}\to\mathcal{H}^\text{comb}$, which requires us to first apply many isotopies and local moves to bring the foams to a certain non-canonical form that respects the triangulation in some sense), and one could only hope that the resulting map on membrane-nets might have an alternative clean description directly in terms of membrane-nets. In a previous paper \cite{ReischIII}, we performed this procedure in five elementary cases (known to topologists as "handle attachments") and found such clean descriptions. By a known (and not very deep) theorem, all 4-cobordisms are compositions of these elementary processes, and decompositions into such elementary processes are easy to extract. In this way we obtain path integrals in the membrane-net picture which coincide with the state-sum construction.

\subsubsection{4-3-2 theory}\label{4-3-2 theory}

\paragraph{Core data and operations}\label{4-3-2 setup}

\begin{figure}[H]
        \includegraphics[width=1\textwidth]{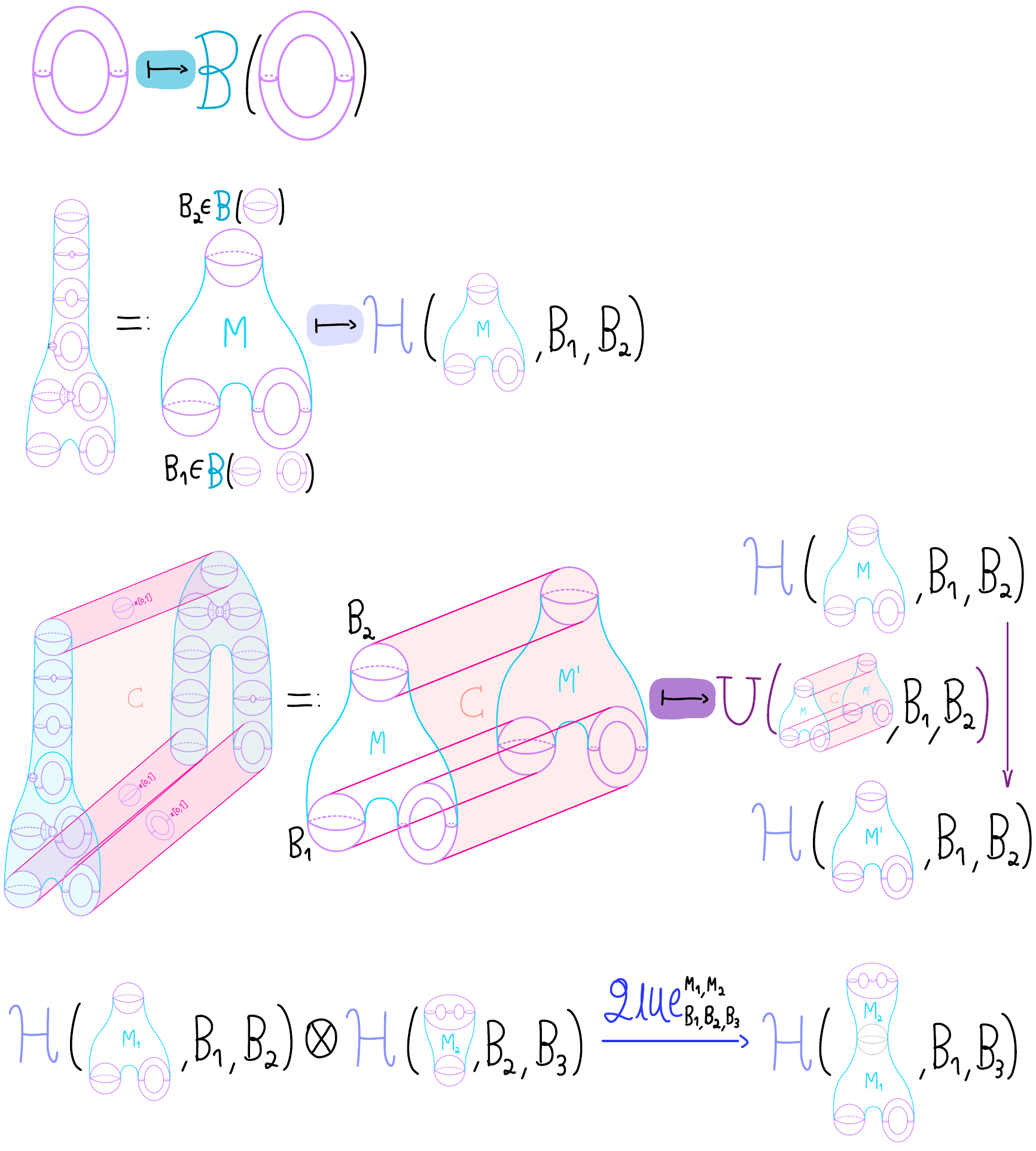}
        \centering{}\caption{The raw data making up the 4-3-2 theory.}\label{core data}
\end{figure}

In a TQFT with possible spatial boundaries, i.e. a 4-3-2 theory, the physical data naturally fits into three layers of structure together with a special operation, which in their most raw form consist of (see figure \ref{core data}):

\begin{itemize}
    \item \textbf{\color{teal}Sets of boundary conditions $\mathcal{B}(S)$}: Given a surface $S$, we can consider the set $\mathcal{B}(S)$ of boundary conditions on the surface $S$, or in other words the possible restrictions of fields to $S$.
    \item \textbf{\color{Lily's Periwinkle}Vector spaces of states $\mathcal{H}(M,B_1,B_2)$}: Given a 3-cobordism $M:S\to S'$ (i.e. a 3-manifold with boundary $\partial M=S\uplus (-S')$) and a pair of boundary conditions $B\in\mathcal{B}(S),\ B'\in\mathcal{B}(S')$, we can consider the space of states $\mathcal{H}(M,B,B')$ for quantum fields on $M$ with prescribed boundary conditions $B,B'$.
    \item \textbf{\color{Plum}Time evolution maps $U(C,B_1,B_2)$}: Given a 4-cobordism $C: M\Rightarrow M'$ where $M,M'$ are by themselves 3-cobordisms $M,M':S\to S'$, we can treat it as a slice of spacetime interpolating between $M$ and $M'$, so we should provide time evolution maps $U(C,B,B'):\mathcal{H}(M,B,B')\to \mathcal{H}(M',B,B')$ indexed by $B,B'$ and interpreted as the path integral on $C$ with fixed spatial boundary conditions.
    \item \textbf{\color{blue}Gluing map $\text{glue}(\_,\_)$} Given a pair of 3-cobordisms $S_1\xrightarrow{M}S_2\xrightarrow{M'}S_3$ together with boundary conditions $B_i\in\mathcal{B}(S_i)$, we should be able to glue a pair of classical field configurations on $M,M'$ satisfying these boundary conditions to obtain a classical field configuration on $M'\circ M$, the composed 3-cobordism (defined by gluing $M$ to $M'$ along $B_2$). At the quantum level this should manifest as a canonical bilinear map:
    \begin{equation}
        \text{glue}^{M,M'}_{B_1,B_2,B_3}:\mathcal{H}(M,B_1,B_2)\times\mathcal{H}(M',B_2,B_3)\to\mathcal{H}(M'\circ M,B_1,B_3)
    \end{equation}
\end{itemize}

As in the 4-3 part, we describe in this paper a pair of independent constructions for this raw data from a given (spherical pre)fusion 2-category: a combinatorial version and a membrane-net version. Roughly, the two constructions go as follows:
\\
\\
\textbf{Combinatorial construction of the 4-3-2 data}

\begin{itemize}
    \item {\color{teal}$\mathcal{B}^\text{comb}(S,\Delta)$} is defined using a triangulation $\Delta$ on $S$, and is simply the set of allowed decorations on its edges and triangles following the same rules as in the bulk. This set is sensitive to the choice of $\Delta$.
    \item {\color{Lily's Periwinkle}$\mathcal{H}^\text{comb}(M,B_1,B_2)$} is defined on a 3-cobordism $M:S_1\to S_2$ where the $S_i$ are equipped with triangulations $\Delta_i$ so that the $B_i$ can even be defined. We define it like in the 4-3 case as a kind of canonical projection of the space of superpositions of decorations of a triangulation of $M$ that restricts to the $\Delta_i$ at the boundaries, where the projection is defined by multiplying all of the local projectors supported on interior regions of $M$, with the boundary condition left untouched. This, in turn, gets rid of the bulk triangulation dependence by identifying the various lattice realizations canonically as in the 4-3 theory, though only triangulations with identical boundary restriction are identified.
    \item \textbf{\color{Plum}$U^\text{comb}(C,B_1,B_2)$} is defined by the state sum on a 4-cobordism $C:M\Rightarrow M':S_1\to S_2$, though some care must be taken regarding $C$'s boundary. Since its boundary must include $M$ and $M'$, which by themselves have boundaries $S_1,S_2$ each, there are two main conventions for what $C$'s boundary could look like: either $\partial C$ is the gluing of $M,M'$ along their shared boundaries, or $M,M'$ are disjoint with an $S_i\times[0,1]$ cylinder connecting the corresponding boundaries (which corresponds to the boundaries remaining stationary). We call these the \emph{pinched} and \emph{unpinched} conventions, respectively. We provide in this paper appropriate definitions for both conventions. In the pinched case, a pair of states $|\psi\rangle\in\mathcal{H}^\text{comb}(M,B_i),\ |\psi'\rangle\in\mathcal{H}^\text{comb}(M',B_i)$ determine a state on the closed 3-manifold $\partial C$, hence the state sum can be computed as before. In the unpinched case, we need to pick a triangulation on the $S_i\times[0,1]$ cylinders which restricts to the $\Delta_i$ at each boundary of a cylinder, then decorate it with an appropriate state (possibly in $H^\text{comb}(S_i\times[0,1],B_1,B_1)$ and not necessarily in $\mathcal{H}^\text{comb}(S_i\times[0,1],B_1,B_1)$). While there is no canonical choice, we make a minimalistic choice that generalizes nicely, and show later in the paper that all reasonable choices yield the same state sum.
    \item \textbf{\color{blue}$\text{glue}(\_,\_)$} for some $S_1\xrightarrow{M_1}S_2\xrightarrow{M_2}S_3$ and $B_i\in\mathcal{B}^\text{comb}(S_i)$ could naively be defined on a pair of states $|\psi_i\rangle$ on the $M_i$ by pushing forward the decorations under the inclusion $M_i\hookrightarrow M_2\circ M_1$. However, this may violate the "local Gauss law" demanded by projectors localized on the $S_2$, since they play no role in defining the $\mathcal{H}^\text{comb}(M_i,B_i,B_{i+1})$ subspaces, so such a naive gluing would only result in a state that's in $H^\text{comb}(M_2\circ M_1,B_1,B_3)$. We defined $\text{glue}(|\psi\rangle,|\psi'\rangle)$ as the image of this naive gluing under the canonical projector:
    \begin{equation}
        H^\text{comb}(M_2\circ M_1,B_1,B_3)\to\mathcal{H}^\text{comb}(M_2\circ M_1,B_1,B_3).
    \end{equation}
\end{itemize}

Note that two complications seem to arise from this construction: 
\begin{enumerate}
    \item The unpinched $U$ maps may not satisfy the causality condition since their gluing would alter the cylinders' decorations as well as the underlying triangulation. This will be resolved by showing mid-construction a partial equivalence with the membrane-net formalism, which suffices for deducing that this doesn't cause any problems. The key tool here are the \emph{identity states} expanded on in \ref{morita 2-functor}.
    \item A more serious problem is that the above construction seems to heavily depend on the choice of triangulation on surfaces, so that it doesn't seem to describe a \emph{topological} QFT. We will see that nevertheless the resulting once extended TQFTs (see \ref{beyond Morita 2-fuctor}) are physically equivalent in an appropriate sense.
\end{enumerate}

\textbf{Membrane-net construction of the 4-3-2 data}

\begin{itemize}
    \item {\color{teal}$\mathcal{B}^\text{mem}(S)$} is defined as the set \emph{boundary foams} on $S$, which are roughly anything that one could get by putting $S$ in some 3-manifold and letting it generically intersect a (bulk) foam. Concretely, this means we have a collection of wires embedded in $S$ intersecting along certain vertices, and these wires and vertices carry decorations that in the bulk would correspond to a valid decoration of sheets and wires (respectively), so that (bulk) foams can end on boundary foams in a natural way. Unlike $\mathcal{B}^\text{comb}$, this is a very big (and non-discrete) set, admitting a canonical action of $\text{Diff}S$. We often denote $\mathcal{B}^\text{mem}(S)$'s elements by $F$ instead of $B$, though we still use $B$ when we don't specify a choice of construction.
    \item {\color{Lily's Periwinkle}$\mathcal{H}^\text{mem}(M,F_1,F_2)$} is defined on a 3-cobordism $M:S_1\to S_2$ by taking the space $H^\text{mem}(M,F_1,F_2)$ of formal superpositions of foams on $M$ that restrict to the $F_i$ at the corresponding boundaries, then modding out by isotopies and local relations occurring in interior balls. In particular, a germ at the boundary is preserved.
    \item \textbf{\color{Plum}$U^\text{mem}(C,F_1,F_2)$} is defined in essentially the same way as in the 4-3 theory, since the description of the elementary processes is local in the attaching region of the handle (so in the first place it was agnostic to the existence of a boundary).
    \item \textbf{\color{blue}$\text{glue}(\_,\_)$} for some $S_1\xrightarrow{M_1}S_2\xrightarrow{M_2}S_3$ and $F_i\in\mathcal{B}^\text{mem}(S_i)$ is defined on foams by a literal gluing along $B_2$, and extends to membrane-nets in a well-defined manner since this commutes with bulk local relations and isotopies.
\end{itemize}

\paragraph{2-functor - profunctorial/Morita version}\label{morita 2-functor}\label{summary of 2-functor}

Just as the data of the 4-3 theory fit into a (symmetric monoidal) 1-functor, so does the data of the 4-3-2 theory fit into a \emph{(symmetric monoidal) 2-functor}. However, the latter is a much more technically and conceptually involved construction/organization, and so we are rewarded with multiple powerful physical statements. Practically, this is a sophisticated organization of the raw data from \ref{4-3-2 setup}, and the claim that it satisfies the \emph{coherence laws} of a 2-functor is a collection of theorems (of varying complexity and nontriviality) that can be summarized together as a notion of \emph{spatial locality}.

\begin{figure}[H]
        \includegraphics[width=0.74\textwidth]{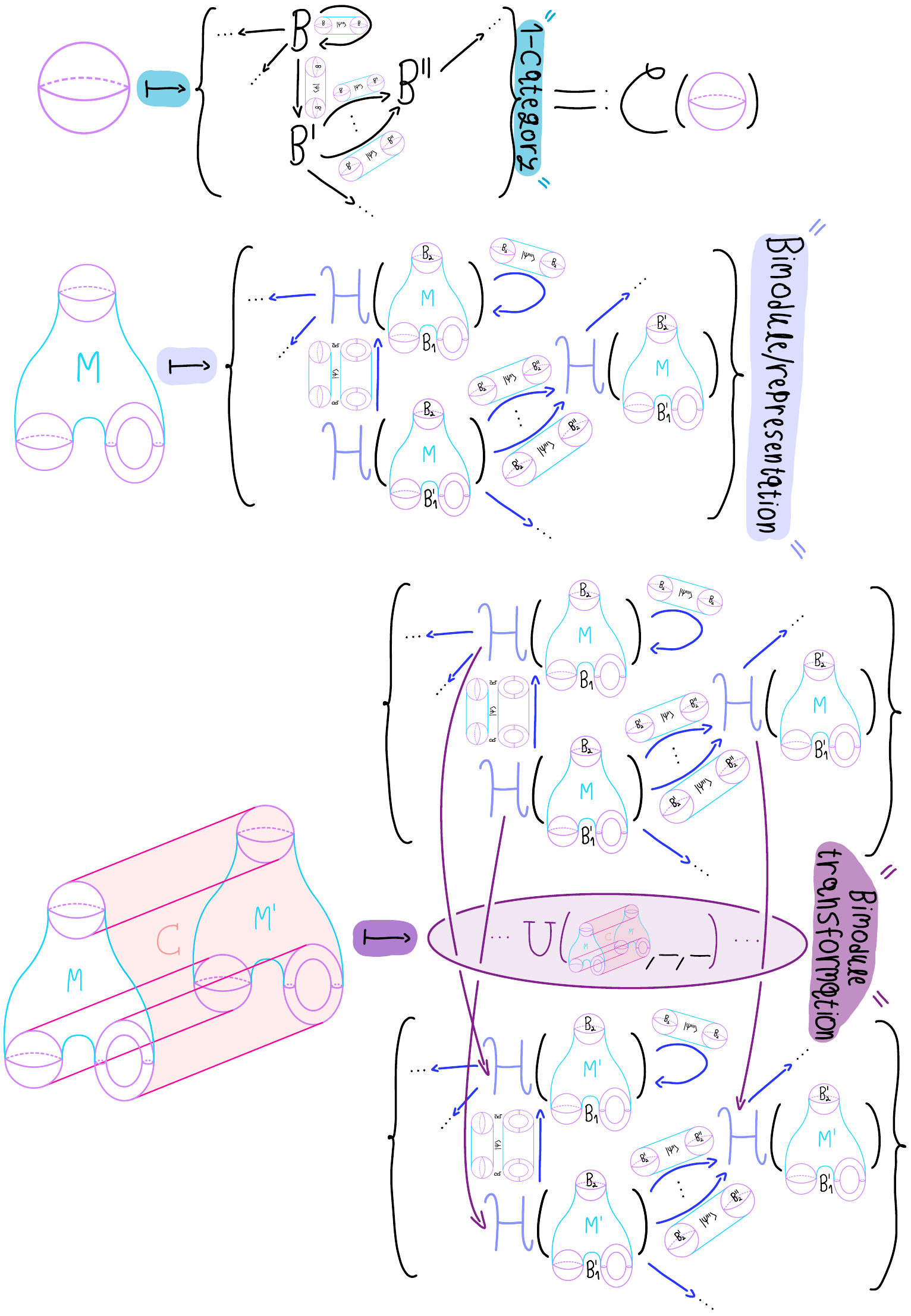}
        \centering{}\caption{Reorganizing the raw data into more sophisticated algebraic structures (the picture is embedded as a pdf, so we recommend zooming in). In the first row we depict the category $\mathcal{C}(S)$, whose objects ($B,B',B'',\dots$) are boundary conditions on $S$ and whose 1-morphisms/arrows are states on the cylinder interpolating between the corresponding pair of boundary conditions. In the second row we depict the (categorified) bimodule $\mathcal{H}(M,\_,\_)$, which to a specific $M:S\to S'$ assigns for every pair of boundary conditions $B_1,B_2$ on the source and target of $M$ the vector space $\mathcal{H}(M,B_1,B_2)$ (in the figure $(M,B_1,B_2)$ is drawn as $M$ with its two boundaries decorated by the labels $B_1,B_2$), to every $|\psi\rangle:B_1\to B_1'$ we assign a linear map $\mathcal{H}(M,B_1',B_2)\to\mathcal{H}(M,B_1,B_2)$ (since we're gluing the cylinder to the source of $M$, hence the gluing is done along the cylinder's boundary) and similarly to every $|\psi\rangle:B_2\to B_2'$ we assign a linear map $\mathcal{H}(M,B_1,B_2)\to\mathcal{H}(M,B_1,B'_2)$ (this time in the same direction since we are gluing $M$'s target to the cylinder's source). For a fixed $B_1$, this collection of vector spaces and maps has the same "shape" as $\mathcal{C}(S')$, while for fixed $B_2$ it has the same "shape" as $\mathcal{C}(S)^\text{op}$ (i.e. all arrows are reversed). In the third row we depict the bimodule map $U(C,\_,\_)$, which sends each vector space in the bimodule $\mathcal{H}(M,\_,\_)$ (upper $\{\ \}$) to the corresponding vector space in the bimodule $\mathcal{H}(M',\_,\_)$ through a linear map (plum arrow), and the collection of these linear maps (encircled in plum) is what defines a single bimodule map $\mathcal{H}(M,\_,\_)\to\mathcal{H}(M',\_,\_)$}\label{Morita 2-functor}
\end{figure}

First, we notice that the raw data can be upgraded to the following algebraic structures (see figure \ref{Morita 2-functor}):
\begin{itemize}
    \item \textbf{\color{teal}Categories of boundary conditions $\mathcal{C}(S)$}: Given a surface $S$, we can obtain not just a set $\mathcal{B}(S)$ of boundary conditions on the surface $S$, but an entire \emph{linear category} - also known as an \emph{algebroid} - denoted $\mathcal{C}(S)$. This consists of a set of "objects" $\mathcal{C}(S)^0$ (which in our case is $\mathcal{C}(S)^0\coloneqq\mathcal{B}(S)$), for each pair of objects $B,B'\in\mathcal{C}^0$ a vector space of "morphisms" $\mathcal{C}(S)^1_{BB'}$\footnote{Often denoted $\text{Hom}_{\mathcal{C}(S)}(B,B')$} (which in our case is the space of cylinder states interpolating between $B,B'$, i.e. $\mathcal{C}(S)^1_{BB'}\coloneqq\mathcal{H}(S\times[0,1],B,B')$), and a (bilinear) composition operation $\mathcal{C}(S)^1_{BB'}\times\mathcal{C}(S)^1_{B'B''}\to\mathcal{C}(S)^1_{BB''}$ (which in our case is given by the $\text{glue}(\_,\_)$ maps). An algebroid can be thought of as the "many object generalization" (also known as the \emph{oidification}) of an algebra: an algebroid with a single object is just a vector space with a bilinear operation, hence an ordinary algebra, and so the existence of multiple objects simply restricts which compositions can be performed. Following standard convention, we will often write $|\psi\rangle:B\to B'$ to denote a morphism $|\psi\rangle\in\mathcal{C}(S)^1_{BB'}$, and will think of it as a kind of "arrow" between $B$ and $B'$\footnote{Note that this is a direct generalization of the D-brane categories familiar from worldvolume theories: if we think of our TQFT as such a worldvolume theory for a $3$-brane, then $\mathcal{C}(S)^0$ is essentially the collection of D-branes and $|\psi\rangle:B\to B'$ is literally a $3$-brane configuration stretching between $B$ and $B'$, justifying the arrow notation.}. {\color{gray}Note that for this to define an honest category, certain associativity and unitality axioms must be obeyed.}
    \item \textbf{\color{Lily's Periwinkle}(categorified) bimodules of states $\mathcal{H}(M,\_,\_)$}: Given a 3-cobordism $M:S_1\to S_2$, the collection of vector spaces $\left\{\mathcal{H}(M,B_1,B_2)\right\}^{B_2\in\mathcal{B}(S_2)}_{B_1\in\mathcal{B}(S_1)}$ admits a canonical (categorified) left action of $\mathcal{C}(S_1)$ and a right action of $\mathcal{C}(S_2)$ (or oppositely, depending on the convention), meaning for each $|\psi_i\rangle:B_i\to B_i'$ we have linear maps:
    \begin{equation}
        \mathcal{H}(M,B_1,B_2)\xleftarrow{|\psi_1\rangle\overline\circ\_}\mathcal{H}(M,B'_1,B_2)\xrightarrow{\_\overline\circ|\psi_2\rangle}\mathcal{H}(M,B'_1,B'_2)
    \end{equation}
    which in our case are given by the glue maps:
    \begin{equation}
        |\psi_1\rangle\overline\circ\_\coloneqq\text{glue}^{S_1\times[0,1],M}_{B_1,B'_1,B_2}(|\psi_1\rangle,\_),\quad \_\overline\circ|\psi_2\rangle\coloneqq\text{glue}^{M,S_2\times [0,1]}_{B'_1,B_2,B'_2}(|\psi_2\rangle,\_).
    \end{equation}
    This structure is known as a \emph{$(\mathcal{C}(S_1),\mathcal{C}(S_2))$-bimodule} or a \emph{profunctor} $\mathcal{H}(M,\_,\_):\mathcal{C}(S_1)\tobar\mathcal{C}(S_2)$, and can be thought of as a kind of arrow from $\mathcal{C}(S_1)$ to $\mathcal{C}(S_2)$. It can also be thought of as a kind of "categorified representation" of each of the algebroid $\mathcal{C}(S_1)^\text{op},\mathcal{C}(S_2)$ (where $\mathcal{C}(S_1)^\text{op}$ is $\mathcal{C}(S_1)$ with morphism directions formally flipped): whereas an algebra representation consists of a single vector space on which the algebra's elements act by linear maps, an algebroid representation consists of a separate vector space \emph{for each object} together with a linear map for each morphism whose source and target are the vector spaces assigned to the tip and tail of the morphism. {\color{gray}Note that for this to define an honest categorified representation/bimodule/profunctor, the composition of the linear maps must match the morphism compositions.}
    \item \textbf{\color{Plum}Time evolution natural transformations $U(C,\_,\_)$}: Given a 4-cobordism $C: M\Rightarrow M':S\to S'$, the collection of maps $\left\{U(C,B,B')\right\}^{B'\in\mathcal{C}(S')^0}_{B\in\mathcal{C}(S)^0}$ essentially interpolates between the pair of categorified representations/bimodules/profunctors $\mathcal{H}(M,\_,\_)$ and $\mathcal{H}(M',\_,\_)$ as a whole, hence should really be viewed as a single mathematical object, known as a \emph{categorified intertwiner/bimodule map/natural transformation of profunctors}, depending on the naming convention (respectively). {\color{gray}Note that for this to define an honest categorified intertwiner/bimodule map/natural transformation, the time evolution maps $U(C,\_,\_)$ must commute with the (categorified) actions of $\mathcal{C}(S), \mathcal{C}(S')$ on $\mathcal{H}(M,\_,\_)$.}
\end{itemize}

Already at the level of the above three layers, we see that there are nontrivial conditions (gray text) that the formalism suggests, which we must prove if we are to call $\mathcal{C}(S),\mathcal{H}(M,\_,\_),U(C,\_,\_)$ algebroids, bimodules and intertwiners (respectively). Once these are verified, the assignments:

\begin{equation}
    {\color{Orchid}S}{\color{teal}\longmapsto\mathcal{C}}({\color{Orchid}S}),\qquad \quad {\color{cyan}M}{\color{Lily's Periwinkle}\longmapsto\mathcal{H}}({\color{cyan}M},\_,\_),\qquad {\color{Lavender}C}{\color{Plum}\longmapsto U}({\color{Lavender}C},\_,\_)
\end{equation}
together form what's known as a \emph{(symmetric monoidal) 2-functor} $\text{Bord}_{4,3,2}\to\text{2Prof}$, also known as a \emph{(Morita) once-extended TQFT} or a \emph{(Morita) 4-3-2 TQFT}, if they satisfy a collection of axioms known as the \emph{coherence laws} of the 2-functor (the Morita prefix will soon be explained). Concretely, proving the conditions colored in gray together with those coherence laws that don't follow immediately from the causality discussed in \ref{4-3 recap} essentially boils down to proving the following 4-part theorem, ordered by increasing non-triviality:

\begin{center}
\vspace{\intextsep} 
\begin{tcolorbox}[
    width=0.9\textwidth,          
    colback=gray!5,               
    colframe=black!75,            
    arc=2pt,                      
    boxrule=0.8pt                 
]
    {\centering\Large\bfseries Theorem: 2-functoriality/spatial locality}\label{theorema} \\[0.5em]
    \begin{enumerate}
        \item \textbf{Associativity/gluing locality:} For all 3-cobordisms ${S_1}\xrightarrow{M}S_2\xrightarrow{M'}S_3\xrightarrow{M''}S_4$ and every $B_i\in\mathcal{B}(S_i)$, the following equation holds:
        \begin{equation}
        \begin{split}
            \text{glue}_{B_1,B_3,B_4}^{M'\circ M,M''}\circ(\text{glue}_{B_1,B_2,B_3}^{M,M'}\otimes1_{\mathcal{H}(M'',B_3\uplus B_4)})\\=\\
            \text{glue}_{B_1,B_2,B_4}^{M,M''\circ M'}\circ(1_{\mathcal{H}(M,B_1\uplus B_2)}\otimes\text{glue}_{B_2,B_3,B_4}^{M',M''})
        \end{split}
        \end{equation}
        or in commutative diagram form:
        \begin{equation*}
            \resizebox{0.9\textwidth}{!}{%
            \begin{tikzcd}[row sep=4em, column sep=0em, ampersand replacement=\&] 
              \& 
              {\color{Lily's Periwinkle}\mathcal{H}}(M,B_1,B_2)\otimes{\color{Lily's Periwinkle}\mathcal{H}}(M',B_2,B_3)\otimes{\color{Lily's Periwinkle}\mathcal{H}}(M'',B_3,B_4) 
              \arrow[dr, blue, "1_{{\color{Periwinkle}\mathcal{H}}(M,B_1,B_2)}\otimes\text{glue}^{M',M''}_{B_2,B_3,B_4}"] \arrow[dl, blue, "\text{glue}^{M,M'}_{B_1,B_2,B_3}\otimes1_{{\color{Periwinkle}\mathcal{H}}(M'',B_3,B_4)}"'] 
              \& \\
              {\color{Lily's Periwinkle}\mathcal{H}}(M'\circ M,B_1,B_3)\otimes{\color{Lily's Periwinkle}\mathcal{H}}(M'',B_3,B_4) 
              \arrow[dr, blue, "\text{glue}^{M'\circ M,M''}_{B_1,B_3,B_4}"'] 
              \& \& 
              {\color{Lily's Periwinkle}\mathcal{H}}(M,B_1,B_2)\otimes{\color{Lily's Periwinkle}\mathcal{H}}(M''\circ M',B_2,B_4)
              \arrow[dl, blue, "\text{glue}^{M,M''\circ M'}_{B_1,B_2,B_4}"] \\
              \& 
              {\color{Lily's Periwinkle}\mathcal{H}}(M''\circ M'\circ M,B_1,B_4) 
              \&
            \end{tikzcd}%
            }
        \end{equation*}
        \item \textbf{Unitality/uniform states:} For each $S$ and $B\in\mathcal{B}(S)$, there exists a distinguished state $|1_B\rangle\in\mathcal{C}(S)^1_{BB}$ such that:
        \begin{equation}
            \text{glue}^{S\times[0,1],M}_{B,B,B'}(|1_B\rangle,\_)=1_{\mathcal{H}(M,B,B')}=\text{glue}^{M,S'\times[0,1]}_{B,B',B'}(\_,|1_{B'}\rangle)
        \end{equation}
        holds for all $M:S\to S'$ and $B\in\mathcal{B}(S),B'\in\mathcal{B}(S')$.
        \item \textbf{Naturality/"no propagating degrees of freedom":} Time evolution commutes with gluing, meaning for every $S\xrightarrow[M_1]{M'_1}S'\xrightarrow[M_2]{M_2'}S''$, $B\in\mathcal{B}(S),\ B'\in\mathcal{B}(S'),\ B''\in\mathcal{B}(S'')$ and $C_i:M_i\to M_i'$, the following diagram commutes:
        \begin{equation}
            \begin{tikzcd}[column sep=huge, row sep=large]
            {\color{Lily's Periwinkle}\mathcal{H}}(M_1,B,B')\otimes{\color{Lily's Periwinkle}\mathcal{H}}(M_2,B',B'') \arrow[r, blue, "{\text{glue}^{M_1,M_2}_{B,B',B''}}"] \arrow[d, Plum, "{U(C_1,B,B')\otimes U(C_2,B',B'')}"]
            & {\color{Lily's Periwinkle}\mathcal{H}}(M_2\circ M_1,B,B'') \arrow[d, Plum, "{U(C_2\circ C_1,B,B'')}"] \\
            {\color{Lily's Periwinkle}\mathcal{H}}(M'_1,B,B')\otimes{\color{Lily's Periwinkle}\mathcal{H}}(M'_2,B',B'') \arrow[r, blue, "{\text{glue}^{M'_1,M'_2}_{B,B',B''}}"]
            & {\color{Lily's Periwinkle}\mathcal{H}}(M'_2\circ M'_1,B,B'')
            \end{tikzcd}
        \end{equation}
        where $C_2\circ C_1:M_2\circ M_1\Rightarrow M_2'\circ M_1'$ is the gluing of $C_2,C_1$ in the spatial direction along their shared $S'\times[0,1]$ boundary.
        \item \textbf{Horizontal functoriality/state space locality:} For every $S\xrightarrow{M}S'\xrightarrow{M'}S''$, we have a canonical equivalence of bimodules:
        \begin{equation}\label{coend formul}
            \mathcal{H}(M'\circ M,\_,\_)\cong\int^{B\in\mathcal{C}(S')}\mathcal{H}(M,\_,B)\otimes\mathcal{H}(M',B,\_).
        \end{equation}
        where the r.h.s is the \emph{coend} over $\mathcal{C}(S')$.
    \end{enumerate}
\end{tcolorbox}
\vspace{\intextsep} 
\end{center}
\textbf{Interpretations/significance}

Each of the above four statements expresses a different physical aspect of locality, so let us expand on their interpretations and significance.

\begin{enumerate}
    \item The first part of the theorem tells us that the action of gluing states on 3-manifolds to form a state on the glued 3-manifold is a local operation: if we glue $M$ to $M'$ along some component of $M'$'s boundary and glue $M''$ to $M'$ along a disjoint component of the boundary, the order of the gluings should not affect the result, since classically the gluing affects only the infinitesimal neighborhood of the gluing region. This property will be almost immediate from both of our explicit constructions, but at the level of the abstract structure described in \ref{4-3-2 setup} it is a nontrivial demand: the linear maps $\text{glue}(\_,\_)$ could have been arbitrary maps of state spaces, with no clear interaction with the TQFT's locality, as could happen for non-local quantum systems.
    \item The second part of the theorem is more mysterious physically, and corresponds to the existence of states on $S\times[0,1]$ which are essentially "constant in the $[0,1]$ direction", together with the statement that extending a manifold by such a state from one of its boundary components is a trivial operation on the quantum theory\footnote{Even at the level of the 3-manifold itself, this operation of course takes it to a different 3-manifold, so we are implicitly assuming an identification of $M\circ (S\times[0,1])$ with $M$. Such a diffeomorphism always exists since we are simply stretching the boundary outwards, but there are many such diffeomorphisms, each taking classical fields on $M\circ (S\times[0,1])$ to a different field on $M$, and there is no canonical choice. Fortunately, we single out a connected family of such diffeomorphisms, and at the quantum level this implies that the difference of the resulting states is a null state, so we can safely ignore it. When we go down in dimension to the gluing of surfaces along their boundary we will have to be more careful, since boundary conditions can't be identified under deformations as naively as states, but we will see that this distinguished family is smoothly parametrized by a contractible space so we can carefully ignore this ambiguity.}. While this is easy to establish in some TQFT descriptions (such as our membrane-net construction), in others it can be highly nontrivial (for instance in our combinatorial construction). These uniform/identity states are crucial for some definitions (say defining time evolution maps assigned to 4-cobordisms between 3-manifolds with boundary, which requires a notion of constant boundary conditions on the sides of the cobordism) and some proof details, as well as some computations.
    \item The third part of the theorem gives a precise meaning to the well-known slogan that TQFTs have "no propagating degrees of freedom". In a path integral formulation, gluing followed by time evolution computes the path integral on $C_2\circ C_1$, while time evolution followed by gluing computes the same path integral but with an extra condition that the fields' restriction to the temporal wall $S'\times [0,1]$ (which separates the 4-cobordism into $C_1$ and $C_2$) be a uniform state (or in other words the fields restrict to a fixed, non-changing boundary condition on $S'$ at every point in time), then sums over all possible boundary conditions on $S'$. This essentially freezes the dynamics on the wall separating the spatial manifold into two, so nothing can propagate from one side to the other, though the two sides are still coupled through the condition that they share the same boundary conditions. A more nuanced interpretation is that once we get rid of null states, we are only left with special superpositions of fields which are diffeomorphism invariant (or equivalence classes closed under diffeomorphisms in the membrane-net picture) and often invariant under more powerful symmetries, which forces the summation over all histories of fields with such an input superposition to result in the same superposition of boundary conditions along the wall at all times, though the former interpretation is more physically illuminating.
    \item The fourth part of the theorem is often the least trivial to establish, and its very statement uses a categorical notion unfamiliar to many physicists, namely the notion of a coend. However, it is a powerful statement and perhaps the one that captures the locality of a TQFT (as opposed to an arbitrary quantum mechanical system on manifolds, which need not be local) best, and is also a strong computational tool. The idea behind this property is that in principle, since a classical field on a 3-manifold $M$ can be described by decomposing $M$ along a surface into $M=M_2\circ M_1$ then specifying a field configuration on each $M_i$ s.t. their restrictions to $M_1\cap M_2\coloneqq S'$ agree, we should also be able to describe a state of quantum fields on such a 3-manifold $M$ as a superposition of states of the form $\text{glue}(|\psi_1\rangle,|\psi_2\rangle)$ where $|\psi_i\rangle$ is a state on $M_i$. Naively, this suggests a decomposition:
    \begin{equation}
        \mathcal{H}(M_2\circ M_1,\_,\_)\overset{?}\cong\bigoplus_{B}\mathcal{H}(M_1,\_,B)\otimes\mathcal{H}(M_2,B,\_).
    \end{equation}
    However, such a decomposition can't be true on the nose, since the gluing of two cylinders is a cylinder so if we pick some specific $B_0\in\mathcal{B}(S)$, we find that $\mathcal{H}(S\times[0,1],B_0,B_0)$ (the l.h.s) is isomorphic to a direct sum of spaces that contain $\left(\mathcal{H}(S\times[0,1],B_0,B_0)\right)^{\otimes2}$ as a summand, and in general this is not a 1-dimensional space and the rest of the terms in the direct sum are in general not 0-dimensional. Physically, this can be understood as a quantum phenomenon, either as a result of the fact that gluing a pair of non-null states may result in a null state (which we don't include in our spaces of states), or (equivalently) as a result of the fact that the non-null states are special superpositions which are invariant under isotopies (and in general under even stronger symmetries) hence for every $|\psi\rangle\in\mathcal{C}(S)^1_{BB'}$ pairs of states of the form:
    \begin{equation}
        \left(|\psi_1\rangle\overline\circ|\psi\rangle\right)\otimes |\psi_2\rangle,\quad\left(|\psi_1\rangle\otimes|\psi\rangle\right)\overline\circ |\psi_2\rangle
    \end{equation}
    will coincide under $\text{glue}(\_,\_)$ (which essentially averages over isotopies after the gluing, as shown intuitively in figure \ref{1-coend intuition}). The \emph{coend formula} \ref{coend formul} (later appearing as equation \ref{1-coend formula}) says that the $\text{glue}(\_,\_)$ maps are surjective, and the above class of examples covers \emph{all} of the possible degeneracy, or equivalently:
    \begin{equation}\label{longcoend}
    \begin{split}
        \mathcal{H}(M'\circ M,\_,\_)\xleftarrow[\text{glue}]{\cong}\bigoplus_{B}\mathcal{H}(M,\_,B)\otimes\mathcal{H}(M',B,\_)/\text{ker}\left(\bigoplus_{B}\text{glue}(\_,\_)\right)= \\
        \bigoplus_{B}\mathcal{H}(M,\_,B)\otimes\mathcal{H}(M',B,\_)/\bigoplus_{|\psi\rangle:B\to B'}\text{Im}\left(1_{\mathcal{H}(M,\_,B)}\otimes\left(|\psi\rangle\overline\circ\_\right)-\left(\_\overline\circ|\psi\rangle\right)\otimes1_{\mathcal{H}(M',B',\_)}\right),
    \end{split}
    \end{equation}
    where the expression on the bottom row of \ref{longcoend} (which only uses the bimodule structure hence is defined for any pair of bimodules) is often called a \emph{coend} and denoted:
    \begin{equation}
        \int^{B\in\mathcal{C}(S)}\mathcal{H}(M,\_,B)\otimes\mathcal{H}(M',B,\_).
    \end{equation}
    Practically, this allows us to compute the space of states assigned to a 3-manifold by cutting it into simple pieces, understanding the bimodule structure of each piece, then substituting in the coend formula.
\end{enumerate}

This paper's results include a proof that our combinatorial and membrane-net constructions indeed form such 2-functors, as well as a proof of their equivalence\footnote{As we will see in \ref{beyond Morita 2-fuctor}, there is a notion of equivalence in this "Morita" setting which is weaker than the usual equivalence of categories, and indeed only once we lift the "Morita" constructions to extended TQFTs in the standard sense will we see a categorical equivalence.}.

\paragraph{Lifting to an extended TQFT (via Kan extensions)}\label{beyond Morita 2-fuctor}

In \ref{Morita 2-functor}, we have seen how the core data of 4-3-2 theory fits into the structure of a 2-functor $\text{Bord}_{4,3,2}\to2\text{Prof}$, with the functoriality statement expressing a notion of locality and providing a few (important) computational tools. However, the usual notion of a \emph{once extended TQFT} - as envisioned by \cite{BD95} and \cite{Law93} - is that of a 2-functor $Z_2:\text{Bord}_{4,3,2}\to2\text{Vect}$, which concretely assigns:

\begin{itemize}
    \item \emph{Cocomplete} (or sometimes, \emph{Cauchy complete}) linear categories $Z_2(S)$ to closed 2-manifolds $S$. These are algebroids which are closed under various natural operations, in particular including direct sums of objects, which allows us to take superpositions of fields with different boundary conditions, a structure that should be present in a full quantum theory. For this reason they are often called \emph{2-vector spaces}, since superpositions now make sense in both the object and morphism layers.
    \item \emph{Linear functors} $Z_2(M):Z_2(S)\to Z_2(S')$ to 3-cobordisms $M:S\to S'$. These are the natural and common notion of a "map between linear categories" (unlike the more exotic-seeming notion of a categorified bimodule): such a linear functor takes objects $B\in Z_2(S)^0$ to objects $Z_2(M)(B)\in Z_2(S')^0$ and morphisms $|\psi\rangle: B\to B'$ to morphisms $Z_2(M)(|\psi\rangle):Z_2(M)(B)\to Z_2(M)(B')$ s.t. compositions (and identity states) are preserved.
    \item \emph{Natural transformations} $Z_2(C):Z_2(M)\to Z_2(M')$ to 4-cobordisms $C:M\Rightarrow M':S\to S'$. These are the natural notion of a "morphism of functors", assigning a morphism $Z_2(C)(B):Z_2(M)(B)\to Z_2(M')(B)$ to every object $B\in Z_2(S)$ in a way that commutes with morphisms, i.e. for every $|\psi\rangle\in Z_2(S)^1_{BB'}$:
    \begin{equation}
        Z_2(C)(B')\circ Z_2(M)(|\psi\rangle)=Z_2(M')(|\psi\rangle)\circ Z_2(C)(B)
    \end{equation}
\end{itemize}

For such assignments to form a 2-functor $Z_2(\_)$, certain coherence laws must hold, analogous to those discussed in \ref{Morita 2-functor}. However, since the natural notion of composition for linear functors is much more straightforward (we simply compose the map of objects and the maps of morphisms provided by the two functors) than that of categorified bimodules (which was a coend), these coherence laws are usually easier to state and work with: the coend formula is replaced by the demand that the composition of 3-cobordisms is sent to the composition of linear functors.

The difference between the above notion and the \emph{Morita version} (or \emph{profunctorial version}) discussed in \ref{Morita 2-functor} will become more dramatic when we move to the 4-3-2-1 theory, and it is highly desirable to have both. While the Morita version is more concrete and closer to the raw data, it is sometimes more difficult to work with and perform explicit computations, and it is less categorically natural and conceptually clean. To obtain this cleaner notion from the Morita version, we will move to the corresponding \emph{representation categories} and apply a \emph{$\text{Vect}$-enriched left Kan extension}:

\begin{itemize}
    \item \textbf{Algebroid $\mapsto$ cocomplete category} The cocomplete linear category $Z_2(S)$ will be defined as the \emph{representation category} (also known as the \emph{category of linear presheaves}) of $\mathcal{C}(-S)$, denoted $\mathcal{RC}(-S)$ or $\text{Func}(\mathcal{C}(-S)^\text{op},\text{Vect})$, and defined as the category whose objects are linear functors $F:\mathcal{C}(-S)^\text{op}\to\text{Vect}$ and whose morphisms are natural transformations. The representation category is also known as the \emph{free cocompletion}, since it essentially freely adjoins all colimits, so moving from a category to its representation category is a higher analog of taking the "free span". Physically, one can think of it as closing $\mathcal{C}(S)$ under superpositions of boundary conditions, not just superpositions of fields with the same boundary conditions. Note that in the categorical setting being cocomplete is a property rather than an extra structure (since direct sums and more generally colimits can always be uniquely defined through universal properties, though their existence is not guaranteed), so unlike the free span the free cocompletion is indeed a kind of closure/completion operation.
    \item \textbf{Bimodule $\mapsto$ functor} Viewing $\mathcal{H}(M,\_,\_)$ as a functor $\mathcal{C}(-S)\to\mathcal{R}\mathcal{C}(-S')$ by substitution, the linear functor $Z_2(M)$ is defined as the \emph{($\text{Vect}$-enriched) left Kan extension} of $\mathcal{H}(M,\_,\_)$ along the \emph{Yoneda embedding} $\yen:\mathcal{C}(-S)\to\mathcal{RC}(-S)$. Explicitly, this means $Z_2(M)$ takes a representation $R$ of $\mathcal{C}(-S)$ to the following representation of $\mathcal{C}(-S')$:
    \begin{equation}
        Z_2(M)(R)(\_)=\int^{B\in\mathcal{C}(-S)}R(B)\otimes\mathcal{H}(M,B,\_)
    \end{equation}
    where $R(\_)$ is viewed as a $(1,\mathcal{C})$-bimodule.
    \item \textbf{Bimodule map $\mapsto$ natural transformation} The bimodule map $U(C,\_,\_)$ lifts to a well-defined natural transformation $Z_2(C):Z_2(M)\to Z_2(M')$ since the naturality condition from \hyperref[theorema]{the 2-functoriality theorem} implies that $U$ respects the coend relation, or equivalently since left Kan extensions are functorial in the input functors (i.e. functorial as functors between functor categories).
\end{itemize}

We perform this lift in detail in this paper. In a later paper we will use it for a major result, but for now we note an immediate application that we explore in this paper.
\begin{itemize}
    \item \textbf{Morita equivalence $\mapsto$ categorical equivalence} So far, we gave two constructions for the raw input data of the 4-3-2 theory - the combinatorial construction and the membrane-net construction - and claimed that they yield "equivalent theories", which is formally captured by an equivalence of 2-functors. We prove this equivalence in the paper. In the case of an ordinary once extended TQFT $Z_2:\text{Bord}_{4,3,2}\to\text{2Vect}$, such as the one described above, this requires specifying an equivalence of categories $\Phi:Z_2^\text{comb}(S)\xrightarrow{\cong}Z_2^\text{mem}(S)$ (with the superscripts denoting the combinatorial version of $\mathcal{C}(S)$ and its membrane-net version, respectively) together with a natural isomorphism of functors $Z_2^\text{comb}(M)\xrightarrow{\cong}Z_2^\text{mem}(M)$ which commutes with time evolution. However, in the Morita setting there is a weaker notion of equivalence. We do not have a categorical equivalence $\Phi:\mathcal{C}^\text{comb}(S)\xrightarrow{\cong}\mathcal{C}^\text{mem}(S)$, but instead have the weaker notion of a \emph{Morita equivalence} between them, which is an isomorphism \emph{in the ambient category $2\text{Prof}$}. Explicitly, this means there is a $\left(\mathcal{C}^\text{comb}(S),\mathcal{C}^\text{mem}(S)\right)$-bimodule $\mathcal{H}_1(\_,\_)$ and a $\left(\mathcal{C}^\text{mem}(S),\mathcal{C}^\text{comb}(S)\right)$-bimodule $\mathcal{H}_2(\_,\_)$ which "invert" each other, meaning the coends:
    \begin{equation}
        \int^{B\in\mathcal{C}^\text{mem}(S)}\mathcal{H}_1(\_,B)\otimes\mathcal{H}_2(B,\_),\quad \int^{B\in\mathcal{C}^\text{comb}(S)}\mathcal{H}_2(\_,B)\otimes\mathcal{H}_1(B,\_)
    \end{equation}
    are equivalent to the "trivial bimodules" $\text{Hom}_{\mathcal{C}^\text{mem}}(\_,\_),\ \text{Hom}_{\mathcal{C}^\text{comb}}(\_,\_)$ (respectively), and the bimodule maps implementing this equivalence are required to satisfy a certain "zigzag identity". We similarly only demand an equivalence of bimodules:
    \begin{equation}
        \left(\int^{B\in\mathcal{C}^\text{comb}(S')}\mathcal{H}^\text{comb}(M,\_,B)\otimes \mathcal{H}_1(B,\_)\right)\xrightarrow{\cong}\left(\int^{B\in\mathcal{C}^\text{mem}(S)}\mathcal{H}_1(\_,B)\otimes \mathcal{H}^\text{mem}(M,B,\_)\right)
    \end{equation}
    (and similarly for $\mathcal{H}_2$) which respect compositions and units in appropriate senses. However, once we lift to an ordinary once extended TQFT via the Kan extension, such a Morita equivalence lifts to a true categorical equivalence of the $Z_2(S)$ categories, as well as a natural isomorphism of the $Z_2(M)$ functors. {\color{teal}\textbf{Note}: In the combinatorial setting, the raw data used for constructing the 2-functor depended on a choice of triangulation on the surfaces, so we should have written $\mathcal{C}^\text{comb}(S,\Delta)$, incorporating $\Delta$ explicitly everywhere. However, it turns out that a change of triangulation only affects this category up to Morita equivalence, and this lifts to an equivalence of all bimodules and bimodule maps as well.}
\end{itemize}
The contents of this section are summarized in the following table:

\begin{center}
\begin{tabular}{| m{18.5em} | m{18.5em} |} 
 \hline
 Morita version  & Left Kan extension \\
 \hline\hline
 Algebroid $\mathcal{C}(S)$ & Cocomplete category $Z_2(S)$ \\ 
 \hline
 Bimodule $\mathcal{H}(M,\_,\_):\mathcal{C}(S)\times\mathcal{C}(S')^\text{op}\to\text{Vect}$ & Functor $Z_2(M):Z_2(S)\to Z_2(S')$ \\
 \hline
Intertwiner $U(C,\_,\_):\mathcal{H}(M,\_,\_)\to\mathcal{H}(M',\_,\_)$ & Natural transformation  $Z_2(C):Z_2(M)\Rightarrow Z_2(M')$\\
 \hline
 Coend $\mathcal{H}(M'\circ M,\_,\_)\cong\int^B\mathcal{H}(M,\_,B)\otimes\mathcal{H}(M',B,\_)$ & Composition $Z_2(M'\circ M)=Z_2(M')\circ Z_2(M)$ \\
 \hline
 $\mathcal{C}^\text{comb}(S,\Delta)\underset{\text{Morita}}{\cong}\mathcal{C}^\text{comb}(S,\Delta')$ & $Z_2^\text{comb}(S,\Delta')\cong Z_2^\text{comb}(S,\Delta)$ \\
 \hline
 $\mathcal{C}^\text{comb}(S)\underset{\text{Morita}}{\cong}\mathcal{C}^\text{mem}(S)$ & $Z_2^\text{comb}(S)\cong Z_2^\text{mem}(S)$ \\
 \hline
\end{tabular}
\end{center}

\subsubsection{4-3-2-1 theory}\label{4-3-2-1}

\paragraph{Core data and operations}\label{raw data 2}

In a 4-3-2-1 theory, the physical data naturally fits into four layers of structure together with a pair of special operations, which in their most raw form consist of:

\begin{itemize}
    \item \textbf{\color{magenta}Sets of seam conditions $\mathcal{S}(L)$}: Given a 1-manifold $L$, we can consider the set of \emph{seam conditions} or \emph{seam data} on $L$ (which could also be referred to as \emph{2-fold boundary conditions}), which encode the possible restrictions of boundary conditions to $L$. When we divide a boundary surface into pieces along $L$, $\mathcal{S}(L)$ represents the set of possible local data around the separating curve $L$, so we could also refer to them as "junctions of boundary conditions".
    \item \textbf{\color{teal}Sets of boundary conditions $\mathcal{B}(S,\gamma_1,\gamma_2)$}: Given a 2-cobordism $S:L_1\to L_2$ and a pair of seam conditions $\gamma_i\in\mathcal{S}(L_i)$, we can consider the set $\mathcal{B}(S,\gamma_1,\gamma_2)$ of boundary conditions on the surface $S$ that restrict to the $\gamma_i$ on the corresponding boundaries.
    \item \textbf{\color{Lily's Periwinkle}Vector spaces of states $\mathcal{H}(M,B_1,B_2)$}: Given a 3-cobordism $M:S_1\Rightarrow S_2:L_1\to L_2$, a pair of seam conditions $\gamma_i\in\mathcal{S}(L_i)$ and a pair of boundary conditions $B_i\in\mathcal{B}(S_i,\gamma_1,\gamma_2)$, we can consider the space of states $\mathcal{H}(M,B_1,B_2)$ (where the $\gamma_i$ dependence is already baked into the $B_i$) for quantum fields on $M$ with these prescribed seam and boundary conditions.
    \item \textbf{\color{Plum}Time evolution maps $U(C,B_1,B_2)$}: Given a 4-cobordism $C: M_1\Rrightarrow M_2:S_1\Rightarrow S_2:L_1\to L_2$ and seam + boundary conditions, we should provide time evolution maps $U(C,B_1,B_2):\mathcal{H}(M_1,B_1,B_2)\to \mathcal{H}(M_2,B_1,B_2)$ indexed by $B_1,B_2$ and corresponding seam conditions, interpreted as the path integral on $C$ with fixed spatial boundary conditions. The seam data only serve to define the appropriate spaces for the $B_i$, playing no additional role here.
    \item \textbf{\color{Emerald}Stitching map $\text{Stitch}(\_,\_)$ (or $\_\bowtie\_$)}: Given a pair of 2-cobordisms $L_1\xrightarrow{S_1}L_2\xrightarrow{S_2}L_3$ and seam data $\gamma_i\in\mathcal{S}(L_i)$, we should be able to glue boundary conditions together, which manifests in a canonical map:
    \begin{equation}
        \text{Stitch}^{S_1,S_2}_{\gamma_1,\gamma_2,\gamma_3}:\mathcal{B}(S_1,\gamma_1,\gamma_2)\times\mathcal{B}(S_2,\gamma_2,\gamma_3)\to\mathcal{B}(S_2\bowtie S_1,\gamma_1,\gamma_3)
    \end{equation}
    where $L_1\xrightarrow{S_2\bowtie S_1}L_3$ is the 2-cobordism obtained by stitching $L_1\xrightarrow{S_1}L_2$ to $L_2\xrightarrow{S_2}L_3$ along $L_2$. We will often denote the stitch map itself by $\bowtie$ as well, since as we will see its construction is always a naive stitching, unlike the $\text{glue}$ maps which involve an extra subtlety in practice.
    \item \textbf{\color{blue}Gluing map $\text{glue}(\_,\_)$} Given a pair of 3-cobordisms $S_1\overset{M}{\Rightarrow}S_2\overset{M'}{\Rightarrow}S_3$ where $S_i:L\to L'$, together with seam conditions $\gamma\in\mathcal{S}(L),\ \gamma'\in\mathcal{S}(L')$ and boundary conditions $B_i\in\mathcal{B}(S_i,\gamma,\gamma')$, we should have a canonical bilinear map:
    \begin{equation}
        \text{glue}^{M,M'}_{B_1,B_2,B_3}:\mathcal{H}(M,B_1,B_2)\times\mathcal{H}(M',B_2,B_3)\to\mathcal{H}(M'\circ M,B_1,B_3).
    \end{equation}
\end{itemize}

At the level of the raw data, these extra layers add little complication to the story, and their combinatorial and membrane-net constructions are both straightforward, as we describe below\footnote{We only describe some of the raw data, but the rest barely interact with the new ingredients.}. However, the resulting categorical structures will be much more elaborate and intricate (and in turn, encode a lot of important information).
\\
\\
\textbf{Combinatorial construction of the 4-3-2-1 data}
\begin{itemize}
    \item {\color{magenta}$\mathcal{S}^\text{comb}(L,\Delta)$} is straightforwardly defined using a choice of triangulation $\Delta$ on $L$ as the set of possible decorations of $\Delta$, as if $L$ were part of a surface carrying a boundary condition. Like the $\mathcal{B}^\text{comb}$ sets in the 4-3-2 theory, this set is explicitly sensitive to the choice of $\Delta$.
    \item {\color{teal}$\mathcal{B}^\text{comb}(S,\Delta,\gamma_1,\gamma_2)$} is defined on a 2-cobordism $S:L_1\to L_2$ using a triangulation $\Delta$ on $S$ (which agrees with the triangulations used to define the $\gamma_i$) as the set of decorations of $\Delta$ that define a boundary condition using the same rules as in the 4-3-2 theory, together with the condition that the decorations restrict to the $\gamma_i$ on the corresponding boundaries. Once again, these sets are explicitly sensitive to the choice of $\Delta$.
    \item {\color{Lily's Periwinkle}$\mathcal{H}^\text{comb}(M,B_1,B_2)$} is defined for a pinched 3-cobordism $M:S_1\Rightarrow S_2:L_1\to L_2$ by treating it as a 3-manifold with boundary $S_1\cup_{L_i} S_2$ decorated by the boundary condition $B_1\cup_{L_i}B_2$, in which case we already know how to define the state space $\mathcal{H}^\text{comb}$. For an unpinched 3-cobordism, one would have to pick a decoration for the sides $L_i\times[0,1]$, and like in the case of unpinched 4-cobordisms in the 4-3-2 theory there is no canonical choice nor even a canonical choice of triangulation for the sides, and as in that case even sticking to a single arbitrary choice requires some care since gluing along the $S_i$ would necessarily enlarge the triangulations of the sides. We resolve this by a higher version of the 4-3-2 argument, namely using the unitality of \hyperref[theoremb]{the 3-functoriality theorem}.
    \item {\color{Emerald}$\text{stitch}(\_,\_)$} for some $L_1\xrightarrow{S_1}L_2\xrightarrow{S_2}L_3$ (with suitable triangulations) is defined on a pair of boundary conditions $B_i\in\mathcal{B}(S_i)$ by pushing forward the decorations defining the $B_i$ along the inclusions $S_i\hookrightarrow S_2\bowtie S_1$. Note that unlike the $\text{glue}(\_,\_)$, this is truly the naive stitching operation and doesn't require any extra steps.
\end{itemize}
\textbf{Membrane-net construction of the 4-3-2-1 data}

\begin{itemize}
    \item {\color{magenta}$\mathcal{S}^\text{mem}(L)$} is defined as the set of \emph{seam foams} on $L$, which are essentially anything that one could get by restricting a boundary foam on an ambient surface to a curve identified with $L$. This means a seam foam consists of a collection of points in $L$ (which we call \emph{bights}) decorated by the same kinds of labels that the sheets of a (bulk) foam could be decorated by. We will usually denote seam foams using $\mathfrak{f}$ instead of $\gamma$.
    \item {\color{teal}$\mathcal{B}^\text{mem}(S,\mathfrak{f_1,f_2})$} is defined on a 2-cobordism $S:L_1\to L_2$ as the set of possible boundary foams on $S$ that restrict to the $\mathfrak{f}_i$ on the corresponding boundaries.
    \item {\color{Lily's Periwinkle}$\mathcal{H}^\text{mem}(M,F_1,F_2)$} is defined for a pinched 3-cobordism $M:S_1\Rightarrow S_2:L_1\to L_2$ by treating it as a 3-manifold with boundary $S_1\cup_{L_i} S_2$ decorated by the boundary foams $F_1\cup_{L_i}F_2$. For an unpinched 3-cobordism, one would have to pick a decoration for the sides $L_i\times[0,1]$, and unlike the combinatorial setting there is a canonical choice which reduces to the seam foam defining the $B_i$ at each $s\in[0,1]$ and is uniform as one varies $s$.
    \item {\color{Emerald}$\text{stitch}(\_,\_)$} for some $L_1\xrightarrow{S_1}L_2\xrightarrow{S_2}L_3$ is defined on boundary foams by a literal stitching with no further modifications.
\end{itemize}

\paragraph{3-functor - Morita version}
{\color{Lavender}In the 2-functorial setting, we began with a "Morita" version (i.e. a 2-functor $\text{Bord}_{4,3,2}\to 2\text{Prof}$), which was easier to define, then we used higher representation theory to get a once extended TQFT in the standard Baez-Dolan sense (i.e. a 2-functor $\text{Bord}_{4,3,2}\to 2\text{Vect}$). In the 3-functorial setting there are actually two different levels of "profunctoriality" (since 2-profunctors/bimodules can be either 2-functors $C\times D^\text{op}\to\text{2Vect}$ or 2-functors into 2Prof), with the corresponding target 3-categories denoted $3\text{Prof}_\text{2Prof}$ and $3\text{Prof}_\text{2Vect}$, respectively. It will be easiest to work with the former, then go to the latter through a kind of "local Cauchy completion", and finally apply a \emph{higher left Kan extension} to get a twice-extended TQFT in the standard sense. Such abstract nonsense is not necessary for understanding the summary, but the categorically-oriented reader may find it helpful, so we will color such remarks in lavender.}

We begin with the "Morita version" of the 3-functor (which by itself has two versions that we will call the \emph{$2\text{Prof}$-enriched} and \emph{$\text{2Vect}$-enriched} settings), which first reorganizes the raw data from \ref{raw data 2} into:

\begin{itemize}
    \item \textbf{\color{magenta}2-categories of seam data $\mathcal{T}(L)$}: Given a 1-manifold $L$, we can obtain a whole \emph{linear 2-category} - also known as a \emph{2-algebroid} - of seam conditions, denoted $\mathcal{T}(L)$. This consists of a set $\mathcal{T}(L)^0$ known as $\mathcal{T}$'s "objects" (which in our case is $\mathcal{S}(L)$) and a linear 1-category/algebroid $\mathcal{T}(L)^{1,2}_{\gamma,\gamma'}$ for every $\gamma,\gamma'\in\mathcal{T}(L)^0$ whose set of objects $\mathcal{T}(L)^1_{\gamma\gamma'}$ is known as the set of "1-morphisms" of $\mathcal{T}(L)$ (which in our case is $\mathcal{B}(L,\gamma,\gamma')$) and whose vector spaces of morphisms $\mathcal{T}(L)^2_{BB'}$ are known as the "2-morphisms" of $\mathcal{T}(L)$ (which in our case is $\mathcal{H}(L\times[0,1]^2,B,B')$). The linear 1-category $\mathcal{T}(L)^{1,2}_{\gamma,\gamma'}$ is also known as the \emph{Hom category} of $\gamma,\gamma'$, and its composition operation is known as \emph{vertical composition}, denoted here by $\cdot$. A 2-algebroid has one extra piece of structure, known as \emph{horizontal composition}, which in the "2Prof-enriched" setting means we have for every $\gamma,\gamma',\gamma''\in\mathcal{T}(L)^0$ a linear profunctor:
    \begin{equation}
        \circ:\mathcal{T}(L)^{1,2}_{\gamma,\gamma'}\times\mathcal{T}(L)^{1,2}_{\gamma',\gamma''}\tobar\mathcal{T}(L)^{1,2}_{\gamma,\gamma''}
    \end{equation}
    (or equivalently a $\left(\mathcal{T}(L)^{1,2}_{\gamma,\gamma'}\times\mathcal{T}(L)^{1,2}_{\gamma',\gamma''},\mathcal{T}(L)^{1,2}_{\gamma,\gamma''}\right)$-bimodule) {\color{gray} satisfying certain "categorified associativity and unitality" conditions}. In the "2Vect-enriched" setting, the horizontal composition is instead an honest linear functor:
     \begin{equation}
        \circ:\mathcal{T}(L)^{1,2}_{\gamma,\gamma'}\times\mathcal{T}(L)^{1,2}_{\gamma',\gamma''}\to\mathcal{T}(L)^{1,2}_{\gamma,\gamma''}.
    \end{equation}
    {\color{Lavender}The names "2Prof-enriched" and "2Vect-enriched" (which are standard in the categorical literature) essentially come from the fact that in each setting, the horizontal composition itself is a 1-morphism $\mathcal{T}(L)^{1,2}_{\gamma,\gamma'}\times\mathcal{T}(L)^{1,2}_{\gamma',\gamma''}\to\mathcal{T}(L)^{1,2}_{\gamma,\gamma''}$ in the ambient 2-categories 2Prof and 2Vect (respectively), and indeed the collection of objects in both of them is the collection of linear 1-categories.}
    In our case, the former notion (2Prof-enriched) roughly takes a triple of 1-morphisms $B_1\in\mathcal{T}(L)^{1,2}_{\gamma,\gamma'},\ B_2\in\mathcal{T}(L)^{1,2}_{\gamma',\gamma''},\ B_3\in\mathcal{T}(L)^{1,2}_{\gamma,\gamma''}$ to the vector space $\mathcal{H}(L\times[0,1]^2,B_1\bowtie B_2,B_3)$ with left and right action given by the glue maps, whereas the latter notion acts on 1-morphisms by the corresponding $\text{stitch}(\_,\_)$ maps and on 2-morphisms by the corresponding $\text{glue}(\_,\_)$ maps.
    \item \textbf{\color{teal}2-profunctor/bimodule of boundary conditions $\mathcal{C}(S,\_,\_)$}: Given a 2-cobordism $S:L_1\to L_2$, we obtain not just a set of boundary conditions or even a 1-category of boundary conditions, but rather an entire \emph{$\left(\mathcal{T}(L_1),\mathcal{T}(L_2)\right)$-2-bimodule} of boundary conditions. This means that for every pair of seam conditions $\gamma_i\in\mathcal{T}(L_i)^0$ we get an algebroid/linear 1-category $\mathcal{C}(S,\gamma_1,\gamma_2)$ (which in our case is a fixed seam condition version of the cylinder 1-categories from the 4-3-2 setting: the object set $\mathcal{C}(S,\gamma_1,\gamma_2)^0$ is $\mathcal{B}(S,\gamma_1,\gamma_2)$, the morphism spaces are $\mathcal{H}(S\times[0,1],B,B')$ and the composition operation is given by the corresponding $\text{glue}(\_,\_)$ maps). Further, the collection of (1-)algebroids $\left\{\mathcal{C}(S,\gamma_1,\gamma_2)\right\}^{\gamma_2\in\mathcal{T}(L_2)^0}_{\gamma_1\in\mathcal{T}(L_1)^0}$ admits a (twice categorified) right and left action of the 2-algebroids $\mathcal{T}(L_i)$, which in the 2Prof-enriched setting means that for every quadruple of seam conditions $\gamma_1,\gamma'_1\in\mathcal{T}(L_1)^0,\ \gamma_2,\gamma_2'\in\mathcal{T}(L_2)^0$ we get linear (1-)profunctors/(1-)bimodules:
    \begin{equation}
        \mathcal{C}(S,\gamma_1,\gamma_2;\gamma_2'):\mathcal{C}(S,\gamma_1,\gamma_2)\times\mathcal{T}(L_2)^{1,2}_{\gamma_2,\gamma'_2}\tobar\mathcal{C}(S,\gamma_1,\gamma'_2)
    \end{equation}
    \begin{equation}
        \mathcal{C}(S,\gamma_1;\gamma'_1,\gamma_2):\mathcal{T}(L_1)^{1,2}_{\gamma_1,\gamma'_1}\times\mathcal{C}(S,\gamma'_1,\gamma_2)\tobar\mathcal{C}(S,\gamma_1,\gamma_2)
    \end{equation}
    and in the 2Vect-enriched setting we instead get honest linear 1-functors. Similarly to the horizontal composition of the $\mathcal{T}(L_i)$, in the 2Prof-enriched setting the $\mathcal{C}(S,\gamma_1,\gamma_2;\gamma_2')$ (1-)bimodules/(1-)profunctors roughly take a triple of boundary conditions:
    \begin{equation}
        B_1\in\mathcal{C}(S,\gamma_1,\gamma_2),\ B_2\in\mathcal{T}(L_2)^{1,2}_{\gamma_2,\gamma'_2},\ B_3\in\mathcal{C}(S,\gamma_1,\gamma'_2)
    \end{equation}
    to the vector space $\mathcal{H}(S\times[0,1]^2,B_1\bowtie B_2,B_3)$ with the actions of states given by the corresponding $\text{glue}(\_,\_)$ maps, whereas in the 2Vect-enriched setting the $\mathcal{C}(S,\gamma_1,\gamma_2;\gamma_2')$ linear (1-)functors act on the two input boundary conditions by the corresponding $\text{stitch}(\_,\_)$ maps and on states by the $\text{glue}(\_,\_)$ maps.
    \item \textbf{\color{Lily's Periwinkle}2-bimodule intertwiners of states $\mathcal{H}(M,\_,\_)$}: Given a 3-cobordism $M:S_1\Rightarrow S_2:L_1\to L_2$, we obtain not just a single space of states or even a 1-bimodule, but rather an entire \emph{2-bimodule intertwiner} between $\mathcal{C}(S_1,\_,\_)$ and $\mathcal{C}(S_2,\_,\_)$. In detail, this means that first of all, for every pair of seam conditions $\gamma_i\in\mathcal{S}(L_i)$ and pair of boundary conditions $B_i\in\mathcal{B}(S_i,\gamma_1,\gamma_2)$ we obtain a (1-)bimodule/(1-)profunctor:
    \begin{equation}
        \mathcal{H}(M,\gamma_1,\gamma_2)(\_,\_):\mathcal{C}(S_1,\gamma_1,\gamma_2)\tobar\mathcal{C}(S_2,\gamma_1,\gamma_2)
    \end{equation}
    in the 2Prof-enriched setting, or an honest functor in the 2Vect setting. We will sometimes compress the above notation into $\mathcal{H}(M)^{\gamma_2}_{\gamma_1}(\_,\_)$. The former are defined almost exactly as in the 4-3-2 theory since the presence of a non-empty $L_i$ barely affects the construction of the $\mathcal{H}$ spaces, while the latter are a bit more mysterious and we omit their description from the summary (roughly speaking, they are the left Kan extension of the former). Further, a 2-bimodule intertwiner should also respect the $\mathcal{T}(L_i)$ action in some way, and so contains another piece of structure, which is a kind of categorified naturality. The reader who might prefer not to delve too much into its details may skip to the next bullet point. Given a boundary condition $B'\in\mathcal{T}(L_2)^1_{\gamma_2,\gamma'_2}$, we can consider the following two 1-functor compositions in the 2Vect-enriched setting:
    \begin{equation}
        \begin{tikzcd}[row sep=8em, column sep=6em]
           \mathcal{C}(S,\gamma_1,\gamma_2) \ar[r, "{\mathcal{C}(S,\gamma_1,\gamma_2;\gamma'_2)(\_,B')}"] \ar[d, "{\mathcal{H}(M,\gamma_1,\gamma_2)(\_,\_)}"'] & \mathcal{C}(S,\gamma_1,\gamma'_2) \ar[d, "{\mathcal{H}(M,\gamma_1,\gamma'_2)(\_,\_)}"]\ar[ld,shorten =57pt,equal, "?"]
        \\ \mathcal{C}(S',\gamma_1,\gamma_2) \ar[r, "{\mathcal{C}(S',\gamma_1,\gamma_2;\gamma'_2)(\_,B')}"]        & \mathcal{C}(S',\gamma_1,\gamma'_2)
        \end{tikzcd}
    \end{equation}
    or in the $2\text{Prof}$-enriched setting (where "1-profunctor compositions" are given by coends):
    \begin{equation}
        \begin{tikzcd}[row sep=7em, column sep=6em]
           \mathcal{C}(S,\gamma_1,\gamma_2) \ar[r, "{\mathcal{C}(S,\gamma_1,\gamma_2;\gamma'_2)(\_,B')}"{above=5pt}, "|" marking] \ar[d, "{\mathcal{H}(M,\gamma_1,\gamma_2)(\_,\_)}"'{left=5pt}, "|" marking] & \mathcal{C}(S,\gamma_1,\gamma'_2) \ar[d, "{\mathcal{H}(M,\gamma_1,\gamma'_2)(\_,\_)}"{right=5pt}, "|" marking]\ar[ld,shorten =55pt,equal, "?"]
        \\ \mathcal{C}(S',\gamma_1,\gamma_2) \ar[r, "{\mathcal{C}(S',\gamma_1,\gamma_2;\gamma'_2)(\_,B')}"'{below=5pt}, "|" marking]        & \mathcal{C}(S',\gamma_1,\gamma'_2)
        \end{tikzcd}
    \end{equation}
    and one could ask whether this diagram should commute (i.e., whether the left and right actions strictly commute with the 2-bimodule intertwiner's components). However, since we are in the realm of higher category theory, the more natural thing to ask for is not a strict commutativity condition but rather an extra piece of structure, namely a choice of a \emph{natural isomorphism} $\mathcal{H}(M,\gamma_1,B')(\_,\_)$ between the two 1-functor compositions (or a \emph{bimodule equivalence} between the coends in the 2Prof-enriched setting):
    \begin{equation}\label{natural iso}
        \begin{tikzcd}[row sep=8em, column sep=8em]
           \mathcal{C}(S,\gamma_1,\gamma_2) \ar[r, "{\mathcal{C}(S,\gamma_1,\gamma_2;\gamma'_2)(\_,B')}"] \ar[d, "{\mathcal{H}(M,\gamma_1,\gamma_2)(\_,\_)}"'] & \mathcal{C}(S,\gamma_1,\gamma'_2) \ar[d, "{\mathcal{H}(M,\gamma_1,\gamma'_2)(\_,\_)}"]\ar[ld,shorten =50pt,Rightarrow, "{\mathcal{H}(M,\gamma_1,B')(\_,\_)}", "\cong"']
            \\ \mathcal{C}(S',\gamma_1,\gamma_2) \ar[r, "{\mathcal{C}(S',\gamma_1,\gamma_2;\gamma'_2)(\_,B')}"]        & \mathcal{C}(S',\gamma_1,\gamma'_2)
            \end{tikzcd}
        \end{equation}
    In our case, these will be given by a certain deformation of $M$'s boundary that pushes $B'$ from $M$'s source ($S$) to $M$'s target $S'$, either along the $L_2\times[0,1]$ part of $\partial M$ (if we are in the unpinched convention), or through the $L_2$ crease (if we are in the pinched convention). {\color{gray}For this to define a 2-bimodule intertwiner, we must also ensure that various coherence laws are obeyed by \ref{natural iso}, ensuring higher naturality, compositionality and unitality.}
    \item \textbf{\color{Plum}Time evolution bimodule modifications $U(C,\_,\_)$}: Given a 4-cobordism $C: M_1\Rrightarrow M_2:S_1\Rightarrow S_2:L_1\to L_2$, we don't just expect the collections of time evolution maps $\left\{U(C,B_1,B_2)\right\}^{B_2\in\mathcal{C}(S,\gamma_1,\gamma_2)}_{B_1\in\mathcal{C}(S',\gamma_1,\gamma_2)}$ to form (1-)bimodule maps/intertwiners $U(C,\_,\_):\mathcal{H}(M_1,\gamma_1,\gamma_2)(\_,\_)\to \mathcal{H}(M_2,\gamma_1,\gamma_2)(\_,\_)$ for fixed $\gamma_1,\gamma_2$, but rather we expect the entire collection $\left\{\left\{U(C,B_1,B_2)\right\}^{B_1\in\mathcal{C}(S,\gamma_1,\gamma_2)}_{B_2\in\mathcal{C}(S',\gamma_1,\gamma_2)}\right\}^{\gamma_2\in\mathcal{T}(L_2)^0}_{\gamma_1\in\mathcal{T}(L_1)^0}$ to form a \emph{2-bimodule modification} between the 2-bimodule intertwiners $\mathcal{H}(M_1,\_,\_)$ and $\mathcal{H}(M_2,\_,\_)$. {\color{gray}This manifests in a higher naturality condition involving \ref{natural iso}}.
\end{itemize}

\textbf{A remark on the two enrichments}

One could ask why we bother describing both a 2Prof-enriched version and a 2Vect-enriched version if we have a good general description of both of them. The main reason is that in the combinatorial construction, horizontal composition in $\mathcal{T}(L)$ doesn't make much sense in the 2Vect-setting if we try to define it by naive stitching, since to define the sets of 1-morphisms we have to pick a triangulation $\Delta$ on the cylinder $L\times[0,1]$, and stitching a pair of boundary conditions:
\begin{equation}
    B\in\mathcal{B}^\text{comb}(L\times[0,1],\Delta,\gamma_1,\gamma_2),\quad B'\in\mathcal{B}^\text{comb}(L\times[0,1],\Delta,\gamma_2,\gamma_3)
\end{equation}
yields a boundary condition on a cylinder with triangulation $\Delta\cup_L\Delta$, not $\Delta$. We could resolve this by enlarging the sets of 1-morphisms to be unions of the form:
\begin{equation}
    \mathcal{T}(L)^1_{\gamma\gamma'}\overset{?}{\coloneqq}\bigcup_\Delta\mathcal{B}^\text{comb}(L\times[0,1],\Delta,\gamma,\gamma')
\end{equation}
but then we would lose manifest finiteness. Instead, we work in the 2Prof-enriched setting, where the bimodule that describes horizontal composition allows for its "source" and "target" to carry different triangulations. If we wish to work in the 2Vect-enriched setting, we can replace the Hom categories $\mathcal{T}(L)^{1,2}_{\gamma\gamma'}$ by their representation 1-categories $\mathcal{R}\left(\mathcal{T}(L)^{1,2}_{\gamma\gamma'}\right)$ and perform a left Kan extension on the horizontal composition bimodules, which would resolve the problem. However, this happens to be too large of an extension, and will yield inequivalent twice extended TQFTs when we later lift the whole 3-functor from the Morita version to a twice extended TQFT in the standard sense via a higher left Kan extension. A resolution that we take in this paper is to instead replace the Hom categories by their \emph{Cauchy completions} $\mathcal{R}^\text{Cau}\left(\mathcal{T}(L)^{1,2}_{\gamma\gamma'}\right)$, which is a certain canonical subcategory of the representation category, and we show that the left Kan extensions of the horizontal compositions indeed descend in a well-defined way to the Cauchy completions (which is a nontrivial statement and follows from our specific constructions). Cauchy completion is a more gentle (co)completion operation with better idempotence behavior, hence will eventually not affect the lift to a twice extended TQFT, which replaces the $\mathcal{T}(L)$ 2-algebroids by their \emph{representation 2-categories}.

In the membrane-net setting there is no such complication, hence we can define horizontal compositions by honest linear 1-functors, which in particular also induce corresponding 1-profunctors.

\textbf{3-functoriality theorem}

As in the 2-functorial setting (i.e. the 4-3-2 theory), to even use the names "2-category", "2-(pro)functor/bimodule" and so on, we must prove a large set of properties (gray text), and as in the 2-functorial setting we further claim the above assignments form a \emph{3-functor}, which requires the proof of higher coherence laws that are essentially a categorification of \hyperref[theorema]{the 2-functoriality theorem}, hence a much stronger notion of locality that involves a complicated interaction of all of these layers of structure. Many of the relevant properties and coherence laws are direct generalizations of all that was mentioned in \ref{4-3-2 theory}, so we omit them from this section, though all are proved throughout the paper. Instead, we present here some of the properties involving the new layer of locality and its new ingredients\footnote{There are many such properties, so we present only a few that we deem more important or enlightening than the rest. We omit certain higher naturality, unitality, associativity and compositionality structures and coherence laws whose actual construction adds little insight in our opinion, which in the membrane-net setting mostly come from certain non-canonical isotopies (and homotopies of isotopies) picked out of certain contractible (higher) groupoids.}:

\begin{center}
\vspace{\intextsep} 
\begin{tcolorbox}[
    width=0.9\textwidth,          
    colback=gray!5,               
    colframe=black!75,            
    arc=2pt,                      
    boxrule=0.8pt                 
]
    {\centering\Large\bfseries Theorem: 3-functoriality}\label{theoremb} \\[0.5em]
    \begin{enumerate}
        \item \textbf{Higher (almost strict) associativity/stitching locality:} For all 2-cobordisms ${L_1}\xrightarrow{S}L_2\xrightarrow{S'}L_3\xrightarrow{S''}L_4$ and every $\gamma_i\in\mathcal{S}(L_i)$, the following equation holds:
        \begin{equation}
        \begin{split}
            \text{stitch}_{\gamma_1,\gamma_3,\gamma_4}^{S'\circ S,S''}\circ(\text{stitch}_{\gamma_1,\gamma_2,\gamma_3}^{S,S'}\times1_{\mathcal{B}(S'',\gamma_3\uplus \gamma_4)})\\=\\
            \text{stitch}_{\gamma_1,\gamma_2,\gamma_4}^{S,S''\circ S'}\circ(1_{\mathcal{B}(S,\gamma_1\uplus \gamma_2)}\times\text{stitch}_{\gamma_2,\gamma_3,\gamma_4}^{S',S''})
        \end{split}
        \end{equation}
        \item \textbf{Higher unitality/uniform boundary conditions:} For each $L$ and $\gamma\in\mathcal{S}(L)$, there exists a distinguished boundary condition $1_\gamma\in\mathcal{T}(L)^1_{\gamma\gamma}$ such that:
        \begin{equation}
        \begin{split}
            \text{stitch}^{L\times[0,1],S}_{\gamma,\gamma,\gamma'}(1_\gamma,\_):\mathcal{B}(S,\gamma,\gamma')\to\mathcal{B}(S,\gamma,\gamma')\\ \text{stitch}^{S,L'\times[0,1]}_{\gamma,\gamma',\gamma'}(\_,1_{\gamma'}):\mathcal{B}(S,\gamma,\gamma')\to\mathcal{B}(S,\gamma,\gamma')
        \end{split}
        \end{equation}
        extend to bimodule 2-endo(pro)functors of $\mathcal{C}(S,\_,\_)$, together with equivalences between these bimodule 2-endo(pro)functors and the identity, satisfying higher unitality conditions.
        \item \textbf{Whiskerator/Higher locality of states}: For each $M:S_1\Rightarrow S_2:L\to L'$ and $M':S_3\Rightarrow S_4:L'\to L''$ there is a canonical equivalence of 2-bimodule intertwiners:
        \begin{equation}
            U(M,M'):\int^\gamma\mathcal{H}(M')^\gamma_\_(\_,\_)\otimes\mathcal{H}(M)^\__\gamma(\_,\_)\xrightarrow{\simeq} \mathcal{H}^\__\_(M\bowtie M')(\_,\_)
        \end{equation}
        which commutes with time evolution, where the l.h.s is the whiskering of 2-bimodule intertwiners (a 2-coend along $\mathcal{T}(L')$).
        \item \textbf{Transversal functoriality/Locality of boundary conditions:} For every $L\xrightarrow{S}L'\xrightarrow{S'}L''$, we have a canonical equivalence of 2-bimodules/profunctors:
        \begin{equation}\label{2-coend formul}
            \mathcal{C}(S'\bowtie S,\_,\_)\cong\int^{\gamma\in\mathcal{T}(L')}\mathcal{C}(S,\_,\gamma)\boxtimes\mathcal{C}(S',\gamma,\_).
        \end{equation}
        where the r.h.s is the \emph{2-coend} over $\mathcal{T}(L')$.
        \item[5+] \emph{Many more coherences...}
    \end{enumerate}
\end{tcolorbox}
\vspace{\intextsep} 
\end{center}
Among the above, perhaps the most useful one is \ref{2-coend formul}, which we refer to as the \emph{2-coend formula}. Analogously to the 1-coend formula, it gives us an explicit formula for computing the category of boundary conditions (truly for the entire 2-bimodule) on a surface from a decomposition into the stitching of two simpler surfaces, which is essentially a "higher contraction/trace" over the right and left actions of the 2-category of seam conditions (assigned to the splitting seam) on the categories of boundary conditions on each piece in the decomposition. A 2-coend is a categorification of the 1-coend concept: whereas the 1-coend $\oplus$s over identical boundary conditions along the cut then identifies pairs of states on the pair of 3-manifolds which are related by acting on each side with the same cylinder state (in other words, identifying pairs related by cutting out a small piece from one 3-manifold's boundary and gluing it to the other), the 2-coend sums over matching seam data along the cutting seam, but doesn't just identify pairs of boundary conditions related by an analogous operation - instead, it adds to this direct sum of boundary conditions categories new 1-isomorphisms that implement this cutting-and-gluing operation. In other words, since we are moving from a gluing of state spaces to a gluing of boundary condition categories, what used to be a strict quotient becomes a special cylinder state between the two pairs of boundary conditions that we would've identified. For more detail on 2-coends, see the appendix; the main takeaway is that performing a 2-coend is a very explicit operation which can be computed by hand from the two 2-bimodules of boundary conditions.

\paragraph{Lifting to a twice extended TQFT (via 2-Kan extensions)}

Just like the 4-3-2 story, we eventually wish to get a twice extended TQFT in the standard sense of Baez and Dolan, with the Morita version being an intermediate notion (though useful by itself for many purposes). Formally, such a twice extended theory is defined to be a 3-functor $Z_3:\text{Bord}_{4,3,2,1}\to3\text{Vect}$, which in detail assigns:

\begin{itemize}
    \item \emph{Cocomplete linear 2-categories} $Z_3(L)$ to closed 1-manifolds $L$. These are 2-algebroids closed under \emph{2-colimits}, which can be seen as a collection of natural operations on 2-categories that can always be uniquely defined but whose existence is not guaranteed. In particular, they include a kind of direct sum of objects, which allows us to take superpositions of quantum fields with distinct boundary \emph{and} seam conditions, an operation we expect to have in any quantum field theory.
    \item \emph{Cocontinuous linear pseudofunctors} $Z_3(S):Z_3(L)\to Z_3(L')$ to closed 2-cobordisms $S:L\to L'$, often referred to as \emph{(Cocontinuous linear) weak 2-functors} or simply (cocontinuous linear) 2-functors, though the last one is sometimes reserved for a more strict notion of 2-functors. Such a pseudofunctor consists of a map of objects $Z_3(S)(\_):Z_3(L)^0\to Z_3(L')^0$, together with cocontinuous linear 1-functors between the corresponding hom categories $Z_3(S)(\gamma,\gamma'):Z_3(L)^{1,2}_{\gamma\gamma'}\to Z_3(L')^{1,2}_{Z_3(S)(\gamma),\ Z_3(S)(\gamma')}$. Further, just like 1-functors $F:\mathcal{C}\to\mathcal{C}'$ respect horizontal compositions $F(f\circ g)=F(f)\circ F(g)$, so do 2-functors, but in the 2-categorical world the more natural thing to ask for is a collection of invertible 2-morphisms $Z_3(S)(B_1,B_2):Z_3(S)(B_1\bowtie B_2)\Rightarrow Z_3(S)(B_1)\bowtie Z_3(S)(B_2)$ which commute with 2-morphisms $|\psi_i\rangle:B_i\to B_i'$, that we call \emph{compositors}. {\color{Lavender}One should also ask for 2-morphisms implementing an analogous higher unitality condition, and an appropriate coherence law should be demanded as well.} Pseudofunctors have a canonical composition operation, denoted $*$, which simply composes the object maps and the 1-functors of hom categories.
    \item \emph{Pseudonatural transformations} $Z_3(M):Z_3(S)\Rightarrow Z_3(S'):Z_3(L)\to Z_3(L')$ to 3-cobordisms $M:S\Rightarrow S':L\to L'$. These assign 1-morphisms $Z_3(M)(\gamma):Z_3(S)(\gamma)\to Z_3(S')(\gamma)$ to objects $\gamma\in Z_3(L)^0$, and satisfy a higher naturality condition analogous to the one defining natural transformations. Like the compositionality of pseudofunctors categorifies from a strict condition to a collection of invertible 2-morphisms satisfying a coherence law, this higher naturality is implemented by a collection of invertible 2-morphisms $Z_3(S)(B)\circ Z_3(M)$
    \begin{equation}
        \begin{tikzcd}[row sep=5em, column sep=5em]
           Z_3(S)(\gamma) \ar[r, "{Z_3(M)(\gamma)}"] \ar[d, "{Z_3(S)(B)}"'] & Z_3(S')(\gamma) \ar[d, "{Z_3(S')(B)}"]\ar[ld,shorten =38pt,Rightarrow, "{Z_3(M)(B)}", "\cong"']
            \\ Z_3(S)(\gamma') \ar[r, "{Z_3(M)(\gamma')}"]        & Z_3(S')(\gamma')
            \end{tikzcd}
        \end{equation}
        which we call \emph{naturality 2-morphisms}, which commute with the $Z_3(S),Z_3(S')$ images of 2-morphisms in $Z_3(L)$.
    \item \emph{Modifications} $Z_3(C):Z_3(M)\Rrightarrow Z_3(M'):Z_3(S)\Rightarrow Z_3(S'):Z_3(L)\to Z_3(L')$. These assign to every object $\gamma\in Z_3(L)^0$ a 2-morphism $Z_3(C)(\gamma):Z_3(M)(\gamma)\Rightarrow Z_3(M')(\gamma)$ which commute with the naturality 2-morphisms of $Z_3(M),Z_3(M')$.
\end{itemize}

Categorifying the ideas of \ref{beyond Morita 2-fuctor}, in this paper we lift the Morita version to such a $Z_3$ by means of a \emph{2-Kan extension}, which - as the name suggests - is the 2-categorical version of Kan extensions. We describe this lift below in less detail than the 4-3-2 story for ease of exposition.

\begin{itemize}
    \item \textbf{2-Algebroid $\mapsto$ cocomplete linear 2-category} We replace the 2-algebroids $\mathcal{T}(L)$ by their \emph{representation 2-categories} $\mathcal{RT}(L)$, also denoted $\text{Func}(\mathcal{T}(L)^\text{op},2\text{Vect})$, defined as the 2-category whose objects are linear 2-functors $R:\mathcal{T}(L)^\text{op}\to2\text{Vect}$, where $^\text{op}$ inverts a 2-category's 1-morphism directions and $2\text{Vect}$ denotes the 2-category whose objects are linear (cocomplete) 1-categories, whose 1-morphisms are linear cocontinuous 1-functors and whose 2-morphisms are natural transformations. The latter was also the target category of the 4-3-2 theory.
    \item \textbf{2-bimodule $\mapsto$ 2-functor} Given a 2-cobordism $S:L\to L'$, the 2-bimodule $\mathcal{C}(S,\_,\_)$ can be seen as a 2-functor $\mathcal{T}(L)\to\mathcal{RT}(L')$, assigning to each $\gamma\in\mathcal{T}(L)^0$ the 2-representation $\mathcal{C}(S,\gamma,\_)$, and similarly for 1-,2-morphisms. We can then enlarge the source 2-category along the \emph{2-Yoneda embedding} $\mathcal{T}(L)\hookrightarrow\mathcal{RT}(L)$, and extend our 2-functor $\mathcal{T}(L)\to\mathcal{RT}(L')$ along the corresponding \emph{left 2-Kan extension} ({\color{Lavender}which occurs in the ambient 3-category $\text{3Vect}$}), which produces a canonical cocontinuous linear 2-functor $Z_3(S):\mathcal{RT}(L)\to\mathcal{RT}(L')$. Explicitly, $Z_3(S)$ assigns to a 2-representation $R\in\mathcal{RT}(L)^0$ the 2-coend:
    \begin{equation}
        Z_3(S)(R)(\_)\coloneqq\int^{\gamma\in\mathcal{T}(L)^0}R(\gamma)\boxtimes \mathcal{C}(S,\gamma,\_)
    \end{equation}
    which indeed extends 2-functorially to intertwiners of 2-representations and their modifications.
    \item \textbf{2-Bimodule intertwiner $\mapsto$ pseudonatural transformation} Similarly to the 4-3-2 story, given a 3-cobordism $M:S\Rightarrow S':L\to L'$ the 2-Bimodule intertwiner $\mathcal{H}(M,\_,\_)$ lifts in a well-defined manner to a pseudonatural transformation $Z_3(M):Z_3(S)\Rightarrow Z_3(S')$.
    \item \textbf{2-bimodule modifications $\mapsto$ modification} Analogous to the previous bullet point.
    \item \textbf{Morita equivalence $\mapsto$ 2-categorical equivalence} Categorifying the 4-3-2 case, in the Morita version the various categorical structures in the combinatorial setting depend on the triangulations up to \emph{2-Morita equivalence}, a weakening of the standard equivalence of 2-categories which only demands the existence of a pair of 2-bimodules between the 2-categories which "invert" each other in an appropriate higher sense. Similarly, the equivalence between the membrane-net version and the combinatorial version is only through such a Morita equivalence, and not a true 2-categorical equivalence. However, once we move to the representation 2-categories and perform the left 2-Kan extension, these lift to honest 2-categorical equivalences.
\end{itemize}
The contents of this section are summarized in the following table:

\begin{center}
\begin{tabular}{| m{18.5em} | m{18.5em} |} 
 \hline
 Morita version  & Left Kan extension \\
 \hline\hline
 2-Algebroid $\mathcal{T}(L)$ & Cocomplete 2-category $Z_3(L)$ \\
 \hline
 2-Bimodule $\mathcal{C}(S,\_,\_):\mathcal{T}(L)\tobar\mathcal{T}(L')$ & Cocontinuous 2-functor $Z_3(S):Z_3(L)\to Z_3(L')$ \\ 
 \hline
 2-Bimodule intertwiner $\mathcal{H}(M,\_,\_):\mathcal{C}(S,\_,\_)\Rightarrow\mathcal{C}(S',\_,\_)$ & Pseudonatural transformation $Z_3(M):Z_3(S)\Rightarrow Z_3(S')$ \\
 \hline
 2-Bimodule modification $U(C,\_,\_):\mathcal{H}(M,\_,\_)\to\mathcal{H}(M',\_,\_)$ & Modification $Z_3(C):Z_3(M)\Rrightarrow Z_3(M')$\\
 \hline
 2-Coend $\mathcal{C}(S'\circ S,\_,\_)\cong\int^\gamma\mathcal{C}(S,\_,\gamma)\boxtimes\mathcal{C}(S',\gamma,\_)$ & Transversal composition $Z_3(S'\bowtie S)=Z_3(S')*Z_3(S)$ \\
 \hline
 Whiskerator of 2-bimodule intertwiners $U(M,M'):\int^\gamma\left(\mathcal{H}(M')^\gamma_\_(\_,\_)\otimes\mathcal{H}(M)^\__\gamma(\_,\_)\right)\xrightarrow{\cong} \mathcal{H}^\__\_(M\bowtie M')(\_,\_)$ & Whiskerator of pseudonatural transformations $Z_3(M,M'):(Z_3(M')*Z_3(M))\xrightarrow{\cong} Z_3(M\bowtie M')$ \\
 \hline
 1-Coend $\mathcal{H}(M'\circ M,\_,\_)\cong\int^B\mathcal{H}(M,\_,B)\otimes\mathcal{H}(M',B,\_)$ & Horizontal composition $Z_3(M'\circ M)=Z_3(M')\circ Z_3(M)$ \\
 \hline
 $\mathcal{T}^\text{comb}(L,\Delta)\underset{\text{Morita}}{\cong}\mathcal{T}^\text{comb}(L,\Delta')$ & $Z_3^\text{comb}(L,\Delta)\cong Z_3^\text{comb}(L,\Delta')$ \\
 \hline
 $\mathcal{C}^\text{comb}(S,\Delta,\_,\_)\underset{\text{Morita}}{\cong}\mathcal{C}^\text{comb}(S,\Delta',\_,\_)$ & $Z_3^\text{comb}(S,\Delta)\cong Z_3^\text{comb}(S,\Delta')$ \\
 \hline
 $\mathcal{T}^\text{comb}(L)\underset{\text{Morita}}{\cong}\mathcal{T}^\text{mem}(L)$ & $Z_3^\text{comb}(L)\cong Z_3^\text{mem}(L)$ \\
 \hline
 $\mathcal{C}^\text{comb}(S)\underset{\text{Morita}}{\cong}\mathcal{C}^\text{mem}(S)$ & $Z_3^\text{comb}(S)\cong Z_3^\text{mem}(S)$ \\
 \hline
 \centering{...} & \centerline{...} \\
 \hline
\end{tabular}
\end{center}

\section{Background}\label{sec:background}

\subsection{Fusion 2-categories and their state sums}
\label{review}

Topological quantum field theories admit a description in terms of extended topological structures and their composition laws. In three spacetime dimensions, fusion categories provide the algebraic framework underlying the Turaev-Viro state sum and the Levin-Wen string-net construction. In four spacetime dimensions, the corresponding structure is richer: in addition to surface operators, one must account for their junction lines and the local operators at which these junctions meet. Fusion 2-categories provide a natural algebraic framework for organizing these structures and their composition.

A fusion 2-category consists of objects, 1-morphisms, and 2-morphisms, together with composition, a monoidal product, duality, and suitable finiteness and semisimplicity conditions. These data admit a geometric interpretation in terms of labeled surfaces, their junction lines, and junction operators. The graphical calculus translates the categorical operations and identities into local manipulations of these geometric configurations. With an appropriate spherical structure, the categorical data can be used to construct the Douglas-Reutter state sum, which defines an invariant of closed oriented four-manifolds.

In this section, we review the elements of fusion 2-category theory needed for our construction, emphasizing their geometric interpretation. We then describe the Douglas-Reutter state sum as a discrete path integral, in which categorical labels are assigned to simplices of a triangulation and local amplitudes are combined into a partition function. More precisely, this is a globalization of local path integral, with the numerical values associated to simplices representing a finite set of path integral values from which the path integral on any 4-manifold can be obtained, since all the different geometries of a ball are equivalent in a topological field theory. This state-sum formulation will provide the starting point for the construction of state spaces and cobordism maps.

\subsubsection{Fusion 2-categories}

\begin{figure}[H]
\includegraphics[width=0.3\textwidth]{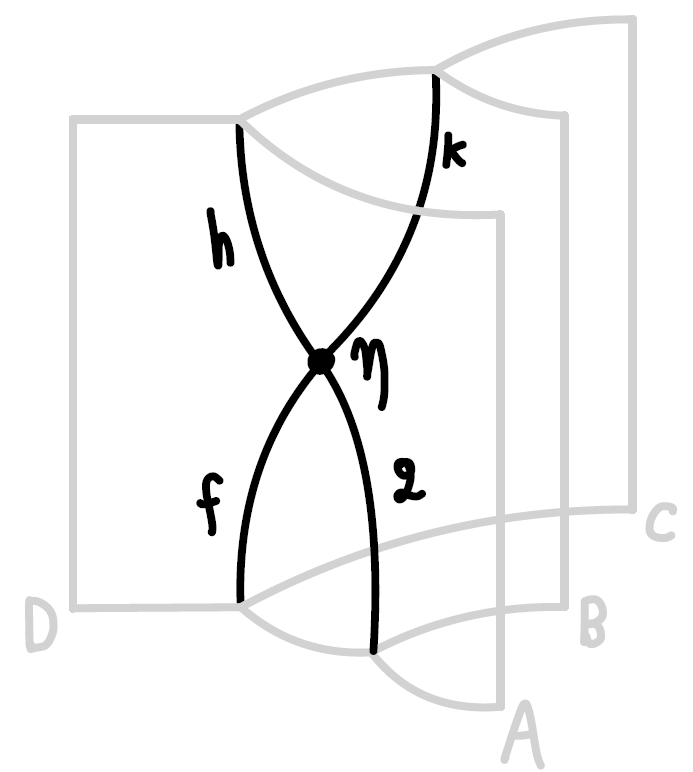}
\centering{}
\caption{Objects, 1-morphisms, and a 2-morphism in a fusion 2-category.
Shaded \textbf{sheets} are \textbf{objects} \(A,B,C,D\). The \textbf{strands} where sheets meet are
\textbf{1-morphisms}; vertical stacking denotes the $\cdot$ composition, horizontal gluing
denotes the $\circ$ composition and juxtaposition in the direction perpendicular to the page denotes the monoidal product $\Box$. The right boundary is the object \(A\!\Box\!B\!\Box\!C\)
and the left boundary is \(D\), so both composites \(f\circ g\) and \(h\circ k\) lie in
\(\mathrm{Hom}(A\!\Box\! B \!\Box\!C,\,D)\). The \textbf{coupon} labeled \(\eta\) is a
\textbf{2-morphism}
\(\eta: f\circ g \Rightarrow h\circ k\) in that Hom 1-category.}
\label{2category}
\end{figure}

Fusion 2-categories have three algebraic layers, each with their own operations, shown in Fig. \ref{2category}.

\paragraph{objects = spatial boundary conditions}
First, a fusion 2-category $\mathcal{C}$ has a set of "objects" $\text{ob}\mathcal{C}$ which we think of as \emph{string types} or as \emph{spatial boundary conditions} for strings. We can combine two objects $A,B$ by putting them next to each other along some coordinate and this topological operation is algebraically encoded by the "monoidal product" $A\Box B$ \footnote{An example are
1-form symmetry surfaces in four dimensions, where the labels are group elements $A,B$, and
$U_A(\Sigma)\;\square\; U_B(\Sigma) \;=\; U_{AB}(\Sigma)$.}. The $\Box$ operation is associative (which is necessary if we are to think of it as physically putting them next to each other) but not necessarily commutative (order matters). This operation also has a unit which we denote by $1$, the empty boundary condition.
\paragraph{1-morphisms = string configurations}
The second layer consists of a set of "1-morphisms" between every pair of objects $A,B$ which we denote by $\text{Hom}_\mathcal{C}(A,B)$ and think of as some \emph{spatial configuration of strings} stretching from one boundary condition $A$ to another boundary condition $B$. If we adopt the string type intuition then we think of a string touching a boundary point labeled by $A$ as "a string of type $A$". We will sometimes write the statement that $f\in\text{Hom}_\mathcal{C}(A,B)$ as $f:A\to B$ (invoking the usual notation for functions) and say that "$f$ is a 1-morphism from $A$ to $B$". The 1-morphisms can also depict strings that intersect in interior vertices (or "junctions"), not just strings ending on the boundaries. For 1-morphisms there are two kinds of operations. Given two 1-morphisms $f:A\to B,g:C\to D$ we can put them side by side along the direction of the monoidal product to obtain a 1-morphism:
\begin{equation}
f\Box g:A\Box C\to B\Box D \ .
\end{equation}
If $B=C$ then we can also "compose" the two 1-morphisms by gluing along their shared boundary which we think of as coupling the two sets of strings to obtain a larger string $f\circ g$. These two operations are also associative. For each object $A\in\text{ob}\mathcal{C}$ there is unit 1-morphism $1_A:A\to A$ which we think of as the straight string stretching from one copy of $A$ to the other $A$ and this 1-morphism is a unit w.r.t the $\circ$ operation (at least in topological contexts where simply stretching something doesn't do anything physical). The data mentioned so far defines a \emph{monoidal 1-category}.\footnote{Only if we are in a strict fusion 2-category. For the purpose of this exposition we omit bicategory coherences.}
\paragraph{2-morphisms = string processes}
The third layer is a kind of "morphisms between morphisms". For every pair of 1-morphisms with the same boundary conditions $f,g:A\to B$ there is a set of "2-morphisms" between them $\text{Hom}_{\text{Hom}_\mathcal{C}(A,B)}(f,g)$\footnote{The notation $\text{Hom}_{\text{Hom}}$ stresses the fact that $\text{Hom}_\mathcal{C}(A,B)$ is a 1-category with objects being 1-morphisms $f:A\to B$. The 1-morphisms inside that 1-category are then the 2-morphisms $\alpha:f\Rightarrow g$, and following the notation from the previous section on 1-morphisms we see where the $\text{Hom}_{\text{Hom}}$ comes from.} which we think of as \emph{processes of strings} in which $f$ turns into $g$ as time progresses while preserving the boundary conditions. We will often write the statement that $\alpha$ is a 2-morphism between $f$ and $g$ as $\alpha:f\Rightarrow g$. 2-morphisms have three kinds of operations - we can put any two of them $\alpha:f\Rightarrow g,\beta:e\Rightarrow h$ side by side along the direction of the monoidal product to form $\alpha\Box \beta$ regardless of the source/target of the 1-morphisms, we can glue $\alpha,\beta$ along the 1-morphism direction if the target object of $f,g$ matches the source object of $e,h$ to obtain a 2-morphism:
\begin{equation}
\beta\circ\alpha:e\circ f\Rightarrow h\circ g \ ,    
\end{equation}
and we can glue two of them along the temporal coordinate if $g=e$ to obtain a 2-morphism $\beta\cdot \alpha:f\Rightarrow h$. The first operation describes two unrelated processes happening side by side, the second describes a process in which a coupled system of strings undergoes two simultaneous independent processes in two of its regions (separated by the shared boundary) and the third operation describes a longer process in which $\alpha$ happens to $f$ turning it into $g$ then $\beta$ occurs on $g$ (turning it into $h$). These are known respectively as the "monoidal product", "horizontal composition" and "vertical composition". Finally, for each 1-morphism $f$ there should be an "identity 2-morphism" $1_f:f\Rightarrow f$ which is a unit w.r.t $\cdot$ - this describes the process in which nothing happens to the string represented by $f$.

We will sometimes denote the set of objects by $\mathcal{C}^0$ and the sets of $k$-morphisms by $\mathcal{C}^k$. The $\circ,\cdot$ define the "2-category" structure of $\mathcal{C}$ and the $\Box$ operation is known as a "monoidal structure". A fusion 2-category has two more additional kinds of structure - linearity and duality.

\paragraph{Linear 2-category = superpositions}
In quantum mechanical contexts it is natural to equip the higher categories with a "linear" structure to describe superpositions. For 2-categories, linearity means that the 2-morphism spaces come with the structure of a vector space (so we can take linear combinations of processes), the 1-morphisms have a $\oplus$ operation and the objects have a more abstract $\boxplus$ operation. Often we will take a kind of representation of the linear 2-category and then the 2-morphisms will actually be linear maps and the 1-morphism spaces will be their domain/range, in which case $\oplus$ will become the familiar direct sum - this is analogous to the abstract structure of a Lie group that we often represent using vector spaces and linear maps but have many inequivalent representations with the same underlying structure. More formally we define a direct sum of two 1-morphisms $f_1,f_2:A\to B$ to be a 1-morphism $f_1\oplus f_2:A\to B$ with canonical "projection" and "inclusion" 2-morphisms:
\begin{equation}
p_j:f_1\oplus f_2\Rightarrow f_j,\quad i_j:f_j\Rightarrow f_1\oplus f_2 \ 
\end{equation}

satisfying:
    \begin{itemize}
        \item $i_1\cdot p_1+i_2\cdot p_2=1_{f_1\oplus f_2}$
        \item $p_j\cdot i_j=1_{f_j}$
        \item $p_1\cdot i_2=p_2\cdot i_1=0.$
    \end{itemize}
Note that we just used the linear structure on the 2-morphisms to define this operation. Similarly, we define the direct sum of two objects $A_1,A_2$ to be an object $A_1\boxplus A_2$ together with canonical "projection" and "inclusion" 1-morphisms:
\begin{equation}
\rho_j:A_1\boxplus A_2\to A_j,\quad \iota_j:A_j\to A_1\boxplus A_2 \ 
\end{equation}
satisfying:
\begin{itemize}
        \item $\iota_1\circ \rho_1\oplus \iota_2\circ\rho_2=1_{A_1\boxplus A_2}$
        \item $\rho_j\circ \iota_j\cong1_{A_j}$
        \item $\rho_1\circ \iota_2=\rho_2\circ \iota_1=0.$
    \end{itemize}

\paragraph{2-category with duals = CPT}
Fusion 2-categories are also "2-categories with duals", meaning they come with a few important involutive "duality" operations. First, there is an operation taking an object $A$ into its "object dual" $A^\#$ s.t. $A^{\#\#}=A$, thought of as the \emph{anti-string} of the corresponding string type. This introduces a kind of \emph{charge conjugation} operation into our algebraic structure. This structure can be used to track orientations - strings oriented from source to target and visually labeled by $A$ will correspond to the object $A$, while strings oriented from target to source and visually labeled by $A$ will correspond to the object $A^\#$. Since strings can generically bend in such a way that there are local minima/maxima in the 1-morphism direction, we should have some canonical 1-morphisms:
\begin{equation}
e_A:A\Box A^\#\to 1,i_A:1\to A^\#\Box A \ ,   
\end{equation}
known as the "evaluation" and "coevaluation" 1-morphisms and interpreted as bends in the 1-morphism direction. For the latter reason they are often called "folds". We should also have canonical 2-morphisms:
\begin{equation}
C_A:(e_A\Box 1_A)\circ (1_A\Box i_A)\Rightarrow 1_A, D_A:1_{A^\#}\Rightarrow \left(1_{A^\#}\Box e_A\right)\circ \left(i_A\Box1_{A^\#}\right) \ ,    
\end{equation}
known as the "cusps" and describing a process in which a minimum-maximum pair cancels out. We can use this kind of charge conjugation structure to construct "left and right mates" for 1-morphisms using the folds, taking a 1-morphism $f:A\to B$ into $f^\#:B^\#\to A^\#$ and $^\#f:B^\#\to A^\#$ respectively. We can use the cusps interpolate between the two mates. Similarly, we can construct "left and right mates" of 2-morphisms, taking $\alpha:f\Rightarrow g$ into: $\alpha^\#:g^\#\Rightarrow f^\#$ and $^\#\alpha:\ ^\#g\Rightarrow\ ^\#f$.
The second kind of involution is known as the "1-morphism dual" (or "adjoint"), taking a 1-morphism $f:A\to B$ into $f^*:B\to A$ and satisfying $f^{**}=f$. Notice that it just swaps the boundary conditions but doesn't change them. This can be thought of as a reflection in the 1-morphism direction, a kind of \emph{parity} transformation. Similarly to the object dual, this operation induces further structure. Recall that we decompose the 1-morphisms into junctions of strings taking one set of string types into the other. These junctions behave like particles coupled to each other by the strings and over time they trace curves in spacetime. We can use the 1-morphism dual to keep track of orientations - when a junction is oriented from initial to final configuration is visually labeled by $f$ we will treat it as a junction of type $f$ and when it points in the opposite temporal direction while still being visually labeled by $f$ we will treat it as a junction of type $f^*$. We can bend the curve traced by a junction $f:A\to B$ to get canonical 2-morphisms:
\begin{equation}
i_f:1_A\Rightarrow f^*\circ f,e_f:f\circ f^*\Rightarrow1_B \ ,    
\end{equation}
known as the "unit" and "counit" respectively, and they describe pair creation/annihilation processes for the particles coupled by the strings. Sometimes they will be denoted as $\eta_f,\epsilon_f$ to distinguish them from the analogous 1-morphisms for $\#$, though we prefer this notation since it highlights their similar role. As before we can also form the "left and right mates" of a 2-morphism $\alpha$ which we denote by $^*\alpha,\alpha^*$.

We could also add a "2-morphism dual" that takes a 2-morphism $\alpha:f\Rightarrow g$ into $\alpha^\dagger:g\Rightarrow f$ and describes a time-reversal operation. Though anyonic string models typically have this kind of structure, fusion 2-categories don't always come equipped with 2-morphism duals and indeed we will not need it for constructing TQFTs out of fusion 2-categories.

Finally, all of the above structure obeys some key axioms ensuring a notion of semisimplicity and isotopy invariance:
\paragraph{Semisimplicity = decomposition into irreps}
The linear structure is of a more algebraic nature than the rest of the structure (which can be described purely graphically). This has to do with the fact that we want the fusion 2-category to eventually encode operator algebras. Typically in physics we deal with "semisimple" theories, meaning we have some set of "irreducible" creatures out of which we can build everything by taking the right notion of direct sums. In the case of 2-morphisms the "sum" operation is just the vector space sum so we can always pick a basis. Given two objects $A,B$ we can decompose the space of 1-morphisms between them $\text{Hom}_\mathcal{C}(A,B)$ into a finite set of "simple" 1-morphisms $f_1,...,f_n$ and the rest of the 1-morphisms will be direct sums of these. This is the abstract version of "decomposing into irreducible representations". At the level of objects, we also have a finite set of "simple" objects whose direct sums give all the other objects. "Simplicity" means three things: simple objects and 1-morphisms cannot be decomposed further, the set of 2-morphisms between two simple 1-morphisms is $\mathbb{C}$ if they are isomorphic or 0 otherwise, and finally the simple objects have simple identities. There is one extra condition defining semisimplicity: the whole 2-category has to be "idempotent complete". This is an important technical condition described in detail in \cite{DR18} but shouldn't worry those that prefer to skip details of this kind - every 2-category can be "completed" to one satisfying this property in an essentially unique way so it doesn't actually add new physical data.

Note that the semisimplicity implies something particularly important - when we bring two string types $A,B$ together into a single object $A\Box B$, we should be able to decompose it into simple objects! \footnote{In a semisimple theory, stacking two simple surfaces decomposes into a sum of simple surfaces:
$A \square B \;\cong\; \bigoplus_{C} N^{C}_{AB}\, C$, where the integers $N^{C}_{AB}$ are the fusion multiplicities.
Choosing a summand $C$ is encoded by a 1-morphism
$f:\; A \square B \longrightarrow C$, which is the topological line living on the fused surface along their seam.
For 1-form symmetry surfaces, the seam carries the canonical 1-morphism implementing the group structure
$A\square B  \to AB$.} Similarly, nearby particles $f_1,f_2$ sitting at the junctions can be composed to yield a single 1-morphism $f_1\circ f_2$ and so we should be able to decompose those into a direct sum of simples as well. These decompositions of pairs are known as the \emph{fusion rules} and as the name suggests they allow us to fuse pairs of surface and line operators into a single one.

\paragraph{Isotopy invariance = topological theory}
Our graphical language has the property that if we apply any isotopy (that is, a continuous deformation that does not cause the points, lines and surfaces to gain new intersections) that preserves the order of objects, 1-morphisms and 2-morphisms in the directions of $\Box,\circ,\cdot$ then the diagram will represent the same algebraic object - the algebraic structure is simply blind to such deformations. In topological contexts (when the theory or operators are topological or if we are just interested in the statistics of the excitations) something stronger should hold - the graphical calculus should be invariant to \emph{arbitrary} deformations. In fact we have to be a little cautious about what we mean by "arbitrary". When one deals with (potentially exotic) particle statistics in 2+1 dimensions, we have to keep track of the order of the particles in the plane and we just demand that processes with the same initial and final configuration that are related by a continuous deformation that fixes the initial and final configurations will be physically equivalent - this allows us to treat processes in which particles swap locations as nontrivial but the precise path that each of them took does not matter to us. We will do the same here, namely demand the 2-morphisms (processes) with the same source and target that are related by an isotopy fixing those source and target (and also the boundary conditions!) will be \emph{equal}. This implies a lot of axioms for the fusion 2-categories that come from the topology, for instance if we apply the cusp to create a minimum-maximum pair then we compose with another one to kill those minimum-maximum pair we should get the identity 2-morphisms as the whole surface can be isotoped into a straight one. There are also a lot of axioms we did not mention that tell us how the various structures interact. They all capture exactly what the topological interpretation tells us. For instance, $i_{f\Box g}$ should equal $i_f\Box i_g$. The full axioms are listed explicitly in \cite{DR18}, though all we need to know is that they capture precisely what we need for the graphical calculus to make sense and for isotopies of the 2-morphisms to not do anything. A full treatment of this property is described in \cite{BMS24}.

Note that since we are keeping track of order, the following two compositions should be treated as distinct 1-morphisms for any choice of 1-morphisms $f:A\to B,g:C\to D$:
\begin{eqnarray}
(f\Box1_D)&\circ&(1_A\Box g) \nonumber\\
(1_B\Box g)&\circ&(f\Box1_C) \ .   
\end{eqnarray}

If we define $f\Box g$ as the two string configurations $f,g$ sitting exactly next to each other, then the slightest perturbation will take $f\Box g$ to one of the above two - it is unnatural and ungeneric. We thus choose to \emph{define} $f\Box g$ as putting them both side by side only when one of them is an identity 1-morphism and otherwise define this product as the first of the two perturbations. The process swapping the order of $f,g$ from the first decomposition into the second one is a nontrivial 2-morphism $\phi_{f,g}$ known as the "tensorator" or "interchanger", and corresponds to a nontrivial movie of strings. Its time reversal inverts it due to a straightforward isotopy.

The graphical calculus of monoidal 2-categories with duals is discussed extensively in \cite{DR18}, developed originally in \cite{BMS24} and surveyed shortly in many sources (including \cite{XLLC21}). We will make extensive use of this graphical calculus, relying strongly on the results of \cite{BMS24}, to which we refer readers who wish to familiarize themselves with the many technicalities of Gray category diagrams. In particular, we make strong use of the graphical calculus' invariance under 3-ball isotopies (rel boundary).

Now that we explored the definition and structure of fusion 2-categories, let us discuss two last points before moving on to constructing TQFTs out of them.

\paragraph{Traces and dimensions}\label{quantum dimensions}
Fusion 2-categories admit a kind of "trace" operation that we get for free out of all the previous structure. Given some 2-morphism with the same source and target $\alpha:f\Rightarrow f$ with $f:A\to B$ we can define its trace by first closing $f$ into a sphere using $i_f, e_{f^*}$, getting a closed $f$-labeled circle on an $A$-labeled plane, or algebraically a 2-morphism $i_f\cdot(1_{f^*}\circ\alpha)\cdot e_{f^*}$. Now we close this plane into a sphere using the bottom cup $i_{i_A}$, the top cap $e_{e_A}$ and the folds on either side together with the identity $1_{1_A}$. Together these make up a 2-morphism $\text{Tr}(\alpha):1_1\to1_1$. The vector space of such 2-morphisms is 1-dimensional since $1_1$ is simple and it has a canonical basis element $1_{1_1}$ therefore we can identify $\text{Tr}\alpha$ with a number! As the name implies, this number is invariant under cyclic permutations and satisfies a few properties reminiscent of the usual matrix trace. Note that there is actually one ambiguity in this construction - we could have also done this closing with a reverse orientation which in general can yield a different result (the two are not related by an isotopy in $\mathbb{R}^3$). The extra condition requiring these two traces to coincide is known as \emph{sphericality}.

Given these traces, we can define three important kinds of "dimensions". Let $A$ be an object and $f:B\to C$ be a 1-morphism. We define:

\begin{equation}
    \dim(A)\coloneqq\text{Tr}\left(1_{1_A}\right),\ \dim(f)\coloneqq\text{Tr}\left(1_f\right),\ \dim(\mathcal{C})\coloneqq\sum_{[A]\in\pi_0\mathcal{C}}\frac{1}{\dim(\text{End}(A))}
\end{equation}
where $\dim(\text{End}(A))=\sum_{f\in\text{Irr}(\text{End}(A))}\dim(f)^2$ is the usual dimension of a fusion 1-category (applied on the fusion 1-category $\text{End}(A)$) and $\pi_0\mathcal{C}$ is the set of \emph{connected components} of $\mathcal{C}$ (defined as the quotient of the set of simple objects $\text{Irr}\mathcal{C}$ by the equivalence relation identifying simple objects between which there is a nonzero 1-morphism)\footnote{Note that this is indeed an equivalence relation and $\dim\text{End}A$ is independent of the representative in the equivalence class.}. A useful renormalization of the above is the rescaled dimension:

\begin{equation}
    d(A)\coloneqq\dim(A)\dim(\text{End}A)n(A)
\end{equation}
where $n(A)$ is the number of equivalence classes of simple objects in the connected component of $A$ (under the usual equivalence relation of objects in a 2-category, not under the equivalence relation defining a connected component). We will sometimes shorten $\dim(f)$ to $d(f)$.

We will also make use of the following key formula from \cite{DR18} (appearing there as corollary B.4) which mixes the various dimensions:

\begin{equation}
    \sum_{B,A\xrightarrow{f}B}\frac{\dim(f)^2}{d(B)}=\dim(A)
\end{equation}
where the sum is over simple $B,\ f$ with $A$ a (non necessarily simple) fixed object.

\paragraph{Summarizing table}

For convenience, we organize all of the above interpretations in a table:
\begin{center}
\begin{tabular}{||c c||} 
 \hline
 algebraic structure/operation & Interpretation\\ [0.5ex] 
 \hline\hline
 object $A $& string type/boundary condition (BC)\\ 
 \hline
 1-morphism $f:A\to B$ & string configuration between the BC $A,B$\\
 \hline
 2-morphism $\alpha:f \Rightarrow g$ & process of strings from $f$ to $g$\\
 \hline
 monoidal product $\Box$ & (ordered) disjoint union\\
 \hline
 horizontal composition $\circ$ & coupling strings along a shared BC\\
 \hline
 vertical composition $\cdot$ & combining processes into a long one\\
 \hline
 $+,\oplus,\boxplus$ & superpositions\\
 \hline
  "object" dual $\#$ & Charge conjugation\\
 \hline
  "1-morphism" dual $*$ & Parity\\
 \hline
  "2-morphism" dual $\dagger$ & Time reversal\\
 \hline
  $e,i$ & folds\\
 \hline
  $C,D$ & cusps\\
 \hline

\end{tabular}
\end{center}

\paragraph{Gluing rules}\label{gluing rules}

Throughout the paper, we will make extensive use of three cut-and-glue rules that hold in fusion 2-category diagrams, proved in the appendices of \cite{DR18} and reviewed in \cite{ReischI}. We denote by $\overline\alpha$ the dual of alpha w.r.t the $\langle\_,\_\rangle=\text{Tr}(\_\cdot\_)$ pairing, with assumed summations over pairs of a 2-morphism and its dual that appear in the same diagram. Summations over objects and 1-morphisms are done over a fixed set of representatives of the equivalence classes of simple objects and simple 1-morphisms in the corresponding $\text{Hom}$ category. In the graphical calculus, the gluing rules are:

\begin{itemize}
    \item \textbf{Gluing rule I: twining/untwining} For any fixed sources and targets (bottom and top 1-morphism wires and object sheets):
    \begin{equation}
        \sum_{g}\dim(g)\glueI=\glueres.
    \end{equation}
    \item \textbf{Gluing rule II: bubble pop} For any fixed sources and targets (bottom and top 1-morphism wires and object sheets):
    \begin{equation}
        \sum_{f,g,A}\frac{\dim(f)\dim(g)}{d(A)}\glueII=\glueres.
    \end{equation}
    \item \textbf{gluing rule III: trace gluing} For each pair of 2-endomorphisms $\alpha:f\to f,\ \beta:f\to f$ of a simple 1-morphism $f$:
    \begin{equation}
        \frac{\text{Tr}\left(\alpha\right)\text{Tr}\left(\beta\right)}{\dim(f)}=\text{Tr}\left(\alpha\cdot\beta\right)=\langle\alpha,\beta\rangle.
    \end{equation}
\end{itemize}

\paragraph{State sum}
In principle, the algebra of observables (and their correlators) should contain all of the physical information. We thus expect to be able to reconstruct a TQFT from a fusion n-category. In the case of a 4D TQFT, the only "topologically interesting" operators are surface operators - operators of higher or lower codimension cannot knot, meaning their isotopies are "trivial" in a sense. The relevant category is then a (spherical) fusion 2-category. The most explicit of the general constructions that let us reproduce a TQFT from this kind of data is known as a \emph{state sum model} and allows us to construct spaces of states, a notion of classical fields and a path integral that resemble familiar QFTs. In the 4D case the most general state sum construction was carefully defined by Douglas and Reutter \cite{DR18}\footnote{In fact they only showed how to extract a number from every closed 4-manifold that is computed in a path-integral fashion. We will see that adding state spaces and defining a time evolution operator does not require a lot of work.} and we will later see how to extend it to have most of the other features of a physical QFT, namely including observables and turning the TQFT into a local theory.

Their definition of the path integral for a closed 4-manifold $M$ goes as follows:
\begin{itemize}
    \item First, pick some triangulation $K$ on $M$, stratifying it into a set of 4-simplices $K^4$ intersecting in 3-simplices from $K^3$ which are patched together along the 2-simplices in $K^2$ and so on.
    \item Define a \emph{classical field/state} on the triangulated manifold as an assignment of simple objects to the edges, simple 1-morphisms to the triangles whose domain and range are given by the 3 objects on the boundary of the triangle (with the $\Box$ operation used to combine multiple objects into a single one since we have 3 boundary edges) and finally an assignment of 2-morphisms to each tetrahedron whose domain/range is given by the boundary triangles (again we combine 1-morphisms using $\circ$).
    \item Define the \emph{amplitude} of a classical field configuration to be a product of the amplitudes at each 4-simplex, defined as the trace of the $\cdot$ of all the 2-morphisms in the boundary tetrahedra of the 4-simplex. We also normalize the amplitude by the dimensions of the simple objects and 1-morphisms
    \item Finally, define the partition function of $M$ by summing the amplitudes of all possible classical fields. This sum is not well defined - there are finitely many simple objects and 1-morphisms, but the spaces of 2-morphisms are complex vector spaces so they have an infinite number of elements. The more natural thing would then be to sum over a particular \emph{basis} in each vector space, since this is analogous to the notion of simple objects/1-morphisms as "generating" their corresponding spaces. To pick a canonical basis we can combine $\cdot,\text{Tr}$ into a non-degenerate bilinear form which picks out a class of "nice" bases.
\end{itemize}
Douglas and Reutter proved that the fusion 2-category axioms imply this procedure yields an invariant of the 4-manifold - it does not depend on the choice of triangulation and so we can interpret it as the partition function of the theory. Though they did define a notion of "classical fields/states", they \emph{do} depend on the specific triangulation, but all of the extra auxiliary data disappears under summation. In the next section we will review their construction in full formality then show how it can be extended naturally to a TQFT.

\subsubsection{The Path Integral}\label{sec:path-integral}
Let $\mathcal{C}$ be a spherical prefusion 2-category and let $K$ be an ordered, oriented combinatorial manifold of dimension~4.  We define a state sum path integral on $K$ by assigning categorical data to its simplices and summing over all such labelings.

\paragraph{Combinatorial Manifolds}\label{sec:comb-manifolds}

We work throughout with finite simplicial complexes.

\textbf{Balls, spheres, and manifolds.}
A \emph{combinatorial $n$-ball} is a simplicial complex (PL) isomorphic to the standard $n$-simplex; its boundary is a \emph{combinatorial $(n\!-\!1)$-sphere}.
A \emph{combinatorial $n$-manifold} is a finite simplicial complex in which the link of every vertex is a combinatorial $(n\!-\!1)$-sphere.
A \emph{singular combinatorial $n$-manifold} relaxes this by requiring instead that the link of each vertex is a \emph{combinatorial $(n\!-\!1)$-manifold} (not necessarily a sphere). While the Douglas-Reutter state-sum invariant is well-defined on singular combinatorial closed 4-manifolds, we will mainly restrict our attention to the non-singular case for convenience. We will often deal with \emph{combinatorial manifolds with boundary}, which relax the link condition by allowing the link of a vertex to be either a combinatorial sphere or a combinatorial ball (where the latter is the case of vertices on the boundary and the former is the case of vertices in the interior).

\textbf{Orientation.}
An \emph{orientation} of a combinatorial $n$-manifold is a choice of orientation on each $n$-simplex such that the orientations induced on any shared $(n\!-\!1)$-face by its two adjacent $n$-simplices are opposite.

\textbf{Global order and notation.}
An \emph{ordered, oriented} combinatorial $n$-manifold is an oriented combinatorial $n$-manifold together with a global total order $o$ on its vertices (the order need not agree with the orientation).
We write $K^{o}$ for such a triangulation and $K^{o}_{k}$ for its set of $k$-simplices. More often than not we will omit the $o$ from the notation, but we will always assume that we have some fixed order.

The global order $o$ lets us specify faces unambiguously.
For an $n$-simplex $\tau\in K^{o}_{n}$, identify its vertices with $\{0,1,\dots,n\}$ according to the local order induced by $o$.
For any strictly increasing multi-index $[j_{0}\cdots j_{k}]\subset\{0,\dots,n\}$, we denote the corresponding $k$-face by $[j_0\cdots j_k]^\tau$. When the choice of $n$-simplex is clear from context, we will omit the superscript and just write $[j_0\cdots j_k]$.

\textbf{Standing assumption.}
Unless noted otherwise, all triangulations below are \emph{ordered, oriented combinatorial manifolds} in this sense, and all face maps are taken with respect to the global order $o$.

\paragraph{$\mathcal{C}$-States}\label{ssec:states-notation}

A \emph{$\mathcal{C}$-state} or \emph{partial state} is a labeling of a fixed triangulated manifold by data taken from a spherical (pre)fusion 2-category $\mathcal{C}$.
Formally, a $\mathcal{C}$-state $\Gamma$ on $K^o$ consists of:
\begin{itemize}
  \item A choice of simple object $\Gamma(e)\in\mathrm{Ob}\,\mathcal{C}$ for each edge $e\in K_1$. When $e$ is given as the $[ij]^\tau$ of some $n$-simplex $\tau$, we will denote $\Gamma([ij])\coloneqq[ij]_\Gamma$ or occasionally just $[ij]$ when it is clear from the context that we are working with the object assigned to the edge and not with the edge itself.
  \item A choice of simple 1-morphism:
  \begin{equation}
    \Gamma(s)\;\in\;
    \text{Hom}_\mathcal{C}\bigl(
      [01]^s_\Gamma\,\Box\,[12]^s_\Gamma\,,\,
      [02]^s_\Gamma
    \bigr) \ .
  \end{equation}
  for each face $s\in K_2$. In the graphical calculus it corresponds to a configuration of strings with "source" BC obtained by putting $[01]^s_\Gamma,[12]^s_\Gamma$ side by side and "target"  BC $[02]^s_\Gamma$.
\end{itemize}
For a 3-simplex $\kappa=[0\,1\,2\,3]$, the four boundary 1-morphisms naturally split into two composable pairs:

\begin{equation}
[(012)3]:=\;[023]\circ \big([012]\Box1_{[23]}\big),~~~~
[0(123)]:=\;[013]\circ\big(1_{[01]} \Box [123]\big) \ .    
\end{equation}
Both are 1-morphisms with the same source ($[01]\Box[12]\Box[23]$) and target ([03]) so we can consider the space of 2-morphisms between them. In the graphical calculus these correspond to a process in which we apply some kind of "associativity" operation between different "factorizations". \footnote{The $[(012)3]$ string-net starts at the triple $[01]\Box[12]\Box[23]$, combines the first two into $[02]$ using the $[012]$ vertex while doing nothing to the $[23]$ on the right, then combines the latter two objects into $[03]$ using the $[023]$ vertex. On the other hand, the $[0(123)]$ string-net starts at $[01]\Box[12]\Box[23]$, combines the last two into $[13]$ using the $[123]$ vertex while doing nothing to the $[01]$ on the left, then combines the latter two objects into $[03]$ using the $[013]$ vertex. The 2-morphisms between $[(012)3]$ and $[0(123)]$ interpolate between the two ways of taking this triple "product" hence we call them "associators".}

We then define the \emph{associator state spaces}
\begin{equation}
  V^+(\Gamma,\kappa)\;=\;\text{Hom}_\mathcal{C}\bigl([012]3\,,\,[0(123)]\bigr),
  \quad
  V^-(\Gamma,\kappa)\;=\;\text{Hom}_\mathcal{C}\bigl([0(123)]\,,\,[012]3\bigr) \ ,
\end{equation}
equipped with the canonical nondegenerate pairing
$\langle\cdot,\cdot\rangle:V^+\otimes V^-\to\Bbbk$ defined by:

\begin{equation}
  \langle\alpha,\beta\rangle\coloneqq\text{Tr}(\alpha\cdot\beta).
\end{equation}
This pairing also induces a canonical isomorphism with the dual $\gamma\to\hat\gamma$

\paragraph{Classical States And The Action}\label{ssec:action}

For each 3-simplex $\kappa\in K_3$, let
\begin{equation}
  \cup_{\Gamma,\kappa}\;:\;
  \Bbbk\;\longrightarrow\;
  V^+(\Gamma,\kappa)\,\otimes\,V^-(\Gamma,\kappa) \ ,
\end{equation}
be the canonical copairing dual to $\langle\cdot,\cdot\rangle$.  Taking the tensor over all 3-simplices gives
\begin{equation}
  \cup_\Gamma
  \;=\;
  \bigotimes_{\kappa\in K_3}
  \cup_{\Gamma,\kappa}
  (\;1\;)
  \;\in\;
  \bigotimes_{\kappa\in K_3}
  \bigl(V^+(\Gamma,\kappa)\otimes V^-(\Gamma,\kappa)\bigr) \ .
\end{equation}

For a given $\mathcal{C}$-state $\Gamma$, we call $\cup_\Gamma$ the \emph{complete state} or the \emph{classical field}. Implicitly, $\cup_\Gamma$ picks out a particular linear combination of some canonical basis for the associator spaces and we intuitively think of this basis as the set of "simple 2-morphisms"\footnote{Indeed, a basis generates the spaces associated to 3-simplices by taking linear combinations, like the simple objects/1-morphisms generate the spaces associated to 1/2-simplices by taking direct sums.}

Next, for each 4-simplex $\mu\in K_4$, the pentagonator 2-endomorphism defines a linear map:
\begin{equation}
z(\Gamma,\mu)\;:\;
  \bigotimes_{\kappa<\mu}
  V^{\epsilon_0(\kappa)}(\Gamma,\kappa)
  \;\longrightarrow\;\Bbbk .   
\end{equation}
Tensoring over all $\mu\in K_4$ yields
\begin{equation}
  z(\Gamma)\;=\;\bigotimes_{\mu\in K_4}\,z(\Gamma,\mu)
  \;:\;
  \bigotimes_{\kappa\in K_3}
  \bigl(V^+(\Gamma,\kappa)\otimes V^-(\Gamma,\kappa)\bigr)
  \;\longrightarrow\;\Bbbk \ .
\end{equation}
We then define the \emph{amplitude} of the complete state $\Gamma$ by
\begin{equation}
  Z(\Gamma)
  \;=\;
  z(\Gamma)\,(\cup_\Gamma)
  \;\in\;\Bbbk \ .
\end{equation}

\paragraph{The Partition Function}\label{ssec:partition-function}

Choose a simplicial skeleton $I$ of $C$ (one simple object per equivalence class, one simple 1-morphism per isomorphism class).  For each $\Gamma$ valued in $\Omega$, define normalization factors
\[
  \phi(\mathcal{C})=\dim(\mathcal{C})^{-1},\quad \phi(\Gamma(e))=\left(\dim(\Gamma(e))\dim(\text{End}_\mathcal{C}(\Gamma(e)))n(\Gamma(e))\right)^{-1},\quad
  \phi(\Gamma(s))=\dim\bigl(\Gamma(s)\bigr),
\]
where $n(\Gamma(e))$ counts the equivalence classes of simple objects in the component of $\Gamma(e)$.  Then the \emph{state sum} is
\begin{equation}
  Z(K^o,\Omega)
  \;=\;
  \sum_{\Gamma\colon K^o\to\Omega}
    \biggl[
      \prod_{v\in K_0}\phi\bigl(\mathcal{C}\bigr)\,
      \prod_{e\in K_1}\phi\bigl(\Gamma(e)\bigr)\,
      \prod_{s\in K_2}\phi\bigl(\Gamma(s)\bigr)
    \biggr]
    Z(\Gamma) \ .
\end{equation}
Douglas–Reutter’s proof (and our alternative, purely diagrammatic proof in \cite{ReischI}) shows that $Z(K^o,\Omega)$ depends only on the PL-homeomorphism type of the underlying 4-manifold, and thus furnishes a topological invariant. We think of this number as the partition function.

\textbf{Remark on physical meanings of the state sum}

Note that the categorical labels assigned to simplices should not
be confused with the excitation content of the theory. They are the microscopic degrees of freedom summed over by the path integral, flux membranes and their junctions, in the same way that the strings of a string-net model are flux lines rather than
anyons. The genuine topological excitations of the resulting $4$D theory are the codimension-$\geq2$ defects, and these are governed by the Drinfeld $2$-center $\mathcal{Z}(\mathcal{C})$, as we discuss in other papers in the series \cite{ReischV}.

The partition function defined above may seem somewhat unfamiliar, but it is a straightforward generalization of very well known theories. For particular choices of $\mathcal{C}$, this recovers the Dijkgraaf-Witten model, also known as finite group gauge theory, with the state sum being a sum over $G$-bundles with the 10j weights reducing to cocycle weights. For other values of $\mathcal{C}$, we can also recover higher gauge theories, as well as Crane-Yetter-Kauffman theories \cite{CY93,CKY97} (whose boundary is Reshetikhin-Turaev theory, a vast generalization of Chern-Simons theory).

While the state sum may be interpreted as a discretized path integral, one may see it instead as a globalization of a continuous path integral. The key principle behind it is that given the path integral on the $4$-ball for a collection of appropriate boundary conditions, one may recover the path integral on a general 4-manifold by dividing the latter into pentachora (which are topologically 4-balls) to yield a combinatorial presentation of the 4-manifold, multiplying the path integrals on each pentachoron for fixed boundary conditions that match along intersections, then summing over said boundary conditions. The complex numbers extracted from the spherical fusion 2-category (quantum dimensions and 10j symbols) are then precisely the finite collection of path integral results on the 4-ball needed for this recipe.

\subsection{Some categorical technicalities}\label{sec:cats}

\subsubsection{The target of the TQFT}

Recall that a (3+1 dimensional) $k$-times-extended TQFT is formally a $(k+1)$-functor $Z_{k+1}:\text{Bord}_{4,\dots,4-k-1}\to (k+1)\text{Vect}$. The source category $\text{Bord}_{4,\dots,4-k-1}$ has as its objects $(\text{Bord}_{4,\dots,4-k-1})^0$ the set of closed $(4-k-1)$-dimensional manifolds and as its sets of $j+1$-morphisms between two $j$-morphisms $f,g$ (where $0$-morphisms are objects) the set $(\text{Bord}_{4,\dots,4-k-1})^{j+1}_{fg}$ of $(4-k+j)$-cobordisms $\alpha:f\to g$. The target category is a bit more subtle. 

There are two main ways to define what "$n\text{Vect}$" should mean. The most straightforward categorification is the $n$-category of linear (cocomplete/abelian) categories with $k$-morphisms being linear $k$-transfors between them:

\begin{enumerate}
    \item The objects of $n\text{Vect}$ are linear $(n-1)$-categories
    \item The 1-morphisms are linear $(n-1)$-functors
    \item The 2-morphisms are linear $(n-1)$-transformations
    \item The 3-morphisms are linear $(n-1)$-modifications
    \item The 4-morphisms are linear $(n-1)$-perturbations
    \item $\vdots$
\end{enumerate}

where the precise definition of the above names depends on the dimension and how strict we choose our $n$-categories to be. A linear 0-category is a vector space and a linear 0-functor is a linear map, so for $n=1$ we recover Vect. For $n=2$ the linear functors are ordinary functors and the 2-transformations are natural transformations. For $n=3$ the objects are linear 2-categories, the 1-morphisms are $2$-functors (or pseudofunctors if we are in the weak setting), the 2-morphisms are \emph{pseudonatural transformations} and the 3-morphisms are \emph{modifications}. We refer the reader to \cite{JY21} for the precise definition of these higher transformations (or to \cite{ReischV} for a review aimed at physicists, written in the conventions of this paper series), and we refer the reader to \cite{Gur06} for the ambient framework in which these take place (tricategories) and for the definitions of higher transfors one categorical level up (trifunctors, tritransformations, modifications and perturbations). The physical meaning of each of those pieces of data will be explained below when we construct the TQFTs explicitly. Unless stated otherwise, we shall assume that $n\text{Vect}$ is as defined above.

\subsubsection{Linear profunctoriality}

There is a second natural categorification which allows for more flexibility, where we replace functors by \emph{linear profunctors} (also known as \emph{linear distributors} or \emph{bimodules}). Given $n$-categories $C,D$, a \emph{linear $n$-profunctor} $F$ from $C$ to $D$ (usually denoted by $F:C\tobar D$) is defined as a linear $n$-functor:

\begin{equation}\label{profunctor}
    F:D^{\text{op}}\times C\to n\text{Vect}.
\end{equation}
where $C^\text{op}$ is defined as the $n$-category $C$ with 1-morphism directions reversed. Sometimes, profunctors are defined in an opposite convention, so that \ref{profunctor} defines a profunctor $F:D\tobar C$. The idea behind profunctors is analogous to the idea that a linear map $T:U\to V$ can often be viewed as a bilinear form $\tilde T:V^*\otimes U\to\mathbb{C}$ (where the latter is essentially the matrix elements of the former).

In the case of linear maps (i.e. 0-functors) between finite dimensional spaces, the notion of a 0-functor and a 0-profunctor are infrrf equivalent. To see this, recall that we can treat $V$ as its double dual $V^{**}$ (as the two are canonically isomorphic), i.e. the space of linear functionals $\phi:V^*\to \mathbb{C}$. Then, any map $T:U\to V$ (treated as a map $T:U\to V^{**}$) determines a bilinear form $\tilde{T}:U\times V^*\to\mathbb{C}$ defined by $\tilde{T}(v,\phi)\coloneqq(T(v))(\phi)$. Conversely, any bilinear form $B:U\times V^*\to\mathbb{C}$ determines a map $S_B:U\to V^{**}\cong V$ defined by $T_B(u)(\_)\coloneqq B(u,\_)$, and the two operations invert each other (i.e. $\tilde{({S_B})}=B$ and $S_{\tilde T}=T$). What we described here is a combination of a special case of the more general \emph{substitution isomorphism} (also known as the \emph{uncurrying isomorphism}), which canonically identifies maps $U\to\text{Map}(V,W)$ with maps $U\times V\to W$, together with the canonical isomorphism $V^{**}\cong V$.

A similar story works for $n$-categories and $n$-profunctors. Given an $n$-category $C$, we may consider its \emph{$n$-category of representations}, denoted $\mathcal{R}C$ or $\text{Func}(C^\text{op},n\text{Vect})$, whose objects are $n$-functors $F:C^\text{op}\to n\text{Vect}$, 1-morphisms are $n$-transformations and so on - in other words, $\mathcal{R}C$ is just $\text{Hom}_{(n+1)\text{Vect}}(C^\text{op},n\text{Vect}
)$. Both $C\to C^\text{op}$ and $C\to \text{Func}(C,n\text{Vect})$ a kinds of "duality" operations on $n$-categories, so their combination $\mathcal{R}C$ is one of four natural definitions for the "double dual" (in particular there is a canonical embedding $C\hookrightarrow\mathcal{R}C$ that we will soon mention), and happens to be the relevant one for applying a categorified version of the argument in the previous paragraph. Given an $n$-functor:

\begin{equation}
\begin{split}
    F:C\to\mathcal{R}D\\
    c\in C^0\mapsto F(c)\in(\mathcal{RD})^0\\
    f\in C^1_{cc'}\mapsto F(f)\in (\mathcal{RD})^1_{F(c)F(c')}\\
    \vdots
\end{split}
\end{equation}
we can form an $n$-profunctor:
\begin{equation}
\begin{split}
    \tilde{F}:C\times{D}^\text{op}\to n\text{Vect}\\
    (c,d)\in C^0\times D^0\mapsto F(c)(d)\in n\text{Vect}^0\\
    \vdots
\end{split}
\end{equation}
where the functoriality of $\tilde{F}(c,d)\coloneqq F(c)(d)$ in $d$ is a consequence of $F(c)$ being a representation. One can also show explicitly that the components of an $n$-transformation $\tau$ of $n$-functors $F,F'$ into a category of representations arrange into an $n$-transformation $\tilde{\tau}$ of the corresponding $\tilde{F},\tilde{F}'$s\footnote{This is truly just a matter of unpacking definitions, involving no nontrivial computations}, and similarly for higher transfors (modifications, perturbations, etc). We shall refer to $\_\to\tilde{\_}$ as the \emph{substitution isomorphism}, identifying profunctors $F:C\tobar D$ with functors $F:C\to\mathcal{R}D$. It turns out that in some sense profunctors $F:C\tobar D$ are also equivalent to a nicely behaved class of functors $F:\mathcal{R}C\to \mathcal{R}D$, namely \emph{cocontinuous} functors.

\subsubsection{Cocontinuity, free cocompletion and the Cauchy completion}

A highly useful notion in (higher) category theory is that of a \emph{colimit}, a very general way of stitching together multiple objects. Notable examples include quotients, direct sums/disjoint unions, direct limits, cokernels (all of which make sense in most reasonable categories, such as the category of topological spaces, groups, sets, etc), and essentially anything fitting into the vague "stitching/combining" intuition. We shall encounter more examples of colimits later, using \emph{coends} to stitch together the physical data living on certain manifolds when we glue them along their boundaries. Not every colimit exists in every category, for instance an infinite direct sum takes us out of the category of finite-dimensional vector spaces and some quotients takes us out of the category of manifolds. A category that admits certain families of colimits is said to be \emph{cocomplete}. We will mostly care about "small" colimits, where all involved cardinalities are at most those of the continuum, and we will often implicitly assume $(n+1)\text{Vect}$ consists of cocomplete linear $n$-categories. A functor preserving colimits is known as a \emph{cocontinuous} functor.

When working with general (not necessarily cocomplete) linear categories, we will typically want to cocomplete them, both for working with cleaner mathematical objects and for physical reasons (for instance adding "direct sums" by hand will be crucial for forming superpositions of fields with different boundary conditions). There are two main ways of doing so - \emph{free cocompletion} and \emph{Cauchy completions} - both of which embed the original category in a larger one, adding nonexistent colimits. The former is defined by embedding the linear $n$-category $C$ in $\mathcal{R}C$ through the \emph{Yoneda embedding}, denoted $\yen(\cdot)$, $\text{Hom}(\_,\cdot)$ or $R_\cdot$, which takes an object $c\in C^0$ to the $n$-representation $\yen(c)\coloneqq R_c\coloneqq\text{Hom}(\_,c)$. Explicitly, this $n$-representation assigns to another object $c'\in C^0$ the $n$-category $\text{Hom}(c',c)$, with 1-morphisms $f:c'\to c''$ in $C$ (that is, 1-morphisms $c''\to c'$ in $C^\text{op}$) acting by precomposition:

\begin{equation}
    \_\circ f:\text{Hom}(c'',c)\to \text{Hom}(c',c)
\end{equation}
and similarly for higher morphisms. As for the functoriality in $c$, this works similarly using poscompositions, obtaining functoriality in $C$ this time (as desired) instead of functoriality in $C^\text{op}$. The \emph{Yoneda lemma} states that this is an embedding, meaning it is an equivalence on Hom categories, but may not be surjective on isomorphism classes of objects in $\mathcal{R}C$. One can show that $\mathcal{R}C$ is the free cocompletion of $C$, in the sense that $\mathcal{R}C$ is cocomplete and any functor $F:C\to D$ into a cocomplete category $D$ determines a unique (up to isomorphism) cocontinuous functor $F^\text{ext}:\mathcal{R}C\to D$, and we will soon expand on how to obtain $F^\text{ext}$ explicitly from $F$. Recovering $F$ from $F^\text{ext}$ is easier: we just restrict to the image of $\yen$, known as the subcategory of \emph{representable functors} or \emph{representables}. Further, $F\mapsto F^\text{ext}$ is a bijection between functors $F:C\to D$ and cocontinuous functors $\mathcal{R}C\to D$.

Note that while $\yen$ itself is fully faithful (i.e. an embedding), replacing a category by its representation category is not an idempotent operation due to cardinality issues ($\mathcal{RR}C\ncong\mathcal{R}C$ in general), though $\mathcal{R}$ does satisfy a weaker notion of idempotency: namely (when working in the setting of 1-categories) it does define a \emph{lax idempotent 2-monad}, a notion we will not need in this text. Also, not every category is equivalent to one of the form $\mathcal{RC}$ for some $C$. These are two important ways in which $C\to\mathcal{R}C$ differs from the double dual of a finite dimensional vector space.

As for the notion of Cauchy completion, this more refined construction can be done in two equivalent ways. In the first approach, one begins with $\mathcal{R}C$ and restrict to the full subcategory on those representations which are finite direct sums of \emph{retracts} (also known as \emph{summands}) of representables, i.e. representations $R:C^\text{op}\to n\text{Vect}$ for which there is a representable $\yen(c)$ and another representation $R'$ s.t. $\yen(c)=R\oplus R'$. The second approach is to start with $C$ and freely split idempotent morphisms and freely add direct sums, an approach we will not take here. We will often denote the Cauchy completion of $C$ by $\mathcal{R}^\text{Cau}C$, emphasizing that it is a distinguished subcategory of $\mathcal{R}C$. Unlike $\_\to\mathcal{R}\_$, replacing a category by its Cauchy completion is quite harmless: it is an idempotent operation (i.e. $\mathcal{R}^\text{Cau}\mathcal{R}^\text{Cau}C\cong \mathcal{R}^\text{Cau}C$), it commutes with $\mathcal{C}\to\mathcal{C}^\text{op}$, it does not affect the representation category (at least in the case of 1-categories, $\mathcal{R}\mathcal{R}^\text{Cau}C\cong\mathcal{R}C$, which is the case we'll need) and one can recover a category from its representation category only up to Cauchy completion. This is a manifestation of $\mathcal{R}^\text{Cau}$'s "minimal" nature. Unlike the free cocompletion, the Cauchy completion only adds \emph{absolute} colimits, meaning those colimits preserved by \emph{any} functor.

\subsubsection{Composing profunctors using coends, and the definition of $n\text{prof}$}

The notation $C\tobar D$ and the comparison with matrix elements (as opposed to transformations) suggests that, like functors $C\to D$, $n$-profunctors may have a composition law of their own, taking $F:C\tobar D$ and $G:D\tobar E$ to a profunctor $G\circ F:C\tobar E$. Such an operation indeed exists, and should morally be a kind of "summation" or "tracing out" of the $D,D^\text{op}$ inputs, denoted:

\begin{equation}
    (G\circ F)(\_,\_)=\int^{d\in D^0}F(\_,d)\otimes G(d,\_).
\end{equation}
The above is a special case of a more general notion known as a \emph{coend}. In the 0-categorical case, it reduces to the familiar matrix composition formula:
\begin{equation}
    \langle e|(T'\circ T)|c\rangle=\langle e|T'|d\rangle\langle d|T|c\rangle.
\end{equation}
In the $n$-categorical case, this is known as an \emph{$n$-coend}, and may be defined for any $n$-functor $C\times D^\text{op}\times D\times E^\text{op}\to n\text{Vect}$ (not just ones of the form $F\times G$ for $F:C\tobar D,\ G:D\tobar E$), though the $C,E^\text{op}$ don't play an interesting role in the definition.

The $n=1$ case goes as follows. Let $P:C\times C^\text{op}\to\text{Vect}$ be a linear 1-functor. We define the 1-coend $\int^{c\in C^0} P(c,c)\in\text{Vect}^0$ as follows:
\begin{equation}
    \int^{c\in C^0} P(c,c)\coloneqq\left(\bigoplus_{c\in C^0} P(c,c)\right)/\bigoplus_{f:c\to c'}\text{Im}\left(P(f,c')-P(c,f)\right)
\end{equation}
where $P(f,c'):P(c,c')\to P(c',c')$ is extended here to a map $P(f,c'):\bigoplus_{c''}P(c'',c')\hookleftarrow$ by assigning the 0 vector to $c''\neq c$ summands, and similarly for $P(c,f)$. We shall see later how this arises physically, but for now let us analyze the special case where $P=G\otimes F$ for some $F:C^\text{op}\to\text{Vect},\ G:C\to \text{Vect}$. In that case, $\int^{c\in C^0}G(c)\otimes F(c)$ is constructed by first looking at the space spanned by all pairs $v\otimes v')$ for $v\in G(c),v'\in F(c)$ and $c\in C^0$, then identifying pairs of elements of the form $G(f)v\otimes v',\ v\otimes F(f)v'$ for $v\in G(c),\ v'\in F(c')$ and $f:c\to c'$, meaning we quotient by the minimal relation allowing us to "slide the linear action of $f$ from one side to the other".

2-coends should function similarly, following the philosophy of higher category theory - we start with the categorified analogue of a direct sum over $c$, then freely add 1-isomorphisms implementing the relation allowing us to slide the $f$ action from one side to the other, and then demand that these 1-isomorphisms satisfy certain natural coherence laws. 2-coends are treated in detail in the appendix. An important takeaway from the appendix is that like 1-coends, 2-coends can be defined very explicitly, so one can use them in practical computations.

The composition operation defined by (higher) coends is associative and we will soon see that it is unital as well, thus we can define an analogue of $n\text{Vect}$ defined in the same way except we use linear $(n-1)$-profunctors as 1-morphisms instead of linear $(n-1)$-functors. This profunctorial version of $n\text{Vect}$ is denoted by $n\text{Prof}$\footnote{$n\text{Prof}$ is commonly used for set-valued profunctors rather than linear ones, so a better notation might be $n\text{Bim}$ (short for bimodules) or $n\text{Mor}$ (short for Morita). We stick with $n\text{Prof}$ anyway, since we use the term "profunctoriality" quite often.}.

\subsubsection{The co-Yoneda lemma and (higher) left Kan extensions}\label{HigherKan}
As a final (important) note on cocontinuity and profunctoriality, there is a dual version of the Yoneda lemma known as the \emph{co-Yoneda lemma}, which asserts that:

\begin{equation}
    \int^{c'\in C^0} F(c')\otimes\yen(c)(c') \cong F(c)
\end{equation}
for any $F:C\to n\text{Vect}$ (where the $\cong$ stands for a certain canonical isomorphism that can and will often be replaced by $=$ by a slight abuse of notation), and more generally for profunctors $F:C\tobar D$:

\begin{equation}
    (F\circ\yen^C)(c,d)=\int^{c'\in C^0} F(c',d)\otimes\yen(c)(c') = F(c,d)
\end{equation}
where $\yen^C:C\tobar C$ is the \emph{Yoneda profunctor} $\yen^C(c,c')\coloneqq\yen(c)(c')$. This implies two important things. Firstly, $n\text{Prof}$ has identity 1-morphisms (which are the $\yen^C$s). Secondly, since (higher) coends are special kinds of colimits, we can explicitly extend any $n$-functor $F:C\to D$ into a cocomplete $D$ to a cocontinuous functor $F^\text{ext}:\mathcal{R}C\to D$ (as claimed before) by the formula:

\begin{equation}\label{coendextension}
    F^\text{ext}(R)\coloneqq\int^{c\in C^0} R(c)\otimes F(c)
\end{equation}
and this agrees with $F(c)$ (up to canonical isomorphism) when a representable $R=\yen(c)$ is inserted, so it agrees with the identification of $C$ as a subcategory of $\mathcal{R}C$, hence must be the explicit formula for the $F^\text{ext}$ we mentioned before. Applying the result to profunctors, we see that the following notions are equivalent:

\begin{enumerate}
    \item A linear profunctor $F:C\tobar D$
    \item A linear functor $F:C\to\mathcal{R}D$
    \item A linear cocontinuous functor $F^\text{ext}:\mathcal{R}C\to \mathcal{R}D$
\end{enumerate}
and this extends to an equivalence of the corresponding $n$-categories using the functoriality of (higher) coends in each of the two input (pro)functors, an equivalence known as a \emph{(higher) left Kan extension}\footnote{More generally, a left Kan extension of a functor $F:C\to D'$ along a functor $G:C\to C'$ is a functor $F!:C'\to D'$ together with a natural transformation $\eta:F\Rightarrow F!\circ G$ satisfying the following universal property: for any other $F':C'\to D',\ \eta':F\Rightarrow F'\circ G$, there is a unique $\sigma:F!\Rightarrow F'$ s.t. $\eta'=\sigma\circ\eta$. In our case, $C'$ is $\mathcal{R}C$, $D'$ is any cocomplete category (say $\mathcal{R}D$ for some $D$) $F!$ is the coend extension of $F:C\to D'$ to a cocontinuous functor $F^\text{ext}:\mathcal{R}C\to D'$ as defined in \ref{coendextension}, $G$ is the Yoneda embedding $\yen$ and $\eta$ has components $\eta_{b}:F(b)\to F^\text{ext}(\yen(b))$ given by the canonical isomorphism defining the coend extension. The universal property defining a left Kan extension implies that it is unique up to unique isomorphism, hence can be called \emph{the} left Kan extension. The higher categorical version is similarly defined, and one can check that the higher coend extension indeed satisfies the appropriate higher universal property.}. We will often omit the $\_^\text{ext}$ superscript.

\subsubsection{Bordism categories}
To formalize $k$-times-extended 4D TQFTs as functors $Z_{k+1}:\text{Bord}_{4,...,4-k-1}\to n\text{Vect}$, we should also describe the source category $\text{Bord}_{4,...,4-k-1}$ a bit more carefully. As with $n$Vect we once again have two conventions: "pinched" and "unpinched" cobordisms\footnote{To the author's knowledge these names are not standard in the literature. We use them anyway since they describe the two conventions most transparently in our view.}. For a more careful construction of the unpiched case, see \cite{GMTW09,Hai24}. Note that we always work in the PL setting, and treat 4-manifolds as identical when they are diffeomorphic (in a way that respects whatever boundary decomposition/extra data we have), while treating non-equal $n$-manifolds as distinct, following the standard philosophy of (higher) category theory.

In both cases the objects and 1-morphisms of each $k+1$-category are identical: the objects are closed $4-k-1$ manifolds and a 1-morphism between two such objects $S,S'$ is a \emph{$(4-k)$-cobordism} $M:S\to S'$, defined as a $(4-k)$-manifold $M$ with boundary together with a canonical diffeomorphism $\phi_M:\partial M\to S\uplus (-S')$. We denote the corresponding disjoint components of $M$'s boundary by $\partial_1 M,\partial_2 M$ and treat them as equal to $S,S'$ (respectively) when the choice of:

\begin{equation}
    \phi_M|_{\partial_1M}:\partial_1M\to S,\quad \phi_M|_{\partial_2M}:\partial_2M\to -S'
\end{equation}
is of lesser interest. The composition of 1-morphisms $M:S\to S',\ M': S'\to S''$ is then defined by attaching $\partial_2M$ to $\partial_1 M$ along the map $(\phi_{M'}|_{\partial_1 M'})^{-1}\circ (\phi_M|_{\partial_2 M})$\footnote{To fully formalize the gluing operations in the setting of smooth manifolds, the data contained in $\phi$ is not sufficient - one also has to specify a collar neighborhood of the boundary (see \cite{Hai24}), and so we implicitly assume that cobordisms come with this extra data when we are working with smooth manifolds. When working in the PL/combinatorial setting, an attaching map $\phi$ suffices (see \cite[Sec.~2.5]{Lan15}).}. Often, we will instead regard the cobordism $M$ as just a topological space with a partition of its boundary into $\partial M = S\uplus (-S')$ (without the extra $\phi$ data), in which case to compose it with another cobordism we would have to choose an isomorphism of the corresponding boundary components. For $k>0$ we also need to define 2-morphisms (and higher morphisms), and that's where the pinched and unpinched extensions differ.

\subsubsection{Cobordisms with corners ("unpinched extension")}\label{abstract corners}

\begin{figure}[H]
        \includegraphics[width=0.5\textwidth]{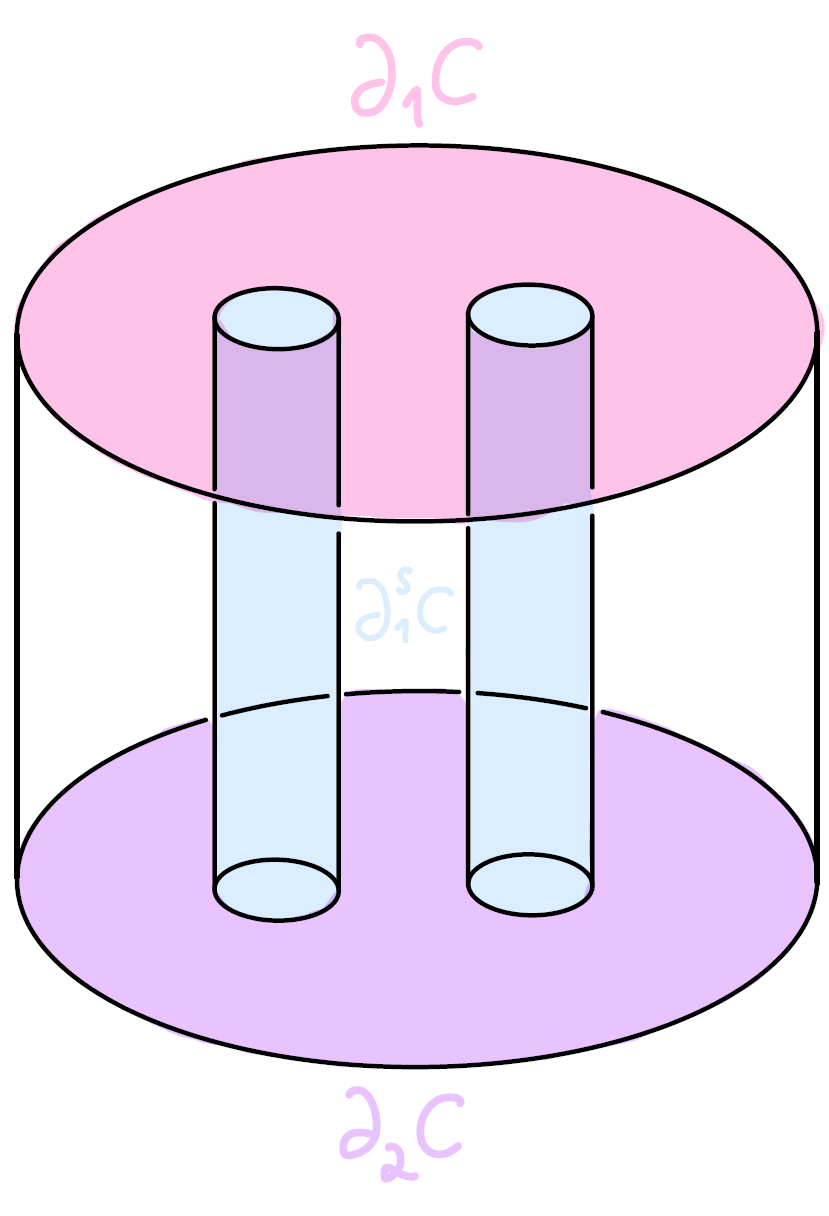}
        \centering{}\caption{Anatomy of a (3-)cobordism with corners. The 3-manifold $C$ is the bulk region in the figure, obtained by removing the two hollow sky-blue cylinders from the large solid cylinder along with their interior. The source $\partial_1 C$ and target $\partial_2 C$ of $C$ are highlighted in pink and purple (respectively), both of which are twice-punctured disks (also known as the "pair of pants" 2-cobordism). The interior/source side $\partial^s_1 C$ of $C$ is the pair of hollow cylinders highlighted in sky-blue, while the outer/target side $\partial^s_2C$ is the (unhighlighted) thick hollow cylinder encircling the sky-blue cylinders.}\label{cobanatomy}
\end{figure}

We define a 2-morphism $C: M\Rightarrow M':S\to S'$ in the \emph{unpinched cobordism $(k+1)$-category} (which we also refer to as \emph{cobordisms with corners}) as a $(4-k+1)$-manifold $C$ with a decomposition of its boundary into $(4-k)$-manifolds (which themselves have intersecting boundaries):

\begin{equation}
    \partial C = (\partial_1 C\uplus \partial_2 C)\cup (\partial_1^s C\uplus\partial_2^s C)
\end{equation}
together with the data of four orientation-preserving diffeomorphisms:

\begin{equation}
    \phi_1:\partial_1 C\to M,\quad\phi_2:\partial_2 C\to (-M')
\end{equation}

\begin{equation}
    \phi_1^s:\partial_1^s C\to S\times[1,2],\quad\phi_2^s:\partial_2^s C\to (-S')\times[1,2]
\end{equation}
s.t. $\partial_iC$ intersects $\partial_j^s C$ along $\phi^{-1}_j(\_\times\{i\})$, the $\phi_i$s agree with the $\phi_i^s$s where their domains intersect and the $\phi$s of $C$ agree with the attaching maps $\phi_M,\phi_{M'}$ of $M,M'$ wherever both can be applied\footnote{One should also demand that the various $\phi$s respect collar choices as well when the latter are relevant.}. The $\partial^s$s are referred to as the \emph{sides} of $C$. Figure \ref{cobanatomy} depicts an illustration of this definition. The higher morphisms are defined similarly, for instance a 3-morphism $W:C\to C'$ has $\partial_1W\cong C,\partial_2 W\cong C'$ and two "sides" $\partial_i^s W$ canonically diffeomorphic to the smeared boundaries $\partial_i C\times[1,2]$ s.t. all of the various $\phi$s respect each other.

Given 2-morphisms $C:M\Rightarrow M',\ C':M'\Rightarrow M''$ we define their vertical composition $C'\cdot C$ by attaching the target of $C$ to the source of $C'$ using the corresponding $\phi$s (in this case the relevant structure diffeomorphisms are the $\phi_2$ of $C$ and the $\phi_1$ of $C'$). Horizontal composition of 2-morphisms:

\begin{equation}
    C_1:M_1\Rightarrow M_2:S\to S',\quad C_2:M_3\Rightarrow M_4:S'\to S''
\end{equation}
is defined similarly by attaching $C_1$ to $C_2$ along the embedded copies of $S'\times[1,2]$ using the $\phi_2^s$ of $C_1$ and the $\phi_1^s$ of $C_2$\footnote{As well as the corresponding side collars that we are omitting}. Due to the fact that the $\phi_i^s$ respect the $\phi_{M_j}$ maps, we indeed get a cobordism:

\begin{equation}
    C_2\circ C_1:M_3\circ M_1\Rightarrow M_4\circ M_2.
\end{equation}

Similar operations can be defined for the higher morphisms.

\subsubsection{The pinched extension}

A 2-morphism $C:M\Rightarrow M':S\to S'$ in the \emph{pinched cobordism (k+1)-category} is defined similarly as a $(4-k+1)$-manifold, this time with a decomposition of its boundary into $(4-k)$-manifolds (with boundary):

\begin{equation}
    \partial C=\partial_1 C\cup \partial_2 C
\end{equation}
s.t. $\partial_1 C\cap\partial_2 C\cong S\uplus (-S')$, together with diffeomorphisms $\phi_1:\partial_1 C\to M$ and $\phi_2:\partial_2 C\to M'$ that respect the attaching maps $\phi_M,\phi_{M'}$. Figure \ref{pinchanatomy} illustrates the main difference from the cobordisms with corners case: the sides have been "pinched" from $S\times[0,1],S'\times[0,1]$ into $S,S'$. Higher morphisms are defined by further pinching, for example a 3-morphism $W:C\to C'$ has $\partial W\cong C\cup C'$ where the embeddings of $C,C'$ in $\partial W$ intresect along their boundary s.t. all of the various $\phi$s respect each other.

While pinched cobordisms can be composed vertically by attaching target to source as in the case of cobordisms with corners, their horizontal composition is a bit more subtle. We can't just glue pinched cobordisms along their "sides" (referred to as \emph{creases} here) since they are submanifolds of codimension $\geq 2$ hence the result will not even be a manifold. To circumvent that, note that every cobordism with corners $C:M\Rightarrow M':S\to S'$ can be seen as a pinched cobordism $C:M\circ( S\times[1,2])\Rightarrow (S'\times[1,2])\circ M'$\footnote{with slight abuse of notation since $M,M',S\times[1,2],S'\times[1,2]$ are not submanifolds of $C$ but rather embedded canonically using the $\phi$s.} or equivalently (under a diffeomorphism defined using the collars) as a pinched cobordism $C:M\Rightarrow M'$. We refer to this change of perspective as \emph{pinching}. Conversely, every pinched cobordism $C:M\Rightarrow M':S\to S'$ can be turned into a cobordism with corners by harmlessly splitting $M$ into $(S\times[1,2])\circ M$ and $M'$ into $M'\circ(S'\times[1,2])$ using a pair of diffeomorphisms\footnote{This can be done canonically using the collar neighborhoods mentioned before, and secretly corresponds to a unitor application.}, and we refer to this operation as \emph{unpinching}. The two operations clearly invert each other (provided we picks compatible diffeomorpisms). We can then use the horizontal composition from the case of cobordisms with corners to define the horizontal composition of pinched cobordisms. An analogous idea works for the higher morphisms.

Alternatively to the above definition of horizontal composition, we may instead stitch two pinched cobordisms along their creases then add thickening cylinders on the source and target of the combined cobordism, smoothing out the pinch by this thickening. This works particularly nicely for combinatorial/PL manifolds, and may be more convenient at times.

\subsection{A note on diffeomorphism invariant theories and a general philosophy for their quantization}

In this paper we consider a pair of descriptions for a very general class of theories that are expected encompass all fully local 4D QFTs with (non-anomalous) diffeomorphism invariance and finite path integrals on all 4-manifolds. It is thus worth to first step back and discuss some general features of the quantization of such background independent theories. Consider then a classical theory with fields denoted by $\phi$ and action ($\text{Diff}$-invariant) action $S$ defines on oriented 4-manifolds without an a priori choice of geometry, and suppose we can define a true path integral measure $\mathcal{D}\phi$ on the space $\mathcal{C}_M$ of classical fields on a manifold $M$ that is invariant under diffeomorphisms.

A naive approach to quantizing such a theory would be to define the Hilbert space of a 3-manifold to be some version of $\mathbb{C}[\mathcal{C}_M]$, say complex distributions on $\mathcal{C}_M$ w.r.t to $\mathcal{D}\phi$, which would be spanned (in an appropriate sense) by delta distributions $\left\{\delta_{\phi}\right\}_{\phi\in\mathcal{C}_M}$, or in more traditional notation $\left\{|\phi\rangle\right\}_{\phi\in\mathcal{C}_M}$, with time evolution along a 4-cobrodism $C:M\to M'$ governed by the collection of amplitudes $\left\{\langle\phi'|U(C)|\phi\rangle\coloneqq\int[\mathcal{D}\Phi]^{\phi'}_\phi e^{\alpha S[\phi]}\right\}^{\phi'\in\mathcal{C}_{M'}}_{\phi\in\mathcal{C}_M}$ for $\alpha =i$ or $\alpha=-1$, and observables computed by weighing $e^{\alpha S}$ by functions of field values on certain submanifolds of $C$ or allowing certain specified singularities along some submanifolds of $C$, and we consider only operators respecting the diffeomorphism symmetry. Denote by $\mathcal{H}^\text{naive}(M)$ the corresponidng Hilbert space assigned to $M$. There is, however, a fundamental problem with such a naive approach. Consider an isotopy $u:M\times[0,1]\to M$, then this induces an action $u_*:\mathcal{C}_M\to\mathcal{C}_M$ by acting with $u_1$, and for each $\phi\in\mathcal{C}_M$ we can consider the state $|\phi\rangle-|u_*\phi\rangle$, which is almost always a nonzero state. Notice then that any path integral (with or without operator insertions) on a 4-cobordism $C$ with $|\phi\rangle$ on one of its boundary components evaluates to the same number as that same path integral with $|u_*\phi\rangle$ on that same boundary component, since isotopies can be extended to a diffeomorphism of the entire $C$ (and even absorbed into a small collar of the boundary component). Thus, $|\phi\rangle-|u_*\phi\rangle$ is a \emph{null state}, in the sense that its time evolution and all of its correlation functions vanish. This is a pathological object which is quite unphysical and in general we want to get rid of such states.

There are two main ways to circumvent the above complication, and truly this is a general issue of gauge symmetries, not just diffeomorphisms. Denote by $\mathcal{O}_u:\mathcal{H}^\text{naive}(M)\to\mathcal{H}^\text{naive}(M)$ the linearization of $u_*$'s action, i.e. the unitary action of diffeomorphisms on the Hilbert space, and let $\text{Diff}_0(M)$ be the connected component of the identity in $\text{Diff}(M)$, i.e. the group of isotopies $M\to M$. The two main solutions consist of replacing $\mathcal{H}^\text{naive}(M)$ by:

\begin{enumerate}
    \item The space of \emph{invariants} $\mathcal{H}^\text{inv}(M)\coloneqq\bigcap_{u\in\text{Diff}_0(M)}\ker\left(I-\mathcal{O}_u\right)$.
    \item The space of \emph{coinvariants} $\mathcal{H}^\text{coinv}(M)\coloneqq\mathcal{H}^\text{naive}(M)/\bigoplus_{u\in\text{Diff}_0(M)}\text{Im}\left(I-\mathcal{O}_u\right)$.
\end{enumerate}
The first one is a space of gauge representatives, or in other words a kind of canonical gauge fix. The second is the space of gauge orbits, hence manifestly gauge invariant. The combinatorial and membrane-net constructions should be understood as the very general manifestation of each of those solutions (respectively), with the former picking a representative out of a space that keeps track of geometries via canonical projections, while the latter simply works from the start with isotopy equivalence classes. We urge the physically-oriented reader to keep both of those in mind as they read this paper, since this is the fundamental idea that everything was based on.

\subsection{The 1-functor: state spaces and propagators (from 2nd paper)}\label{1-func}

We now turn to showing that the Douglas-Reutter invariant without defects extends to a TQFT in the sense of Atiyah - that is, we should assign vector spaces $\mathcal{H}(M)$ to closed 3-manifolds and assign linear maps $U(C):\mathcal{H}(\partial_1C)\to\mathcal{H}(\partial_2C)$ to 4-dimensional cobordisms $C:\partial_1C\to\partial_2C$ s.t. $U(C)$ for a closed manifold is a map $\mathbb{C}\to\mathbb{C}$ whose single matrix element is the Douglas-Reutter invariant. Our main idea will be to construct a (non-topological) QFT from the categorical data, then separate the data in that QFT into a "geometric sector" and a "topological sector", and finally show that they can be explicitly decoupled.

The procedure itself is an application of standard TQFT arguments to a new setting: in the known setting of gauge theory \cite{DW90} the procedure reduces to demanding the flatness of the connection using Gauss law constraints then carefully omitting anomalous representations, and a more general scheme was sketched in \cite{Walker06,Walker21}. Morally, what we do here is take one of the two approaches to quantizing a gauge theory - we first quantize a (lattice-like) theory with "gauge redundancy", then apply constraints at the quantum level that impose "gauge invariance" (reducing the theory to a small invariant subspace from the original large space of states), which in particular also turns the theory into a topological one (like the gauging in \cite{DW90,Kit03,LW05} and similar models). In the section on membrane-nets we will follow the opposite approach, first introducing the local constraints and then quantizing\footnote{Though unlike more standard cases, the gauge constraints involve superpositions of classical fields, so we will actually have to work with formal superpositions even at the "classical" level. The main difference is that we are taking a natural quotient rather than restricting to a subspace}.

\subsubsection{Defining the QFT}\label{defining the QFT}

Let $M$ be a closed (ordered, oriented) combinatorial 3-manifold. Recall that we use $\Gamma$ to denote $\mathcal{C}$-states on $M$ (which we sometimes call partial states), $M^i$ to denote the set of $j$-simplices in $M$, $o$ to denote the order on $M^0$, $\epsilon_o(\kappa)$ to denote the relative sign between the orientations induced on a $j$-simplex $\kappa$ by $o$ and by the orientation of $M$, and finally $V^\pm(\Gamma,\kappa)$ to denote the spaces of associators on a 3-simplex $\kappa$ for a given $\mathcal{C}$-state $\Gamma$ on $M$ (in other words the space of ways to complete the local partial state on $\partial\kappa$ to a full state on $\kappa$). When we want to separate the combinatorial structure from the topology in the notation, we will mention both $M$ (as a topological space) and the combinatorial structure $\Delta$ (useful for when we want to vary $\Delta$ for a fixed $M$). "combinatorial structure" and "triangulation" will implicitly refer from now on to both a choice of triangulation and a choice of order $o$ on the vertices. We can then define the vector space of "lattice states":
\begin{equation}
H(M)\coloneqq\bigoplus_{\Gamma} H(M,\Gamma)\coloneqq\bigoplus_{\Gamma}\bigotimes_{\kappa\in M^3}V^{\epsilon_o(\kappa)}(\Gamma,\kappa).
\end{equation}
$H(M)$ is canonically dual to the space associated to the orientation reverse $H(\overline{M})$ using the pairing $\bigoplus_\Gamma\bigotimes_\kappa\langle\cdot,\cdot\rangle_{\Gamma,\kappa}$\footnote{which is \textbf{not} the pairing Douglas and Reutter use for state sums with boundary, but rather the pairing appearing in the path integral construction for closed 4-manifolds that we presented earlier.}. Note that $H(M)$ is sensitive to changes in $M$'s combinatorial structure so we can't naively set $\mathcal{H}(M)=H(M)$, and while the pairing is non-degenerate it is not necessarily positive definite, so we refrain from calling $H(M)$ a "Hilbert" space.

To an (ordered oriented) combinatorial 4-cobordism $C:\partial_1C\to\partial_2C$ we can assign a linear map $\tilde{U}(C):H(\partial_1C)\to H(\partial_2C)$ (where we use the induced order, orientation and combinatorial structure on $\partial_iC$) which we define by describing its matrix elements $\langle b_2|\tilde{U}(C)|b_1\rangle$\footnote{where $\langle b_2|$ is the dual of $|b_2\rangle$ w.r.t the non-degenerate pairing $\langle\cdot,\cdot\rangle$ mentioned before.}, defined on each summand in $H$'s definition (indexed by $\Gamma|_{\partial C}$) as follows:

\begin{enumerate}
    \item Fix summands $H(\partial_iC, \Gamma_i)$ corresponding to partial states $\Gamma_i$ on $\partial_iC$. These summands decompose as tensor products $\bigotimes_{\kappa\in (\partial_iC)^3} V^{\epsilon_o(\kappa)}(\kappa,\Gamma_i)$
    \item The summands $H(\partial_iC, \Gamma_i)$ are spanned by the elements of the form $|b_i\rangle=\bigotimes_{\kappa\in (\partial_iC)^3}|b_{i,\kappa}\rangle\in H(\partial_iC,\Gamma_i)$ (where $|b_{i,\kappa}\rangle\in V^{\epsilon_o(\kappa)}(\kappa,\Gamma_i)$ may vary over some orthonormal basis of the 3-simplex spaces) which correspond to complete/classical states of the boundary 3-manifolds $\partial_i C$.
    \item To define $\langle b_2|U(C)|b_1\rangle$, compute the path integral on $C$ as for closed 4-manifolds except we fix labels on $\partial_iC$ to be $\Gamma_i,\ |b_i\rangle$ and take the square root of the $\phi$ weights of boundary simplices:
        \begin{equation}
            \langle b_2|U(C)|b_1\rangle\coloneqq\sum_{\Gamma\text{ s.t. }\Gamma|_{\partial_iC}=\Gamma_i}
                \biggl[
                  \prod_{v\notin(\partial C)^0}\phi\bigl(\mathcal{C}\bigr)\,
                  \prod_{e\notin(\partial C)^1}\phi\bigl(\Gamma(e)\bigr)\,
                  \prod_{s\notin(\partial C)^2}\phi\bigl(\Gamma(s)\bigr)
                \biggr]
                \tilde{Z}_\Gamma
        \end{equation}
        \begin{equation}\label{sqrt version}
            \tilde{Z}^{\frac12\frac12}_\Gamma \coloneqq \sqrt{
            \prod_{v\in(\partial C)^0}\phi\bigl(\mathcal{C}\bigr)\,
            \prod_{e\in(\partial C)^1}\phi\bigl(\Gamma(e)\bigr)\,
            \prod_{s\in(\partial C)^2}\phi\bigl(\Gamma(s)\bigr)}
            \prod_{\mu\in C^4}z(\Gamma,\mu)(\cup_{\Gamma|_{C\backslash\partial C}}(1)\otimes|b_1\rangle\otimes|b_2\rangle)
        \end{equation}
\end{enumerate}

One can think of the terms in the square root as (exponents of) boundary terms in the action, or just as part of the (exponent of the) usual bulk action with the square root being an artifact of the lattice approximation near the boundary (essentially halving the action of the boundary simplices since they only affect "half a spacetime portion" compared to the interior ones). Due to the local nature of the proof for the invariance of the path integral for closed 4-manifolds (see \cite{ReischI} or \cite{DR18}), we see that an important generalization immediately follows for the 4-manifold with boundary case: $\tilde{U}(C)$ is sensitive to the combinatorial structure of the boundaries $\partial_iC$ but not to the combinatorial structure of the interior $C\backslash\partial C$. By construction, $H,\tilde{U}$ also behave appropriately under composition of cobordisms:

\begin{equation}\label{combinatorial 1-functoriality}
     \tilde{U}(C\circ C')=\tilde{U}(C)\circ\tilde{U}(C')
\end{equation}
and disjoint unions:

\begin{equation}
    H(M\uplus M')=H(M)\otimes H(M'),\quad \tilde{U}(C\uplus C')=\tilde{U}(C)\otimes\tilde{U}(C').
\end{equation}
The $(H,\tilde{U})$ collections thus define the state spaces and time evolution operators (respectively) of a geometry-sensitive QFT\footnote{Or in fancier terms a 1-functor $\text{Bord}^\text{comb}_{4,3}\to\text{Vect}$, where $\text{Bord}^\text{comb}_{4,3}$ is the category of 4-cobordisms between 3-manifolds with combinatorial structure.}.
Note that the square root in \ref{sqrt version} is crucial for \ref{combinatorial 1-functoriality} to hold, since we get boundary terms from both $\tilde{U}(C),\tilde{U}(C')$ and their combined power has to sum to 1 for them to become bulk terms in $\tilde{U}(C\circ C')$. However, we could've also used different powers for the source and target:

\begin{equation}\label{general version}
\begin{split}
            \tilde{Z}^{\alpha\beta}_\Gamma \coloneqq \left(
            \prod_{v\in(\partial_1 C)^0}\phi\bigl(\mathcal{C}\bigr)\,
            \prod_{e\in(\partial_1 C)^1}\phi\bigl(\Gamma(e)\bigr)\,
            \prod_{s\in(\partial_1 C)^2}\phi\bigl(\Gamma(s)\bigr)\right)^\alpha\ \times\\
            \left(
            \prod_{v\in(\partial_2 C)^0}\phi\bigl(\mathcal{C}\bigr)\,
            \prod_{e\in(\partial_2 C)^1}\phi\bigl(\Gamma(e)\bigr)\,
            \prod_{s\in(\partial_2 C)^2}\phi\bigl(\Gamma(s)\bigr)\right)^\beta\ \times\\
            \prod_{\mu\in C^4}z(\Gamma,\mu)\left(\cup_{\Gamma|_{C\backslash\partial C}}(1)\otimes|b_1\rangle\otimes|b_2\rangle\right)
\end{split}
\end{equation}
so long as $\alpha+\beta=1$, defining an equivalent theory up to a (re)normalization of states in the state spaces. In practical calculations, we will work with $\alpha=0,\ \beta=1$. We will sometimes refer to the above as the \emph{normalized 10j action}, as in \cite{DR18}.
\\
\\
\textbf{Remark: pinched cobordisms}

We will also need the notion of a \emph{pinched cobordism} between (triangulated) 3-manifolds $M_1,M_2$, which is a 4-manifold $C$ with boundary $\partial_1C\cup_{\partial_\text{pinch}}\partial_2C$ for some $\partial_\text{pinch}C\subseteq\partial_iC\subseteq C$ (in other words, we allow $\partial_1C$ and $\partial_2C$ to share a subcomplex). Even more generally, $C$ could be a partial gluing of a 4-manifold $C_\text{4}$ to a (triangulated) 3-manifold $M$ along some gluing region $M_\text{glue}\subseteq M$, so that $C:M\to\left(\partial C_0\cup_{M_\text{glue}} M\right)\backslash \text{interior}\left(M_\text{glue}\right)$. As a particular example, $C_0$ could be a single pentachoron implementing a Pachner move on $M$, in which case $M_\text{glue}$ is the collection of input tetrahedra of the Pachner move and $\partial C_0\backslash\text{interior}\left(M_\text{glue}\right)$ is the output tetrahedra of the Pachner move, and both tetrahedra collections share the (2D) subcomplex $\partial M_\text{glue}$, and the $\partial_i C$ share both this (2D) subcomplex as well as the (closure of the) subomplex $M\backslash M_\text{glue}$. In this more general setting, we can still define the state sum given a pair of states on the $\partial_iC$ which agree along their shared subcomplex, which we define by the same formulae except simplices on the shared subcomplex contribute no $\phi$ weights.

\subsubsection{Decoupling geometry and topology}\label{decoupling}
The next goal should be to get rid of the boundary triangulations. To achieve this, we will separate the data in the triangulation-sensitive QFT $(H,\tilde{U})$ into a "pure geometry" part and a "pure topology" part, beginning with the former\footnote{In this specific case, "geometry" means combinatorial structure. However, the exact same argument works for extracting a TQFT from any QFT whose path integral depends only on the boundary geometry, for any notion of geometry.}.

Fix a closed oriented 3-manifold $M$ (without a combinatorial structure). For every pair of ordered combinatorial structures $\Delta_1,\Delta_2$ on $M$ denote by $I_M(\Delta_1,\Delta_2)$ the (ordered oriented) combinatorial 4-cobordism between combinatorial manifolds $(M,\Delta_1)\to(M,\Delta_2)$ whose underlying topology is that of a cylinder $I_M\coloneqq M\times[0,1]$ and whose combinatorial structure restricts to $\Delta_1,\Delta_2$ on $\partial_i I_M\coloneqq M\times\{i-1\}$ respectively, with an arbitrary combinatorial structure on the interior\footnote{Such a cylinder must exist by Pachner's theorem (\cite{Pac90,Pac91,Casali95}) - we can always thicken a manifold into an identity cobordism with the same triangulation on both source and target (we show an explicit construction for this part in the next section, corresponding to the product of the to-be-defined $\berkanan_v$ operators), then we continue the thickening from the target 3-manifold by attaching 4-simplices corresponding to the Pachner moves that interpolate between $\Delta$ and $\Delta'$.}. For each such $\Delta_1,\Delta_2$ pair we can then define the map:

\begin{equation}
    \tilde{U}_{\Delta_2\Delta_1}\coloneqq\tilde{U}(I_M(\Delta_1,\Delta_2)):H(M,\Delta_1)\to H(M,\Delta_2)
\end{equation}
which depends only on $\Delta,\Delta'$ and not on the arbitrary choice of combinatorial structure in the interior of $I_M$.

Note that if $(H,\tilde{U})$ defined an honest TQFT then all of the $H(M,\Delta)$ spaces were identical for fixed $M$, and all the $\tilde{U}(\Delta_1,\Delta_2)$ time-evolution operators were the identity operator\footnote{Or possibly a projector, depending on the convention, though this more general case doesn't actually add anything as we'll soon see - the kernel of the projector would consist of states that are killed by all time evolution operator, hence are unphysical}. Further, given a 4-cobordism $C:\partial_1C\to\partial C_2$ and a pair of combinatorial structures $\Delta_i,\Delta_i'$ on its boundaries $\partial_i C$ we see that the time evolution operator $\tilde{U}(C_{\Delta_1\Delta_2})$ assigned to the $\Delta_i$ triangulations of $\partial_iC$ is related to the time evolution operator $\tilde{U}(C_{\Delta'_1\Delta'_2})$ assigned to the $\Delta'_i$ triangulations by postcomposing and precomposing $\tilde{U}(C_{\Delta_1\Delta_2})$ with the cylinder maps $\tilde{U}_{\Delta'_2\Delta_2},\tilde{U}_{\Delta_1\Delta_1'}$ to obtain $\tilde{U}(C_{\Delta'_1\Delta'_2})$:

\begin{equation} \label{Geotop}
    \tilde{U}(C_{\Delta'_1\Delta'_2})=\tilde{U}_{\Delta'_2\Delta_2}\circ\tilde{U}(C_{\Delta_1\Delta_2})\circ\tilde{U}_{\Delta_1\Delta'_1}
\end{equation}
and similarly in the other direction, where we used the fact that attaching a cylinder to a boundary doesn't change the topology. Thus, all of the geometry dependence is captured by the $\tilde{U}_{\Delta_2\Delta_1}$ operators and they don't interact with any kind of topological information by themselves.

Since the path integral depends only on the combinatorial structure of the boundaries and the composition of cylinders is a cylinder, the $\tilde{U}_{\Delta_2\Delta_1}$ operators satisfy:

\begin{equation}
    \tilde{U}_{\Delta_3\Delta_2}\circ \tilde{U}_{\Delta_2\Delta_1} = \tilde{U}_{\Delta_3\Delta_1}
\end{equation}
and in particular we see that every $\tilde{U}_{\Delta\Delta}$ is a projector onto $H_\Delta\coloneqq\text{Im}\tilde{U}_{\Delta\Delta}$. Further, by applying equation \ref{Geotop} for an arbitrary cobordism $C$ with boundary triangulations $\Delta_i$, we find that $\tilde{U}(C)$ is entirely supported on $H_{\Delta_1}$ and its image lies entirely in $H_{\Delta_2}$ since:

\begin{equation}
    \tilde{U}(C)=\tilde{U}(C)\circ\tilde{U}_{\Delta_1\Delta_1}=\tilde{U}_{\Delta_2\Delta_2}\circ\tilde{U}(C).
\end{equation}
Thus, we can restrict the domain and range of the $\tilde{U}$s to the $H_\Delta$s in a well defined way without losing any information regarding the "topological part" of the theory: states orthogonal to those in $H_\Delta(M)$ lie in the kernel of $\tilde{U}(C)$ for \emph{any} $C:M\to M'$ (so they are annihilated by any kind of time evolution hence are unphysical) and are orthogonal to \emph{all} states in the image of $\tilde{U}(C')$ for \emph{any} $C:M'\to M$ (so time evolution can't result in such a state). Finally, as a special case of \ref{Geotop} we see that:

\begin{equation}
    \tilde{U}_{\Delta_2\Delta_1}\circ \tilde{U}_{\Delta_1\Delta_2} = \tilde{U}_{\Delta_2\Delta_2} \quad \tilde{U}_{\Delta_1\Delta_2}\circ \tilde{U}_{\Delta_2\Delta_1} = \tilde{U}_{\Delta_1\Delta_1}
\end{equation}
so when we restrict the domain and range of the $\tilde{U}$s to the $H_\Delta$ subspaces, the maps:

\begin{equation}
    \tilde{U}_{\Delta_2\Delta_1}:H_{\Delta_1}\to H_{\Delta_2}
\end{equation}
become canonical isomorphisms that interpolate between the spaces associated with the projectors $\tilde{U}_{\Delta\Delta}$ and invert each other, hence restricting to the $H_\Delta$s gets rid of all the geometry dependence and preserves all of the topology dependence - the choice of $\Delta$ is entirely superficial, utilized only for obtaining an explicit presentation of the physical/invariant space of states. More formally, if we define $\mathcal{H}(M)\coloneqq\text{Im}\tilde{U}(I_M(\Delta,\Delta))\subseteq H(M,\Delta)$ (for arbitrary $\Delta$ on every $M$) and define $U(C)\coloneqq\tilde{U}(C)|_{\mathcal{H}(M)}$ then we just found that:

\[\text{$(\mathcal{H},U)$ furnishes a TQFT in the sense of Atiyah.}\]
\\
\\
\textbf{Remark: $U$ of a pinched cobordism}

Note that given a pinched cobordism $C$ (in the most general sense mentioned in the previous remark on pinched cobordisms), we can define the $U(C):\mathcal{H}(\partial_1C)\to\mathcal{H}(\partial_2C)$ maps using the corresponding state sum, which still satisfy $U(C'\cdot C)=U(C')\cdot U(C)$.

\subsubsection{Digression: flat connection on the moduli space of geometries}
Note that this approach gives us a family of "realizations" of the state spaces that is parametrized by the choice of geometry, and the $\tilde{U}_{\Delta_2\Delta_1}$s let us move between these spaces such that if we start at some $\Delta_1$ then move between different $H_{\Delta\_i}$ in an arbitrary "loop":

\begin{equation}
    H_{\Delta_1}\xrightarrow{\tilde{U}_{\Delta_2\Delta_1}} H_{\Delta_2}\xrightarrow{\tilde{U}_{\Delta_3\Delta_2}}\cdots\xrightarrow{\tilde{U}_{\Delta_n\Delta_{n-1}}} H_{\Delta_n}\xrightarrow{\tilde{U}_{\Delta_1\Delta_{n}}}H_{\Delta_1}
\end{equation}
we always get the identity map. This structure is very reminiscent of the flat connection on the moduli space of conformal structures on a surface induced by Chern-Simons theory on its boundary \cite{Wit89}, and the above argument indeed generalizes to that case (where "geometry" will now mean conformal structure instead of combinatorial structure). More mathematically, we can think of the collection of $H_\Delta$s as the objects of a category whose morphisms are the $\tilde{U}_{\Delta_2\Delta_1}$ and this category can be thought of as the fundamental groupoid of some simply connected space, or more strongly as a "contractible space of choices" (when we think of this as an $\infty$-groupoid) that we can safely ignore when by moving from the QFT to the TQFT using the $H_{\Delta}\to\mathcal{H}$ restrictions.

\subsection{Membrane-nets: a summary from paper II}

The TQFTs described in \ref{1-func} using a combinatorial, lattice QFT-like construction admit a continuum description using the (skein-theoretic) notion of \emph{membrane-nets}. We review the components of this description at the Atiyah-Segal (1-categorical) level in this section, and will expand on this description as we extend the theory down from 4-,3-manifolds to 2-,1-manifolds, introducing new components that show up at these lower dimensional (correspondingly, higher categorical) levels.

\subsubsection{The space of membrane-nets}

The $\mathcal{H}$ spaces admit a skein-theoretic description which is manifestly triangulation independent, constructed without the help of a combinatorial "scaffolding" from the very beginning. The resulting space can be seen as an analog of Levin and Wen's "string-nets", one dimension higher - instead of webs on surfaces related by local relations in disks, this space is defined using "foams" on 3-manifolds related by local relation in balls, which we refer to as \emph{membrane-nets}. A similar space can also be defined on 4-manifolds given a braiding on the input 2-category $\mathcal{C}$ (or equivalently a second compatible monoidal structure), which should yield many interesting invariants related to skein lasagna modules that we postpone to future work.

Let $M$ be a closed 3-manifold. We define the \emph{space of membrane nets} on $M$ as the quotient:

\begin{equation}
    \mathcal{H}^\text{mem}(M)\coloneqq H^\text{mem}(M)/D(M)
\end{equation}
where $H^\text{mem}(M),D(M)$ are defined as follows:

\begin{itemize}
    \item The (infinite dimensional) vector space $H^\text{mem}(M)$ is defined as the set of formal linear combinations of elements of $\text{Foam}(M)$\footnote{Another good notation for $H^\text{mem}(M)$ would be $\mathbb{C}[\text{Foam}(M)]$, the free span on $\text{Foam}(M)$.}, where the latter is the set of oriented dual cell decompositions of $M$ with sheets labeled by simple objects of $\mathcal{C}$, edges labeled by 1-morphisms and vertices labeled by 2-morphisms subject to certain conditions coming from $\mathcal{C}$'s 2-categorical structure, with higher dual cells playing no role (and will often not be included as part of the available data). The 2-morphism vertices come with closed neighborhoods and canonical homeomorphisms of those neighborhoods into the closed cube, generic in the sense that the homeomorphisms take the region around a 2-morphism vertex to generic diagrams as defined in \cite{BMS24}. The 1-,2-morphism labels are then required to match the sources and targets determined by those progressive diagrams. We also demand that every point in the interior of the lines and surfaces has a neighborhood homeomorphic to a 3-cube taking the foam in that neighborhood to a generic diagram representing an identity 2-morphism in the case of lines or an identity 2-morphism of an identity 1-morphism in the case of surfaces. These condition ensure that every ball in $M$ whose boundary intersects a foam generically has a homeomorphism with the unit cube defining a 2-morphism in $\mathcal{C}$ by evaluating a corresponding generic diagram. We will often soften the condition of being dual to a cell decomposition to allow for arbitrary decorated stratifications (again caring only about 0D,1D and 2D components), so long as the result restricts to a diagram of $\mathcal{C}$ in every 3-ball.
    \item The (infinite dimensional) subspace $D(M)\subseteq H^\text{mem}(M)$ is defined as the direct sum $\bigoplus_d D(d)$ over cube embeddings $d:D^3\to M$, where $D(d)$ is defined as the set of linear combinations $c_1\psi_1+\cdots+c_N\psi_n$ of foams $\psi_i$ s.t. the all the $\psi_i$ agree outside the interior of $\text{Im}(d)$, the pullbacks $d^{-1}(\psi_i)$ define generic diagrams, and the evaluations of those diagrams (denoted $\text{ev}_d(\psi_i)$) satisfy $\sum_ic_i\text{ev}_d(\psi_i)=0$. In essence, the space $D(d)$ was defined s.t. the quotient by it identifies (superpositions of) foams that differ by isotopies and local relations coming from equations among 2-morphisms in $\mathcal{C}$\footnote{Those local relations are a higher dimensional analog of skein relations on knots such as those obeyed by Wilson lines Chern-Simons theory (defining the Jones polynomial), where in that case "skein relations" refers to those coming from a ribbon category using Shum's theorem \cite{Shu94} (of which there are infinitely many), rather than the use of the term in the context of knot polynomials (where a single (often qaudratic) skein relation is chosen such that it implies all of the other relations coming from the ribbon category).}.
\end{itemize}
We will call the elements of $D(M)$ \emph{fabric relations} or \emph{surface skein relations} and may sometimes call the space $\mathcal{H}^\text{mem}(M)$ the \emph{surface skein module} or the \emph{fabric module} assigned to $M$. The former space's elements should be thought of as kinds of gauge transformations. The latter space's elements will individually be referred to as membrane-nets, surface skeins or fabrics, and we should think of them as huge equivalence classes of (superpositions of) foams.

As an example for the kind of manipulations that the $D(M)$ quotient allows us to do, suppose we begin with the membrane-net represented by a foam that locally looks like:

\begin{equation}
    \mempty
\end{equation}
and suppose we draw a ball around one of the 2-morphism vertices, say:

\begin{equation}
    \memball.
\end{equation}
We can now interpret the interior of the ball as a 2-morphism in $\mathcal{C}$ between the 1-morphism diagrams on the ball's "southern" and "northern" hemispheres, and suppose the corresponding Hom space is two dimensional, then for every other pair of diagrams (say those shown in \ref{lineardependence}) in the same Hom space we can find some $\alpha,\beta,\gamma\in\mathbb{C}$ for which:

\begin{equation}\label{lineardependence}
    \alpha\ballone=\beta\balltwo+\gamma\ballthree
\end{equation}
and then the $D(M)$ quotient enforces:

\begin{equation}
     \alpha\memball = \beta\memballone + \gamma\memballtwo.
\end{equation}
We can thus perform such local surgeries on foams, allowing us to decompose complicated foams into a superposition of simpler ones. This is the essence of \emph{skein theory}, a collection of ideas and concepts that inspired the above construction. The physically-oriented reader might recognize this kind of argument from \cite{Wit89}.

In passing from $\mathcal{H}(M)$ to $\mathcal{H}^\text{mem}(M)$ we gain manifest topological invariance, but lose manifest finiteness. The goal of this section is to show that the two are canonically isomorphic (i.e. $\mathcal{H}(M)\cong\mathcal{H}^\text{mem}(M)$ in a way independent of the specific realization of $\mathcal{H}(M)$), and use the proof technique to construct a tensor network description of our TQFT, which we expect to provide a wide variety of quantum error correcting codes. The isomorphism between the two spaces will turn out to be the natural one, described explicitly as follows:

\begin{itemize}
    \item Begin with a state $|\psi\rangle\in\mathcal{H}(M)$.
    \item Pick a triangulation $\Delta$ on $M$, realizing $\mathcal{H}(M)$ as a subspace of $H(M,\Delta)$.
    \item Express $|\psi\rangle$ as a linear combination of states $c_1|\psi_1\rangle+\cdots+c_n|\psi_n\rangle$ each of which corresponds to a specific partial/$\mathcal{C}$-state on $(M,\Delta)$ (corresponding to the summands we used for defining $H(M,\Delta)$).
    \item For each $|\psi_i\rangle$, pick a foam whose underlying cell decomposition is Poincare-dual to $\Delta$ and whose labels are such that the label on a cell agrees with the label on the simplex it is dual to. Pass to the membrane-net equivalence class $\psi_i$ that this foam belongs to.
    \item The image of $|\psi\rangle$ under the $\mathcal{H}(M)\to\mathcal{H}^\text{mem}(M)$ isomorphism is defined to be (the equivalence class of) $c_1\psi_1+\cdots+c_n\psi_n$.
\end{itemize}

The above defines a map $\pi_\Delta:H(M,\Delta)\to\mathcal{H}^\text{mem}(M)$ for each $\Delta$ which we claim descends to an isomorphism $\pi_\Delta|_{\text{Im}U_{\Delta\Delta}}:\mathcal{H}(M)\xrightarrow{\cong}\mathcal{H}^\text{mem}(M)$, but even once we verify that these maps are indeed isomorphisms, a priori they could be \emph{distinct} isomorphisms, depending on the specific choice of $\Delta$. For this collection of isomorphisms to be independent of $\Delta$ (making the $\mathcal{H}(M)\cong\mathcal{H}^\text{mem}(M)$ isomorphism canonical), we must demand:
\begin{equation}\label{canonicity}
    \pi_\Delta=\pi_{\Delta'}\circ\tilde{U}_{\Delta'\Delta}
\end{equation}
as maps $H(M,\Delta)\to\mathcal{H}^\text{mem}(M)$. We refer to this property as the \emph{canonicity of the $\pi_\Delta$ maps}. Both this property and the fact that the natural maps $\pi|_{\text{Im}U_{\Delta\Delta}}$ are isomorphisms were shown in \cite{ReischII}, making use of \emph{categorified Kirby colors} (see \cite{ReischII}).

\subsubsection{$\mathcal{H}^\text{mem}_\Delta$ and the idea behind the $\mathcal{H}^\text{mem}\cong\mathcal{H}$ proof}\label{H^mem_Delta}

Let $\Delta$ be a combinatorial structure on a closed oriented 3-manifold $M$. Recall that a partial/$\mathcal{C}$-state $\Gamma$ on $\Delta$ consists of maps $\gamma:\Delta^1\to\mathcal{C}^0$ and $\beta:\Delta^2\to\mathcal{C}^1$ where the output of $\beta$ is a simple 1-morphism $\beta(s)$ with source/target determined by the simple objects $\gamma(e'),\gamma(e''),\gamma(e''')$ assigned to  the three edges of $\partial s$. Given a partial state $\Gamma=(\gamma,\beta)$, we can define $H^\text{mem}_{\Delta^{0,1,2}}(M,\Gamma)$ to be the subspace spanned by foams that are Poincare-dual to $\Delta$ s.t. their labels match those of the corresponding dual simplices. Explicitly, this amounts to the following conditions on a foam $\psi$:

\begin{enumerate}
    \item $\psi$ does not intersect $\Delta^0$. In other words, it can be thought of as a foam in the punctured 3-manifold $M-\Delta^0$, so we may regard it as an element of $\text{Foam}(M-\Delta^0)\subseteq H^\text{mem}(M-\Delta^0)$.
    \item $\psi$ intersects $\Delta^1,\ \Delta^2$ generically (i.e. the object-sheets of $\psi$ intersect $\Delta^1$ transversaly, the 1-morphism lines in $\psi$ don't intersect $\Delta^1$ and the 1-morphism lines intersect $\Delta^2$ transversally).
    \item Given $e\in\Delta^1$, the intersection $\psi\cap e$ is a single point on the line $e$. That point inherits a label in $\mathcal{C}^0$ from the corresponding object-sheet of $\psi$ and we demand this label to agree with $\Gamma(e)$ or with $\Gamma(e)^\#$, depending on whether the orientation of the corresponding sheet agrees with the orientation of $e$ at the point of intersection\footnote{By "agreement" we mean that a positively-oriented tangent vector to $e$ at the point of intersection $p$ completes a 2-form representing the orientation of the corresponding sheet at $p$ to a 3-form lying in the equivalence class defining $M$'s orientation.} or not (respectively).
    \item Similarly to the previous condition, given some $s\in\Delta^2$, the intersection $\psi\cap s$ is required to contain a single point coming from a 1-morphism line, which then specifies a well defined 1-morphism $f\in\mathcal{C}^1$ by using either the label on the corresponding line or its adjoint (depending on whether the orientations agree or not, respectively). We require this 1-morphism $f$ to equal $\beta(s)$.
\end{enumerate}

After quotienting by the subspace of $D(M)$ consisting of local relations that don't violate these conditions\footnote{More specifically, we allow isotopies that don't violate the conditions at any point during the corresponding path of embeddings (not just at its beginning and end), and we allow all local relations happening in balls that don't intersect $\Delta^0\cup\Delta^1\cup\Delta^2$.}, we get a space which we denote by $\mathcal{H}^\text{mem}_{\Delta^{0,1,2}}(M,\Gamma)$. We can analogously define $\mathcal{H}^\text{mem}_{\Delta^{0,1}}(M,\gamma)$ by dropping all conditions involving the 2-simplices\footnote{or equivalently setting $\Delta^2=\emptyset$, which is no longer a valid triangulation but still makes sense in the above definitions.}, and similarly define $\mathcal{H}^\text{mem}_{\Delta^0}(M)\coloneqq\mathcal{H}^\text{mem}(M-\Delta^0)$.

Since the graphical calculus of monoidal 2-categories with duals represents the corresponding algebraic objects faithfully (see \cite{BMS24}), we can canonically identify the $H(\kappa,\Gamma)\coloneqq V^{\epsilon_o(\kappa)}(\Gamma,\kappa)$ spaces with $\mathcal{H}^\text{mem}_{\Delta^{0,1,2}}(\kappa,\Gamma|_\kappa)$. Under this identification we thus have:

\begin{equation}
    H(M)=\bigoplus_{\Gamma}\mathcal{H}^\text{mem}_{\Delta^{0,1,2}}(\kappa,\Gamma|_\kappa)=\bigoplus_{\gamma,\ \beta}\mathcal{H}^\text{mem}_{\Delta^{0,1,2}}(\kappa,\gamma|_\kappa,\beta|_\kappa).
\end{equation}
For later use, we define:

\begin{equation}
    \mathcal{H}^\text{mem}_{\Delta^{0,1,2}}(M,\gamma)\coloneqq\bigoplus_\beta\mathcal{H}^\text{mem}_{\Delta^{0,1,2}}(M,\gamma,\beta), \quad \mathcal{H}^\text{mem}_{\Delta^{0,1,2}}(M)\coloneqq\bigoplus_{\gamma,\ \beta}\mathcal{H}^\text{mem}_{\Delta^{0,1,2}}(M,\gamma,\beta).
\end{equation}

Now, let $\Delta$ be an arbitrary embedded cell complex in $M$ (not necessarily a triangulation) with 0-,1-,2-simplices and possibly some (irrelevant) 3-simplices. The above list of conditions makes sense for this more general case as well, and $\mathcal{H}^\text{mem}_{\Delta^{0,1}}(M),\mathcal{H}^\text{mem}_{\Delta^0}(M)$ are obtained from $\mathcal{H}^\text{mem}_{\Delta^{0,1,2}}(M)$ by removing the 2-simplices, 1-,2-simplices from $\Delta$ (respectively). Let:

\begin{equation}
    v\in\Delta^0,\ e\in\Delta^1,\ s\in\Delta^2
\end{equation}
and consider the embedded cell complexes $\Delta_v,\ \Delta_e,\ \Delta_s$ obtained by erasing $v,\ e,\ s$ (respectively) from $\Delta$. By a Cerf-theoretic argument\footnote{and similarly to lemma 5.5 in \cite{Kir11}}, we can obtain the spaces $\mathcal{H}^\text{mem}_{\Delta_s^{0,1,2}}(M,\Gamma|_{\Delta_s}),\ \mathcal{H}^\text{mem}_{\Delta_e^{0,1}}(M,\Gamma|_{\Delta_e}),\ \mathcal{H}^\text{mem}_{\Delta_v^0}(M)$ by quotienting by the following relations:

\begin{equation}
    \mathcal{H}^\text{mem}_{\Delta_s^{0,1,2}}(M,\Gamma|_{\Delta_s})=\bigoplus_{\Gamma(s)}\mathcal{H}^\text{mem}_{\Delta^{0,1,2}}(M,\Gamma)/\left\langle \rightvertexblue - \leftvertexblue \right\rangle
\end{equation}

\begin{equation}
    \mathcal{H}^\text{mem}_{\Delta_e^{0,1}}(M,\Gamma|_{\Delta_e})=\bigoplus_{\Gamma(e)}\mathcal{H}^\text{mem}_{\Delta^{0,1}}(M,\Gamma)/\left\langle \rightcurve - \leftcurve \right\rangle
\end{equation}

\begin{equation}
    \mathcal{H}^\text{mem}_{\Delta_v^0}(M)=\mathcal{H}^\text{mem}_{\Delta^0}(M)/\left\langle\shiftedfillupsphere-\shiftedfilldownsphere\right\rangle
\end{equation}
where the purple simplices on the r.h.s are the $s,e,v$ on the l.h.s and the gray sheets, black lines and blue vertices are labeled by arbitrary objects, 1-morphisms and 2-morphisms (respectively), and the $\bigoplus_{\Gamma(s)},\ \bigoplus_{\Gamma(e)}$ summations are over all the possible ways to complete $\Gamma|_{\Delta_s}$ to a partial state on $\Delta$ (so a sum over simple 1-morphisms in the case of $s$ and over simple objects in the $e$ case).

In \cite{ReischII}, our strategy for proving $\mathcal{H}^\text{mem}(M)\cong\mathcal{H}(M)$ was to show that the $\tilde{U}:H\cong \mathcal{H}^\text{mem}_{\Delta^{0,1,2}}\to\mathcal{H}$ projectors from before factorize into a chain of projectors:

\begin{equation}
    \mathcal{H}^\text{mem}_{\Delta^{0,1,2}}\xrightarrow{\prod_{s\in\Delta^2}q_s}\mathcal{H}^\text{mem}_{\Delta^{0,1}}\xrightarrow{\prod_{e\in\Delta^1}q_e}\mathcal{H}^\text{mem}_{\Delta^{0}}\xrightarrow{\prod_{v\in\Delta^0}q_v}\mathcal{H}^\text{mem}
\end{equation}
where in each step a quotient map $q_\_$ corresponding to the above relations is applied (for instance $q_v$ removes the vertex $v$, $q_{e_1}q_{e_2}$ removes the two edges $e_1,e_2$). This factorization then yields a canonical isomorphism $\mathcal{H}^\text{mem}\cong\text{Im}\tilde{U}=\mathcal{H}$.

\subsubsection{\emph{optional background} Time evolution in the membrane-net picture}

\textbf{Remark} - \emph{In this section we describe how to compute the time evolution operators in the membrane-net picture given a handle decomposition of a 4-cobordism. This part is not a strict prerequisite for the rest of the paper (which is instead more concerned with 3-,2-,1-cobordisms), but provides a more complete picture.}

As we have seen, the membrane-net spaces provide a canonical, manifestly topological and visual description of the state spaces of our TQFT. However, thus far we have only described the path integral/time evolution operators in the combinatorial setting, so even though we have a neat description for the state spaces we must go to the combinatorial picture to compute time evolution maps (which were defined using a clear recipe that does not provide much visual intuition), then return to the membrane-net picture through the canonical isomorphism. In \cite{ReischIII} we saw how this process is carried out in a few key examples, then provided an equivalent description of the linear map as a clean and visual operation on membrane-nets in each case.

The examples we picked are not arbitrary, but rather correspond to \emph{handle attachments}, which by a fundamental result in Morse theory (see \cite{Bry02,GS99}) yield elementary 4-cobordisms from which all 4-cobordisms can be obtained by composition. Physically, they correspond to kinds of "irreducible" topology changes of the spatial manifold, and all topology changes can be decomposed into these fundamental processes. Thus, by providing a membrane-net description for these particular cases we obtain a description of any time evolution in the membrane-net setting, allowing us to forget the combinatorial picture completely. On the spatial manifold itself, the processes correspond to the following 5 topology changes, taking some 3-manifold $M$ to some other 3-manifold $M'$:

\begin{enumerate}
    \item \textbf{Baby universe creation ("0-handle attachment")}: A disjoint 3-sphere is added to $M$, expanding from a point into a new connected component of the 3-manifold, so the resulting 3-manifold is $M'=M\uplus S^3$.
    \item \textbf{Baby universe annihilation ("4-handle attachement")}: A 3-sphere component of spacetime shrinks to a point and disappears, so $M=M'\uplus S^3$.
    \item \textbf{Wormhole creation ("1-handle attachment")}: A pair of balls in the 3-manifold disappear, replaced by a wormhole's throat (topologically $S^2\times[0,1]$) attached to the new spherical holes, connecting them radially.
    \item \textbf{Wormhole annihilation ("3-handle attachment")}: A wormhole throat $S^2\times[0,1]$ is severed into $S^2\times[0,\frac{1}{2}],\ S^2\times[\frac{1}{2},1]$, and the two copies of $S^2\times\{\frac{1}{2}\}$ collapse to a point, resulting in two balls closing off the two spherical mouths of the old wormhole.
    \item \textbf{Dehn surgery ("2-handle attachment")}: A solid torus disconnects from the 3-manifold, leaving a hole with a $\mathbb{T}^2$ boundary, then reattaches to the same boundary along a new attaching map\footnote{which is a nontrivial operation precisely when the old and new attaching maps belong to different mapping classes}.
\end{enumerate}
As for the 4-cobordism $C_k$ that performs the operation, in all cases we will obtain it by first thickening the source 3-manifold $M$ into a cylinder $M\times[0,1]$, then we attach a 4-ball $B^4$ onto the target region $M\times\{1\}$ of this cylinder. The only difference is the part of the ball's boundary that gets glued to $M\times\{1\}$, known as the \emph{attaching region} $L_k\subseteq B^4$ with its \emph{attaching map} $f:L_k\to M$, and since the boundary of such a $C_k$ splits into $M\times\{0\}$ and $-\left(M\times\{1\}\backslash f(L_k)\right)\cup_{f(\partial L_k)}\left(S^3\backslash L_k\right)$ we see that $C_k$ can be seen as a 4-cobordism $C_k:M\to (M\backslash f(L_k))\cup_{f(\partial L_k)}\left(S^3\backslash L_k\right)$. In the $k$th case (with $0\leq k\leq4$), known as a \emph{$k$-handle attachment} (with $k$ known as the \emph{index} of the handle), we will view the 4-ball as a product $B^k\times B^{4-k}$, which induces the boundary decomposition:

\begin{equation}
    \partial_1(B^k\times B^{4-k})=S^{k-1}\times B^{4-k}\coloneqq L_k,\quad \partial_2(B^k\times B^{4-k})=B^k\times S^{3-k}\coloneqq J_k.
\end{equation}\footnote{The $\partial_i$ notation is identical to that of cobordisms since we are secretly viewing the 4-ball itself as a pinched/cornered cobordism $B^4:L_K\to J_k$.}
The index $k$ together with the attaching map $f$ completely specify the 4-cobordism, so we will use the notation $C_k^f$ to denote the specific $k$-handle attachment determined by this pair. $J_k$ is known as the \emph{belt region}. For a more detailed introduction to handle theory, see \cite{Bry02} and \cite{GS99}.

For each of the above cases, we will describe a map $U^\text{mem}(C^f_k):H^\text{mem}(\partial_1C_k^f)\to H^\text{mem}(\partial_2C_k^f)$, then explain why it commutes with local relations so that it descends to a map $U^\text{mem}(C^f_k):\mathcal{H}^\text{mem}(\partial_1C_k^f)\to\mathcal{H}^\text{mem}(\partial_2C_k^f)$. Then, we will pick a triangulation on the 4-cobordism\footnote{It will suffice to pick a triangulation on the 4-ball that respects the $B^{4-k}\times B^4$ splitting} and verify that the $U^\text{mem}(C^f_k)$ description coincides (under the canonical $\varphi:\mathcal{H}\xrightarrow{\cong}\mathcal{H}^\text{mem}$ isomorphism) with the time evolution maps $U(C_k^f):\mathcal{H}(\partial_1C_k^f)\to\mathcal{H}(\partial_2C_k^f)$ defined in the combinatorial setting. In other words, we will verify that:

\begin{equation}\label{naturaltrans}
    U^\text{mem}(C_k^f)\circ\varphi(\partial_1C_k^f)=\varphi(\partial_2C_k^f)\circ U(C_k^f)
\end{equation}\footnote{In a more categorical language, since TQFTs in the sense of Atiyah are 1-functors $Z:\text{Bord}_{4,3}\to\text{Vect}$, the right notion of an isomorphism of theories is a natural transformations of functors. Verifying \ref{naturaltrans} proves that the candidate components $\varphi(\_)$ indeed furnish a natural transformation of 1-functors.}

Since the $U$ maps are triangulation-independent, we will use the minimal possible triangulation in each case for the verification, and it will suffice to only compute the map induced by the attached 4-ball (seen as a pinched cobordism/cobordism with corners) since the cylindrical part $M\times[0,1]$ simply applies the projector defining $\mathcal{H}$.

\paragraph{Baby universe annihilation - membrane-net description}
Suppose first that $M=S^3$, so we are describing $U^\text{mem}(C_4^{\text{id}_{S^3}})$. In this case $C_4^{\text{id}_{S^3}}\cong B^4:S^3\to\emptyset$ is the 4-cobordism of interest, so let $\psi$ be a foam in $S^3$. By picking a point in $S^3$ that $\psi$ does not intersect, we can stereographically project onto $\mathbb{R}^3$ to obtain a fusion 2-category diagram depicting a 2-endomorphism $1_1\Rightarrow1_1$, which can be identified with a scalar as usual, denoted $\text{Tr}\psi$ (recall that this is the coefficient $c$ for which the diagram equals $c\cdot1_{1_1}$, i.e. $c$ times the empty diagram). This evaluation is independent of the choice of $p$ by sphericality, extends uniquely to formal linear combinations of foams by imposing linearity, and is invariant under local relations since the trace is evaluated inside the fusion 2-category. Thus, we get a well-defined linear functional $\mathcal{H}^\text{mem}(S^3)\to\mathbb{C}=\mathcal{H}(\emptyset)$.

In the more general case that $M$ is of the form $M=M'\uplus S^3$ (in which case $f$ just specifies the $S^3$ that we will annihilate), we define the map $U^\text{mem}(C_4^f):\mathcal{H}^\text{mem}(M)\to\mathcal{H}^\text{mem}(M')$  by using the canonical decomposition $\mathcal{H}^\text{mem}(M)\cong\mathcal{H}^\text{mem}(M')\otimes\mathcal{H}^\text{mem}(S^3)$, then defining $U^\text{mem}(C_4^f)$ to be $\text{id}_{\mathcal{H}^\text{mem}(M')}\otimes U^\text{mem}(C_4^{\text{id}_{S^3}})$.

\paragraph{Baby universe creation - membrane-net description}
Suppose first that $M=\emptyset$, so we are describing $U^\text{mem}(C_0^{\text{id}_\emptyset})$. In this case we regard the 4-ball as a 4-cobordism $H_4(\emptyset)\cong B^4:\emptyset\to S^3$, so the corresponding map is of the form:

\begin{equation}
    U^\text{mem}(H_4(\emptyset)):\mathcal{H}^\text{mem}(\emptyset)\cong\mathbb{C}\to\mathcal{H}^\text{mem}(S^3).
\end{equation}
We let this map be $c\mapsto \frac{c}{\dim\mathcal{C}}\cdot\emptyset^\text{mem}$, where $\emptyset^\text{mem}$ is the empty membrane-net.

As in the case of baby universe annihilation, we extend this to general 3-manifolds $M$ by tensoring with $\text{id}_{\mathcal{H}^\text{mem}(M)}$.

\paragraph{Wormhole creation - membrane-net description}
In this case, the attaching map $f$ specifies a pair of 3-balls in $M$ which we denote by $B_1,B_2$, together with a diffeomorphism of those balls into the unit 3-ball. We shall assume that the (representative foam(s) of the) membrane-net intersects their boundary 2-spheres transversally, so in particular no 2-morphism vertices intersect these spheres. We will define the map $U^\text{mem}(C_1^f)$ on representative foams s.t. it acts as the identity on the part of the foam that's outside the $B_i$, and this outer part of the foam will not affect the membrane-net created inside the wormhole throat, so we will only need to specify how the foam's restriction to the $B_i$ (denoted $\psi_\text{balls})$ determines a superposition of foams $\alpha_1\psi_1+\cdots+\alpha_n\psi_n$ in the new wormhole throat satisfying $\psi_i\cap \partial B_j=\psi_\text{balls}\cap\partial B_j$, where the equality is understood as an equality of decorated complexes/stratifications, not merely sets (in others words, we need to specify a superposition of foams which can be sensibly attached to the part of the input representative foam lying in $M\backslash(B_1\uplus B_2)$).

\begin{figure}[H]
        \includegraphics[width=0.6\textwidth]{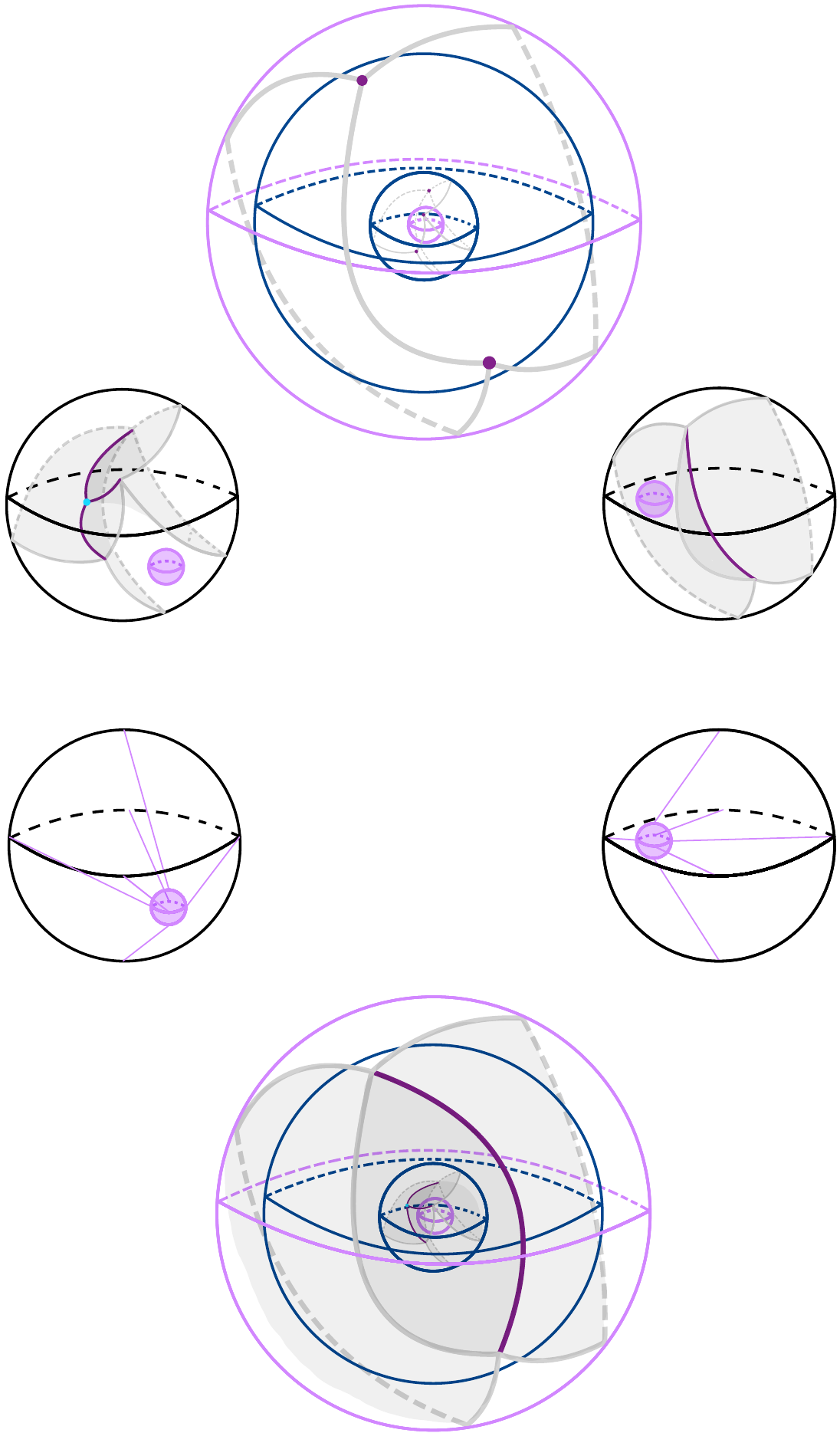}
        \centering{}\caption{Wormhole creation process. We begin with a pair of embedded balls $B_1,B_2\hookrightarrow M$ inside a 3-manifold carrying a representative foam $\psi$ of our membrane-net, with $\psi$'s restriction to the $B_i$ denoted $\psi_\text{balls}$ and depicted in the second row. We then remove those balls from $M$ and glue in a wormhole throat $S^2\times[0,1]$ with $S^2\times\{i-1\}$ identified with $B_i$, and we should now describe the new membrane net replacing $\psi_\text{balls}$. The $S^2\times[0,1]$ is depicted in the first row, with the radial coordinate corresponding to $[0,1]$ and the angular coordinate to $S^2$, with the inner orchid sphere being $S^2\times\{0\}$, the outer one being $S^2\times\{1\}$ and the dark blue ones being $S^2\times\{\frac{1}{4},\frac{3}{4}\}$. For the new membrane-net to connect to the rest of $\psi$ (i.e. $\psi$'s restriction to $M\backslash(B_1\uplus B_2)$, which is unaffected by the procedure), its restriction to $S^2\times\{i-1\}$ must be $\psi_\text{balls}$'s restriction to $B_i$, as drawn on the orchid spherse in the first row. It remains to fill in the region between the two orchid spheres. To do so, we first pick orchid balls $b_i$ in each $B_i$ that don't intersect $\psi_\text{balls}$ (as shown in the second row) and remove their interior from the $B_i$, remaining with something diffeomorphic to $S^2\times[a,b]$. We identify $B_1\backslash b_1$ (left ball) with $S^1\times[0,\frac{1}{4}]$ by stretching straight lines from each point on the orchid sphere to the corresponding point on $\partial B_1$ (as shown in the third row on the left), so that each line corresponds to a point on $S^2$ and the coordinate along the line is linearly identified with $[0,\frac{1}{4}]$. We apply a similar identification of $B_2\backslash b_2$ as shown on the right side of the third row. Finally, through this identification we can fill in the region between each orchid sphere in the first row and the dark blue sphere closest to it, obtaining the foam in the fourth row. To get $U^\text{mem}(C^f_1)\psi$ from the fourth row, add a Kirby sphere at $S^2\times\{\frac{1}{2}\}$ (as in \ref{wormhole creation with Kirby}).}\label{wormhole creation}
\end{figure}

\begin{figure}[H]
        \includegraphics[width=1\textwidth]{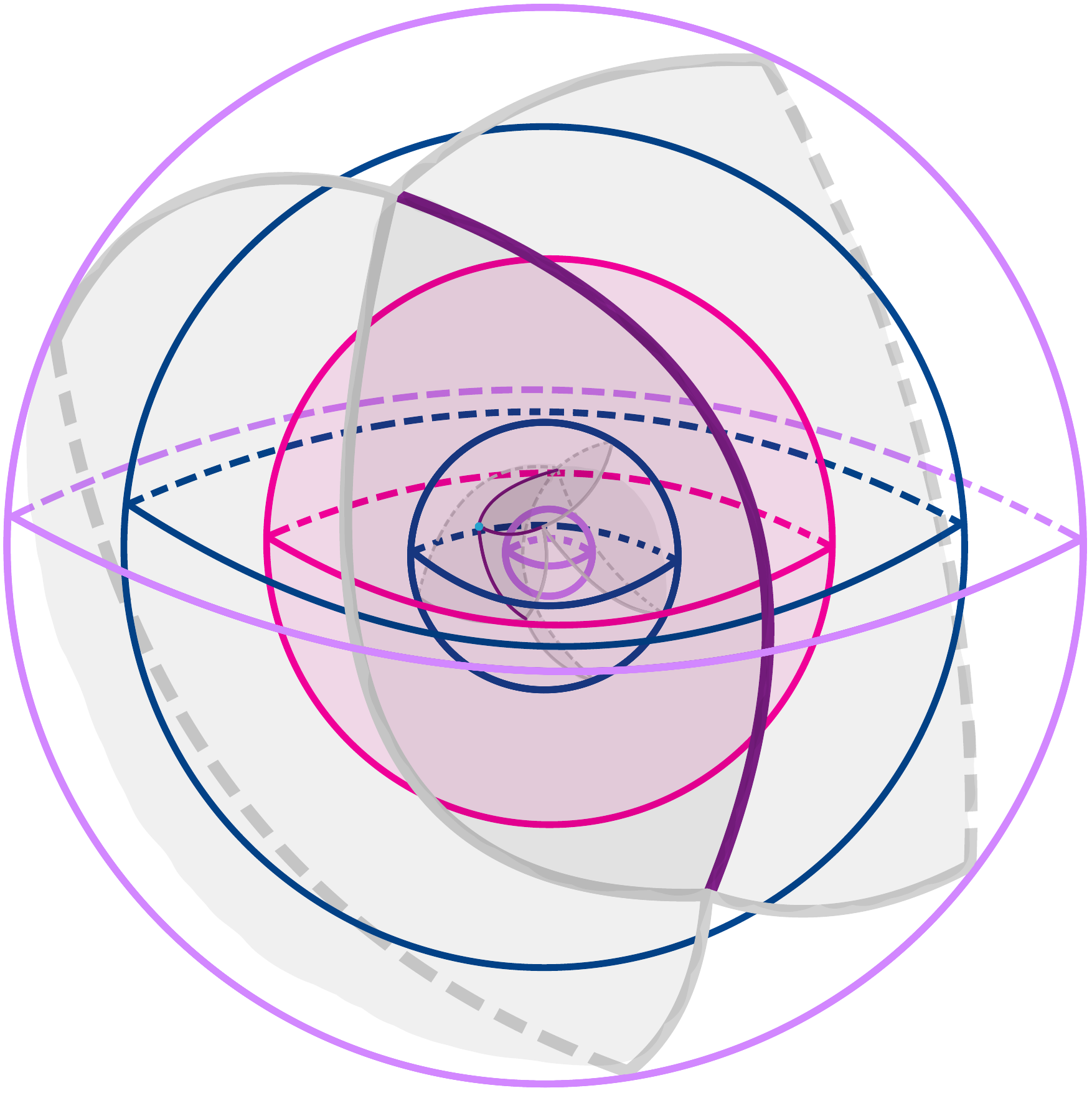}
        \centering{}\caption{Adding the Kirby sphere to get $U^\text{mem}(C^f_1)\psi$.}\label{wormhole creation with Kirby}
\end{figure}

To describe the action of $U^\text{mem}(C^f_1)$ on a representative foam $\psi_\text{balls}$ as above, first pick a small ball $b_i$ inside each $B_i$ that does not intersect $\psi_\text{balls}$. The (closure of the) complements $B_i/b_i$ can then be identified with $S^2\times[0,\frac{1}{4}],\ S^2\times[\frac{3}{4},1]$ canonically (up to isotopy rel boundary), with the identifications:

\begin{equation}
    S^2\times\{0\}\sim\partial B_1,\quad S^2\times\{\frac{1}{4}\}=b_1,\quad S^2\times\{\frac{3}{4}\}=b_2,\quad S^2\times\{1\}=B_2
\end{equation}
induced by the diffeomorphisms $B_1,B_2\cong B^3$ provided by $f$\footnote{the identifications involving the $b_i$ also make use of this information, identifying $b_i\subseteq B_i\cong B^3$ with $B^3$ through the unique rescaling + translation in $\mathbb{R}^3$ identifying the two.}. To get the entire wormhole throat $S^2\times[0,1]$, remove the (interior of the) $b_i$ from $M$ and attach a short empty throat $S^2\times[\frac{1}{4},\frac{3}{4}]$ to the small spheres using the above identifications. Informally, we just pushed the foams that formerly inhabited the $B_i$ into the new wormhole throat in an arbitrary direction, see figure \ref{wormhole creation}. Finally, after we obtained this foam in $S^2\times[0,1]$, replace it by a superposition of foams which corresponds to adding a Kirby sphere\footnote{which is a superposition of $A$ spheres summed over all simple objects $A$ with weights $\frac{1}{d(A)}$, see \cite{ReischII} for details and properties of higher Kirby colors.} wrapping $S^2\times\{\frac{1}{2}\}$, separating the wormhole throat into two (see figure \ref{wormhole creation with Kirby}).

To see that the result is not sensitive to the choice of the $b_i$ (i.e. doesn't depend on the way we push the membrane-nets that were in the $B_i$ into the wormhole) and respects the local relations, it suffices to show that if we pick the same $b_i$ and apply the above procedure to a representative foam identical to the old foam in $M\backslash B_i$ whose restriction to the $B_i$ is isotopic to $\psi_\text{balls}$ and misses the $b_i$, then we obtain as an output a membrane-net equivalent to $U^\text{mem}(C^f_1)\psi_\text{balls}$. This is an immediate consequence of property 5 of the Kirby colors\footnote{Again, see \cite{ReischII} for details on higher Kirby color properties}.

\paragraph{Wormhole annihilation - membrane-net description}

As for the reverse process $C_3^f$, we now begin with the throat $S^2\times[0,1]$ and want to sever it into two, closing off the cutting region with a pair of 3-balls. It suffices to specify an operation taking a membrane-net in $S^2\times[0,1]$ (with some fixed restriction to $S^2\times\{0,1\}$) to a membrane net in $S^2\times [0,\frac{1}{2}-\varepsilon]\uplus S^2\times [\frac{1}{2}+\varepsilon,1]$ (with the same restriction to $S^2\times\{0,1\}$ and an empty intersection with $S^2\times\{\frac{1}{2}\pm\varepsilon\}$) for some small $\varepsilon>0$ - since we can then close off the new 2-spheres $S^2\times\{\frac{1}{2}\pm\varepsilon\}$ with a pair of empty 3-balls - and we must ensure this operation commutes with local relations.

Thus, let $\psi$ be a foam in $S^2\times[0,1]$, with some fixed restriction to $S^2\times\{0,1\}$. We will first need to bring $\psi$ to a certain canonical form using local relations before we describe the action of $U^\text{mem}(C_3)$. By a small perturbation we can make $\psi$ intersect $S^2\times[\frac{1}{2}-\varepsilon,\frac{1}{2}+\varepsilon]$ transversally, so that in particular no 2-morphism vertices intersect this region and the object sheets and 1-morphism wires intersect $S^2\times\{\frac{1}{2}\pm\varepsilon\}$ transversally. We can also ensure that all 1-morphism lines intersecting this region will intersect each of the spheres $S_\pm\coloneqq S^2\times\{\frac{1}{2}\pm\varepsilon\}$ exactly once, so that no 1-morphism wire will enter and leave through the same $S_\pm$ and no 1-morphism loops will sit in the thickened region $S^2\times[\frac{1}{2}\pm\varepsilon]$. Picking a point $p\in S^2$ s.t. $\{p\}\times[\frac{1}{2}-\varepsilon,\frac{1}{2}+\varepsilon]\cap\psi=\emptyset$\footnote{If there is no such a $p$, we can always isotope $\psi$ before enacting this procedure to ensure the existence of such a point. Indeed, it suffices to find a point $p\in S^2$ s.t. a small $\varepsilon'\leq\varepsilon$ ball around $p\times \{\frac{1}{2}\}$ does not intersect $\psi$, since then we can simply work with $\varepsilon'$ instead of $\varepsilon$, preserving all previous conditions demanded on $\varepsilon$ while making $p$ satisfy $\{p\}\times[\frac{1}{2}-\varepsilon',\frac{1}{2}+\varepsilon']\cap\psi=\emptyset$.}, we can then use the radial contraction of the disk $S^2\backslash\{p\}$ onto some other point $q\in S^2\backslash\{p\}$ to isotope the foam so that 1-morphism wires and object sheets will intersect $S^2\times(\frac{1-\varepsilon}{2},\frac{1+\varepsilon}{2})$ only in a small cylinder $K_q$ of the form $K_q\coloneqq B_q\times(\frac{1-\varepsilon}{2},\frac{1+\varepsilon}{2})$ where $q\in B_q\subseteq S^2$ is a small 2-disk around $q$. Note that the object sheets in $K$ stretch between pairs of 1-morphism wires in $K$. Now, we apply a local relation in $K_q$ to split this collection of 1-morphism wires (with object sheets between them) into a pair of contracted 2-morphism vertices in lying in $\{q\}\times\{\frac{1}{2}\pm\frac{\varepsilon}{4}\}$ connected by a (local) Kirby colored\footnote{Which is a sum over all simple 1-morphisms weighted by their dimensions as in \ref{gluing rules}, see \cite{ReischII} for more on higher Kirby colors.} radial segment $\{q\}\times[\frac{1}{2}-\frac{\varepsilon}{4},\frac{1}{2}+\frac{\varepsilon}{4}]$, with the old 1-morphism wires emerging from the top vertex into their previous exit locations on $S^2\times\{\frac{1+\varepsilon}{2}\}$ and similarly from the bottom vertex into $S^2\times\{\frac{1-\varepsilon}{2}\}$, and no object sheet ends on the radial Kirby wire, hence it lives in the Hom 1-category $\text{Hom}_\mathcal{C}(1,1)$. In other words, we applied gluing operation 1, so this is an equivalent membrane-net. The procedure described in this paragraph is shown in figure \ref{wormhole annihilation}:

\begin{figure}[H]
        \includegraphics[width=0.5\textwidth]{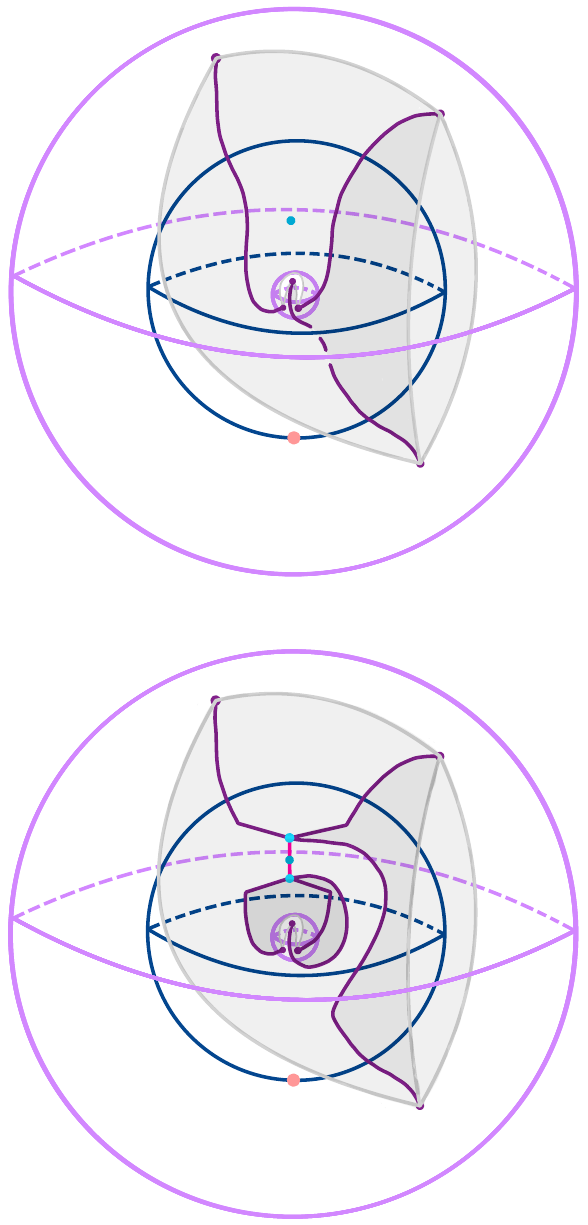}
        \centering{}\caption{The operation done on a foam $\psi\in S^2\times[0,1]$ to prepare it for an application of $U^\text{mem}(C_3)$. As described in the preceding paragraph, we first isotope $\psi$ so that all 1-morphism wires (purple) in $S^2\times[\frac{1}{2}-\varepsilon,\frac{1}{2}+\varepsilon]$ enter through one of the boundary 2-spheres $S^2\times\{\frac{1}{2}\pm\varepsilon\}$ and exit through the other, with no 2-morphism vertex in that region. An example is shown in this figure, with the inner and outer orchid spheres corresponding to $S^2\times\{\frac{1}{2}\pm\varepsilon\}$ and the blue sphere corresponding to $S^2\times\{\frac{1}{2}\}$. We then pick a pair of points $p,q\in S^2$ (pink and teal points in the figure, respectively) s.t. $\psi$ doesn't intersect $\{p,q\}\times\{\frac{1}{2}\}$ nor $\{p\}\times[\frac{1}{2}-\varepsilon',\frac{1}{2}+\varepsilon']$, then we use the radial contraction of $S^2\backslash\{p\}$ to make $\psi$ intersect $S^2\times[\frac{1-\varepsilon}{2},\frac{1+\varepsilon}{2}]$ only in a cylinder of the form $B_q\times[\frac{1-\varepsilon}{2},\frac{1+\varepsilon}{2}]$ (where $B_q\subseteq S^2$ is a small disk about $q$). Finally, we move from the upper figure to the lower one by collapsing the foam in this cylinder into a collection of 1-morphisms (with object sheets between them) going from $B_q\times\{\frac{1+\varepsilon}{2}\}$ into a 2-morpism vertex (top cyan vertex) lying in $\{q\}\times\{\frac{1}{2}+\frac{\varepsilon}{4}\}$, then a Kirby wire emerges from this vertex and continues down through $\{q\}\times\{\frac{1}{2}\}$ and into $\{q\}\times\{\frac{1}{2}-\frac{\varepsilon}{4}\}$, where it ends on a 2-morphism vertex (bottom cyan vertex) contracted with the former one, and finally the original collection of 1-morphism wires and object  sheets between them emerges from this bottom 2-morphism vertex and out of the cylinder through $B_q\times\{\frac{1-\varepsilon}{2}\}$. Note that since all of the object sheets entering the top 2-morphism vertex were between the 1-morphism wires that entered it, none of them are external sheets, hence no object sheet ends on the Kirby wire.}\label{wormhole annihilation}
\end{figure}

\begin{figure}[H]
        \includegraphics[width=0.7\textwidth]{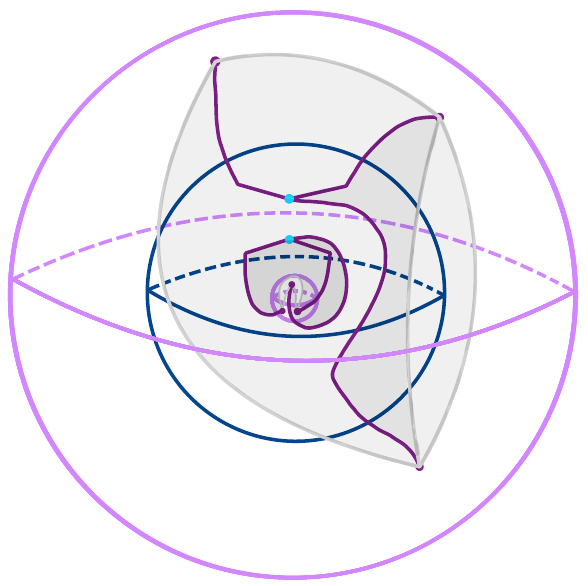}
        \centering{}\caption{The action of $U^\text{mem}(C_3)$, described in the preceding paragraph, drawn for the example from \ref{wormhole annihilation} using the canonical form obtained in its second row. We simply remove the Kirby wire, which corresponds to picking out of the superposition of simple 1-morphisms $f:1\to 1$ that it represents only the $f=1_1$ component.}\label{severed Kirby}
\end{figure}

Now, given the above canonical form, we describe the (highly non-invertible) operation of $U^\text{mem}(C_3)$. Previously, we obtained a superposition of many foams, indexed by the simple 1-morphism $f\in\text{Hom}_\mathcal{C}(1,1)$ on the radial segment and by the basis element $\varphi$ labeling the pair of contracted 2-morphism vertices. Out of this superposition, keep only the components with $f=1_1$, setting the rest to 0. By a local relation we can make the radial segment disappear since it carries an identity 1-morphism of the identity object. We can now safely remove the $S^2\times(\frac{1}{2}-\frac{\varepsilon}{8},\frac{1}{2}+\frac{\varepsilon}{8})$ region since it contains no piece of the foams in this reduced superposition, obtaining a superposition of foams in $S^2\times [0,\frac{1}{2}-\frac{\varepsilon}{8}]\uplus S^2\times [\frac{1}{2}+\frac{\varepsilon}{8},1]$ as desired. The result of the non-invertible operation described in this paragraph is visualized in figure \ref{severed Kirby}.

To see that the above description does not depend on the arbitrary choices made before the non-trivial operation of $U^\text{mem}(C_3)$, note that due to the capping off with 3-balls we may isotope the $\varphi$ vertices to the center of the new balls, obtaining a configuration independent of $q,p$. The more interesting issue is our arbitrary choices of which mouth ($S^2\times [0,\frac{1}{2}-\frac{\varepsilon}{8}]$ or $S^2\times [\frac{1}{2}+\frac{\varepsilon}{8},1]$) to push each part of the membrane-net into before the non-invertible severing of the radial Kirby wire, and showing that this choice does not affect the resulting membrane-net is equivalent to proving the following fusion 2-category identity:

\begin{equation}\label{sliding along Kirby wire}
    \lhs = \rhs
\end{equation}
where the top three and bottom four 1-morphism wires (purple) are identical in both figures as well as their object sheets (gray), the 2-morphism vertices (cyan) are fixed and the dark blue vertices are a contracted pair of 2-morphisms, with the wire connecting them being a Kirby wire. \ref{sliding along Kirby wire} should allow for an arbitrary pair of contracted 2-morphism vertices connected by a Kirby wire on which no object sheets end, allowing us to slide 2-morphism vertices through the Kirby wire from the source of one of the contracted 2-morphisms to the target of the other.

It suffices to prove \ref{sliding along Kirby wire} for the case where a single external 1-morphism wire enters/leaves the contracted 2-morphism vertices, in which case there are no object sheets involved and the identity reduces to lemma 3.6 from \cite{Kir11} applied inside the Hom 1-category $\text{Hom}_\mathcal{C}(1,1)$ (which is indeed a fusion 1-category).

\paragraph{Dehn surgery - membrane-net description}
In this case, the attaching map $f:S^1\times B^2\to M$ embeds a solid torus in $M$, which is equivalent to picking a framed link in $M$, or equivalently picking a submanifold $L$ of $M$ homeomorphic to a solid torus (which we should think of as $\text{Im}f$) together with a choice of homotopy class $[\ell]$ of longitudes\footnote{A longitude is defined as a simple curve on the boundary torus $\partial L$ intersecting the meridian once, whereas a meridian is a curve on $\partial L$ that bounds a disk in $L$ but not in $\partial L$.} on $\partial L$ (the chosen longitude on $\partial L$ specifies the image of $S^1\times B^2$'s standard longitude under $f$, which fixes $f$ up to isotopy). We shall assume that the membrane-net prior to the Dehn surgery intersects $\partial L$ transversally, so in particular no 2-morphism vertices intersect this (hollow) torus. As in previous cases, we will define the map $U^\text{mem}(C_2^f)$ s.t. it acts as the identity on the part of the membrane-net that's in $M\backslash L$, and this outer part will not affect the membrane-net created inside the new torus that we will glue to $\partial L$, so we will only need to understand how the membrane-net induced in $f^{-1}(L)$ by the input membrane-net determines the output membrane-net on the handle's belt region $S^3\backslash (S^1\times B^2)=B^2\times S^1$ (where $S^3$ is viewed here as the boundary of $B^2\times B^2$ since we are dealing with 2-handles).

\begin{figure}[H]
        \includegraphics[width=0.7\textwidth]{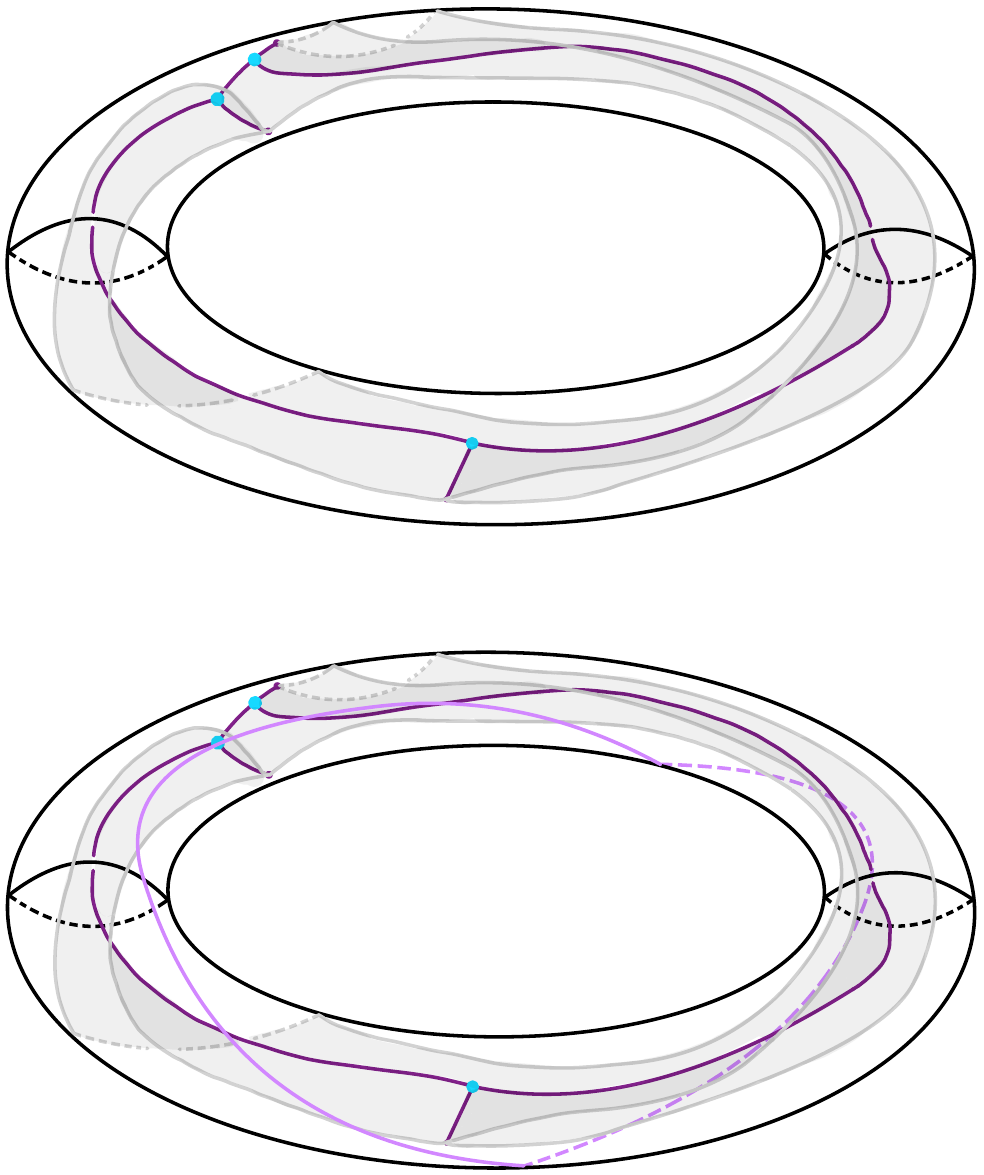}
        \centering{}\caption{An example input to the Dehn surgery process (top figure), identified with a foam $\psi$ in the standard torus of $\mathbb{R}^3$. $\psi$'s object sheets are drawn in transparent gray, 1-morphism wires in purple and 2-morphism vertices in cyan, with the endpoints of the 1-morphism wires that end on the boundary torus $S^1\times S^1$ shown as little purple dots and the endcurves of the object sheets that end on this boundary torus shown as (non-transparent) gray curves. The bottom figure includes an example choice of $\ell$ (orchid curve) for the example foam in the top figure.}\label{Input to Dehn}
\end{figure}

Thus, let $\psi$ be a foam in $S^1\times B^2\subseteq \partial\left(B^2\times B^2\right)\cong S^3$ (pictured as the standard solid torus in $\mathbb{R}^3\uplus\{\infty\}$ as in figure \ref{Input to Dehn}) intersecting the boundary torus $f^{-1}\left(\partial L\right)= S^1\times S^1$ transversally. We denote the boundary foam $\psi\cap S^1\times S^1$ by $F$. A splitting of $S^1\times B^2\cap B^2\cap S^1$ into $S^1\times S^1$ is part of the available data in the case of 2-handle attachment, hence determines a canonical basis for the $H_1\cong\pi_1$ of this torus, namely the homology classes of $\gamma_1\coloneqq S^1\times\{(0,1)\},\ \gamma_2\coloneqq\{(0,1)\}\times S^1$. Pick a simple curve $\ell$ on $S^1\times S^1$ belonging to the homology class $[\gamma_1]+[\gamma_2]$ whose images under the two canonical projections $S^1\xleftarrow{}S^1\times S^1\xrightarrow{}S^1$ are simple and closed (say the diagonal $\{(t,t)|t\in S^1\}$ or the orchid curve in figure \ref{Input to Dehn}, and note that any two such curves are fiber isotopic w.r.t to the $S^1\xleftarrow{}S^1\times S^1\xrightarrow{}S^1$ projections) s.t. $\ell$ intersects $F$ generically.

\begin{figure}[H]
        \includegraphics[width=0.95\textwidth]{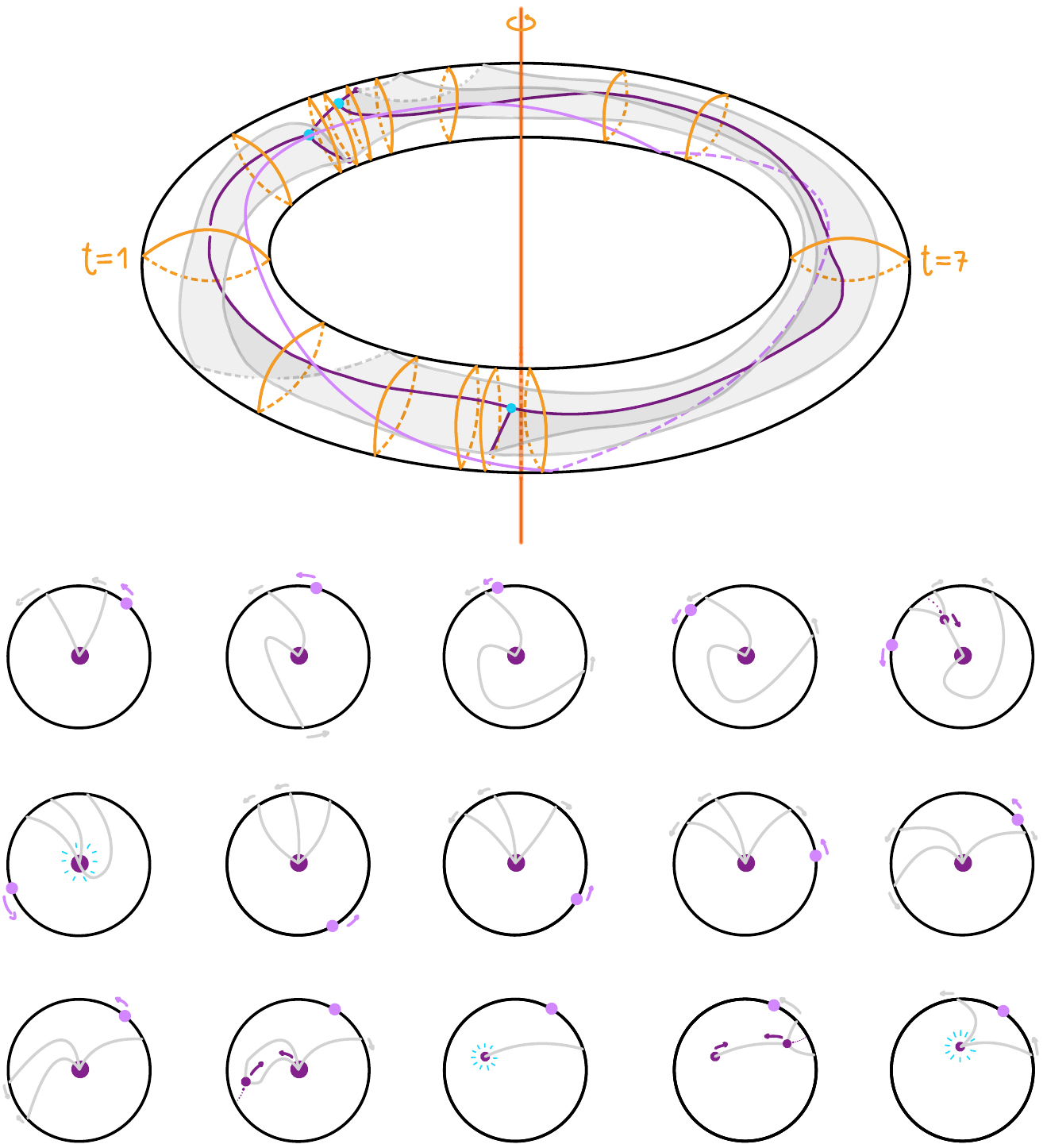}
        \centering{}\caption{An example cyclic movie presentation. We begin with a foam ({\color{cyan}cyan} 2-morphism vertices, {\color{Plum}plum} 1-morphism wires and {\color{gray}gray} object sheets) inside the standard torus in $\mathbb{R}^3$ (black torus), understood as a torus in $S^3$ through the inverse stereographic projection. $\mathbb{R}^3$'s $z$ axis is highlighted in {\color{orange}orange} and the curve $\ell$ is drawn in {\color{Orchid}orchid}. For each $\theta\in[0,2\pi)$ we obtain a 2D frame by restricting to the half plane ending on the $z$ axis which makes an anticlockwise angle $\theta$ with the $-x$ axis, and these frames together form a cyclic movie. In the figure, we present a few generic frames, corresponding to the marked orange circles on the torus and enumerated from $t=1$ to $t=15$, ordered left to right and top to bottom. Object sheets become moving gray wires, 1-morphism wires become moving plum vertices, the curve $\ell$ becomes the special orchid point, and 2-morphism vertices become localized events in which a collection of 1-morphism vertices (with object wires between them) fuse then split into a new collection with new object wires between them. We also draw tiny solid arrows to indicate the future trajectory of some significant points on $\psi$ (such as the special point, 1-moprhism vertices and $S$ endpoints of object wires), and use tiny dotted arrows to indicate past trajectories (specifically in the first frame after a 1-morphism wire emerges from the boundary torus, which in the movie looks like the creation of a plum vertex). Though we only show generic frames here, we show the aftermath of a 2-morphism event by spreading cyan sparkles around the event location in the first frame that follows.}\label{Movie}
\end{figure}

We will now describe a superposition of foams $U^\text{mem}(C_2^f)\psi$ in $B^2\times S^1\subseteq\partial\left(B^2\times B^2\right)\cong S^3$, where we picture $B^2\times S^1$ as the complement of the standard solid torus in $\mathbb{R}^3\cup\{\infty\}$ (see \ref{Movie}), whereas $\psi$ lies inside the standard solid torus. In order to do so, we will present $\mathbb{R}^3$ as a body of revolution about the $z$ axis in $\mathbb{R}^3$ (which becomes a circle once we include the point at infinity), which we shall depict as a cyclic movie of 2D frames in a half plane ending on the $z$ axis, and we will refer to this axis as the axis of revolution\footnote{Note that we are using the term "body of revolution" for anything constructed by wrapping such a cyclic movie about an axis, not just for those symmetric under rotations, which correspond to constant movies.}. From this point of view, each half-plane frame includes a radius 1 circle $S$ bounding a disk $D$ containing a 2D slice of $\psi$, together with a special point on $S$ corresponding to $\ell$, with a 2D slice of $U^\text{mem}(C_2^f)\psi$ contained in the complement of $S$. See figure \ref{Movie} for an example cyclic movie presentation.

As the cyclic movie progresses, there are three kinds of non-generic frames:

\begin{enumerate}
    \item A frame including a 2-morphism vertex of $\psi$, which in the cyclic movie looks like a localized event in which several 1-morphism vertices inside $D$ merge into a single point (together with the object wires connecting them), with new 1-morphism vertices (and new object wires between them) emerging after the event into their separate paths.
    \item A frame including a 1-morphism vertex of $F$, which in the movie looks like an event in which a 1-morphism vertex is created from $S$ and starts moving into $D$, or an event in which a wandering 1-morphism vertex reaches $S$ from $D$ (and then disappears).
    \item A frame including an intersection point of $\ell$ and $F$, appearing in the movie as an event in which the special point on $S$ collides with one of the object wires ending on $S$.
\end{enumerate}

First, let us fix a small temporal neighborhood of each such event (i.e. a small interval of angles out of the body-of-revolution presentation) and describe $U^\text{mem}(C_2^f)\psi$ away from these special events, then we will fill out a description of what happens inside these special temporal neighborhoods. We will also fix a small thickening of the standard torus, which in the body of revolution presentation will appear as an inflation of $S$ into a concentric radius $r=1+\varepsilon$ circle denoted $S'$, for some fixed $\varepsilon$. We will denote the disk $S'$ bounds by $D'$. In each generic frame, we will define $U^\text{mem}(C_2^f)\psi$ as the image of $\psi$ under a kind of "radial inversion" $\Phi:D\backslash\{p\}\to D'\backslash \left(D\cup s\right)$ where $p$ is the special point (the intersection of $\ell$ with the frame) and $s$ is the vertical segment connecting $p$ to $S'$, with decorations pushed forward from $\psi$. The map $\Phi$ can be defined as the map that fixes (setwise) every segment $l$ from $p$ to some point in $S'$ that intersects $S\backslash\{p\}$ once, while on such a segment it acts by fixing $l\cap S$ and taking the subsegment $l_-\coloneqq l\cap\text{int}D$ to the subsegment $l_+\coloneqq l\cap (D'\backslash D)$ through a reflection about $p$ followed by a linear rescaling about $p$. We will often instead display some isotopy of $\Phi$ in the figures which doesn't affect the resulting membrane-net.

\begin{figure}[H]
        \includegraphics[width=0.5\textwidth]{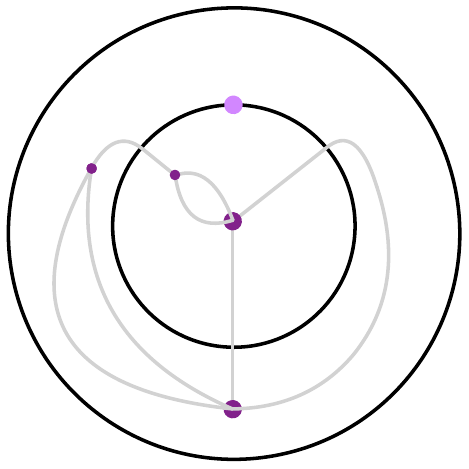}
        \centering{}\caption{(An isotopy of) the radial inversion $\Phi$. $S$ is shown as the inner circle and $S'$ as the outer one, with $\psi$ filling the interior of $D$ and $U^\text{mem}(C_2^f)\psi$ filling the interior of $D'\backslash D$.}\label{Radial inversion}
\end{figure}

\begin{figure}[H]
        \includegraphics[width=1\textwidth]{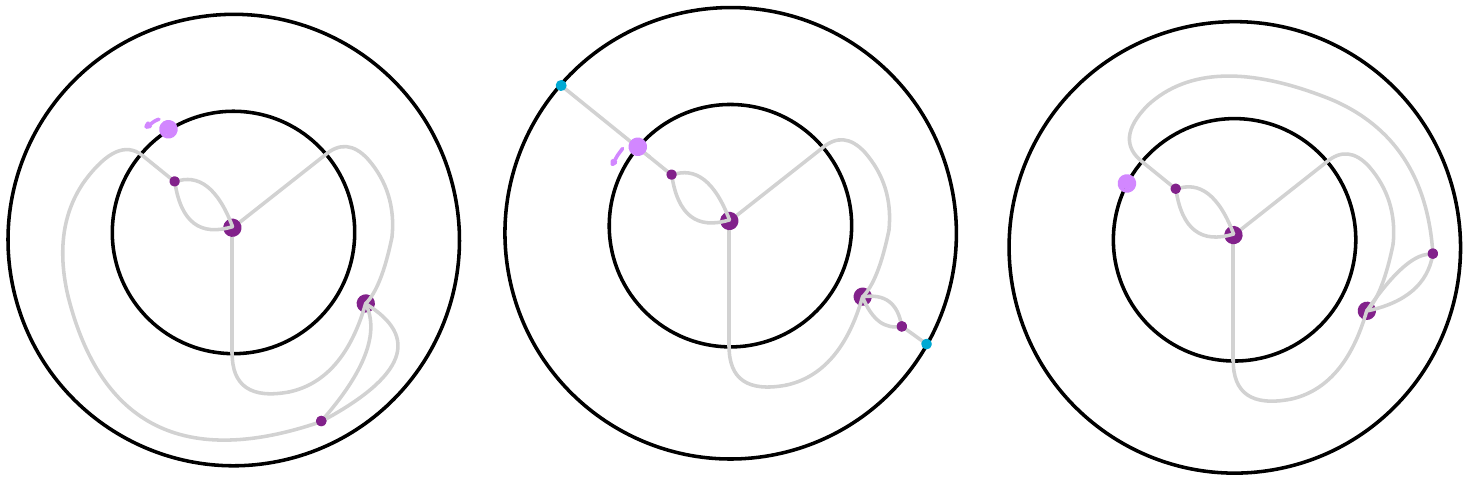}
        \centering{}\caption{The singularity suggested by radially inverting $\psi$ a moment before and a moment after a third type event. As the special point crosses a 1-morphism wire, the corresponding radial inversion shows a discontinuous jump. Before the event (left figure), the wire emerges from $S$ into $D'\backslash D$, makes half a counterclockwise turn then connects to the rest of $U^\text{mem}(C_2^f)\psi$, yielding the left frame. After the event (right figure), it emerges from $S$ into $D'\backslash D$ then performs a\emph{clockwise} turn before connecting to the same point of $U^\text{mem}(C_2^f)\psi$, yielding the right frame. If we could include an event in which the 1-morphism wire breaks into two segments ending on $S'$, we could insert a short submovie (example frame shown in the middle figure) in which the endpoints (teal vertices) of those segments slide in opposite directions along $S'$ then reconnect on the other side, which would resolve the singularity. Our solution will later be to extend $U^\text{mem}(C_2^f)\psi$ out of $D'$ s.t. it restricts in $D'$ to such a submovie.}\label{Singularity}
\end{figure}

As for the non-generic frames, the first two work well with the above description. The first kind of non-generic frame corresponds to a 2-morphism vertex of $\psi$, and in the radially inverted picture will correspond to the same kind of event happening in some point in $D'\backslash D$, so we will naturally place there a vertex of $U^\text{mem}(C_2^f)\psi$ with the same 2-morphism label. The second kind of event will be inverted into a 1-morphism vertex moving from $D'\backslash D$ into the 1-morphism vertex of $F$ at the same time as the corresponding event in $D$, which will simply correspond to a 1-morphism wire of $U^\text{mem}(C_2^f)\psi$ ending on the boundary torus of $B^2\times S^1$, and by a local isotopy of $\psi$ (or $U^\text{mem}(C_2^f)\psi$) we can make $U^\text{mem}(C_2^f)\psi$ and $\psi$ connect smoothly along $F$. The time-inverted version of a second type event works similarly. The only event that requires special care is the third kind of non-generic frame, since naively it suggests a discontinuous jump as in figure \ref{Singularity}.

\begin{figure}[H]
        \includegraphics[width=1\textwidth]{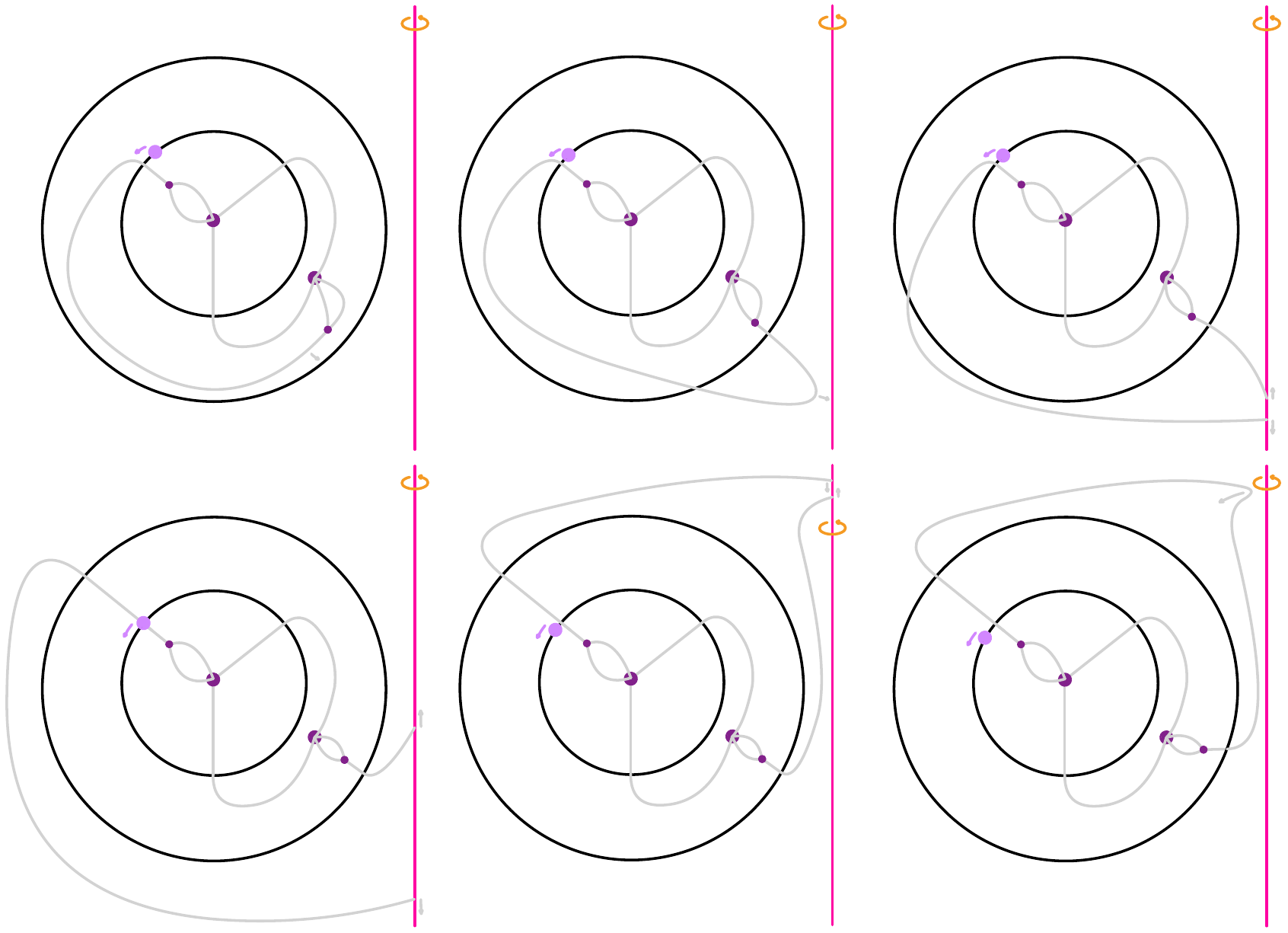}
        \centering{}\caption{The resolution of the singularity from \ref{Singularity}, which utilizes the local Kirby wire placed on the axis of revolution, which is the shared boundary of all the half planes making up the cyclic movie and becomes a circle once we include the point at infinity. As the special point approaches an object wire (top left), we deviate from our naive radial inversion prescription in a small temporal neighborhood of the would-be-collision event as shown in the above figure, beginning by letting that object wire escape $D'$ as shown in the top middle frame, so that in the restriction to $D'$ it appears as if the object wire broke into two as it collided with $S'$. The curved segment connecting the "broken" endpoints outside $D'$ approaches the Kirby wire until they intersect, at which point that wire truly breaks into two arcs that end on the Kirby wire. These segment then move away from other along the Kirby wire as indicated by the tiny gray arrows and shown in the bottom left figure. As they keep moving, at some point one of the arc endpoints continues off to the point at infinity (in this example the bottom arc), continuing its journey around the Kirby loop until it approaches the other arc endpoint (bottom middle frame). These two endpoints then collide, merging back into a single segment as they slide away from the Kirby wire (bottom right frame), then this segment moves back into $D'$ until $U^\text{mem}(C_2^f)\psi$ matches the radial inversion prescription with the special point on the other side of the object wire, so that we can return to the generic recipe as the movie proceeds.}\label{resolution}
\end{figure}

To remedy that, we place a local Kirby wire on the rotation axis (which becomes a Kirby loop once we include infinity), and in the small temporal neighborhood of the collision event we let the object wire of $U^\text{mem}(C_2^f)\psi$ that was on collision course with the special point escape $D'$ and perform the motion depicted in figure \ref{resolution}, and note that after this motion it is again in $D'$ and in the appropriate position for the generic recipe to continue smoothly as the movie progresses. Note that in the 3D point of view, this description corresponds to poking a circular hole in the corresponding object sheet, with the boundary of this hole lying on the axis of revolution, which hosts a Kirby wire. This same Kirby wire is a shared boundary of all object sheets participating in a collision, and is the essential new feature distinguishing $U^\text{mem}(C_2^f)\psi$ from a mere radial inversion of $\psi$ about $\ell$. This finishes the description of $U^\text{mem}(C_2^f)\psi$.

\begin{figure}[H]
        \includegraphics[width=1\textwidth]{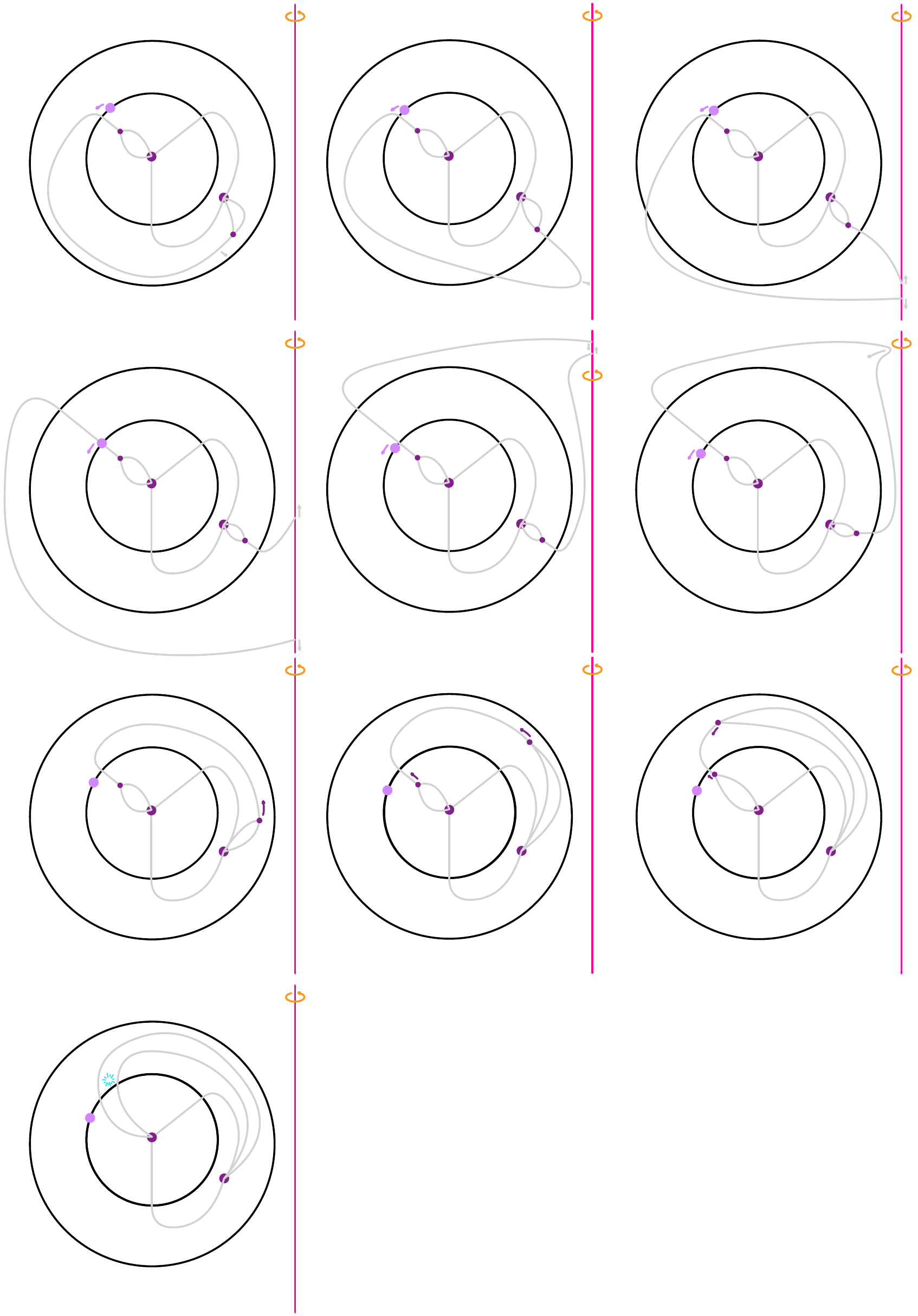}
        \centering{}\caption{An example cyclic movie in which a type 3 event is followed by a type 2 event involving the same 1-morphism wire as in the type 3 event.}\label{Start}
\end{figure}

\begin{figure}[H]
        \includegraphics[width=0.99\textwidth]{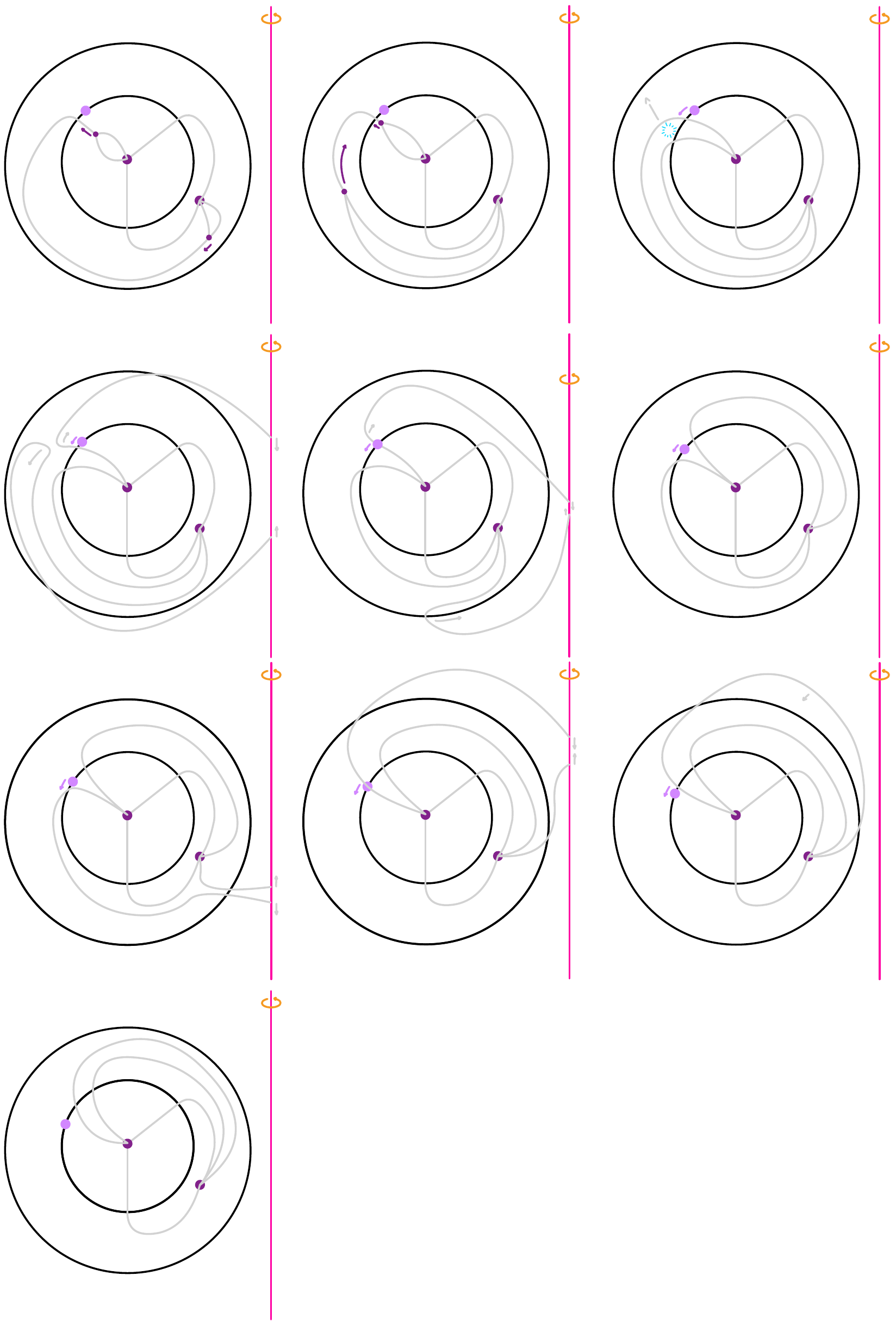}
        \centering{}\caption{An example cyclic movie in which a type 2 event is followed by a type 3 event involving the same 1-morphism wires as in the type 2 event. This movie should be related to \ref{Start} by an isotopy of $\ell$ together with local moves taking \ref{Start}'s $U^\text{mem}(C_2^f)\psi$ to this figure's $U^\text{mem}(C_2^f)\psi$.}\label{End}
\end{figure}

\begin{figure}[H]
        \includegraphics[width=1\textwidth]{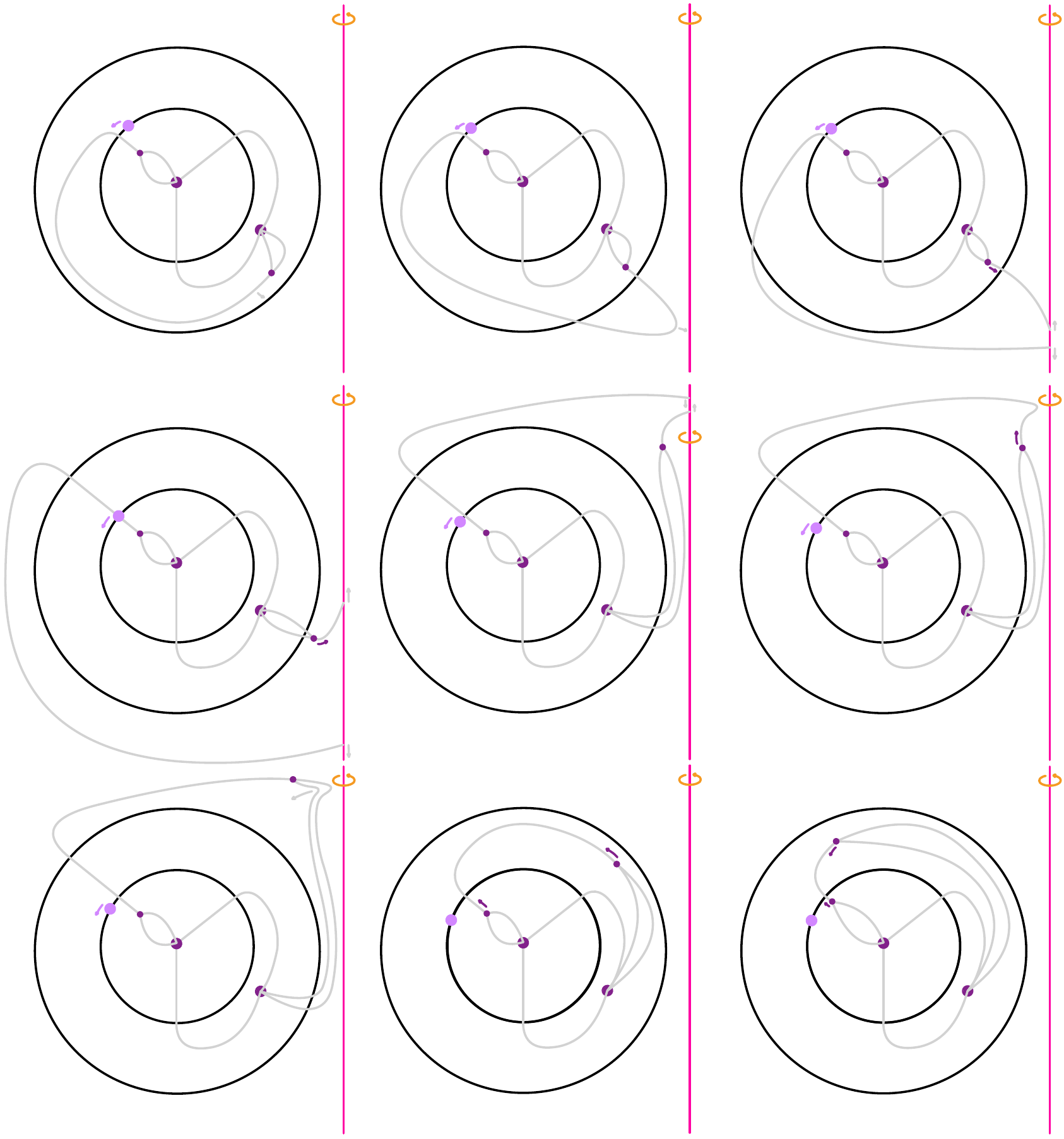}
        \centering{}\caption{The 1st step in taking \ref{Start}'s $U^\text{mem}(C_2^f)\psi$ into \ref{End}'s, omitting both \ref{Start} and \ref{End}'s last (10th) frame as it is identical in both cases. This first step corresponds in the 3D picture to an isotopy of a 1-morphism wire, which in the cyclic movie presentation causes the 1-morphism vertex on the bottom of the third frame start moving along one of its outgoing object wires during the latter's slide along the Kirby wire, instead of happening only after the slide is done.}\label{deformation 1}
\end{figure}

\begin{figure}[H]
        \includegraphics[width=1\textwidth]{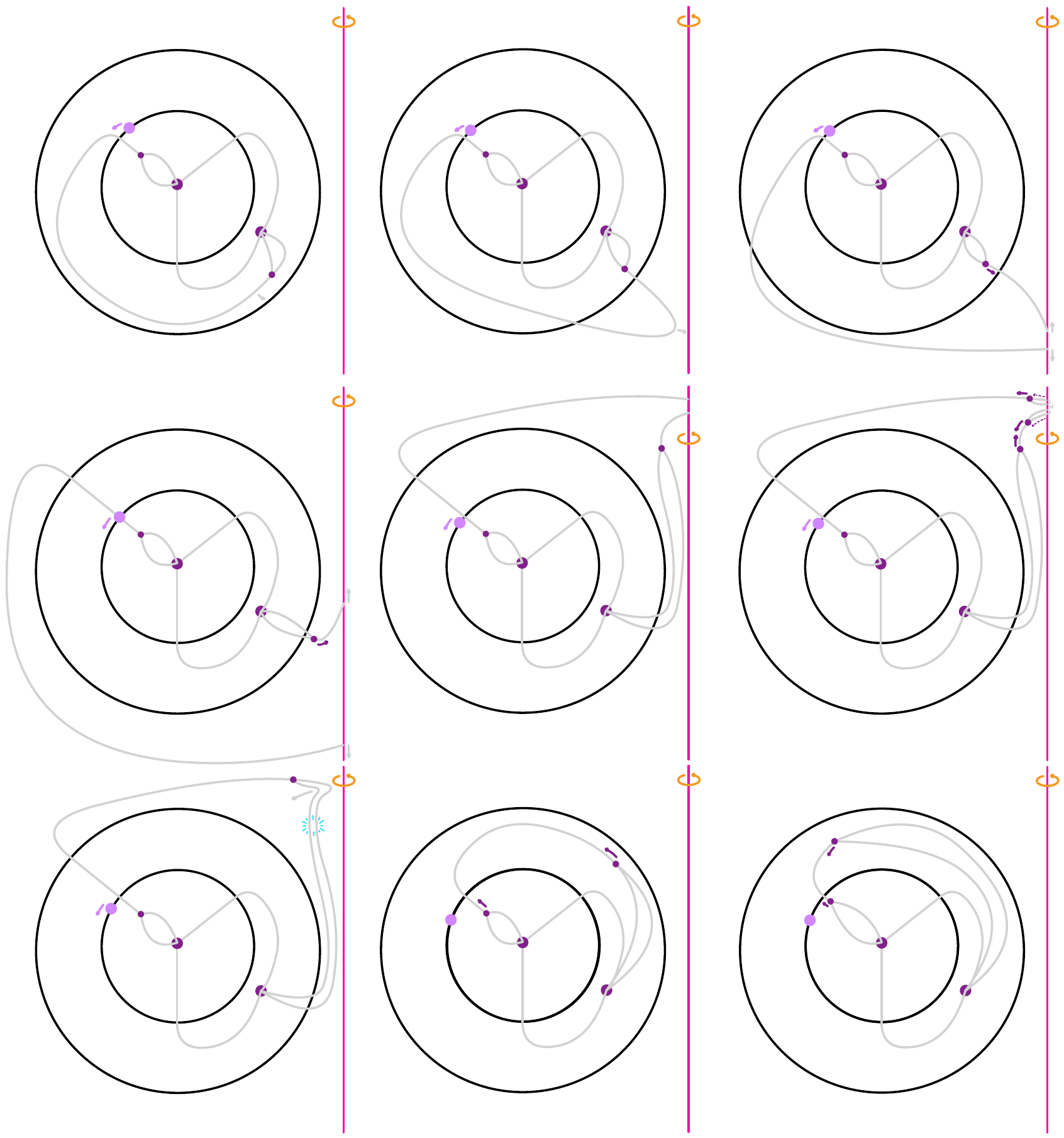}
        \centering{}\caption{The 2nd step in taking \ref{Start}'s $U^\text{mem}(C_2^f)\psi$ into \ref{End}'s, omitting the last frame as in \ref{deformation 1}. In this 2nd step we apply the $\sum_fd(f)\summedleftcurve=\sum_{f,f'}d(f)d(f')\leftcollapse$ step of the proof of property 3 of the Kirby colors, which in the cyclic movie amounts to introducing a dual pair of 1-morphism vertices in the 6th frame (created from a pair of contracted 2-morphism vertice on the Kirby wire), then immediately annihilating the bottom pair in the 7th frame, which corresponds to a coevaluation 2-morphism.}\label{deformation 2}
\end{figure}

\begin{figure}[H]
        \includegraphics[width=1\textwidth]{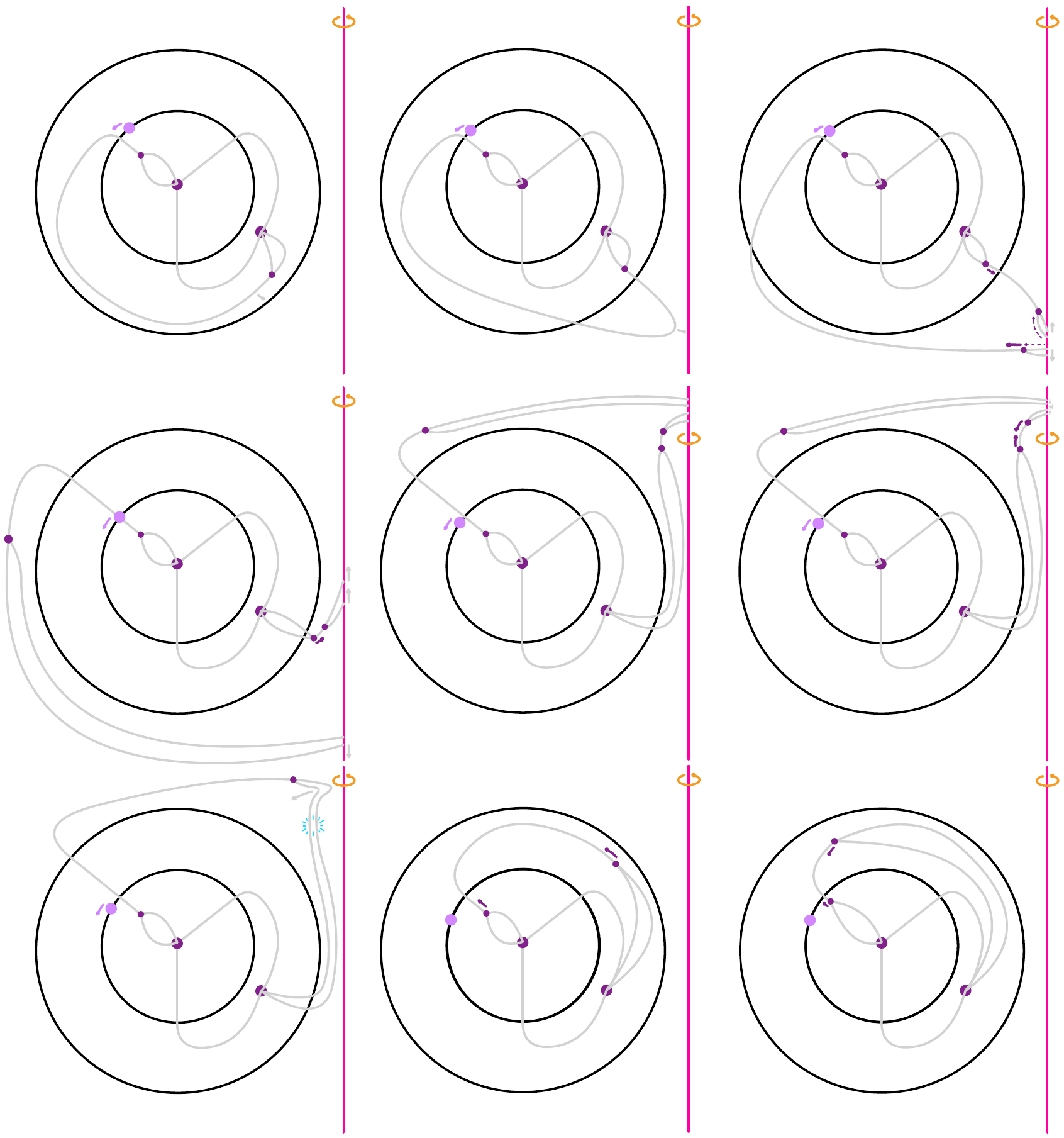}
        \centering{}\caption{The 3rd step in taking \ref{Start}'s $U^\text{mem}(C_2^f)\psi$ into \ref{End}'s, omitting the last frame as in \ref{deformation 2}. In this 3rd step we isotope 1-morphism wires in the 3D picture, which in the cyclic movie presentation makes the pair creation event from step 2 occur before the slide along the Kirby wire (so that it occurs in the third frame). The slide is then performed with the source instead of the target of the 1-morphism vertices, as shown in the 4th, 5th and 6th frames, while the pair annihilation through the coevaluation 2-morphism remains in the 6th frame (i.e. after the slide). This step corresponds to the $\leftcollapse=\rightcollapse$ step of the proof of property 3 of the Kirby colors.}\label{deformation 3}
\end{figure}

\begin{figure}[H]
        \includegraphics[width=1\textwidth]{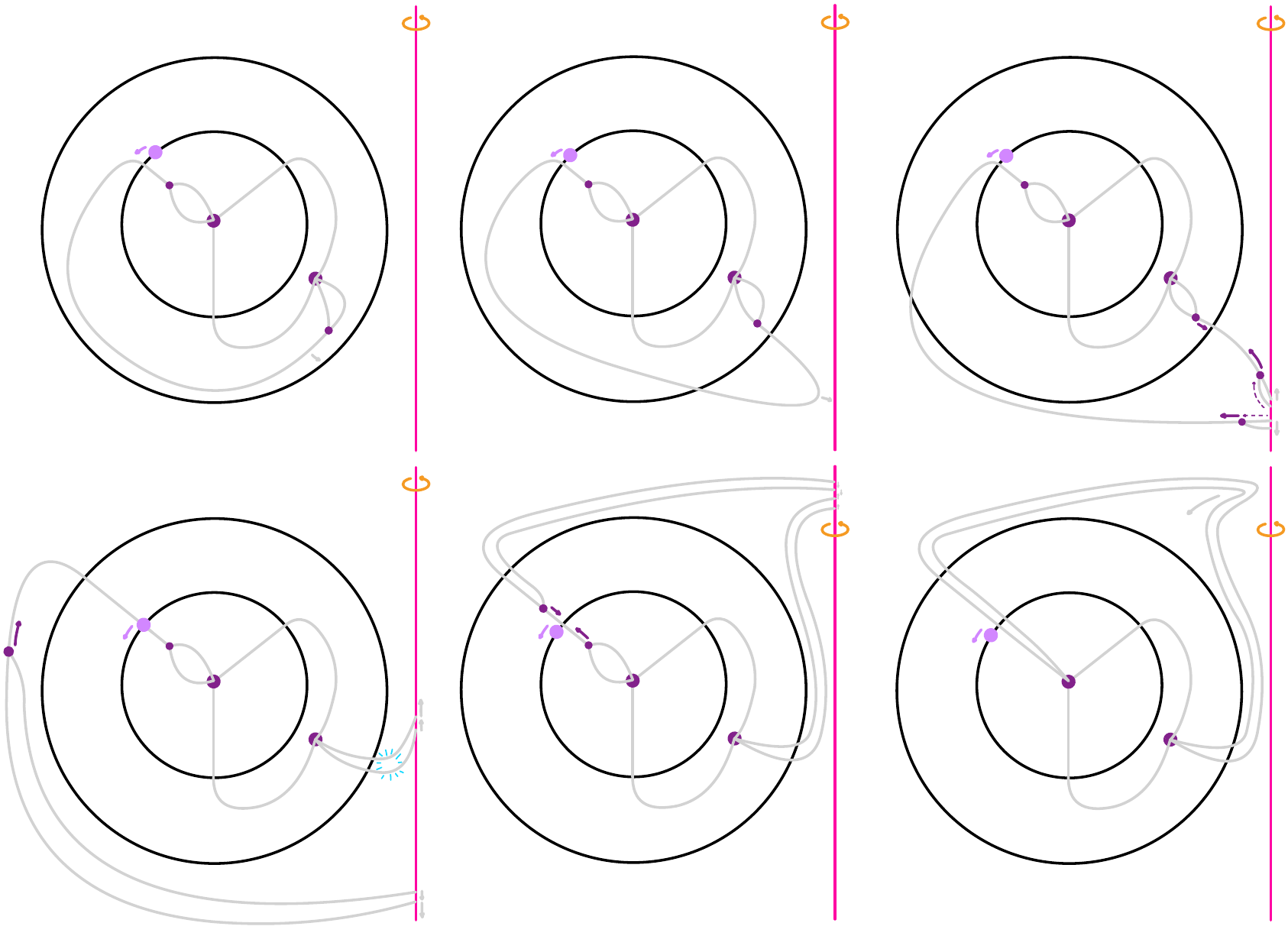}
        \centering{}\caption{The 4th step in taking \ref{Start}'s $U^\text{mem}(C_2^f)\psi$ into \ref{End}'s, omitting the last frame as in \ref{deformation 3}. In this 4th step we isotope 1-morphism wires in the 3D picture, which in the cyclic movie presentation makes the pair annihilation event occur immediately before the slide (i.e. in the third frame).}\label{deformation 4}
\end{figure}

\begin{figure}[H]
        \includegraphics[width=1\textwidth]{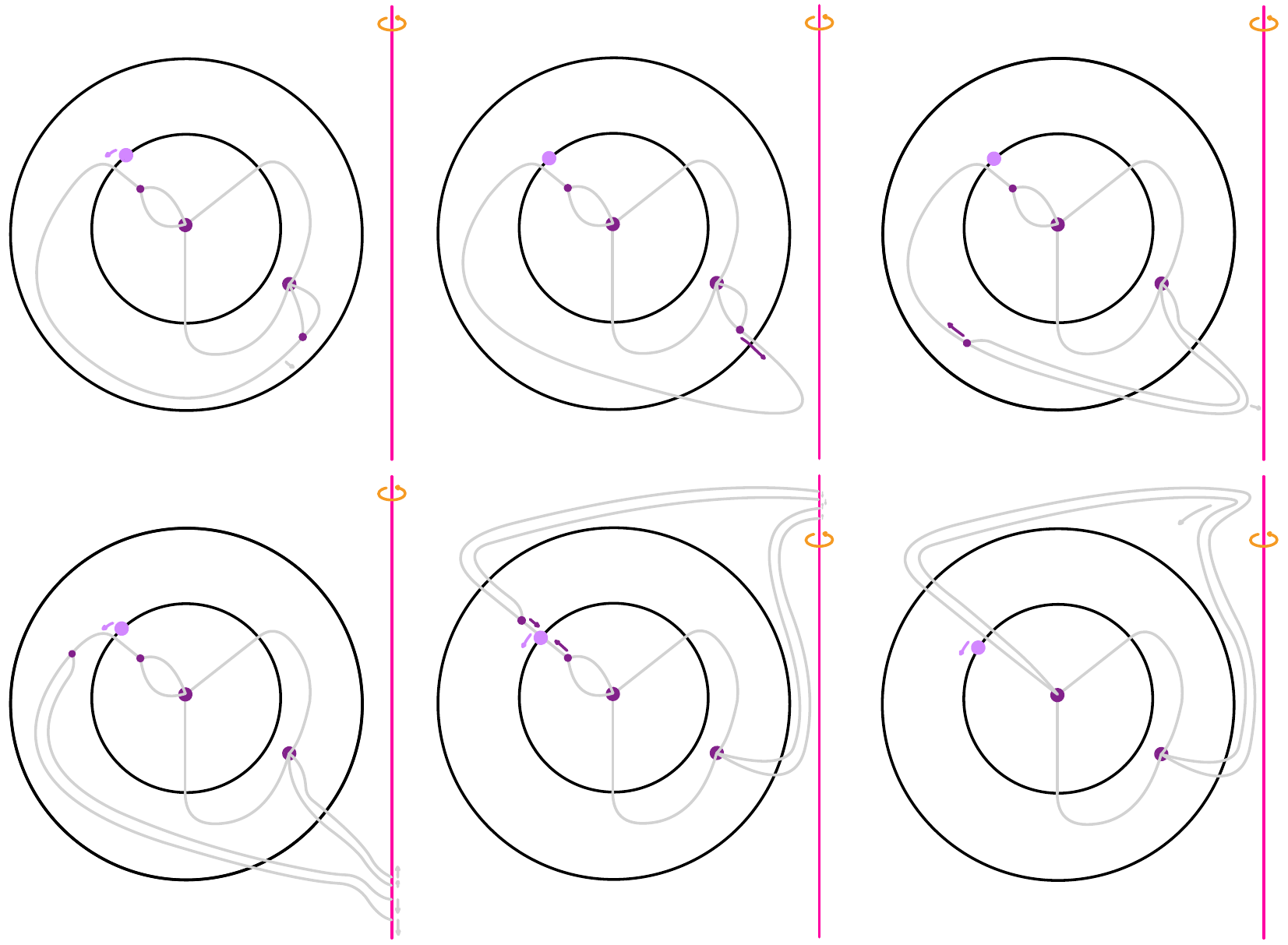}
        \centering{}\caption{The 5th step in taking \ref{Start}'s $U^\text{mem}(C_2^f)\psi$ into \ref{End}'s, omitting the last frame as in \ref{deformation 4}. In this 5th step we apply the $\sum_{f,f'}d(f)d(f')\rightcollapse=\sum_{f'}d(f')\summedrightcurve$ step of the proof of property 3 of the Kirby colors, which in the cyclic movie amounts to an operation inverse to the one done in the 2nd step, meaning we remove the pair creation event from the third frame as well as the annihilation event that followed it, replacing them by a motion of a corresponding 1-morphism vertex along the segment that's about to break (the motion occuring between the 2nd and 3rd frames of the current figure).}\label{deformation 5}
\end{figure}

\begin{figure}[H]
        \includegraphics[width=1\textwidth]{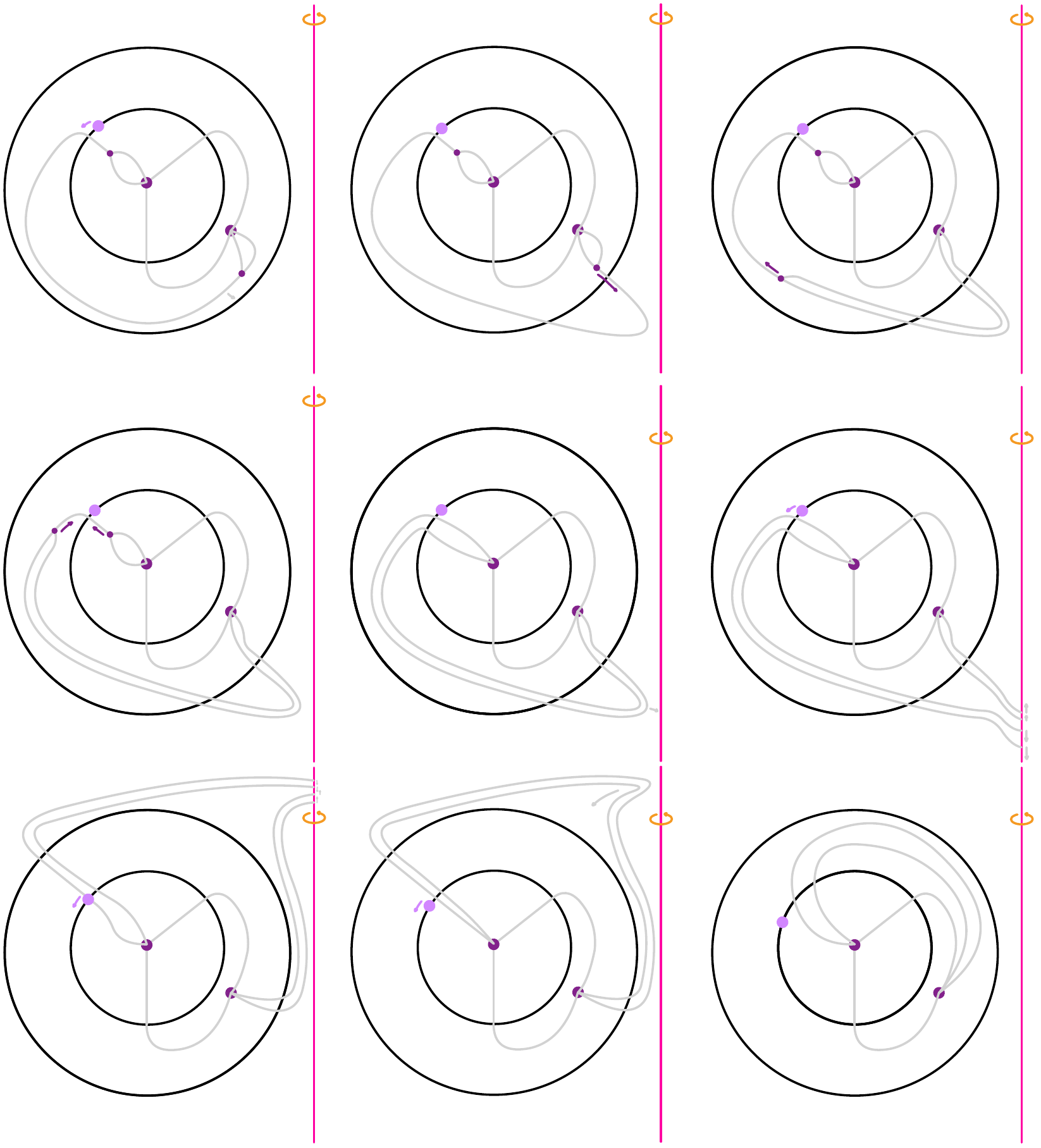}
        \centering{}\caption{Step 6. By a simple isotopy respecting the cyclic movie decomposition, we cause the 2nd type event of \ref{deformation 5} to occur before the special point collides with the corresponding pair of 1-morphism wire, whereas the slide occurs during their collision. We thereby obtain the above movie, which is clearly isotopic to \ref{End}.}\label{deformation 6}
\end{figure}

The above description for $U^\text{mem}(C_2^f)\psi$ made use of a specific choice of simple curve $\ell$, and so we should show that the resulting membrane-net is independent of this choice, which is equivalent to showing that isotopies of $\ell$ leave the membrane-net invariant. This boils down to showing that when $\ell$ crosses a 1-morphism vertex of $F$ during a (fiber) isotopy of $\ell$, the corresponding change to the membrane-net is trivial, which in the cyclic movie representation corresponds to exchanging the temporal order of a 2nd type event and a 3rd type event. Such an exchange is shown in figures \ref{Start}, \ref{End}, which are related by an isotopy of $\ell$ hence should correspond to equivalent membrane-nets, and this is a generic example in that the argument for their equivalence works identically for any other example, which is just an application of property 3 of the Kirby colors. To see this explicitly in the cyclic movie presentation for the example of figures \ref{Start}, \ref{End}, see figures \ref{deformation 1}, \ref{deformation 2}, \ref{deformation 3}, \ref{deformation 4}, \ref{deformation 5}, \ref{deformation 6}, which depict a six step deformation of \ref{Start} into \ref{End}.

\section{The 2-functor: adding spatial boundary conditions}\label{The 2-functor}

Our next step will be to add boundaries to the 1-functorial picture, turning our Atiyah-style TQFT into a (once-)extended TQFT, formally organized into a 2-functor $Z:\text{Bord}_{4,3,2}\to2\text{Vect}$, and we describe this extension both in the pinched and cornered versions of $\text{Bord}_{4,3,2}$. In either of these cases (pinched and cornered), we present both a purely combinatorial extension resembling lattice QFT which has the advantage of being manifestly finite (making it suitable for computer implementation) and a more intuitive skein-theoretic/membrane-net extension which has the advantage of being manifestly topological (making it more suitable for proving general properties and allowing for more natural/easy constructions), resulting in a total of 4 (nontrivially equivalent) extensions. Comparing to the rest of the literature on extended TQFT, our specific methods of extension are conceptually closest to the ideas of \cite{Walker06} and exhibit some of \cite{BK10,Bal10a,Bal10b,Kir11}'s flavor of extension. Our main method for both the once-extension and later the twice-extension ("the 3-functor", or "4-3-2-1 extension") can be roughly summarized as using categorified representation theory to quantize certain "classical TFTs".

We will begin by reviewing core data associated with 4-,3-,2-manifolds, then discuss certain gluing and composition operations on this core data, and finally show that (upon passing to the representation category) these constructions organize into a 2-functor, proving our TQFT is both temporally and spatially local\footnote{A full extension is required for full locality, so in this section we essentially only prove simultaneous locality in a temporal coordinate and in any single spatial coordinate of our choice, which is already quite a strong notion of locality.}. We will describe both the combinatorial and skein-theoretic/membrane-net versions of each component of this extension, which become isomorphic only once we pass to the representation categories.

\subsection{The core data - adding spatial boundary conditions}

\subsubsection{The set of BCs on a surface $\mathcal{B}$ and the (geometric) state spaces $H$}\label{3manwithboundary}
Let $S$ be an ordered oriented combinatorial surface. We can define the set of \emph{boundary conditions on $S$} (BCs for short) $\mathcal{B}(S)$ to be the set of $\mathcal{C}$-states on $S$. We then get for every (ordered oriented) combinatorial 3-manifold $(M,\Delta)$ (where $M$ is the underlying manifold and $\Delta$ is the chosen combinatorial structure) and BC $B\in\mathcal{B}(\partial M)$ a vector space $H(M,\Delta,B)$ defined like the $H(M)$s from the previous section, except that instead of $\oplus$ing over all $\mathcal{C}$-states on $M$ we $\oplus$ only over those $\mathcal{C}$-states that restrict to $B$ on $\partial M$. Clearly, $H(M,B)$ depends on the interior triangulation of $M$, so we need to define an appropriate generalization of the $\tilde{U}_{\Delta\Delta}$ projectors to obtain an analogue of the $\mathcal{H}$ subspaces for this more general setting of 3-manifolds with boundary.

\subsubsection{The membrane-net version of the set of BCs: the set of boundary foams $\mathcal{B}^\text{mem}$}\label{boundaryfoam-BC interaction}
Given a closed oriented surface $S$, we define the set of \emph{boundary foams} $\mathcal{B}(S)$ to be the set of embedded 1D cell complexes whose edges and vertices are labeled by objects and 1-morphisms (respectively) satisfying compatability conditions analogous to our construction of $\text{Foam}(M)$: each vertex comes with a homeomorphism of its neighborhood into the disk $D^2$ which takes that neighborhood to a progressive diagram (in the sense of BMS) and we demand that the 1-morphism label indeed lives in the right Hom-category for this diagram to make sense in $\mathcal{C}$. A useful variant of the above set is $\mathcal{B}^\text{mem}_\text{tri}(S)\subset\mathcal{B}^\text{mem}(S)$, defined as the subset consisting of boundary foams whose vertices are trivalent, whose Poincare dual is a triangulation\footnote{This is a technical non-degeneracy condition that we will get rid of later on. For now, note that any trivalent boundary foam which doesn't satisfy this condition can be completed to a triangulation by adding identity edges and identity vertices, and these will eventually not affect anything.} and whose (object and 1-morphism) labels are all simple. We will call the elements of $\mathcal{B}^\text{mem}_\text{tri}(S)$ trivalent boundary foams, implicitly assuming the latter two conditions.

Let $\Delta$ be a combinatorial structure on $S$. There is a close relationship between $\mathcal{B}(S,\Delta)$ and $\mathcal{B}^\text{mem}_\text{tri}(S)$: we will later see that they are naturally the object sets of equivalent 1-categories, and that there is a larger category whose objects are $\mathcal{B}^\text{mem}(S)$ which realizes the category defined by $\mathcal{B}^\text{mem}_\text{tri}(S)$ as a subcategory with the same Cauchy completion. For now, note that every $B\in\mathcal{B}(S,\Delta)$ determines a family of trivalent boundary foams $\Delta(B)\subseteq\mathcal{B}^\text{mem}_\text{tri}(S)$ as follows. A boundary foam $F\in\mathcal{B}^\text{mem}_\text{tri}(S)$ lies in $\Delta(B)$ iff:
\begin{enumerate}
    \item It does not intersect $\Delta^0$.
    \item It has a single wire intersecting every edge $e\in\Delta^1$ transversally, and this wire must be labeled by $B(e)$.
    \item It has a single vertex in the interior of every 2-simplex $s\in\Delta^2$, and this vertex must be labeled by the 1-morphism $B(s)$.
\end{enumerate}
In other words, $F\in\Delta(B)$ iff the underlying embedded complex is Poincare dual to $\Delta$ and its labels are inherited from the corresponding dual simplices. The above family of trivalent boundary foams is closed under isotopies that respect the above three conditions, so it can be naturally endowed with the structure of an "infinite dimensional manifold" in a diffeological fashion (see appendix \ref{contract}). We will say that a trivalent membrane-net $F$ \emph{respects a triangulation $\Delta$} (or that $\Delta$ respects $F$) if $F$ satisfies the above conditions for some partial state $B$ on $\Delta$. Notice that for fixed $\Delta,F$ this partial state is unique (we can fix it by looking at intersections of $F$ with components of $\Delta$), so we get a well-defined map $\__\Delta:F\mapsto F_\Delta$ taking trivalent boundary foams to partial states, and this map satisfies $F\in\Delta(F_\Delta)$. We will denote the subset of (trivalent) boundary foams that respect a given triangulation $\Delta$ by $\mathcal{B}^\text{mem}_\Delta(S)\subseteq\mathcal{B}^\text{mem}_\text{tri}(S)$

\subsubsection{Getting rid of the 3D geometry (from $H$ to $\mathcal{H}$)}
\begin{figure}[H]
        \includegraphics[width=1\textwidth]{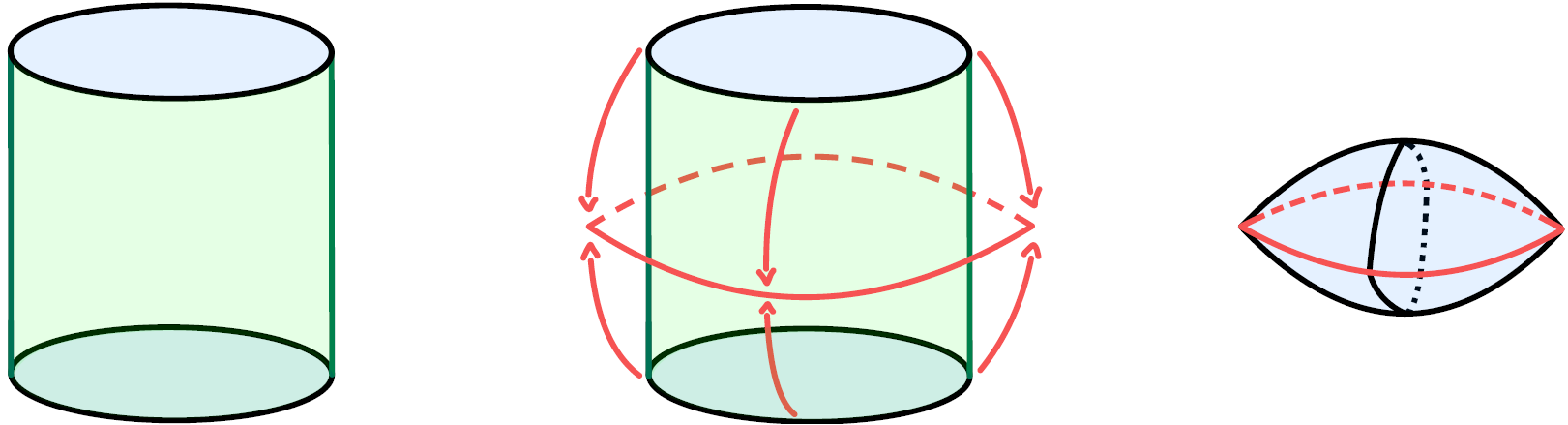}
        \centering{}\caption{An unpinched 3-cobordism (cylinder on the left) has three boundary components that intersect each other along their boundary - the source and target 2-manifolds $\partial_1 C, \partial_2 C$ (blue disks) don't intersect and the side of the 3-cobordism $\partial C=\partial\partial_iC\times[0,1]$ (the green hollow cylinder) intersects both the source and target 2-manifolds along their boundary $\partial\partial_1 C\cong\partial\partial_2 C$. To get the pinched version we identify the side(s) with $\partial _iC$ and in particular identify $\partial\partial_1 C$ with $\partial\partial_2 C$ (the blue region collapses to the grapefruit-colored circle in the middle figure along the grapefruit-colored arrows). The resulting pinched 3-cobordism (on the right) has two boundary components (blue disks on the right) intersecting only along their shared boundary (grapefruit-colored circle on the right), which we call the \emph{crease}. Though this is a well-defined operation in the PL setting, we won't have to use it in our constructions - we can just take the original cobordism $C$ and redefine its two boundaries by extending $\partial_1C$'s and $\partial_2C$'s definitions to include $\partial\partial_1C\times[0,\frac{1}{2}],\ \partial\partial_2C\times[\frac{1}{2},1]$ (respectively).}\label{pinching}\label{pinchanatomy}
\end{figure}

For an oriented 3-manifold (with boundary) $M$ and two (ordered) combinatorial structures $(\Delta,\Delta')$ of $M$ that agree on its boundary (that is, $\Delta|_{\partial M}=\Delta'|_{\partial M}$), we can define the "pinched cylinder" $I^\Delta_{\Delta'}$ to be an (ordered oriented) combinatorial 4-cobordism with underlying topology $M\times_{\text{pinched}}[0,1]$ where the "pinched" product means the boundary of this manifold decomposes into $(M\times\{0\})\cup_{\partial M}(-M\times\{1\})$, and the $\cup_{\partial M}$ symbol means that the two copies of $M$ on the boundary of $I^\Delta_{\Delta'}$ intersect along their (identical) boundaries but are disjoint elsewhere. Intuitively, whereas the usual definition of a product manifold would result in a boundary:

\begin{equation}
    (M\times\{0,1\})\cup(\partial M\times [0,1]),
\end{equation}
to get the pinched version we "pinch" the 3-submanifold $\partial M\times [0,1]$ on the boundary into the surface $\partial M$ as illustrated (one dimension down) in figure \ref{pinching}. The combinatorial structure of $I^\Delta_{\Delta'}$ is defined to be $\Delta$ on $M\times\{0\}$, $\Delta'$ on $M\times\{1\}$ and defined arbitrarily in the interior of $I^\Delta_{\Delta'}$, with the agreement condition on $\Delta,\Delta'$ ensuring there is such a combinatorial structure. Note that $I^\Delta_\Delta$ is the identity in the combinatorial analog of the category of pinched cobordisms. For a more careful formalization of pinched products we refer the reader to \cite{MW12}, and we will often assume that the crease had been smoothed out when working with smooth manifolds. In the PL setting we can smooth out such creases in a rather natural way once we pick a combinatorial structure.

Using the pinched cylinders we can define a map:

\begin{equation}
    \tilde{U}_{\Delta'\Delta}(M,B):H(M,\Delta,B)\to H(M,\Delta', B)
\end{equation}
whose matrix elements $\langle \psi_2|\tilde{U}_{\Delta'\Delta}(M,B)|\psi_1\rangle$ are computed by fixing the classical states on $M\times\{i\}$ to be $|\psi_i\rangle$\footnote{Note that the fact that the $|\psi_i\rangle$s both restrict to $B$ on their boundary was crucial for this to make sense.} then computing the state-sum-with-boundary on $I^\Delta_{\Delta'}$ as in the 1-functorial section. Once again, this defines $\tilde{U}_{\Delta'\Delta}(M,B)$ between pairs of summands $H(M,\Delta,\Gamma_1,B),H(M,\Delta',\Gamma_2,B)$ indexed by partial states $\Gamma_i$ on the boundaries $\partial_iC$ that restrict to $B$ on the crease, and this extends by linearity to a full definition of $\tilde{U}_{\Delta'\Delta}(M,B)$ on the direct sums $H(M,\_,B)=\bigoplus_\Gamma H(M,\_,\Gamma,B)$.

Now that we have a generalization of the $\tilde{U}$ maps to the setting of 3-manifolds with boundary, we can define $\mathcal{H}(M,B)$ to be the image of $\tilde{U}_{\Delta\Delta}(M,B)$ (or even $\tilde{U}_{\Delta'\Delta}(M,B)$) for some arbitrary $\Delta$ on $M$. Due to the same set of arguments as in the 1-functorial section, even though $\mathcal{H}(M,B)=\text{Im}\tilde{U}_{\Delta\Delta}(M,B)$ is explicitly defined using a specific combinatorial structure $\Delta$, the canonical $\tilde{U}_{\Delta'\Delta}(M,B)$ maps interpolate isomorphically between the different definitions of $\mathcal{H}(M,B)$ and they invert each other, getting rid of the dependence on the combinatorial data in a well-defined manner. As mentioned in the digression in the 1-functorial section, the intrinsic property that allowed this was the contractibility of a certain groupoid (the one whose 1-morphisms were the $\tilde{U}$ maps).

\subsubsection{The membrane net version of $\mathcal{H}(M,B)$: the space(s) of membrane-nets with boundary $\mathcal{H}^\text{mem}(M,F)$ and $\mathcal{H}^\text{mem}_\Delta(M,B)$}
There are three approaches for adding boundaries to the membrane-net spaces, two of which are equivalent and more natural/well-behaved from the point of view of categorification and from a physical point of view, while the third (somewhat naive) approach is a (very) coarse quotient of the other two.

Recall that $\mathcal{H}(M)\cong\mathcal{H}^\text{mem}(M)$ for closed 3-manifolds (where the latter is the space of membrane-nets on $M$), and the map implementing this canonical isomorphism takes a state $|\psi\rangle\in\mathcal{H}(M)$ to the membrane net that locally agrees with $|\psi\rangle$ when restricted to specific $k$-simplices\footnote{This was a well defined map since the graphical calculus of the pivotal 2-category $\mathcal{C}$ in the ball represents it faithfully and membrane-nets were defined up to isotopies and up to local relations holding in $\mathcal{C}$.}. Our proof that this map is an isomorphism easily generalizes to the case of combinatorial 3-manifolds with boundary $(M,\Delta)$: the product of $\berkanan_v$ operators over all interior vertices in a triangulation $\Delta$ of a 3-manifold with boundary $M$ which comes with a fixed BC $B\in\mathcal{B}(\partial M)$ corresponds precisely to an application of a pinched cylinder projector (taking $H\to\mathcal{H}$), and the same proof using local and global Kirby colors shows that $\prod_{v\in(\Delta/\partial M)^0}\berkanan_v$ exactly removes all conditions on the membrane-nets forced by the interior simplicial complex, keeps the boundary condition $B$ untouched and does nothing else. We thus find that $\mathcal{H}(M,B)$ is canonically isomorphic to the space of membrane-nets on $M$ \emph{respecting $(\Delta,B)$}, denoted $\mathcal{H}^\text{mem}_{\Delta|_{\partial M}}(M,B)$ and constructed explicitly as follows (where from now on $\Delta$ is short for $\Delta|_{\partial M}$ since the interior triangulation is no longer relevant):

\begin{enumerate}
    \item Begin with $\text{Foam}(M,\Delta)$, the set of foams $\psi$ on $M$ whose boundary restriction $\psi|_{\partial M}$ is a boundary foam respecting $\Delta$.
    \item Restrict to the subset $\text{Foam}(M,\Delta,B)\subseteq\text{Foam}(M,\Delta)$ consisting of those $F$s whose boundary restriction satisfies $\psi|_{\partial M}\in\Delta(B)$\footnote{As in many formalizations of similar graphical calculi, we should also fix a germ of sheets and wires near $\partial M$, say by using the implicit choices of collars to straighten the sheets and wires ending on $\partial M$ w.r.t to the collar direction in some fixed sub-interval of the collar. Such technicalities will remain implicit in this text.}.
    \item Take the free span $H^\text{mem}_\Delta(M,B)\coloneqq\mathbb{C}\left[\text{Foam}(M,\Delta,B)\right]$.
    \item Quotient by the same local relations $D(M)$ as in the case of membrane-nets on closed 3-manifolds, considering only those relations coming from balls in the interior of $M$ (so in particular these allow for isotopies that fix the boundary).
    \item Quotient also by isotopies of foams that aren't trivial on the boundary, so long as they preserve the $\psi|_{\partial M}\in\Delta(B)$ condition in every frame of the isotopy (so we allow for the boundary to move smoothly inside the diffeological space $\Delta(B)$).
\end{enumerate}
In other words, $\mathcal{H}^\text{mem}_{\Delta|_{\partial M}}(M,B)$ allows for isotopies of the boundary foam that respect the boundary triangulation in a mild way (preventing only certain "large" isotopies) but doesn't allow any local relations that change the combinatorial structure/labels of the boundary foams, and defined exactly like before regarding local relations in the interior of $M$.

The above description is almost triangulation independent: the resulting $\mathcal{H}^\text{mem}_{\Delta|_{\partial M}}(M,B)$ space depends only on the family of boundary foams $\Delta(B)$ itself. We eventually wish to completely get rid of $\Delta$ in the membrane-net setting, so the natural solution is to just reassign the role that $\Delta(B)$ plays in the definition to some other natural set of boundary foams unrelated to $\Delta$.

For instance, we may define a refined collection of spaces $\mathcal{H}^\text{mem}(M,F)$ by replacing $\Delta(B)$ by a singleton $\left\{F\right\}$, meaning we take the free span on those foams that restrict to $F$ on $\partial M$ and quotient out by all local relations in interior balls without allowing any boundary manipulation. This is much more rigid than the above triangulated version and as a result we see that we have a huge collection of vector spaces, one for each boundary foam $F\in\mathcal{B}^\text{mem}(S)$ (even non-trivalent ones). It is straightforward to show (using the contractibility of $\Delta(B)$) that this more rigid/refined notion is canonically isomorphic to the triangulated version for any triangulation $\Delta$ that an $F\in\mathcal{B}^\text{mem}_\text{tri}(S)$ respects, where the isomorphism takes the membrane-net to itself except now it is interpreted as an element of $\mathcal{H}(M,\Delta,F_\Delta)$.

One can similarly show that under arbitrary isotopies of the boundary foam the $\mathcal{H}^\text{mem}(M,F)$ spaces change into isomorphic vector spaces. It is then tempting to attempt an argument similar to the one for removing the triangulation dependence $H\to\mathcal{H}$ using the $U$ maps, to try to replace the rigid boundary foams by isotopy equivalence classes of boundary foams. However, the linear isomorphisms induced on the vector spaces depend in a nontrivial way on the specific path of deformations generating the isotopy! As we will see in detail later\footnote{we postpone an extensive discussion for later since the action of isotopies will be part of a larger, more useful and important structure - the categorified action of cylinder categories.}, in general there is an infinite discrete family of canonical isomorphisms between two such $\mathcal{H}^\text{mem}(M,F)$s, none of which is more "natural" than the other. Another way of describing the situation (more familiar to physicists and geometers) is that $F\mapsto\mathcal{H}^\text{mem}(M,F)$ defines a smooth vector bundle over the "infinite-dimensional manifold" $\mathcal{B}^\text{mem}(M)$ (which as we mentioned before can be naturally endowed with a diffeological structure, hence formalizing the notion of smoothness on such an infinite dimensional manifold), and paths in $\mathcal{B}^\text{mem}(M)$ (defined by isotopies) lift to linear isomorphisms of the fibers through a canonical flat connection, but this connection has nontrivial monodromies in general. The resulting countable families of isomorphisms will be finitely presented in an appropriate sense and every triangulation will yield a (different) finite presentation, exemplifying the slogan that "the membrane-net version is manifestly topological while the combinatorial version is manifestly finite". For now we have to work with rigid $F$s in the membrane-net setting if we prefer not to choose a triangulation.

In the membrane-net setting, the $\mathcal{H}^\text{mem}(M,F)$ spaces (those with rigid $F$) are more natural and so we will always refer to them by default, unless a combinatorial structure on the boundary is explicitly mentioned as in the notation $\mathcal{H}^\text{mem}(M,\Delta|_{\partial M},B)$ or $\mathcal{H}^\text{mem}_{\Delta|_{\partial M}}(M,B)$.

\subsubsection{Time evolution operators in the presence of a boundary (from $\tilde{U}$ to $U$) - pinched version}\label{pinched4cob}

Similarly to the $\tilde{U}$s defined on cylinders, we can also define $\tilde{U}(C,\Delta,B)$ for an arbitrary pinched 4-cobordism $C:M_1\Rightarrow M_2$ between (ordered oriented) combinatorial 3-manifolds $M_1,M_2$ sharing a boundary, and once again these $\tilde{U}(C)$s depend on the combinatorial structure $\Delta$ only through its restrictions to the boundaries $\Delta_i\coloneqq\Delta|_{M_i}$ (which satisfy $\Delta_1|_{\partial M_1}=\Delta_2|_{\partial M_2}$ since $\partial M_1=\partial M_2$). Upon restricting from the $H$s to the $\mathcal{H}$s, these $\tilde{U}$s become the appropriate analogs of the $U$s, defining time evolution operators $U(C,B):\mathcal{H}(M,B)\to\mathcal{H}(M',B)$ that are not sensitive to the combinatorial structure in the interior of $M_1,M_2$ due to the same argument as in the 1-functorial section. However, they are still sensitive to the combinatorial structure on the boundary of $M_1,M_2$, since even the pinched cylinder maps $\tilde{U}(M_i,\Delta_i,\Delta'_i,B)$ that interpolate between different interior triangulations of $M_i$ were only defined for fixed boundary triangulation $\Delta_i|_{\partial M_i}=\Delta'_i|_{\partial M_i}$ (and we also used the triangulation of $\partial M_i$ to define the boundary condition $B$ itself). We would eventually like to get rid of the boundary combinatorial structure, but for now we have to work with such structures, and we will later show that they only affect things up to an appropriate notion of equivalence.

The boundary combinatorial structure $\Delta|_{\partial M}$ in $\mathcal{H}^\text{mem}_{\Delta}(M,B)$ is truly just convenient scaffolding: as we mentioned regarding the (isomorphic) membrane-net version $\mathcal{H}^\text{mem}(M,F)$, the state spaces depend on the BC $B\in\mathcal{B}(\partial M,\Delta)$ only through the family of trivalent boundary foams it represents. We can partially go in the other direction - starting with a trivalent boundary foam and recovering a labeled triangulation - which we need to do in order to transfer the $U(C,B)$ maps to the membrane-net description. Let us describe how to perform this change of settings. Given a trivalent boundary foam $F\in\mathcal{B}^\text{mem}_\text{tri}(M,F)$, we can define a map:
\begin{equation}
    U^\text{mem}_\Delta(C,F):\mathcal{H}^\text{mem}(M,F)\to\mathcal{H}^\text{mem}(M',F)
\end{equation}
as follows:
\begin{itemize}
    \item Choose an arbitrary triangulation $\Delta$ that $F$ respects. The family of possible choices is precisely the collection of triangulations Poincare dual to $F$.
    \item $F$ induces a partial state $F_\Delta$ on $\Delta$ as mentioned before.
    \item Given a pair of membrane-nets $\psi\in\mathcal{H}^\text{mem}(M,F),\ \psi'\in\mathcal{H}^\text{mem}(M',F)$, we can canonically identify them with states $|\psi\rangle\in\mathcal{H}(M,F_\Delta),\ |\psi'\rangle\in\mathcal{H}(M',F_\Delta)$.
    \item Define the $\psi'$-$\psi$ matrix element of $U^\text{mem}_\Delta(C,F)$ to be $\langle\psi'|U(C,F_\Delta)|\psi\rangle$.
\end{itemize}
A priori, it appears $U^\text{mem}_\Delta(C,F)$ might be sensitive to the choice of $\Delta$. However, it turns out not to be the case, so we may as well forgo the $\Delta$ from the notation, writing $U^\text{mem}(C,F)$ instead of $U^\text{mem}_\Delta(C,F)$. There are three ways to see why this is true. First, note that the combinatorics of $\Delta$ are completely determined by the condition of $\Delta$ being Poincare-dual to $F$, and the definition of $U(C,F_\Delta)$ only uses the combinatorics and labels themselves and not the specific embedding of the triangulation, hence $U^\text{mem}_\Delta$ is independent of the choice of $\Delta$. The second way to see this is by direct computation: similarly to the case of 4-cobordisms between closed 3-manifolds we can decompose any 4-cobordism (even pinched/with corners) into handle attachments, the corresponding linear maps computed in the closed 3-manifold case had a membrane-net description affected only by the parts of the foam that are in the vicinity of the attaching sphere (which doesn't intersect the boundary of $M$) and the derivation of that description works here identically, so in particular the boundary data can be ignored when computing these maps. The third way to see this uses the full structure of the to-be-defined $Z_2$ as a once-extended TQFT, an approach we will not explore in this paper.

Note that since the handle attachment map descriptions generalize straightforwardly to non-closed 3-manifolds (as mentioned in the above paragraph), we can use them as a \emph{definition} for $U^\text{mem}(C,F)$, which coincides with the combinatorial definition when $F$ is trivalent but works also when $F$ is not trivalent. While this seems like an piece of data that did not exist in the combinatorial setting, we will later see that the maps in the trivalent case determine the non-trivalent cases uniquely.

\subsubsection{Identity states}
To define the $U$ maps for unpinched cobordisms we will need an extra tool which will appear again in a few places: \emph{the identity states}. Given a closed oriented surface $S$ and a boundary foam $F\in\mathcal{B}^\text{mem}(S)$, we define the identity state $1_F\in\mathcal{H}^\text{mem}(S\times[0,1],F,F)$ to be the membrane-net defined by the foam $F\times [0,1]\subseteq S\times[0,1]$. In every disk $D\subseteq S$, this membrane-net simply stretches the 1-morphism diagram $F\cap D\times\{0\}$ into an identity 2-morphism connecting this diagram in the source to an identical diagram $F\cap D\times\{1\}$ in the target.

In the combinatorial version, the closed oriented surface $S$ comes with a combinatorial structure $\Delta$, so we will define for every BC $B\in\mathcal{B}(S,\Delta)$ an identity state $|1_B\rangle\in\mathcal{H}(S\times[0,1],B,B)$. There are two equivalent ways of defining this state. One way to do so is to pick a boundary foam $F\in\Delta(B)$ (which satisfies $F_\Delta=B$ by construction), use the membrane-net definition for $1_F$ then use the canonical isomorphism $\mathcal{H}(M,F_\Delta,F_\Delta))\cong\mathcal{H}^\text{mem}(M,F,F)$ to get a state $|1_F\rangle\in\mathcal{H}(S\times[0,1],F_\Delta,F_\Delta)=\mathcal{H}(S\times[0,1],B,B)$. While this seems to depend on the choice of $F$, the different $F$s in $\Delta(B)$ are related by local isotopies that can always be extended to an isotopy of the membrane-net $1_F$, so the resulting states are identical.

\begin{figure}[H]
        \includegraphics[width=0.8\textwidth]{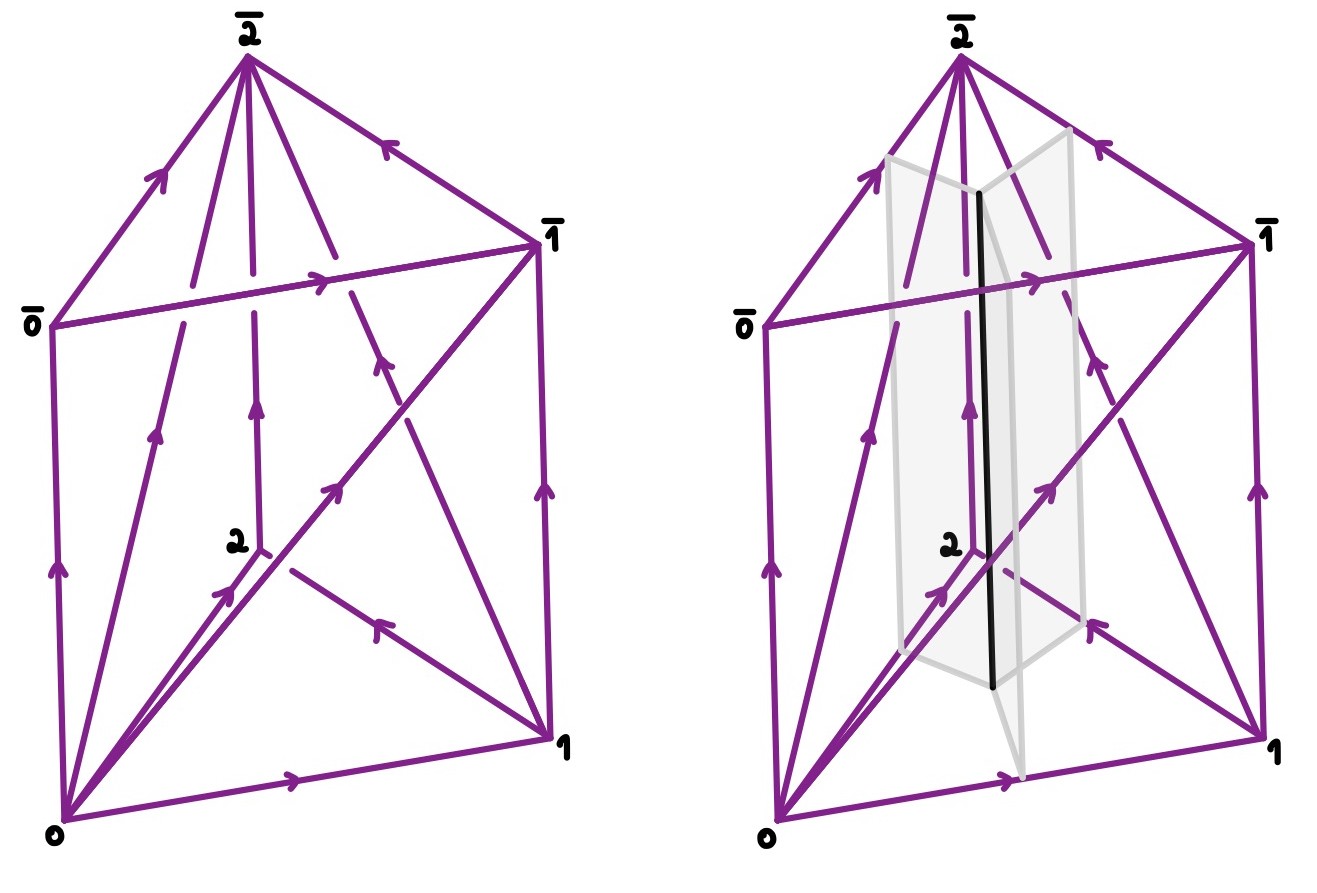}
        \centering{}\caption{On the left is shown the choice of $\Delta'$ above each triangle $[ijk]\in\Delta\times\{0\}$ (where in the figure we chose $[ijk]=[012]$ arbitrarily). Note that the diagonal edge above each $[ij]$ always goes from $i$ to $\overline{j}$, so these prisms glue nicely to a well-defined triangulation of the entire cylinder $S\times[0,1]$. On the right is drawn the membrane-net description $1_F$ of the state $|1_B\rangle=|1_{F_\Delta}\rangle$, showing that the two definitions coincide.}\label{cylinder-extended combinatorics}
\end{figure}

Alternatively, we can avoid using the membrane-net description by equipping $S\times[0,1]$ with the combinatorial structure $\Delta'$ shown in figure \ref{cylinder-extended combinatorics}, which defines for every 2-simplex $s\in\Delta^2$ the combinatorial structure of $s\times[0,1]$ in a way that glues nicely along the three faces $\partial s\times[0,1]$. To define the order $o'$ on the vertices of $S\times[0,1]$, note that the combinatorial structure on $S$ includes an order $o$ on its vertices. We define the order on $S\times\{0\}$ to be $o$ and the order on $S\times\{1\}$ to be $\overline{o}\coloneqq o+|\Delta^0|$, so in particular the induced order on the boundaries $S\times\{i\}$ is the original order $o$. The orientations of the edges shown in figure \ref{cylinder-extended combinatorics} are then those induced by the order $o'$.

We can now use $\Delta'$ to define $|1_B\rangle$ explicitly as the image of a specific state $|\phi_B\rangle\in{H}(S\times[0,1],\Delta',B,B)$ under the $\tilde{U}_{\Delta'\Delta'}(S\times[0,1],B,B)$ projector. $|\phi_B\rangle$ is defined on $\Delta'$ as follows:
\begin{itemize}
    \item The vertical edges $[i\overline{i}]$ are labeled by the identity object $1$.
    \item The labels on the horizontal edges $[ij]$ and $[\overline{i}\overline{j}]$ are identical and fixed by $B$ to be $B([ij])=B([\overline{i}\overline{j}])$.
    \item The labels on the diagonal edges $[i\overline{j}]$ are $B([ij])=B[\overline{i}\overline{j}])$. identical to the label on the horizontal edges below and above them.
    \item The labels on the triangles with vertical normals $[ijk],\ [\overline{ijk}]$ are fixed by $B$ to be $B([ijk])=B([\overline{ijk}])$.
    \item The labels on the pair of "mixed triangles" $[ij\overline{k}],\ [i\overline{j}\overline{k}]$ (those with diagonal normals) between each vertical triangle pair $[ijk],\ [\overline{ijk}]$ is the 1-morphism $B([ijk])=B([\overline{ijk}])$, identical to the corresponding vertical pair.
    \item The labels on the two triangles with horizontal normals $[ij\overline{j}],\ [i\overline{i}\overline{j}]$ between each horizontal edge pair $[ij],\ [\overline{ij}]$ are identity 1-morphisms\footnote{Note that those should truly be 2-monoidal unitors, not identity 1-morphisms, but as usual we omit unitors from the monoidal 2-categorical notation using the strictification theorem of tricategories.}:
    \begin{equation}
        |\phi_B\rangle([ij\overline{j}]):|\phi_B\rangle([ij])\Box |\phi_B\rangle([j\overline{j{}}])\to|\phi_B\rangle([i\overline{j}]) \quad = \quad 1_{B([ij])}:B([ij])\Box 1\to B([ij])
    \end{equation}
    \begin{equation}
        |\phi_B\rangle(i\overline{i}\overline{j}]):|\phi_B\rangle([i\overline{i}])\Box |\phi_B\rangle([\overline{i}\overline{j{}}])\to|\phi_B\rangle([i\overline{j}]) \quad = \quad 1_{B([ij])}:1\Box B([ij])\to B([ij])
    \end{equation}
    \item The labels on the three types of 3-simplices $[ijk\overline{k}],\ [ij\overline{j}\overline{k}],\ [i\overline{ijk}]$ are all identity 2-morphisms $1_{B(ijk)}$, and their sources/targets are all $B([ijk])$s ($\Box$ed with various identity 1-morphisms which can be removed).
\end{itemize}
The membrane-net description of the above state is then shown in the r.h.s of figure \ref{cylinder-extended combinatorics} (with identity objects/1-morphisms/2-morphisms not shown as allowed by the graphical calculus), which is precisely the $1_F$ described earlier. While this is essentially the simplest prescription, we could've used more intricate (and inhomogeneous) combinatorial structures - any choice works as long as the resulting membrane-net description coincides with the $1_F$ described earlier.

\subsubsection{Time evolution operators in the presence of a boundary (from $\tilde{U}$ to $U$) - with-corners/unpinched version}\label{4cobwithcorners}
We can define similar maps $U(C,B,B')$ assigned to a 4-cobordism with corners $C:M\Rightarrow M':S\to S'$ and indexed by BCs $B\in\mathcal{B}(S),\ B'\in\mathcal{B}(S')$, whose components $\langle \psi|U(C,B,B')|\phi\rangle$ are defined by fixing the states on the source and target to be $|\phi\rangle\in\mathcal{H}(M,B,B'),|\psi\rangle\in\mathcal{H}(M',B,B')$ (respectively), fixing the states on the sides to be the identity states $|1_{B_i}\rangle$ and computing the path integral as in the case of a 4-manifold with boundary (as we did in the 1-functorial section and in the pinched version of $U(C,B,B')$). Note that the result of this path-integral-with-boundary only depends on the $H\to\mathcal{H}$ projection of the complete state on the sides and so does not change if we pick a different triangulation realizing the same state (under the canonical equivalence of the different realizations of $\mathcal{H}$\footnote{Indeed, we can always apply a $\tilde{U}_{\Delta\Delta'}$ on one of the sides to interpolate between realizations of $|1_{B_i}\rangle$ on different combinatorial structures. This is equivalent to thickening the part of the boundary on which the old $|1_{B_i}\rangle$ sat by adding pentachora s.t. the outer side of the thickened region $I_{\Delta\Delta'}$ is the new combinatorial structure $\Delta'$ and fixing on this outer side a complete state that corresponds to the $\Delta'$ realization of the identity state, while the fixed condition on the inner boundary of the $I_{\Delta\Delta'}$ (i.e. the $\Delta$ realization) is relaxed and summed over (as usual when gluing pentachora). The new path-integral-with-boundary can then be computed by fixing the complete state $|\psi\rangle$ on the interior boundary of $I_{\Delta\Delta'}$ to be some arbitrary state in $\mathcal{H}$, computing the path-integral-with-boundary on the old cobordism $C$ with $|\psi\rangle$ where the old $|1_{B_i}\rangle$ once was, multiplying the resulting number by $\langle\psi|\tilde{U}_{\Delta\Delta'}|1_{B_i}\rangle$ (which is the result of the path integral on $I_{\Delta\Delta'}$), then summing over $|\psi\rangle$. However, by definition $\tilde{U}_{\Delta\Delta'}|1_{B_i}\rangle=|1_{B_i}\rangle$, so the result is the original path-integral-with-boundary.}). Even if we choose to work with pinched cobordisms, the unpinched maps will be useful later on.

\subsection{The operations - composing spacetime slices, gluing spatial manifolds and forming multiverses}\label{operations}
We thus obtained for every (ordered oriented) combinatorial surface $S$ a set of BC $\mathcal{B}(S)$, for every 3-manifold with combinatorial boundary $M$ a set of vector spaces $\mathcal{H}(M,\_)$ indexed by BCs in $\mathcal{B}(\partial M)$, and for every 4-cobordism $C:M\Rightarrow M':S\to S'$ (pinched or with corners) a set of maps $U(C,\_):\mathcal{H}(M,\_)\to\mathcal{H}(M',\_)$ indexed by shared BCs of $M,M'$. For each of these we also obtained a membrane-net version. A small caveat prevents each of those version from being ready for defining a TQFT: in the combinatorial setting the set of BCs $\mathcal{B}(S)$ explicitly depends on the combinatorial structure of $S$, while in the membrane-net description we obtained a set of BCs $\mathcal{B}^\text{mem}_{tri}(S)$ independent of this combinatorial structure but instead of a well-defined $U^\text{mem}$ for each BC we obtained a family of definitions $U_\Delta^\text{mem}$ (parametrized by the combinatorial structure $\Delta$ on $S$) which could a priori depend on $\Delta$ non-trivially. We took care of the latter problem by direct computation, but a more conceptual solution would be preferable. Another (fixable but important) issue arises in both versions - we have no way of taking superpositions of different boundary conditions.

The core data mentioned in the preceding paragraph comes with an important set of natural operations, allowing notions of locality, causality, changes of BC and equivalence of BCs (that will eventually allow us get rid of the dependence on the combinatorial structure on surfaces once we organize all of the above into a 2-functor). The goal of section \ref{operations} will be to describe this set of operations and study some of their main properties.

\subsubsection{Composing 4-Cobordisms along a 3-manifold with boundary}\label{4cobalong3cobwithboundary}
Given 3-manifolds $M,M',M''$ with identical combinatorial boundaries $\partial M=\partial M'=\partial M''$ we can consider a pair of 4-cobordisms $C:M\to M',\ C':M'\to M''$ pinched along the shared (combinatorial) boundary $S\coloneqq\partial M=\partial M'=\partial M''$. Given a BC $B\in\mathcal{B}(S)$ we then get a pair of composable linear maps:

\begin{equation}
    \mathcal{H}(M,B)\xrightarrow[]{U(C,B)}\mathcal{H}(M',B)\xrightarrow[]{U(C',B)}\mathcal{H}(M'',B).
\end{equation}
As in the 1-functorial section, our constructions directly imply that:

\begin{equation}
    U(C'\cdot C,B)=U(C',B)\circ U(C,B).
\end{equation}

The 4-cobordism with corners version is defined similarly by gluing target to source, up to a small subtlety. We defined the maps assigned to 4-cobordisms with corners by fixing the states on their sides to be identity states $|1_{B_i}\rangle$, so we have to ensure that after attaching the two 4-cobordisms with corners, the states on the new, longer sides are still sent to the corresponding identity states $|1_{B_i}\rangle$ under the $\tilde{U}$ projector of the new triangulation (with a different triangulation realizing those identity states). This follows directly from the equivalent membrane-net description of the identity states.

\subsubsection{Gluing 3-manifolds along a closed surface - combinatorial description}\label{gluing}
Given 3-manifolds $M_1,M_2$ with (ordered oriented) combinatorial boundaries $\partial M_1=S_1\uplus S_2,\ \partial M_2=S_2'\uplus S_3$ and an orientation-preserving combinatorial isomorphism $f:S_2\to S_2'$, we can glue $S_2$ to $S_2'$ using $f$ to get a 3-manifold $M\coloneqq M_1\cup_{f} M_2$. Let $\Delta_1,\Delta_2$ be combinatorial structures on $M_1,M_2$ (respectively) that restrict to the already defined combinatorial structures on $\partial M_1,\partial M_2$ (respectively). This determines a combinatorial structure $\Delta\coloneqq\Delta_1\cup_{f}\Delta_2$ on $M$. For every BC $B\in\mathcal{B}(S_2)$, the map $f$ determines a BC $f_*B\in\mathcal{B}(S_2')$\footnote{We will often omit $f_*$ from the notation and simply identify $\mathcal{B}(S_2)$ with $\mathcal{B}(S'_2)$}, and so for every $B_i\in\mathcal{B}(S_i)$ we get a bilinear map:

\begin{equation}
    g_f^B:H(M_1,\Delta_1,B_1\uplus B)\times H(M_2,\Delta_2,f_* B\uplus B_3)\to H(M,\Delta,B_1\uplus B_3)
\end{equation}
defined by gluing a pair of classical states $|b_i\rangle$ along $f$ to get a state $|b\rangle$ on $\Delta$. If we replace the $\times$ by $\otimes$ (using the universal property of $\otimes$) and sum over $B$ we get the identity map by the definition of the $H$s. To get a similar gluing operation involving the $\mathcal{H}$ subspaces we can first precompose each $H$ factor with a $\tilde{U}$ projector, obtaining:

\begin{equation}
    g^B_f\circ(\tilde{U}_{\Delta_1\Delta_1}(M_1,B_1\uplus B)\times\tilde{U}_{\Delta_2\Delta_2}(M_2,B\uplus B_3)):\mathcal{H}(M_1,B_1\uplus B)\times\mathcal{H}(M_2,B\uplus B_3)\to H(M,\Delta,B_1\uplus B_3).
\end{equation}

Note that in this case we are using the $\Delta_1,\Delta_2$ construction of the $\mathcal{H}$s but we can interpolate between different combinatorial structures on the domain isomorphically and canonically as before. To get a map entirely between $\mathcal{H}$s (as we should have in a TQFT), we can postcompose with the projector $\tilde{U}_{\Delta\Delta}(M,B_1\uplus B_3)$\footnote{As an interesting observation which may be useful computationally, note that since the $\tilde{U}$ maps only depend on the triangulations of the boundary 3-manifolds, instead of doing this postcomposition we can apply only the maps coming from attaching 4-simplices to the region around $B_2$ (since together with the $\tilde{U}$ precompositions they merge into a combinatorial 4-cobordism thickening the entire 3-manifold $M$)}. We thereby get a map:

\begin{equation}
    \text{glue}_{B_1,B,B_3}^{M_1,M_2,f}:\mathcal{H}(M_1,B_1\uplus B)\times\mathcal{H}(M_2,B\uplus B_3)\to\mathcal{H}(M,B_1\uplus B_3)
\end{equation}
and get rid of the (interior) combinatorial structures of $M_i,M$ completely. By construction, $\bigoplus_B\text{glue}_{B_1,B,B_3}^{M_1,M_2,f}$ is surjective, $\mathcal{H}(M,B_1\uplus B_3)$ is a subspace of:

\begin{equation}
    \bigoplus_{B}\mathcal{H}(M_1,B_1\uplus B)\otimes\mathcal{H}(M_2,B\uplus B_3)
\end{equation}
and $\bigoplus_B\text{glue}_{B_1,B,B_3}^{M_1,M_2,f}$ acts trivially on this subspace, so we can extend it to a projection:
\begin{equation}
    \bigoplus_B\text{glue}_{B_1,B,B_3}^{M_1,M_2,f}:\bigoplus_{B}\mathcal{H}(M_1,B_1\uplus B)\otimes\mathcal{H}(M_2,B\uplus B_3)\hookleftarrow
\end{equation}

The fact that the gluing itself can be done entirely by attaching 4-simplices around the glued $B$-surface expresses the fact that we are secretly gluing (superpositions of) classical fields along the boundary and kill the component that violates a certain local Gauss law constraint at the boundary, so everything must be done locally. This becomes more manifest in the membrane-net description.

Due to the same argument as we just described - that regardless of the (4D) combinatorial structure we use to thicken the different regions of a 3-manifold into a 4-cylinder and regardless of the order in which we thicken different regions, we get the same projection $\tilde{U}:H\to\mathcal{H}$ - the gluing rule satisfies an associativity rule crucial for the physical interpretation. Formally, given 3-manifolds $M_1,M_2,M_3$ with combinatorial boundary surfaces:

\begin{equation}
    \partial M_1= S_1\uplus S_2,\quad \partial M_2=S_2'\uplus S_3,\quad \partial M_3=S_3'\uplus S_4,
\end{equation}
combinatorial isomorphisms $f:S_2\to S_2',\ g:S_3\to S_3'$ and choice of BC $B_i\in\mathcal{B}(S_i)$, the following associativity condition holds:

\begin{equation}
    \text{glue}_{B_1,B_3,B_4}^{M_1\cup_f M_2,M_3,g}\circ(\text{glue}_{B_1,B_2,B_3}^{M_1,M_2,f}\times1_{\mathcal{H}(M_3,B_3\uplus B_4)})=
    \text{glue}_{B_1,B_2,B_4}^{M_1,M_2\cup_g M_3,f}\circ(1_{\mathcal{H}(M_1,B_1\uplus B_2)}\times\text{glue}_{B_2,B_3,B_4}^{M_2,M_3,g})
\end{equation}
or more compactly (dropping some of the indices on the glue maps):

\begin{equation}
    \text{glue}^g\circ(\text{glue}^f\times1_{\mathcal{H}(M_3,B_3\uplus B_4)})=
    \text{glue}^f\circ(1_{\mathcal{H}(M_1,B_1\uplus B_2)}\times\text{glue}^g).
\end{equation}
In other words, the glue maps are not just projectors but \emph{commuting} projectors.

We will sometimes denote $M_1\cup_f M_2$ by $M_2\circ M_1$, especially when regarding the $M_i$s as 3-cobordisms $S_1\xrightarrow{M_1}S_2\xrightarrow{M_2}S_3$.

\begin{figure}[H]
        \includegraphics[width=0.68\textwidth]{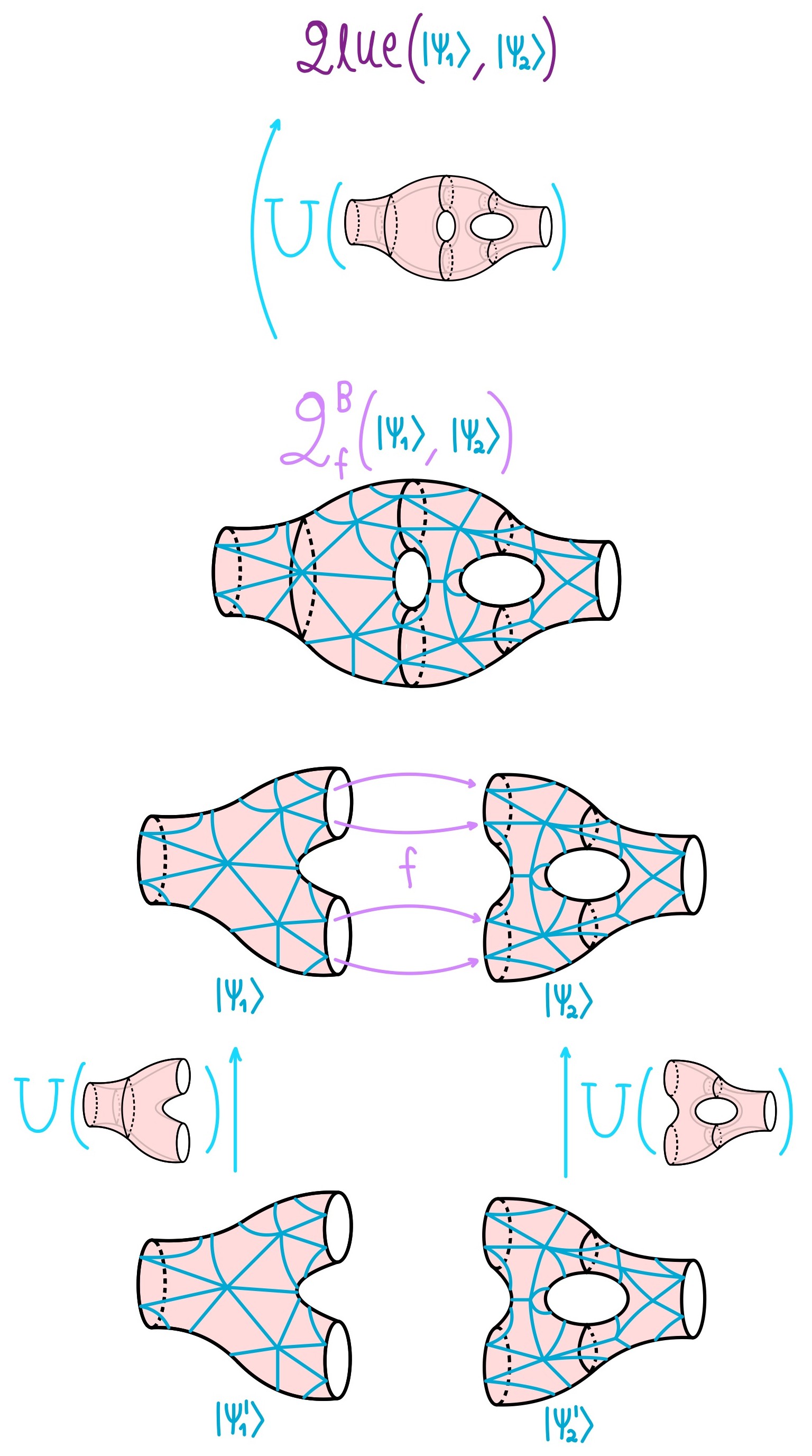}
        \centering{}\caption{The $\text{glue}(\_,\_)$ maps, drawn one dimension down (so surfaces in this figure correspond to 3-manifolds and circles correspond to surfaces). To glue a pair of states $|\psi_1\rangle\in\mathcal{H}(M_1,B_1,B_2),\ |\psi_2\rangle\in\mathcal{H}(M_2,f_*B_2,B_3)$ along an attaching map $f:\partial_2M_1\to\partial_1 M_2$, we first view them as the image of a pair of states $|\psi'_1\rangle\in H(M_1,B_1,B_2),\ |\psi'_2\rangle\in H(M_2,f_*B_2,B_3)$ under the $\tilde U$ projector, which were defined by computing the state sum on the corresponding (pinched) thickened manifolds as shown in the figure next to the cyan arrows, with gray lines showing the source of the pinched cylinder and black lines showing the target. Under this viewpoint, the $|\psi_i\rangle$ states are seen as elements of the $H$ spaces, so we can obtain a state $g^B_f(|\psi_1\rangle,|\psi_2\rangle)$ in $H(M_2\circ M_1,B_1,B_3)$ by gluing the decorated manifolds along $f$ (in other words, $g^B_f(|\psi_1\rangle,|\psi_2\rangle)$ is the state on $M_2\circ M_1$ whose restriction to $M_i$ is $|\psi_i\rangle$. Finally, to obtain a state in $\mathcal{H}(M_2\circ M_1,B_1,B_3)$ we thicken $M_2\circ M_1$ to apply a cylinder projector on $g^B_f(|\psi_1\rangle,|\psi_2\rangle)$. The resulting state is our definition for $\text{glue}(|\psi_1\rangle,|\psi_2\rangle)$.}\label{glue}
\end{figure}

\subsubsection{Gluing 3-manifolds along a closed surface - insights from the membrane-net description}
\emph{\color{BlueGreen}Remark: We will frequently omit the fixed boundary conditions $B_1,B_3$ throughout this section to keep the notation concise.}

The above (combinatorial) construction of the $\text{glue}$ maps has a clean membrane-net interpretation, which we can arrive at by following the combinatorial construction (summarized in figure \ref{memcombgluing equivalence}). In the combinatorial setting, we began with the following setup:
\begin{itemize}
    \item A pair of oriented 3-manifolds $M_1,M_2$ with (topological) boundaries $\partial M_1=S_1\uplus S_2,\ \partial M_2=S_2'\uplus S_3$.
    \item A pair of combinatorial structures $\Delta_i$ on the $M_i$.
    \item An orientation-preserving combinatorial isomorphism $f:\Delta_1|_{S_2}\to \Delta_2|_{S'_2}$
    \item A pair of BCs $B_1\in\mathcal{B}(S_1,\Delta_1|_{S_1}),\ B_3\in\mathcal{B}(S_3,\Delta_2|_{S_3})$.
\end{itemize}
We then looked at the collection of spaces $H(M_1,\Delta_1,B_1,B_2)\otimes H(M_2,\Delta_2,B_2,B_3)$ (parametrized by BCs $B_2\in\mathcal{B}(S_2,\Delta_1|_{S_2})\overset{f}{=}\mathcal{B}(S'_2,\Delta_2|_{S'_2})$), which can be canonically identified with the space $\mathcal{H}^\text{mem}_{(\Delta_1\cup_f\Delta_2)^{0,1,2}}(M_1\cup_fM_2,B_2)$, where the latter is defined as follows:

\begin{enumerate}
    \item Begin with $H^\text{mem}_{(\Delta_1\cup_f\Delta_2)^{0,1,2}}(M_1\cup_fM_2)$, defined as in \ref{H^mem_Delta} except we introduce boundaries to the 3-manifolds, so we allow the foams to intersect $(S_1,\Delta_1|_{S_1})\ ,(S_3,\Delta_2|_{S_3})$ transversally.
    \item Restrict to the subspace $H^\text{mem}_{(\Delta_1\cup_f\Delta_2)^{0,1,2}}(M_1\cup_fM_2,\{B_i\}_{i=1,2,3})\subseteq H^\text{mem}_{(\Delta_1\cup_f\Delta_2)^{0,1,2}}(M_1\cup_fM_2)$ spanned by those foams whose restriction to $S_i\subseteq M_1\cup_fM_2$ is a boundary foam in $\left(\Delta_1\cup_f\Delta_2|_{S_i}\right)(B_i)$.
    \item Define $D(M_1\cup_fM_2,\{B_i\}_{i=1,2,3})\subseteq D(M_1\cup_f M_2)\cap H^\text{mem}_{(\Delta_1\cup_f\Delta_2)^{0,1,2}}(M_1\cup_fM_2,\{B_i\}_{i=1,2,3})$ as the space of local relations on $H^\text{mem}_{(\Delta_1\cup_f\Delta_2)^{0,1,2}}(M_1\cup_fM_2,\{B_i\}_{i=1,2,3})$ that don't violate the condition imposed by the $B_i$.
    \item Define $\mathcal{H}^\text{mem}_{(\Delta_1\cup_f\Delta_2)^{0,1,2}}(M_1\cup_fM_2,\{B_i\}_{i=1,2,3})\coloneqq H^\text{mem}_{(\Delta_1\cup_f\Delta_2)^{0,1,2}}(M_1\cup_fM_2,\{B_i\}_{i=1,2,3})/D(M_1\cup_fM_2,\{B_i\}_{i=1,2,3})$
\end{enumerate}
By $\oplus$ing $H(M_1,\Delta_1,B_1,B_2)\otimes H(M_2,\Delta_2,B_2,B_3)\cong\mathcal{H}^\text{mem}_{(\Delta_1\cup_f\Delta_2)^{0,1,2}}(M_1\cup_fM_2,B_2)$ over $B_2$, we get the space $H(M_1\cup_f M_2,B_1,B_3)$, which has the (canonically isomorphic) membrane-net version $\mathcal{H}^\text{mem}_{(\Delta_1\cup_f\Delta_2)^{0,1,2}}(M_1\cup_fM_2,B_1,B_3)$.

There is then a canonical map (namely the inclusion map):
\begin{equation}
    (g^\text{mem})_f^{B_2}: \mathcal{H}^\text{mem}_{(\Delta_1\cup_f\Delta_2)^{0,1,2}}(M_1\cup_fM_2,B_2)\to\mathcal{H}^\text{mem}_{(\Delta_1\cup_f\Delta_2)^{0,1,2}}(M_1\cup_fM_2)
\end{equation}
which becomes the identity map upon $\oplus$ing over $B_2$ (i.e. $\bigoplus_{B_2} (g^\text{mem})_f^{B_2}=1_{\mathcal{H}^\text{mem}_{(\Delta_1\cup_f\Delta_2)^{0,1,2}}(M_1\cup_fM_2)}$), and coincides with the combinatorial $g^{B_2}_f$ when we translate between the pictures.

Returning to fixed $B_2$ in the combinatorial setting, to obtain a map between state spaces that don't depend on the (interior) combinatorial structures, we first precomposed each factor in the $H(M_1,\Delta_1,B_1,B_2)\otimes H(M_2,\Delta_2,B_2,B_3)$ decomposition with $\tilde{U}_{\Delta_i\Delta_i}$ projectors to get rid of the dependency on the (interior) combinatorial structures $\Delta_i|_{M_i\backslash\partial M_i}$ in the domain, then postcomposed with the $\tilde{U}_{\Delta_1\cup_f\Delta_2,\ \Delta_1\cup_f\Delta_2}$ projector to get rid of the combinatorial structure on $S_2$ in the range. In the membrane-net description, the former corresponds to precomposing with the $\prod_{v\in(\Delta_i|_{M_i\backslash\partial M_i})^0}\berkanan_v$ operator, whose action is equivalent to quotienting out of $\bigoplus_{B_2}\mathcal{H}^\text{mem}_{(\Delta_1)^{0,1,2}}(M_1,B_1,B_2)\otimes \mathcal{H}^\text{mem}_{(\Delta_2)^{0,1,2}}(M_2,f_*B_2,B_3)$ the conditions on foams imposed by the interior simplices in the combinatorial structure of each of the 3-manifolds $M_1,M_2$, so we get a map\footnote{Once again we omit the part of the triangulation lying on $S_1,S_3$, since those boundaries are untouched during the whole gluing procedure.}:

\begin{equation}
    \bigoplus_{B_2}\mathcal{H}^\text{mem}_{(\Delta_1|_{S_2})^{0,1,2}}(M_1,B_1,B_2)\otimes \mathcal{H}^\text{mem}_{(\Delta_2|_{S_2'})^{0,1,2}}(M_2,f_*B_2,B_3)\to\mathcal{H}^\text{mem}_{(\Delta_1\cup_f\Delta_2)^{0,1,2}}(M_1\cup_fM_2).
\end{equation}

\begin{figure}[H]
        \includegraphics[width=0.5\textwidth]{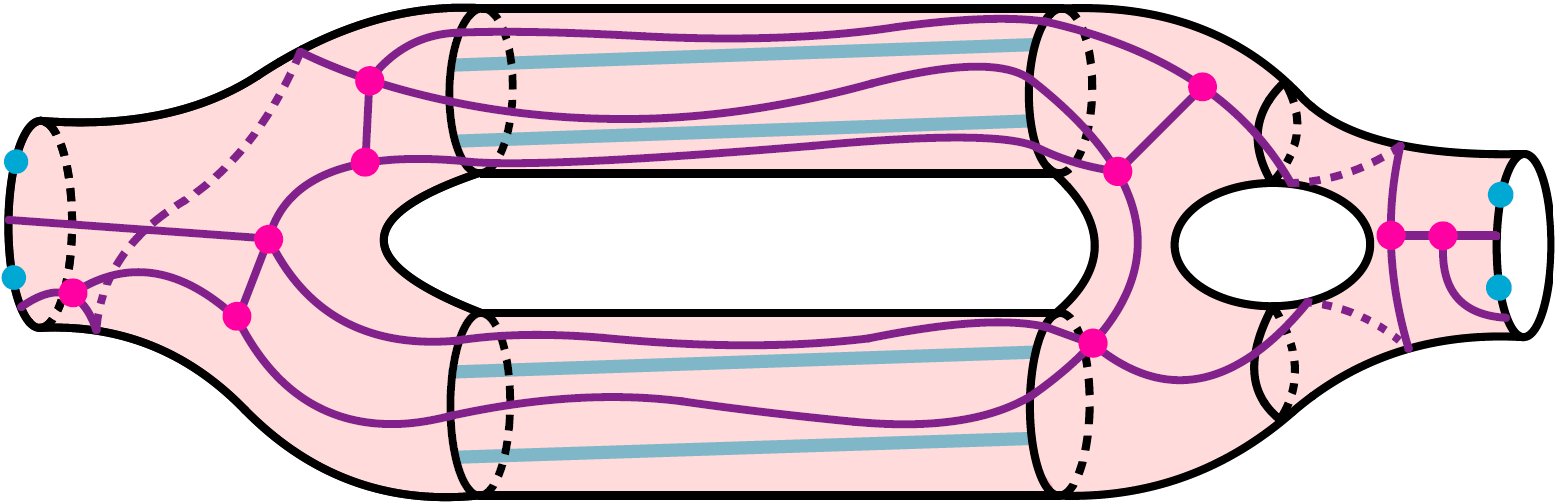}
        \centering{}\caption{Gluing a pair of cobordisms (pair of pants on the left and its flipped genus 1 version on the right) carrying membrane-nets with isomorphic boundary foams along a mapping cylinder (middle cylinder). The figure is drawn one dimension down for ease of visualization, so the surfaces correspond to 3-manifolds and the string-nets (purple object wires and magenta morphism vertices) to membrane-net - in other words, we drew the analogous situation in Turaev-Viro theory. The teal vertices indicate the boundary triangulations $B_1,B_3$, and the transparent teal lines are the result of stretching the vertices of $B_2$ along the mapping cylinder (i.e. taking $B_2\times[0,1]$ and identifying $B_2\times\{0\}$ with $B_2$ and $B_2\times\{1\}$ with $f_* B_2$). The membrane-net on the mapping cylinder displays an isotopy from the boundary foam of the left cobordism to the one of the right cobordism, with the $t$th slice of the cylinder $S_2\times\{t\}$ decorated by the $t$th frame of the isotopy. The isotopy is required to keep the boundary foam in $\Delta(B_2)$, which visually manifests in the figure as the condition that the membrane-net on the mapping  cylinder avoids the teal lines.}\label{memapping cylinder}
\end{figure}

\begin{figure}[H]
        \includegraphics[width=0.9\textwidth]{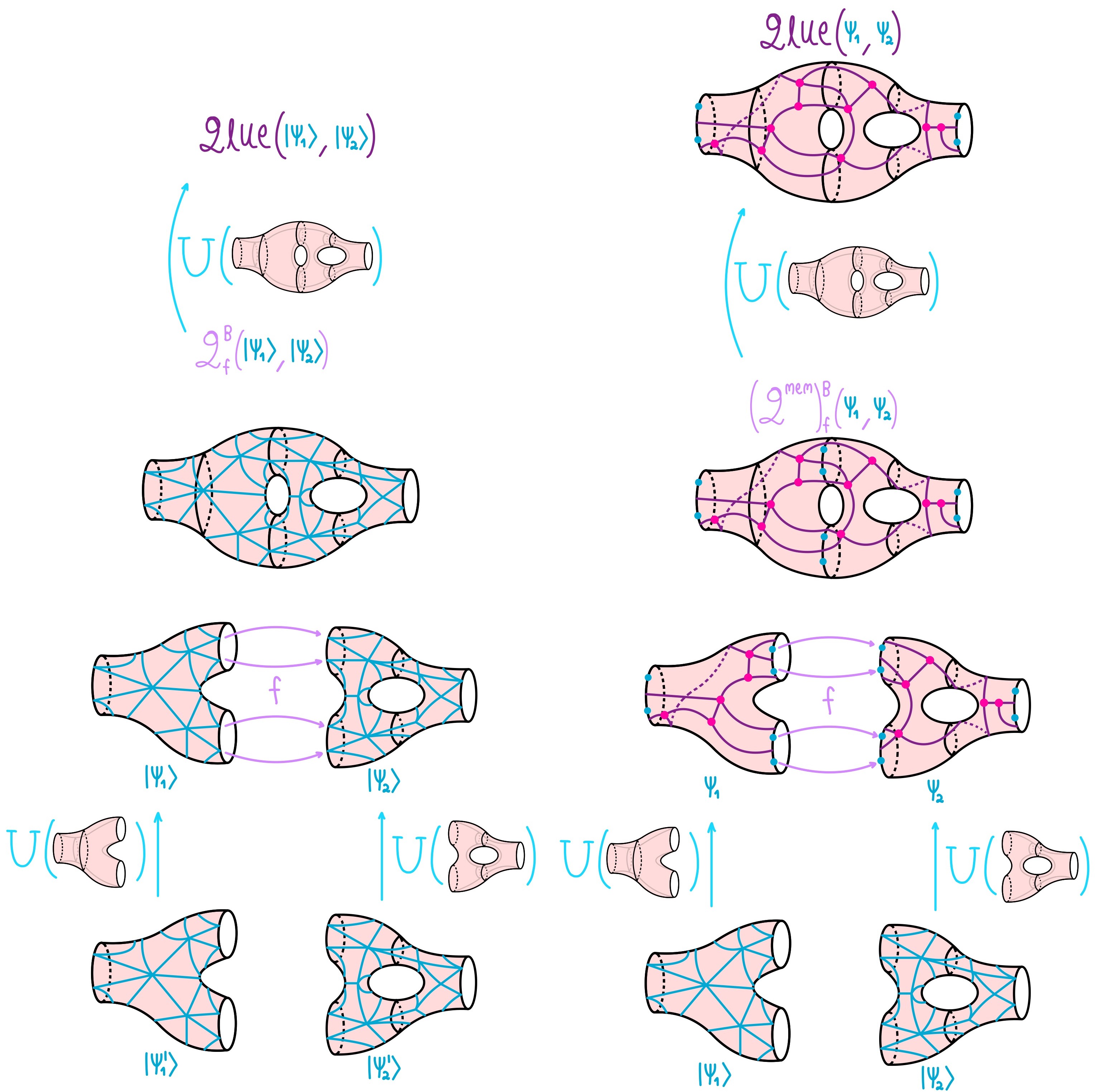}
        \centering{}\caption{Equivalence of the $\text{glue}(\_,\_)$ maps in the combinatorial setting and the membrane-net setting, illustrated in the rigid boundary foam case (unlike \ref{memapping cylinder} where we add the necessary mapping cylinder to account for the flexibility in the choice of representatives of $\Delta(B_2)$), drawn one dimension down as in the notation of \ref{memapping cylinder}. On the left we have the construction of $\text{glue}(\_,\_)$ from \ref{glue}, and on the right we have the corresponding membrane-net version of each step. We begin with a pair of cobordisms carrying membrane-nets $\psi_i$, equivalent under the usual equivalence to a pair of combinatorial cobordisms carrying states $|\psi_i\rangle$ in the corresponding $\mathcal{H}$ spaces. In \ref{glue}, we viewed the $|\psi_i\rangle$ as the image of some $|\psi_i'\rangle$ from the $H$ spaces under the corresponding cylinder projector. In the membrane-net setting, these projectors just remove the conditions enforced by a triangulation, so we may view the $\psi_i$ as the membrane-nets corresponding $|\psi'_i\rangle$ as well, considered up to the usual isotopies and local relation that respect the boundary triangulations (teal vertices on the right side). Now, to compute $\text{glue}(\_,\_)$ in the combinatrial setting, we first literally glued the two decorated cobordisms along the $f$ map, obtaining a state $g^B_f(|\psi_1\rangle,|\psi_2\rangle)$ that is not necessarily in the $\mathcal{H}$ space of the $M_2\circ M_1$, only in its $H$ space. In the membrane-net setting, this corresponds to gluing the $\psi_i$ along their matching boundary and regarding the result as a membrane-net on $M_2\circ M_1$ considered up to isotopies and local relations \emph{that respect the $B_2$ triangulation}, even though it is now in the interior of $M_2\circ M_1$. In the combinatorial setting, to get a state $\text{glue}(|\psi_1\rangle,|\psi_2\rangle)$ in the $\mathcal{H}$ space of $M_2\circ M_1$ we then applied its cylinder projector on $g^B_f(|\psi_1\rangle,|\psi_2\rangle)$, which in the membrane-net setting removes the condition imposed by the $B_2$ triangulation and does nothing else, so we see that the $\text{glue}(\_,\_)$ map is defined on membrane-nets in the most straightforward way possible: the membrane-net $\text{glue}(\psi_1,\psi_2)$ is obtained by simply gluing the $\psi_i$ along $f$ and regarding the result as a membrane-net on $M_2\circ M_1$.}\label{memcombgluing equivalence}
\end{figure}

As for the postcomposition by $\tilde{U}_{\Delta_1\cup_f\Delta_2,\ \Delta_1\cup_f\Delta_2}$, recall that it sufficed to apply 4-simplex maps around the $S_2$ surface instead of using the full thickening defining $\tilde{U}_{\Delta_1\cup_f\Delta_2,\ \Delta_1\cup_f\Delta_2}$, where the former corresponds in the membrane-net setting to an application of $\prod_{v\in(\left(\Delta_1\cup_f\Delta_2\right)|_{S_2})^0}\berkanan_v$, and this operator precisely removes the conditions on foams imposed by the vertices and edges in the combinatorial structure of $S_2$, hence overall we obtain a map:

\begin{equation}
    \text{glue}^\text{mem}_f:\bigoplus_{B_2}\mathcal{H}^\text{mem}_{(\Delta_1|_{S_2})^{0,1,2}}(M_1,B_1,B_2)\otimes \mathcal{H}^\text{mem}_{(\Delta_2|_{S_2'})^{0,1,2}}(M_2,f_*B_2,B_3)\to\mathcal{H}^\text{mem}(M_1\cup_fM_2).
\end{equation}
This membrane-net version of the gluing map has a simple description that we now describe explicitly, even though it follows directly from the above discussion. Given membrane-nets $[\psi_1]\in\mathcal{H}^\text{mem}(M_1,B_1,B_2),\ [\psi_2]\in\mathcal{H}^\text{mem}(M_2,f_*B_2,B_3)$ represented (WLOG) by foams $\psi_1,\ \psi_2$ restricting to (rigid) boundary foams $\psi_1|_{S_2}\in\Delta(B_2),\ \psi_2|_{S'_2}\in\Delta(f_*B_2)$, the action of $\text{glue}^{M_1,f,M_2}_{B_1,B_2,B_3}$ can be formally described as follows (illustrated in \ref{memapping cylinder}):
\begin{enumerate}
    \item Consider $J_f:S_2\to S'_2$, the mapping cylinder defined by $f$.
    \item Decorate the boundaries of $J_f$ by the restrictions $\psi_1|_{S_2},\ \psi_2|_{S'_2}.$
    \item Pull back $\psi_2|_{S'_2}$ to $S_2$ using $f_*^{-1}$ to obtain some boundary foam that we denote by $F\in\Delta(B_2)$.
    \item Pick a smooth\footnote{See the appendix for the smooth structure on foam spaces; the notion of smoothness is inherited from the actions of multiparameter isotopies in a diffeological fashion.} path $t\mapsto F_t$ taking $\psi_1|_{S_2}$ to $F$ while demanding that this path of boundary foams remains in $\Delta(B_2)$, or in other words $F_0=\psi_1|_{S_2},\ F_1= F$ and $\forall t: F_t\in\Delta(B_2)$. Such a path exists and is unique up to smooth homotopy\footnote{See the appendix}.
    \item The path $F_t$ defines a foam denoted by $F_*$ on $J_f$\footnote{Constructed by identifying the cylinder's canonical $[0,1]$-valued coordinate $t$ with the path parametrization, so that the foam $F_*$ is defined explicitly as $\left\{\left(t,F_t\right)|t\in[0,1]\right\}$.} that restricts to $\psi_1|_{S_2},\ \psi_2|_{S'_2}$ on the boundaries of $J_f$, and $F_\_$'s uniqueness up to (smooth) homotopy-rel-boundary-rel-endpoints guarantees the independence of the membrane-net $[F_*]$ on the specific choice of $F_t$, since such a homotopy of $F_t$s is equivalent to acting with an isotopy rel-boundary of $J_f$ (which is a trivial operation on membrane-nets).
    \item Now glue $M_2\circ J_f\circ M_1$ along their matching boundaries (which can be done canonically due to the structure of mapping cylinders), obtaining a foam on $M_2\circ M_1$. The membrane-net equivalence class represented by this foam is $\text{glue}^{M_1,f,M_2}_{B_1,B_2,B_3}\left([\psi_1],[\psi_2]\right)$.
\end{enumerate}

A simpler description applies in the rigid boundary foam version (where we are given rigid boundary foams $F_i\in\Delta(B_i)$ rather than just the families $\Delta(B_i)$), in which case we don't have to isotope anything to perform the gluing, nor do we really need the cylinder $J_f$ - we can just glue the cylinders along $f$, attaching the $\psi_i$ along their shared boundary foam\footnote{Formally, we might also need to specify a germ of foams on the attached boundaries, since a naive attachment will in general have a (well-behaved) smoothness singularity along the shared boundary foam. This can also be easily taken care of by working with mapping cylinders that simply ensure a smooth gluing, by performing a small local perturbation near the glued boundaries before the gluing, or by demanding that foams restrict to identity foams/states inside the collars used in the formalization of cobordism categories (since collars allow us to identify neighborhoods of the boundaries with cylinders). However we choose to deal with this issue, it will not affect our final construction in any meaningful way.}. Though formally involved, the above list of steps essentially just says that $\text{glue}^{M_1,f,M_2}_{B_1,B_2,B_3}$ "slightly isotopes one of the $\psi_i$ near its boundary so that their boundaries match, then literally glues them together", where the notion of "slightly" is captured by the restriction to isotopies moving the boundary foams inside the family $\Delta(B)$.

The above membrane-net description has an important consequence. Let $M:S_1\to S_2$ be a (topological) 3-cobordism, let $\Delta_i$ be combinatorial structures on $S_i$, let $B_i\in\mathcal{B}(S_i)$ be BCs and let $|\psi\rangle\in\mathcal{H}(M,B_1,B_2)\cong\mathcal{H}^\text{mem}(M,B_1,B_2)$ be an arbitrary state, then the membrane-net description directly implies that:

\begin{equation}\label{identity}
    \text{glue}^{M,1_{\Delta_2},S_2\times[0,1]}_{B_1,B_2,B_2}(|\psi\rangle,|1_{B_2}\rangle)=|\psi\rangle=\text{glue}^{S_1\times[0,1],1_{\Delta_1},M}_{B_1,B_1,B_2}(|1_{B_1}\rangle,|\psi\rangle).
\end{equation}
Equation \ref{identity} follows from a straightforward isotopy in the corresponding membrane-net picture, namely the isotopy that contracts the added cylinder along its second coordinate\footnote{Up to a small correction by an isotopy deforming the boundary foam along which we are gluing along a smooth path inside the contractible space $\Delta(B)$, which is an artifact of the definition of the glue maps in the non-rigid BC version.}. A similar story works in the rigid boundary foam version.

\subsubsection{Gluing pinched/cornered 4-cobordisms along their creases/sides}\label{glueside}
Given a pair of 4-cobordisms with combinatorial corners:

\begin{equation}
    C_1:M_1\Rightarrow M_2:S_1\to S_2,\quad C_2:M_3\Rightarrow M_4:S'_2\to S_3
\end{equation}
and a combinatorial isomorphism $f:S_2\to S'_2$, we can glue $C_1$ to $C_2$ along their $S_2\times[0,1],\ S'_2\times[0,1]$ sides to obtain a 4-cobordism:

\begin{equation}
    C\coloneqq C_2\circ C_1: M_3\circ M_1\Rightarrow M_4\circ M_2:S_1\to S_3
\end{equation}
which then yields a collection of maps:

\begin{equation}
    U(C,B_1,B_3):\mathcal{H}(M_3\circ M_1,B_1,B_3)\to\mathcal{H}(M_4\circ M_2,B_1,B_3)
\end{equation}
indexed by BCs $B_1\in\mathcal{B}(S_1),\ B_3\in\mathcal{B}(S_3)$.

Now, given a triple of BCs $B_i\in\mathcal{B}(S_i)$ and a pair of states:

\begin{equation}
    |\psi\rangle\in\mathcal{H}(M_1,B_1,B_2),\quad|\phi\rangle\in\mathcal{H}(M_3,B_2,B_3)
\end{equation}
there are two natural ways to obtain a state in $\mathcal{H}(M_4\circ M_2,B_1,B_3)$: we can either glue both states to obtain a state in $\mathcal{H}(M_3\circ M_1,B_1,B_3)$ then apply $U(C,B_1,B_3)$, or first apply $U(C_1,B_1,B_2),\ U(C_2,B_2,B_3)$ on $|\psi\rangle,\ |\phi\rangle$ (respectively) then glue the resulting pair of states together. We shall refer to the two linear maps obtained this way either as the first and second composition (respectively), or as "gluing then evolving" and "evolving then gluing" (respectively), We wish to compare these two maps, and show that they coincide. 

\begin{figure}[H]
        \includegraphics[width=0.8\textwidth]{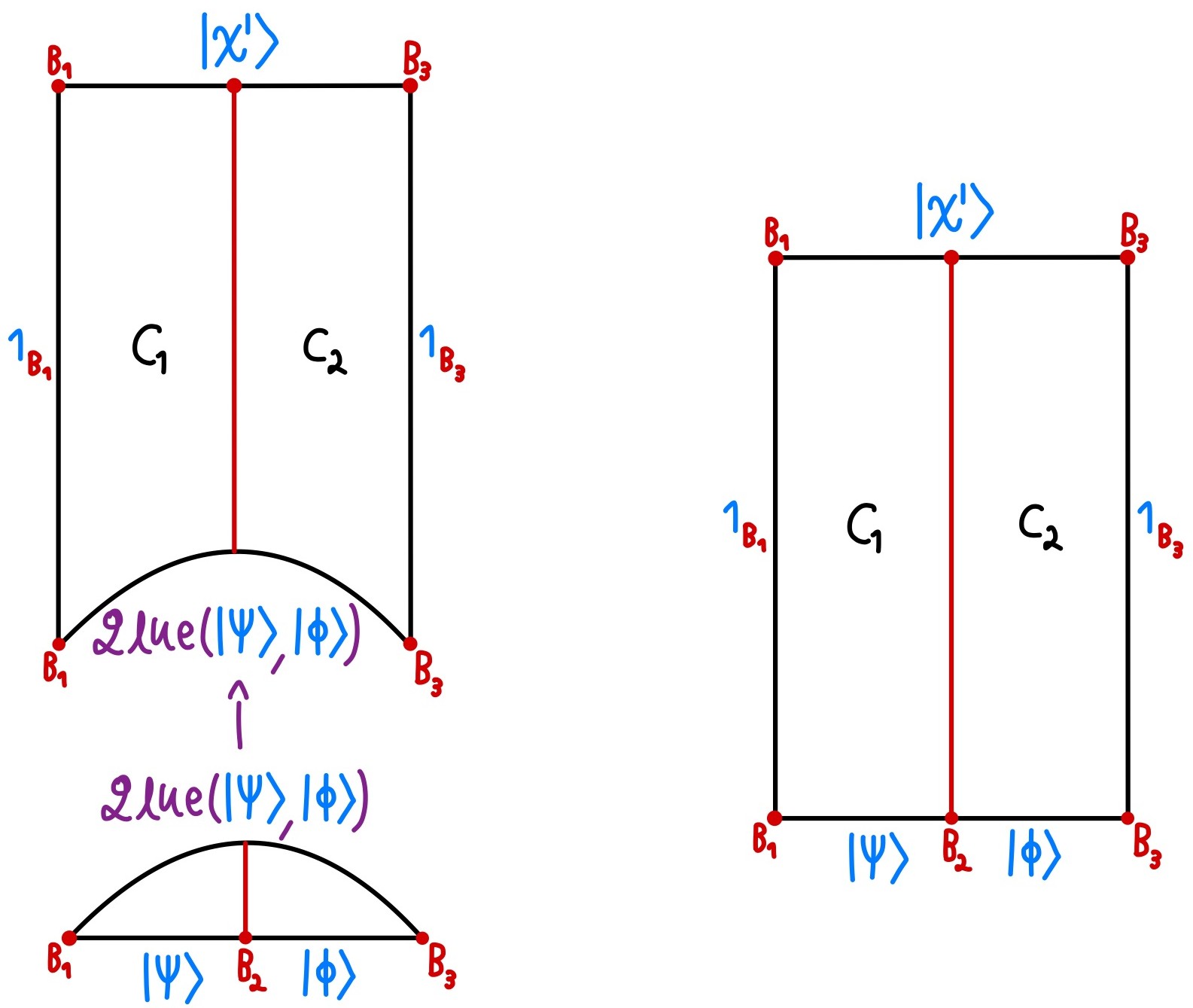}
        \centering{}\caption{The first composition (left) consists of first gluing the two states $|\psi\rangle,\ |\phi\rangle$ using a pinched cylinder projector (bottom bump), then plugging the result into $U(C,B_1,B_3)$ (indented rectangle). The vertical red line indicates $S_2$ smeared into a cylinder $S_2\times[0,1]$ and it is purely visual - it does not impose any condition in its neighborhood. Everything is drawn two dimensions down - the black edges are 3-manifolds, the red vertices are surfaces (forming the corners of the cobordisms) and the white regions bounded by the black lines are 4-manifolds. Labeled red vertices correspond to fixed BCs, while the unlabeled red vertices on the targets just indicate the location of $S_2$ (but don't represent any restrictive condition like the labeled ones). The bump on the bottom is a pinched cylinder $I:M_3\circ M_1\hookleftarrow$ whose source is labeled by $|\psi\rangle\otimes|\phi\rangle$ (where the two states touch along a $B_2$-labeled surface) and whose target state is computed by summing (with weights) over an arbitrary set of internal 4-simplices as in the definition of the $\tilde{U}$ maps, resulting in the state $\text{glue}^{M_1,f,M_3}_{B_1,B_2,B_3}(|\psi\rangle,|\phi\rangle)$. The indented rectangle represents the gluing of $C_1$ to $C_2$ along their $S_2\times[0,1],\ S'_2\times[0,1]$ sides using the attaching map $f:S_2\to S'_2$. The boundary of the $C_2\circ C_1$ 4-cobordism is divided into source ($M_3\circ M_1$, labeled by $\text{glue}^{M_1,f,M_3}_{B_1,B_2,B_3}(|\psi\rangle,|\phi\rangle)$ with BCs $B_1\in\mathcal{B}(S_1)$ and $B_3\in\mathcal{B}(S_3)$), sides ($S_1\times[0,1]$ and $\ S_3\times[0,1]$, labeled by identity states $|1_{B_1}\rangle$ and $\ |1_{B_2}\rangle$ (respectively)), and target ($M_4\circ M_2$, with BCs $B_1\in\mathcal{B}(S_1),\ B_3\in\mathcal{B}(S_3)$ and undecorated interior). We can then obtain a state $|\chi'\rangle\in\mathcal{H}(M_4\circ M_2,B_1,B_3)$ by computing the state-sum-with-boundary (which gives us the numerical components of $|\chi'\rangle$ in some arbitrary basis of $\mathcal{H}(M_4\circ M_2,B_1,B_3)$), and this computation is precisely the first composition ("gluing then evolving"). Our constructions directly imply that this composition is equivalent to performing the state-sum-with-boundary shown on the right, where the drawn 4-cobordism is the result of gluing the pinched cylinder (bump on the left) to $C_2\circ C_1$ (indented rectangle on the left) along their matching target-source pair, fixing the boundary labels on the source and sides of the resulting 4-cobordism to be $|\psi\rangle\otimes|\phi\rangle$ and $|1_{B_1}\rangle,\ |1_{B_3}\rangle$ (respectively) then computing the state-sum-with-boundary to obtain a state on the target of this new 4-cobordism, which has to be $|\chi'\rangle$. In other words, the attaching of the pinched cylinder only deformed the 4-cobordism but didn't change its topology, so we see that the glue map doesn't really do anything in this context.}\label{gluing then evolving}
\end{figure}

\begin{figure}[H]
        \includegraphics[width=0.65\textwidth]{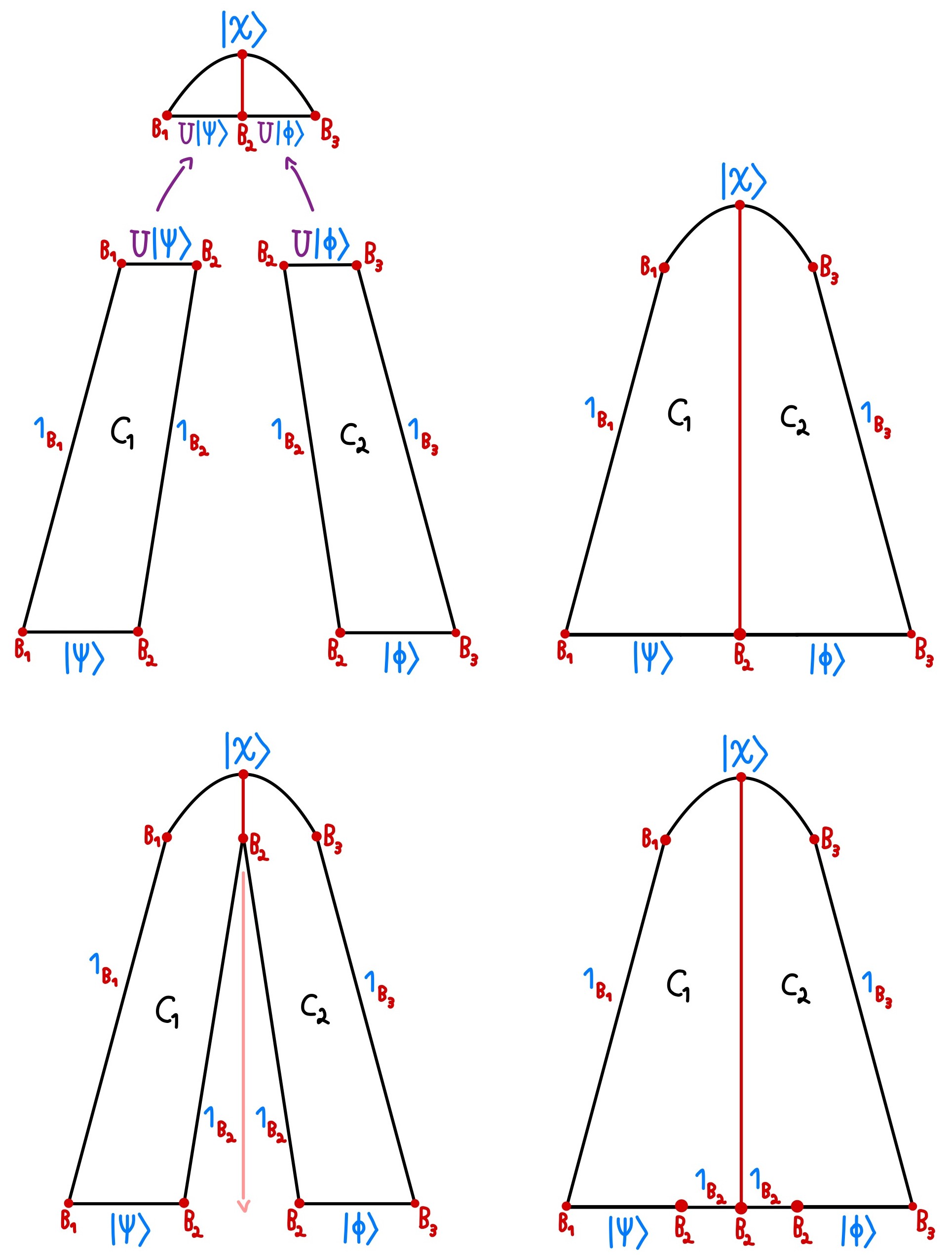}
        \centering{}\caption{The second composition is a bit more involved. The notation here is the same as in figure \ref{gluing then evolving} - red vertices are surfaces and only the labeled ones represent BC constraints, black edges denote 3-manifolds and bounded white regions denote 4-cobordisms. The top-left drawing describes the second composition in steps. We first compute the state-sum-with-boundary on $C_1$, fixing the state on the source $M_1$ to be $|\psi\rangle$ and the states on the sides to be $|1_{B_1}\rangle,\ |1_{B_2}\rangle$, obtaining a state $U|\psi\rangle$ on the target $M_2$. We do a similar computation using $C_2$, obtaining a state $U|\phi\rangle$ on the target $M_4$ from a state $|\phi\rangle$ on the osurce $M_3$. These yield a state $U|\psi\rangle\otimes U|\phi\rangle\in\mathcal{H}(M_1,B_1,B_2)\otimes\mathcal{H}(M_2,B_2,B_3)$ which can be glued using a pinched cylinder to get a state $|\chi\rangle$, which is (by definition) the result of the second composition. As before, we can equivalently get $|\chi\rangle$ by performing the state-sum-with-boundary shown in the bottom-left diagram, where we use the pinched cobordism to glue the $C_i$ along their target. This is a state-sum-with-boundary with six different boundary labels - the two horizontal edges correspond to $M_1,\ M_3$ and carry the $|\psi\rangle,\ |\phi\rangle$ states (respectively), the "$\Lambda$-shaped" edges connecting them are both $S_2\times[0,1]$ cylinders labeled by $|1_{B_2}\rangle$, the diagonal edge on the left is an $S_1\times[0,1]$ cylinder labeled by $|1_{B_1}\rangle$ and similarly the diagonal edge on the right is an $S_3\times[0,1]$ cylinder labeled by $|1_{B_3}\rangle$, and finally the curved edge at the top (between the $B_1,B_3$ vertices) carries the $|\chi\rangle$ state after the summation. We can deform this 4-manifold with boundary by pulling the $B_2$-surface at the peak of the $\Lambda$-shape to the bottom along the pink arrow, arriving at the diagram on the right. This is an allowed deformation in the neighborhood of the boundary of the 4-manifold and doesn't do anything nontrivial\protect\footnotemark, obtaining the bottom-right decorated 4-cobordism. The source of the latter is divided into four 3-manifolds glued along $B_2$-labeled surfaces, and as in figure \ref{gluing then evolving} we can freely apply glue maps without changing the result $|\chi\rangle$. We can thus eliminate the two $|1_{B_2}\rangle$ identity states on the source, obtaining the diagram at the top-right, which is just the diagram on the right in figure \ref{gluing then evolving} (up to an allowed deformation). This proves that $|\chi\rangle=|\chi'\rangle$ as desired.}\label{evolving then gluing}
\end{figure}

Recall that we defined the gluing map of a pair of 3-manifolds $M,M'$ by thickening the combined 3-manifold $M'\circ M$ into $(M'\circ M)\times[0,1]$ in a pinched manner, then applying $U$ on the thickening. This means we can describe the first composition (gluing $M_1,M_3\mapsto M_3\circ M_1$ then applying $U(C)$) and the second composition (applying $U(C_1)\otimes U(C_2)$ then gluing $M_2,M_4\mapsto M_4\circ M_2$) as computing the path-integral-with-boundary $U$ on the two decorated 4-cobordisms with corners shown schematically in figures \ref{gluing then evolving}, \ref{evolving then gluing}. Since the gluing of two identity states is the identity state and the 4-cobordisms are PL-equivalent, we see that the two ways of combining $|\psi\rangle,|\phi\rangle$ to form a state in $\mathcal{H}(M_4\circ M_2,B_1,B_3)$ indeed coincide (a more detailed explanation is provided in the figures below). We refer to this property as the \emph{naturality of the gluing}, and expand on its physical meaning in \ref{summary of 2-functor} - it captures the fact that a topological theory enjoys a very strong notion of protection against local dynamics, popularly phrased as the (slightly misleading) slogan "TQFTs have no propagating degrees of freedom".

\footnotetext{In particular, if we work in the combinatorial setting, it only deforms interior triangulations but doesn't change their underlying combinatorics.}

\begin{figure}[H]
        \includegraphics[width=1\textwidth]{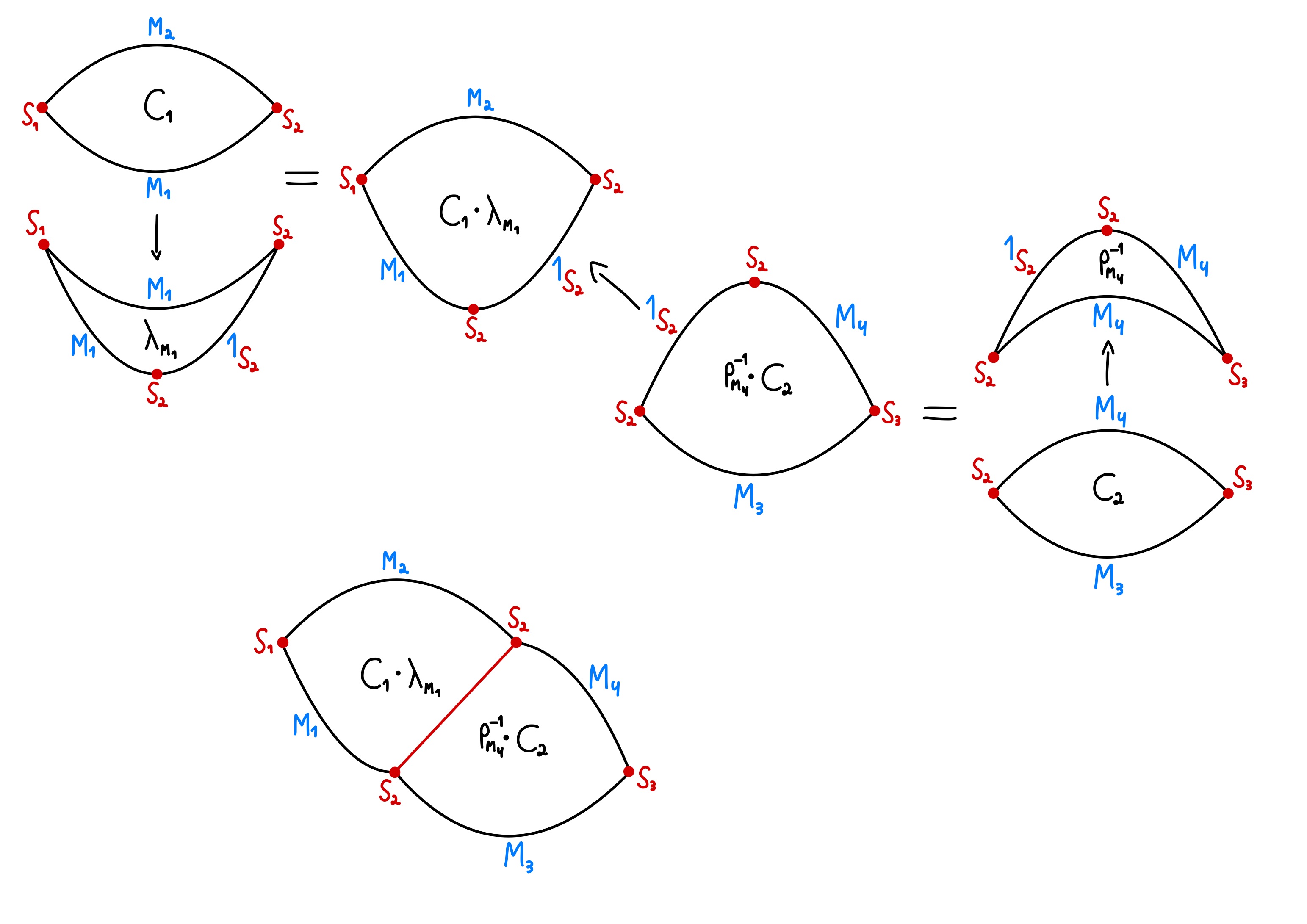}
        \centering{}\caption{The construction of $C$ in the pinched case, drawn schematically two dimensions down. The construction is purely topological so the labels here denote topological objects, not categorical decorations: the red vertices are closed surfaces, the black edges are 3-cobordisms (with topology written in blue) and the white regions are 4-cobordisms (with topology written in black). To construct $C$ we first vertically precompose $C_1$ with $\lambda_{M_1}$ (beginning with the pair on the left and getting the diagram next to it), then we postcompose $C_2$ with $\rho_{M_4}^{-1}$ (beginning with the pair on the right and getting the diagram next to it), then we attach the two composed pairs along the black arrow in the middle to get the diagram on the bottom. The red line denotes an internal $S_2\times[0,1]$ cylinder.}\label{unpinching}
\end{figure}

As for the pinched version, we can define the gluing of two 4-cobordisms:
\begin{equation}
    C_1:M_1\Rightarrow M_2:S_1\to S_2,\quad C_2:M_3\Rightarrow M_4:S'_2\to S_3
\end{equation}
along their creases by converting to the cornered version ("opening up the crease" or "unpinching"). One way this can be done is by vertically precomposing $C_1$ with the pinched combinatorial 4-cobordism:
\begin{equation}
    \lambda_{M_1}:1_{S_2}\circ M_1\Rightarrow M_1: S_1\to S_2\footnotemark
\end{equation}\footnotetext{The notation $1_{S_2}$ refers to the cylinder $S_2\times[0,1]$ and we use it to stress the fact that this cylinder is an identity 1-morphism in (the combinatorial version of) $\text{Bord}_{4,3,2}$. We choose to do so since $\lambda$ has the interpretation of a left unitor in that 2-category.}which has the (interior) topology and the target of the cylinder $M_1\times[0,1]$ but has an (artificial) decomposition of its source into $1_{S_2}\circ M_1$ (which we can obtain for instance by picking a collar neighborhood of an $M_1$-cylinder's crease), then vertically postcomposing $C_2$ with the pinched combinatorial 4-cobordism:
\begin{equation}
    \rho^{-1}_{M_4}:M_4\Rightarrow M_4\circ 1_{S'_2}: S'_2\to S_3
\end{equation}
which has the (interior) topology of the cylinder $M_4\times[0,1]$ (but now with an artificial decomposition of its source), then finally attaching $C_1\cdot\lambda_{M_1}$ to $\rho^{-1}_{M_4}\cdot C_2$ along the $1_{S_2},1_{S'_2}$ (as shown later in figure \ref{unpinching}). This process yields a pinched combinatorial 4-cobordism:

\begin{equation}
    C: M_3\circ M_1\Rightarrow M_4\circ M_2:S_1\to S_3.
\end{equation}

\begin{figure}[H]
        \includegraphics[width=0.8\textwidth]{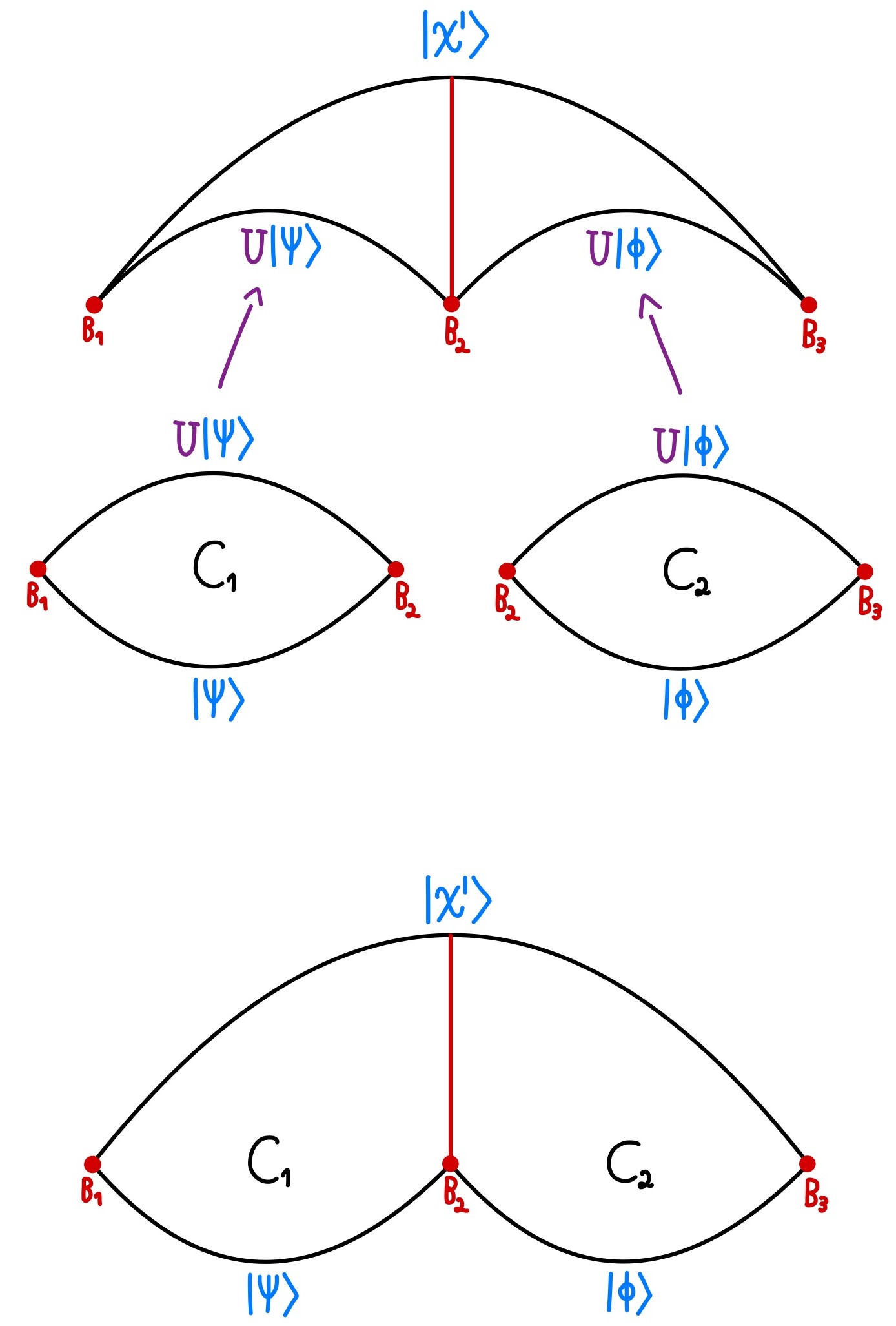}
        \centering{}\caption{The first composition, drawn schematically two dimensions down in the notation of the last few figures. We begin by plugging the state $|\psi\rangle$ into the source $M_1$ of the pinched 4-cobordism $C_1$, then compute the state-sum-with-boundary to get a state $U|\psi\rangle$ on the target $M_2$. We similarly plug $|\phi\rangle$ into the source $M_3$ of $C_2$ to get a state $U|\phi\rangle$ on the target $M_4$. We then plug the pair $U|\psi\rangle\otimes U|\phi\rangle$ into a pinched $M_4\circ M_2$ cylinder to apply the gluing map, obtaining a state $|\chi'\rangle\coloneqq\text{glue}(U|\psi\rangle,U|\phi\rangle)$.}\label{pinched evolving then gluing}
\end{figure}

\begin{figure}[H]
        \includegraphics[width=1\textwidth]{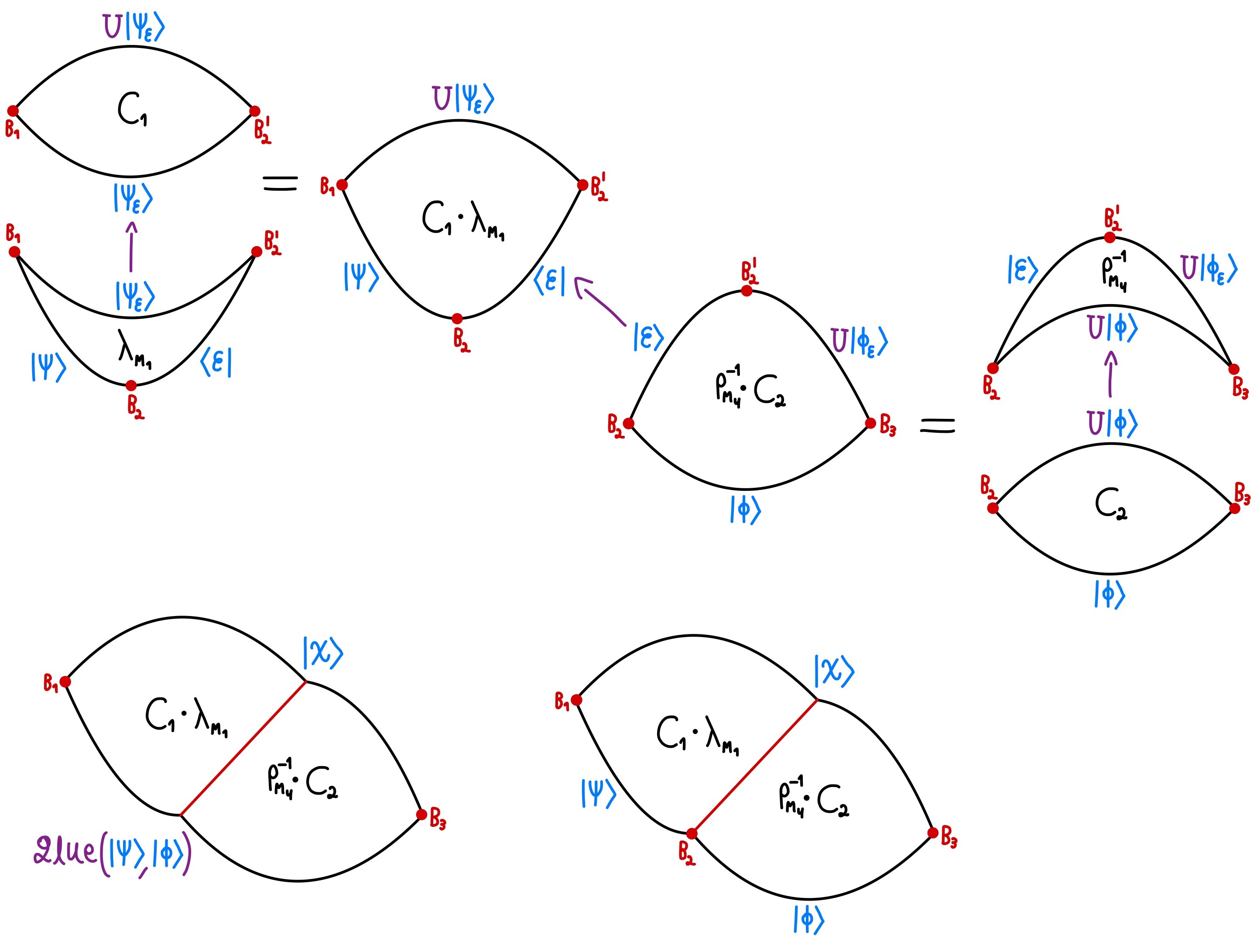}
        \centering{}\caption{The second composition, drawn schematically in the same notation. We begin by picking a BC $B_2'\in\mathcal{B}(S_2)$ and a state $|\varepsilon\rangle\in\mathcal{H}(S_2\times[0,1],B_2,B_2')$ (we will eventually sum over these choices). We then plug the state $|\psi\rangle$ together with $|\varepsilon\rangle$ into the source $1_{S_2}\circ M_1$ of the 4-cobordism $\lambda_{M_1}$, obtaining a state $|\psi_\varepsilon\rangle$ on the target $M_1$ through the state-sum-with-boundary. We then plug the latter state into the source $M_1$ of $C_1$ (as indicated by the purple arrow on the left diagram), obtaining a state $U|\psi_\varepsilon\rangle$ (short for $U(C)$) on the target $M_2$. This is equivalent to performing the state-sum-with-boundary on the 2nd diagram from the left. We similarly plug $|\phi\rangle$ into the source of the right diagram, and together with $|\varepsilon\rangle$ we obtain a pair state $|\varepsilon\rangle\otimes U|\phi_\varepsilon\rangle$ on the target. We then contract the two $|\epsilon\rangle$s and sum over $B_2'$, which is equivalent to computing the state-sum-with-boundary on the bottom-right 4-cobordism, obtaining a state $|\chi\rangle$ on the target $M_4\circ M_2$. As before, the red line denotes an internal $S_2\times[0,1]$ cylinder. Due to the same argument from before, we can harmlessly remove the $B_2$ condition on the source and instead plug $\text{glue}(|\psi\rangle,|\phi\rangle)$ into the source (as in the bottom-left diagram) to get the same $|\chi\rangle$, and this is precisely the second composition. A straightforward deformation of the bottom-right 4-cobordism takes it to the 4-cobordism on the bottom of the previous figure, proving that $|\chi\rangle=|\chi'\rangle$.}\label{pinched gluing then evolving}
\end{figure}

As in the unpinched version, given a triple of BCs $B_i\in\mathcal{B}(S_i)$ and a pair of states:

\begin{equation}
    |\psi\rangle\in\mathcal{H}(M_1,B_1,B_2),\quad|\phi\rangle\in\mathcal{H}(M_3,B_2,B_3)
\end{equation}
we now have two ways of obtaining a state in $\mathcal{H}(M_4\circ M_2,B_1,B_3)$: we can either glue both states to get a state in $\mathcal{H}(M_3\circ M_1,B_1,B_3)$ then apply $U(C,B_1,B_3)$ on this state, or we can first apply $U(C_1,B_1,B_2),\ U(C_2,B_2,B_3)$ and then glue the resulting pair of states together. Once again, the two compositions can be described by applying $U$ on the two 4-cobordisms shown in figures \ref{pinched evolving then gluing}, \ref{pinched gluing then evolving}, and again the topologies are equivalent so the resulting maps coincide (with more details in the figure captions as before). Conceptually, the $\rho,\lambda$ cobordisms play the role of unitors in the corresponding (combinatorial) cobordism category and satisfy the usual coherences.

\subsubsection{Disjoint union of surfaces}\label{2-functor on disjoint1}
Given two (ordered oriented) combinatorial surfaces $S,S'$, we can form their disjoint union $S\uplus S'$. The resulting set of BCs is then (by construction):

\begin{equation}
    \mathcal{B}(S\uplus S')=\mathcal{B}(S)\times\mathcal{B}(S').
\end{equation}
We sometimes denote a pair $B\times B'\in\mathcal{B}(S\uplus S')$ by $B\uplus B'$.

\subsubsection{Disjoint union of 3-manifolds}\label{2-functor on disjoint2}
Given two 3-manifolds $M,M'$ with combinatorial boundaries $\partial M=S_1\uplus S_2,\ \partial M'=S_3\uplus S_4$, we can form their disjoint union $M\uplus M'$ which has combinatorial boundary $\biguplus_{i=1}^4S_i$. Given BCs $B_i\in\mathcal{B}(S_i)$, the resulting space of states $\mathcal{H}$ decomposes (by construction) into:

\begin{equation}
    \mathcal{H}(M\uplus M',B_1,B_2,B_3,B_4)=\mathcal{H}(M,B_1,B_2)\otimes\mathcal{H}(M',B_3,B_4).
\end{equation}

\subsubsection{Disjoint union of 4-manifolds}\label{2-functor on disjoint3}
Given four 3-manifolds $M_1,M_2,M'_1,M'_2$ with combinatorial boundaries $\partial M_i=S_1\uplus S_2,\ \partial M'_i=S_3\uplus S_4$ and 4-cobordisms $C:M_1\to M_2,\ C':M'_1\to M'_2$ pinched along the $S_j$s, we can form the disjoint union $(C\uplus C'):(M_1\uplus M'_1)\to (M_2\uplus M'_2)$. The resulting linear maps then satisfy (by construction):

\begin{equation}
    U(C\uplus C',B_1\uplus B_1',B_2\uplus B_2')=U(C,B_1,B_2)\otimes U(C',B_1',B_2').
\end{equation}

\subsection{2-functoriality - locality, causality and equivalence of boundary conditions}

In this section, we will show that the core data and operations mentioned so far furnish a 2-functor $Z_2:\text{Bord}_{4,3,2}\to\text{2Vect}$, or in other words a \emph{once-extended TQFT}, encoding locality, causality and resolving the issue regarding the combinatorial structure on surfaces needed to define boundary conditions.

Recall that to define a 2-functor $Z_2:\text{Bord}_{4,3,2}\to\text{2Vect}$, we need to assign to every closed surface $S$ a linear (cocomplete) 1-category $Z_2(S)$, to every 3-cobordism $M:S\to S'$ a linear 1-functor $Z_2(M):Z_2(S)\to Z_2(S')$ and to every 4-cobordism $C:M\to M'$ pinched along the shared boundary $\partial M=\partial M'$ (or equivalently cobordism with corners) a linear natural transformation $Z_2(C):Z_2(M)\Rightarrow Z_2(M')$; then we need to prove various "coherence laws" which show that the different types of gluings are well-behaved and commute when they should. We shall begin with $Z_2(S)$.

\subsubsection{The linear 1-category $Z_2(S)$ - combinatorial description}
Fix a closed (ordered oriented) combinatorial surface $S$.

Beforehand, we defined a set of ("classical") boundary conditions $\mathcal{B}(S)$ that depends on the combinatorial structure of $S$. We can extend this to the \emph{combinatorial cylinder 1-category} $\text{ccc}(S)$, whose set of objects is $\text{ccc}(S)^0\coloneqq\mathcal{B}(S)$ and whose vector spaces of 1-morphisms (referred to as "cylinder states" from now on) are:

\begin{equation}
    \text{ccc}(S)^1_{BB'}\coloneqq\mathcal{H}(S\times[0,1],B,B').
\end{equation}
with composition defined by gluing cylinders using the $\text{glue}(\_,\_)$ maps\footnote{Strictly speaking, the gluing of two copies of $S\times[0,1]$ is $S\times[0,2]$, so we need to identify the latter with the former using some diffeomorphism to truly view the gluing of two such unit cylinders as a unit cylinder. We can arbitrarily choose the scaling diffeomorphism that rescales the second coordinate by a factor of 2, though this seems like something that might conflict with associativity of the composition. Fortunately, the (orientation-preserving component of the) self-diffeomorphism group of $[0,1]$ is contractable, hence the group of orientation-preserving diffeomorphisms $[0,2]\to[0,1]$ is contractable as well, so we may be cavalier about such identifications.} and identity states as identity 1-morphisms. This data defines a linear 1-category which can be thought of as describing superpositions of classical fields obeying a "(quantum) Gauss-law constraint", since the space $H(S\times[0,1],B,B')$ (for a fixed combinatorial structure on $S\times[0,1]$) is just defined as formal linear combinations of classical fields and the restriction $H\to\mathcal{H}$ is defined by applying many local "Gauss-law projectors"\footnote{In fact the $\tilde{U}_{\Delta\Delta}$s are very similar in spirit to \cite{LW05}'s Gauss law projectors and the analogy can be made precise: the $\tilde{U}_{\Delta\Delta}$ projectors are products of the $\berkanan_v$ operators, which are exactly the categorified/higher dimensional analog of Levin and Wen's $B_p$ operators.} at each vertex. The $\text{ccc}$ initials can thus also be read as "constrained classical configurations", with emphasis on classical - $\text{ccc}(S)$ doesn't necessarily come with a notion of $\oplus$ of objects\footnote{It is not closed under colimits in general, so in particular even finite coproducts don't always exist.}, necessary for defining superpositions of BCs (and of fields with different BCs). To get the "quantum" version, we look at the \emph{representation 1-category}:

\begin{equation}
    Z_2(S)\coloneqq\mathcal{R}\text{ccc}(-S)=\text{Func}(\text{ccc}(-S)^\text{op},\text{Vect})\cong\text{Func}(\text{ccc}(S),\text{Vect}).
\end{equation}

In addition to being more suitable for defining the extended theory, this representation category has a clean physical interpretation - it essentially closes $\text{ccc}(-S)$ under superpositions of boundary conditions. Under a disjoint union of surfaces $S\uplus S'$, the assigned linear 1-category decomposes (by construction) as:

\begin{equation}
    Z_2(S\uplus S')=Z_2(S)\boxtimes Z_2(S')
\end{equation}
where $\boxtimes$ is the tensor product of cocomplete linear 1-categories\footnote{While many such tensor products exist in the literature with subtle differences, in our case (presheaf categories of linear 1-categories with finite dimensional hom spaces) they roughly coincide. More precisely, they only differ by the size of colimits we limit ourselves to; for Cauchy completions the Deligne product is the relevant operation (naive product followed by Cauchy completion), while for free cocompletions one considers Kelly/Lurie type constructions (\cite{Kel82,Lur17}). For representation/presheaf categories, $\mathcal{R(C)\boxtimes R(D)=R(C\otimes D)}$ where $\otimes$ is the naive tensor product, which reduces to the Deligne product upon restriction to the $\mathcal{R}^\text{Cau}$ subcategories.}. Under orientation reversal $S\to -S$, the linear 1-category $\text{ccc}(S)$ is clearly taken to its opposite $\text{ccc}(-S)\cong\text{ccc}(S)^\text{op}$\footnote{Defined by reversing the directions of all 1-morphisms.}, which takes $Z_2(S)$ to its dual\footnote{With duality data $Z_2(-S)\boxtimes Z_2(S)\xrightarrow{\text{ev}}\text{Vect}\xrightarrow{\text{coev}}Z_2(S)\boxtimes Z_2(-S)$ defined by the Kan extension of the Hom functor along the Yoneda embedding and by the unique linear functor that takes $\mathbb{C}$ to the identity bimodule, respectively.}.

Note that analogs of $\text{ccc}(S)$ and $Z_2(S)$ appear in many places in the physics literature, for instance the category formed by D-branes and string states connecting different D-branes. Our case can be viewed as a generalization of these D-brane categories from the setting of strings to the setting of 3-branes, and we believe that all TQFTs in 4D (under an appropriate definition of "TQFT") can be fruitfully thought of as sigma models into some appropriate notion of a "target space", perhaps using an analog or generalization of Schreiber's cohesive $\infty$-topoi \cite{Sch-dcct}.

\subsubsection{The 1-functors $Z_2(M)$ - combinatorial description}\label{Z_2(M)}
Let $M:S\to S'$ be a 3-cobordism between combinatorial surfaces $S,S'$, which is by definition a 3-manifold with boundary partitioned into $\partial M=S\uplus(-S')$. Note that we can always regard it also as a cobordism $S'\to S$ by reversing orientations - only the relative orientation truly matters.

We saw before that we can assign to $M$ a set of vector spaces $\mathcal{H}(M,B,B')$ parametrized by the BCs $B\in\mathcal{B}(S),B'\in\mathcal{B}(S')$. In fact, this collection of vector spaces furnishes a representation of $\text{ccc}(S\uplus (-S'))\cong\text{ccc}(S)\boxtimes\text{ccc}(S')^\text{op}$. The representation:

\begin{equation}
    \tilde Z_2(M):(\text{ccc}(S)\boxtimes\text{ccc}(S')^\text{op})^\text{op}\cong\text{ccc}(S)^\text{op}\boxtimes\text{ccc}(S')\to\text{Vect}
\end{equation}
is defined on objects (BCs) $B\times B'\in\mathcal{B}(S)\times\mathcal{B}(S')$ by taking them to the corresponding space of field states $\tilde Z_2(M)(B,B')\coloneqq\mathcal{H}(M,B,B')$, defined on 1-morphisms (cylinder states) in $M$'s source $|\psi\rangle\in\mathcal{H}(S\times I,B,B'')$ by taking them to the linear maps:

\begin{equation}
    \tilde Z_2(M)(|\psi\rangle,1_{B'})\coloneqq\text{glue}_{B,B'',B'}^{S\times[0,1],1_S,M}(|\psi\rangle,\_):\mathcal{H}(M,B'',B')\to\mathcal{H}(M\footnotemark,B,B')
\end{equation}
\footnotetext{again, strictly speaking the of such a gluing is $\mathcal{H}((S\times[0,1])\cup_{S\times\{0\}}M,B,B')$, not $\mathcal{H}(M,B,B')$, so we need to pick a diffeomorphism $(S\times[0,1])\cup_{S\times\{0\}}M\to M$ and that might mess with the functoriality (and might also seem somewhat uncanonical/unnatural). However, there is a natural choice in this case. Recall that cobordisms implicitly come with a choice of collar neighborhood of their boundaries, i.e. a neighborhood of $S$ (or $S'$) identified with $S\times[0,1)$ (or $(0,1]\times S'$). We can then "absorb" the $S$-cylinder into $M$'s collar by the same rescaling-by-two diffeomorphism we used to define $\text{ccc}(S)$, or truly using any diffeomorphism $[0,2]\to[0,1]$. Since the space of such diffeomorphisms and the space of collar choices are contractable, we can be cavalier about such choices.} and similarly takes 1-morphisms (cylinder states) in $M$'s target $|\phi\rangle\in\mathcal{H}(S'\times I,B',B'')$ to the linear maps:
\begin{equation}
    \tilde Z_2(M)(1_B,|\phi\rangle)\coloneqq\text{glue}_{B,B',B''}^{M,1_{S'},S'\times[0,1]}(\_,|\phi\rangle):\mathcal{H}(M,B,B')\to\mathcal{H}(M,B',B'').
\end{equation}
The functoriality of this $\tilde Z_2(M)$ follows from the asscociativity property of $\text{glue}(\_,\_)$ that we mentioned in section \ref{gluing}, hence it forms an honest representation of $\text{ccc}(S)\boxtimes\text{ccc}(S')^\text{op}$.

Given such a $\tilde Z_2(M)$, we can now define a functor $Z_2(M):Z_2(S)\to Z_2(S')$ as follows. Since $\text{ccc}(S)^\text{op}\cong\text{ccc}(-S)$ and $\text{ccc}(S')\cong\text{ccc}(-S')^\text{op}$, we may equivalently view $\tilde{Z}_2(M)$ as:

\begin{equation}
    \tilde{Z}_2(M):\text{ccc}(-S)\boxtimes\text{ccc}(-S')^\text{op}\to\text{Vect}.
\end{equation}
We may formally curry the $\text{ccc}(-S')^\text{op}$ to the target by substitution:

\begin{equation}
    \tilde{Z}_2(M):\text{ccc}(-S)\to\text{Func}(\text{ccc}(-S')^\text{op},\text{Vect})=\mathcal{R}\text{ccc}(-S')
\end{equation}
and so we just need to extend the inputs of this $\tilde{Z}_2(M)$ from $\text{ccc}(-S)$ to its representation category $\mathcal{R}\text{ccc}(-S)$. To do so, recall two key facts from section \ref{sec:cats}. First, by the Yoneda lemma we may embed $\text{ccc}(-S)$ into $\mathcal{R}\text{ccc}(-S)$ by taking an object $B\in\text{ccc}(-S)^0$ to the \emph{representable presheaf} $R_B:\text{ccc}(-S)^\text{op}\to\text{Vect}$ defined by: 

\begin{equation}
    R_B(B')=\text{ccc}(-S)^1_{B'B},\quad R_B(f:B'\to B'')=\_\circ f:R_B(B'')\to R_B(B'),
\end{equation}
and taking 1-morphisms $f:B\to B'$ to the natural transformation given by postcomposition $R_f=f\circ\_:R_B\to R_{B'}$. Second, by the co-Yoneda lemma every representation $R:\text{ccc}(-S)^\text{op}\to\text{Vect}$ can be expressed as a \emph{1-coend} of representables:

\begin{equation}
    R(\_)=\int^B R(B)\otimes R_B(\_),
\end{equation}
a notion we expanded on in section \ref{sec:cats} and will revisit in more detail again in section \ref{1-coend formula}. We can extend $\tilde{Z}_2(M):\text{ccc}(-S)\to\mathcal{R}\text{ccc}(-S')$ to a 1-functor $Z_2:\mathcal{R}\text{ccc}(-S)\to\mathcal{R}\text{ccc}(-S')$ by defining for every $R\in\left(\mathcal{R}\text{ccc}(-S)\right)^0$ the representation:

\begin{equation}
    Z_2(M)(R)(\_)=\int^B R(B)\otimes \tilde Z_2(M)(B)(\_)=\int^B R(B)\otimes \mathcal{H}(M,B,\_),
\end{equation}
which is indeed functorial in $\_$ and $R$, and by the co-Yoneda lemma reduces to $\tilde Z_2(M)(B,\_)$ when we insert a representable $R=R_B$, so we can use $\tilde Z_2$ and $Z_2$ interchangeably. From now on, we will almost exclusively use the latter symbol.

\subsubsection{Composition of 1-functors = gluing of 3-manifolds}\label{1-coend formula}
For $Z_2$ to be a 2-functor $\text{Bord}_{4,3,2}\to2\text{Vect}$, it must behave well under the gluing of 3-manifolds. Specifically, given a pair of 3-manifolds $M_1,M_2$ with combinatorial boundaries $\partial M_i= S_i\uplus (-S'_i)$ and a combinatorial isomorphism $f:S'_1\to S_2$, we can consider the 3-manifold $M\coloneqq M_1\cup_f M_2$ as a 3-cobordism $M: S_1\to S_2'$. The assigned (pro)functors must then satisfy:

\begin{equation}
    Z_2(M) = Z_2(M_2)\circ Z_2(M_1)
\end{equation}
where $\circ$ is the composition of (pro)functors $Z_2(M_i):Z_2(S_i)\to Z_2(S'_i)$. Since we defined the (pro)functors $Z_2(M_i)$ using the data of a representation of $\text{ccc}(S_i\uplus (-S'_i))$, it suffices to show that the representation $Z(M):\text{ccc}(S_1\uplus (-S'_2))^\text{op}\to \text{Vect}$ is given by the \emph{1-coend}:

\begin{equation}
    Z_2(M)(\_,\_)=\int^BZ_2(M_2)(B,\_)\boxtimes Z_2(M_1)(\_,B).
\end{equation}

Let us prove this 1-coend formula (and recall what a 1-coend means). By definition, the 1-coend (r.h.s) assigns to a pair of BCs $B_1\in\mathcal{B}(S_1),B_2\in\mathcal{B}(S'_2)$ the quotient space:

\begin{equation}\label{1-coend as a quotient}
    \bigoplus_B Z_2(M_2)(B,B_2)\otimes Z_2(M_1)(B_1,B)/\bigoplus_{B,B',\ |\psi\rangle:B\to B'}\text{Im}G(B,B',|\psi\rangle)
\end{equation}
where the $G(B,B',|\psi\rangle)$ maps have domain and range:

\begin{equation}
    Z_2(M_2)(B',B_2)\otimes\mathcal{H}(S_2\times[0,1],B,B')\otimes Z_2(M_1)(B_1,B)\to \bigoplus_B Z_2(M_2)(B,B_2)\otimes Z_2(M_1)(B_1,B)
\end{equation}
and are defined by the formula:

\begin{equation}
    G(B,B',|\psi\rangle)\coloneqq1_{Z_2(M_2)(B',B_2)}\otimes Z_2(M_1)(1_{B_1},|\psi\rangle)-Z_2(M_2)(|\psi\rangle,1_{B_2})\otimes 1_{Z_2(M_1)(B_1,B)}.
\end{equation}

\begin{figure}[H]
        \includegraphics[width=1\textwidth]{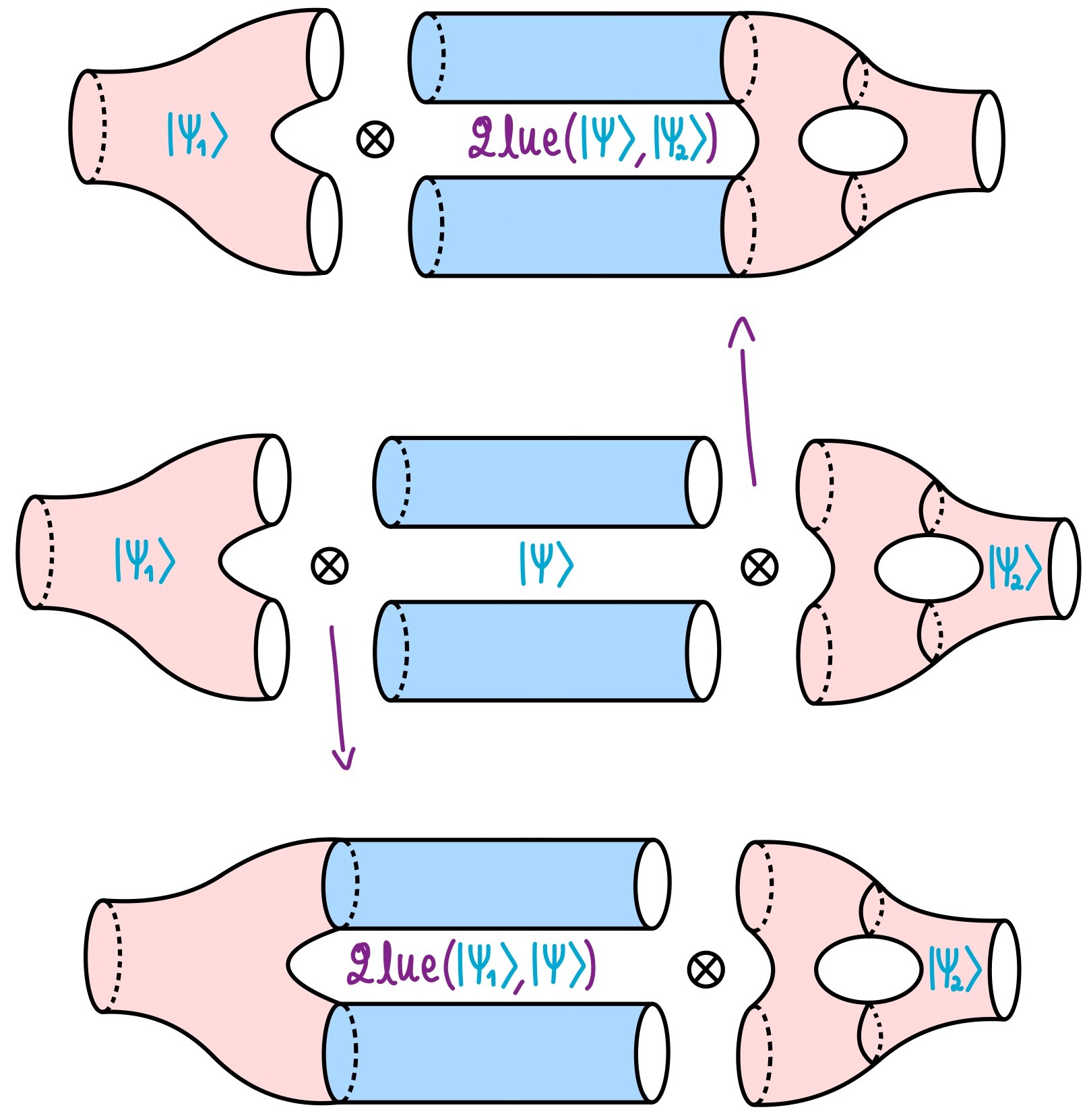}
        \centering{}\caption{The relation defining the (1-)coend has a visual interpretation and topological motivation. In the figure, the 3-manifolds $M_i$ carry states $|\psi_i\rangle$. State spaces on 3-manifolds describe certain superpositions of classical fields, and the gluing map should be interpreted as attaching two classical configurations to form a single field configuration on the entire manifold, extended to superpositions by linearity. This description clearly shows that any state can be decomposed into a state on the disjoint union $M_1\uplus M_2$, but in general there may be some degeneracy in this decomposition as the membrane net description shows: states on $M_1\uplus M_2$ are considered up to isotopies in each manifold separately that preserve the middle boundary $S_2$, while states on $M_1\cup_f M_2$ are also considered up to isotopies that move things through the boundary from $M_1$ to $M_2$ and vice versa. We can thus identify the states in $\mathcal{H}(M_1\cup_f M_2,B_1,B_2)$ as a quotient of $\bigoplus_B\mathcal{H}(M_1,B_1,B)\otimes\mathcal{H}(M_2,B_2,B)$ that identifies states on the latter related by the operation of "detaching a small piece from $M_1$ and attaching it to $M_2$". Stated otherwise, we identify expressions of the form $|\psi_1\psi\rangle\otimes|\psi_2\rangle-|\psi_1\rangle\otimes|\psi\psi_2\rangle$ with the zero state, where $|\psi\rangle$ is a state on the cylinder $S_1'\times[0,1]\cong S_2\times[0,1]$ and $|\psi_1\psi\rangle\coloneqq\text{glue}(|\psi_1\rangle,|\psi\rangle),\ |\psi\psi_2\rangle\coloneqq\text{glue}(|\psi\rangle,|\psi_2\rangle)$, as shown in the above figure. This is just the definition of the 1-coend, hence it captures precisely this intuition.}\label{1-coend intuition}
\end{figure}

For later use, we refer to the first map on the r.h.s by $G_1$ and to the second map on the r.h.s by $G_2$, so we can write $G=G_1-G_2$. The quotient by $\text{Im}G$ has a pictorial definition in our case, illustrated and explained in figure \ref{1-coend intuition}.

For a 1-coend to define a representation of $\text{ccc}(S_1\uplus (-S'_2))$, we also need to describe how cylinder states act on the vector spaces assigned by the 1-coend. To a cylinder state $|\phi\rangle\in\mathcal{H}(S_1\times[0,1],B'_1,B_1)$, the coend assigns the linear map:

\begin{equation}
    \bigoplus_B1_{Z_2(M_2)(B,B_2)}\otimes Z_2(M_1)(|\phi\rangle,1_B)/\bigoplus_{B,B',\ |\psi\rangle:B\to B'}\text{Im}G(B,B',|\psi\rangle).
\end{equation}

The above expression means we define the cylinder state action on representatives of the equivalence classes by the map $\bigoplus_B1_{Z_2(M_2)(B,B_2)}\otimes Z_2(M_1)(|\psi\rangle,1_B)$, then we (rightfully) assume that it descends to equivalence classes under the $/\bigoplus_{B,B',\ |\psi\rangle:B\to B'}\text{Im}G(B,B',|\psi\rangle)$ quotient in a well defined way. This can be confirmed easily by looking at the definition of the $G$ maps and seeing that the above action of cylinder states respects the relations defined by $G$\footnote{This is also a standard property of profunctors: categories of some particular type together with structure-respecting profunctors furnish a 1-category, where the composition of 1-morphisms (which are the profunctors) is defined by taking coends.}.

Now that we explicitly defined the 1-coend, we must show that $Z_2(M)(\_,\_)$ indeed equals this 1-coend, or more precisely that they are canonically isomorphic. We will be more careful and explicit about our various natural identifications in this proof. For a fixed pair of BCs $B_1\in\mathcal{B}(S_1),B_2\in\mathcal{B}(S'_2)$, we wish to describe the vector space $Z_2(M)(B_1,B_2)$ using the glue maps. We first rewrite $M=M_1\cup_f M_2$ as $M\underset{\phi}\cong M_1\cup_{1_{S_2}} J_f\cup_{1_{S'_1}} M_2$ where $J_f$ is the mapping cylinder of $f$ ($J_f\cong S_2\times[0,1]$ as manifolds with boundary, and the boundary combinatorial structures and orientations are those of $S_2,-S'_1$) and $\phi$ is a canonical diffeomorphism\footnote{Further, it is an equivalence of 3-cobordisms, since it respects the collar and boundary identifications at both the source and target of $M$.} given by absorbing half of $J_f$ into $M_1$'s collar and the other half into $M_2$'s using the choice of collars that defines a 3-cobordism. Note that there are also canonical compatible diffeomorphisms:
\begin{equation}
    M_1\xleftarrow[\cong]{\phi_1}M_1\cup_{1_{S_2}}J_f,\quad M_2\xrightarrow[\cong]{\phi_2}J_f\cup_{1_{S_1'}}M_2
\end{equation}
which induce canonical isomorphisms $\Phi^{BB'}_1,\ \Phi^{B'B''}_2$ on the corresponding $\mathcal{H}$ spaces with boundary conditions $B,B'$ or $B',B"$, and similarly $\phi$ induces a $\Phi^{B_1B_2}$ isomorphism on the corresponding $\mathcal{H}$ space. Then the $G_i$s are just the glue maps (composed with a corresponding $\Phi_i$):

\begin{equation}
    G_1(B,B',|\psi\rangle)(\_)=1_{Z_2(M_2)(B',B_2)}\otimes\left(\Phi_1^{B'B_1}\circ\text{glue}^{M_1,J_f,1_{S_2}}_{B_1,B,B'}(\_,|\psi\rangle)\right)
\end{equation}

\begin{equation}
    G_2(B,B',|\psi\rangle)(\_)=\left(\Phi_2^{B_2B}\circ\text{glue}^{J_f,M_2,1_{S'_1}}_{B,B',B_2}(|\psi\rangle,\_)\right)\otimes1_{Z_2(M_1)(B_1,B)}.
\end{equation}
and we can similarly define triple gluing versions:
\begin{equation}
    G_{12}(B,B',B'')\coloneqq\text{glue}^{M_1\cup_{1_{S_2}} J_f,M_2,1_{S'_1}}_{B_1,B',B_2}\circ\left(1_{Z_2(M_2)(B',B_2)}\otimes \text{glue}^{M_1,J_f,1_{S_2}}_{B_1,B,B'}\right):V\to Z_2(M,B_1,B_2)
\end{equation}
\begin{equation}
    G_{21}\coloneqq\text{glue}^{M_1,J_f\cup_{1_{S'_1}} M_2,1_{S_2}}_{B_1,B,B_2}\circ\left(\text{glue}^{J_f,M_2,1_{S'_1}}_{B,B',B_2}\otimes 1_{Z_2(M_1)(B_1,B)}\right):V\to Z_2(M,B_1,B_2)
\end{equation}
Let:
\begin{equation}
    V_{B,B'}\coloneqq Z_2(M_2)(B',B_2)\otimes\mathcal{H}(S_2\times[0,1],B,B')\otimes Z_2(M_1)(B_1,B),\quad V\coloneqq\bigoplus_{B,B'}V
\end{equation}
and:
\begin{equation}
    V'_B\coloneqq Z_2(M_2)(B,B_2)\otimes Z_2(M_1)(B_1,B),\quad V'\coloneqq\bigoplus_B V'_B,
\end{equation}
then we can define:
\begin{equation}
    G_i\coloneqq\bigoplus_{B,B'}G_i(B,B',\_)(\_):V\to V'
\end{equation}
as well as:
\begin{equation}
    G_{12}\coloneqq\bigoplus_{B,B',B''}G_{12}(B,B',B'')
\end{equation}
As mentioned in \ref{gluing}, due to our specific explicit construction of the glue maps there are canonical inclusions:
\begin{equation}
    \iota^{BB'}_1:\mathcal{H}(M_1\cup_{1_{S_2}}J_f,B,B')\hookrightarrow\bigoplus_{B''}Z_2(M_1)(B,B'')\otimes\mathcal{H}(J_f,B'',B')
\end{equation}
\begin{equation}
    \bigoplus_{B''}\mathcal{H}(J_f,B,B'')\otimes Z_2(M_2)(B'',B')\hookleftarrow\mathcal{H}(J_f\cup_{1_{S'_1}}M_2,B,B'):\iota^{BB'}_2
\end{equation}
s.t. $\iota^{BB'}_i$ is a section of the corresponding $\text{glue}$ map, and in particular the following two endomorphisms of $V$ become projectors:
\begin{equation}
    g_1\coloneqq\bigoplus_{B,B'}1_{Z_2(M_2)(B',B_2)}\otimes\left(\iota^{B'B_1}_1\circ\text{glue}^{M_1,J_f,1_{S_2}}_{B_1,B,B'}\right)
\end{equation}
\begin{equation}
    g_2\coloneqq\bigoplus_{B,B'}\left(\iota^{B_2B}_2\circ\text{glue}^{J_f,M_2,1_{S'_1}}_{B,B',B_2}\right)\otimes1_{Z_2(M_1)(B_1,B)},
\end{equation}
and the $G_i$ restrict to isomorphisms:
\begin{equation}\label{isothing}
    \text{Im}g_1\xrightarrow[\cong]{G_1|_{\text{Im}g_1}}V'\xleftarrow[\cong]{G_2|_{\text{Im}g_2}}\text{Im}g_2,\quad \text{Im}g_1g_2\xrightarrow[\cong]{G_{21}}Z_2(M)(B_1,B_2)\xleftarrow[\cong]{G_{12}}\text{Im}g_2g_1
\end{equation}
Note that since the $\iota_i^{BB'}$ are sections of the corresponding $\text{glue}$ maps, we also have $G_i\circ g_i=G_i$. If we denote by $T$ the surjection:
\begin{equation}
    T\coloneqq\bigoplus_B\text{glue}^{M_1,M_2,f}_{B_1,B,B_2}:V'\to Z_2(M,B_1,B_2)
\end{equation}
then proving the 1-coend formula reduces to showing:
\begin{equation}
    \ker T =\text{Im}\left(G_1-G_2\right)
\end{equation}
since the image of a map (in this case $\text{Im}T=Z_2(M,B_1,B_2)$) is isomorphic to the quotient of the domain by its kernel (which in this case is the quotient \ref{1-coend as a quotient}). With the above notations, the associativity of the gluing (see \ref{gluing}) implies:
\begin{equation}\label{a pair of identities}
    g_1\circ g_2=g_2\circ g_1,\quad T\circ G_1=\Phi^{B_1B_2}\circ G_{12}=\Phi^{B_1B_2}\circ G_{21}=T\circ G_2.
\end{equation}
Together with $G_i=G_i\circ g_i$, the right equation in \ref{a pair of identities} implies in particular that the four equated maps are invariant under precomposition with $g_1,g_2$ and since $\Phi^{B_1B_2}$ is an isomorphism we get that $G_{12}\circ g_1\circ g_2=G_{12}$ and $G_{21}\circ g_1\circ g_2=G_{21}$. The right equation also implies $T\circ\left(G_1-G_2\right)=0$, hence $\text{Im}(G_1-G_2)\subseteq\ker T$ and it suffices to show the reverse inclusion. The left equation in \ref{a pair of identities} tells us we have two commuting projectors on $V$, so we can perform a simultaneous eigenvalue decomposition $V=\bigoplus_{\alpha,\beta\in\{0,1\}}V_{\alpha\beta}$ where $V_{\alpha\beta}$ is the $g_1=\alpha\cdot\text{id}_V,\ g_2=\beta\cdot\text{id}_V$ eigenspace, and:
\begin{equation}
    V_{10}\oplus V_{11}=\text{Im}g_1\xrightarrow[\cong]{G_1}V'\xleftarrow[\cong]{G_2}\text{Im}g_2=V_{01}\oplus V_{11},\quad V_{11}=\text{Im}g_1g_2\xrightarrow[\cong]{G_{12}\text{ or }G_{21}}Z_2(M)(B_1,B_2).
\end{equation}
Similarly, $G_i\circ g_i=G_i$ implies that $\ker G_1=V_{00}\oplus V_{01}$ and $\ker G_2=V_{00}\oplus V_{10}$. Finally, let $v'\in V'$, then:
\begin{equation}
\begin{split}
    0=Tv'=TG_1\left(G_1|_{V_{10}\oplus V_{11}}\right)^{-1}v'=\Phi^{B_1B_2}G_{12}\left(G_1|_{V_{10}\oplus V_{11}}\right)^{-1}v'\iff\\
    \iff0=G_{12}\left(G_1|_{V_{10}\oplus V_{11}}\right)^{-1}v'\iff\left(G_1|_{V_{10}\oplus V_{11}}\right)^{-1}v'\in V_{10}
\end{split}
\end{equation}
and $\left(G_1|_{V_{10}\oplus V_{11}}\right)^{-1}v'\in V_{10}\implies\exists v\in V_{10}:v'=G_1v=(G_1-G_2)v$, therefore $\text{ker}T\subseteq\text{Im}(G_1-G_2)$.

As a final remark, note that the associativity of the gluing also implies that the canonical actions of $S_1,-S_2'$-cylinder states on $M$ agrees with their canonical action on the coend, hence the canonical isomorphisms of vector spaces $Z_2(M)(B_1,B_2)\cong\int^B Z_2(M_2,B_2,B)\otimes Z_2(M_1,B,B_1)$ described above lifts to an equivalence of representations (i.e., the isomorphisms commute with cylinder states interpolating between $B_1$s and $B_2$s).

\subsubsection{The linear 1-category $Z_2(S)$ does not depend on the combinatorial structure on $S$}\label{Z_2(S)ind}
Before we move on to the membrane-net version of $Z_2(M)$ and the data assigned to 4-cobordisms, note that we still did not get rid of the combinatorial structure on surfaces. We can do a similar decoupling trick like the one we used in section \ref{decoupling} to "decouple the geometry from the topology" on the 3-manifolds except this time it turns out we can skip an important step - the "projectors" will just be equivalences. Let $\Delta,\Delta'$ be two combinatorial structures on a (topological) surface $S$ and define the functor $F_{\Delta'\Delta}:Z_2(S_\Delta)\to Z_2(S_{\Delta'})$ (where $S_\Delta$ is short for the combinatorial surface $(S,\Delta)$) to be $Z_2(S\times[0,1])$, where the cylinder $S\times[0,1]$ is given the combinatorial structures $\Delta,\Delta'$ on its boundaries (and an arbitrary combinatorial structure in the interior). Since the 1-functors assigned to 3-cobordisms depend on the combinatorial structure of the 3-cobordism only through its restriction to the boundaries and the composition of two cylinders is a cylinder, the $F_{\Delta'\Delta}$s are fixed by the choice of $\Delta,\Delta'$ and satisfy:

\begin{equation}
    F_{\Delta_3\Delta_2}\circ F_{\Delta_2\Delta_1} = F_{\Delta_3\Delta_1}.
\end{equation}

Thus - due to the same argument as we used to go from $(H,\tilde{U})$ to $(\mathcal{H},U)$ - the essential images $\text{Im}F_{\Delta\Delta}$ (which are subcategories of the $Z_2(S_\Delta)$s) depend on the combinatorial structure $\Delta$ only up to unique equivalence of categories, and the 1-functors $Z_2(M):Z_2(S)\to Z_2(S')$ assigned to 3-cobordisms $M:S\to S'$ (and similarly for $S'\to S$) depend on the boundary combinatorial structures only up to canonical (pre-,post-)composition with the $F_{\Delta'\Delta}$s, so we can safely ignore the choice of combinatorial structure on surfaces so long as we restrict to the essential images of the $F_{\Delta\Delta}$s. In this case however (as opposed to section \ref{decoupling}), $F_{\Delta\Delta}$ is by definition the $\text{ccc}\to\mathcal{R}\text{ccc}$ extension of profunctor induced by the identity functor of $\text{ccc}(S_\Delta)$ hence becomes the identity functor when we work with the representation categories $Z_2(S_\Delta)$, so $\text{Im}F_{\Delta\Delta}=Z_2(S)$ and we see that $Z_2(S_\Delta)$ itself depends on $\Delta$ only up to unique equivalence! We can therefore omit the choice of combinatorial structures on surfaces when working with the $Z_2(S)$s or with the 1-functors between them $Z_2(M)$, even without restricting to a subcategory of the $Z_2(S)$s.

\subsubsection{The linear 1-category $Z_2(S)$ - membrane-net description}\label{mem1cat}
There is a second (equivalent) description of $\text{ccc}(S)$ in terms of membrane-nets which is manifestly topological and much more convenient for intuition and proofs (though not necessarily for explicit computations), and in turn will yield a skein-theoretic description of $Z_2(S)$.

Let $S$ be a (topological) surface. We can define the \emph{surface skein selvage} 1-category $\text{sss}(S)$ as follows:
\begin{itemize}
    \item The set of objects $\text{sss}(S)^0$ is $\mathcal{B}^\text{mem}(S)$, the set of (rigid) boundary foams on $S$.
    \item Given a pair of boundary foams $F_1,F_2\in\mathcal{B}^\text{mem}(S)$, we define the space of 1-morphisms $\text{sss}(S)^1_{F_1F_2}$ to be $\mathcal{H}^\text{mem}(S\times[0,1],F_1,F_2)$.
    \item The composition operation of $|\psi\rangle\in\text{sss}(S\times[0,1])_{BB'},\ |\psi'\rangle\in\text{sss}(S\times[0,1])_{B'B''}$ is $\text{glue}(|\psi\rangle,|\psi'\rangle)$, denoted $|\psi\rangle\circ|\psi'\rangle$ or $|\psi'\rangle\circ|\psi\rangle$ depending on one's preferred 1-categorical notation.
    \item The identity 1-morphism $1_F$ of a boundary foam $F$ is the identity state of $F$.
\end{itemize}
We denote $\text{sss}(S)$'s full subcategory on $\mathcal{B}^\text{mem}_\text{tri}(S)$ by $\text{sss}(S)_\text{tri}$, and the full subcategory on $\mathcal{B}^\text{mem}_\Delta(S)\subseteq\mathcal{B}^\text{mem}_\text{tri}(S)$ by $\text{sss}(S)_\Delta$. Our goal in this section will be to show that $\text{ccc}(S,\Delta)\cong\text{sss}(S)_\Delta$ and that $\text{sss}(S)_\Delta,\ \text{sss}(S)_\text{tri}$ have the same additive completion as the larger category $\text{sss}(S)$, thereby showing that all three $\text{sss}(S)$ variations have the same representation category (and in particular give different descriptions of the same 1-category $Z_2(S)$ upon taking $\mathcal{R}$s).

First, let us prove that $\text{sss}(S)$ is equivalent to its full \emph{additive} subcategory on $\mathcal{B}^\text{mem}_\Delta(S)\subseteq\mathcal{B}^\text{mem}(S)$ (the subset of boundary foams respecting $\Delta$), denoted $\text{sss}(S)^\oplus_\Delta$. It suffices to show that every boundary foam $F\in\mathcal{B}^\text{mem}(S)$ is isomorphic to a direct sum $\overline{F}=\bigoplus_i \overline{F}_i$ of boundary foams respecting $\Delta$ $\overline{F}_i\in\mathcal{B}^\text{mem}_\Delta(S)$. Thus, let $F\in\mathcal{B}^\text{mem}(S)$. We will construct its \emph{$\Delta$-trivalentization} $\varphi_\Delta :F\rightleftarrows\overline{F}:\varphi_\Delta^{-1}$ by applying a sequence of isomorphisms in $\text{sss}(S)$ that compose to $\varphi_\Delta$. Each of those isomorphisms will be a \emph{local move morphism}, meaning it looks like an identity state everywhere outside an embedded cylinder $D^2\times[0,1]\hookrightarrow S\times[0,1]$ (where the embedding map is the identity on the interval coordinate) and in that cylinder it just looks like a 2-morphism $\alpha$ in $\mathcal{C}^2$\footnote{In particular, it may be that $\alpha$ is an identity 2-morphism whose boundary restrictions $\alpha|_{S\times\{0\}},\ \alpha|_{S\times\{1\}}$ are different in $\mathcal{B}^\text{mem}(S)$ but represent the same 1-morphism in $\mathcal{C}$. For instance, it may be that the two boundaries are (progressive) isotopies of the same 1-morphism (in which case we will call the local move morphism a \emph{local isotopy}, or that they differ by the addition of an identity vertex/wire.}. In the following paragraph, we will construct such a sequence of local move isomorphisms.

Let $\Delta$ be a combinatorial structure on $S$ and let $F\in\mathcal{B}^\text{mem}(S)$ be a boundary foam. We will show that $F$ decomposes into a direct sum of trivalent boundary foams respecting $\Delta$ as follows:
\begin{enumerate}
    \item We can perturb $F$ using local isotopies into an isomorphic boundary foam that is in general position with $\Delta$ (meaning the vertices of $F$ lie only in the interior of $\Delta$'s 2-simplices, $F$'s edges intersect the edges of $\Delta$ transversally and $F$ is completely disjoint from $\Delta^0$).
    \item Let $e\in\Delta^1$. If $F$ intersects $e$ in $n\geq1$ points then $F\cap e$ can be identified with some object $A_1\Box \cdots \Box A_n$. We can decompose $F$ into a direct sum $F=\bigoplus_k F_k^{\oplus N_k}$, where each $F_k$ intersects $e$ in a single point labeled by a simple object $B_k$ from our chosen complete set, and the projection-inclusion morphisms $p_k:F\rightleftarrows F_k^{\oplus N_k}:i_k$ defining the direct sum decomposition will be local morphisms supported on a small disk around $e$. $F_k$ is identical to $F$ outside a small neighborhood of $e$, and in that neighborhood the $A_1,\dots,A_n$ wires split into the corresponding $\rho$-$\iota$ pair as in figure \ref{F-Fk}:
    \begin{figure}[H]
        \includegraphics[width=0.7\textwidth]{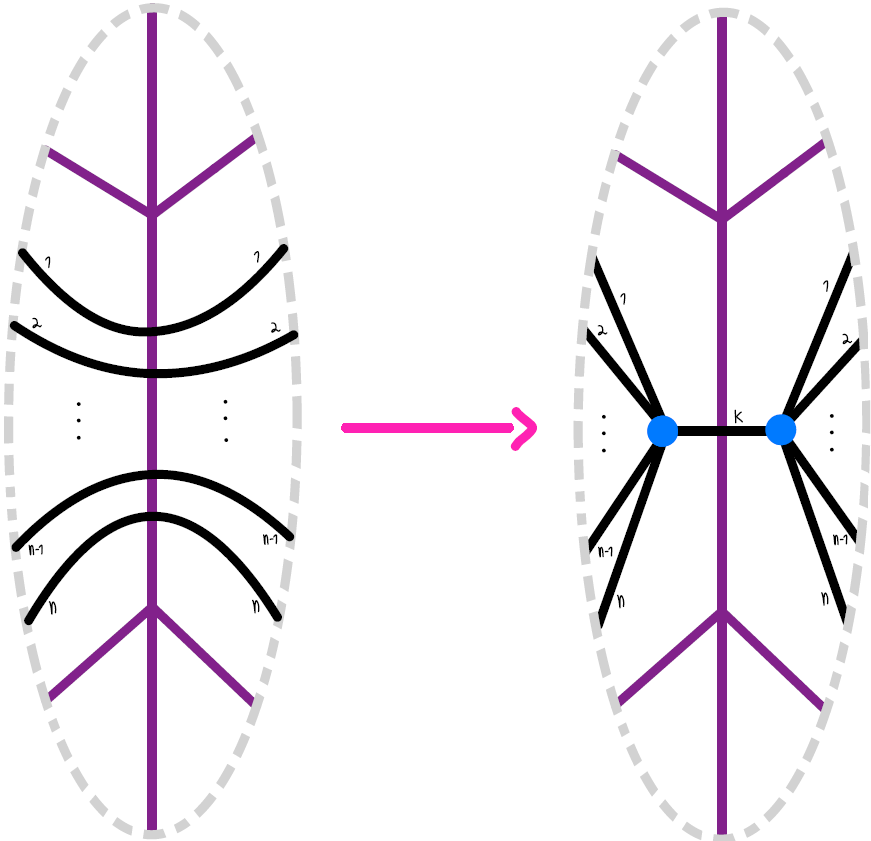}
        \centering{}\caption{\label{F-Fk}The difference between $F$ and $F_k$ is contained entirely in a small disk around the edge $e$. The edges of the triangulation are shown in purple, the object wires of $F_k$ are shown in black and the 1-morphism vertices of $F_k$ are shown in blue. Unlike $F$ (which intersects the purple edge in the middle $n$ times), the summand $F_k$ intersects it only in a single point. The $1,\dots,n$ on the exterior edges label the objects $A_1,\dots,A_n$ while the $k$ in the middle denotes the simple objects $B_k$. The blue vertices are the corresponding $\rho_k$-$\iota_k$ pair.}
    \end{figure}
        Both the 2-morphisms defining $p_k,i_k$ and the 1-morphisms $\rho_k,\iota_k$ are taken from the definition of the direct sum of objects in $\mathcal{C}$ applied on the decomposition of $A_1\Box\cdots\Box A_n$ into simples $\bigoplus_kB_k$, so that everything is uniquely defined. We repeat this for all $e\in\Delta^1$ and focus on a particular summand from now on.
    \item Let $F$ be one of the summands from the previous step, which is an arbitrary boundary foam in general position with $\Delta$ that intersects each $e\in\Delta^1$ in a single point (or doesn't intersect it). We now apply a local move isomorphism on each $s\in\Delta^2$ (which is an embedded disk), merging all of the 1-morphism vertices in $s$ into a single vertex (and if there weren't any such 1-morphism vertices we place an identity vertex). The condition on the intersections with $\Delta^1$ ensures this vertex is at most trivalent.
    \item Let $v$ be a vertex of $F$ labeled by a 1-morphism $f$, then $f$ has a (unique) decomposition into simple 1-morphisms $f=\bigoplus_{i}a^{\oplus m_i(f)}_i$, where $i$ runs over our chosen complete set of simple 1-morphisms in the corresponding $\text{Hom}$-category and the $m_i(f)$ are the integers counting the number of times each $a_i$ appears in the decomposition of $f$. This induces a direct sum decomposition of $F=\bigoplus_{i_1,\dots,i_n} F_{i_1,\dots,i_n}^{\oplus m_{i_1}(f_1)\cdots m_{i_n}(f_n)}$ into foams identical to $F$ except the labels $f_1,\dots,f_n$ on the vertices $v_1,\dots,v_n$ of $F$ have been replaced by the simple 1-morphisms $a_{i_1},\dots,a_{i_n}$, and the morphisms defining this direct sum decompositions are compositions of the local move morphisms defining the direct sum decomposition of each $f_j$\footnote{where the disks supporting each such local move morphism are disjoint and each surrounds a small region around a unique $f_j$ vertex, so that the composition of those local move morphisms will be order independent).}. We will once again focus on a particular summand $F_{i_1,\dots,i_n}$, which we denote by $F$ in the next step.
    \item We thus obtained a boundary foam $F$ in general position with $\Delta$ with a single vertex in the interior of each $s\in\Delta^2$, at most a single wire intersecting each $e\in\Delta^1$, and with simple labelings. We now use local move isomorphisms to add an identity wire intersecting every edge of $\Delta$ which $F$ does not intersect already, where the endpoints of those wires are the vertices in the interior of the 2-simplices on either sides of the edge. This yields a boundary foam that respects $\Delta$.
\end{enumerate}
This shows that the full subcategory of $\text{sss}(S)$ on the subset $\mathcal{B}^\text{mem}_\Delta(S)\subseteq\mathcal{B}^\text{mem}(S)$ of boundary foams that respect $\Delta$ (which we denoted by $\text{sss}(S)_\Delta$) has the same Cauchy completion as $\text{sss}(S)$ (and in particular has the same representation category). Note that this also implies that $\text{sss}(S)_\text{tri}$ has the same Cauchy completion as those two since it is the full subcategory of $\text{sss}(S)$ on $\mathcal{B}^\text{mem}_\text{tri}$, a subset of the objects satisfying $\mathcal{B}^\text{mem}_\Delta(S)\subseteq\mathcal{B}^\text{mem}_\text{tri}(S)\subseteq\mathcal{B}^\text{mem}(S)$.

We now claim that $\text{sss}(S)_\Delta\cong\text{ccc}(S,\Delta)$, and will prove that in the next paragraph.

Recall that we previously defined a map $F\to F_\Delta$ which takes a boundary foam $F\in\mathcal{B}^\text{mem}_\Delta(S)$ to a partial state $F_\Delta\in\mathcal{B}(S,\Delta)$. This extends to a functor $G_{S,\Delta}:\text{sss}_\Delta(S)\to\text{ccc}(S,\Delta)$ by taking a membrane-net with rigid BCs $\psi\in\mathcal{H}^\text{mem}(S\times[0,1],F,F')$ (where $F,F'\in\mathcal{B}^\text{mem}_\Delta(S)$) to the of membrane-nets with flexible BCS that it represents:
\begin{equation}
    G_{S,\Delta}(\psi)\in\mathcal{H}^\text{mem}_{\Delta\times\{0\}\uplus\Delta\times\{0\}}(S\times[0,1],F_\Delta,F'_\Delta)\cong\mathcal{H}(S\times[0,1],F_\Delta,F'_\Delta)
\end{equation}
The functor $G_{S,\Delta}$ is clearly surjective on the object sets and cylinder state spaces (so it's an essentially surjective full functor). It remains to show that it is injective on state spaces (in other words, that it is a faithful functor). Since the only difference between the state spaces in both categories is the rigidity of the BCs, what we need to show is that every pair of membrane-nets $\psi,\psi'\in\mathcal{H}^\text{mem}(S\times[0,1],F,F')$ that are related by an isotopy $\phi:S\times[0,1]^2\to S\times[0,1]$ that satisfies:

\begin{equation}
    \forall p\times s\in S\times[0,1]:\phi(p,s,0)=(p,s),\quad \phi(\psi,1)=\psi'
\end{equation}
\begin{equation}
    \forall t\in[0,1]:\phi(F,0,t)\in\Delta(F_\Delta)\times\{0\},\ \phi(F',1,t)\in\Delta(F'_\Delta)\times\{1\}
\end{equation}
are also related by an isotopy satisfying the stricter conditions:
\begin{equation}
   \phi(\psi,1)=\psi',\quad \forall p\times s\in S\times[0,1]:\phi(p,s,0)=(p,s)
\end{equation}
\begin{equation}
    \forall t\in[0,1]:\quad\left[\phi(F,0,t)=F\ \text{and}\ \phi(F',1,t)=F'\right].
\end{equation}
It suffices to show that given some $F\in\mathcal{B}^\text{mem}_\Delta(S)$, the space of diffeomorphisms $\phi:S\to S$ satisfying $\phi(F)\in\Delta(F_\Delta)$ is simply connected\footnote{Depending on one's conventions, we might need to prove the more refined statement that every \emph{smooth} closed loop in that space can be \emph{smoothly} contracted to the trivial loop. We prove a stronger statement in appendix A.}. We show in appendix A that this space in fact admits a smooth deformation retraction to the identity diffeomorphism.

\subsubsection{The 1-functors $Z_2(M)$ - membrane-net description}\label{1-funcs memnets}
Let $M:S\to S'$ be a 3-cobordism between (topological) surfaces $S,S'$. We showed before that $M$ naturally defines a 1-functor $Z_2(M):Z_2(S)\to Z_2(S')$ and used the combinatorial description to define this 1-functor. Now that we have an equivalent description of the linear 1-categories $Z_2(S),\ Z_2(S')$ in terms of membrane-nets, we can also provide a membrane-net description of $Z_2(M)$.

Recall that to define a functor $Z_2(S)\to Z_2(S')$, we found it more convenient to instead construct a representation $\text{ccc}(S)^\text{op}\boxtimes\text{ccc}(S')\cong\text{ccc}(-S)\boxtimes\text{ccc}(-S')^\text{op}\to\text{Vect}$, and by currying together with a coend extension this notion was equivalent to a (cocontinuous) functor $\mathcal{R}\text{ccc}(-S)\to\mathcal{R}\text{ccc}(-S')$, i.e. $Z_2(S)\to Z_2(S')$). In practice, it was a bit easier to construct a representation $\text{ccc}(S)^\text{op}\boxtimes\text{ccc}(S')\to\text{Vect}$, which gave us a representation of the former kind by reversing orientations. Using the skein-theoretic description of $Z_2(S),\ Z_2(S')$, we could instead construct a representation $\text{sss}(S)^\text{op}\boxtimes\text{sss}(S')\to\text{Vect}$, so we will now describe such a representation $Z_2(M)$ and interpret it as a (cocontinuous) 1-functor $Z_2(M):\mathcal{R}\text{ccc}(-S)\to\mathcal{R}\text{ccc}(-S')$ by the same currying + coend idea.

The membrane-net version of the representation $Z_2(M)$ is defined on objects $F\times F'\in\mathcal{B}^\text{mem}(S)\times\mathcal{B}^\text{mem}(S')$ by taking them to the corresponding space of membrane-nets:

\begin{equation}
    Z_2(M)(F,F')\coloneqq\mathcal{H}^\text{mem}(M,F,F'),
\end{equation}
defined on cylinder membrane-nets $\psi\in\mathcal{H}^\text{mem}(S\times[0,1],F,F'')$ by taking them to the linear map:

\begin{equation}
    Z_2(M)(\psi\rangle,1_{F'})\coloneqq\text{glue}_{F,F'',F'}^{S\times[0,1],1_S,M}(\psi,\_):\mathcal{H}^\text{mem}(M,F'',F')\to\mathcal{H}^\text{mem}(M,F,F')
\end{equation}
and similarly takes cylinder membrane-nets $\psi'\in\mathcal{H}(S'\times I,F',F'')$ to the linear map:
\begin{equation}
    Z_2(M)(1_F,\psi')\coloneqq\text{glue}_{F,F',F''}^{M,1_{S'},S'\times[0,1]}(\_,\psi'):\mathcal{H}^\text{mem}(M,F,F')\to\mathcal{H}^\text{mem}(M,F',F'').
\end{equation}
The functoriality of this $Z_2(M)$ follows from the associativity property of $\text{glue}(\_,\_)$ that we mentioned before, thus $Z_2(M)$ is a genuine representation. To see that it is equivalent to the combinatorial version, simply apply the canonical $\mathcal{H}^\text{mem}\cong\mathcal{H}$ isomorphism for fixed BCS together with the $\mathcal{R}\text{ccc}(-S)\cong\mathcal{R}\text{sss}(-S)$ equivalence described in section \ref{mem1cat}.

Note that while $\left\{Z_2(M)(F,F')\right\}_{F,F'}$ seems to be an infinite-dimensional collection of different vector spaces, they do vary isomorphically under isotopies of $F,F'$ (through the corresponding cylinder states induced by such isotopies). However, these isomorphisms depend on the specific path of boundary foams in certain cases, determined by the endpoints only up to a certain discrete group action. We will expand on this in section \ref{MC2G}. It will turn out that for $S,S'$ other than the 2-sphere and the 2-torus, there is no dependence on the path of isotopies and one can safely relax the rigidness of the boundary foams, whereas for $S,S'$ the 2-sphere or the 2-torus one can do so if they track certain hidden gradings. An important caveat is that this only holds if the boundary foams have no nontrivial automorphisms as decorated graphs which can be realized by isotopies.

\subsubsection{Composition of 1-functors - membrane-net description}
Similarly to the combinatorial description, given a pair of 3-cobordisms $M_1:S_1\to S_2,\ M_2:S_2\to S_3$ we can form their composition $M\coloneqq M_2\circ M_1$, and 2-functoriality of our TQFT requires $Z_2(M)$ to equal $Z_2(M_2)\circ Z_2(M_1)$. Since we already proved this equation in the combinatorial description and showed that the two descriptions of the 1-categories assigned to surfaces $Z_2(S),Z_2(S')$ and of the 1-functors assigned to 3-cobordisms $Z_2(M)$ are equivalent, this equation follows for the membrane-net version as well. However, we can actually reprove it in the membrane-net description much more easily, shedding some light on the 1-coend formula from a different perspective.

Recall that since we defined the $Z_2(M_i)$ in the membrane-net picture by constructing certain representations of the surface skein selvage category assigned to $\partial M$, the composition $Z_2(M_2)\circ Z_2(M_1)$ is defined using \emph{1-profunctor composition} (also known as a \emph{1-coend}), denoted by:

\begin{equation}\label{mem1coend}
    Z_2(M)(\_,\_)=\int^FZ_2(M_2)(F,\_)\boxtimes Z_2(M_1(\_,F)
\end{equation}
and defined exactly like we described in the combinatorial version, except that now the direct sums of vector spaces are indexed by boundary foams, which form an infinite-dimensional manifold. However, the proof of \ref{mem1coend} is actually much simpler in this setting: it follows directly from the fact that any isotopy (rel boundary) of a foam in $M$ can be performed by a sequence of isotopies that each either fix the $S_2$ in the interior, or only act in a thickened neighborhood of this $S_2$. The former types of isotopies are already taken care of by the definition of $Z_2(M_1)(F_1,F),\ Z_2(M_2)(F,F_2)$ for arbitrary $F_1,F,F_2$ and the latter type of isotopies quotient out exactly the cylinder relation in figure \ref{1-coend intuition} for cylinders containing no non-identity 2-morphism vertices. Local moves that change the $F$ on $S_2$ (given by cylinder relations involving non-identity 2-morphism vertices) are also taken into account since we can always use the second kind of isotopies to move all of $F$ into either $M_1$ or $M_2$, perform the desired local moves inside that 3-manifold, then isotope $F$ back into position. Clearly, this captures all the new allowed manipulations due to the cylinder relations, and nothing more than that.

\subsubsection{The natural transformations $Z_2(C)$}

Finally, to a pair of 3-cobordisms $M, M':S_1\to S_2$ and a 4-cobordism $C:M\Rightarrow M'$ (either pinched along the shared boundary $\partial M=\partial M'$ or unpinched) we should assign a natural transformation $Z_2(C):Z_2(M)\Rightarrow Z_2(M')$. Since we defined the linear 1-functor $Z_2(M)$ in the combinatorial setting by specifying a certain representation $\text{ccc}(S_1)^\text{op}\boxtimes\text{ccc}(S_2)\to\text{Vect}$ (up to an inversion of orientations), it suffices to describe a natural transformation of such representations. Explicitly, to every pair of BCs $B\in \mathcal{B}(S),B'\in\mathcal{B}(S')$ we should assign a linear map:

\begin{equation}
    Z_2(C)(B,B'):\mathcal{H}(M,B,B')\to\mathcal{H}(M',B,B')
\end{equation}

that commutes with the action of cylinder states. We let this map be $U(C,B,B')$ from \ref{4cobwithcorners} or \ref{pinched4cob} (depending on the chosen convention). To see that it commutes with the action of cylinder states, note that this is just a special case of the naturality coherence mentioned in \ref{glueside}\footnote{In fact this is just the whiskering variant whereas in that section we defined general horizontal composition.}.

As for the membrane-net version, it again suffices to describe a linear natural transformations of the $\text{sss}(S)^\text{op}\uplus\text{sss}(S')\to\text{Vect}$ representation that we denoted by $Z_2(M),\ Z_2(M')$. We let the components of this representation be the $U^\text{mem}(C,B,B')$ from from \ref{4cobwithcorners} or \ref{pinched4cob} (depending on the chosen convention).

\subsubsection{Vertical and horizontal functoriality of $Z_2$}
For $Z_2$ to be a 2-functor, it must satisfy two final conditions, which we refer to as \emph{vertical functoriality} and \emph{horizontal functoriality}. The former requires $Z_2(C_2\cdot C_1)=Z_2(C_2)Z_2(C_1)$ (in other words the vertical composition of 4-cobordisms turns into the composition of natural transformations upon an application of $Z_2$) and the latter requires $Z_2(C_2\circ C_1)$ to commute with the corresponding gluing maps\footnote{which play the role of a bicategorical compositor in this case, see the review on pseudofunctors of bicategories.}. At the level of representables, the vertical functoriality reduces to showing $U(C_2\cdot C_1)=U(C_2,B,B')U(C_1,B,B'))$ (which we mentioned in \ref{4cobalong3cobwithboundary}) and the horizontal functoriality reduces to the naturality coherence of the gluings mentioned in \ref{glueside}. For general representations, the corresponding conditions are forced by cocontinuity.

\subsubsection{Monoidal functoriality}
The 2-categories $\text{Bord}_{4,3,2},\ 2\text{Vect}$ come with canonical monoidal structures $\uplus,\ \boxtimes$, where the former is the disjoint union of manifolds and the latter is the tensor product of cocomplete linear 1-categories. Moreover, both of them are equipped with \emph{symmetric} structures, meaning they come with canonical braiding 1-morphisms $\beta_{A,B},\tau_{A,B}$, braiding naturality 2-morphisms $\beta_{f,B},\tau_{f,B},\beta_{A,g},\tau_{A,g}$, monoidality 2-morphisms $\tilde{\beta}_{A,B},\tilde{\tau}_{A,B}$ and syllepsis' $\nu_{A,B},s_{A,B}$ satisfying a long list of coherence axioms. The last ingredient we need for $Z_2$ to be a once-extended TQFT is for it to be a \emph{symmetric monoidal 2-functor} between these two 2-categories, meaning it preserves the symmetric monoidal structure in some weak sense. The definition of a symmetric monoidal structure on a (strict or weak) 2-category is quite involved and the definition of a symmetric monoidal 2-functor is even more involved\footnote{See \cite{Gur11} for the axioms of a braided monoidal functor between bicategories and \cite{GO13} for the symmetric case.}, making this property difficult to verify in general. Fortunately, $Z_2$ is much stricter in our case - we constructed everything such that (on representables) $Z_2$ will send every component of the symmetric monoidal structure in $\text{Bord}_{4,3,2}$ exactly to the corresponding component in 2Vect, making it maximally strict\footnote{Again, on representables.} w.r.t to the symmetric monoidal structure (but not w.r.t the 2-categorical structure due to the nontrivial glue maps). We will therefore have no axioms to verify once we show this identification, since cocontinuity will enforce symmetric monoidality on general inputs (and not just representables).

The monoidal structure on $\text{Bord}_{4,3,2}$ is defined on any pair of manifolds (of the same dimension) by simply taking their disjoint union. Given a pair of closed surfaces $S_1,S_2$, the braiding 1-morphism $\beta_{S_1,S_2}$ is defined as the 3-cobordism:

\begin{equation}
    \beta_{S_1,S_2}:S_1\uplus S_2\to S_2\uplus S_1
\end{equation}
with underlying topology $R^{S_2}_{S_1}\coloneqq(S_1\uplus S_2)\times[0,1]$, source diffeomorphism $\phi_{R^{S_2}_{S_1}}|_{\partial_1R^{S_2}_{S_1}}=1_{S_1\uplus S_2}$ and target diffeomorphism $\phi_{R^{S_2}_{S_1}}|_{\partial_2R^{S_2}_{S_1}}$ defined on each summand $S_i$ as the identity while formally swapping their order in the disjoint union. The structure 2-morphisms are then also identities but with different formal order in the $\uplus$ decomposition of their boundaries.

Similarly, the monoidal structure on 2Vect is the tensor product of cocomplete linear 1-categories. The symmetric structure is once again defined by identity functors and natural transformations with formal swappings of the order inside each tensor product defining the sources/targets.

Finally, to see that $Z_2$ identifies these two structures with one another, note that we already mentioned all of the relevant properties in \ref{2-functor on disjoint1}, \ref{2-functor on disjoint2} and \ref{2-functor on disjoint3}.

\section{The 3-functor: circle compactification and boundary patchwork}\label{The 3-functor}

In previous sections we extended the TQFT down to closed surfaces, allowing us to add spatial boundary conditions to our TQFT. Now we turn to constructing the twice-extended part, letting us cut the surfaces along 1-manifolds ("seams") into smaller pieces and recover the linear categories of boundary conditions from the stitching of these smaller pieces along the seams.

\subsection{The core data - boundary patchwork}

\subsubsection{The stitching data and boundary conditions/foams in the presence of a seam}
Given an oriented combinatorial closed 1-manifold $L$, we define its set of \emph{seam datum} $\mathcal{S}(L)$ to be the set of labelings $\gamma:L^1\to \text{ob}\mathcal{C}$. Given a closed (oriented combinatorial) 1-manifold $L$, an oriented combinatorial surface $S$ with $\partial S=L$ and a seam datum $\gamma\in\mathcal{S}(L)$, we define the set of BCs $\mathcal{B}(S,\gamma)$ to be the set of partial/$\mathcal{C}$-states $\Gamma$ on $S$ that restrict to $\gamma$ on the boundary (i.e. $\Gamma|_{\partial S}=\gamma$).

The membrane-net version is similarly defined. Given an oriented closed 1-manifold $L$ (that is, a bunch of circles) we define its set of \emph{seam foams} $\mathcal{S}^\text{mem}(L)$ to be the set of finite sets of labeled points of $L$, where the labels are drawn from $\mathcal{C}^0$. We shall call the individual labeled points \emph{bights}. We denote by $\mathcal{S}^\text{mem}_\text{sim}$ the subset consisting of seam foams with simple labels that include at least two bights in each component of $L$\footnote{this is analogous to the non-degeneracy condition in the definition of $\mathcal{B}^\text{mem}_\text{tri}$ and plays the same technical role. We will see that we can always add identity-labeled bights without affecting anything, so we can easily turn simply-labeled seam foams into elements of $\mathcal{S}^\text{mem}_\text{sim}(L)$}. We shall call the elements of $\mathcal{S}^\text{mem}_\text{sim}(L)$ \emph{simple seam foams}, implicitly assuming the second condition.

Finally, given a surface $S$ with boundary $\partial S=L$, we similarly denote by $\mathcal{B}^\text{mem}(S,\mathfrak{f})$ the set of boundary foams on $S$ that restrict to $\mathfrak{f}$ on $\partial S$. Given a simple seam foam $\mathfrak{f}\in\mathcal{S}^\text{mem}_\text{sim}(L)$, we denote by $\mathcal{B}^\text{mem}_\text{tri}(S,\mathfrak{f})\subseteq\mathcal{B}^\text{mem}(S,\mathfrak{f})$ the subset of $\mathcal{B}^\text{mem}(S,\mathfrak{f})$ consisting of trivalent membrane-nets\footnote{Again implicitly assuming that they are Poincare-dual to triangulation and carry simple labels.}.

The membrane-net and combinatorial notions of seam data/foams interact similarly to the case of BCs/boundary foams. Given a closed oriented 1-manifold $L$, a combinatorial structure $\Delta$ on $L$ and a seam datum $\gamma\in\mathcal{S}(L,\Delta)$, we can define a family of seam foams $\Delta(\gamma)\subseteq\mathcal{S}^\text{mem}_\text{sim}(L)\subseteq\mathcal{S}^\text{mem}(L)$ as follows. We will say that a seam foam $\mathfrak{f}\in\mathcal{S}^\text{mem}_\text{sim}(L)$ is in $\Delta(\gamma)$ if:

\begin{enumerate}
    \item The bights of $\mathfrak{f}$ don't intersect the vertices of $\Delta$.
    \item The bights of $\mathfrak{f}$ are (the vertices of a) Poincare-dual to $\Delta$.
    \item The label on a bight $p$ of $\mathfrak{f}$ is $\gamma(e_p)$, where $e_p\in\Delta^1$ is the unique edge containing $p$.
\end{enumerate}

We will say that a simple seam foam $\mathfrak{f}\in\mathcal{S}^\text{mem}_\text{sim}(L)$ \emph{respects} a combinatorial structure $\Delta$ if there is some $\gamma\in\mathcal{S}(L,\Delta)$ for which $\mathfrak{f}\in\Delta(\gamma)$, in which case this $\gamma$ is uniquely determined. We thus have a well-defined map $\mathfrak{f}\mapsto\mathfrak{f}_\Delta$ taking a simple seam foam $\mathfrak{f}$ respecting $\Delta$ to a seam datum $\mathfrak{f}_\Delta$ satisfying $\mathfrak{f}\in\Delta(\mathfrak{f}_\Delta)$

All of the notions from \ref{boundaryfoam-BC interaction} regarding the interaction of boundary foams and surface triangulations generalize straightforwardly to the case of surfaces with boundary once we fix seam data.

\subsubsection{Identity BCs/boundary foams}\label{identity BCs}
Let $L$ be a closed oriented 1-manifold. Given a seam foam, $\mathfrak{f}\in\mathcal{S}^\text{mem}(L)$ we can define its \emph{identity boundary foam} $1_\mathfrak{f}\in\mathcal{B}^\text{mem}(L\times[0,1],\mathfrak{f},\mathfrak{f})$ to be $\mathfrak{f}\times[0,1]$, the vertex-less foam defined by stretching the bights into straight object wires.

\begin{figure}[H]
        \includegraphics[width=0.5\textwidth]{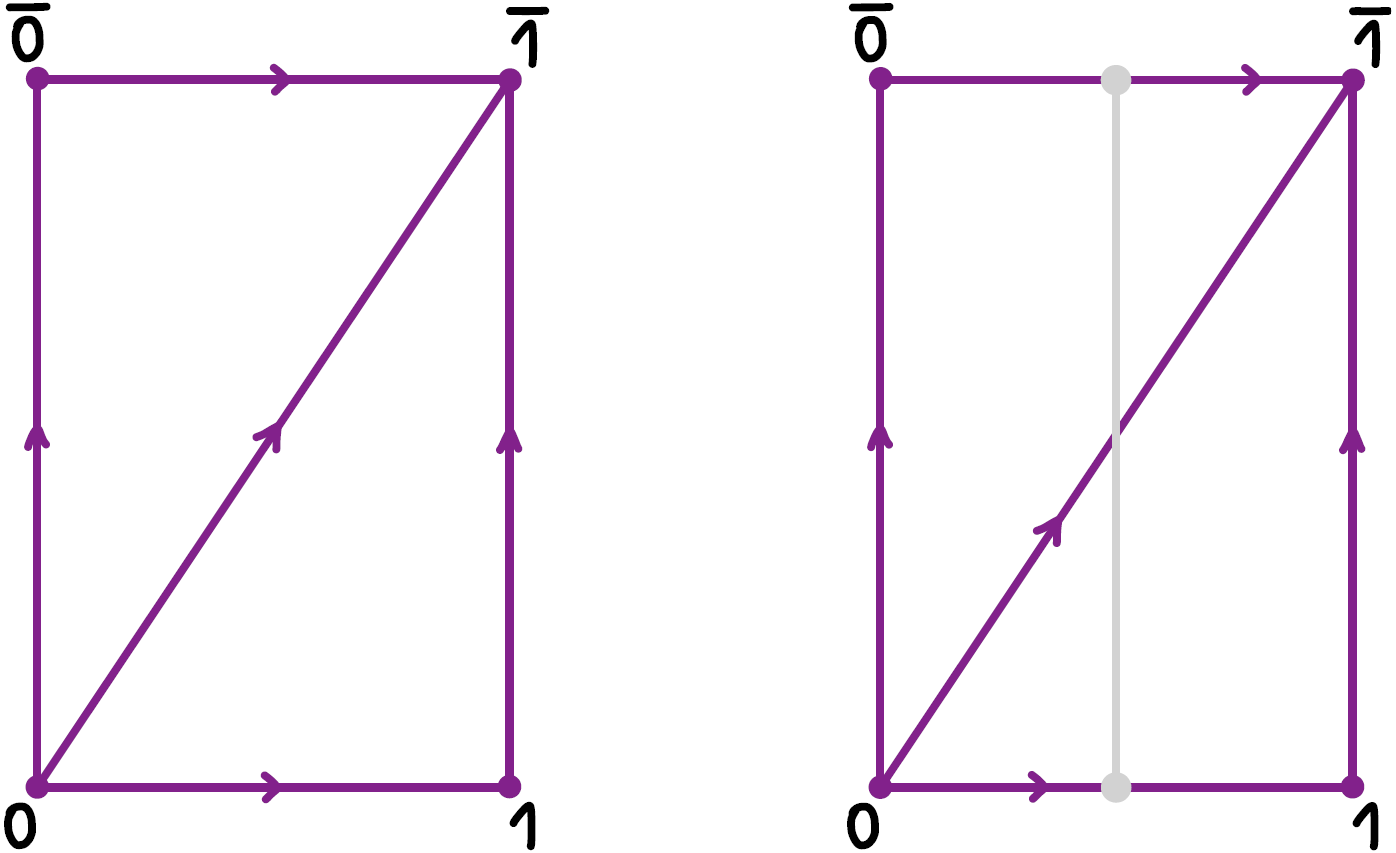}
        \centering{}\caption{The identity boundary condition of $\gamma$. Above each edge $e\in\Delta^1$ (horizontal edge on the bottom), we extend the combinatorial structure to $L\times[0,1]$ using the local model shown on the left. In particular, the triangulation of $L\times\{0\}$ (corresponding to the bottom edges) and that of $L\times\{1\}$ coincide, and between each matching pair of edges of those triangulations there is one diagonal and two vertical edges. The order on the vertices of $\Delta_\text{extended}$ is the unique one that induces the original order $o$ on both $L\times\{0\}$ and $L\times\{1\}$, s.t. the vertices of $L\times\{1\}$ are assigned larger values than those of $L\times\{0\}$. Explicitly, the order on the vertices of $L\times\{0\}$ is $o$ and the order on $L\times\{1\}$'s vertices is $\overline{o}\coloneqq o+|\Delta^0|$. We then label this triangulation such that the vertical edges $i\overline{i},\ j\overline{j}$ are all labeled by the identity object $1$, the horizontal edge on the top $\overline{ij}$ is labeled by the original label $\gamma([ij])$ and the diagonal edge $[i\overline{j}]$ is labeled by $\gamma([ij])$ (like the two horizontal ones). The 2-simplices are all labeled by identity 1-morphisms (or unitors if we were to work with weak 2-categories). The corresponding boundary foam is shown on the right, stretching the bights on the source $L\times\{0\}$ into straight object wires.}\label{identity BC}
\end{figure}

To define the combinatorial version, let $\Delta$ be a combinatorial structure on $L$ and let $\gamma\in\mathcal{S}(L)$ be a seam datum. We can equip $L\times[0,1]$ with the triangulation $\Delta_\text{extended}$ shown in figure \ref{identity BC}, then use it to define a boundary condition $1_\gamma\in\mathcal{B}(L\times[0,1],\Delta_\text{extended},\gamma,\gamma)$ as described in the figure.

Of course, the choice of combinatorial structure $\Delta_\text{extended}$ on $L\times[0,1]$ was somewhat arbitrary - the important property was that an identity boundary foam $1_\mathfrak{f}$ (where $\mathfrak{f}\in\Delta(\gamma)$ is an arbitrary representative) restricts to $1_\gamma$'s labels on each component of $\Delta_\text{extended}$ (where we treat an empty intersection as an identity object or 1-morphism).

We can thus define identity BCs for a much larger class of triangulations $\Delta'$ on $L\times[0,1]$ that restrict to $\Delta$ on the boundaries $\Delta'|_{L\times\{0,1\}}=\Delta\uplus\Delta$ by picking a representative $\mathfrak{f}\in\Delta(\gamma)$ for which $\mathfrak{f}\times[0,1]$ intersects every $e\in\Delta$ at most once\footnote{The existence of such a $\mathfrak{f}$ is what limits the possible choices of triangulations and we shall refer to this condition as \emph{admissibility}. We will only invoke this condition once, during the combinatorial construction of $Z_3(L)$.}, then defining $1_\gamma$ to be the BC with labels inherited from the intersections with $\mathfrak{f}$, where an empty intersection with an edge is regarded as an identity object and all 2-simplices carry identity 1-morphisms. Unless explicitly stated, we will always assume that $\Delta'$ is the triangulation from the above figure, and this more general construction will only be used once, in which case $1_\gamma$ will be sensitive to the choice of representative seam foam $\mathfrak{f}$ but in a way that will only affect our final construction up to an appropriate notion of equivalence.

\subsubsection{The (geometric) state spaces $H$ in the presence of a seam}

Given an oriented combinatorial 3-cobordism $M:S_1\Rightarrow S_2:L_1\to L_2$, we can define a collection of vector spaces $H(M,B_i,\gamma_\alpha)$ indexed by seam data $\gamma_\alpha\in\mathcal{S}(L_\alpha)$ and boundary conditions $B_i\in\mathcal{B}(S_i,\gamma_\alpha)$.

If we work in the pinched convention, then we shall define $H(M,B_i,\gamma_\alpha)$ to be the space of complete/classical states on $M$ that restrict to $B_1,B_2$ on each boundary, with the $\gamma_\alpha$ simply forcing the $B_i$ to agree on the pinched $L_\alpha$s. This definition of course coincides with $H(M,B_1\cup B_2)$ as defined in \ref{3manwithboundary} for a 3-manifold with boundary labeled by $B_1\cup_{\gamma_\alpha} B_2$.

If we work in the cobordisms with corners convention, then we define $H(M,B_i,\gamma_\alpha)$ to be the space of complete/classical states on $M$ that restrict to $B_1$ on the source $\partial_1 M$, restrict to $B_2$ on the target $\partial_2 M$ and restrict to the identity BCs $1_{\gamma_\alpha}$ on the sides $\partial_\alpha^s M$. Once again, this agrees with the space $H(M,B_1\cup B_2\cup 1_{\gamma_1}\cup1_{\gamma_2})$ as defined in \ref{3manwithboundary} for a 3-manifold with boundary.

\subsubsection{Time evolution operators in the pinched convention and quantum state spaces $\mathcal{H}$}
\begin{figure}[H]
        \includegraphics[width=1\textwidth]{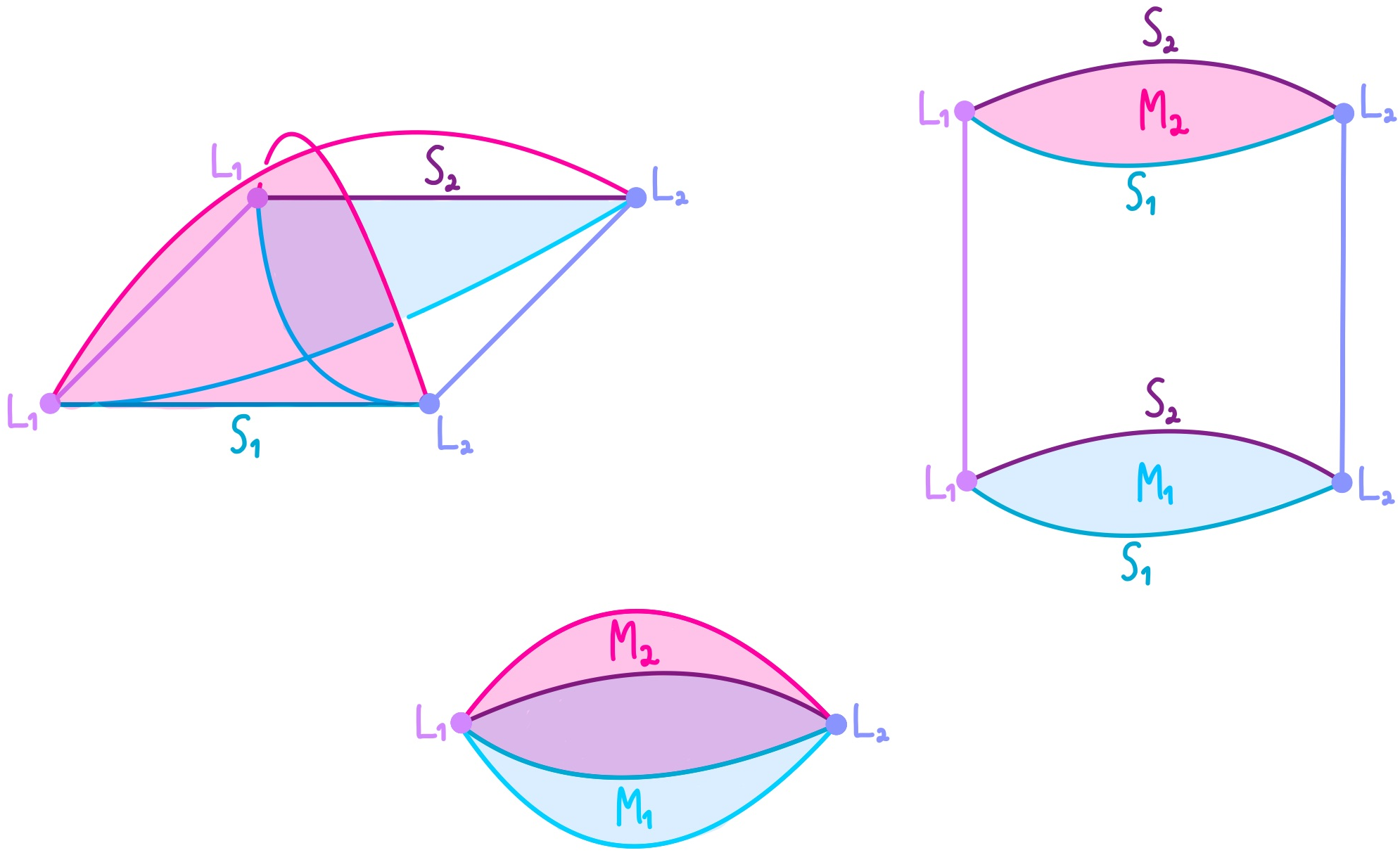}
        \centering{}\caption{The three pinching variations for a 4-cobordism $C:M_1\Rrightarrow M_2:S_1\Rightarrow S_2:L_1\to L_2$, drawn schematically one dimension down. On the left is shown a temporally-pinched 4-cobordism between spatially-unpinched 3-cobordisms $M_i:S_1\Rightarrow S_2:L_1\to L_2$. The boundary of the $M_i$ is drawn as a hollow square in the figure, with the source $\partial_1 M=S_1$ drawn as a horizontal teal edge, the target $\partial_2 M=S_2$ drawn as a horizontal dark purple edge and the sides $\partial^s_1 M=L_1\times[0,1],\ \partial^s_2 M= L_2\times[0,1]$ drawn as the two diagonal edges in light-purple and purplish-blue, matching the colors of the corresponding vertices (which represent the $L_i$). Two bloated disks end on this boundary, corresponding to the source and target of the 4-cobordism $\partial_i C=M_i$. Both of these bloated disks are artificially divided into 4 "pizza slices" by a pair of crossing arcs (purely for visual purposes as these arcs play no role in the definitions), and a single such "pizza slice" is highlighted for each of the disks. The top magenta disk corresopnds to $M_2$ and the bottom cyan disk corresponds to $M_1$. In the middle of the figure is shown a temporally-pinched 4-cobordism between spatially-pinhced 3-cobordims, which can be obtained from the left picture by collapsing the diagonal edges representing the $L_i\times[0,1]$ to a single vertex each. The pair of artificial crossing arcs on each disk are replaced by a single arc on each disk that divides its surface into two regions, which can be thought of as the corresponding deformation of two of the four "pizza slices" under the collapse of the $L_i\times[0,1]$. A single region is highlighted in each bloated disk - the region closer to the observer is highlighted on the magenta disk and the region further from the observer is highlighted on the cyan disk. Finally, a temporally unpinched 4-cobordism between spatially-pinched 3-cobordisms is shown on the right this figure. This last case has source $M_1$ highlighted in cyan, target $M_2$ highlighted in magenta, and sides $\partial_j^s=S_j\times[0,1]$ unhighlighted.}\label{3pinches}
\end{figure}

Let $M:S_1\Rightarrow S_2:L_1\to L_2$ be a (combinatorial oriented) 3-cobordism (either with corners or pinched along the $L_i$) and let $\gamma_\alpha\in\mathcal{S}(L_\alpha),\ B_i\in\mathcal{B}(S_i,\gamma_\alpha)$. Denote by $B\in\mathcal{B}(\partial M)$ the corresponding boundary condition on $\partial M$, which is either $B_1\cup B_2$ or $B_1\cup B_2\cup 1_{\gamma_1}\cup1_{\gamma_2}$ depending on whether we choose the pinched or unpinched conventions (respectively). Then $H(M,B_i,\gamma_\alpha)$ is just $H(M,B)$\footnote{Where we now use the definition of $H(M,B)$ from the 2-functorial section since we don't mention any seam data in the notation, and the $\gamma_\alpha$ only play the role of marked closed curves on $\partial M$ on which we choose some fixed labeling.}. In particular, we can define $\mathcal{H}(M,B_i,\gamma_\alpha)$ to be $\mathcal{H}(M,B)$, and this is what we would have gotten from considering the cylinder $M\times[0,1]$ (pinched along $\partial M$) and applying the corresponding $\tilde{U}$ projector. Note that there are two different "pinching" notions in this situation: in the definition of $M$ we choose whether to pinch the boundary from $S_1\cup S_2\cup L_1\times[0,1]\cup L_2\times[0,1]$ to $S_1\cup_{L_1\uplus L_2}S_2$, and in the definition of the cylinder projector we pinch $M\times[0,1]$ along $\partial M$ regardless of how we partition $\partial M$. We shall call the first kind of pinching \emph{spatial pinching} and the latter kind \emph{temporal pinching}; to define the $\mathcal{H}$s in the presence of a seam we therefore used temporally-pinched cylinders that are not necessarily spatially-pinched (depending on the convention). The three pinching possibilities are shown in figure \ref{3pinches}, and the fully unpinched (usual cobordism with corners) will be shown later in figure \ref{fullyunpinched}.

More generally, given a 4-cobordism (either pinched or with corners):

\begin{equation}
    C: M_1\Rrightarrow M_2:S_1\Rightarrow S_2:L_1\to L_2
\end{equation}
we can define a collection of maps:

\begin{equation}
    \tilde{U}(C):H(M_1,B_i,\gamma_\alpha)\to H(M_2,B_i,\gamma_\alpha)
\end{equation}
indexed by $\gamma_\alpha\in\mathcal{S}(L_\alpha),\ B_i\in\mathcal{B}(S_i,\gamma_\alpha)$. In the pinched convention, these $\tilde{U}$s are defined as in the 2-functorial section: their matrix elements are defined by fixing the classical/complete states on the boundary of $C$ and computing the state sum. The $B_i,\gamma_\alpha$ only restrict the possible boundary states in this convention. To define the unpinched ("with corners") version, we will need an extra tool.

\subsubsection{Identity states and transfer states}\label{transfer}
Let $S:L_1\to L_2$ be a 2-cobordism and let $\Delta,\ \Delta'$ be two pairs of combinatorial structures on $S$ that agree on the boundaries, i.e. $\Delta|_{L_\alpha}=\Delta'|_{L_\alpha}$. Let $\mathfrak{f}_\alpha\in\mathcal{S}(L_\alpha)$ be seam foams that respect $\Delta|_{L_\alpha}, \Delta'|_{L_\alpha}$ and let $F\in\mathcal{B}^\text{mem}(S,\mathfrak{f}_\alpha)$ be a boundary foam between the $\mathfrak{f}_\alpha$s that is in general position with $\Delta,\ \Delta'$. We can then define a \emph{transfer state between $\Delta$ and $\Delta'$} as the state on the (pinched or unpinched) cylinder $S\times[0,1]$ represented by the membrane-net $F\times[0,1]$, where the $S\times\{0\}$ boundary is equipped with the combinatorial structure $\Delta$ and the $S\times\{1\}$ boundary is equipped with the combinatorial structure $S\times\{1\}$. If we work in the unpinched convention, the we equip the sides of $S\times[0,1]$ with the identity boundary foams $1_{\mathfrak{f}_\alpha}$ or the identity BCs $|1_{(\mathfrak{f}_\alpha)_{\Delta|_{L_\alpha}}}\rangle$, depending on whether we work in the membrane-net or combinatorial picture. When viewed as an element of $\mathcal{H}(S\times[0,1],F_\Delta,F_{\Delta'})$ the transfer state will often be denoted by $|F_{\Delta\Delta'}\rangle$, and when viewed as an element of $\mathcal{H}^\text{mem}(S\times[0,1],F,F')$ we will often denote it by $F_{\Delta\Delta'}$\footnote{The two notions of course coincide under the canonical $\mathcal{H}\cong\mathcal{H}^\text{mem}$ equivalence.}. In the special case that $\Delta=\Delta'$, the transfer state will be referred to as the \emph{identity state of $F,\Delta$} (or identity membrane-net), in which case we will sometimes omit the combinatorial structure from the notation and denote the state/membrane-net by $|1_F\rangle$ or $1_F$. In the particular case of identity states, the resulting $|1_F\rangle$ state does not depend on the particular boundary foam $F$ but rather only depends on its intersection with $\Delta$, so we may write $|1_{F_\Delta}\rangle$.

Let $M$ be a 3-manifold with boundary $\partial M$ decomposed into many surfaces with boundary $S_1,\dots, S_n$ that connect along their boundary circles. Suppose we equip each of the $S_i$ with a boundary foam $F^i\in\mathcal{B}^\text{mem}(S)$\footnote{Which determine seam data along their shared boundary circles} and a  pair of combinatorial structures $\Delta_i,\ \Delta'_i$ that the $F^i$ respect. The transfer states then define \emph{transfer isomorphisms}:

\begin{equation}
    T^i_{\Delta'_i\Delta_i}(F^i)\coloneqq\text{glue}(\_,|F^i_{\Delta\Delta'}\rangle):\mathcal{H}(M,F^1_{\Delta_1},\dots,F^n_{\Delta_n})\to\mathcal{H}(M,F^1_{\Delta_1},\dots,F^{i-1}_{\Delta_{i-1}},F^i_{\Delta'_i},F^{i+1}_{\Delta_{i+1}},\dots,F^n_{\Delta_n})
\end{equation}
which become trivial under the membrane-net equivalence since they glue an identity membrane-net to the state on $M$, hence the name - they only change the artifical choice of triangulation on the boundary. In particular we see that $T^i_{\Delta''_i\Delta'_i}(F^i)\circ T^i_{\Delta'_i\Delta_i}(F^i)=T^i_{\Delta''_i\Delta_i}(F^i)$. We stress again that for $\Delta_i\neq\Delta'_i$, the $T^i_{\Delta'_i\Delta_i}(F^i)$ do in general depend on the specific $F^i$ and not just on $F^i_\Delta$, since $F^i_{\Delta'}$ is not fixed by the BC $F^i_\Delta$.

\subsubsection{Time evolution operators - unpinched version, from $\tilde{U}$ to $U$, and $U^\text{mem}$}

\begin{figure}[H]
        \includegraphics[width=1\textwidth]{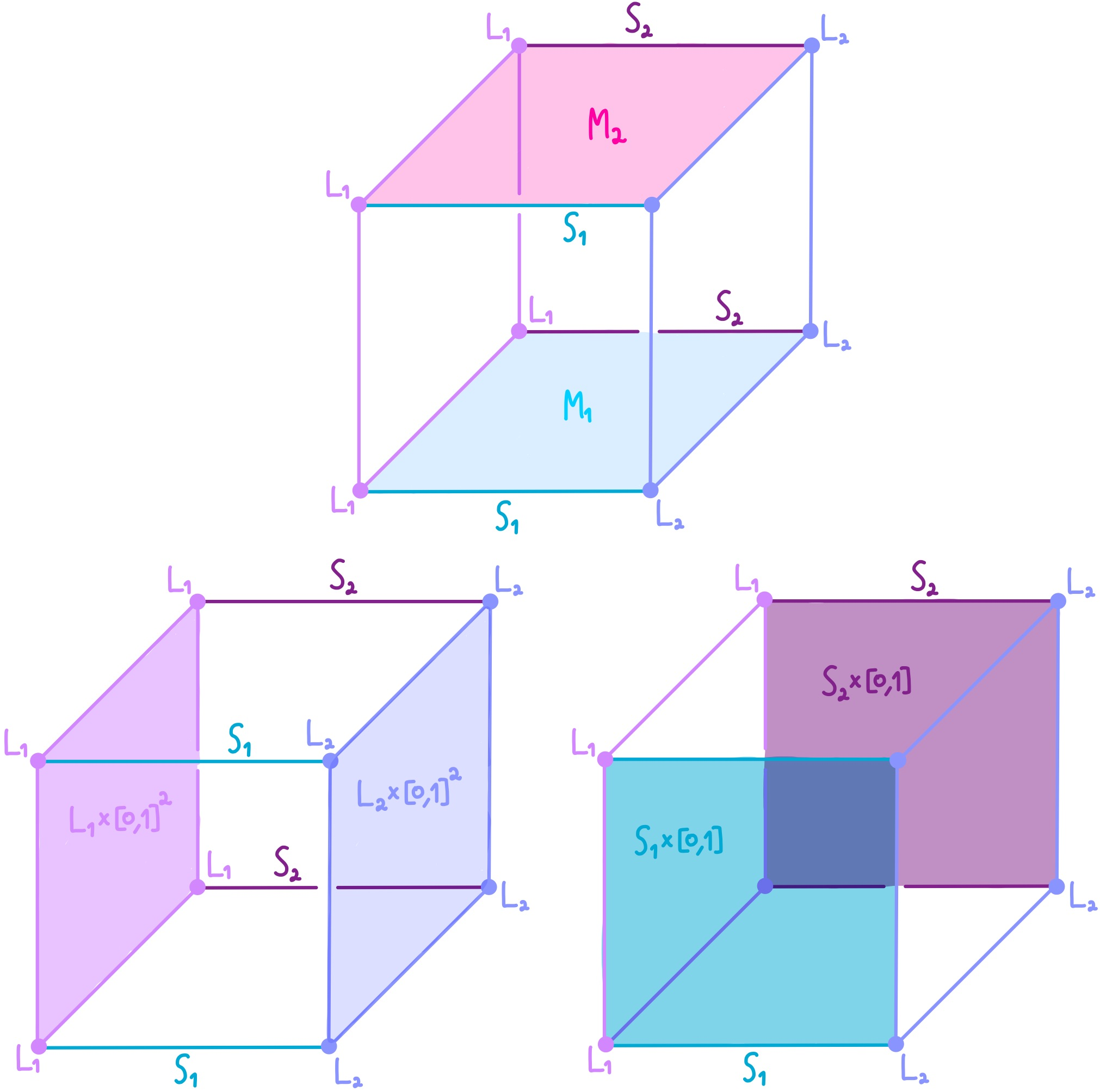}
        \centering{}\caption{Anatomy of a 4-cobordism with corners (equivalently, a temporally-unpinched 4-cobordism between spatially-unpinched 3-cobordisms), drawn schematically two dimensions down. The three pictures depict the same 4-cobordism with different components of its boundary highlighted in each case. In all three of them, the horizontal edges represent the two surfaces $S_1,\ S_2$, with the former drawn in teal and the latter in dark purple. The vertices represent the $L_i$, with light purple representing $L_1$ and purplish-blue representing $L_2$. The vertical edges represent the stretched curves $L_i\times[0,1]$, with colors matching the corresponding vertices. The bulk region is the 4-coboridsm $C$ itself. The boundary of $C$ is divided into 6 squares in the figure, corresponding to various 3-cobordisms with corners. In the top picture, the source $\partial_1 C=M_1$ and target $\partial_2C=M_2$ are highlighted in cyan and magenta (respectively). In the right picture, the source-side $\partial^s_1 C=S_1\times[0,1]$ is highlighted in teal (matching the corresponding horizontal edges) and the target-side $\partial^s_2 C=S_2\times[0,1]$ is highlighted in dark purple (again matching the corresponding horizontal edges). Finally, the left picture shows the 2-fold sides $\partial_\alpha^{ss}C=L_\alpha\times[0,1]^2$ highlighted in the colors matching the corresponding $L_i$ vertices.}\label{fullyunpinched}
\end{figure}

In the unpinched convention, a 4-cobordism with corners $C:M_1\Rrightarrow M_2:S_1\Rightarrow S_2:L_1\to L_2$ has (see figure \ref{fullyunpinched}):

\begin{itemize}
    \item Source $\partial_1 C=M_1$
    \item Target $\partial_2 C = M_2$
    \item Source and target sides $\partial^s_j C=S_j\times[1,2]$
    \item 2-fold sides $\partial^{ss}_\alpha C=\gamma_\alpha\times[1,2]^2$ 
\end{itemize}

We can then define for such a $C$ a map $\tilde{U}(C,B_i,\gamma_\alpha)$ by setting its matrix elements $\langle\psi_2|\tilde{U}|\psi_1\rangle$ to be the evaluation of the state sum on $C$ with fixed boundary decorations:

\begin{itemize}
    \item $\partial_i C$ is labeled by $|\psi_i\rangle$
    \item $\partial^s_j C$ is labeled by the identity state $|1_{B_j}\rangle$
    \item $\partial^{ss}_\alpha C$ is labeled by the identity state of the identity BC $|1_{1_{\gamma_\alpha}}\rangle$
\end{itemize}

In both pinched and unpinched conventions, we can define the $U$ version of the above $\tilde{U}$s by precomposing and postcomposing with the $\tilde{U}$ projectors assigned to cylinders (or equivalently just restricting to $|\psi_i\rangle$s in the $\mathcal{H}$ subspaces of the $H$s), obtaining a collection of time evolution operators:

\begin{equation}
    U(C,B_i,\gamma_\alpha):\mathcal{H}(M_1,B_i,\gamma_\alpha)\to \mathcal{H}(M_2,B_i,\gamma_\alpha)
\end{equation}
indexed by the BCs $B_i$ and seam data $\gamma_\alpha$. Note that the $\gamma_\alpha$s can be determined from the $B_i$s, so we can omit them from the notation and write $U(C,B_j),\ \mathcal{H}(M_i,B_j)$ even when the $S_j$s are not closed.

As for the membrane-net version of these pinched and unpinched variations, we simply replace the source/target states $|\psi_i\rangle$ by membrane-nets $\psi_i$, identity states $|1_{B_i}\rangle$ by identity membrane-nets $1_{B_i}$ and identity staes of identity BCs $|1_{1_{\gamma_\alpha}}\rangle$ by identity membrane-nets of identity boundary foams $1_{1_{\mathfrak{f}\alpha}}$, computing $U^\text{mem}$ as in the 1-,2-functorial sections (which makes sense since we are still just working with 4-manifolds with boundary, with the only difference being a more intricate partition of the 4-manifold's boundary).

\subsection{The operations - composing spacetime slices, gluing spatial manifolds, stitching boundaries and forming multiverses}
As in the 2-functorial section, now that we have the core data, we can discuss how the various natural operations of cobordisms act on the associated core data. Our main new operation will be the stitching of 2-cobordisms along their boundary, with the rest of the higher-dimensional operations working almost identically to the 2-functorial section.

\subsubsection{Composing 4-cobordisms along a 3-manifold with corners}

Given pinched (oriented combinatorial) 4-cobordisms:

\begin{equation}
    C:M\Rrightarrow M':S_1\Rightarrow S_2:L_1\to L_2
\end{equation}

\begin{equation}
    C':M'\Rrightarrow M'':S_1\Rightarrow S_2:L_1\to L_2
\end{equation}
and seam data $\gamma_\alpha\in\mathcal{S}(L_\alpha)$ together with BCs $B_i\in\mathcal{B}(S_i)$, we get a pair of composable linear maps:

\begin{equation}
    \mathcal{H}(M,B_i,\gamma_\alpha)\xrightarrow[]{U(C,B_i,\gamma_\alpha)}\mathcal{H}(M',B_i,\gamma_\alpha)\xrightarrow[]{U(C',B_i,\gamma_\alpha)}\mathcal{H}(M'',B_i,\gamma_\alpha).
\end{equation}
As before, our construction directly implies that:

\begin{equation}\label{vertical 3-functoriality}
    U(C'\cdot C,B_i,\gamma_\alpha)=U(C',B_i,\gamma_\alpha) U(C,B_i,\gamma_\alpha).
\end{equation}
As for the cobordism with corners version, we again have a pair of composable maps, and once again \ref{vertical 3-functoriality} holds for the same reason, up to a small subtlety regarding the sides which is almost identical to the one we encountered in \ref{4cobalong3cobwithboundary}. The only difference is that now we also have the 2-fold sides labeled by $|1_{1_{\gamma_\alpha}}\rangle$, and we must ensure that after attaching the two 4-cobordisms with corners we get (a realization on a different triangulation of) the same $|1_{1_{\gamma_\alpha}}\rangle$ state. As before, this reduces to showing $\text{glue}(|1_{1_{\gamma_\alpha}}\rangle,|1_{1_{\gamma_\alpha}}\rangle)=|1_{1_{\gamma_\alpha}}\rangle$, but this is a special case of the much more general statement proven earlier that for any $|\psi\rangle$ and BC $B$ we have:
\begin{equation}
    \text{glue}(|1_B\rangle,|\psi\rangle)=|\psi\rangle=\text{glue}(|\psi\rangle,|1_B\rangle).
\end{equation}
In other words, \ref{vertical 3-functoriality} is truly special case of the argument we used in \ref{4cobalong3cobwithboundary}.

\subsubsection{Gluing 3-cobordisms along a 2-manifold with boundary seams}\label{gluewithseams}

Let:

\begin{equation}
    M_1:S_1\Rightarrow S_2:L_1\to L_2
\end{equation}

\begin{equation}
    M_2:S_2\Rightarrow S_3:L_1\to L_2
\end{equation}
be a (combinatorial oriented) 3-cobordism (pinched or with corners) and let $\gamma_\alpha\in\mathcal{S}(L_\alpha),\ B_i\in\mathcal{B}(S_i,\gamma_\alpha)$. The two 3-cobordisms can be glued along $S_2$\footnote{Unlike the analogous "gluing 3-cobordisms along a closed surface" section in the 2-functorial part, here we use 3-cobordisms with \emph{identical} source and target instead of using (more generally) a pair of \emph{combinatorially isomorphic} source and target together with an attaching map. To get the latter version from this approach simply insert a mapping cylinder. In the 2-functorial part we did not know yet that the combinatorial structure on the surfaces does not affect the resulting categories so it was important to keep track of such information as explicitly as possible, but now we are wiser and so choose this approach. We will return to the attaching map description when stitching along seams.} to produce a 3-cobordism:

\begin{equation}
    M:S_1\Rightarrow S_3:L_1\to L_2.
\end{equation}

We can extend our gluing maps from \ref{gluing} to the case of pinched 3-cobordisms, first defining a bilinear map that literally glues the two (classical/geometric) states together along the boundary:

\begin{equation}
    g^{B_2}_f:H(M_1,B_1,B_2,\gamma_\alpha)\times H(M_2,B_2,B_3,\gamma_\alpha)\to H(M,B_1,B_3,\gamma_\alpha).
\end{equation}

Once again if we lift this to a map from the $\otimes$ of the two spaces (instead of the $\times$) and $\oplus$ over $B_2$ then we get the isomorphism:

\begin{equation}
    \bigoplus_{B_2\in\mathcal{B}(S_2,\gamma_\alpha)}g^{B_2}_f:\bigoplus_{B_2\in\mathcal{B}(S_2,\gamma_\alpha)}H(M_1,B_1,B_2,\gamma_\alpha)\otimes H(M_2,B_2,B_3,\gamma_\alpha)\xrightarrow{\cong} H(M,B_1,B_3,\gamma_\alpha)
\end{equation}
and as before, if we recall our original definition for the $H$s as a tensor product over 2-simplex spaces we see that this isomorphism is just the identity map, realizing each:

\begin{equation}
    H(M_1,B_1,B_2,\gamma_\alpha)\otimes H(M_2,B_2,B_3,\gamma_\alpha)
\end{equation}
as a subspace of $H(M,B_1,B_3,\gamma_\alpha)$ using the inclusion map $g_f^{B_2}$.

Following the procedure from the 2-functorial section, we then precompose and postcompose with the projectors assigned to the corresponding $\tilde{U}$ cylinders to get a map:

\begin{equation}
    \text{glue}^{M1,M_2}_{B_1,B_2,B_3}:\mathcal{H}(M_1,B_1,B_2,\gamma_\alpha)\times \mathcal{H}(M_2,B_2,B_3,\gamma_\alpha)\to \mathcal{H}(M,B_1,B_3,\gamma_\alpha)
\end{equation}

and if we lift this to a map from the $\otimes$ of the two spaces and $\oplus$ over $B_2$ we get a surjective map:

\begin{equation}
    \bigoplus_{B_2\in\mathcal{B}(S_2,\gamma_\alpha)}\text{glue}^{M1,M_2}_{B_1,B_2,B_3}:\bigoplus_{B_2\in\mathcal{B}(S_2,\gamma_\alpha)}\mathcal{H}(M_1,B_1,B_2,\gamma_\alpha)\otimes \mathcal{H}(M_2,B_2,B_3,\gamma_\alpha)\to \mathcal{H}(M,B_1,B_3,\gamma_\alpha).
\end{equation}
An analogous associativity law is obeyed by these $\text{glue}$ maps due to the same argument as in the 2-functorial section. The main takeaway is that the $\gamma_\alpha$s don't introduce any complication in the pinched convention.

As for the 3-cobordism with corners version, the same ideas work up to the familiar subtlety arising from the sides - since we label the sides of the $M_i$s by the identity BCs $1_{\gamma_\alpha}$ (special cylinder states to be defined later), we must ensure that the labeling of $\partial M$ induced by the gluing has sides labeled by the same identity BCs $1_{\gamma_\alpha}$. In the membrane-net description, this follows directly from the definition of $1_{\gamma_\alpha}$. In the combinatorial description, upon gluing $M_1$ and $M_2$ (which both had sides carrying the somewhat-arbitrary combinatorial structure $\Delta_\alpha$ that we used to define the identity BCs of $\gamma_\alpha$), we find that the sides of $M$ carry a different combinatorial structure than the one we used to define the identity BC! Instead, they carry two stacked copies of $\Delta_\alpha$, which we denote by $2\Delta_\alpha$. To remedy the issue, we pick some $\mathfrak{f}_\alpha\in\Delta_\alpha(\gamma_\alpha)$ and glue transfer states $|(1_{\mathfrak{f}_{\alpha}})_{2\Delta_\alpha,\Delta_\alpha}\rangle$ to the sides, turning the $2\Delta_\alpha$s into $\Delta_\alpha$s and obtaining identity BCs in the $\Delta_\alpha$ triangulations. Notice that in this particular situation the state $|(1_{\mathfrak{f}_\alpha})_{2\Delta_\alpha,\Delta_\alpha}\rangle$ does not depend on the choice of $\mathfrak{f}_\alpha$. This procedure becomes trivial under the membrane-net equivalence, and by the usual set of arguments commutes with precomposition of the $M_i$ by $\tilde{U}$ cylinder projectors and postcomposition of $M$ with a $\tilde{U}$ cylinder projector, so we get a well defined $\text{glue}^{M_1,M_2}$ map that agrees with the more straightforward gluing in the membrane-net picture. Note that this is a special case of a transfer isomorphism.

\begin{figure}[H]
        \includegraphics[width=1\textwidth]{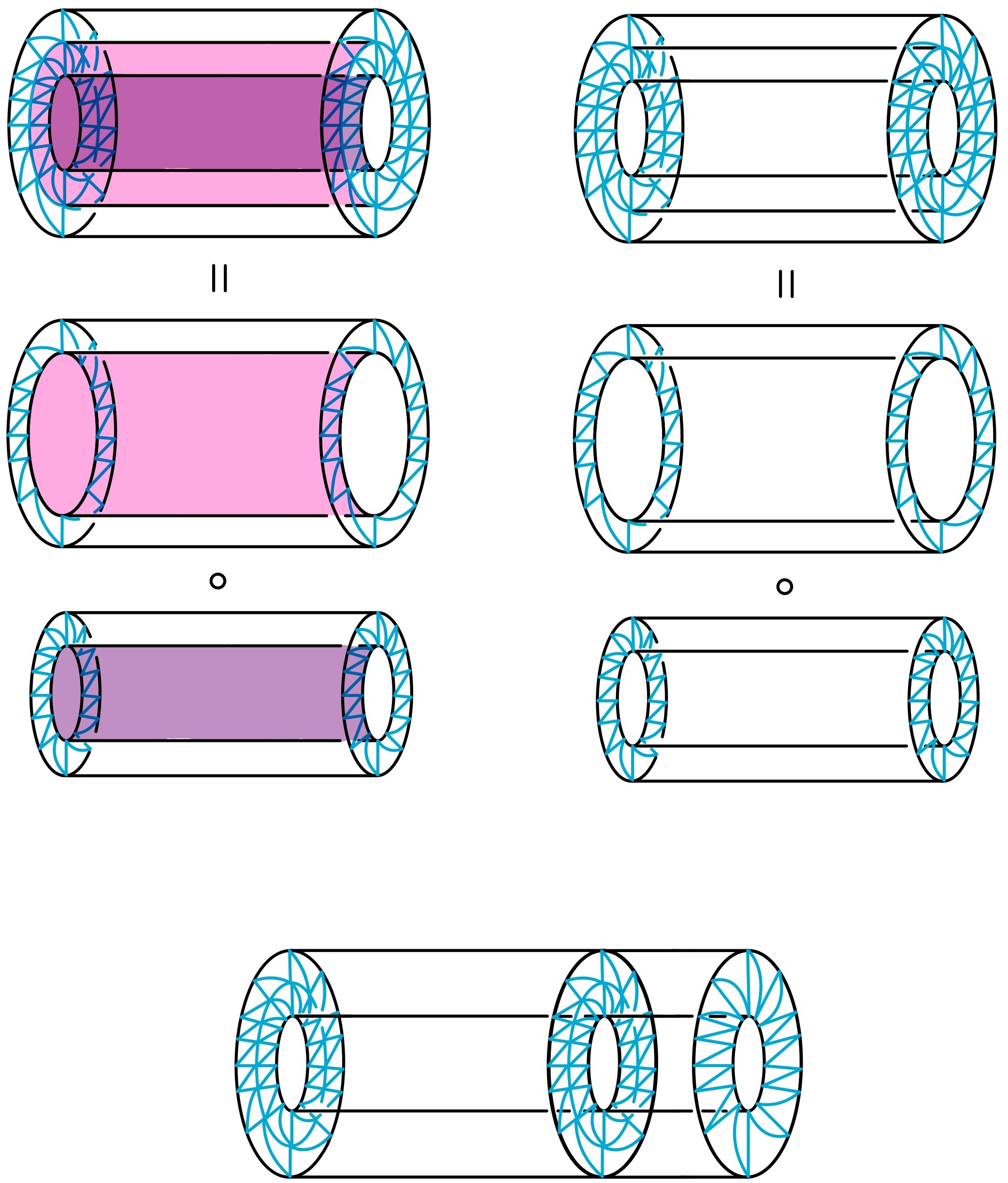}
        \centering{}\caption{Composing a pair of 3-cobordisms with cobordism along a surface with boundary. The cobordisms are shown on the bottom side of the equations, with their source highlighted in purple and pink in the left version and their target being the outer cylinders encircling each tube. The sides carry the triangulation from \ref{identity BC}, so the naive gluing in the suggested equation(s) results in the decorated 3-manifolds shown on the top side of the suggested equations, whose sides no longer carry \ref{identity BC}'s triangulation. To resolve the issue, we glue horizontally identity 3-cobordisms of the identity 2-cobordism, carrying the membrane-nets corresponding to the transfer states defined in \ref{transfer}, allowing us to naturally interpolate between side triangulations, as shown for one of the sides in the bottom of the figure.}
\end{figure}

\subsubsection{Stitching 2-cobordisms along a seam}

Given oriented combinatorial 2-cobordisms $S:L_1\to L_2,\ S': L'_2\to L_3$ and a combinatorial isomorphism $f: L_2\to L_2'$, we can stitch them along $f$ to get a 2-cobordism denoted $S'\bowtie S:L_1\to L_3$. This induces a collection of maps:

\begin{equation}
    \text{stitch}^{S,f,S'}_{\gamma_1,\gamma_2,\gamma_3}:\mathcal{B}(S,\gamma_1,\gamma_2)\times\mathcal{B}(S',f_*\gamma_2,\gamma_3)\to\mathcal{B}(S'\bowtie S,\gamma_1,\gamma_3)
\end{equation}
indexed by seam data $\gamma_\alpha\in\mathcal{S}(L_\alpha)$, where $f_*\gamma_2\in\mathcal{S}(L_2')$ is the labeling defined by $f_*\gamma_2(e)\coloneqq \gamma_2(f^{-1}(e))$. This collection of maps is defined on a pair of BCs:

\begin{equation}
    B_1\in\mathcal{B}(S,\gamma_1,\gamma_2),\quad B_2\in\mathcal{B}(S',f_*\gamma_2,\gamma_3)
\end{equation}
by taking them to the BC $\text{stitch}^{S,f,S'}_{\gamma_1,\gamma_2,\gamma_3}(B_1,B_2)\in\mathcal{B}(S'\bowtie S)$ that restricts to each $B_i$ on the corresponding $S_i$. By construction, this collection of maps assembles into a collection of isomorphisms when we $\cup$ over $\gamma_2$:

\begin{equation}
    \bigcup_{\gamma_2}\text{stitch}^{S,f,S'}_{\gamma_1,\gamma_2,\gamma_3}:\bigcup_{\gamma_2}\left[\mathcal{B}(S,\gamma_1,\gamma_2)\times\mathcal{B}(S',f_*\gamma_2,\gamma_3)\right]\xrightarrow{\cong}\mathcal{B}(S'\bowtie S,\gamma_1,\gamma_3)
\end{equation}
and the $\text{stitch}(\_,\_)$ maps clearly satisfy an associativity law analogous to the one obeyed by the $\text{glue}(\_,\_)$ maps:

\begin{equation}
    \text{stitch}_{\gamma_1,\gamma_3,\gamma_4}^{S_1\cup_f S_2,S_3,g}\circ(\text{stitch}_{\gamma_1,\gamma_2,\gamma_3}^{S_1,S_2,f}\times1_{\mathcal{B}(S_3,\gamma_3\uplus \gamma_4)})=
    \text{stitch}_{\gamma_1,\gamma_2,\gamma_4}^{S_1,S_2\cup_g S_3,f}\circ(1_{\mathcal{B}(S_1,\gamma_1\uplus \gamma_2)}\times\text{stitch}_{\gamma_2,\gamma_3,\gamma_4}^{S_2,S_3,g}).
\end{equation}

We will often just write $\text{stitch}(\_,\_)$ without the superscripts and subscripts when the details are clear from the context. Often, we will also drop the $f$ map and work with $S_i$ that have \emph{identical} target-pair instead of using the more general version that uses a combinatorial isomorphism $f$, recovering the latter more general case by using mapping cylinders. We will sometimes denote the $\text{stitch}(\_,\_)$ maps by $\_\bowtie\_$, using the same symbol for both the stitching of the surfaces themselves and the stitching of their boundary foams. Unlike the gluing maps, the stitching operation attaches two boundary conditions without any extra modification, so this notation makes sense.

The membrane-net description of the $\text{stitch}(\_,\_)$ maps is essentially identical, attaching two boundary foams along their shared bights with no extra modifications.

\subsubsection{Stitching 3-cobordisms along sides}

Given a pair of combinatorial 3-cobordisms with corners $M_i:S_i\Rightarrow S'_i$ where $S_1,S'_1:L_1\to L_2$ and $S_2,S'_2:L_2\to L_3$, we can stitch them along their $L_2\times[0,1]$ sides to form a 3-cobordism:

\begin{equation}
    M\coloneqq M_2\bowtie M_1:S_2\bowtie S_1\Rightarrow S'_2\bowtie S'_1:L_1\to L_3.
\end{equation}
This induces a collection of maps:

\begin{equation}
    \text{stitch}^{M_1,M_2}_{B_1,B_2,B'_1,B'_2}:\mathcal{H}(M_1,B_1,B'_1)\otimes\mathcal{H}(M_2,B_2,B'_2)\to\mathcal{H}(M_2\bowtie M_1,B_2\bowtie B_1,B'_2\bowtie B'_1)
\end{equation}
indexed by seam data $\gamma_\alpha\in\mathcal{S}(L_\alpha)$ and BCs $B_1,B'_1\in\mathcal{B}(S_1,\gamma_1,\gamma_2),\ B_2,B'_2\in\mathcal{B}(S_2,\gamma_2,\gamma_3)$. Similarly to the stitching of surfaces, we will often drop the superscripts and subscripts when they are clear from the context. For such fixed seam data and boundary conditions, the above $\text{stitch}(\_,\_)$ map will be defined in two steps. First, we define a binary $\bowtie$ operation on a pair of states $|\psi_1\rangle\otimes|\psi_2\rangle\in\mathcal{H}(M_1,\dots)\otimes\mathcal{H}(M_2,\dots)$ by taking them to the (unique) classical/complete state on $M_2\bowtie M_1$ denoted by $|\psi_1\rangle\bowtie|\psi_2\rangle\in H(M_2\bowtie M_1,\dots)$ that restricts to $|\psi_i\rangle$ on the $M_i$\footnote{Note that this state indeed lives in $H(M_2\bowtie M_1,\dots)$ and not in $\mathcal{H}(M_2\bowtie M_1,\dots)$ since it doesn't necessarily obey the local "Gauss-law" constraints near the attaching region.}. Then, we apply the $\tilde{U}$ projector assigned to the pinched cylinder $(M_2\bowtie M_1)\times[0,1]$ to get the state $\tilde{U}((M_2\bowtie M_1)\times[0,1],\dots)(|\psi_1\rangle\bowtie|\psi_2\rangle)$ in $\mathcal{H}(M_2\bowtie M_1,\dots)$, and this shall be the definition of $\text{stitch}(|\psi_1\rangle,|\psi_2\rangle)$. Note that indeed before applying the projector we got a classical state that restricts to the identity BCs $1_{\gamma_1},\ 1_{\gamma_3}$ on the sides of $M_2\bowtie M_1$ and restricts to $B'_1\bowtie B_1,\ B'_2\bowtie B_2$ on the source/target of $M_2\bowtie M_1$ (respectively), and so its image under the $\tilde{U}$ projector satisfies those conditions as well. The $\tilde{U}$ projector plays the same role as it played in \ref{gluewithseams}, imposing the "Gauss-law constraint" along the seam. Unlike the stitching of surfaces along a seam, the two operations $\_\bowtie\_$ and $\text{stitch}(\_,\_)$ differ crucially in the case of stitching 3-cobordisms along their sides. When we want to write the stitch map as a binary operation, we will thus use $\_\overline\bowtie\_$, to emphasize that we are $\bowtie$ing two states \emph{and then applying a nontrivial projection} to obtain the $\text{stitch}(\_,\_)$ operation. Similarly, we will often write the $\text{glue}(\_,\_)$ map as a binary operation $\_\overline\circ\_$.

As for the pinched version, we could enact a similar procedure to the one we carried out in \ref{glueside}, rewriting the boundary conditions $B_1,B'_2$ as $1_{\gamma_2}\bowtie B_1,\ B'_2\bowtie 1_{\gamma_2}$ respectively by attaching transfer states analogous to the $\rho,\lambda$ from before, then gluing along the $1_{\gamma_2}$s. Alternatively, we can stitch the two pinched cobordisms along their $\gamma_2$ crease (a codimension 2 submanifold of the $M_i$s), then preglue and postglue identity states\footnote{Which harmlessly thicken the combined 3-cobordism so as to remove the singularity around the shared $\gamma_2$ crease.} to the result to get a state $|\psi_2\rangle\overline\bowtie|\psi_1\rangle$ on a pinched 3-cobordism denoted:

\begin{equation}
    M_2\bowtie M_1:S_2\bowtie S_1\Rightarrow S'_2\bowtie S'_1:L_1\to L_3.
\end{equation}
These two definitions for the pinched version agree due to the membrane-net description of the above operations, though the second one is easier to implement in practice\footnote{and doesn't require the transfer state construction}.

Both the pinched and unpinched versions of $\text{stitch}(\_,\_)$ satisfy associativity and commutativity laws:

\begin{equation}
    \text{stitch}(|\psi_3\rangle,\ \text{stitch}(|\psi_2\rangle,|\psi_1\rangle))=\text{stitch}(\text{stitch}(|\psi_3\rangle,|\psi_2\rangle),\ |\psi_1\rangle)
\end{equation}

\begin{equation}
    \text{glue}(\text{stitch}(|\psi_3\rangle,|\psi_1\rangle),\ \text{stitch}(|\psi_4\rangle,|\psi_2\rangle))=\text{stitch}(\text{glue}(|\psi_3\rangle,|\psi_4\rangle),\ \text{glue}(|\psi_1\rangle,|\psi_2\rangle))
\end{equation}
or more succinctly using the binary operation notation:
\begin{equation}
    |\psi_3\rangle\overline\bowtie(|\psi_2\rangle\overline\bowtie|\psi_1\rangle)=(|\psi_3\rangle\overline\bowtie|\psi_2\rangle)\overline\bowtie|\psi_1\rangle
\end{equation}

\begin{equation}
    (|\psi_3\rangle\overline\bowtie|\psi_1\rangle)\overline\circ(|\psi_4\rangle\overline\bowtie|\psi_2\rangle)=(|\psi_3\rangle\overline\circ|\psi_4\rangle)\overline\bowtie(|\psi_1\rangle\overline\circ|\psi_2\rangle)
\end{equation}

The proof of these laws is another direct consequence of the membrane-net description, which also shows us that the pinched and unpinched versions coincide.

\subsubsection{Disjoint union of curves}\label{disjoint1}

Given a pair of closed 1-manifolds $L_1,L_2$ with combinatorial structures $\Delta_1,\Delta_2$, we can form their disjoint union $L_1\uplus L_2$ which inherits a combinatorial structure $\Delta_1\uplus\Delta_2$. By construction, there is then a canonical isomorphism:

\begin{equation}
    \uplus:\mathcal{S}(L_1,\Delta_1)\times\mathcal{S}(L_2,\Delta_2)\xrightarrow{\cong}\mathcal{S}(L_1\uplus L_2,\Delta_1\uplus\Delta_2)
\end{equation}
and:
\begin{equation}
    \uplus:\mathcal{S}^\text{mem}(L_1)\times\mathcal{S}^\text{mem}(L_2)\xrightarrow{\cong}\mathcal{S}^\text{mem}(L_1\uplus L_2)
\end{equation}

\subsubsection{Disjoint union of surfaces}\label{disjoint2}

Given a pair of surfaces $S_1,S_2$ with boundaries $\partial S_i\coloneqq L_i$ and combinatorial structures $\Delta_i$, we can form their disjoint union $S_1\uplus S_2$ which has boundary:

\begin{equation}
    \partial(S_1\uplus S_2)=(L_1\uplus L_2,\Delta_1|_{L_1}\uplus\Delta_2|_{L_2}).
\end{equation}
By construction, we then get for every pair of seam data $\gamma_i\in\mathcal{S}(L_i,\Delta_i|_{L_i})$ a canonical isomorphism:

\begin{equation}
    \uplus:\mathcal{B}(S_1,\Delta_1,\gamma_1)\times\mathcal{B}(S_2,\Delta_2,\gamma_2)\xrightarrow{\cong}\mathcal{B}(S_1\uplus S_2,\Delta_1\uplus\Delta_2,\gamma_1\uplus\gamma_2)
\end{equation}
and for every pair of seam foams $\mathfrak{f}_i\in\mathcal{S}^\text{mem}(L_i)$ a canonical isomorphism:

\begin{equation}
    \uplus:\mathcal{B}^\text{mem}(S_1,\mathfrak{f}_1)\times\mathcal{B}^\text{mem}(S_2,\mathfrak{f}_2)\xrightarrow{\cong}\mathcal{B}^\text{mem}(S_1\uplus S_2,\mathfrak{f}_1\uplus\mathfrak{f}_2)
\end{equation}

\subsubsection{Disjoint union of 3-manifolds}\label{disjoint3}

Given a pair of 3-cobordisms $M_i: S_i\Rightarrow S_i':L_i\to L_i'$ (either pinched or with corners), combinatorial stuctures $\Delta_i,\Delta'_i$ on the $S_i,S_i'$ (respectively) and seam data $\gamma_i\in\mathcal{S}(L_i,\Delta_i),\ \gamma_i'\in\mathcal{S}(L_i',\Delta_i')$, we can form the disjoint union $M_1\uplus M_2$. By construction, we then get for every quadruple of BCs $B_i\in\mathcal{B}(S_i,\Delta_i,\gamma_i),\ B'_i\in\mathcal{B}(S'_i,\Delta_i',\gamma'_i)$ a canonical isomorphism:

\begin{equation}
    \uplus:\bigotimes_{i=1,2}\mathcal{H}(M_i,B_i,B'_i,\gamma_i,\gamma'_i)\xrightarrow{\cong} \mathcal{H}(M_1\uplus M_2,B_1\uplus B_2,B'_1\uplus B'_2,\gamma_1\uplus \gamma_2,\gamma'_1\uplus\gamma'_2).
\end{equation}
The membrane-net version works similarly, dropping the $\Delta_i$, replacing the $\mathcal{H}$s by $\mathcal{H}^\text{mem}$s, replacing the BCs by boundary foams and replacing the seam data by seam foams.

\subsubsection{Disjoint union of 4-manifolds}\label{disjoint4}

Given a pair of (oriented combinatorial) 4-cobordisms:

\begin{equation}
    C_i:M_i\Rrightarrow M'_i:S_i\Rightarrow S'_i:L_i\to L'_i
\end{equation}
we can form their disjoint union:

\begin{equation}
    C_1\uplus C_2:M_1\uplus M_2\Rrightarrow M'_1\uplus M'_2:S_1\uplus S_2\Rightarrow S'_1\uplus S_2:L_1\uplus L_2\to L'_1\uplus L'_2.
\end{equation}
By construction, we then get for every seam data $\gamma_i\in\mathcal{S}(L_i),\ \gamma'_i\in\mathcal{S}(L'_i)$ and BCs $B_i\in\mathcal{B}(S_i),\ B'_i\in\mathcal{B}(S'_i)$ an equality:

\begin{equation}
    U(C_1\uplus C_2,B_1\uplus B_2,B'_1\uplus B'_2,\gamma_1\uplus\gamma_2,\gamma'_1\uplus\gamma'_2)=U(C_1,B_1,B'_1,\gamma_1,\gamma'_1)\otimes U(C_2,B_2,B'_2,\gamma_2,\gamma'_2).
\end{equation}
The membrane-net version obeys an analogous condition.

\subsection{3-functoriality}

The core data and operations mentioned thus far furnish a 3-functor $Z_3:\text{Bord}_{4,3,2,1}\to\text{3Vect}$, or in other words a \emph{twice-extended TQFT}, encoding a stronger notion of locality and removing the dependence on the combinatorial structure on the seams.

\subsubsection{Combinatorial description of the linear 2-category $Z_3(L)$, step 1: the linear 1-categories $\text{ccc}(S,\gamma_1,\gamma_2)$ and the object set of $\text{ccc}(L)$}\label{step 1 of ccc(L)}

A 3-functor $Z_3:\text{Bord}_{4,3,2,1}\to\text{3Vect}$ assigns to every closed 1-manifold a linear (cocomplete) 2-category. Fix then a closed oriented combinatorial 1-manifold $L$ and let us describe the 2-category $Z_3(L)$. We will later show that $Z_3(L)$ indeed depends on the combinatorial structure of $L$ only up to (natural) 2-categorical equivalence.

First, we define the \emph{combinatorial cylinder 2-category} $\text{ccc}(L)$ as follows. The set of objects is $\text{ccc}(L)^0\coloneqq\mathcal{S}(L)$, and the hom 1-categories $\text{ccc}(L)^{1,2}_{\gamma,\gamma'}$ (consisting of the 1-morphisms between $\gamma$ and $\gamma'$, the 2-morphisms between those and the vertical composition of the latter) are essentially the cocomplete linear 1-categories we built in the 2-functorial section, generalized to the case of surfaces with boundary:

\begin{equation}
    \text{ccc}(L)^{1,2}_{\gamma,\gamma'}\coloneqq\mathcal{R}\text{ccc}(L\times[0,1],\gamma,\gamma')=\text{Func}(\text{ccc}(L\times[0,1],\gamma,\gamma')^\text{op},\text{Vect}).
\end{equation}

In the 2-functorial section we worked with closed surfaces, so let expand on these $\text{ccc}(L\times[0,1],\gamma,\gamma')$ 1-categories. More generally, let $S:L_1\to L_2$ be a combinatorial 2-cobordism and fix seam data $\gamma_\alpha\in\mathcal{S}(L_\alpha)$. The  set of objects and spaces of 1-morphisms of the linear 1-category $\text{ccc}(S,\gamma_1,\gamma_2)$ are:

\begin{equation}
    \text{ccc}(S,\gamma_1,\gamma_2)^0\coloneqq\mathcal{B}(S,\gamma_1,\gamma_2)
\end{equation}

\begin{equation}
    \text{ccc}(S,\gamma_1,\gamma_2)^1_{B,B'}\coloneqq\mathcal{H}(S\times[0,1],B,B')
\end{equation}
where $S\times[0,1]$ may be either pinched or unpinched, depending on the chosen convention. Vertical composition is then defined by the $\text{glue}(\_,\_)$ maps on 3-cobordisms between surfaces with boundary seams, and the identity 1-morphisms are given by identity states. We can move to the corresponding representation 1-category to get the cocomplete linear 1-category $\mathcal{R}\text{ccc}(S,\gamma_1,\gamma_2)$, which is just the generalization of the $Z_2(S)$ from the 2-functorial section to the case of surfaces with boundary seams. In particular, the same argument shows that this cocomplete linear 1-category depends on the combinatorial structure on the interior of $S$ only up to canonical equivalence, induced as in the 2-functorial section by (the Kan extension under the Yoneda embedding of the profunctor assigned to) the cylinder $S\times[0,1]$ with the two combinatorial structures on its source $S\times\left\{0\right\}$ and target $S\times\left\{1\right\}$. However, in the 3-functorial setting we will need to actively interpolate between combinatorial structures on surfaces and so we will need explicit equivalences. The transfer states of \ref{transfer} will play that role.

Returning to $\text{ccc}(L)$, we see that to define the hom 1-categories $\text{ccc}(L)^{1,2}_{\gamma,\gamma'}$ we need further combinatorial data, namely combinatorial structure(s) on $L\times[0,1]$. To retain manifest finiteness of the data we deal with, we choose a single combinatorial structure $\Delta$ on $L\times[0,1]$ that restricts to $L$'s combinatorial structure on the boundaries $L\times\{0,1\}$. We shall assume that $\Delta$ is admissible in the sense defined in \ref{identity BCs}, and we will later show that $\Delta$ only affects the to-be-defined 2-category $Z_3(L)$ up to equivalence. To complete the description of $\text{ccc}(L)$, we also need to define horizontal composition, which to every triple of objects $\gamma,\gamma',\gamma''\in\text{ccc}(L)^0=\mathcal{S}(L)$ should assign a linear (cocontinuous) 1-functor:

\begin{equation}
    \dagaz:\left(\text{ccc}(L)\right)^1_{\gamma,\gamma'}\times\left(\text{ccc}(L)\right)^1_{\gamma',\gamma''}\to \left(\text{ccc}(L)\right)^1_{\gamma,\gamma''}
\end{equation}
which explicitly means a 1-functor:

\begin{equation}
    \dagaz:\mathcal{R}\text{ccc}(L\times[0,1],\gamma,\gamma')\times\mathcal{R}\text{ccc}(L\times[0,1],\gamma',\gamma'')\to \mathcal{R}\text{ccc}(L\times[0,1],\gamma,\gamma''),
\end{equation}
or equivalently\footnote{using the fact that $\mathcal{RD}$ is generated under colimits by the representable functors $R_d(\_)\coloneqq\text{Hom}_\mathcal{D}(\_,d)$ for $d\in\mathcal{D}^0$.} a linear 1-functor:

\begin{equation}
    \dagaz:\text{ccc}(L\times[0,1],\gamma,\gamma')\times\text{ccc}(L\times[0,1],\gamma',\gamma'')\to \mathcal{R}\text{ccc}(L\times[0,1],\gamma,\gamma'')
\end{equation}
which by substitution is equivalent to a linear 1-functor:

\begin{equation}
    \dagaz:\text{ccc}(L\times[0,1],\gamma,\gamma')\times\text{ccc}(L\times[0,1],\gamma',\gamma'')\times\text{ccc}(L\times[0,1],\gamma,\gamma'')^\text{op}\to \text{Vect}.
\end{equation}
There is a canonical such $\dagaz$ 1-functor, with two (equivalent) natural definitions explored in \ref{dagaz}.

\subsubsection{Combinatorial description of the linear 2-category $Z_3(L)$, step 2: horizontal composition and the $\dagaz$ construction}\label{dagaz}

\begin{figure}[H]
        \includegraphics[width=0.5\textwidth]{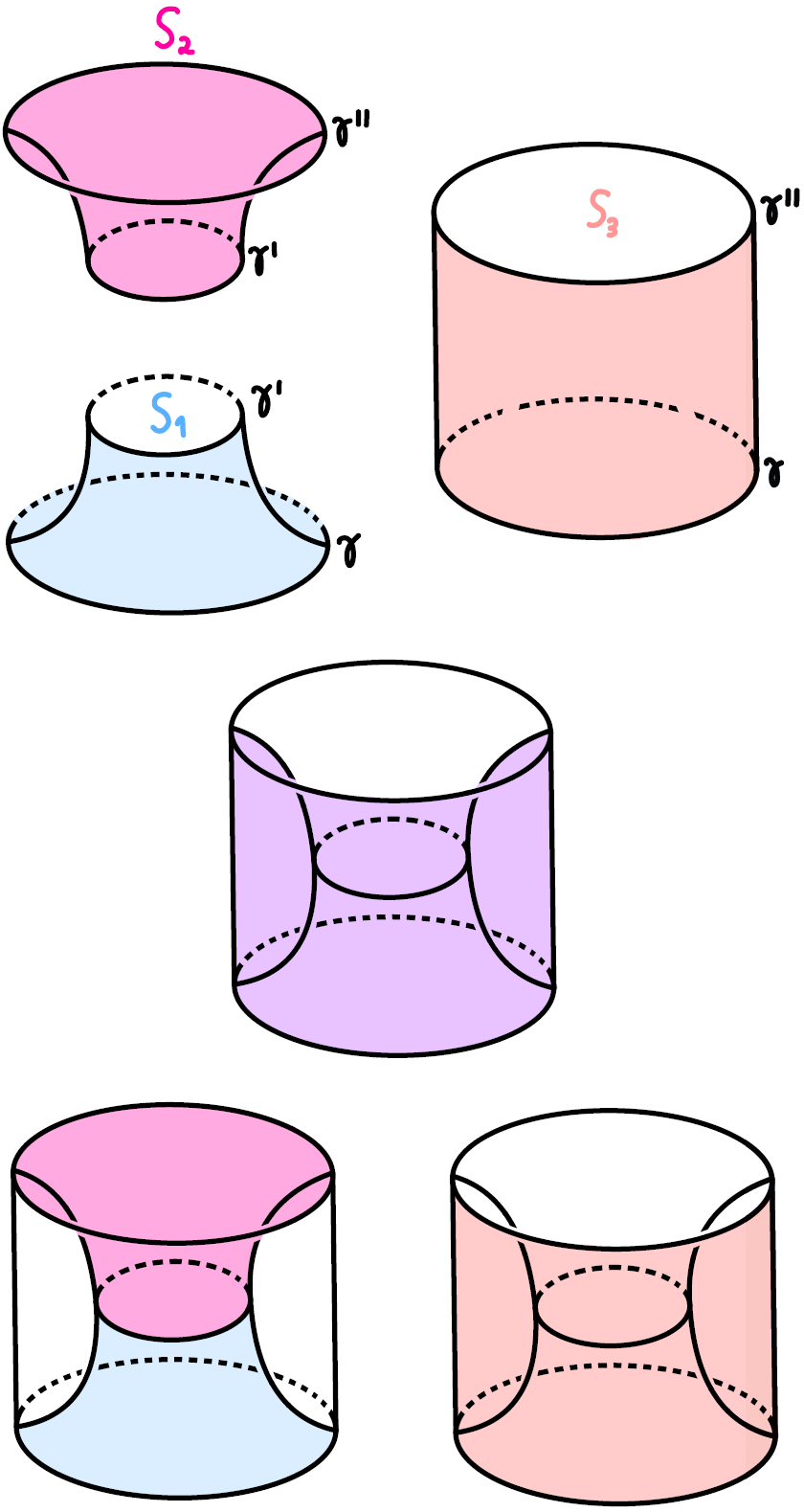}
        \centering{}\caption{The $\dagaz$ representation, illustrated for case where $L$ is a single circle (without much loss of generality, since any other $L$ is a finite disjoint union of circles). For a triple of seam data $\gamma,\gamma',\gamma''\in\mathcal{S}(L)$, the $\dagaz$ representation is defined by taking the three cylinders $S_1,S_2,S_3$ (all of which are $L\times[0,1]$ with the combinatorial structure $\Delta$) with boundaries decorated by $\gamma\uplus \gamma',\ \gamma'\uplus \gamma'',\ \gamma\uplus\gamma''$ (respectively), drawn in the figure as the cyan, magenta and peach cylinders (respectively) at the top of the figure. We then glue $S_1$ to $S_2$ by collapsing the gap between them in the 3D embedding shown in the figure, and glue $S_3$ to the corresponding boundaries of this cylinder by rigidly inserting the $S_1\bowtie S_2$ into the peach cylinder, obtaining the torus shown in the center and bottom two diagrams. The region bounded the torus (purple) in this embedding is filled, and this interior is seen as a pinched $L\times[0,1]:S_3\to S_1\bowtie S_2$ 3-cobordism (topologically a solid torus). The three boundary $S_i$ cylinders are highlighted again in the same colors on the bottom of the figure, this time as part of the solid torus 3-cobordism. We then get for every choice of BCs $F_i$ on the $S_i$ a vector space of states $\dagaz(F_1,F_2,F_3)\coloneqq\mathcal{H}(L\times[0,1]^2,F_1\uplus F_2\uplus (-F_3))$, and we can act on this collection of states by cylinder states $|\psi_i\rangle\in\mathcal{H}(S_i,F_i,F_i')$ by gluing a $|\psi_i\rangle$-decorated cylinder to the $S_i$ on the boundary of the solid torus using the $\text{glue}(\_,\_)$ maps. The gluing respects the direction of 2-cobordism composition, so such a $|\psi_3\rangle$ is glued to the solid torus along its target $F_3'$, while such $|\psi_1\rangle,|\psi_2\rangle$ are glued along their source, resulting in contravariant functoriality in $F_3$ and covariant functoriality in $F_1,F_2$ as desired.}\label{dagazfigure}
\end{figure}

The first (more involved) definition of $\dagaz$ is illustrated in figure \ref{dagazfigure} and goes as follows. We first stitch two $L$-cylinders to get a combinatorial 2-manifold with boundary $(L\times[0,1])\bowtie(L\times[0,1])$ which has the topology of $L\times[0,1]$\footnote{We can identify them by a rescaling of the second coordinate.} but a different combinatorial structure, then we consider the pinched 3-cobordism between combinatorial surfaces:
\begin{equation}
    L\times[0,1]\times[0,1]:\quad L\times[0,1]\to (L\times[0,1])\bowtie(L\times[0,1]).
\end{equation}
Labeling the source cylinder as $S_3$ (which will have boundary seams labeled by $\gamma,\gamma'')$, the left cylinder in the target by $S_1$ (which will have $\gamma,\gamma'$ boundary seams) and the right cylinder in the target by $S_2$ (which will have $\gamma',\gamma''$), we can equivalently view $L\times[0,1]^2$ as a pinched 3-cobordism with any of the following three source/boundary decompositions:

\begin{equation}
    S_3\to S_1\bowtie S_2,\quad \text{or}\quad S_3\bowtie(-S_2)\to S_1,\quad \text{or}\quad (-S_1)\bowtie S_3\to S_2
\end{equation}
and we shall refer to these decompositions as $312,\ 321,\ 132$ respectively. Viewing the different decompositions of $L\times[0,1]^2$'s boundary as differnet 3-cobordisms, we shall denote them by $M_{312},M_{321},M_{132}$ respectively. Now, given a triple of BCs:

\begin{equation}
    B_1\in\text{ccc}(L\times[0,1],\gamma,\gamma')^0,\quad B_2\in\text{ccc}(L\times[0,1],\gamma',\gamma'')^0,\quad B_3\in\text{ccc}(L\times[0,1],\gamma,\gamma'')^0
\end{equation}
we get a vector space $\dagaz(B_1,B_2,B_3)$ which can be (equivalently) defined in each of the three decompositions as:
\begin{equation}
    \mathcal{H}(M_{312},B_3,B_1\bowtie B_2),\quad \mathcal{H}(M_{321},B_3\bowtie(-B_2),B_1),\quad \mathcal{H}(M_{132},(-B_1)\bowtie B_3,B_2).
\end{equation}
Given states:
\begin{equation}
    |\psi_1\rangle\in\text{ccc}(L\times[0,1],\gamma,\gamma')^1_{B_1,B_1'},\quad |\psi_2\rangle\in\text{ccc}(L\times[0,1],\gamma',\gamma'')^1_{B_2,B_2'},\quad |\psi_3\rangle\in\text{ccc}(L\times[0,1],\gamma,\gamma'')^1_{B_3,B_3'}
\end{equation}
we then get maps:
\begin{equation}
    \dagaz(|\psi_1\rangle,|1_{B_2}\rangle,|1_{B_3}\rangle)\coloneqq\text{glue}^{M_{321}}(\_,|\psi_1\rangle):\dagaz(B_1,B_2,B_3)\to\dagaz(B'_1,B_2,B_3)
\end{equation}

\begin{equation}
    \dagaz(|1_{B_1}\rangle,|\psi_2\rangle,|1_{B_3}\rangle)\coloneqq\text{glue}^{M_{132}}(\_,|\psi_2\rangle):\dagaz(B_1,B_2,B_3)\to\dagaz(B_1,B'_2,B_3)
\end{equation}

\begin{equation}
    \dagaz(|1_{B_1}\rangle,|1_{B_2}\rangle,|\psi_3\rangle)\coloneqq\text{glue}^{M_{321}}(|\psi_3\rangle,\_):\dagaz(B_1,B_2,B'_3)\to\dagaz(B_1,B_2,B_3)
\end{equation}
and these three operations can be shown to commute with each other\footnote{Which can be seen directly in the second (equivalent) definition of $\dagaz$, to be described in a moment.}, thus we obtain an honest functor $\dagaz$ from the product of three linear 1-categories.

The other definition for $\dagaz$ instead views $L\times[0,1]^2$ as a 3-cobordism from the empty surface $\emptyset$ to the stitching of $S_1,S_2,(-S_3)$ along their boundary seams (which has the topology of $L\times S^1$):
\begin{equation}
    L\times[0,1]^2:\emptyset\to (S_1\bowtie_{L_1} S_2)\bowtie^{\footnotemark}_{L_1\uplus L_1}(-S_3)\coloneqq S_{123}
\end{equation}\footnotetext{The subscripts on the $\bowtie$s denote the closed combinatorial 1-manifold along which we perform the stitching.}which means we define:

\begin{equation}
    \dagaz(B_1,B_2,B_3)\coloneqq \mathcal{H}(S_{123},(B_1\bowtie_{L_1} B_2)\bowtie_{L_1\uplus L_1}(-B_3)).
\end{equation}
The linear action of the $|\psi_i\rangle$s then becomes:
\begin{equation}
    \dagaz(|\psi_1\rangle,|\psi_2\rangle,|\psi_3\rangle)\coloneqq \_\overline\circ\left[(|\psi_1\rangle\overline\bowtie_{L_1}|\psi_2\rangle)\overline\bowtie_{L_1\uplus L_1}\langle\psi_3|\footnotemark\right]:\dagaz(B_1,B_2,B'_3)\to\dagaz(B'_1,B'_2,B_3)
\end{equation}\footnotetext{The $\langle\psi_3|$ denotes the dual of $|\psi_3\rangle$ as usual, since the $(-S_3)\times[0,1]$ cylinder on which $|\psi_3\rangle$ lives is glued oppositely, or equivalently an oppositely-oriented cylinder is glued normally since we saw that the vector space of states on an oppositely-oriented 3-manifold is canonically identified with the dual space on the originally-oriented 3-manifold.}and we can recover each of the three linear operations from before by substituting $|1_{B_i}\rangle$ instead of two of the $|\psi_j\rangle$s. The commutation of the three linear operations from before is then a direct consequence of the commutation of $\overline\circ,\overline\bowtie$, which enables a Eckmann–Hilton type of argument - to illustrate it pairwise, notice that any pair of states $|\psi\rangle:B_1\to B_2$ and $|\psi'\rangle: B'_1\to B'_2$ satisfy:

\begin{equation}\label{Eckmann-Hilton}
\begin{split}
    (|\psi\rangle\overline\bowtie|1_{B'_2}\rangle)\overline\circ(|1_{B_1}\rangle\overline\bowtie|\psi'\rangle)=(|\psi\rangle\overline\circ|1_{B_1}\rangle)\overline\bowtie(|1_{B'_2}\rangle\overline\circ |\psi'\rangle)=|\psi\rangle\overline\bowtie|\psi'\rangle= \\
    =|\psi\rangle\overline\bowtie|\psi'\rangle=(|1_{B_2}\rangle\overline\circ|\psi\rangle)\overline\bowtie(|\psi'\rangle\overline\circ |1_{B'_1}\rangle)=(|1_{B_2}\rangle\overline\bowtie|\psi\rangle')\overline\circ(|\psi\rangle\overline\bowtie |1_{B'_1}\rangle)
\end{split}
\end{equation}

\begin{figure}[H]
        \includegraphics[width=1\textwidth]{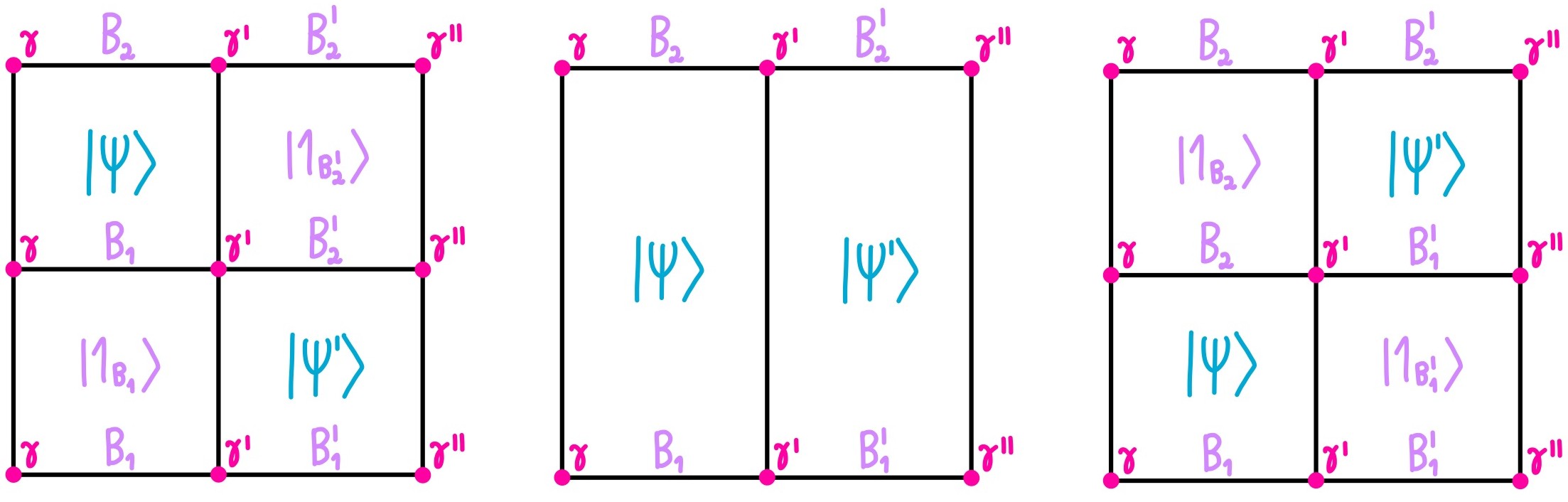}
        \centering{}\caption{The Eckmann-Hilton-type argument of \ref{Eckmann-Hilton}, drawn schematically one dimension down. The magenta vertices correspond to 1-manifolds and are labeled by the corresponding seam data, the edges correspond to surfaces whose boundary are the corresponding surfaces and are decorated by the BCs in bright purple (or by identity BCs in the case of the vertical edges), and the white regions correspond to 3-manifolds carrying the state written in teal (or in bright purple in the case of identity states). Horizontal gluing depicts $\overline \bowtie$, while vertical gluing depicts $\overline \circ$.}
\end{figure}

As a final comment regarding this $\dagaz$ construction, note that if we want to obtain the actual representation in $\mathcal{R}\text{ccc}(L\times[0,1],\gamma,\gamma'')$ that we get from horizontally composing a pair of BCs $B_1,B_2$\footnote{identifying them with the Yoneda representations $\text{Hom}_{\text{ccc}(L)}(B_i,\_)$}, we just consider the representation $\dagaz(B_1,B_2,\_)$ (where the first two $\dagaz$ inputs are replaced by $|1_{B_1}\rangle,\ |1_{B_2}\rangle$ when inputing a 1-morphism into the third $\_$). For a general pair of representations $R_1\in\mathcal{R}\text{ccc}(L\times[0,1],\gamma,\gamma')$ and $R_2\in\mathcal{R}\text{ccc}(L\times[0,1],\gamma',\gamma'')$, their horizontal composition is then given by the 1-coend\footnote{Using the co-Yoneda lemma}:
\begin{equation}
    R_1\bowtie R_2\coloneqq\text{stitch}(R_1,R_2)(\_)\coloneqq\int^{B_1\in\text{ccc}(L\times[0,1],\gamma,\gamma')^0,\ B_2\in\text{ccc}(L\times[0,1],\gamma',\gamma'')^0} R_1(B_1)\otimes R_2(B_2)\otimes\dagaz(B_1,B_2,\_),
\end{equation}
which depends functorially on $R_1,R_2$ and so indeed defines an honest horizontal composition functor in $\text{ccc}(L)$.

\subsubsection{Combinatorial description of the linear 2-category $Z_3(L)$, step 3: associativity and unitality}\label{step 3 of ccc(L)}

Finally, to show that $\text{ccc}(L)$ is a 2-category, we need to show that it admits identity 1-morphisms, associators, unitors and that the latter two satisfy the identities defining a (weak) 2-category. Given a seam datum $\gamma\in\text{ccc}(L)^0$, we define its identity 1-morphism to be the identity BC $1_{\gamma}\in\text{ccc}(L)^1_{\gamma,\gamma}$. It turns out that $\text{ccc}(L)$ is strictly associative, so we don't actually need to describe associators (and to confirm their pentagon identity). To see why that is true, consider three 1-morphisms (cylinder representations) $\gamma\xrightarrow{R}\gamma'\xrightarrow{R'}\gamma''\xrightarrow{R''}\gamma'''$. In terms of the $\dagaz$ representations, the two possible ways to bracket this composition result in the coends:

\begin{equation}
    \int^{B_1:\gamma\to\gamma',\ B_2,B'_2:\gamma'\to\gamma'',\ B_3:\gamma''\to\gamma''',\ B:\gamma\to\gamma''} R(B_1)\otimes R'(B_2)\otimes R''(B_3)\otimes\dagaz(B_1,B_2,B)\otimes\dagaz(B,B_3,\_)
\end{equation}

\begin{equation}
    \int^{B_1:\gamma\to\gamma',\ B_2,B'_2:\gamma'\to\gamma'',\ B_3:\gamma''\to\gamma''',\ B:\gamma'\to\gamma'''} R(B_1)\otimes R'(B_2)\otimes R''(B_3)\otimes\dagaz(B_2,B_3,B)\otimes\dagaz(B_1,B,\_)
\end{equation}
where the coends are taken over 1-morphisms in $\text{ccc}(L\times[0,1],\dots)$ instead of their representation 1-categories, which in other words means the above $\int$s are short for:

\begin{equation}
    \int^{B_1\in\text{ccc}(L\times[0,1],\gamma,\gamma')^0,\ B_2,B'_2\in\text{ccc}(L\times[0,1],\gamma',\gamma'')^0,\ B_3\in\text{ccc}(L\times[0,1],\gamma'',\gamma''')^0,\ B\in\text{ccc}(L\times[0,1],\gamma,\gamma'')^0}
\end{equation}

\begin{equation}
    \int^{B_1\in\text{ccc}(L\times[0,1],\gamma,\gamma')^0,\ B_2,B'_2\in\text{ccc}(L\times[0,1],\gamma',\gamma'')^0,\ B_3\in\text{ccc}(L\times[0,1],\gamma'',\gamma''')^0,\ B\in\text{ccc}(L\times[0,1],\gamma',\gamma''')^0}
\end{equation}
respectively. It thus suffices to show that for fixed $B_1,B_2,B'_2,B_3$ we have:

\begin{equation}\label{Bcoends}
    \int^{B:\gamma\to\gamma''} \dagaz(B_1,B_2,B)\otimes\dagaz(B,B_3,\_) = \int^{B:\gamma'\to\gamma'''} \dagaz(B_2,B_3,B)\otimes\dagaz(B_1,B,\_).
\end{equation}
Each $\dagaz$ representation corresponds to a trisection of $L\times[0,1]^2$'s boundary, and by a direct generalization of the argument we gave for the 1-coend formula in \ref{gluing} we find that the above 1-coends over $B$ each correspond to gluing two $L\times[0,1]^2$'s along one of their three boundary components, obtaining an $L\times[0,1]^2$ with quadrisected boundary. In both sides of \ref{Bcoends}, the resulting four boundary components are exactly $R_1,R_2,R_3$ and the input $\_$, stitched together in the same pattern, therefore we get the same representation from both $B$ 1-coends and \ref{Bcoends} indeed holds. This proves the strict associativity of $\text{ccc}(L)$.

\begin{figure}[H]
        \includegraphics[width=1\textwidth]{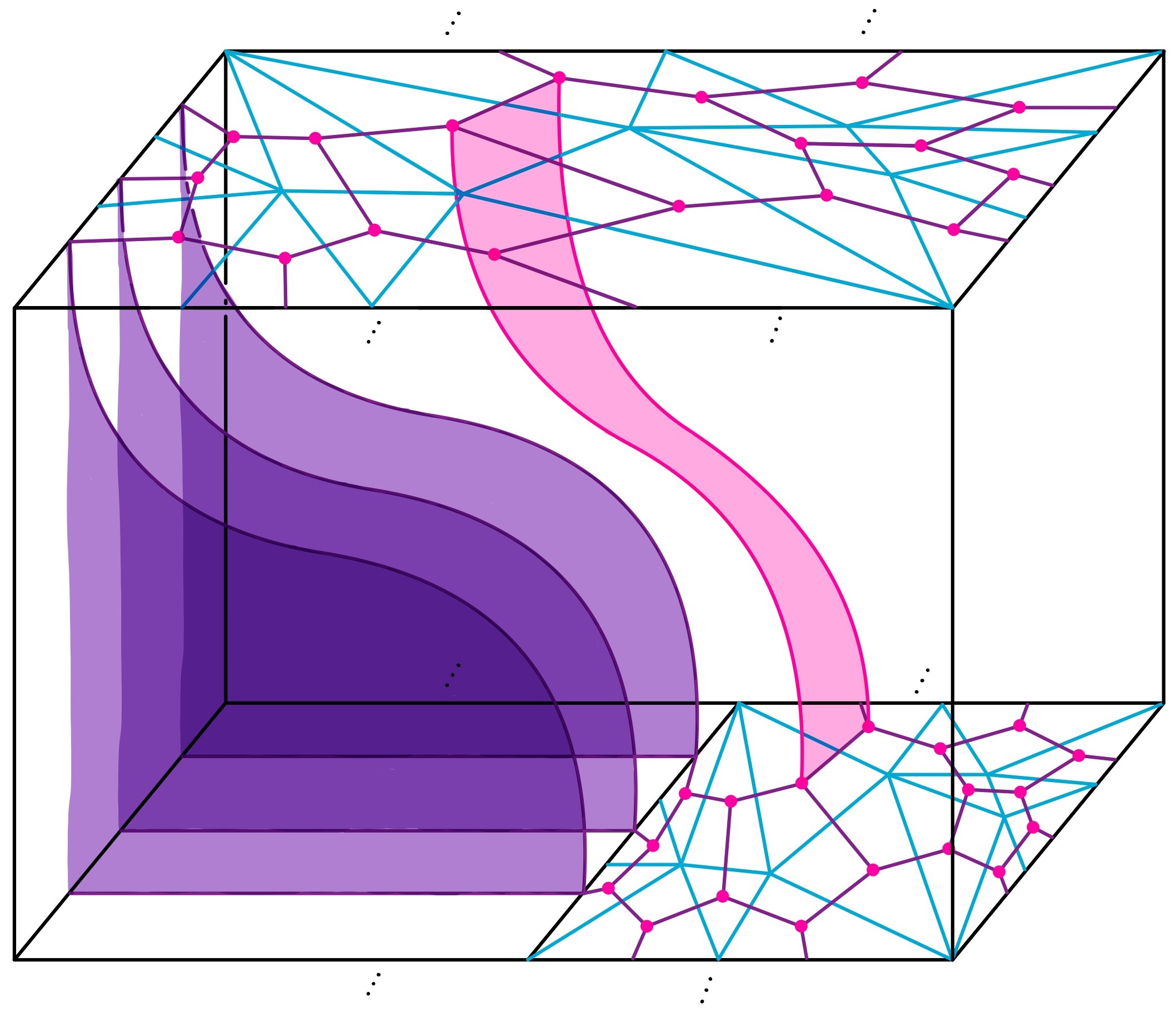}
        \centering{}\caption{The membrane-nets used in the construction of the unitors of $\text{ccc}(L)$, shown in the region corresponding some arc $c$ out of $L$ (short edge of the cube), displaying the entire 1-morphism direction (horizontal direction) and entire 2-morphism direction (vertical direction), meaning we only drww the intersection of the membrane-net with $c\times[0,1]\times[0,1]$. Given a BC on the triangulation $\Delta$ (teal triangles on the top surface), we pick a boundary foam $F$ that respects it (object wires in purple, 1-morphism vertices in magenta). The bottom surface displays the $\bowtie$ of $B$ and $1_\gamma$, where the latter is the identity BC of $B$'s source, and this $1_\gamma\bowtie B$ is identified with a foam on $L\times[0,1]$ instead of a boundary foam on $L\times[0,2]$ as a naive stitching would create. The triangulation on which $1_\gamma$ is defined is not shown, instead only showing its canonical representative boundary foam $1_{F|_{L\times\{0\}}}$ consisting of straight object lines from the ${F|_{L\times\{0\}}}$ on $L\times\{\frac{1}{2}\}$ to the source $L\times\{0\}$. We now consider an isotopy that contracts the $L\times[0,\frac{1}{2}]$ part of the bottom surface $L\times[0,1]\times\{0\}$ onto its source $L\times\{0\}\times\{0\}$ while stretching the $L\times[\frac{1}{2},1]$ part by a factor of two into the entire $L\times[0,1]$ surface. We thereby obtain a membrane-net on $L\times[0,1]\times[0,1]$ by displaying the isotopy's $t$th frame on the $t$th slice $L\times[0,1]\times\{t\}$ of $L\times[0,1]\times[0,1]$. some of the membrane-net's 1-morphism wires and object sheets are shown (and no 2-morphism vertices as the membrane-net doesn't contain any): we drew a pair of 1-morphism wires in magenta as well as the object sheet connecting them, and partially drew the object sheets corresponding to the contracted straight lines. The purple wires connecting the bottom and top surface are \emph{not} 1-morphism wires, but rather track the motion of $F\cap\{\frac{1}{2}\}$'s bights along the isotopy - the object sheets below them should continue through them and end on corresponding 1-morphism wires.}\label{unitor}
\end{figure}

As for the unitors of $\text{ccc}(L)$, these are significantly more straightforward to define and work with. Let $R:\gamma\to \gamma'$ be a representation of $\text{ccc}(L\times[0,1],\gamma,\gamma')$ and consider the horizontal composition $1_\gamma\bowtie R$\footnote{where $1_\gamma$ is once again regarded as the representable functor $\text{Hom}_{\text{ccc}(L\times[0,1],\gamma,\gamma)}(1_\gamma,\_)$ using the Yoneda embedding}. In terms of the $\dagaz$ representations we get the coend:

\begin{equation}
    \int^{B:\gamma\to\gamma'} R(B)\otimes\dagaz(1_\gamma,B,\_).
\end{equation}
It thus suffices to construct for every $B:\gamma\to\gamma'$ a natural isomorphism of representations $\lambda_B:\dagaz(1_{\gamma},B,\_)\to\text{Hom}_{\text{ccc}(L\times[0,1],\gamma,\gamma)}(\_,B)$, since this induces a natural isomorphism:
\begin{equation}
    \int^{B:\gamma\to\gamma'} R(B)\otimes\dagaz(1_\gamma,B,\_) \to \int^{B:\gamma\to\gamma'} R(B)\otimes\text{Hom}_{\text{ccc}(L\times[0,1],\gamma,\gamma)}(\_,B)\cong R(\_)
\end{equation}
where the canonical equivalence on the right is the co-Yoneda lemma. Hence, let $B:\gamma\to\gamma'$. The $\dagaz(1_\gamma,B,\_)$ representation is just the one associated to an $L\times[0,1]^2$ with boundary trisected into $1_\gamma,B,\_$ (or equivalently seen as a pinched 3-cobordism from a $\_$-labeled $L\times[0,1]$ to a $1_\gamma\bowtie B$-labeled $L\times[0,1]$), while the $\text{Hom}_{\text{ccc}(L\times[0,1],\gamma,\gamma)}(\_,B)$ representation is just the one associated to an $L\times[0,1]^2$ with boundary bisected into $B,\_$ (equivalently seen as a pinched 3-cobordism from a $\_$-labeled $L\times[0,1]$ to a $B$-labeled $L\times[0,1]$). The target surface of the former can be canonically taken to the latter's by a state $|\psi_B\rangle
\in\mathcal{H}(L\times[0,1]^2,1_\gamma\bowtie B,B)$ described as follows. Pick an arbitrary boundary foam $F$ respecting $B$ (which in particular satisfies $F_\Delta=B$) and extend it to a boundary foam $F_\text{long}$ respecting $1_\gamma\bowtie B$ by stretching $F$'s source to the entire $L\times[0,1]\bowtie L\times[0,1]$ that carries $1_\gamma\bowtie B$ using straight lines\footnote{We shall assume that $F$ restricts on $L$ to the seam foam used to define $1_\gamma$, so that this $F_\text{long}$ will be compatible with $1_\gamma$'s definition.}. Then, consider the isotopy $\phi:[0,1]\times(L\times[0,1])$ that shrinks the region with the straight lines onto the source $L\times\{0\}$, which takes $F_\text{long}$ to $F$, then $\phi$ can be interpreted as an invertible membrane-net $\psi_B:F_\text{long}\to F$ which then yields a state $|\psi_B\rangle$ by using the equivalence to the combinatorial description (see \ref{unitor}).

Now, given some input BC $B'\in\text{ccc}(L,\gamma,\gamma')^0$, the linear isomorphism:
\begin{equation}
    \lambda^{B'}_B\coloneqq\text{glue}(\_,|\psi_B\rangle):\mathcal{H}(L\times[0,1]^2,1_\gamma\bowtie B,B')\to\mathcal{H}(L\times[0,1]^2,B,B')
\end{equation}
is by definition a linear isomorphism with source and target:
\begin{equation}
    \lambda^{B'}_B:\dagaz(1_\gamma, B,B')\to\text{Hom}_{\text{ccc}(L\times[0,1],\gamma,\gamma)}(B',B)
\end{equation}
and the collection $\{\lambda_B^{B'}\}_{B'\in\text{ccc}(L,\gamma,\gamma')^0}$ clearly commutes with pregluings $\text{glue}(|\psi'\rangle,\_)$ for any $|\psi'\rangle:B''\to B'$, thus the collection of maps $\{\lambda_B^{B'}\}_{B'\in\text{ccc}(L,\gamma,\gamma')^0}$ defines the components of a natural isomoprhism of representations $\lambda_B$. We can similarly define right unitors $\rho_B:B\bowtie1_{\gamma'}\to B$, and straightforward isotopies in the equivalent membrane-net description show that both the left unitors $\lambda_B$ and right unitors $\rho_B$ are natural in $B$ and that they commute with each other, meaning $\rho_B\overline\bowtie 1_{B'}=1_B\overline\bowtie\lambda_{B'}$ for any $\gamma\xrightarrow{B}\gamma'\xrightarrow{B'}\gamma''$. This then implies the same identities when we replace the $B$s by arbitrary representations $R$, therefore $\text{ccc}(L)$ defines a (weakly unital) 2-category.

\subsubsection{Combinatorial description of the linear 2-category $Z_3(L)$, step 4: the Cauchy reduction}\label{step4}
It turns out that $\text{ccc}(L)$ is a bit too large for our purposes. In the construction of $\text{ccc}(L)$ we took the representation category of the $\text{Hom}$ 1-categories, which was necessary for defining $\text{ccc}(L)$'s horizontal composition\footnote{Since we work with BCs on $(S,\Delta)$ corresponding to \emph{simple} labelings of $\Delta^{1,2}$, there is a certain (artificial) cutoff on "how complex" a BC can get (limited by the size of $\Delta$) and that's secretly why we needed the representation categories. However, their size will cause us problems. The "complexity cutoff" issue can also be remedied by working with non-simple labelings (which would sacrifice manifest finiteness since there are infinitely many such labelings) or by letting BCs come with different choices of triangulation (so that we redefine $\mathcal{B}(S)$ to be $\bigcup_\Delta\mathcal{B}(S,\Delta)$, which sacrifices manifest finiteness in a different way). However, there is also a third solution that we present now that will not come at the cost of manifest finiteness, and will eventually yield a definition for $\text{ccc}(L)$ equivalent to the other two solutions suggested in this footnote.}. As we will see in \ref{mem2cat} this step is not needed in the membrane-net picture, hinting at a more minimal solution in the combinatorial setting, which we turn to now.

Due to our specific construction, it happens that we only need to Cauchy (co)complete the Hom 1-categories, which is a more gentle and idempotent operation (unlike taking the representation category, also known as freely cocompleting, which is not idempotent in general and instead might keep increasing the size of the category with each iteration\footnote{Though it is lax idempotent as a relative pseudomonad}). In the language of categorified representation theory, this means we look at the \emph{reduced} subcategory $\text{ccc}(L)_\text{red}$ of $\text{ccc}(L)$, which has the same set of objects and its $\text{Hom}$ 1-categories are certain subcategories of the $\text{Hom}$ 1-categories of $\text{ccc}(L)$. Specifically, let $\gamma,\gamma'\in\text{ccc}(L)_\text{red}^0=\text{ccc}(L)^0$. The 1-category $\text{ccc}(L)^{1,2}_{\text{red},\ \gamma,\gamma'}$ is defined as the full additive subcategory of $\text{ccc}(L)^{1,2}_{\ \gamma,\gamma'}=\mathcal{R}\text{ccc}(L\times[0,1],\gamma,\gamma')$ on representations $R$ that are \emph{summands} or equivalently \emph{retracts} of representable functors $R_B\coloneqq\text{Hom}_{\text{ccc}(L\times[0,1],\gamma,\gamma')}(\_,B)$, meaning that there are natural transformations $R\xrightarrow{i}R_B\xrightarrow{r}R$ that compose to the identity $r\cdot i=1_R$. The only complication that could arise in replacing the Hom 1-categories by these reduced versions is that the old horizontal composition functors:

\begin{equation}
    \_\bowtie\_:\text{ccc}(L)^{1,2}_{\gamma,\gamma'}\times\text{ccc}(L)^{1,2}_{\gamma',\gamma''}\to\text{ccc}(L)^{1,2}_{\gamma,\gamma''}
\end{equation}
might not descend in a well defined way to the reduced subcategory. It suffices to show that given a pair of BCs $\gamma\xrightarrow{B}\gamma'\xrightarrow{B'}\gamma''$ and retracts $R\xrightarrow{i}R_B\xrightarrow{r}R,\ R'\xrightarrow{i'}R_{B'}\xrightarrow{r}R'$, the horizontal composition (in the non-reduced $\text{ccc}(L)$):

\begin{equation}
    (R\bowtie R')(\_)=\int^{B_1:\gamma\to \gamma',\ B_2:\gamma'\to\gamma''}R(B_1)\otimes R'(B_2)\otimes\dagaz(B_1,B_2,\_)
\end{equation}
is a retract of a sum of representables. First, note that by the functoriality of $\bowtie$ (or equivalently the functoriality of the coend) $R\bowtie R'$ is a retract of $R_B\bowtie R_{B'}$, and by the co-Yoneda lemma $(R_B\bowtie R_{B'})(\_)=\dagaz(B,B',\_)$, so we just have to show that $\dagaz(B,B',\_)$ is isomorphic to a direct sum of representables. Let $F\in\Delta(B\bowtie B')$ be a boundary foam that respects $B\bowtie B'$\footnote{which is \emph{not} a BC on $\Delta$, but rather on $\Delta\bowtie \Delta\coloneqq2\Delta$}. By a direct generalization of the argument we gave in \ref{mem1cat}) there is a (finite) collection of membrane nets $\psi_1,\dots,\psi_n,\phi_1,\dots,\phi_n$ with source/target $F\xrightarrow{\psi_i}F^i\xrightarrow{\phi_i}F$ such that the $F^i$ respect $\Delta$ and the $\psi_i,\phi_i$ satisfy the conditions defining a direct sum decomposition $F=\bigoplus_iF^i$:

\begin{equation}
    \forall i,j: \text{glue}(\phi_i,\psi_j)=\delta_{ij}1_{F_i},\quad \sum_i\text{glue}(\psi_i,\phi_i)=1_F.
\end{equation}
Then, by the equivalence established before, we can canonically identify $1_{F_1},\dots,1_{F_n},1_F$ with the states $|1_{(F_1)_\Delta}\rangle,\dots,|1_{(F_n)_\Delta}\rangle,|1_{F_{2\Delta}}\rangle$ and $\psi_i,\phi_i$ with states:

\begin{equation}
    |\psi_i\rangle\in\mathcal{H}(L\times[0,1]^2,F_{2\Delta},(F_i)_\Delta),\ |\phi_i\rangle\in\mathcal{H}(L\times[0,1]^2,(F_i)_\Delta,F_{2\Delta})
\end{equation}
satisfying gluing relations analogous to the $\psi_i,\phi_i$, and by definition $F_{2\Delta}=B\bowtie B'$, so (if we denote the BCs $(F_i)_\Delta$ by $B_i$) we find that $\dagaz(B,B',\_)$ decomposes as a direct sum of representations:

\begin{equation}
    \dagaz(B,B',\_)\xrightarrow{p_i}R_{B_i}(\_)\xrightarrow{s_i}\dagaz(B,B',\_)
\end{equation}
where the $p_i,s_i$ are the natural transformations of representations whose $B''$ components are the linear maps:
\begin{equation}
    \dagaz(B,B',B'')\ni|\psi\rangle\mapsto\text{glue}(|\psi\rangle,|\psi_i\rangle)\in R_{B_i}(B''),\quad R_{B_i}(B'')\ni|\psi\rangle\mapsto\text{glue}(|\psi\rangle,|\phi_i\rangle)\in\dagaz(B,B',B'')
\end{equation}
respectively. Note that the maps in the above equations indeed define natural transformations of representations since they commute with pregluings $\text{glue}(|\chi\rangle,\_)$ by the associativity of $\text{glue}(\_,\_)$ ,and these pregluings are precisely the linear action assigned by both the $\dagaz(B,B',\_)$ and $R_{B_i}(\_)$ representations.

\subsubsection{Combinatorial description of the linear 2-category $Z_3(L)$, step 5: passing to the representation 2-category}\label{step 5 of ccc(L)}

We thus described a linear 2-category $\text{ccc}(L)_\text{red}$ whose hom 1-categories are Cauchy complete (as 1-categories), allowing for superpositions of boundary conditions with identical seam data. However, similarly to the 2-functorial section, the 2-category $\text{ccc}(L)$ is not cocomplete as a 2-category, meaning it lacks the necessary structure for forming superpositions of states with different seam data. We therefore define $Z_3(L)$ to be its \emph{representation 2-category}:

\begin{equation}
    Z_3(L)\coloneqq\mathcal{R}\text{ccc}(L)=\text{Func}(\text{ccc}(L)^\text{op}_\text{red},\text{2Vect})
\end{equation}
where $\text{ccc}(L)^\text{op}_\text{red}$ is defined by reversing the direction of all 1-morphisms in $\text{ccc}(L)_\text{red}$. This representation 2-category of $\text{ccc}(L)_\text{red}$ has 2-functors $F:\text{ccc}(L)^\text{op}_\text{red}\to\text{2Vect}$ as its objects, pseudonatural transformations as 1-morphisms and modifications as 2-morphisms, with the usual $\cdot,\ \circ$ operations of such transfors.

Before moving on to the membrane-net description of $Z_3(L)$, let us state some basic properties of the assignment $L\to Z_3(L)$. Under a disjoint union of 1-manifolds $L\uplus L'$, the assigned linear 2-category decomposes (by construction) as:

\begin{equation}
    Z_3(L\uplus L')=Z_3(L)\boxtimes Z_3(L')
\end{equation}
where $\boxtimes$ is the tensor 2-product of cocomplete linear 2-categories\footnote{The Deligne 2-product $\mathcal{C\boxtimes D}$ is defined by taking the 2-category whose objects and 1-morphisms are formal products $C\times D,\ f\times g$ and whose 2-morphism spaces are tensor products of the 2-morphism spaces of each factor in the product (which we together call the \emph{naive tensor product} $\otimes$), then taking the additive + 2-idempotent completion of this 2-category (see \cite{Dec24Deligne}). The corresponding operation on cocomplete linear 2-categories is a Kelly/Lurie type construction, but as in the 1-categorical case we will only need its definition on representation 2-categories, which is just the representation 2-category of the product of the linear 2-categories. Note that there are two main options for the latter product (linear Gray and naive tensor), among which the latter will suffice in our case.}. Under orientation reversal $L\to -L$, the linear 2-category $\text{ccc}(L)$ is clearly taken to its opposite 2-category $\text{ccc}(L)^\text{op}$, hence $Z_3(L)$ is sent to its dual.

Notice that our construction of $Z_3(L)$ seems to depend on the choice of combinatorial structure $\Delta$ on $L\times[0,1]$ and on the combinatorial structure of $L$. We will soon see (in two different ways) that they only affect $Z_3(L)$ up to equivalence, and thus only serve as convenient scaffolding for presenting $Z_3(L)$ explicitly and finitely.

\subsubsection{The linear 2-category $Z_2(L)$ and the linear 1-categories $\text{sss}(S,\mathfrak{f,f'})$ - membrane-net description}\label{mem2cat}
The above complicated (but manifestly finite) construction of $Z_3(L)$ can be cast in terms of membrane-nets, yielding a much more concise and manifestly topological description of the same linear 2-category. Once again, fix a closed oriented 1-manifold $L$.

First, we will define the \emph{surface skein selvage} 2-category of $L$, denoted $\text{sss}(L)$. The core data in this 2-category is as follows:

\begin{itemize}
    \item The set of objects $\text{sss}(L)^0$ will be defined as $\mathcal{S}^\text{mem}(L)$, the set of seam foams on $L$.
    \item Given a pair of objects (seam foams) $\mathfrak{f,f'}\in\text{sss}(L)^0$, their Hom 1-category $\text{sss}(L)^{1,2}_\mathfrak{f,f'}$ will be defined as $\text{sss}(L\times[0,1],\mathfrak{f,f'})$\footnote{Similarly to the combinatorial description, we only defined the surface skein selvage 2-category for closed surfaces. For a 2-cobordism $S:L_1\to L_2$ with boundary seams carrying seam foams $\mathfrak{f}_\alpha\in\mathcal{S}^\text{mem}(L_\alpha)$, the set of objects of $\text{sss}(S,\mathfrak{f}_\alpha)$ is $\mathcal{B}^\text{mem}(S,\mathfrak{f}_\alpha)$, the spaces of 1-morphisms are the $\mathcal{H}^\text{mem}$-spaces assigned to the corresponding (pinched or unpinched) 3-cobordisms, composition is given by the $\text{glue}(\_,\_)$ maps, and identity morphisms are given by identity states.}.
    \item The horizontal composition 1-functor is given by the $\text{stitch}(\_,\_)$ maps (which on 1-morphisms acts by $\bowtie$ and on 2-morphisms by $\overline{\bowtie}$), and its functoriality follows from the commutativity of the $\text{stitch}(\_,\_)$ and $\text{glue(\_,\_)}$ maps. Note that we defined the $\text{stitch}(\_,\_)$ maps such that they stitch two 2-cobordisms along a seam without any modification, so technically they take a pair of boundary foam-carrying $L\times[0,1]$s to a boundary foam-carrying $L\times[0,2]$, hence we implicitly assume here that the stitch maps also rescale the second coordinate of the result by a factor of 2. For example:
\begin{equation}\label{cylinscale}
    \cylinone \bowtie \cylintwo = \cylinthree,
\end{equation}
    where the gray line visually indicates the middle of the cylinder (so unlike the teal object wires and magenta 1-morphism vertices, it is not a part of the boundary foam on the r.h.s, but rather a visual aid).
    \item The only source of non-associativity comes from the different order of rescalings, so the associators are given by the obvious isotopy taking one uneven rescaling to the other.
    \item The unitors are given by an isotopy contracting the straight lines defining the identity boundary foams onto the corresponding bights.
\end{itemize}
The axioms involving associators and unitors follow from obvious isotopies (rel boundary) of the membrane-nets, thus we obtain a (weak) 2-category $\text{sss}(L)$. As before, this 2-category is not cocomplete in general (meaning it lacks the necessary structure for forming superpositions of states with different pairs of seam foams), so we take its representations 2-category:

\begin{equation}
    Z_3(L)\coloneqq\mathcal{R}\text{sss}(L)=\text{Func}(\text{sss}(L)^\text{op},\text{2Vect}).
\end{equation}

\subsubsection{The combinatorial and membrane-net descriptions of $Z_2(L)$ agree}\label{2catequiv}
We should now verify that the definition of $Z_2(L)$ given in \ref{mem2cat} agrees with the combinatorial definition, so let $\Delta$ be a combinatorial structure on $L$ and extend it to some (fixed) combinatorial structure $\Delta'$ on $L\times[0,1]$ that satisfies $\Delta'|_{L\times\{0,1\}}=\Delta\uplus\Delta$. We wish to show that $\text{ccc}(L,\Delta')_\text{red}$ and $\text{sss}(L)$ have equivalent representation 2-categories. We shall begin by slightly tweaking this initial setup.

First, note that we can replace the Hom 1-categories of $\text{sss}(L)$ by their Cauchy completion without affecting the its representation category. Indeed, a representation $R$ of a linear 2-category $\mathcal{D}$ is an assignment of a linear 1-category $R(d)$ to every object $d\in\mathcal{D}^0$ and a choice of linear 1-functor $R_{d,d'}:\text{Hom}_\mathcal{D}(d,d')\to\text{Hom}_\text{2Vect}(R(d),R(d'))$ for every $d,d'\in\mathcal{D}^0$ together with some structure 2-isomorphisms satisfying appropriate coherence conditions. Since $\text{2Vect}$ is locally Cauchy complete, every such $R_{d,d'}$ extends uniquely to a cocontinuous 1-functor on the Cauchy completion of $\text{Hom}_\mathcal{D}(d,d')$, yielding an equivalence of representation 2-categories upon considering the structure 2-isomorphisms. We shall denote this local cocompletion of $\text{sss}(L)$ by $\text{sss}^\text{coco}(L)$. Also, notice that each Hom 1-category $\text{sss}(L)^{1,2}_{\mathfrak{f,f'}}$ comes with a canonical action of \emph{progressive isotopies} of $L\times[0,1]$, meaning diffeomorphisms of the form $\phi\times1_L$ where $\phi:[0,1]\hookleftarrow$ is some monotone diffeomorphisms. The action is defined on objects of the Hom 1-categories (that is, 1-morphisms of $\text{sss}(L)$, or in other words boundary foams) by just applying $\phi\times1_L$ on the underlying string net and pushing forward the labels, denoted $F\to(\phi\times1_L)_*F$. The action on membrane nets $\psi:F\to F'$ is by the pushforward of $\phi\times1_L\times1_L$, which then clearly defines an (endo)functor of the Hom 1-categories $\phi_*:\text{sss}(L)^{1,2}_\mathfrak{f,f'}\hookleftarrow$. Further, $\phi_*$ commutes with horizontal composition in $\text{sss}(L)$, and the group of such $\phi$s is deformation contractible to the identity by using the deformation retract $\phi\to t\cdot1_{[0,1]}+(1-t)\cdot\phi$, so we can quotient out by this group action to obtain a canonical equivalence $\text{sss}(L)\to\tilde{\text{sss}}(L)$. This quotient commutes with Cauchy completion of the Hom 1-categories, so we can apply both of these operations to obtain an equivalence:

\begin{equation}
    \text{sss}(L)\to\tilde{\text{sss}}^\text{coco}(L)\coloneqq\overline{\text{sss}}(L).
\end{equation}

The 2-category on the r.h.s is then strictly associative due to the gorup action and locally Cauchy (co)complete (has Cauchy (co)complete Hom 1-categories). Now, working with $\overline{\text{sss}}(L)$, it suffices to construct a 2-functor $G:\text{ccc}(L,\Delta')_\text{red}\to\overline{\text{sss}}(L)$ such that:

\begin{enumerate}
    \item Every seam foam $\mathfrak{f}\in\mathcal{S}^\text{mem}(L)$ is isomorphic to $\boxplus_\alpha G(\gamma_\alpha)$ for some $\gamma_1,\dots,\gamma_n\in\mathcal{S}(L,\Delta)$.
    \item Every boundary foam $F\in\mathcal{B}^\text{mem}(L\times[0,1],G(\gamma),G(\gamma'))$ for any $\gamma,\gamma'\in\mathcal{S}(L,\Delta)$ is isomorphic to $\bigoplus_iG(B_i)$ for some $B_1,\dots,B_n\in\mathcal{B}(L\times[0,1],G(\gamma),G(\gamma'))$.
    \item $G$ is bijective on 2-morphism spaces.
\end{enumerate}

We will define $G$ as follows. Pick some collection of points $\mathfrak{F}\coloneqq p_1,\dots,p_n\in L$ Poincare dual to $\Delta$ (so a single point in the interior of each edge $e\in\Delta$ and none coinciding with vertices $v\in\Delta^0$), and pick a trivalent string-net $f$ Poincare dual to $\Delta'$ (so a single point in the interior of each $s\in\Delta'^2$ and a single curve connecting adjacent pairs of points for every $e\in\Delta'^1$ such that this curve intersects $e$ transversally and (among the elements of $(\Delta')^2$) intersects only the pair of 2-simplices containing that pair of points). $G$ then takes a seam datum $\gamma\in\mathcal{S}(L,\Delta')$ to the seam foam $G(\gamma)$ whose underlying set of points is $\mathfrak{F}$ and whose bight labels are chosen (uniquely) such that $G(\gamma)_\Delta=\gamma$. For a BC $B\in\mathcal{B}(L\times[0,1],\gamma,\gamma')$, $G(B)$ is defined as the boundary foam whose underlying string-net is $f$ and whose labels are chosen (uniquely) such that $G(B)_{\Delta'}=B$. On a state $|\psi\rangle$, $G(|\psi\rangle)$ is defined to be the equivalent membrane-net $\psi$\footnote{The membrane-net equivalence works just as in the 2-functorial setting since the corners/pinches on a 3-cobordism $M$ just restrict the possible choices of BCs on $M$, but don't affect the definition of $\mathcal{H}(M)$ or $\mathcal{H}^\text{mem}(M)$.}, so $G$ is a linear isomorphism on 2-morphism spaces by construction. $G$ is clearly vertically functorial (meaning it preserves vertical compositions of 2-morphisms, or equivalently that it takes $\text{glue}(\_,\_)$ maps in the combinatorial setting to $\text{glue}(\_,\_)$ maps in the membrane-net setting, which indeed follows from their equivalence as noted before).

However, it is not at all clear that $G$ is horizontally functorial - the horizontal composition in $\text{ccc}(L)_\text{red}$ was defined quite differently than the naive stitching in $\text{sss}(L)$, and it is not immediately obvious that $G$ preserves horizontal compositions even up to isomorphism. Nevertheless, recall that we showed in \ref{step4} that for any pair of BCs $B,B'$, the horizontal composition $R_B\bowtie R_{B'}$ decomposes into a direct sum of representables $R_B\bowtie R_{B'}\cong\bigoplus_iR_{B_i}$. In fact, the method itself for obtaining this decomposition was to switch to the membrane-net setting by picking arbitrary representatives $F_B\in\Delta(B),F_{B'}\in\Delta(B')$, then pull back the direct sum decomposition of $F_B\bowtie F_{B'}$ in the membrane-net setting. If we just pick the representatives $F_B=G(B),\ F_{B'}=G(B)$, we find that (by construction) the direct sum decomposition $G(B\bowtie B')\cong\bigoplus_iG(B_i)$ coincides with the direct sum decomposition of $G(B)\bowtie G(B')$, so $G$ preserves horizontal compositions of 1-morphism up to 2-isomorphism.

We can actually say something stronger than that. The representation $R_B\bowtie R_{B'}$ was defined as $\dagaz(B,B',\_)$. Under $G$, it is sent to a representation that we denote by $\dagaz(G(B),G(B'),\_)$ defined as follows. For arbitrary boundary foams $\mathfrak{f}\xrightarrow{F}\mathfrak{f'}\xrightarrow{F'}\mathfrak{f''}$ and $\mathfrak{f}\xrightarrow{F''}\mathfrak{f''}$ we define the vector space $\dagaz(F,F',F'')$ to be $\mathcal{H}^\text{mem}(L\times[0,1]^2,F'',F\bowtie F')$ where $L\times[0,1]^2$ is regarded a 3-cobordism $L\times[0,1]\to L\times[0,1]\bowtie L\times[0,1]$. The linear action of cylinder membrane nets that change $F,F'$ or $F''$ is defined similarly to the combinatorial version of $\dagaz$ by applying $\text{glue}(\_,\_)$ and/or $\text{stitch(\_,\_)}$ maps. Unlike the combinatorial case, in the membrane-net description $F\bowtie F'$ is also a 1-morphism of $\text{sss}(L)$\footnote{In the combinatorial case this stitching changed the combinatorial structure on $L\times[0,1]$ so it wasn't exactly an object of $\text{ccc}(L\times[0,1],\Delta',\mathfrak{f}_\Delta,\mathfrak{f''}_\Delta)$.}, and we see that $\dagaz(F,F',\_)$ is just $R_{F\bowtie F'}(\_)$. In particular, we find that $G(R_B\bowtie R_{B'})=R_{G(B)\bowtie G(B')}$, hence $G$ is strictly horizontally functorial (in other words, it has trivial compositors). The associators of $\overline{\text{sss}}(L)$ are trivial by design, so $G$ also satisfies the associativity coherence of pseudofunctors.

To show that $G$ is really a (pseudo)functor of (weakly unital) 2-categories we should also specify a 2-isomorphism $G(1_\gamma)\Rightarrow 1_{G(\gamma)}$ for every seam datum $\gamma$. Instead, we will alter $G(1_\gamma)$'s definition - while for non-identity boundary foams we used the underlying string-net $f$, here we will instead use the underlying string net of $\mathfrak{f}\times[0,1]$, where $\mathfrak{f}$ is the seam foam we used for defining $1_\gamma$ (see the section on identity BCs). This turns $G$ into a strict 2-functor, and it indeed takes unitors to unitor since we defined $\lambda_B,\rho_B$ in the first place by pulling back the corresponding membrane-net unitors.

Thus, we have defined a strict 2-functor $G:\text{ccc}(L,\Delta')_\text{red}\to\overline{\text{sss}}(L)$ that is bijective on 2-morphism spaces (which we previously listeed as "condition 3"). It remains to verify conditions 1,2. Beginning with condition 2, let $F\in\mathcal{B}^\text{mem}(L\times[0,1],G(\gamma),G(\gamma'))$ for some $\gamma,\gamma'\in\mathcal{S}(L,\Delta)$. We wish to show that $F$ is isomorphic to a direct sum of boundary foams of the form $G(B)$. Equivalently, we wish to show that it is isomorphic to a direct sum of boundary foams respecting $\Delta'$\footnote{Due to our previous modification to make $G$ strictly unital, $G(1_\gamma)$ does not respect $\Delta'$. However, it is clearly isomorphic to a boundary foam that does respect $\Delta'$, since we can always use local move isomorphisms (as in \ref{mem1cat}) to add identity-labeled vertices and edges such that the result will respect $\Delta'$.}. This follows from a direct generalization of the argument we used in \ref{mem1cat}, as the boundary seams don't add any substantial complication.

It remains to verify condition 1, so let $\mathfrak{f}\in\mathcal{S}^\text{mem}(L)$. We wish to show that it is isomorphic to $\boxplus_\alpha G(\gamma_\alpha)$ for some $\gamma_1,\dots,\gamma_n\in\mathcal{S}(L,\Delta)$. First, note that $\mathfrak{f}$ is equivalent to a seam foam which respects $\Delta$. Indeed, for every bight $p$ of $\mathfrak{f}$ that coincides with a vertex $v\in\Delta^0$, we can consider an isotopy $\phi_p:[0,1]\times L\to L$ of $L$ supported in a small neighborhood of $v$ that pushes $p$ a bit in the direction of $L$'s orientation. These isotopies commute with each other due to their localized support and they can be regarded as 1-morphisms $(\phi_p)_*\mathfrak{f}:\mathfrak{f}\to(\phi_p(\_,1))_*\mathfrak{f}$, in which case the $\bowtie$ composition of the $\phi_*\mathfrak{f}$s as 1-morphisms coincides with the $\circ$ composition of the $\phi_p$s as isotopies. We define $\phi$ to be the composition of all those $\phi_p$s. Then, denoting the time reversal of $\phi$ by $\phi^{-1}$ (i.e. $\phi^{-1}(\_,t)\coloneqq\phi(\_,-t)$), there's clearly a pair of isotopies rel-boundary $\Phi_\pm:L\times[0,1]^2\to L\times[0,1]$ satisfying $\Phi_\pm(\_,0)=(\phi^{\mp 1}\circ\phi^{\pm1})(\_)$ and $\Phi_\pm(\_,1)=\_$, so we get 2-morphisms $\Phi_{\pm*}\mathfrak{f}:(\phi^{\mp1})_*\mathfrak{f}\bowtie(\phi^{\pm1})_*\mathfrak{f}\Rightarrow 1_\mathfrak{f}$. Denoting the time reversal of those $\Phi_\pm$s by $\Phi^{-1}_\pm$, we get 2-morphisms $\Phi^{-1}_{\pm*}\mathfrak{f}:1_\mathfrak{f}\Rightarrow(\phi^{\mp1})_*\mathfrak{f}\bowtie(\phi^{\pm1})_*\mathfrak{f}$, and clearly $\Phi^{-1}_{\pm*}\mathfrak{f}\overline{\circ}\Phi_{\pm}\mathfrak{f}=\Phi_{\pm*}\mathfrak{f}\overline{\circ}\Phi^{-1}_{\pm}\mathfrak{f}=1_{1_\mathfrak{f}}$, so we see that $\mathfrak{f}$ is indeed equivalent to $(\phi_p(\_,1))_*\mathfrak{f}$, which is just $\mathfrak{f}$ with bights slightly shifted s.t. they don't intersect $\Delta^0$.

\begin{figure}[H]
        \includegraphics[width=1\textwidth]{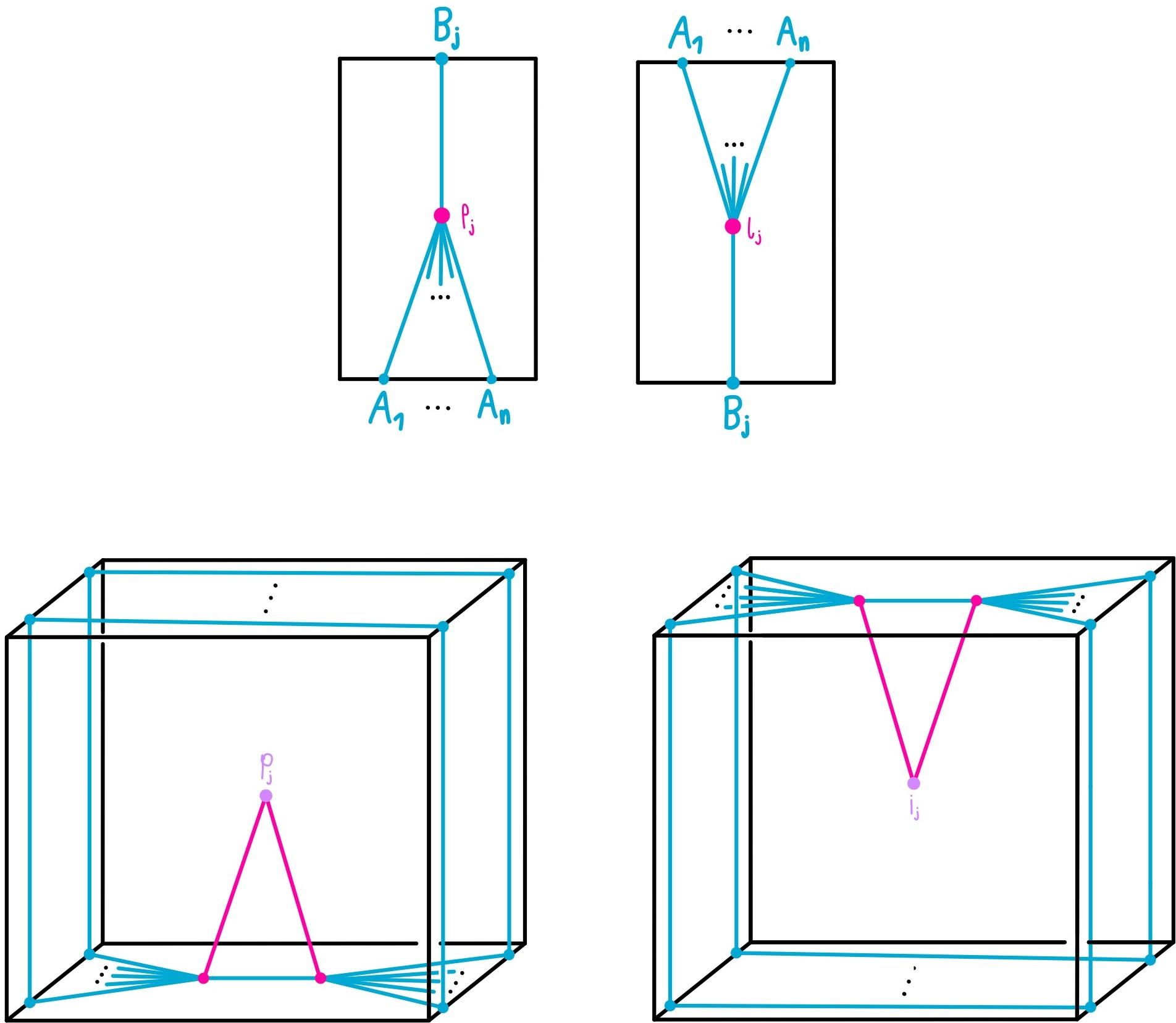}
        \centering{}\caption{The boundary foams $F_{\rho_j},F_{\iota_j}$ are drawn in the top diagram. The figure only shows the part contained in $e\times[0,1]$, and outside that region the two boundary foams extend the bights into straight lines (that is, outside that region the boundary foams look like identity boundary foams). Similarly, in the bottom diagram we have drawn $\psi_{p_j},\psi_{i_j}$ only in the region contained in $e\times[0,1]^2$, and it is assumed that outside that region the membrane-nets look like identity membrane-nets.}\label{splitting the bight}
\end{figure}

Finally, let $\mathfrak{f}\in\mathcal{S}^\text{mem}$ be a seam foam whose bights avoid $\Delta^0$ and let $e\in\Delta^1$. We will show that $\mathfrak{f}$ is a direct sum of seam foams identical outside of $e$ such that inside $e$ they each have a single bight labeled by a simple object, and that bight will be located at the point $\mathfrak{F}\cap e$. Consider then the bights of $\mathfrak{f}\cap e$, which carry object labels $A_1,\dots,A_n$ (ordered according to $L$'s orientation). The object $A\coloneqq A_1\Box\cdots\Box A_n$ has a direct sum decomposition into simple objects $B_1\boxplus\cdots\boxplus B_m$, meaning there are 1-morphisms $A\xrightarrow{\rho_j} B_j\xrightarrow{\iota_j} A$, 2-isomorphisms $\rho_j\circ\iota_j\xRightarrow{k_j}1_{B_j}$ and 2-morphisms:

\begin{equation}
    \iota_j\circ\rho_j\xRightarrow{i_j}1_A\xRightarrow{p_j}\iota_j\circ\rho_j
\end{equation}
s.t. $\rho_j\circ\iota_{j'}\cong 0$ for $j\neq j'$ and s.t. the $p_j,i_j$ satisfy the conditions defining a 1-categorical direct sum:
\begin{equation}
    \forall j:p_j\circ i_j=1_{\iota_j\circ\rho_j},\quad \forall j\neq j':p_j\circ i_{j'}=0,\quad \sum_ji_j\circ p_j=1_{1_A}.
\end{equation}
Then, we can obtain boundary foams $F_{\rho_j},F_{\iota_j}$ and membrane-nets $\psi_{p_j},\psi_{i_j}$ satisfying the same conditions as the corresponding (1-,2-)morphisms in $\mathcal{C}$ by the constructions shown in figure \ref{splitting the bight}. The $F_{\rho_j}\bowtie F_{\iota_j}\cong 1_{G(B_i)},\ F_{\rho_j}\bowtie F_{\iota_j'}\cong 0$ 2-isomorphisms are similarly defined.

By repeating for all edges (including those containing no $\mathfrak{f}$ bights) we find that $\mathfrak{f}$ is indeed equivalent to a direct sums of simply-labeled copies of $\mathfrak{F}$, finishing the proof.

\subsubsection{The 2-functors $Z_3(S)$ and the $\raido$ representation}\label{surface2funcs}

Let $S:L'\to L$ be a (combinatorial oriented) 2-cobordism. The 3-functor $Z_3$ should assign to it a linear 2-functor\footnote{which should not depend on the choice of combinatorial structure}:

\begin{equation}
    Z_3(S):Z_3(L')\to Z_3(L).
\end{equation}

\emph{\color{BlueGreen}Remark on orientations: In the 2-functorial setting we defined $Z_2(S)=\mathcal{R}\text{ccc}(-S)$. The 1-categories that $Z_3$ assigns to a 2-cobordism $S$ (with fixed seam data) will be representation categories of the cylinder categories of $-S$. To shorten notation, from here on we suppress this orientation reversal: for the 2-cobordisms $S$ (and $S_1,S_2$, $S'$, \dots) to which $Z_3$ is applied, the symbols $\text{ccc}(S,\gamma,\gamma')$, $\text{sss}(S,\mathfrak{f},\mathfrak{f}')$, $\mathcal{H}(S\times[0,1],\dots)$, $\mathcal{H}^\text{mem}(S\times[0,1],\dots)$, $S\bowtie\dots$ and $\raido^S$ refer to $-S$, while the cylinders $L\times[0,1]$ defining $\text{ccc}(L)$ keep their orientation. In particular, for $S:L'\to L$ the surface $-S$ is a 2-cobordism $L\to L'$, so $L'$-cylinders are stitched onto it along an outgoing boundary, and for a closed surface $Z_3(S)(\emptyset,\emptyset)=\mathcal{R}\text{ccc}(-S)=Z_2(S)$.}

Since $Z_3(L)=\mathcal{R}\text{ccc}(L)_\text{red}$ is a category of functors, a 2-functor $Z_3(S):Z_3(L')\to Z_3(L)$ is just a 2-functor $Z_3(S):\text{ccc}(L)_\text{red}^\text{op}\times Z_3(L')\to\text{2Vect}$. It thus suffices to specify a 2-representation:

\begin{equation}
    Z_3(S):\text{ccc}(L)^\text{op}_\text{red}\boxtimes\text{ccc}(L')_\text{red}\to\text{2Vect}.
\end{equation}
which will uniquely extend (cocontinuously) to $Z_3(L')=\mathcal{R}\text{ccc}(L')_\text{red}$ by the (2-)co-Yoneda lemma. Let us construct this 2-representation. Given seam data $\gamma\in\mathcal{S}(L),\ \gamma'\in\mathcal{S}(L')$, recall that we can define a linear 1-category $\text{ccc}(S,\gamma,\gamma')$ whose set of objects $\text{ccc}(S,\gamma,\gamma')^0$ is $\mathcal{B}(S,\gamma\uplus(-\gamma'))$ and whose vector spaces of 1-morphisms are:

\begin{equation}
    \text{ccc}(S,\gamma,\gamma')^1_{B_1B_2}\coloneqq\mathcal{H}(S,B_1,B_2).
\end{equation}
We then define $Z_3(S)(\gamma,\gamma')$ to be the representation 1-category of $\text{ccc}(S,\gamma,\gamma')$, denoted by $\mathcal{R}\text{ccc}(S,\gamma,\gamma')$. To see that the $Z_3(S)(\_,\_)$s furnish a 2-representation, we should also define a (categorified) action of $\text{ccc}(L)_\text{red}^\text{op}\times\text{ccc}(L')_\text{red}$ on them, which we now describe using a very similar set of tricks as we used for defining the $\dagaz$ representations. Fixing $\gamma$, we should specify for every pair of seam data $\gamma',\gamma''\in\mathcal{S}(L')$ a 1-functor:

\begin{equation}
    Z_3(S)(\gamma;\gamma',\gamma''):\text{Hom}_{\text{ccc}(L')_\text{red}}(\gamma',\gamma'')\to\text{Hom}_\text{2Vect}(Z_3(S)(\gamma,\gamma'),Z_3(S)(\gamma,\gamma''))
\end{equation}
which by the definition of the two involved 2-categories is a 1-functor:

\begin{equation}
    Z_3(S)(\gamma;\gamma',\gamma''):\mathcal{R}\text{ccc}(L'\times[0,1],\gamma',\gamma'')\to\text{Func}(Z_3(S)(\gamma,\gamma'),Z_3(S)(\gamma,\gamma'')).
\end{equation}
In other words, we should specify a 1-functor:

\begin{equation}
    Z_3(S)(\gamma;\gamma',\gamma''):Z_3(S)(\gamma,\gamma')\times\mathcal{R}\text{ccc}(L'\times[0,1],\gamma',\gamma'')\to Z_3(S)(\gamma,\gamma'')
\end{equation}
and by our definition of $Z_3(S)(\gamma,\gamma'),Z_3(S)(\gamma,\gamma'')$ we equivalently seek a 1-functor:

\begin{equation}
    Z_3(S)(\gamma;\gamma',\gamma''):\mathcal{R}\text{ccc}(S,\gamma,\gamma')\times\mathcal{R}\text{ccc}(L'\times[0,1],\gamma',\gamma'')\to\mathcal{R}\text{ccc}(S,\gamma,\gamma'').
\end{equation}
The target is a category of 1-functors $\text{ccc}(S,\gamma,\gamma'')^\text{op}\to\text{Vect}$, so specifying such a $\tilde{Z}_3(S)(\gamma;\gamma',\gamma'')$ is equivalent (by substitution) to specifying a 1-functor:

\begin{equation}
   Z_3(S)(\gamma;\gamma',\gamma''):\mathcal{R}\text{ccc}(S,\gamma,\gamma')\times\mathcal{R}\text{ccc}(L'\times[0,1],\gamma',\gamma'')\times\text{ccc}(S,\gamma,\gamma'')^\text{op}\to\text{Vect}.
\end{equation}
To define such a $\tilde{Z}_3(S)(\gamma;\gamma',\gamma'')$, it suffices to define a 1-functor:

\begin{equation}
    \raido^{S}_{\gamma;\gamma',\gamma''}(\_,\_,\_):\text{ccc}(S,\gamma,\gamma')\times\text{ccc}(L'\times[0,1],\gamma',\gamma'')\times\text{ccc}(S,\gamma,\gamma'')^\text{op}\to\text{Vect}.
\end{equation}
then extend it to more general inputs by taking 1-coends on the first two factors. In fact, we can use the exact same ideas as in the construction of the $\dagaz$ representations. The representation $\raido^{S}_{\gamma;\gamma',\gamma''}(\_,\_,\_)$ will assign to BCs:
\begin{equation}
    B_1\in\mathcal{B}(S,\gamma,\gamma'),\ B_2\in\mathcal{B}(L'\times[0,1],\gamma',\gamma''),\ B\in\mathcal{B}(S,\gamma,\gamma'')
\end{equation}
the vector space:
\begin{equation}
    \raido^{S}_{\gamma;\gamma',\gamma''}(B_1,B_2,B_3)\coloneqq\mathcal{H}(S\times[0,1],B_3,B_1\bowtie B_2)
\end{equation}
where $S\times[0,1]$ is treated as a (pinched or unpinched) 3-cobordism between the combinatorial surfaces $S,\ S\bowtie(L'\times[0,1])$ (which are canonically diffeomorphic but carry different combinatorial structures). Similarly, the linear action of states that interpolate between BCs is defined on the corresponding $\raido^{S}_{\gamma;\gamma',\gamma''}(\_,\_,\_)$ spaces just as in the $\dagaz$ case\footnote{That is, a trio of states $|\psi_1\rangle,|\psi_2\rangle,|\psi_3\rangle$ which interpolate between BCs $|\psi_i\rangle:B_i\to B_i'$ act by the gluing map $\text{glue}(\_,|\psi_1\rangle\overline\bowtie|\psi_2\rangle\overline\bowtie\langle\psi_3|)$ as in the $\dagaz$ construction, and this linear map indeed has domain $\raido^{S}_{\gamma;\gamma',\gamma''}(B_1,B_2,B'_3)$ and range $\raido^{S}_{\gamma;\gamma',\gamma''}(B'_1,B'_2,B_3)$.} and satisfy the same functoriality properties - the exact same arguments from \ref{dagaz} translate directly to the present case since we didn't use the specific topology of the three stitched surfaces when working with the $\dagaz$ representations. This shows that $\raido^{S}_{\gamma;\gamma',\gamma''}(\_,\_,\_)$ is indeed a 1-functor. Note that this construction would have worked for any three 2-cobordisms $S_1,S_2,S_3$ carrying seam data appropriate for stitching them cyclically to form the boundary of a cylinder\footnote{Requiring of course an identification $S_1\bowtie S_2\cong S_3$ for the bulk filling to be a "clylinder".}, so we can similarly define 1-functors:
\begin{equation}
    \raido^{S_1,S_2,S_3}_{\gamma,\gamma',\gamma''}(\_,\_,\_):\text{ccc}(S_1,\gamma,\gamma')\times\text{ccc}(S_2,\gamma',\gamma'')\times\text{ccc}(S_3,\gamma,\gamma'')^\text{op}\to\text{Vect}.
\end{equation}
In this notation, $\raido^{S}_{\gamma;\gamma',\gamma''}=\raido^{S,L'\times[0,1],S}_{\gamma,\gamma',\gamma''}$ and $\dagaz=\raido^{L\times[0,1],L\times[0,1],L\times[0,1]}$. Returning to our original context, we can then canonically (cocontinuously) extend the domain to the representation 1-categories by using 1-coends as usual:
\begin{equation}\label{Z_3(S)ext}
    Z_3(S)(\gamma;\gamma',\gamma'')(R_1,R_2,B_3)=\int^{B_1:\gamma\to\gamma',\ B_2:\gamma'\to\gamma''} R_1(B_1)\otimes R_2(B_2)\otimes \raido^{S}_{\gamma;\gamma',\gamma''}(B_1,B_2,B_3)
\end{equation}
which indeed depends functorially on $R_1,R_2,B_3$, hence can also be interpreted as a 1-functor:

\begin{equation}
    Z_3(S)(\gamma;\gamma',\gamma''):\mathcal{R}\text{ccc}(S,\gamma,\gamma')\times\mathcal{R}\text{ccc}(L'\times[0,1],\gamma',\gamma'')\to\mathcal{R}\text{ccc}(S,\gamma,\gamma'')
\end{equation}
by taking a pair of representations $R_1,R_2$ to the representation $Z_3(S)(\gamma;\gamma',\gamma'')(R_1,R_2,\_)$.

Similarly, given a pair of seam data $\gamma,\gamma''\in\mathcal{S}(L)$, we can fix a seam datum $\gamma'\in\mathcal{S}(L')$ and define a (functorial) $Z_3(S)(\gamma'',\gamma')\to Z_3(S)(\gamma,\gamma')$ action of $(\text{ccc}(L)^\text{op})^{1,2}_{\gamma,\gamma''}$ using $\raido^S_{\gamma,\gamma'';\gamma'}\coloneqq\raido^{S,L'\times[0,1],S}_{\gamma,\gamma'',\gamma'}$:

\begin{equation}
    Z_3(S)(\gamma,\gamma'';\gamma')(R_1,R_2)(\_)\coloneqq\int^{B_1:\gamma\to\gamma'',\ B_2:\gamma''\to\gamma'}R_1(\_)\otimes R_2(\_)\otimes\raido^S_{\gamma,\gamma'';\gamma'}(B_1,B_2,\_).
\end{equation}
Transporting the argument for the associativity of $\dagaz$ (which was essentially just the 1-coend formula from the 2-functorial part) to this more general $\raido$ setting, we get two important properties: the two (functorial) actions described above (the one associated to pairs of seams on $L'$ and the one with pairs of seams on $L$) strictly commute, and both $Z_3(S)(\gamma;\_,\_)$ and $Z_3(S)(\_,\_;\gamma)$ are strictly compositional for fixed $\gamma$, where the latter property means for $Z_3(S)(\_;\_,\gamma)$ (and similarly for $Z_3(S)(\gamma,\_;\_)$): 

\begin{equation}
   Z_3(S)(\gamma;\gamma',\gamma''')(R,R_1\bowtie R_2) = Z_3(S)(\gamma;\gamma'',\gamma''')(\left[Z_3(S)(\gamma;\gamma',\gamma'')(R,R_1)(\_)\right],R_2)
\end{equation}
which when regarding $Z_3(S)(\gamma;\gamma'',\gamma''')(?,R_2),\ Z_3(S)(\gamma;\gamma',\gamma'')(\_,R_1)$ as 1-functors between representation categories\footnote{Taking a representation $?$,\ $\_$ as inputs and outputing the representation $Z_3(S)(\gamma;\gamma'',\gamma''')(?,R_2),\ Z_3(S)(\gamma;\gamma',\gamma'')(\_,R_1)$ (respectively).} (1-morphisms in 2Vect) can be rewritten as:

\begin{equation}
     Z_3(S)(\gamma;\gamma',\gamma''')(\_,R_1\bowtie R_2)=Z_3(S)(\gamma;\gamma'',\gamma''')(?,R_2)\circ Z_3(S)(\gamma;\gamma',\gamma'')(\_,R_1),
\end{equation}
appealing to the name "strict compositionality".

Finally, to define a 2-representation $Z_3(S)$ of $\text{ccc}(L)^\text{op}_\text{red}\times\text{ccc}(L)_\text{red}$, we should treat preservation of units. Since $\text{ccc}(L),\text{ccc}(L')$ are not strictly unital and 2Vect is strictly unital, we just need to define a collection of natural isomorphisms of 1-functors $\eta^{\gamma;\gamma',\gamma'}:Z_3(\gamma;\gamma',\gamma')(\_,R_{1_{\gamma'}})\to\text{id}_{Z_3(\gamma,\gamma')}(\_)$ that can be replaced by unitors when possible (we shall write this condition down explicitly in a moment), and likewise for $\text{ccc}(L)_\text{red}$. It suffices to define the components $\eta^{\gamma;\gamma',\gamma'}_{R_B}$ of $\eta^{\gamma;\gamma',\gamma'}$ on representables $R_B$, and such components should be natural isomorphisms of representations $\eta^{\gamma;\gamma',\gamma'}_{R_B}:\raido^{S}_{\gamma,\gamma',\gamma'}(B,1_{\gamma'},\_)\to R_B(\_)$. We define these $\eta^{\gamma;\gamma',\gamma'}_{R_B}$s very similarly to the unitors of $\text{ccc}(L')$: for a given $B'\in\mathcal{B}(S,\gamma,\gamma')$, to define the map:
\begin{equation}
    (\eta^{\gamma;\gamma',\gamma'}_{R_B})_{B'}:Z_3(\gamma;\gamma',\gamma')(R_B,R_{1_{\gamma'}})(B')=\raido^{S}_{\gamma,\gamma',\gamma'}(B,1_{\gamma'},B')\to R_B(B')
\end{equation}
we denote by $F\bowtie 1_\mathfrak{f'},F$ the representative boundary foams of $B\bowtie 1_{\gamma'}, B'$ (respectively) whose underlying string nets are $f_S\bowtie 1_\mathfrak{F'},f_S$\footnote{$f_S$ is an arbitrary string net respecting the combinatorial structure of $S$ while $\mathfrak{F'}$ is the chosen representative of $L'$'s combinatorial structure that we used in the construction of $\text{ccc}(L')_\text{red}$.} (respectively), then we consider the isotopy that shrinks the straight lines of $1_\mathfrak{f'}$ onto the corresponding $\mathfrak{f'}$ bights on the $L'\times\{1\}$ seam of $S\bowtie L'\times[0,1]$. The "trail" left by this isotopy as time progresses can be reinterpreted as a membrane-net $\psi:F\bowtie1_\mathfrak{f'}\to F$ on the (pinched or unpinched) 3-cobordism between combinatorial surfaces $S\times[0,1]:S\to S\bowtie (L'\times[0,1])$, and using the equivalence between the membrane-net description and the combinatorial description we can pull this back to a state $|\psi\rangle:B'\to B\bowtie 1_{\gamma'}$, finally defining the $(\eta^{\gamma;\gamma',\gamma'}_{R_B})_{B'}:\raido^{S}_{\gamma,\gamma',\gamma'}(B,1_{\gamma'},B')\to R_B(B')$ map to be $(\eta^{\gamma;\gamma',\gamma'}_{R_B})_{B'}(\_)\coloneqq\text{glue}(\_,|\psi\rangle)$.

Now that we have defined $\eta^{\gamma;\gamma',\gamma'}$, there are two identities that it has to satisfy - one for the right unitors $\rho_\_$ of $\text{ccc}(L')_\text{red}$ and one for the left unitors $\lambda_\_$ of $\text{ccc}(L')_\text{red}$. Beginning with the former, given a seam datum $\gamma$ and a BC $B\in\mathcal{B}(L'\times[0,1],\gamma',\gamma'')$, we should demand that the following two natural transformations of 1-functors agree\footnote{Though we write their domains differently, strict compositionality of $Z_3(S)(\gamma;\gamma',\gamma'')$ implies that they are equal.}:

\begin{equation}
    Z_3(S)(\gamma;\gamma',\gamma'')(\_,R_{1_{\gamma'}}\bowtie R_B)\xRightarrow{Z_3(S)(\gamma;\gamma',\gamma'')(\_,R_{\rho_B})}Z_3(S)(\gamma;\gamma',\gamma'')(\_,R_B)
\end{equation}

\begin{equation}
    Z_3(S)(\gamma;\gamma',\gamma'')(?,R_B)\circ Z_3(S)(\gamma;\gamma',\gamma')(\_,R_{1_{\gamma'}})\xRightarrow[]{\text{id}_{Z_3(S)(\gamma;\gamma',\gamma')(\_,R_B)}\circ\ \eta^{\gamma;\gamma',\gamma'}}Z_3(S)(\gamma;\gamma',\gamma'')(\_,R_B).
\end{equation}
For the left unitor identity, we should demand that the following natural transformations of 1-functors agree:

\begin{equation}
    Z_3(S)(\gamma;\gamma',\gamma'')(\_,R_B\bowtie R_{1_{\gamma'}})\xRightarrow{Z_3(S)(\gamma;\gamma',\gamma'')(\_,R_{\lambda_B})}Z_3(S)(\gamma;\gamma',\gamma'')(\_,R_B)
\end{equation}

\begin{equation}
    Z_3(S)(\gamma;\gamma'',\gamma'')(?,R_{1_{\gamma'}})\circ Z_3(S)(\gamma;\gamma',\gamma'')(\_,R_B)\xRightarrow[]{\eta^{\gamma;\gamma',\gamma'}\circ\ \text{id}_{Z_3(S)(\gamma;\gamma',\gamma'')(\_,R_B)}}Z_3(S)(\gamma;\gamma',\gamma'')(\_,R_B).
\end{equation}
Both identities follow immediately from the membrane-net description of $\eta,\rho,\lambda$, and it should not be surprising - the unitors of $\text{ccc}(L'))_\text{red}$ were also defined in the membrane-net description, and in that description they were defined using the same "shrinking straight lines with an isotopy then interpreting it as a membrane-net" trick. We can also define $\eta^{\gamma,\gamma;\gamma'}$ natural isomorphisms for the $\text{ccc}(L)^\text{op}_\text{red}$ action in exactly the same way, and they obey analogous identities due the same arguments. Thus, $Z_3(S)$ defines a genuine (weakly unital) 2-functor:

\begin{equation}
    Z_3(S):\text{ccc}(L)^\text{op}_\text{red}\times\text{ccc}(L')_\text{red}\to \text{2Vect}
\end{equation}
or in other words a 2-functor $Z_3(S):\text{ccc}(L')_\text{red}\to\mathcal{R}\text{ccc}(L)_\text{red}$.

Finally, recall that our goal was to define the more general notion of a 2-functor $Z_3(S):\mathcal{R}\text{ccc}(L')_\text{red}\to\mathcal{R}\text{ccc}(L)_\text{red}$. To extend our definition to an input consisting of a general 2-representation $R'\in\mathcal{R}\text{ccc}(L')^0_\text{red}$, we use the unique (cocontinuous) extension given by the \emph{2-coend}\footnote{A natural (yet nontrivial categorification of the 1-coend, see the appendix for an explicit description and general introduction.}:

\begin{equation}
    Z_3(S)(\gamma,R')=\int^{\gamma'}R'(\gamma')\boxtimes Z_3(S)(\gamma,\gamma')
\end{equation}
which indeed depends 2-functorially on $\gamma,R'$ and reduces to $Z_3(S)(\gamma,\gamma')$ when $R'$ is a representable 2-functor $\ R'_\gamma\coloneqq\text{Hom}(\_\gamma')$ by the 2-co-Yoneda lemma:

\begin{equation}
    Z_3(S)(\gamma,R_{\gamma'})=\int^{\gamma''}R_{\gamma'}(\gamma'')\boxtimes Z_3(S)(\gamma,\gamma'')=Z_3(S)(\gamma,\gamma').
\end{equation}

\subsubsection{The 2-functors $Z_3(S)$ - membrane-net description}\label{2funcs in the mem setting}
Let $S:L'\to L$ be a 2-cobordism. In the membrane-net description, the 3-functor $Z_3$ should assign to it a linear 2-functor $Z_3(S):Z_3(L')\to Z_3(L)$ where now $Z_3(L'),Z_3(L)$ are representation 2-categories of the surface skein categories, so we should specify a linear 2-functor:

\begin{equation}
    Z_3(S):\mathcal{R}\text{sss}(L')\to\mathcal{R}\text{sss}(L)
\end{equation}
or equivalently a linear 2-functor:

\begin{equation}
    Z_3(S):\mathcal{R}\text{sss}(L')\times \text{sss}(L)^\text{op}\to\text{2Vect}.
\end{equation}
As before, it suffices to specify a 2-representation:

\begin{equation}
    Z_3(S):\text{sss}(L')\times \text{sss}(L)^\text{op}\to\text{2Vect}.
\end{equation}
which then extends uniquely to a (cocontinuous) 2-functor receiving general $\text{sss}(L')$ 2-representations as input by taking 2-coends. To define the 2-representation, we will use a piece of data that we mentioned during the formalization of bordism categories (see \ref{sec:cats}) but largely ignored until now: the choice of collars. Recall that a 2-cobordism $S$ should come with a choice of neighborhoods of its boundaries together with a choice of a diffeomorphism out of those neighborhoods identifying them with $L\times[0,1),\ L'\times[0,1)$. We may replace these by closed neighborhoods diffeomorphic to $L\times[0,1],\ L'\times[0,1]$, and will refer to the latter notion as the chosen collars. The space of possible collar choices is contractible, so this doesn't add any invariant data and we could quotient out the collar choices in a well defined way if we wanted to.

We will now describe the 2-representation of $\text{sss}(L')\times \text{sss}(L)^\text{op}$. To a pair of seam foams $\mathfrak{f'}\in\mathcal{S}(L'),\ \mathfrak{f}\in\mathcal{S}(L)$ we assign the linear 1-category $Z_3(S)(\mathfrak{f,f'})\coloneqq\mathcal{R}\text{sss}(S,\mathfrak{f,f'})$. Now fix $\mathfrak{f}$. We should define a functorial action of $\text{sss}(L')$ on the collection of linear 1-categories $Z_3(S)(\mathfrak{f,\_})$. Let $\mathfrak{f',f''}\in\mathcal{S}(L')$. We first need to define a linear 1-functor:

\begin{equation}
    Z_3(S)(\mathfrak{f;f',f''}):\text{sss}(L')^{1,2}_{\mathfrak{f',f''}}\to \text{Func}(Z_3(S)(\mathfrak{f,f'}),Z_3(S)(\mathfrak{f,f''})).
\end{equation}
or equivalently a 1-functor:

\begin{equation}
    Z_3(S)(\mathfrak{f;f',f''}):Z_3(S)(\mathfrak{f,f'})\times\text{sss}(L')^{1,2}_{\mathfrak{f',f''}}\to Z_3(S)(\mathfrak{f,f''}).
\end{equation}
It suffices to define a linear 1-functor:
\begin{equation}
    Z_3(S)(\mathfrak{f;f',f''}):\text{sss}(S,\mathfrak{f,f'})\times\text{sss}(L')^{1,2}_{\mathfrak{f',f''}}\to\text{sss}(S,\mathfrak{f,f''})
\end{equation}
since any 1-functor lifts uniquely (cocontinuously) to the representation categories in a well defined manner. Given a pair of boundary foams:
\begin{equation}
    F\in\mathcal{B}^\text{mem}(S,\mathfrak{f,f'}),\quad F'\in\mathcal{B}^\text{mem}(L'\times[0,1],\mathfrak{f',f''})
\end{equation}
we define:

\begin{equation}
    Z_3(S)(\mathfrak{f;f',f''})(F,F')\in\text{sss}(S,\mathfrak{f,f''})^0=\mathcal{B}^\text{mem}(S,\mathfrak{f,f''})
\end{equation}
by stitching the two boundary foams into $F\bowtie F'\in\mathcal{B}^\text{mem}(S\bowtie( L'\times[0,1]),\mathfrak{f,f''})$, then identifying it with a boundary foam on $S$ by viewing the stitching as an elongation of $S$'s collar from $L'\times[0,1]\to L'\times[0,2]$ and rescaling the latter $ L'\times[0,2]$ into $ L'\times[0,1]$ (essentially absorbing $F'$ into the collar), see the visualization below. Given a pair of states:

\begin{equation}
    |\psi\rangle\in\mathcal{H}^\text{mem}(S\times[0,1],F_1,F_2),\quad |\psi'\rangle\in\mathcal{H}^\text{mem}(L'\times[0,1]^2,F_1',F_2')
\end{equation}
we define the state:

\begin{equation}
\begin{split}
    Z_3(S)(\mathfrak{f;f',f''})(|\psi\rangle,|\psi'\rangle)\in\text{sss}(S,\mathfrak{f,f''})^1_{Z_3(S)(\mathfrak{f;f',f''})(F_1,F'_1),\ Z_3(S)(\mathfrak{f;f',f''})(F_2,F'_2)} \\ 
    =\mathcal{H}^\text{mem}(S\times[0,1],Z_3(S)(\mathfrak{f;f',f''})(F_1,F'_1),Z_3(S)(\mathfrak{f;f',f''})(F_2,F'_2))
\end{split}
\end{equation}
by stitching $|\psi\rangle\bowtie|\psi'\rangle$ then absorbing into the collar as in the definition of $Z_3(S)(\mathfrak{f;f',f''})$'s action on objects. We shall often denote this collar absorption operation by $\bowtie_\text{col}$, i.e.:

\begin{equation}
    Z_3(S)(\mathfrak{f;f',f''})(F,F')=F\bowtie_\text{col}F',\quad Z_3(S)(\mathfrak{f;f',f''})(|\psi\rangle,|\psi'\rangle)=|\psi\rangle\bowtie_\text{col}|\psi'\rangle.
\end{equation}

As a visual example for the use of $\bowtie_\text{col}$, consider the following boundary foam on the pair of pants 2-cobordism, with the output collars highlighted in sky blue, object wires in teal and 1-morphism vertices in magenta:

\begin{equation}\label{pairofpantsfoam}
    \collarone
\end{equation}
and suppose we wish to compute:

\begin{equation}
    \collarone \bowtie_\text{col} \pairofcyls.
\end{equation}
To do so, we first use the collar choice to identify the restriction of \ref{pairofpantsfoam} to the upper and lower sky blue regions with:
\begin{equation}
    \cylinone,\quad \cylinfour
\end{equation}
respectively, so that we can compute the $\bowtie$ of the resulting cylinders then rescale by 2 as in \ref{cylinscale}:

\begin{equation}
\begin{split}
    \cylinone \bowtie \cylintwo \overset{/2}{=} \cylinthree \\
    \cylinfour \bowtie \cylinfive \overset{/2}{=} \cylinsix.
\end{split}
\end{equation}
Finally, using the collar choice again to return to the original 2-cobordism, we get:

\begin{equation}
    \collarone \bowtie_\text{col} \pairofcyls = \collartwo.
\end{equation}

We can similarly define the $L$ action, which will be a 1-functor:
\begin{equation}
    Z_3(S)(\mathfrak{f,f';f''}):(\text{sss}(L)^\text{op})^{1,2}_{\mathfrak{f',f}}\times\text{sss}(S,\mathfrak{f',f''})\to\text{sss}(S,\mathfrak{f,f''}).
\end{equation}
For these two actions to define a genuine 2-representation we need to show that they commute (which trivially holds strictly since the $L$ and $L'$ collars are disjoint), that there are compositor natural isomorphisms:

\begin{equation}
    Z_3(S)(\mathfrak{f;f',f'''})(\_,(F,F')):Z_3(S)(\mathfrak{f;f'',f'''})(\_,F')\circ Z_3(S)(\mathfrak{f;f',f''})(\_,F)\Rightarrow Z_3(S)(\mathfrak{f;f',f'''})(\_,F\bowtie F')
\end{equation}
and that there are unitor natural transformations:

\begin{equation}
    \eta^{L'}_\mathfrak{f'} :Z_3(S)(\mathfrak{f;f',f'})(\_,1_\mathfrak{f'})\to 1_{Z_3(f,f')}(\_)
\end{equation}
s.t. they obey certain coherence laws. Since the source and target 1-functors of the natural isomorphism $Z_3(S)(\mathfrak{f;f',f'''})(\_,(F,F'))$ send a boundary foam $F''$ to the boundary foams on $S$:

\begin{equation}
    Z_3(S)(\mathfrak{f;f'',f'''})(Z_3(S)(\mathfrak{f;f',f''})(F'',F),F'),\quad Z_3(S)(\mathfrak{f;f',f'''})(F'',F\bowtie F')
\end{equation}
(respectively), and these two boundary foams on $S$ differ by a \emph{progressive collar isotopy}\footnote{Defined as a self diffeomorphism of $S$ that acts trivially outside the collars and on the collars acts by $L\times[0,1]\to L\times(\phi_*[0,1])$ and $L'\times[0,1]\to L'\times(\phi'_*[0,1])$ where $\phi,\phi':[0,1]\hookleftarrow$ are monotone diffeomorphisms of the interval.}, we can define the components of the compositor to be given by the membrane-net $\psi_{F,F',F''}$ corresponding to such an isotopy. Progressive collar isotopies are invertible so the components of the compositor are indeed isormopshisms, and we can slide any membrane-net through these $\psi_{\_,\_,\_}$ (since they are simply deformed identity membrane-nets) so they furnish a natural isomorphism. Further, the group of monotone diffeomorphisms of the interval is contractibe so the group of progressive collar isotopies is also contractible, hence regardless of our specific choices of progressive collar isotopies they must satisfy the coherence laws defining a 2-functor. As for the unitor natural isomorphisms, we simply pick isotopies contracting the straight lines of $1_\mathfrak{f'}$ onto the $L'$ boundary as we did when defining $\text{sss}(L)$, and the unitors satisfy the relevant coherence laws for the same reasons.

\subsubsection{The membrane-net and combinatorial descriptions of $Z_3(S)$ agree}\label{memcombagree2func}
Let $S:L'\to L$ be a 2-cobordism and let $\Delta,\Delta'$ be combinatorial structures on $L,L'$, extended arbitrarily to $\Delta_\text{ext},\Delta'_\text{ext}$ on $L\times[0,1],L'\times[0,1]$ to define $\text{ccc}(L,\Delta_\text{ext}),\ \text{ccc}(L',\Delta'_\text{ext})$. We showed in \ref{2catequiv} how to construct an equivalence $G_{\mathfrak{F},f}:\mathcal{R}\text{ccc}(L,\Delta_\text{ext})_\text{red}\to\mathcal{R}\text{sss}(L)$ by picking a collection of (unlabeled) points $\mathfrak{F}$ on $L$ and an unlabeled string net $f$ on $L\times[0,1]$ that respect $\Delta,\Delta_\text{ext}$ (respectively), and similarly for $L'$. Let $\mathfrak{F},f$ be such a pair on $L$, let $\mathfrak{F'},f'$ be such a pair on $L'$, and let $\Delta_S$ be a combinatorial structure on $S$. Denote by:

\begin{equation}
    Z^\text{comb}_3(S,\Delta_S):\mathcal{R}\text{ccc}(L',\Delta'_\text{ext})_\text{red}\to\mathcal{R}\text{ccc}(L,\Delta_\text{ext})_\text{red}
\end{equation}
the combinatorial description of the 2-functor assigned to $(S,\Delta_\text{ext},\Delta'_\text{ext})$ and denote by $Z^\text{mem}_3(S):\mathcal{R}\text{sss}(L')\to\mathcal{R}\text{sss}(L)$ the membrane-net description of the 2-functor assigned to $S$. We wish to show that there is a pseudonatural equivalence:

\begin{equation}
    G_{\mathfrak{F},f}\circ Z^\text{comb}_3(S,\Delta_S)\cong Z^\text{mem}_3(S)\circ G_{\mathfrak{F'},f'}.
\end{equation}

To achieve this, we first move from the surface skein categories $\text{sss}(L),\ \text{sss}(L'),\ \text{sss}(S)$ to their \emph{progressive versions} $\overline{\text{sss}}(L),\ \overline{\text{sss}}(L'),\ \overline{\text{sss}}(S)$, defined by locally Cauchy completing the former pair and Cauchy completing the third, then moving to progressive isotopy equivalence classes in the former pair and to progressive collar isotopy equivalence classes in the third. This quotient is well defined since groups of progressive (collar) isotopies are contractible, and the $Z^\text{mem}_3(S)$ 2-functors clearly descend nicely to the progressive versions. The main point of moving to the (equivalent) progressive versions is that now everything is strictly associative.

Since we described $Z^\text{comb}_3(S,\Delta_S),\ Z^\text{mem}_3(S)$ explicitly using 2-representations:

\begin{equation}
    Z^\text{comb}_3(S,\Delta_S):\text{ccc}(L,\Delta_\text{ext})^\text{op}_\text{red}\times\text{ccc}(L',\Delta'_\text{ext})_\text{red}\to\text{2Vect}
\end{equation}

\begin{equation}
    Z^\text{mem}_3(S):\text{sss}(L)^\text{op}\times\text{sss}(L')\to\text{2Vect}
\end{equation}
it suffices to construct a (pseudo)\footnote{Also known as a 2-natural equivalence, though that term is often reserved for the setting of strict 2-categories;}natural equivalence of these 2-representations:

\begin{equation}
    K:Z^\text{comb}_3(S,\Delta_S)\to Z^\text{mem}_3(S)\circ (G^\text{op}_{\mathfrak{F},f}\times G_{\mathfrak{F'},f'}).
\end{equation}
In components, we first need to define for every pair of seam data $\gamma,\gamma'$ an equivalence of 1-categories:

\begin{equation}
    K(\gamma,\gamma'):Z^\text{comb}_3(S,\Delta_S)(\gamma,\gamma')\to Z^\text{mem}_3(S)(G_{\mathfrak{F},f}(\gamma), G_{\mathfrak{F'},f'}(\gamma')).
\end{equation}
We can do so by picking some (unlabeled) string net $k$ on $S$ that restricts to $\mathfrak{F,F'}$ on the boundaries of $S$, then defining $K(\gamma,\gamma')$ using exactly the same idea as we used to define $G_{\mathfrak{F},f}$ on the Hom 1-categories $\text{ccc}(L,\Delta_\text{ext})_{\text{red},\gamma,\gamma'}^{1,2}$: the 1-functor $K(\gamma,\gamma')$ takes a BC $B\in\mathcal{B}(S,\Delta_S,\gamma,\gamma')$ to the unique boundary foam $K(\gamma,\gamma')(B)$ with underlying string-net $k$ and labels chosen s.t. $K(\gamma,\gamma')(B)\in\Delta_S(B)$, and takes a state $|\psi\rangle\in\mathcal{H}(S,\Delta_S,B,B')$ to the corresponding membrane-net $|\psi\rangle\in\mathcal{H}^\text{mem}(S,K(\gamma,\gamma')(B),K(\gamma,\gamma')(B'))$ assigned to it by the membrane-net equivalence.

To define a pseudonatural equivalence $K$, we also need to specify its 1-morphism components, meaning we have to define for every $\gamma\in\mathcal{S}(L,\Delta_\text{ext}),\ B\in\mathcal{B}(L'\times[0,1],\Delta_\text{ext},\gamma',\gamma'')$ a natural isomorphism of 1-functors:

\begin{equation}
    K(\gamma,B):K(\gamma,\gamma'')\circ Z_3^\text{comb}(S)(\gamma;\gamma',\gamma'')(B)\Rightarrow Z^\text{mem}_3(S)(G_{\mathfrak{F},f}(\gamma);G_{\mathfrak{F'},f'}(\gamma'),G_{\mathfrak{F'},f'}(\gamma''))(G_{\mathfrak{F'},f'}(B))\circ K(\gamma,\gamma')
\end{equation}
and similarly for the $L$ action. Let $B'\in\mathcal{B}(S,\Delta_S,\gamma,\gamma')$, then to define the $B'$ component $K(\gamma,B)(B')$\footnote{Which should itself be a natural isomorphism of 1-representations, since $K(\gamma,B)$ is a natural isomorphism of 1-functors between categories of 1-representations}, recall that the 1-functor:
\begin{equation}
    Z_3^\text{comb}(S)(\gamma;\gamma',\gamma'')(B):\mathcal{R}\text{ccc}(S,\Delta_S,\gamma,\gamma')\to \mathcal{R}\text{ccc}(S,\Delta_S,\gamma,\gamma'')
\end{equation}
was defined using the $\raido^S_{\gamma;\gamma',\gamma''}(\_,B,\_)$ representations, hence $K(\gamma,B)(B')$ should be a natural isomorphism of 1-representations:

\begin{equation}
\begin{split}
    K(\gamma,B)(B'):K(\gamma,\gamma'')(\raido^{(S,\Delta_S)}_{\gamma,\gamma',\gamma''}(B',B,\_))\to \\ \left(Z^\text{mem}_3(S)(G_{\mathfrak{F},f}(\gamma);G_{\mathfrak{F'},f'}(\gamma'),G_{\mathfrak{F'},f'}(\gamma''))(G_{\mathfrak{F'},f'}(B))\circ K(\gamma,\gamma')\right)(B').
\end{split}
\end{equation}
We will do so by applying $K(\gamma,\gamma'')$ on some natural isomorphism out of $\raido^{S,\Delta_S}_{\gamma;\gamma',\gamma''}(B',B,\_)$, so let us first focus on this 1-representation. When a BC $B''\in\mathcal{B}(S,\Delta_S,\gamma,\gamma'')$ is inserted into $\raido^{S,\Delta_S}_{\gamma;\gamma',\gamma''}(B',B,\_)$, it outputs the vector space:

\begin{equation}
    \raido^{S,\Delta_S}_{\gamma;\gamma',\gamma''}(B',B,B'')=\mathcal{H}(S\times[0,1],B'',B'\bowtie B)
\end{equation}
where $S\times[0,1]$ is regarded here as a 3-cobordism $S\to S\bowtie L'\times[0,1]$. When a state $|\psi\rangle$ is inserted, it acts by pregluing $\text{glue}(|\psi\rangle,\_)$. We can identify $\raido^{S,\Delta_S}_{\gamma;\gamma',\gamma''}(B',B,B'')$ with its membrane-net description using $K,G_{_{\mathfrak{F'},f'}}$:

\begin{equation}
    \mathcal{H}^\text{mem}(S\times[0,1],K(\gamma,\gamma'')(B''),K(\gamma,\gamma')(B')\bowtie G_{_{\mathfrak{F'},f'}}(B))
\end{equation}

so that a state $|\psi\rangle$ with target boundary $B''$ will now act by pregluing the corresponding membrane-net $\text{glue}(K(\gamma,\gamma'')(|\psi\rangle),\_)$. With this description we will now define a natural isomorphism of 1-representations:

\begin{equation}
    \tilde{K}(\gamma,B)(B'):\raido^{S,\Delta_S}_{\gamma;\gamma',\gamma''}(B',B,\_)\to\text{Hom}_{\text{sss}(S,\gamma,\gamma'')}(K(\gamma,\gamma'')(\_),K(\gamma,\gamma')(B')\bowtie_\text{col} G_{\mathfrak{F}',f'}(\gamma',\gamma'')(B))
\end{equation}
where the target 1-representation takes a BC $B''$ to (as suggested by the notation):

\begin{equation}
    \text{Hom}_{\text{sss}(S,\gamma,\gamma'')}(K(\gamma,\gamma'')(B''),K(\gamma,\gamma')(B')\bowtie_\text{col} G_{\mathfrak{F}',f'}(B))=\mathcal{H}^\text{mem}(K(\gamma,\gamma'')(B''),K(\gamma,\gamma')(B')\bowtie_\text{col} G_{\mathfrak{F}',f'}(B))
\end{equation}

and a state $|\psi\rangle$ with target $B''$ to (as suggested by the notation) the pregluing $\text{glue}(K(\gamma,\gamma'')(|\psi\rangle),\_)$. In other words, the only difference is that we collar-absorbed the $G_{\mathfrak{F}',f'}(B)$-carrying $L'\times[0,1]$ in the target of $S\times[0,1]$. Thus, we can define $\tilde{K}(\gamma,B)(B')$'s component maps as the postgluing $\text{glue}(\_,\phi_{B',B})$, where $\phi_{B',B}$ is the membrane net on $S\times[0,1]$ (regarded as a 3-cobordism $S\bowtie (L\times[0,1])\to S$) corresponding to the isotopy that performs the collar absorption of $B$ into $S$, meaning $\phi_{B',B}\cap (S\times\{t\})$ is the $t$th frame of this isotopy. It is somewhat trivial that $\tilde{K}(\gamma,B)(B')$ is a natural isomorphism isomorphism (since the action of 1-morpshisms on its source and target is by pregluing while it simply postglues a membrane-net), but in fact something stronger holds: it is also natural in $B,B'$, since we can slide any membrane-net $\psi:B'_1\to B'_2$ through $\phi_{B'_i,B}$ (as $\phi_{B'_i,B}$ is just a deformed identity membrane-net) and similarly for $B$.

Now, let us define $K(\gamma,B)(B')$. First, notice that its source $K(\gamma,\gamma'')(\raido^{(S,\Delta_S)}_{\gamma;\gamma',\gamma''}(B',B,\_))$ is an insertion of a 1-representation (namely $\raido^{S,\Delta_S}_{\gamma;\gamma',\gamma''}(B',B,B'')$) into $K(\gamma,\gamma'')$, which by definition is the 1-representation given by the 1-coend:

\begin{equation}
    \mathcal{B}^\text{mem}(S,G_{\mathfrak{F},f}(\gamma),G_{\mathfrak{F}',f'}(\gamma''))\ni F\xmapsto{K(\gamma,\gamma'')(\raido^{(S,\Delta_S)}_{\gamma;\gamma',\gamma''}(B',B,\_))}\int^{B''}R_{K(\gamma,\gamma'')(B'')}(F)\otimes \raido^{S,\Delta_S}_{\gamma;\gamma',\gamma''}(B',B,B'').
\end{equation}
Next, notice that if we apply $K(\gamma,\gamma'')$ on $\tilde{K}(\gamma,B)(B')$, we get a 1-morphism:

\begin{equation}
\begin{split}
    K(\gamma,\gamma'')(\tilde{K}(\gamma,B)(B')):\int^{B''}R_{K(\gamma,\gamma'')(B'')}\otimes \raido^{S,\Delta_S}_{\gamma;\gamma',\gamma''}(B',B,B'')\to \\ \int^{B''}R_{K(\gamma,\gamma'')(B'')}\otimes \text{Hom}_{\text{sss}(S,\gamma,\gamma'')}(K(\gamma,\gamma'')(B''),K(\gamma,\gamma')(B')\bowtie_\text{col} G_{\mathfrak{F}',f'}(\gamma',\gamma'')(B))\cong \\ R_{K(\gamma,\gamma')(B')\bowtie_\text{col} G_{\mathfrak{F}',f'}(\gamma',\gamma'')(B)} =Z^\text{mem}_3(S)(G_{\mathfrak{F},f}(\gamma);G_{\mathfrak{F'},f'}(\gamma'),G_{\mathfrak{F'},f'}(\gamma''))(G_{\mathfrak{F'},f'}(B))\circ K(\gamma,\gamma')
\end{split}
\end{equation}
where the above canonical isomorphism (denoted $\cong$) is an elementary statement in the calculus of left Kan extensions\footnote{Explicitly, we are using the fact that for 1-functors $F:C\to D,\ G:D\to \text{Vect}$ (i.e. $G\in \mathcal{R}\left(D^\text{op}\right)^0$), the left Kan extension $G\mapsto\text{Lan}_F(G\circ F)=\int^c G(F(c))\otimes\text{Hom}(F(c),\_))$ is the left adjoint to $F^*:\mathcal{R}\left(D^\text{op}\right)\to\mathcal{R}\left(C^\text{op}\right)$ (where the latter is the pullback $F^*(G)\coloneqq G\circ F$), so that if $F$ is an equivalence so is $G\mapsto\text{Lan}_F(G\circ F)$ and we can naturally identify $G$ with $\text{Lan}_F(G\circ F)$.}, and the equality is simply an insertion into the definition of $Z_3^\text{mem}(S)$. Thus, we may set $K(\gamma,B)(B')=K(\gamma,\gamma'')(\tilde{K}(\gamma,B)(B'))$, which by our previous remark on $\tilde{K}(\gamma,B)(B')$ is indeed natural in $B,B'$. The only conditions left to verify are the associativity property of (pseudo)natural transformations (which follows automatically from our progressive quotient) and the unitality property (which is easily verified following computations almost identical to the ones we used to prove the unitality of the structures presented so far), so $K$ indeed defines a pseudonatural equivalence.

This shows in particular that the combinatorial structure $\Delta_S$ used for defining $Z_3^\text{comb}(S,\Delta_S)$ is merely a way to get an explicit and manifestly finite presentation for the 2-functor $Z_3(S)$, and only affects the resulting 2-functor up to equivalence. Different choices of $\Delta_S$ will also be related \emph{canonically} through the construction of \ref{Z_3(M) combinatorial}: applying $Z_3$ on the 3-cobordism $S\times[0,1]$ with combinatorial boundaries $\left(S\times\{0\},\Delta_S\right),\ \left(S\times\{1\},\Delta_S'\right)$ yields an invertible pseudonatural transformation $Z_3^\text{comb}(S,\Delta_S)\xRightarrow{\cong}Z_3^\text{comb}(S,\Delta'_S)$.

\subsubsection{Composition of 2-functors = stitching of surfaces}\label{2-coend formula}
\emph{\color{BlueGreen}Remark: we will make multiple implicit uses of Thom transversality in this proof to bring things into general position and to make certain functions and paths of functions appropriate for applying (stratified) Morse and Cerf theory. In particular, we will always assume "Morse function" means "Morse function with critical points of distinct values". i.e. $f(p)\neq f(p')$ for all $p\neq p'\in M$ at which the Morse function $f:M\to\mathbb{R}$ is critical.}
\paragraph{The goal}

Let $L\xrightarrow{S}L'\xrightarrow{S'}L''$ be a pair of composable 2-cobordisms. We can obtain a 2-functor $Z_3(L)\to Z_3(L'')$ in two different ways: either composing the 2-functors $Z_3(S)$ and $Z_3(S')$, or applying the 2-functor $Z_3(S\bowtie S')$. 3-functoriality requires these two to either coincide identically or up to an invertible pseudonatural equivalence, which (in the membrane-net description) reduces to showing that for every fixed pair of seam foams $\mathfrak{f}\in\mathcal{S^\text{mem}}(L),\ \mathfrak{f''}\in\mathcal{S}^\text{mem}(L'')$, the linear 1-category $Z_3(S\bowtie S')(\mathfrak{f},\mathfrak{f''})$ is equivalent to the 2-coend:

\begin{equation}\label{Another coend}
    Z_3(S\bowtie S')(\mathfrak{f},\mathfrak{f''})\cong\int^{\mathfrak{f}'\in\mathcal{S}^\text{mem}(L')} Z_3(S)(\mathfrak{f},\mathfrak{f}')\boxtimes Z_3(S')(\mathfrak{f}',\mathfrak{f}'').
\end{equation}
In the combinatorial setting (where we choose combinatorial structures on $S,L$), the analogous statement to prove would be that for every fixed pair of seam data $\gamma\in\mathcal{S}(L),\ \gamma''\in\mathcal{S}(L'')$, the linear 1-category $Z_3(S\bowtie S')(\gamma,\gamma'')$ is equivalent to the 2-coend:

\begin{equation}
    Z_3(S\bowtie S')(\gamma,\gamma'')\cong\int^{\gamma'\in\mathcal{S}(L')} Z_3(S)(\gamma,\gamma')\boxtimes Z_3(S')(\gamma',\gamma'').
\end{equation}
\paragraph{An explicit decomposition}

Let us prove this 2-coend formula in the membrane-net setting, which implies it for the combinatorial version by using the equivalence of the 2-functors assigned to surfaces in the two pictures. We shall denote the 2-coend on the right of \ref{Another coend} by $Z(S,S')_\mathfrak{f,f''}$ (or $Z(S,S')_{\gamma,\gamma''}$ in the combinatorial case) and similarly denote by $\text{sss}(S,S',\mathfrak{f,f''})$ the 2-coend:
\begin{equation}
    \text{sss}(S,S',\mathfrak{f,f''})\coloneqq\int^\mathfrak{f'}\text{sss}(S,\mathfrak{f,f'})\boxtimes\text{sss}(S',\mathfrak{f',f''}).
\end{equation}
where the action of $\text{sss}(L')$ on the 1-categories on the right is the one inherited from the representation categories $Z_3(S),Z_3(S')$ (i.e. absorbing cylinders into the $L'$ collars). We will use the explicit generators-and-relations construction of 2-coends (see the appendix) for concreteness, and note that freely cocompleting (i.e. moving to the representation 1-category) a 2-coend is equivalent to freely cocompleting the outputs of the 2-(pro)functor that gave rise to the 2-coend and then taking a 2-coend, so:

\begin{equation}
    \mathcal{R}\text{sss}(S,S',\mathfrak{f,f''})\cong Z(S,S')_\mathfrak{f,f''}\footnotemark.
\end{equation}\footnotetext{The explicit construction of this canonical equivalence is nontrivial and we shall expand on it in \ref{integrating representation categories}. A more abstract way to see this equivalence is that the 2-functor $\mathcal{R}:\text{LinCat}\to2\text{Vect}$ (which takes a linear category to its representation category and Kan extends functors along the Yoneda embedding) is left biadjoint to the forgetful 2-functor $\text{Forg}:2\text{Vect}\to\text{LinCat}$ that forgets cocompleteness and cocontinuity (in other words there's a pseudonatural equivalence $\text{Hom}_{\text{coco}}(\mathcal{R}(\_),\_)\cong\text{Hom}(\_,\text{Forg}(\_))$ which is a restatement of the equivalence mentioned in \ref{HigherKan}), hence preserves bicolimits and in particular 2-coends.}

It thus suffices to show that $\text{sss}(S,S',\mathfrak{f,f''})\cong \text{sss}(S\bowtie S',\mathfrak{f,f''})$. Fix then a pair of seam foams $\mathfrak{f}\in\mathcal{S^\text{mem}}(L),\ \mathfrak{f''}\in\mathcal{S}^\text{mem}(L'')$. We should construct a linear 1-functor:

\begin{equation}
    E:\text{sss}(S\bowtie S',\mathfrak{f,f''})\to \text{sss}(S,S',\mathfrak{f,f''})
\end{equation}
that is essentially surjective (surjective on equivalence classes of objects) and fully faithful (bijective on Hom spaces). First, notice that (as mentioned before) every boundary foam in $\mathcal{B}^\text{mem}(S\bowtie S',\mathfrak{f,f''})$ is (isomorphic to one) of the form $F\bowtie F'$ for some $F\in\mathcal{B}^\text{mem}(S,\mathfrak{f,f'}),\ F'\in\mathcal{B}^\text{mem}(S',\mathfrak{f',f''})$ and $\mathfrak{f'}\in\mathcal{S}^\text{mem}(L')$, so we can simply define $E$ on $\text{sss}(S,S',\mathfrak{f,f''})^0=\text{sss}(S,\mathfrak{f,f'})^0\times\text{sss}(S',\mathfrak{f',f''})^0$ to be given by $E(F,F')=F\bowtie F'$.

\begin{figure}[H]
        \includegraphics[width=1\textwidth]{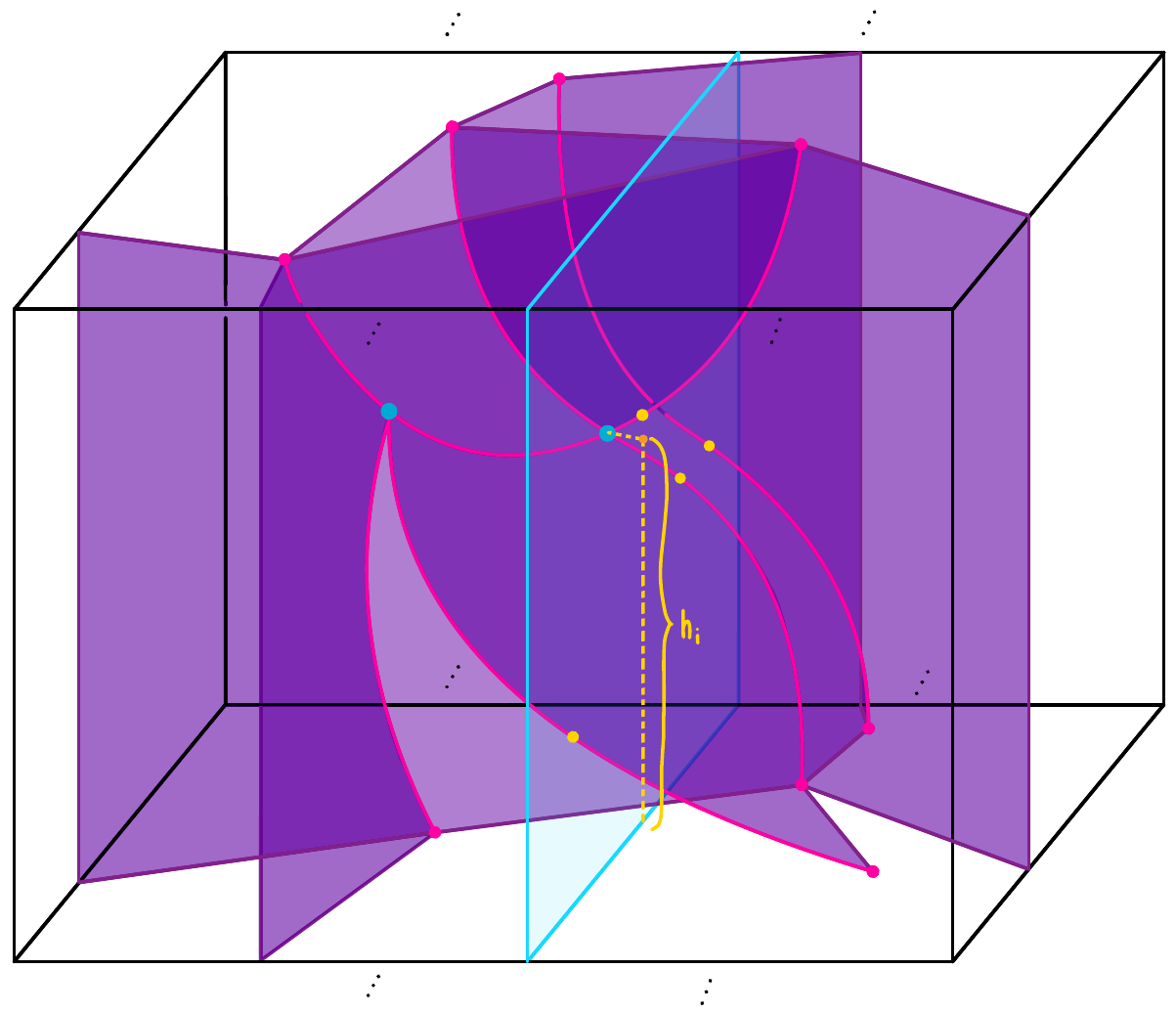}
        \centering{}\caption{A membrane-net in general position in $(S\bowtie S')\times[0,1]$. In the figure we only show the membrane-net's intersection with a region of the form $c\times[-\frac{1}{2},\frac{1}{2}]\times[0,1]$ for some arc $c\subseteq S\cap S'$, where the $[-\frac{1}{2},\frac{1}{2}]$ factor represents a thickening of $c$ using half the collar of $S$ and half the collar of $S'$. The seam sheet $c\times\{0\}\times[0,1]$ is highlighted in blue, with the short edge of the box in the figure aligned with the direction of $c$, the horizontal direction in the figure being the direction of 1-morphism composition (i.e. the $[-\frac{1}{2},\frac{1}{2}]$ factor, along which we can apply $\overline\bowtie$) and the vertical direction being the direction of 2-morphism composition (i.e. the $[0,1]$ factor, along which we can apply $\overline\circ$). The object sheets are shown in purple, the 1-morphism wires in magenta and the 2-morphism vertices in teal. The intersection points of 1-morphism wires with the cyan seam sheet are marked in yellow (a total of 4 in the figure), all of which are at different heights (values of the $[0,1]$ coordinate). We can also compute the heights $h_i$ of the 2-morphism vertices as shown for a particular example in the figure, and indeed these heights are distinct and none of them shares its height with any of the yellow intersection points.}\label{generic membrane}
\end{figure}

As for the definition of $E$ on 1-morphisms, note that every foam $\Psi$ on $(S\bowtie S')\times[0,1]$ can be perturbed by a small isotopy s.t. it satisfies the following "general position" properties (see figure \ref{generic membrane}):
\begin{enumerate}
    \item The 1-morphism wires of $\Psi$ intersects the connecting seam sheet $L'\times[0,1]$ at finitely many points $p_1,\dots,p_n$ (ordered by their second coordinate, referred to as \emph{height} from here on).
    \item No 2-morphism vertex of $\Psi$ nor intersection point $p_i$ shares the same height as another 2-morphism vertex/intersection point.
    \item Object sheets and 1-morphism lines of $\Psi$ intersect the constant height slices $(S\bowtie S')\times\{t\}$ transversally everywhere except at finitely many values of $h\in(0,1)$, and no 2-morphism vertex of $\Psi$ nor intersection point $p_i$ lies in those constant height slices.
\end{enumerate}

\begin{figure}[H]
        \includegraphics[width=0.75\textwidth]{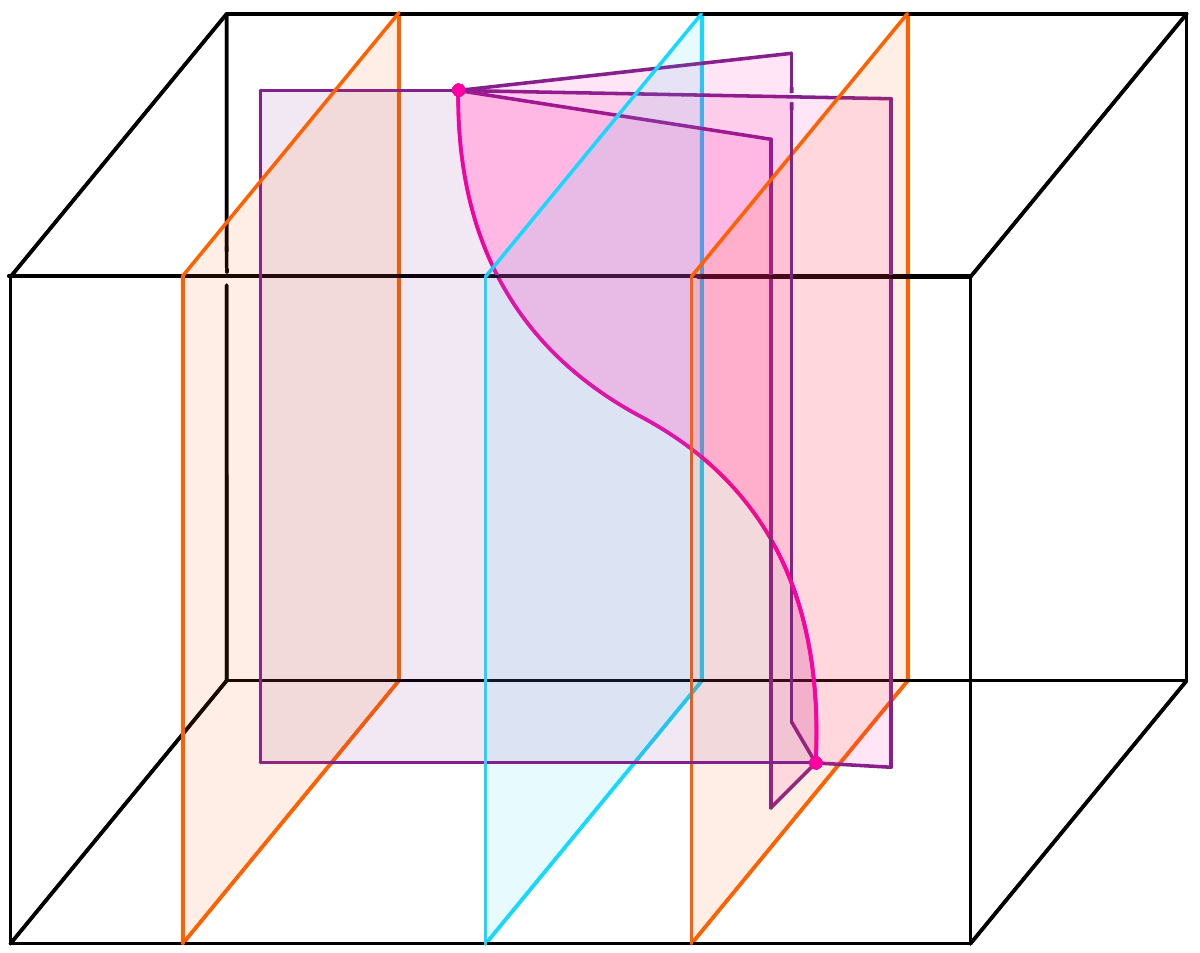}
        \centering{}\caption{A morphism of second type, drawn in the notation and setting of \ref{generic membrane}, with the orange planes denoting the boundaries of $T$. We only draw the part of the foam that doesn't go through a trivial process as the height increases: a single vertex (magenta) passes from the right side of $L\times\{0\}\times\{0\}$ to the left side of $L\times\{0\}\times\{1\}$, corresponding to a (progressive) isotopy supported in $U$.}\label{second type}
\end{figure}

This yields a decomposition of the membrane-nets on $(S\bowtie S')\times[0,1]$ into compositions of membrane-nets of three types:

\begin{enumerate}
    \item A membrane-net of the form $\psi\bowtie\psi'$ for some $\psi$ on $S\times[0,1]$ and $\psi'$ on $S'\times[0,1]$.
    \item A membrane-net that coincides with an identity membrane-net outside a small thickened neighborhood of the connecting seam sheet (where that thickened neighborhood can be chosen canonically as the union of the two $L'$ collars $\times$ed with $[0,1]$), and in that neighborhood takes a small piece of $S'\times\{0\}$ sticking out of $L'\times\{0\}\subseteq S'\times\{0\}$ to the left of $L'\times\{1\}$ using some arbitrary-but-fixed isotopy $\phi:(S\bowtie S')\times[0,1]\to S\bowtie S'$ (which has to be the identity outside the thickened neighborhood)\footnote{We may choose $\phi$ using the chosen associator of $\text{sss}(L')$ for instance.}. The "small piece" can be identified with a boundary foam on an $L'\times[0,1]$ cylinder, so such a membrane-nets takes a boundary foam of the form $F\bowtie (f\bowtie_\text{col} F')$ to a membrane net of the form $(F\bowtie_\text{col} f)\bowtie F'$ for some:
    \begin{equation}
        F\in\mathcal{B}^\text{mem}(S,\mathfrak{f,f}_1),\ F'\in\mathcal{B}^\text{mem}(S,\mathfrak{f}_2,\mathfrak{f''}),\ f\in\mathcal{B}^\text{mem}(L'\times[0,1],\mathfrak{f}_1,\mathfrak{f}_2)
    \end{equation}
    as illustrated in figure \ref{second type}.
    \item Like the second type but taking an $f$ from the left of the seam $L'\times\{0\}$ to the right of the seam $L'\times\{1\}$ using the inverse isotopy $\phi^{-1}$.
\end{enumerate}

For the purpose of defining the second and third types a bit more carefully, fix a bicollar of $L'$ in $S\bowtie S'$, which picks out a thickened neighborhood $T$ of the seam sheet $L'\times[0,1]$ and induces a product structure $T\cong L\times[0,1]\times(-1,1)$. Since the second and third types are fully specified by the choice of $f,F,F'$\footnote{and $\phi$, but we are fixing the same $\phi$ for all choices of $f,F,F'$}, we shall denote them by $\alpha_f(F,F'),\alpha_f(F,F')^{-1}$ respectively. We shall refer to this decomposition as the \emph{height decomposition}, which is done w.r.t to the stratified Morse function given by the $[0,1]$ coordinate of $(S\bowtie S')\times[0,1]$, denoted $h:(S\bowtie S')\times[0,1]\to[0,1]$. While the height decomposition is well defined on foams in general position w.r.t $h$, it does not descend to a unique decomposition of membrane-net, but we claim that the following relations relating different decompositions generate all nontrivial membrane-net equivalences (together with relations derived from $\text{sss}(S,\mathfrak{f,f'}),\ \text{sss}(S',\mathfrak{f',f''})$ for fixed $\mathfrak{f,f',f''}$, which don't come from the 2-coend):

\begin{enumerate}
    \item We can collapse a pair of membrane-nets of the first type $(\psi_1\bowtie\psi'_1)\circ(\psi_2\bowtie\psi'_2)$ into a single one $(\psi_1\circ\psi_2)\bowtie(\psi'_1\circ\psi'_2)$.
    \item We can collapse a pair of membrane-nets of the second (or third) type $\alpha_f(F\bowtie_\text{col}g,F')\circ\alpha_g(F,f\bowtie_\text{col}F')$ into a single one $\alpha_{f\circ g}(F,F')$\footnote{This equation holds up to associators of $\text{sss}(L')$, which can be strictified away by working with progressive isotopy equivalence classes.}.
    \item $\alpha_f(F,F'),\ \alpha_{f}(F,F')^{-1}$ invert each other, so we may replace $\alpha_f(F,F')\circ\alpha_{f}(F,F')^{-1}$ by $1_{(F\bowtie_\text{col}f)\bowtie F'}$ and we may replace $\alpha_f(F,F')^{-1}\circ\alpha_{f}(F,F')$ by $1_{F\bowtie(f\bowtie_\text{col} F')}$.
    \item We can replace $\alpha_{1_\mathfrak{f'}}(F,F')$ by a unitor-inverse unitor pair $(\rho^S_\mathfrak{f'}(F))^{-1}\bowtie\lambda^{S'}_\mathfrak{f'}(F')$ (and similarly for $\alpha_{1_\mathfrak{f'}}(F,F')^{-1}$), where the membrane-nets $\rho^S_\mathfrak{f'}(F),\ \lambda^{S'}_\mathfrak{f'}(F')$ correspond to the isotopies shrinking the straight lines of $1_\mathfrak{f'}$ onto the seam $L'$ and were indeed our definition for the unitors of the $\text{sss}(L')$ action on $Z_3(S),Z_3(S')$.
    \item We can swap the order of a 1st type membrane-net $\psi\bowtie \psi':F_1\bowtie F'_1\to F_2\bowtie F'_2$ and a distant 2nd type membrane-net:
    \begin{equation}
        \alpha_f(F_2,F'_2)\circ(\psi\bowtie(f\bowtie_\text{col}\psi'))=((\psi\bowtie_\text{col}f)\bowtie\psi')\circ\alpha_f(F_1,F'_1)
    \end{equation}
    \item We can swap the order of a membrane-net on $L'\times[0,1]^2$ $\psi:f\Rightarrow f'$ and a consecutive 2nd type membrane-net\footnote{Analogous to the naturality of the braiding/3rd Reidemeister move in braided categories.}:
    \begin{equation}
        \alpha_{f'}(F,F')\circ(1_F\bowtie(\psi\bowtie_\text{col}1_{F'}))=((1_F\bowtie_\text{col}\psi)\bowtie1_{F'})\circ\alpha_f(F,F')
    \end{equation}
\end{enumerate}
We can then define $E$ on 1-morphisms by taking the 1-morphisms of 1st type to themselves, taking $\alpha_f(F,F')$ to the 2-coend's $\beta_f(F\times F')$ (see the appendix for the definition of $\beta_f(F\times F')$) and similarly for the 3rd type, extended to compositions by functoriality. The above 6 relations correspond precisely to the relations defining the explicit description of the 2-coend, so we see that $E$ is well defined and bijective on 1-morphism spaces, hence an equivalence.
\paragraph{Reducing all relations to the above six via stratified Cerf theory}

To verify our claim that the above six relations generate all nontrivial identities, one can reduce this problem to a standard application of stratified Cerf theory (or even just stratified Morse theory). First, note that it suffices to consider local relations occurring in balls disjoint from the seam sheet $\Sigma\coloneqq L'\times[0,1]$, together with isotopies that fix the $L\times[0,1],\ L''\times[0,1]$ sheets, since the such isotopies can bring the ball in which a local relation occurs into $S$ or $S'$. The former induces relations coming from $\text{sss}(S,\mathfrak{f,f'}),\ \text{sss}(S',\mathfrak{f',f''})$ for fixed $\mathfrak{f,f',f''}$ (unrelated to the stitching or the 2-coend), so it suffices to consider the latter. Let $\psi$ be a foam in $M\coloneqq (S\bowtie S')\times[0,1]$ and let $\varphi:[0,1]\times M\to M$ be an isotopy rel boundary. The movie of foams $\left\{\left(t,\varphi(t,\psi)\right)|t\in[0,1]\right\}$ (which lives in $[0,1]\times M$) induces a movie of boundary foams:
\begin{equation}
    \psi_t\coloneqq\varphi(t,\psi)|_{[0,1]\times\Sigma\subseteq[0,1]\times M}
\end{equation}.
By a small perturbation of $\varphi$, this movie of boundary foams defines a foam $\psi_\Sigma\coloneqq\bigcup_{t\in[0,1]}(t,\psi_t)$ on $[0,1]\times\Sigma$ s.t. the $t\in[0,1]$ coordinate is stratified Morse w.r.t to the stratification of $[0,1]\times\Sigma$ that defines $\psi_\Sigma$. Denote by $0<t_1<\cdots<t_n<1$ the times at which $t$ has a critical point on $\psi_\Sigma$. Between every pair of critical times $t_i<t_{i+1}$ on $\psi_\Sigma$, the movie displays an isotopy $\phi_i:[t_i,t_{i+1}]\times\Sigma\to\Sigma$, meaning $\phi_i(\frac{t_i+t_{i+1}}{2},\_)=\text{id}_\Sigma$ and:

\begin{equation}
    \forall t\in(t_i,t_{i+1}):\psi_t=\phi_i\left(t,\psi_\frac{t_{i+1}+t_i}{2}\right).
\end{equation}
Fix some $i\in\{1,...,n\}$, then by stratified Cerf theory (see e.g. theorem 6.1 in \cite{WW15b}, or \cite{BB25}) we may assume that there are some $t_i=t_{i,0}<t_{i,1}<\cdots<t_{i,n_i}<t_{i,n_i+1}=t_{i+1}$ such that $h(\phi_i(t,\_)):\Sigma\to[0,1]$ is stratified Morse w.r.t. $h$ and the stratification defining $\psi_{\frac{t_i+t_{i+1}}{2}}$ for all $t\in(t_i,t_{i+1})\backslash\{t_{i,1},\dots,t_{i,n_i}\}$, and at the $t_{i,k}$ one of the following events occurs in the movie $\left\{\psi_t\right\}_{t\in[t_i,t_{i+1}]}$:
\begin{enumerate}[label=$h$.\arabic*]
    \item \textbf{Height exchange in $\Sigma$}: A pair of critical points/vertices momentarily coincide in height, then split again, exchanging the order of their heights.
    \item \textbf{Interior birth/death in $\Sigma$}: A minimum-maximum pair collide and annihilate in the interior of an object wire of $\psi_t$, or the time reversed event occurs.
    \item \textbf{Bulk-boundary interaction in $\Sigma$}: A critical point in the interior of an object wire collides with one of its boundary 1-morphism vertices and disappears, or the time reversed event occurs.
\end{enumerate}

Now consider the time intervals $[t_{i,k},t_{i,k+1}]$. In the full $S\bowtie S'$ picture, we can consider the full movie of foams $t\mapsto\Psi_t\subseteq M$ instead of the movie boundary foams $\psi_t=\Psi_t\cap\Sigma$. This movie displays the isotopy $\varphi$, meaning $\Psi_t=\varphi(t,\psi)$ for all $t$. By a small deformation we can ensure that for each $i,k$, there are $t_{i,k}=t_{i,k,0}<t_{i,k,1}<\cdots<t_{i,k,m_{ik}}<t_{i,k,m_{ik}}=t_{i,k+1}$ s.t. $h(\varphi(t,\_))$ is stratified Morse w.r.t the stratification defined by $\psi$ and $\Sigma\cap\psi$\footnote{Respecting the $\Sigma\cap\psi$ stratification boils down to ensuring no critical point of $\psi$'s strata intersects $\Sigma$, which by Thom transversality appears only in codimension 1, meaning it generically occurs at finitely many instances. This is responsible for the $h$.8 event below.} for all $t\neq t_{i,k,\ell}$ (where the $\neq$ is demanded for all $i,k,\ell$), and during these new $t_{i,k,1},\dots,t_{i,k,m_{ik}}$ one of the following events occurs:

\begin{enumerate}[label=$h$.\arabic*,start=4]
    \item \textbf{Height exchange between $\Sigma$ and $M\backslash\Sigma$}: A critical point/vertex of $\psi_t=\Psi_t|_\Sigma$ shares a height (i.e. their $h$ value) with a critical point/vertex of $\Psi_t|_{M\backslash\Sigma}$ momentarily, then they split again, exchanging the order of their heights.
    \item \textbf{Height exchange in $M\backslash\Sigma$}: A pair of critical points/vertices of $\Psi_t|_{M\backslash\Sigma}$ momentarily share a height, then split again, exchanging the order of their heights.
    \item \textbf{Birth/death in $M\backslash\Sigma$}: A pair of adjacent-index critical points is created on a 1-morphism wire or object sheet of $\Psi_t|_{M\backslash\Sigma}$.
    \item \textbf{Bulk-boundary interaction in $M\backslash\Sigma$}: A critical point on an object sheet or 1-morphism wire of $\Psi_t|_{M\backslash\Sigma}$ collides with a critical point on a 1-morphism wire or with a 2-morphism vertex (respectively) on its boundary.
    \item \textbf{A critical point from $M\backslash\Sigma$ passes through $\Sigma$}: A critical point on an object sheet or 1-morphism wire of $\psi$ momentarily touches $\Sigma$, passing from the $S$ side to the $S'$ side or vice versa.
\end{enumerate}
It remains to describe which events can occur during the $t_i$ and to describe the relations coming from the above events using our six relations from before. The $t_i$ correspond to critical points of $t$ when restricted to some of the strata of $\psi_\Sigma$, hence are given by the usual classification of critical points on curves and surfaces, counting 2-moprhism vertices of $\psi_\Sigma$ as well. These then correspond to the following events in the movie $\psi_t$:
\begin{enumerate}[label=$t$.\arabic*]
    \item \textbf{Fusion-fission in $\Sigma$}: In $\psi_\Sigma$ this corresponds to a 2-morphism vertex. In the movie $\psi_t$ this manifests as a local event in which the collection of 1-morphism vertices together with their attached object wires merge into a single point momentarily, disappearing together with those object wires that connected them (with the exterior object wires remaining), then a new collection emerges. The incoming and outgoing collections correspond to the source and target of the 2-morphism decorating the vertex of $\psi_\Sigma$. In $M$, this corresponds to the motion in which a 2-morphism vertex passes through $\Sigma$, moving from $S$ to $S'$ or from $S'$ to $S$.
    \item \textbf{Pair creation/annihilation in $\Sigma$}: In $\psi_\Sigma$ this corresponds to a local minimum/maximum of $t$ on a 1-morphism wire. In the movie $\psi_t$ this appears as the pair creation/annihilation of a 1-morphism vertex and its dual. In $M$, this corresponds to the motion in which a 1-morphism wire momentarily becomes tangent to $\Sigma$ while curving towards $S$, then pierces $\Sigma$ to the other side, entering $S'$, possibly with $S,S'$ interchanged and possibly the time reversed process.
    \item \textbf{Circle creation/annihilation in $\Sigma$}: In $\psi_\Sigma$ this corresponds to a local minimum/maximum of $t$ on a 2-morphism sheet. In the movie $\psi_t$ this appears as the creation/annihilation of an object loop from/into a focal point. In $M$, this corresponds to a "finger poke" motion in which an object sheet becomes momentarily tangent to $\Sigma$, curving towards $S$ from all direction (or to $S'$ from all direction) then immediately piercing it to the other side, performing a Roseman 3 move (or its time reversal).
    \item \textbf{Merge/split along a band in $\Sigma$}: In $\psi_\Sigma$ this corresponds to a local saddle of $t$ on a 2-morphism sheet. In the movie $\psi_t$ this appears as a pair of object arcs approaching each other, momentarily becoming tangent at a point then splitting, so that the whole motion performs a 1-handle addition along a band onto the collection of object wires. In $M$, this corresponds to a "saddle poke" motion in which an object sheet becomes momentarily tangent to $\Sigma$, curving towards $S$ towards one direction and towards $S'$ from another, then the point of tangency keeps moving in the same direction, performing a Roseman 4 move (or its time reversal).
\end{enumerate}
Finally, notice that between every $t_{i,k,\ell},t_{i,k,\ell+1}$ the $\Psi_t$ movie displays an isotopy that preserves the height decomposition, hence all nontrivial relations come from identifying the height decomposition of $\Psi_{t-\varepsilon}$ and the height decomposition of $\Psi_{t+\varepsilon}$ for some $(t-\varepsilon,t+\varepsilon)$ in which a single event from the above lists takes place. All $t.1,\dots,t.4,h.1,\dots,h.8$ events can be easily cast into a few applications of our six relations. In detail:
\begin{enumerate}
    \item[$h$.1] This event identifies:
    \begin{equation}
        \alpha_{f'}(F\bowtie_\text{col}f,F')\circ\alpha_f(F,f'\bowtie_\text{col}F'):F\bowtie(f\bowtie_\text{col}(f'\bowtie_\text{col}F'))\to((F\bowtie_\text{col}f)\bowtie_\text{col}f')\bowtie F'
    \end{equation}
    with:
    \begin{equation}
        \alpha_{f}(F\bowtie_\text{col}f',F')\circ\alpha_{f'}(F,f\bowtie_\text{col}F'):F\bowtie(f'\bowtie_\text{col}(f\bowtie_\text{col}F'))\to((F\bowtie_\text{col}f')\bowtie_\text{col}f)\bowtie F'
    \end{equation}
    for some $f,f'$ that satisfy $f\bowtie f'=f'\bowtie f$ in $\text{sss}(L')^1$ (and for which all of those compositions make sense). Given the condition $f\bowtie f'=f'\bowtie f$ which is required for this identification to relate two morphisms in the same hom space, this follows from our second relation.
    \item[$h$.2] This event is equivalent to our sixth relation, applied to the case where $f,f'$ are identical outside some small ball $D$ and in that ball differ by a minimum-maximum cancellation, and $\psi:f\to f'$ restrict to an identity membrane-net outside $D\times[0,1]$ and to a cusp in $D\times[0,1]$.
    \item[$h$.3] similarly to the former point but where $\psi$ implements the local relation on boundary foams that bends an object wire (say decorated by an object $A$) from the target of a 1-morphism wire to its source while absorbing a corresponding $e_A$ or $i_A$ into the 1-morphism vertex's label (or the time reversed process).
    \item[$h$.4] In the case when the point in $\Sigma$ that shares a height with some vertex/critical point in $M$ are is a 1-morphism vertex decorated by $f$, this event is precisely our fifth relation applied to $\alpha_f$. If the point in $\Sigma$ was instead a crticial point in the interior of an object wire (say decorated by the object $A$), this event is again our fifth relation, this time applied to $e_A$ or $i_A$.
    \item[$h$.5] The event either identifies $(1_{F_2}\bowtie \psi')\circ(\psi\bowtie1_{F_1'})$ with $(\psi\bowtie1_{F_2'})\circ(1_{F_1}\bowtie \psi')$ for some $\psi:F_1\to F_2,\ \psi':F_1'\to F_2'$, or identifies $1_F\bowtie(\psi\circ\psi')$ with $1_F\bowtie(\psi'\circ\psi)$ for some $\psi,\psi'$ in $S'\times[0,1]$ that satisfy $\psi\circ\psi'=\psi'\circ\psi$ (or the $S$ version). Both reduce to applying our first relation then relations induced from $\text{sss}(S)$ and $\text{sss}(S')$.
    \item[$h$.6] This reduces to a relation coming from $\text{sss}(S)$ or $\text{sss}(S')$, unrelated to the stitching or the 2-coend.
    \item[$h$.7] This reduces to a relation coming from $\text{sss}(S)$ or $\text{sss}(S')$, unrelated to the stitching or the 2-coend.
    \item[$h$.8] This is an application of our sixth relation for $f,f'$ differing only inside some disk $D$, and $\psi$ being an identity membrane-net outside $D\times[0,1]$ and in $D\times[0,1]$ is is given by a duality 2-morphism (say $e_{e_A}$ or $i_g$ for some object $A$ or 1-morphism $g$).
    \item[$t$.1] This is precisely the event underlying our sixth relation.
    \item[$t$.2] This is precisely the event underlying our third relation.
    \item[$t$.3] This is a special case of our sixth relation for $\psi$ given by $i_{e_A}$ or $e_{i_A}$, where $A$ is the label on the object sheet involved in the event.
    \item[$t$.4] This is a special case of our sixth relation for $\psi$ given by $i_{i_A}$ or $e_{i_A}$, where $A$ is the label on the object sheet involved in the event.
\end{enumerate}

\subsubsection{The pseudonatural transformations $Z_3(M)$ - combinatorial version}\label{Z_3(M) combinatorial}

To a given (pinched or unpinched) 3-cobordism between combinatorial 2-cobordisms:

\begin{equation}
    M:S_1\Rightarrow S_2:L_1\to L_2
\end{equation}
the 3-functor $Z_3$ should assign a linear pseudonatural transformation:

\begin{equation}
    Z_3(M):Z_3(S_1)\Rightarrow Z_3(S_2).
\end{equation}
Since we defined each of the 2-functors $Z_3(S_1),Z_3(S_2)$ using certain 2-representations of $\text{ccc}(L_2)^\text{op}_\text{red}\times\text{ccc}(L_1)_\text{red}$ (with the surface orientation convention of \ref{surface2funcs}), we should describe $Z_3(M)$ as a pseudonatural transformation between these 2-representations. Let us construct this pseudonatural transformation. Given seam data $\gamma_i\in\mathcal{B}(L_i)$, we should define a linear 1-functor:

\begin{equation}
    Z_3(M)(\gamma_1,\gamma_2):Z_3(S_1)(\gamma_1,\gamma_2)\to Z_3(S_2)(\gamma_1,\gamma_2)
\end{equation}
or more explicitly:

\begin{equation}
    Z_3(M)(\gamma_1,\gamma_2):\mathcal{R}\text{ccc}(S_1,\gamma_1,\gamma_2)\to \mathcal{R}\text{ccc}(S_2,\gamma_1,\gamma_2).
\end{equation}
We will employ a set of tricks similar to what we did in \ref{surface2funcs}.

To define $Z_3(M)(\gamma_1,\gamma_2)$, note that it is a 1-functor between categories of functors, so it is equivalent to a 1-functor:

\begin{equation}
    Z_3(M)(\gamma_1,\gamma_2):\mathcal{R}\text{ccc}(S_1,\gamma_1,\gamma_2)\times \text{ccc}(S_2,\gamma_1,\gamma_2)^\text{op}\to \text{Vect}.
\end{equation}
It suffices to define a 1-functor:

\begin{equation}
    Z_3(M)(\gamma_1,\gamma_2):\text{ccc}(S_1,\gamma_1,\gamma_2)\times \text{ccc}(S_2,\gamma_1,\gamma_2)^\text{op}\to \text{Vect}.
\end{equation}
which then extends uniquely (cocontinuously) to general representations of $\text{ccc}(S_1,\gamma_1,\gamma_2)$ by taking 1-coends. In other words, it suffices to describe a 1-representation of $\text{ccc}(S_1,\gamma_1,\gamma_2)^\text{op}\times\text{ccc}(S_2,\gamma_1,\gamma_2)$. We define this 1-represention as follows:

\begin{itemize}
    \item To a pair of BCs $B_i\in\mathcal{B}(S_i,\gamma_1,\gamma_2)$ we assign the space $Z_3(M)(\gamma_1,\gamma_2)(B_1,B_2)\coloneqq\mathcal{H}(M,B_1,B_2)$.
    \item To a pair of cylinder states $|\psi_i\rangle\in\mathcal{H}(S_i\times[0,1],B_i,B'_i,\gamma_1,\gamma_2)$ we assign the map:
    \begin{equation}
        Z_3(M)(\gamma_1,\gamma_2)(|\psi_1\rangle,|\psi_2\rangle)\coloneqq|\psi_2\rangle\overline{\circ}\_\overline{\circ}|\psi_1\rangle:\mathcal{H}(M,B_1,B'_2)\to \mathcal{H}(M,B'_1,B_2).
    \end{equation}
\end{itemize}

When we input a general representation $R$, $Z_3(M)(\gamma_1,\gamma_2)(R,B_2)$ is given (as usual) by the 1-coend:

\begin{equation}
    Z_3(M)(\gamma_1,\gamma_2)(R,B_2)=\int^{B_1}R(B_1)\otimes Z_3(M)(\gamma_1,\gamma_2)(B_1,B_2)
\end{equation}
and it indeed reduces to $Z_3(M)(\gamma_1,\gamma_2)(B_1,B_2)$ when the representable $R_{B_1}$ is inserted. 

Next, to define ${Z}_3(M)$ we also need to specify a natural isomorphism of 1-functors:

\begin{equation}
    {Z}_3(M)(\gamma_1,B):Z_3(M)(\gamma_1,\gamma_2')\circ Z_3(S_1)(\gamma_1;\gamma_2,\gamma_2')(B)\Rightarrow Z_3(S_2)(\gamma_1;\gamma_2,\gamma_2')(B)\circ Z_3(M)(\gamma_1,\gamma_2)
\end{equation}
for every $\gamma_1\in\mathcal{S}(L_1)$ and $B\in\mathcal{B}(L_2\times[0,1],\gamma_2',\gamma_2)$. The definition will differ appropriately for the pinched and unpinched cases, so let us construct each of them separately. Almost identical definitions will work for the action of BCs on $L_1\times[0,1]$ and the two will very clearly commute, so the following pinched and unpinched constructions of the $L_2$ action will finish the definition of $Z_3(M)$. 

In the pinched case, the source of ${Z}_3(M)(\gamma_1,B)$ is a 1-functor first taking a BC $B'\in\mathcal{B}(S_1,\gamma_1,\gamma_2)$ (thought of as the representable $R_{B'}$) to the representation $\raido^{S_1}(B',B,\_)$, then applying $Z_3(M)(\gamma_1,\gamma_2')$, which yields the representation:

\begin{equation}
    \int^{B''}\raido^{S_1}(B',B,B'')\boxtimes Z_3(M)(\gamma_1,\gamma'_2)(B'',\_)=Z_3(M\circ(S_1\times[0,1]))(\gamma_1,\gamma'_2)(B'\bowtie B,\_)\footnotemark
\end{equation}\footnotetext{The above equality is a direct consequence of the 1-coend formula in the case of pinched 3-cobordisms}
where we think of $S_1\times[0,1]$ as a 3-cobordisms:
\begin{equation}
    S_1\times[0,1]:S_1\to S_1\bowtie (L_2\times[0,1])
\end{equation}
as in the definition of $\raido$. This thickening of $M$ can be harmlessly absorbed into its $S_1$ collar, getting a natural isomorphism with the 1-functor $Z_3(M))(\gamma_1,\gamma'_2)(B'\bowtie B,\_)$ (where $M$ is now regarded as the same topological cobordism but with combinatorial structure on $S_1$ enlarged because of the $\_\bowtie B$). Similarly, the target of ${Z}_3(M)(\gamma_1,B)$ is a 1-functor first taking a BC $B'\in\mathcal{B}(S_1,\gamma_1,\gamma_2)$ to the representation $Z_3(M)(\gamma_1,\gamma_2)(B',\_)$, then applying $Z_3(S_2)(\gamma_1;\gamma_2,\gamma'_2)(B)$ which yields the representation $Z_3((S_2\times[0,1])\circ M)(\gamma_1,\gamma_2)(B',\_\bowtie (-B))$ where $(S_2\times[0,1])$ is regarded as a 3-cobordism:

\begin{equation}
    S_2\times[0,1]:S_2\bowtie(L_2\times[0,1])\to S_2
\end{equation}

or equivalently:
\begin{equation}
    S_2\times[0,1]:S_2\to S_2\bowtie(-L_2\times[0,1]).
\end{equation}
We can then absorb the latter thickening of $M$ into its $S_2$ collar, which performs a natural isomorphism into the representation $Z_3(M)(\gamma_1,\gamma_2)(B',\_\bowtie(-B))$ or equivalently $Z_3(M)(\gamma_1,\gamma'_2)(B'\bowtie B,\_)$, coinciding with the source of $Z_3(M)(\gamma_1,B)$. Composing the source's natural isomorphism (which was defined using the $S_1$ collar absorption) with the inverse of this natural isomorphism of the target (corresponding to an $S_2$ collar emission instead of absorption) yields a valid definition for $Z_3(M)(\gamma_1,B)$.

\begin{figure}[H]
    \includegraphics[width=0.8\textwidth]{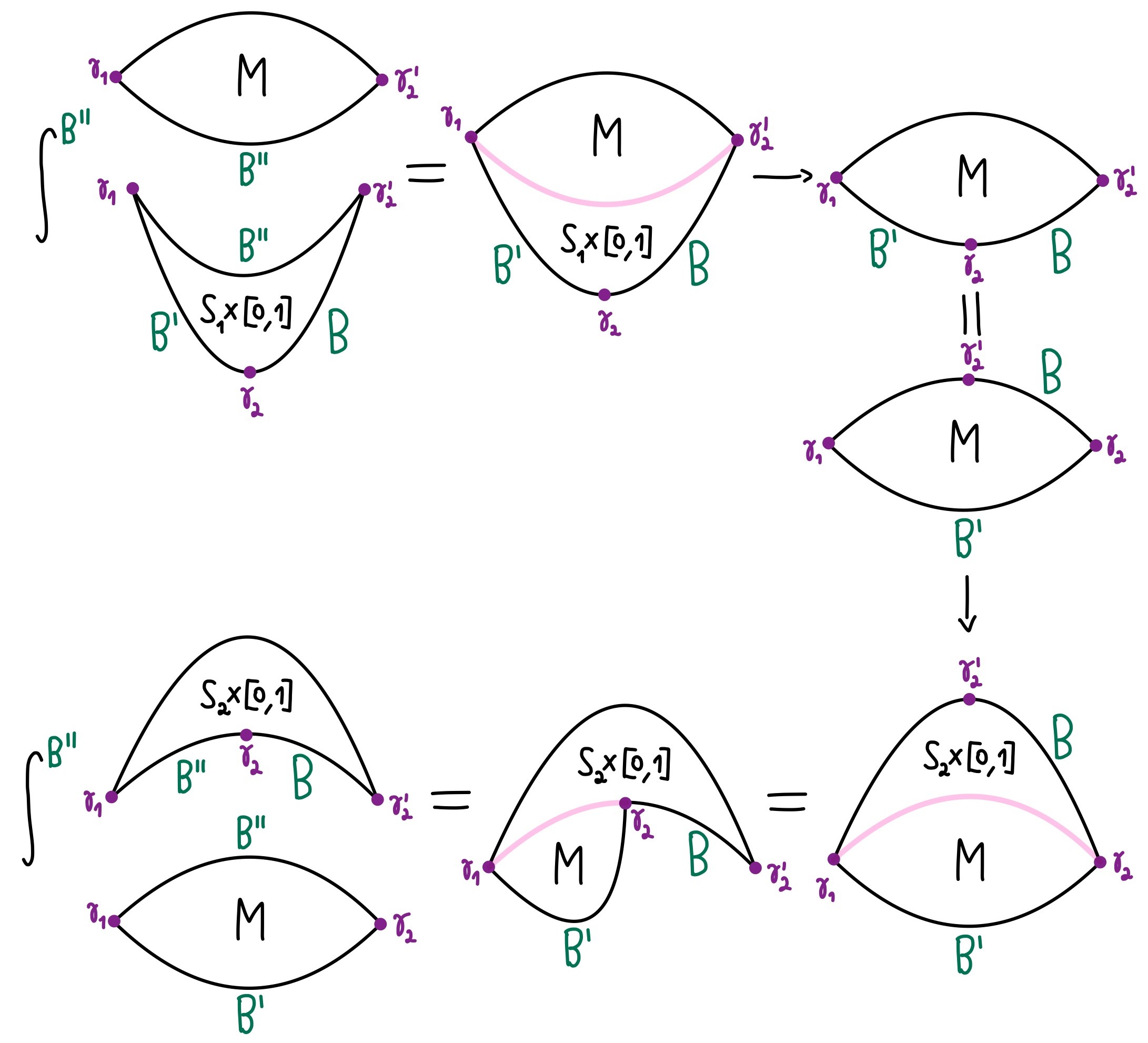}
    \centering{}\caption{The $B$ component of $Z_3(M)$ in the pinched version, illustrated schematically 1 dimension down. As usual, the creases in the figure only serve to visually separate the 3-cobordisms' boundary into source and target. Given a BC $B\in\mathcal{B}(L_2\times[0,1],\gamma_2,\gamma_2')$ and a seam datum $\gamma_1\in\mathcal{S}(L_1)$, we wish to define a natural transformation $Z_3(M)(\gamma_1,B)$ from the functor at the top-left to the functor at the bottom left. At the top-left we have a functor of representation categories, defined on representables $R_{B'}$ by plugging $B'\bowtie B$ into the source of $S_1\times[0,1]$ to get a representation of $\text{ccc}(S_1,\gamma_1,\gamma_2')$ taking BCs $B''$ to the space of states on $S_1\times[0,1]$ with boundary labels as in the figure, then applying $Z_3(M)(\gamma_1,\gamma_2')$ on this representation by tensoring with $Z_3(M)(\gamma_1,\gamma_2')(B''',\_)$ and 1-coending over $B''$. The bottom-left variation is similarly defined. By the 1-coend formula, the top-left 1-functor is equivalent to the one drawn next to it, where now the two 3-manifolds have been glued along the $B''$ instead of coending over it, with a pink curve showing the gluing region. We can then apply a natural transformation by absorbing the bottom $S_1\times[0,1]$ into the $S_1$ collar of $M$, getting the functor of representation categories shown at the top-right corner. By a redefinition of the boundary roles (source/target/sides) we can view the value of the latter functor on a representable $R_{B'}$ as plugging $B'$ into the source and $\_\bowtie(-B)$ into the target, with $\_$ indicating the input of the resulting representation. We now apply the opposite natural transformation on the target, erecting an $S_2\times[0,1]$ cylinder out of $M$ and keeping the target labels, with the gluing region marked in pink again. By a boundary role redefinition we bring $B$ to the source again, finding a gluing of manifolds equivalent to the 1-coend on the bottom-left.}
\end{figure}

The unpinched version is illustrated in figure \ref{unpinchedZ_3(M)}:

\begin{figure}[H]
    \includegraphics[width=0.8\textwidth]{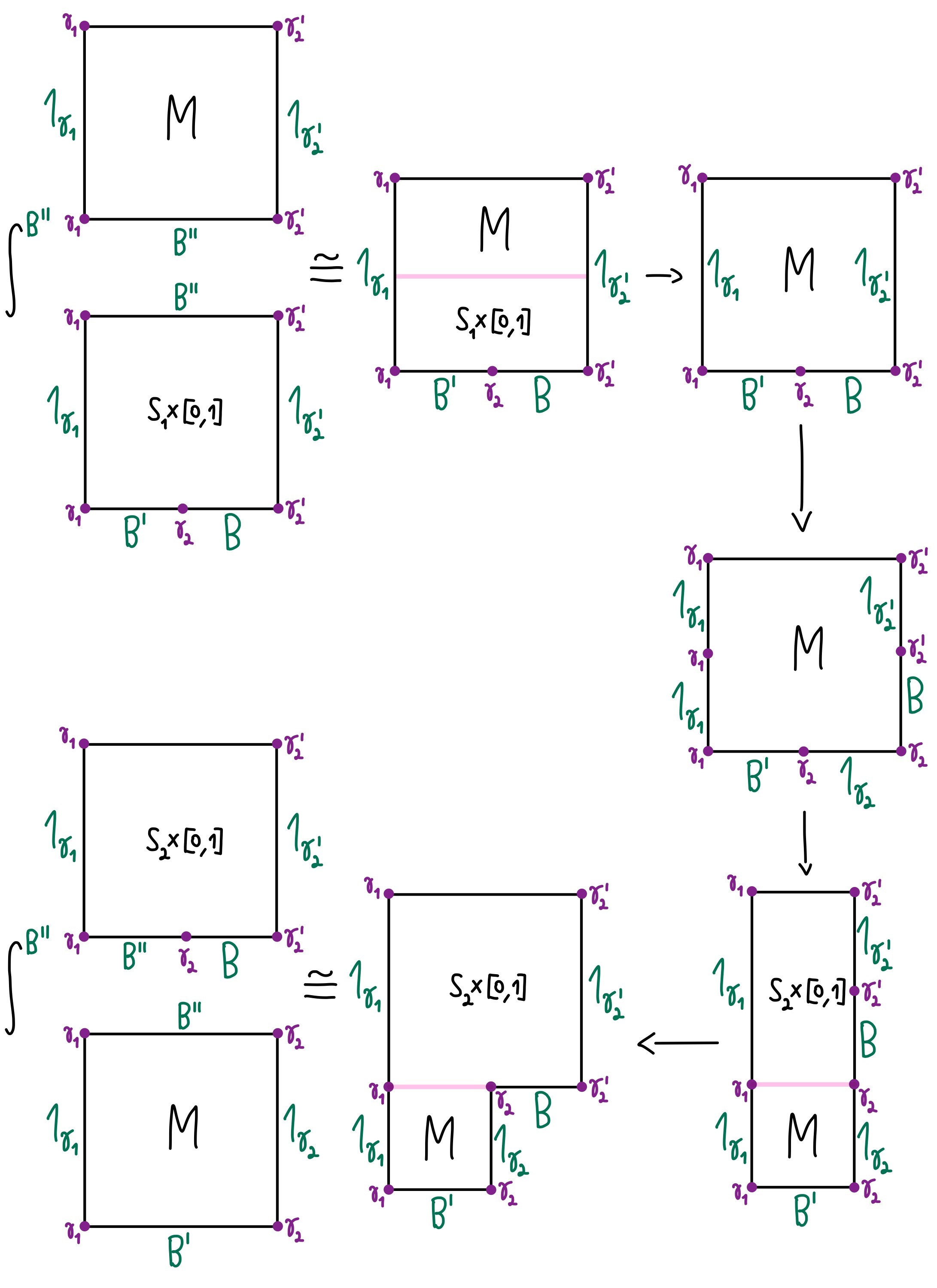}
    \centering{}\caption{The upinched version of $Z_3(M)(\gamma_1,B)$. We begin with the 2-coend on the top-left and use the 1-coend formula to identify it with the representation assigned to the glued manifold drawn next to it, then apply the natural isomorphism defined by absorbing the $S_1\times[0,1]$ into the $S_1$ collar of $M$. We then apply two inverse unitors as shown in the figure and use a boundary role redefinition to slide $B$ from the source to the right side, overall applying another natural isomorphism on the functor. We then erect an $S_2\times[0,1]$ from the target of $M$ and push some of the decorated combinatorial structure on the boundary of $M$ to the $S_2\times[0,1]$ as indicated in the figure, with the gluing region shown in pink, which implements another natural isomorphism. As a final natural transformation, we elongate an $L_2\times[0,1]^2$ from the $L_2\times[0,1]$ side of the $S_2\times[0,1]$, doing another boundary role redefinition to get the middle diagram on the bottom, which is equivalent to the bottom-left functor by the 1-coend formula.}\label{unpinchedZ_3(M)}
\end{figure}

\subsubsection{The pseudonatural transformations $Z_3(M)$ - membrane-net version}\label{Z_3(M)mem}

To a given (pinched or unpinched) 3-cobordism between 2-cobordisms:

\begin{equation}
    M:S_1\Rightarrow S_2:L_1\to L_2
\end{equation}
the 3-functor $Z_3$ should assign a linear pseudonatural transformation:

\begin{equation}
    Z_3(M):Z_3(S_1)\Rightarrow Z_3(S_2).
\end{equation}
Since we defined each of the 2-functors $Z_3(S_1),Z_3(S_2)$ using certain 2-representations of $\text{sss}(L_1)\times\text{sss}(L_2)^\text{op}$, we should describe $Z_3(M)$ as a pseudonatural transformation between these 2-representations. Let us construct this pseudonatural transformation. Given seam foams $\mathfrak{f}_i\in\mathcal{B}^\text{mem}(L_i)$, we should define a linear 1-functor:

\begin{equation}
    Z_3(M)(\mathfrak{f}_1,\mathfrak{f}_2):Z_3(S_1)(\mathfrak{f}_1,\mathfrak{f}_2)\to Z_3(S_2)(\mathfrak{f}_1,\mathfrak{f}_2)
\end{equation}
or more explicitly:

\begin{equation}
    Z_3(M)(\mathfrak{f}_1,\mathfrak{f}_2):\mathcal{R}\text{ccc}(S_1,\mathfrak{f}_1,\mathfrak{f}_2)\to \mathcal{R}\text{ccc}(S_2,\mathfrak{f}_1,\mathfrak{f}_2).
\end{equation}
The definition will be a straightforward variation of the combinatorial version, and can also be obtained through the equivalence between the membrane-net and combinatorial descriptions of the 2-functors $Z_3(S_i)$.

To define $Z_3(M)(\mathfrak{f}_1,\mathfrak{f}_2)$, note that it is a 1-functor between categories of functors, so it is equivalent to a 1-functor:

\begin{equation}
    Z_3(M)(\mathfrak{f}_1,\mathfrak{f}_2):\mathcal{R}\text{ccc}(S_1,\mathfrak{f}_1,\mathfrak{f}_2)\times \text{ccc}(S_2,\mathfrak{f}_1,\mathfrak{f}_2)^\text{op}\to \text{Vect}.
\end{equation}
It suffices to define a 1-functor:

\begin{equation}
    Z_3(M)(\mathfrak{f}_1,\mathfrak{f}_2):\text{ccc}(S_1,\mathfrak{f}_1,\mathfrak{f}_2)\times \text{ccc}(S_2,\mathfrak{f}_1,\mathfrak{f}_2)^\text{op}\to \text{Vect}.
\end{equation}
which then extends uniquely (cocontinuously) to general representations of $\text{sss}(S_1,\mathfrak{f}_1,\mathfrak{f}_2)$ by taking 1-coends. In other words, it suffices to describe a 1-representation of $\text{sss}(S_1,\mathfrak{f}_1,\mathfrak{f}_2)^\text{op}\times\text{sss}(S_2,\mathfrak{f}_1,\mathfrak{f}_2)$. We define this 1-representation as follows:

\begin{itemize}
    \item To a pair of boundary foams $F_i\in\mathcal{B}^\text{mem}(S_i,\mathfrak{f}_1,\mathfrak{f}_2)$ we assign the space $Z_3(M)(\mathfrak{f}_1,\mathfrak{f}_2)(F_1,F_2)\coloneqq\mathcal{H}^\text{mem}(M,F_1,F_2)$.
    \item To a pair of cylinder membrane-nets $\psi_i\in\mathcal{H}^\text{mem}(S_i\times[0,1],F_i,F'_i,\mathfrak{f}_1,\mathfrak{f}_2)$ we assign the map:
    \begin{equation}
        Z_3(M)(\mathfrak{f}_1,\mathfrak{f}_2)(\psi_1,\psi_2)\coloneqq\psi_2\overline{\circ}\_\overline{\circ}\psi_1:\mathcal{H}(M,F_1,F'_2)\to \mathcal{H}(M,F'_1,F_2).
    \end{equation}
\end{itemize}

When we input a general representation $R$, $Z_3(M)(\mathfrak{f}_1,\mathfrak{f}_2)(R,F_2)$ is given by the 1-coend:

\begin{equation}
    Z_3(M)(\mathfrak{f}_1,\mathfrak{f}_2)(R,F_2)=\int^{F_1} R(F_1)\otimes Z_3(M)(\mathfrak{f}_1,\mathfrak{f}_2)(F_1,F_2)
\end{equation}
and it indeed reduces to $Z_3(M)(\mathfrak{f}_1,\mathfrak{f}_2)(F_1,F_2)$ when the representable $R_{F_1}$ is inserted.  

Next, to define $Z_3(M)$ we also need to specify a natural isomorphism of 1-functors:

\begin{equation}\label{prepro}
    {Z}_3(M)(\mathfrak{f}_1,F):Z_3(M)(\mathfrak{f}_1,\mathfrak{f}_2')\circ Z_3(S_1)(\mathfrak{f}_1;\mathfrak{f}_2,\mathfrak{f}_2')(F)\Rightarrow Z_3(S_2)(\mathfrak{f}_1;\mathfrak{f}_2,\mathfrak{f}_2')(F)\circ Z_3(M)(\mathfrak{f}_1,\mathfrak{f}_2)
\end{equation}
for every $\mathfrak{f}_1\in\mathcal{S}^\text{mem}(L_1)$ and $B\in\mathcal{B}^\text{mem}(L_2\times[0,1],\mathfrak{f}'_2,\mathfrak{f}_2)$. Since we described $Z_3(M)(\mathfrak{f}_1,\mathfrak{f}_2)$ in a 1-profunctorial fashion - that is, as a 1-functor:

\begin{equation}
    Z_3(M)(\mathfrak{f}_1,\mathfrak{f}_2)(\_,\_):\text{ccc}(S_1,\mathfrak{f}_1,\mathfrak{f}_2)\times \text{ccc}(S_2,\mathfrak{f}_1,\mathfrak{f}_2)^\text{op}\to \text{Vect}
\end{equation}
- it suffices to specify a natural isomorphism of 1-functors:

\begin{equation}\label{postpro}
    {Z}_3(M)(\mathfrak{f}_1,F):Z_3(M)(\mathfrak{f}_1,\mathfrak{f}_2')(Z_3(S_1)(\mathfrak{f}_1;\mathfrak{f}_2,\mathfrak{f}_2')(F)(\_),\_)\Rightarrow Z_3(M)(\mathfrak{f}_1,\mathfrak{f}_2)(\_,Z_3(S_2)(\mathfrak{f}_1;\mathfrak{f}'_2,\mathfrak{f}_2)(-F)(\_))\footnotemark.
\end{equation}\footnotetext{Where we used the fact that $Z_3(S_2)(\mathfrak{f}_1;\mathfrak{f}'_2,\mathfrak{f}_2)(-F)$ is right adjoint to $Z_3(S_2)(\mathfrak{f}_1;\mathfrak{f}_2,\mathfrak{f}'_2)(F)$. In more detail, recall that we were trying to translate the source and target in \ref{prepro} back to the setting of profunctors. In the membrane-net setting $Z_3(S_1)(\mathfrak{f_1;f_2,f_2'})$ had a simple definition, taking a boundary foam $F':\mathfrak{f_1\to f_2}$ to $F'\bowtie_\text{col} F$, so the source in \ref{prepro} had the simple profunctorial expression that we wrote down in \ref{postpro}. However, the target in \ref{prepro} was $Z_3(S_2)(\mathfrak{f}_1;\mathfrak{f}_2,\mathfrak{f}_2')(F)\circ Z_3(M)(\mathfrak{f}_1,\mathfrak{f}_2)$ and so in the profunctorial version should be the coend $\int^{F'}R_{F'\bowtie_{col}F}\otimes Z_3(M)(\mathfrak{f}_1,\mathfrak{f}_2)(\_,F')$. We can rewrite the $R_{F'\bowtie_{col}F}$ 1-representation using its definition $\text{Hom}_{\text{sss}(S,\mathfrak{f_1,f'_2})}(\_,F'\bowtie_{col}F)$, and recalling that the source-target partition of the cylinder defining the Hom spaces of $\text{sss}(S,\_,\_)$ is entirely artificial we can identify $R_{F'\bowtie_{col}F}$ with $\text{Hom}_{\text{sss}(S,\mathfrak{f_1,f'_2})}(\_\bowtie_{col}(-F),F')$ (which formally expresses the aforementioned right adjointness), and this allows us to apply the co-Yoneda lemma to conclude that the former coend is $\int^{F'}\text{Hom}_{\text{sss}(S,\mathfrak{f_1,f'_2})}(\_\bowtie_{col}(-F),F')\otimes Z_3(M)(\mathfrak{f}_1,\mathfrak{f}_2)(\_,F')=Z_3(M)(\mathfrak{f}_1,\mathfrak{f}_2)(\_,\_\bowtie_{col}(-F))$, which is just the target in \ref{postpro}.}Explicitly, this means we need to assign to every pair of boundary foams $F_1\in\mathcal{B}^\text{mem}(S_1,\mathfrak{f_1,f_2}),\ F_2\in\mathcal{B}^\text{mem}(S_2,\mathfrak{f_1,f_2'})$ a linear map:

\begin{equation}
    {Z}_3(M)(\mathfrak{f}_1,F)(F_1,F_2):Z_3(M)(\mathfrak{f}_1,\mathfrak{f}_2')(F_1\bowtie_\text{col} F,F_2)\Rightarrow Z_3(M)(\mathfrak{f}_1,\mathfrak{f}_2)(F_1,F_2\bowtie_\text{col}(-F))
\end{equation}
commuting with the action of membrane-nets $\psi_i:F_i\to F'_i$ on the collection of vector spaces ${Z}_3(M)(\mathfrak{f_1,f_2})(\_,\_),\ {Z}_3(M)(\mathfrak{f_1,f'_2})(\_,\_)$.

\begin{figure}[H]
    \includegraphics[width=1\textwidth]{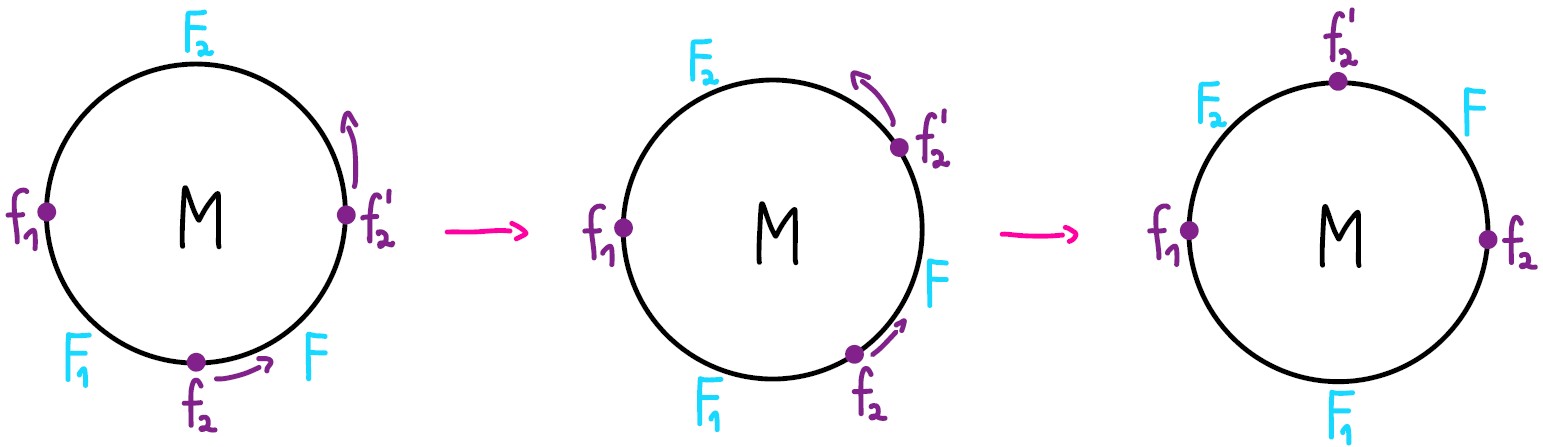}
    \centering{}\caption{The boundary isotopy defining the upinched version of $Z_3(M)(\mathfrak{f}_1,B)$, drawn schematically one dimension down as in the notation of the last few figures. This isotopy extends to an isotopy of $M$ supported in a collar neighborhood of its boundary, hence to a well defined map on foams that commutes with isotopies and local relations, hence to a a well defined map on membrane-nets. Equivalently, we can get the same map by considering the cobordism $M\times[0,1]:M\hookleftarrow$, decorating its sides by the resulting movie of boundary foams on $\partial M$ (meaning $\partial M\times\{t\}$ is decorated by $\phi_t\tilde{F}$, where $\tilde{F}$ is the boundary foam shown in the left diagram), then putting the source and target foams defining a matrix element of the map on $M\times\{0\},\ M\times\{1\}$ respectively.}\label{unpinched isotopy}
\end{figure}

We can get such a ${Z}_3(M)(\mathfrak{f}_1,F)(F_1,F_2)$ map in the pinched case by an isotopy supported in a small thickened neighborhood of the $L_2$ collars of the $S_i$ that slides the $F$ from $S_1$ to $S_2$, pulling it out of the $L_2$ boundary of $S_1$ and pushing it into the $L_2$ boundary of $S_2$ (as depicted in figure \ref{unpinched isotopy}). This isotopy can be extended to an isotopy of $M$ supported in a collar neighborhood of its boundary, hence describes a well defined map on membrane-nets by performing this extended isotopy on the underlying foams. Note that the isotopy can be chosen canonically if we choose an isotopy supported in the union of the $F$-carrying cylinder and of the corresponding collars of the $S_i$, in which case the isotopy can also be chosen to be progressive w.r.t the $[0,1]$ coordinate of the $F$-carrying cylinder and collars of the $S_i$, and the group of such isotopies is contractible, making the choice as unique as possible. In the upinched case we make a similar kind of transformation with a small alteration - we contract the straight lines defining the $1_{\mathfrak{f}_2'}$ on the $L_2\times[0,1]$ side of $M$ while pushing $F$ through the $L_2$ boundary of $S_1$ to fill that side instead of the now-gone $1_{\mathfrak{f}_2'}$, then pull the $F$ through the $L_2$ boundary of $S_2$ while elongating a $1_{\mathfrak{f}_2}$ behind it to fill the $L_2\times[0,1]$ side of $M$.

To see that the above membrane-net description of $Z_3(M)$ agrees with the combinatorial version, recall that we can harmlessly mod out by progressive isotopies of the collars, which makes collar absorptions and all kinds of contractions/elongations trivial identifications. Then, by construction, the progressive quotient of the above membrane-net definition will manifestly coincide with the combinatorial definition for $Z_3(M)$ under the 2-functor equivalence from \ref{memcombagree2func}.

\subsubsection{Horizontal composition of pseudonatural transformations = gluing 3-manifolds along a boundary surface}\label{1-coend modification}

\begin{figure}[H]
    \includegraphics[width=1\textwidth]{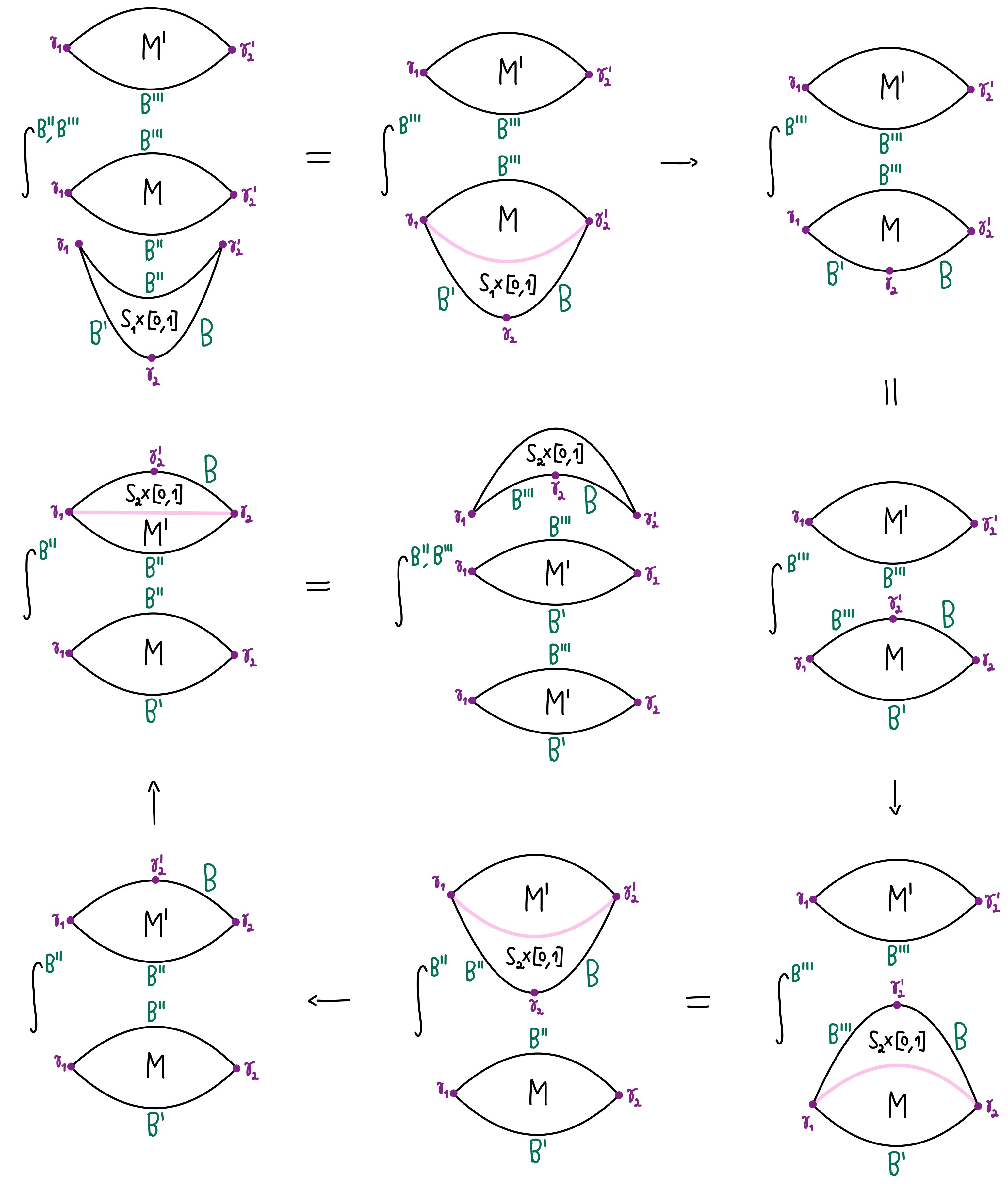}
    \centering{}\caption{$(Z_3(M')\circ Z_3(M))(\gamma_1,B)$ evaluated at $B'$ in the combinatorial setting, drawn using the notation we used to define $Z_3(M)(\gamma_1,B')$, obtained by composing the components $Z_3(M')(\gamma_1,B')\circ Z_3(M)(\gamma_1,B')$, spiraling inwards chronologically. We wish to eliminate the second and third natural isomorphisms (bottom-right corner together with the representations drawn above it and to its left) and shall only modify this part of the composition.}\label{composingMM'1}
\end{figure}

\begin{figure}[H]
    \includegraphics[width=0.99\textwidth]{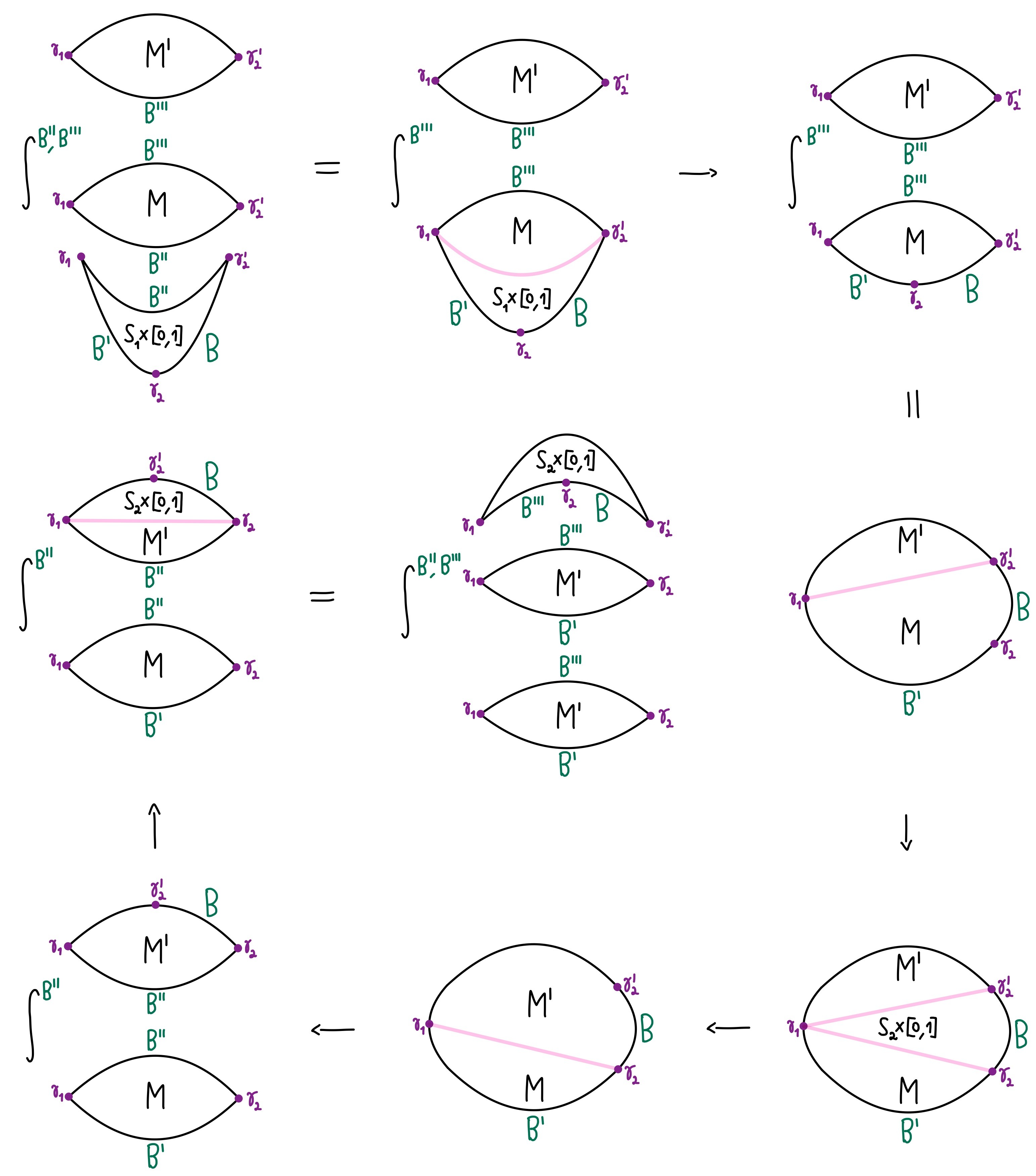}
    \centering{}\caption{We use the 1-coend formula to collapse the 1-representation in the bottom-right corner (as well the ones before and after it) from a 1-coend over intermediate BCs to the 1-representation assigned to the corresponding glued manifold, with the gluing region highlighted in transparent pink. Under this gluing, the second and third isomorphisms are internal isotopies of the pinched 3-cobordism together with a marking or unmarking of a certain $S_2\times[0,1]$-homeomorphic region. The second extends an $S_2\times[0,1]$ out of the corresponding collar of $M$ s.t. it swallows the $B$ on the boundary, while the third absorbs this $S_2\times[0,1]$ (as well as the $B$) into $M'$. To see that their composition acts trivially on the spaces of internal membrane-nets, note that any membrane net in $M$ can be isotoped before applying the second isomorphism such that none of its 2-morphism vertices lies in the region between the two pink lines after the second isomorphism, hence the third isomorphism will only absorb an identity membrane-net into  $M'$. We therefore find that we can completely erase the representation in the bottom-right corner as well as the one above and below it, remaining with the first and fourth isomorphisms, which compose exactly to $Z_3(M'\circ M)(\gamma_1,B)$.}\label{composingMM'2}
\end{figure}

Let:

\begin{equation}
    S_1\xRightarrow{M}S_2\xRightarrow{M'}S_3:L\to L'.
\end{equation}
be a pair of composable 3-cobordisms (pinched/with corners). We claim that $Z_3(M'\circ M)=Z_3(M')\circ Z_3(M)$ holds strictly. It is easy to see from our definitions (in either the membrane-net or combinatorial settings, and either the pinched or unpinched conventions) and from the argument used in \ref{gluing} that the 1-coend formula generalizes to the case of surfaces with boundary immediately in both the membrane-net and combinatorial settings, i.e.:

\begin{equation}
    Z_3(M'\circ M)(\mathfrak{f,f'})(F_1,F_3)=\int^{F_2}Z_3(M)(\mathfrak{f,f'})(F_1,F_2)\otimes Z_3(M')(\mathfrak{f,f'})(F_2,F_3)
\end{equation}

\begin{equation}
    Z_3(M'\circ M)(\gamma,\gamma')(B_1,B_3)=\int^{B_2}Z_3(M)(\gamma,\gamma')(B_1,B_2)\otimes Z_3(M')(\gamma,\gamma')(B_2,B_3)
\end{equation}
thus $Z_3(M'\circ M)(\mathfrak{f,f'})=(Z_3(M')\circ Z_3(M))(\mathfrak{f,f'})$ for any $\mathfrak{f}\in\mathcal{S}^\text{mem}(L),\ \mathfrak{f'}\in\mathcal{S}^\text{mem}(L')$ and similarly in the combinatorial case. As for the natural transformations $Z_3(M'\circ M)(\gamma,B),\ \left[Z_3(M')\circ Z_3(M)\right](\gamma,B)\ $, the proof that they coincide is also not particularly involved and is shown in figures \ref{composingMM'1}, \ref{composingMM'2} for the pinched convention in the combinatorial version and follows from a similar proof mutatis mutandis in the unpinched version. While the analogous property in the membrane-net setting follows from the equivalence between the two pictures, we can actually obtain an almost immediate proof in that setting by comparing compositions of interval isotopies (which form a contractible group(oid) as mentioned before).

\subsubsection{Transversal composition of pseudonatural transformations = stitching 3-manifolds along their sides}\label{transverse}

Let:

\begin{equation}
    M:S_1\Rightarrow S_2:L_1\to L_2,\quad M':S'_1\Rightarrow S'_2:L_2\to L_3
\end{equation}
be (pinched or unpinched) 3-cobordisms and consider their stitching along their $L_2\times[0,1]$ sides $M\bowtie M'$. We wish to construct an invertible modification $Z_3(M\bowtie M')\cong Z_3(M')*Z_3(M)$. We shall do so by first describing the latter pseudonatural transformation, then carefully identifying it with the former. We work in the membrane-net picture, as the combinatorial version follows from an analogous construction (or via the identification of the two pictures).

\paragraph{Unpacking $Z_3(M')*Z_3(M)$}

Since our 2-functors $Z_3(S_i),\ Z_3(S'_i)$ were defined in a profunctorial fashion (that is, using representations of the form $\mathcal{D\times E}^\text{op}\to\text{2Vect}$), the transversal composition $Z_3(M')*Z_3(M)$ should be a pseudonatural transformation between the 2-functors $Z_3( S_i')*Z_3(S_i)$ which output the following 2-representation when a representable $R_\mathfrak{f}$ is inserted:

\begin{equation}
\begin{split}
    (Z_3( S_i')*Z_3(S_i))(R_\mathfrak{f}) = \int^\mathfrak{f'}Z_3(S_i)(\mathfrak{f,f'}) \boxtimes Z_3(S_i')(\mathfrak{f'},\_) \\
    = \int^\mathfrak{f'}\mathcal{R}\text{sss}(S_i,\mathfrak{f,f'}) \boxtimes \mathcal{R}\text{sss}(S_i',\mathfrak{f'},\_)
\end{split}
\end{equation}
which is of course 2-functorial in $\_$ and in $\mathfrak{f}$\footnote{Hence (cocontinuously) 2-functorial in $R_\mathfrak{f}$, allowing us to plug in an arbitrary 2-representation $R$ of $\text{sss}(L_1)$.}. The 2-representation on the r.h.s is a 2-coend over $\mathfrak{f'}$, hence when some $\mathfrak{f''}$ is inserted it produces the 1-category $\int^\mathfrak{f'}\mathcal{R}\text{sss}(S_i,\mathfrak{f,f'}) \boxtimes \mathcal{R}\text{sss}(S_i',\mathfrak{f',f''})$ which has the following explicit description:

\begin{itemize}
    \item The set of objects consists of pairs of 1-representations $(R,R')$ where $R\in\mathcal{R}\text{sss}(S_i,\mathfrak{f},\mathfrak{f'})^0,\ R'\in\mathcal{R}\text{sss}(S'_i,\mathfrak{f'},\mathfrak{f''})^0$ and $\mathfrak{f'}\in\mathcal{S}^\text{mem}(L_2)$ is arbitrary.
    \item The spaces of 1-morphisms are generated under the 2-coend relations (see the appendix) by two types of 1-morphisms, with the first type being of the form $(\tau,\tau'):(R_1,R'_1)\to(R_2,R'_2)$ where $\tau\in\mathcal{R}\text{sss}(S_i,\mathfrak{f},\mathfrak{f'})^1_{R_1R_2}$ and $\tau'\in\mathcal{R}\text{sss}(S_i,\mathfrak{f'},\mathfrak{f''})^1_{R'_1R'_2}$.
    \item The second type of 1-morphism is of the form:
    \begin{equation}
        \beta^{RR'}_{\overline{F}}:(R\bowtie_\text{col}\overline{F},R')\to(R,\overline{F}\bowtie_\text{col}R')
    \end{equation}
    where $R\in\mathcal{R}\text{sss}(S_i,\mathfrak{f},\mathfrak{f'})^0,\ R'\in\mathcal{R}\text{sss}(S'_i,\mathfrak{f''},\mathfrak{f'''})^0$ and $\overline{F}\in\text{sss}(L)^1_{\mathfrak{f'},\mathfrak{f''}}$.
\end{itemize}
Explicitly, the pseudonatural transformation that we get by transversal composition $Z_3(M')*Z_3(M)$ should assign to every $\mathfrak{f}$ a 1-functor:

\begin{equation}
    (Z_3(M')*Z_3(M))(\mathfrak{f,f''}):\int^\mathfrak{f'}\mathcal{R}\text{sss}(S_1,\mathfrak{f,f'}) \boxtimes \mathcal{R}\text{sss}(S_1',\mathfrak{f',f''})\to\int^\mathfrak{f'}\mathcal{R}\text{sss}(S_2,\mathfrak{f,f'}) \boxtimes \mathcal{R}\text{sss}(S_2',\mathfrak{f',f''})
\end{equation}
and to every $\overline{F}:\mathfrak{f\to \overline{f}},\ \overline{F}'':\mathfrak{f''\to \overline{f}''}$ a pair of natural isomorphisms of 1-functors:

\begin{equation}
    (Z_3(M')*Z_3(M))(\mathfrak{f},\overline{F}''):(Z_3(M')*Z_3(M))(\mathfrak{f,\overline{f}''})\circ(\_\bowtie_\text{col}\overline{F}'')\Rightarrow(\_\bowtie_\text{col}\overline{F}'')\circ(Z_3(M')*Z_3(M))(\mathfrak{f,f''})
\end{equation}

\begin{equation}
    (Z_3(M')*Z_3(M))(\overline{F},\mathfrak{f''}):(Z_3(M')*Z_3(M))(\mathfrak{\overline{f},f''})\circ(\overline{F}\bowtie_\text{col}\_)\Rightarrow(\overline{F}\bowtie_\text{col}\_)\circ(Z_3(M')*Z_3(M))(\mathfrak{f,f''})
\end{equation}
that satisfy a couple of coherence laws. Using the list of data that we used for defining the 2-functors $Z_3(S'_i)*Z_3(S_i)$, the 1-functor $(Z_3(M')*Z_3(M))(\mathfrak{f,f''})$ is defined as follows:

\begin{itemize}
    \item $(Z_3(M')*Z_3(M))(\mathfrak{f,f''})$ takes a pair of 1-representations $(R,R')$ to $(Z_3(M)(\mathfrak{f,f'})(R),Z_3(M')(\mathfrak{f',f''})(R'))$.
    \item $(Z_3(M')*Z_3(M))(\mathfrak{f,f''})$ takes 1-morphisms of the first type $(\tau,\tau'):(R_1,R'_1)\to(R_2,R'_2)$ to:
    \begin{equation}
    \begin{split}
        (Z_3(M)(\mathfrak{f,f'})(\tau),Z_3(M')(\mathfrak{f',f''})(\tau')):(Z_3(M)(\mathfrak{f,f'})(R_1),Z_3(M')(\mathfrak{f',f''})(R'_1))\\\to(Z_3(M)(\mathfrak{f,f'})(R_2),Z_3(M')(\mathfrak{f',f''})(R'_2))
    \end{split}
    \end{equation}
    \item $(Z_3(M')*Z_3(M))(\mathfrak{f,f''})$ takes 1-morphisms of the second type $\beta^{RR'}_{\overline{F}}:(R\bowtie_\text{col}\overline{F},R')\to(R,\overline{F}\bowtie_\text{col}R')$ to:
    \begin{equation}
    \begin{split}
        \beta^{Z_3(M)(\mathfrak{f,f'})(R),Z_3(M')(\mathfrak{f',f''})(R')}_{\overline{F}}:(Z_3(M)(\mathfrak{f,f'})(R)\bowtie_\text{col}\overline{F},Z_3(M')(\mathfrak{f',f''})(R'))\\\to(Z_3(M)(\mathfrak{f,f'})(R),\overline{F}\bowtie_\text{col}Z_3(M')(\mathfrak{f',f''})(R')).
    \end{split}
    \end{equation}
\end{itemize}

To verify that this is truly a functor between the 2-coends, one must verify that it respects the 2-coend relations, of which the only nontrivial ones to check are the naturality of $\beta^{RR'}_{\overline{F}}$, which follows from the established functoriality properties of everything defined thus far. As for the natural isomorphisms $(Z_3(M')*Z_3(M))(\mathfrak{f},\overline{F}'')$ and $(Z_3(M')*Z_3(M))(\overline{F},\mathfrak{f''})$, these are defined using the analogous structure of $Z_3(M'),\ Z_3(M)$ respectively and don't interact with the stitchings (or the 2-coends) in interesting ways and so we omit them from the discussion.
\\
\\
\textbf{Object evaluation of $Z_3(M\bowtie M')$}

On the other hand, $Z_3(M\bowtie M')$ is a pseudonatural transformation between the 2-functors $Z_3(S_i\bowtie S'_i)$, which output the following 2-representation when a representable $R_\mathfrak{f}$ is inserted:

\begin{equation}
   (Z_3( S_i\bowtie S'_i))(R_\mathfrak{f}) = \mathcal{R}\text{sss}(S'_i\bowtie S_i,\mathfrak{f,f''})=\mathcal{R}\left(\int^\mathfrak{f'}\text{sss}(S_i,\mathfrak{f,f'}) \boxtimes \text{sss}(S_i',\mathfrak{f'},\_)\right).
\end{equation}

The 1-functor $Z_3(M\bowtie M')(\mathfrak{f,f''})$ and the natural 1-isomorphisms $Z_3(M\bowtie M')(\mathfrak{f},\overline{F}''),\ Z_3(M\bowtie M')(\overline{F},\mathfrak{f''})$ are then defined as described in \ref{Z_3(M)mem}.

\paragraph{$\int\mathcal{R}\xrightarrow{\cong}\mathcal{R}\int$}\label{integrating representation categories}

To construct a modification between the two pseudonatural transformations, we must first identify their source and target 2-functors through the equivalence:

\begin{equation}
   \int^\mathfrak{f'}\mathcal{R}\text{sss}(S_i,\mathfrak{f,f'}) \boxtimes \mathcal{R}\text{sss}(S_i',\mathfrak{f'},\_) \cong \mathcal{R}\left(\int^\mathfrak{f'}\text{sss}(S_i,\mathfrak{f,f'}) \boxtimes \text{sss}(S_i',\mathfrak{f'},\_)\right)=\mathcal{R}\text{sss}(S_i\bowtie S'_i,\mathfrak{f,f''})
\end{equation}
that we mentioned in \ref{2-coend formula} without describing it explicitly. We shall do so now. Given an object in the l.h.s, i.e. a pair of 1-representations $(R,R')$ of the surface skein selvage categories, we can form an object in the r.h.s (i.e. a 1-representation of the 2-coend $\text{sss}(S_i\bowtie S'_i,\mathfrak{f,f''})$) as follows:

\begin{equation}
    (R,R')\mapsto \int^{F,F'} \text{sss}(S_i\bowtie S'_i,\mathfrak{f,f''})(\_,F\bowtie F')\otimes R(F)\otimes R'(F'),
\end{equation}
which is another example of a \emph{left kan extension}\footnote{see \ref{HigherKan}}. The r.h.s is clearly functorial in $R,R'$ separately (that is, regarded as an element $(R,R')$ in a product category rather than a 2-coend: natural transformations $(\tau,\tau')$ of the 1-representations $R,R'$ act on the r.h.s "pointwise" (i.e. via $\int^{F,F'}1_{(R,R')\to \int^{F,F'} \text{sss}(S_i\bowtie S'_i,\mathfrak{f,f''})(\_,F\bowtie F')}\otimes\tau(F)\otimes\tau'(F')$). It also interpolates between the natural right (left) action of $\text{sss}(L_2)$ on the l.h.s and it's natural action on the r.h.s, for instance for an $\overline{F}:\mathfrak{f'}\to\overline{\mathfrak{f}}'$ we have:

\begin{equation}
\begin{split}
    (R,\overline{F}\bowtie_\text{col}R')\mapsto\int^{F,F'} \text{sss}(S_i\bowtie S'_i,\mathfrak{f,f''})(\_,F\bowtie F')\otimes R(F)\otimes (\overline{F}\bowtie_\text{col}R')(F')\\ =\int^{F,F',F''} \text{sss}(S_i\bowtie S'_i,\mathfrak{f,f''})(\_,F\bowtie F')\otimes R(F)\otimes \text{sss}(S_i',\mathfrak{f'},\mathfrak{f''})(F',\overline{F}\bowtie_\text{col}F'')\otimes R(F'')\\ =\int^{F,F''} \text{sss}(S_i\bowtie S'_i,\mathfrak{f,f''})(\_,F\bowtie(\overline{F}\bowtie_\text{col}F''))\otimes R(F)\otimes R(F'')
\end{split}
\end{equation}

\begin{equation}
\begin{split}
    (R\bowtie_\text{col}\overline{F},R')\mapsto\int^{F,F'} \text{sss}(S_i\bowtie S'_i,\mathfrak{f,f''})(\_,F\bowtie F')\otimes (R\bowtie_\text{col}\overline{F})(F)\otimes R'(F')\\ =\int^{F,F',F''} \text{sss}(S_i\bowtie S'_i,\mathfrak{f,f''})(\_,F\bowtie F')\otimes \text{sss}(S_i',\mathfrak{f},\overline{\mathfrak{f}}')(F',F''\bowtie_\text{col}\overline{F})\otimes R(F'')\otimes R(F')\\ =\int^{F',F''} \text{sss}(S_i\bowtie S'_i,\mathfrak{f,f''})(\_,(F''\bowtie_\text{col}\overline{F})\bowtie F')\otimes R(F'')\otimes R(F')
\end{split}
\end{equation}
Finally, we get from the above property that it is also canonically functorial under an application of $\beta^{RR'}_{\overline{F}}:(R,\overline{F}\bowtie_\text{col} R')\to(R\bowtie_\text{col}\overline{F},R')$, taking it to the linear action on the r.h.s defined by postcomposing the $\text{sss}(S_i\bowtie S'_i,\mathfrak{f,f''})(\_,F\bowtie (\overline{F}\bowtie_\text{col}F'))$ spaces with $\beta^{FF'}_{\overline{F}}$.

\paragraph{Applying $\int\mathcal{R}\cong\mathcal{R}\int$ to $Z_3(M')*Z_3(M)$}

\begin{figure}[H]
    \includegraphics[width=0.8\textwidth]{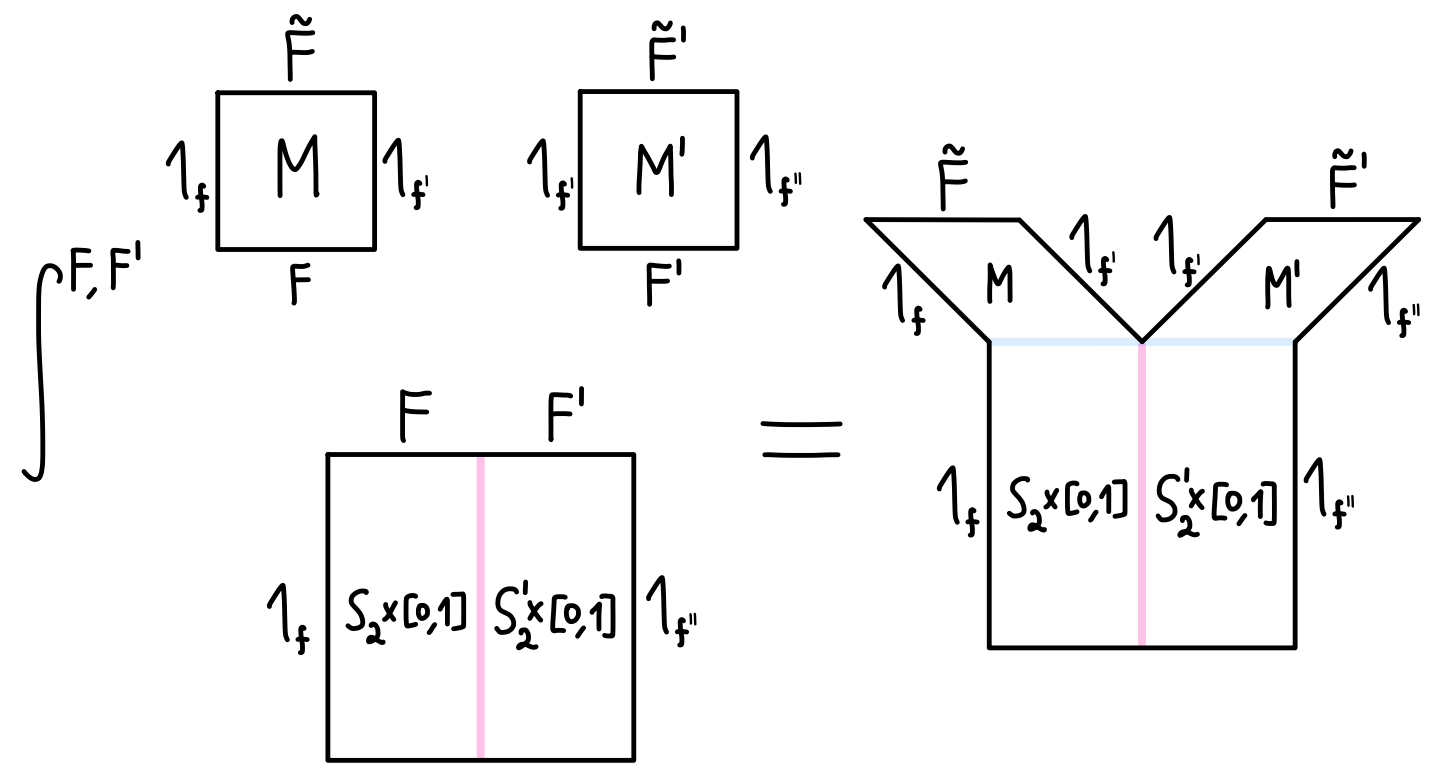}
    \centering{}\caption{The action of $(Z_3(M')*Z_3(M))(\mathfrak{f,f''})$ on a pair of boundary foams $\tilde{F},\tilde{F}$, drawn schematically one dimension down. The 1-functor $(Z_3(M')*Z_3(M))(\mathfrak{f,f''})$ takes $\tilde{F},\tilde{F}$ to the 1-representation defined by the 1-coend on the left, where the source of the $(S_2\times[0,1])\bowtie (S'_2\bowtie[0,1])$ is the input of the 1-representation. By the 1-coend formula, this is the same as the 1-representation drawn on the right, gluing the three 3-cobordisms as in the figure, where the soft aqua/cyan lines mark the gluing region.}\label{transverseobjects}
\end{figure}

Under the above $\int\mathcal{R}\cong\mathcal{R}\int$ equivalence, the transversal composition $Z_3(M')*Z_3(M)$ can be viewed as a pseudonatural transformation:

\begin{equation}
    Z_3(M')*Z_3(M):\mathcal{R}\text{sss}(S_1\bowtie S'_1,\mathfrak{f,f''})\to \mathcal{R}\text{sss}(S_2\bowtie S'_2,\mathfrak{f,f''})
\end{equation}
which we now describe. The 1-functor $(Z_3(M')*Z_3(M))(\mathfrak{f,f''})$ is defined on the full subcategory of representables as follows:

\begin{enumerate}
    \item $(Z_3(M')*Z_3(M))(\mathfrak{f,f''})$ takes a representable $R_{\tilde{F}\bowtie \tilde{F}'}$ to:
    \begin{equation}
        \int^{F,F'} \text{sss}(S_2\bowtie S'_2,\mathfrak{f,f''})(\_,F\bowtie F')\otimes Z_3(M)(\mathfrak{f,f'})(\tilde{F})(F)\otimes Z_3(M')(\mathfrak{f',f''})(\tilde{F}')(F')
    \end{equation}
    where $\mathfrak{f'}$ is the seam foam on $L_2$ shared by $\tilde{F},\tilde{F}'$. By the 1-coend formula, this is just the 2-representation shown in figure \ref{transverseobjects}.
    \item $(Z_3(M')*Z_3(M))(\mathfrak{f,f''})$ takes a 1-morphism of first type $\psi\bowtie\psi':\tilde{F}_1\bowtie\tilde{F}_1'\to\tilde{F}_2\bowtie\tilde{F}_2'$ (viewed as the natural transformation of 1-representations $R_{\psi\bowtie\psi'}:R_{\tilde{F}_1\bowtie \tilde{F}'_1}\to R_{\tilde{F}_2\bowtie \tilde{F}'_2}$) to\footnote{Note that we are using Yoneda here as we are assuming all pairs of natural transformations $(\tau,\tau'):(R_{\tilde{F}_1},R_{\tilde{F}'_1})\to(R_{\tilde{F}_2},R_{\tilde{F}'_2})$ are of the form $(R_\psi,R_{\psi'})$, which is the natural transformation that acts on the $R_{\tilde{F}_1}(\_)=\text{Hom}(\_,\tilde{F}_1)$ factor by $\psi$ postcomposition and on the other factor by $\psi'$ postcomposition.}:
    \begin{equation}
        \int^{F,F'} 1_{\text{sss}(S_2\bowtie S'_2,\mathfrak{f,f''})(\_,F\bowtie F')}\otimes Z_3(M)(\mathfrak{f,f'})(\psi)(F)\otimes Z_3(M')(\mathfrak{f',f''})(\psi')(F')
    \end{equation}
    \item $(Z_3(M')*Z_3(M))(\mathfrak{f,f''})$ takes a 1-morphism of second type $\beta^{\tilde{F}\tilde{F}'}_{\overline{F}}:\tilde{F}\bowtie(\overline{F}\bowtie_\text{col}\tilde{F}')\to(\tilde{F}\bowtie_\text{col}\overline{F})\bowtie\tilde{F}'$ to:
    \begin{equation}
        \int^{F,F'} (\_\circ \beta^{FF'}_{\overline{F}})\otimes 1_{Z_3(M)(\mathfrak{f,f'})(\tilde{F})(F)}\otimes 1_{Z_3(M')(\mathfrak{f',f''})(\tilde{F}')(F')}
    \end{equation}
\end{enumerate}

As for the natural isomorphisms of 1-functors $(Z_3(M')*Z_3(M))(\mathfrak{f},\overline{F}''),\ (Z_3(M')*Z_3(M))(\overline{F},\mathfrak{f}'')$, as mentioned before these don't interact interestingly with the stitching so we will omit them from the present discussion.

\paragraph{The zipping modification}\label{zipping modification}

\begin{figure}[H]
    \includegraphics[width=0.8\textwidth]{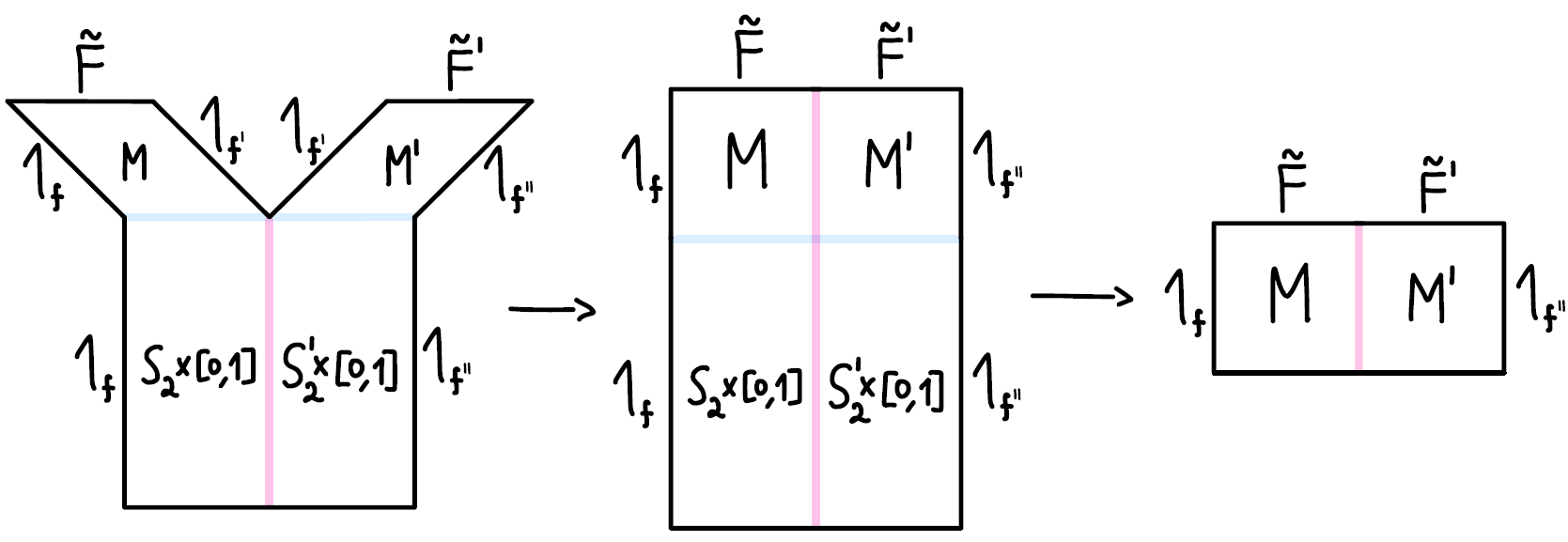}
    \centering{}\caption{The natural isomorphism $Z_3(M,M')(\mathfrak{f,f''})$. We begin with the 1-functor $(Z_3(M')*Z_3(M))(\mathfrak{f,f''})$ evaluated at $\tilde{F},\tilde{F}'$ (which in particular specify a shared seam foam $\mathfrak{f'}\in\mathcal{S}^\text{mem}(L_2)$), obtaining the 1-representation on the left. We should now provide a natural isomorphism of 1-representations that commutes with the action of $\psi:\tilde{F}\to F,\ \psi':\tilde{F}'\to F'$s. The latter is defined by first applying the natural isomorphism that stitches the two $1_{\mathfrak{f'}}$-labeled $L_2\times[0,1]$ cylinders to obtain the 1-representation in the center of the figure, then absorbing the $(S_2\times[0,1])\bowtie(S_2'\times[0,1])$ cylinder into the collar of $M\bowtie M'$ to get the 1-representation on the right. While it's not manifest that the natural transformation that stitches the $1_{\mathfrak{f'}}$s is invertible, this can be easily confirmed: membrane-nets on the 3-cobordism at the center of the figure always admit foam representatives that don't intersect the upper pink segment (which represents the stitching region around the upper $L_2\times[0,1]$), and all local relations relating such representatives can be performed outside a tubular neighbor of the $L_2\times[0,1]$ represented by this upper pink segment. $Z_3(M,M')(\mathfrak{f,f''})$ can also be interpreted as a certain 4-cobordism, which we introduce in \ref{zip4cob}}\label{whiskerator}
\end{figure}

Now that we have unpacked the pseudonatural transformation and compared their source and target 2-functors directly, we can define an invertible modification between them denoted $Z_3(M,M')$. To define a modification, the data we need to provide is simply a collection of natural transformations of 1-functors:

\begin{equation}
    Z_3(M,M')(\mathfrak{f,f''}):(Z_3(M')*Z_3(M))(\mathfrak{f,f''})\to Z_3(M\bowtie M')(\mathfrak{f,f''})
\end{equation}
indexed by $\mathfrak{f,f''}$, s.t. the $Z_3(M,M')(\mathfrak{f,f''})$ will commute with the $\text{sss}(L_1),\text{sss}(L_3)$ action (more precisely they should interpolate between the natural isomorphisms of 1-functors provided by $(Z_3(M')*Z_3(M)),\ Z_3(M\bowtie M')$, which can be easily checked as these don't interact with the stitching while $Z_3(M,M')$ will \emph{only} interact with the stitching region). For $Z_3(M,M')$ to be an \emph{invertible} modification (i.e. an isomorphism/equivalence of pseudonatural transformations), we must demand that the components $Z_3(M,M')(\mathfrak{f,f''})$ be natural \emph{isomorphisms} of 1-functors. The components are defined in figure \ref{whiskerator} and indeed satisfy these properties.

Due to the above visual description, we shall refer to $Z_3(M,M')$ as the \emph{zipping modification} of $M,M'$.

\subsubsection{The modifications $Z_3(C)$}
Let:

\begin{equation}
    C:M\Rrightarrow M':S\Rightarrow S':L\to L'
\end{equation}
be a (pinched or unpinched) 4-cobordism. $Z_3$ should assign to it a modification:

\begin{equation}
    Z_3(C):Z_3(M)\Rrightarrow Z_3(M'):Z_3(S)\Rightarrow Z_3(S'):Z_3(L)\to Z_3(L')
\end{equation}
which in components means a collection of modifications between pseudonatural transformations of 2-representations of $\text{sss}(L')_\text{red}$:

\begin{equation}
    Z_3(C)(R):Z_3(M)(R)\Rightarrow Z_3(M')(R):Z_3(S)(R,\_)\to Z_3(S)(R,\_)
\end{equation}
indexed by $R\in Z_3(L)$ (i.e. 2-reps of $\text{sss}(L)_\text{red}$), or more explicitly a collection of natural isomorphisms of 1-functors indexed by pairs of 2-reps $(R,R')$ of $\text{sss}(L)_\text{red},\ \text{sss}(L')_\text{red}$ (respectively):

\begin{equation}
    Z_3(C)(R)(R'):Z_3(M)(R)(R')\Rightarrow Z_3(M')(R)(R'):Z_3(S)(R,R')\to Z_3(S)(R,R')
\end{equation}
s.t. they interpolate between the natural isomorphisms $Z_3(M)(\tau)(R'),\ Z_3(M)(R)(\tau')$ and $Z_3(M')(\tau)(R'),\ Z_3(M')(R)(\tau')$ (respectively) for all pseudonatural transformations of 2-reps $\tau\in Z_3(L)^1,\ \tau'\in Z_3(L')^1$. As usual, it suffices to define things on the subcategory of representables (so we replace $R$s with $\mathfrak{f}$s and $\tau$s with $B$s) and extend to arbitrary 2-reps via cocontinuity (i.e. by taking 2-coends). (Even more) explicitly, then, we need to specify a collection of natural isomorphisms of 1-functors:

\begin{equation}
    Z_3(C)(\mathfrak{f},\mathfrak{f}'):Z_3(M)(\mathfrak{f},\mathfrak{f}')\Rightarrow Z_3(M')(\mathfrak{f},\mathfrak{f}'):Z_3(S)(\mathfrak{f},\mathfrak{f}')\to Z_3(S)(\mathfrak{f},\mathfrak{f}')
\end{equation}
indexed by $\mathfrak{f}\in\text{sss}(L)^0,\ \mathfrak{f'}\in\text{sss}(L')^0$ that satisfy modification naturality:

\begin{equation}
    \left(Z_3(S_2,\mathfrak{f;f',f''})(F)\circ Z_3(C)(\mathfrak{f,f''})\right)\cdot Z_3(M)(\mathfrak{f},F)= Z_3(M')(\mathfrak{f},F)\cdot\left(Z_3(C)(\mathfrak{f,f''})\circ Z_3(S_1,\mathfrak{f;f',f''})(F))\right)
\end{equation}
for every $F\in\mathcal{B}^\text{mem}(L'\times[0,1],\mathfrak{f',f''})$ and $\mathfrak{f}\in\mathcal{S}^\text{mem}(L)$, and satisfy an analogous identity for the boundary foams on $L\times[0,1]$. Let us construct these $Z_3(C)(\mathfrak{f},\mathfrak{f}')$s and show that they indeed satisfy the desired identity.

In both the pinched and unpinched cases, we will define the $F\in\mathcal{B}^\text{mem}(S,\mathfrak{f,f'}),\ F'\in\mathcal{B}^\text{mem}(S',\mathfrak{f,f'})$ component of the natural transformation $Z_3(C)(\mathfrak{f,f'})$ to be:

\begin{equation}
    Z_3(C)(\mathfrak{f,f'})(F,F')\coloneqq U(C,F,F'):\mathcal{H}(M,F,F')\to\mathcal{H}(M',F,F')
\end{equation}
and recall that we indeed defined $Z_3(M)(\mathfrak{f,f'})(F,F')=\mathcal{H}(M,F,F')$ (and similarly for $M'$). The above definition commutes with the action of membrane-nets $\psi:F\to\tilde{F},\ \psi':F'\to\tilde{F}'$, as can be seen in the pinched case by a simple isotopy of $\partial C$ pushing the membrane-net from source ($M$) to target ($M'$), and in the unpinched case by contracting the straight lines defining the corresponding side of $C$ using an isotopy then expanding straight lines from the other side of the membrane-net (overall moving the membrane-net from the source/target of $M$ to the source/target of $M'$). Luckily we don't have to be that careful when isotoping inside $\partial C$ as the matrix element obtained by placing a membrane-net on $\partial C$ and computing the state sum is just a number strictly invariant under such isotopies. Thus, the components $Z_3(C)(\mathfrak{f,f'})(\_,\_)$ furnish a natural transformation of 1-functors.

Finally, we must verify the modification naturality, which in the membrane-net setting follows almost immediately from the invariance of $U(C)(\_)$ under self isotopies of $C$ (even those that move the boundary labelings around), so precomposing/postcomposing $C$ with a 4-cylinder that just performs such an isotopy does not affect the value of the path integral $U(C)(\_)$.

\subsubsection{$Z_3(C)$ coherences: attaching spacetime slices = composition of time evolution operators, and the commutation of 4-cobordisms with zippings}

Since we have $U(C\cdot C')=U(C)\cdot U(C')$, and the $U$ maps are the components of the modifications $Z_3(C),\ Z_3(C')$, we automatically get $Z_3(C\cdot C')=Z_3(C)\cdot Z_3(C')$.

\begin{figure}[H]
    \includegraphics[width=0.5\textwidth]{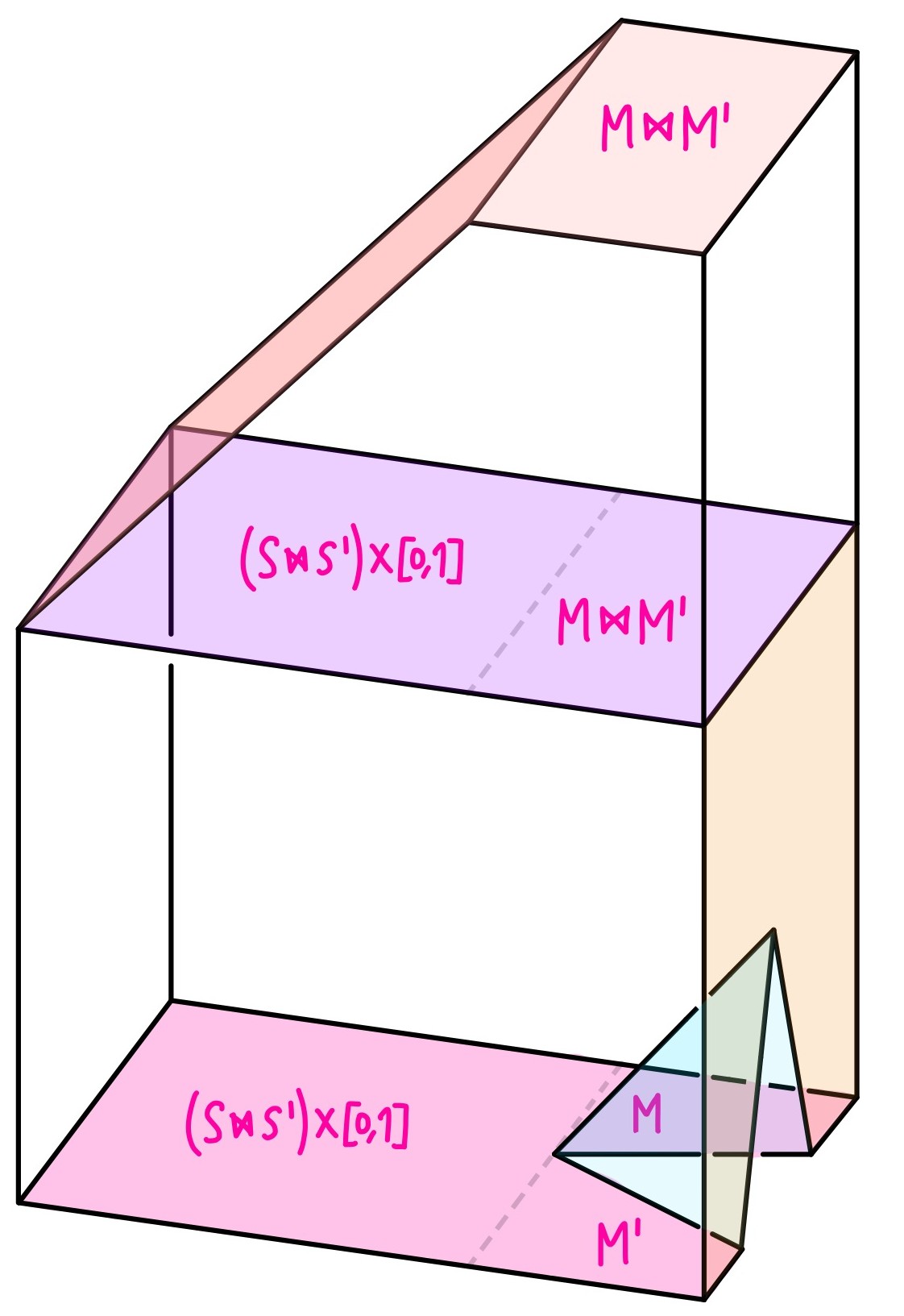}
    \centering{}\caption{The zipping 4-cobordism $C^\text{zip}_{M,M'}$, going from bottom to top, drawn schematically one dimension down. The highlighted purple horizontal rectangle marks the attaching region of the two cobordisms corresponding to the two modifications making up $Z_3(M,M')$, and the rest of the highlighted polygons mark different regions in $\partial C^\text{zip}_{M,M'}$ (with some regions left unhighlighted). The horizontal top and bottom polygons are the source and target of $C^\text{zip}_{M,M'}$ hence carry the two membrane-nets between which we wish to compute a matrix element, while the rest of the boundary carries identity membrane-nets as usual. As for the two triangles near the bottom, their edges all correspond to $1_\mathfrak{f'}$, and we assume the interior of each triangle is a unitor $1_\mathfrak{f'}\bowtie1_\mathfrak{f'}\Rightarrow1_\mathfrak{f'}$.}\label{zip4cob}
\end{figure}

For $Z_3$ to be a 3-functor we must also demand:

\begin{equation}\label{zipping commutation}
    Z_3(C_1\bowtie C_2)\cdot Z_3(M_1,M_2)= Z_3(M'_1,M'_2)\cdot (Z_3(C_2)*Z_3(C_1))
\end{equation}
for every $C_i:M_i\to M'_i$. This can be seen by viewing $Z_3(M_1,M_2)$ and $Z_3(M'_1,M'_2)$ as the maps assigned\footnote{By the usual state sum/$U$ construction} to the \emph{zipping 4-cobordisms} $C^\text{zip}_{M_1,M_2},\ C^\text{zip}_{M'_1,M'_2}$ depicted in figure \ref{zip4cob}, then using the vertical functoriality of $Z_3$ to rewrite \ref{zipping commutation} as:

\begin{equation}
    Z_3\left((C_1\bowtie C_2)\cdot C^\text{zip}_{M_1,M_2}\right)=Z_3\left(C^\text{zip}_{M'_1,M'_2}\cdot \left(Z_3(C_2)*Z_3(C_1)\right)\right)
\end{equation}
which holds since the 4-cobordisms corresponding to the two sides of this equation are diffeomorphic in a way that respects the boundary labelings.

\subsubsection{Collecting everything into a trifunctor $Z_3$}\label{trifunctor}

In previous sections, we described the many structure morphisms and coherences needed for defining a 3-functor $Z_3$. In this section we will show that they assemble into a weak 3-functor, also known as a trifunctor, in the algebraic sense of \cite{Gur06}. We will also use \cite{Gur06}'s notation for the various structure morphisms of tricategories and trifunctors, namely $\chi,\iota,\omega,\gamma,\delta,a,l,r,\pi,\mu,\lambda,\rho$. We will use the membrane-net picture, with the combinatorial version following through the many equivalences established in previous sections, most notably including \ref{2catequiv} and \ref{memcombagree2func}. We will be more careful than before in our various identifications, tracking all canonical isomorphisms that together make up the structure maps of the trifunctor. We will make frequent use of the fact that transfors between representation categories and between Kan extensions of transfors of those categories are completely determined by their evaluations at representables, extended to non-representables by the unique morphisms supplied by (higher) universal properties. We will also make implicit use of the universal property distinguishing 1-,2-coends among extra(pseudo)natural transformations, see \ref{universal}.

\paragraph{A bit more on the source and target tricategories of $Z_3$}

As described in \ref{sec:cats}, the source of $Z_3$ is the tricategory $\text{Bord}_{4,3,2,1}$, which has as its objects closed 1-manifolds, as its 1-morphisms 2-cobordisms, as its 2-morphisms 3-cobordisms and as its 3-morphisms diffeomorphism classes of 4-cobordisms rel boundary. The target $3\text{Vect}$ has cocomplete linear 2-categories as objects, cocontinuous linear pseudofunctors as 1-morphisms, and pseudonatural transformations and modficications as 2-morphisms and 3-morphisms (respectively). There are other good candidates for a target category as described in \ref{sec:cats}, all of which work with our general constructions, and we could also restrict the model described in this paragraph to the full subcategory on "cofree" linear 2-categories, i.e. linear 2-categories of the form $\mathcal{RT}$ for some $\mathcal{T}$. $3\text{Vect}$ is a subcategory the ambient tricategory of bicategories, pseudofunctors, pseunatural transformations and modifications which is treated in detail in the literature, say in \cite{Gur06} or \cite{JY21}. The structure morphisms $a,l,r,\pi,\mu,\lambda,\rho$ of this ambient tricategory are built from identities and from the structure morphisms (compositors, unitors, naturality morphisms) of the involved pseudofunctors and pseudonatural transformations. Note, in particular, that since bicategories and pseudofunctors form an ordinary 1-categrot $\text{Bicat}^{0,1}$, the composition of pseudofunctors $*$ is strictly unital and associative. The structure 1-,2-morphisms of $\text{Bord}_{4,3,2,1}$ are given by mapping cylinders of the canonical diffeomorphisms governing associativity of gluings and collar absorptions, where its structure 3-morphisms are given by mapping cylinders depicting the isotopies that relate different compositions of the former diffeomorphisms with the same targets, and the cohrences follow immediately from the diffeomorphisms rel boundary of the latter mapping cylinders. We do not provide a detailed description of $\text{Bord}_{4,3,2,1}$ as a tricategory beyond this, and we refer the reader to \cite{SP09} for a bicategorical analogue and to \cite{Lur09} or \cite{CS19} for an $(\infty,n)$-categorical analogue. Nevertheless, our constructions are agnostic to the specific model of $\text{Bord}_{4,3,2,1}$ and should fit into any reasonable definition. 

\textbf{Remark on models for $\text{Bord}_{4,3,2,1}$}: Note that instead of working with a model for $\text{Bord}_{4,3,2,1}$ consisting of abstract cobordisms as in \ref{abstract corners} (which requires the use of mapping cylinder associators), we could work with a model of cobordisms embedded in $\mathbb{R}^\infty\coloneqq\text{Colim}_n\mathbb{R}^n$. Specifically, the objects would be closed 1-dimensional (PL) submanifolds $L\subseteq\mathbb{R}^\infty$, 1-morphisms would be (PL) 2-cobordisms in $\mathbb{R}^\infty\times[0,a]$ (so that 2-cobordisms come with the extra data of a certain "length" $a>0$, and the product structure determines the collars), 2-morphisms would be (PL) 3-cobordisms in $\mathbb{R}^\infty\times[0,a]\times[0,b]$ (so that 3-cobordisms also come with the data of a "height", their collars are determined by this product structure, and $a$ is the larger of the two lengths of among the source and target of $M$), and 3-morphisms are still diffeomorphism classes rel boundary of 4-cobordisms instead of specific embeddings. The composition operations of 1-,2-morphisms then become translation + union, which is strictly associative, though unitors remain weak and are defined by collar absorptions (they are given by the 3-cobordism that linearly contracts the identity 2-cobordism $L\times[0,1]$ along its height while fixing the non-identity 2-cobordism). Transversally composing (i.e. stitching) 2-morphisms $M\bowtie M'$ is done by first rescaling the one of smaller height to the height of the other, then translating $M'$ along the second coordinate (the "length" of 2-cobordisms) at each height by the length of $M$ at that height, then taking a union. There is then also a nontrivial interchange diffeomorphism $\left(M_1\bowtie M_2\right)\circ\left(M_3\bowtie M_4\right)\xrightarrow[\cong]{\phi}\left(M_1\circ M_3\right)\bowtie\left(M_2\circ M_4\right)$ given by the corresponding rescaling, and its mapping cylinder is the interchanger of tricategory (which famously survives strictification in general). This embedded approach is taken in many works in the literature, say \cite{Lur09,Sch14,GMTW09} and especially \cite{CS19}.

\paragraph{The data defining the trifunctor}\label{data of a trifunctor}

We will now expand on the data defining the trifunctor $Z_3$ in terms of our previous constructions:

\begin{itemize}
    \item \textbf{Objects}: To an object $L$, $Z_3$ assigns the 2-category $Z_3(L)=\mathcal{R}\text{sss}(L)$ from \ref{step 1 of ccc(L)},\ref{dagaz},\ref{step 3 of ccc(L)},\ref{step4},\ref{step 5 of ccc(L)}.
    \item \textbf{Hom pseudofunctors $Z_3(L,L')$}: To a pair of objects $L,L'$ we must assign a pseudofunctor on the corresponding hom 2-categories $Z_3(L,L'):\left(\text{Bord}_{4,3,2,1}\right)^{1,2,3}_{L,L'}\to\left(3\text{Vect}\right)^{1,2,3}_{Z_3(L),Z_3(L')}$. We define the evaluations of $Z_3(L.L')$ on 1-,2-,3-morphisms $S,M,C$ of $\text{Bord}_{4,3,2,1}$ by taking them to $Z_3(S),Z_3(M),Z_3(C)$, we define its compositor to be the invertible modification constructed in \ref{1-coend modification} (which was strict up to the canonical equivalence that we call the "1-coend formula") and we define its unitor to be the co-Yoneda modification that identifies the identity pseudonatural transformation $1_{Z_3(S)}$ with the Kan extension of $Z_3(S\times[0,1])$ (note that indeed $Z_3(S\times[0,1],F,F')$ was given by $\mathcal{H}(S\times[0,1],F,F')=\text{Hom}_{\text{sss}(S)}(F,F')$, so $Z_3(S\times[0,1],\_,\_)$ was indeed the profunctor induced from the identity functor of $Z_3(S)$).
    \item \textbf{The global compositor $\chi$} To a pair of 1-morphisms $L\xrightarrow{S_1}L'\xrightarrow{S_2}L''$ we must assign a pseudonatural equivalence:
    \begin{equation}
        \chi_{S_1,S_2}:Z_3(S_2)*Z_3(S_1)\xRightarrow{\cong} Z_3(S_1\bowtie S_2).
    \end{equation}
    We define the $\chi_{S_1,S_2}$ evaluation on representables $R_{\mathfrak{f}}$ to be the 2-coend equivalence constructed in \ref{2-coend formula} together with the $\int\mathcal{R}\cong\mathcal{R}\int$ equivalence of \ref{integrating representation categories}. Explicitly, after applying $\int\mathcal{R}\cong\mathcal{R}\int$, the source and target of $\chi_{S_1,S_2}(R_\mathfrak{f})$ are the 2-representations $\mathcal{R}\left(\int^\mathfrak{f}\text{sss}(S_1,\mathfrak{f,f'})\boxtimes\text{sss}(S_2,\mathfrak{f'},\_)\right)$ and $\mathcal{R}\left(\text{sss}(S_1\bowtie S_2,\mathfrak{f},\_)\right)$, so that the data of $\chi_{S_1,S_2}(R_\mathfrak{f})$ reduces to a collection of (1-)equivalences:
    \begin{equation}
        \int^\mathfrak{f}\text{sss}(S_1,\mathfrak{f,f'})\boxtimes\text{sss}(S_2,\mathfrak{f'},\mathfrak{f''})\xrightarrow{\cong}\text{sss}(S_1\bowtie S_2,\mathfrak{f,f''})
    \end{equation}
    which we defined by taking $(F_1,F_2)\mapsto F_1\bowtie F_2$ and $\beta_f\mapsto\alpha_f$ (where the latter are the 2-coend generator of \ref{explicit} and the sliding morphism from \ref{2-coend formula}, respectively), which strictly commutes with the actions of cylinder states $F_1'\to F_1,\ F_2\to F_2'$. Further, to a pair of 3-cobordisms $M_i:S_i\Rightarrow S_i'$ we must assign a naturality modification:
    \begin{equation}
        \chi_{M_1,M_2}:\chi_{S_1',S_2'}\circ\left(Z_3(M_2)*Z_3(M_1)\right)\Rrightarrow Z_3(M_2\bowtie M_1)\circ\chi_{S_1,S_2}
    \end{equation}
    which we define to be the zipping modification $Z_3(M_1,M_2)$ of \ref{zipping modification}. Overall, since the above components are equivalences and invertible (respectively), they assemble into the components of a candidate (adjoint) equivalence:
    \begin{equation}
        \chi_{L,L',L''}:Z_3(\_)*Z_3(\_)\xRightarrow{\cong}Z_3(\_\bowtie\_):(\text{Bord}_{4,3,2,1})^{1,2,3}_{L,L'}\times(\text{Bord}_{4,3,2,1})^{1,2,3}_{L',L''}\to\left(3\text{Vect}\right)^{1,2,3}_{Z_3(L),Z_3(L'')}
    \end{equation}
    whose pseudonaturality has to be established.
    \item \textbf{The unitality pseudonatural equivalence $\iota$}: To an object $L$, we must assign a pseudonatural equivalence $\iota_L:1_{Z_3(L)}\xRightarrow{\cong}Z_3(L\times[0,1])$. Since the r.h.s was defined to be the 2-Kan extension of the hom 2-profunctor $\text{sss}(L\times[0,1],\_,\_)=\text{Hom}_{\text{sss}(L)}(\_,\_)$, $\iota_L$ can be defined as the 2-co-Yoneda equivalence. Note that in the combinatorial version of $Z_3$ there would have been a subtle issue with Cauchy completions here, which can be resolved by invoking the equivalence with the membrane-net version that we described in \ref{memcombagree2func} (and indeed the subtle Cauchy issue was treated in constructing the object-level equivalence of the two pictures in \ref{2catequiv}, a preliminary to \ref{memcombagree2func}).
    \item \textbf{The associativity modification $\omega$} To every triple $L\xrightarrow{S_1}L'\xrightarrow{S_2}L''\xrightarrow{S_3}L'''$, the trifunctor $Z_3$ must assign an invertible modification $\omega_{S_1,S_2,S_3}$:
    \begin{equation}
        \omega_{S_1,S_2,S_3}:\chi_{S_3\bowtie\left(S_2\bowtie S_1\right)}\circ\left(1_{Z_3(S_3)}*\chi_{S_1,S_2}\right)\xRrightarrow{\cong}Z_3(a_{S_1,S_2,S_3})\circ\chi_{\left(S_3\bowtie S_2\right)\bowtie S_1}\circ\left(\chi_{S_3,S_2}*1_{Z_3({S_1)}}\right).
    \end{equation}
    On a representable $R_\mathfrak{f}$, the data defining such a $\omega_{S_1,S_2,S_3}(R_{\mathfrak{f}})$ is an invertible modification of 2-representations, i.e. a collection of natural isomorphisms:
    \begin{equation}
        \chi_{S_3\bowtie\left(S_2\bowtie S_1\right)}\circ\left(1_{Z_3(S_3)}*\chi_{S_1,S_2}\right)(\mathfrak{f,f'})\xRightarrow{\omega_{S_1,S_2,S_3}(\mathfrak{f,f'})}Z_3(a_{S_1,S_2,S_3})\circ\chi_{\left(S_3\bowtie S_2\right)\bowtie S_1}\circ\left(\chi_{S_3,S_2}*1_{Z_3({S_1)}}\right)(\mathfrak{f,f'}).
    \end{equation}
    Since the associator $a_{S_1,S_2,S_3}$ is the mapping cylinder on the unique diffeomorphism $\phi:(S_3\bowtie S_2)\bowtie S_1\xrightarrow{\cong}S_3\bowtie(S_2\bowtie S_1)$ compatible with the inclusions $S_i\hookrightarrow(S_3\bowtie S_2)\bowtie S_1,\ S_i\hookrightarrow S_3\bowtie(S_2\bowtie S_1)$, $Z_3(a_{S_1,S_2,S_3})$ is defined on boundary foams and membrane-nets by the pushforward along $\phi$, hence the source and target of $\omega_{S_1,S_2,S_3}(\mathfrak{f,f'})$ are \emph{identical}; this follows from the fact that the $\chi_{\_,\_}$ (1-)equivalences are defined on pairs of foams $(F,F')$ precisely using these inclusions and on the 2-coend generators $\beta_f$ by sending them to the corresponding $\alpha_f$ (whose definition relied only on the bicollars induced from the collars of the $S_i$, which $\phi$ must respect). Thus, the we choose $\omega_{S_1,S_2,S_3}(\mathfrak{f,f'})$ to be an identity modification.
    \item \textbf{The global unitors $\gamma,\delta$}: Finally, to every 1-morphism $S:L\to L'$ we must assign invertible modifications:
    \begin{equation}
        \gamma_S:Z_3(l_{S})\circ\chi_{S,1_{L'}}\circ\left(\iota_{L'}*1_{Z_3(S)}\right)\xRrightarrow{\cong}1_{1_{Z_3(L')}*Z_3(S)}=1_{Z_3(S)}
    \end{equation}
    \begin{equation}
        \delta^{-1}_S:Z_3(r_{S})\circ\chi_{1_L,S}\circ\left(1_{Z_3(S)}*\iota_L\right)\xRrightarrow{\cong}1_{Z_3(S)*1_{Z_3(L)}}=1_{Z_3(S)}.
    \end{equation}
    As in the case of $\omega$, this reduces to specifying a collection natural isomorphisms:
    \begin{equation}
        Z_3(l_{S})\circ\chi_{S,L'}\circ\left(\iota_{L'}*1_{Z_3(S)}\right)(\mathfrak{f,f'})\xRightarrow{\gamma_S(\mathfrak{f,f'})}1_{Z_3(S)}(\mathfrak{f,f'}):Z_3(S,\mathfrak{f,f'})\to Z_3(S,\mathfrak{f,f'})
    \end{equation}
    and similarly for $\delta_S^{-1}$. The source of $\gamma_S(\mathfrak{f,f'})$ is the endofunctor of $Z_3(S,\mathfrak{f,f'})$ that takes a foam $F$ to $1_{\mathfrak{f'}}\bowtie_\text{col}F$ (where $\bowtie_\text{col}$ is defined as in \ref{2funcs in the mem setting}) and the source of $\delta^{-1}_S(\mathfrak{f,f'})$ is the endofunctor of $Z_3(S,\mathfrak{f,f'})$ that takes a foam $F$ to $F\bowtie_\text{col}1_{\mathfrak{f}}$ whereas their targets of $F$, so we can define the components of $\gamma_S,\delta_S$ to be the $\eta$ unitors from \ref{2funcs in the mem setting}. Note that in the progressive version of \ref{memcombagree2func}, these components become identities, so $\gamma_S,\delta_S$ become trivial just like $\omega_{S_1,S_2,S_3}$.
\end{itemize}

\paragraph{Theorem: this data forms a trifunctor}

There are four kinds of coherence conditions to confirm if we are to claim that the data of \ref{data of a trifunctor} defines an honest trifunctor:
\begin{enumerate}
    \item \textbf{$Z_3(L,L')$ is a pseudofunctor}: We must verify that $Z_3(L,L')$ satisfies the coherence laws of a pseudofunctor. This is just the 2-functoriality statement of \ref{The 2-functor} (not including its symmetric monoidality), adjusted to the setting of surfaces with boundary $L\uplus(-L')$ instead of clsoed surfaces.
    \item \textbf{$\chi_{L,L',L''}$ is pseudonatural}: We must verify that the components $\chi_{S_1,S_2},\ \chi_{M_1,M_2}$ assemble into a pseudonatural transformation $Z_3(\_)*Z_3(\_)\Rightarrow Z_3(\_\bowtie\_)$. There are three coherences to check, known as naturality, unitality and associativity/compositionality. Naturality demand that the $\left\{\chi_{M_1,M_2}\right\}_{M_1,M_2}$ commute with cobordisms $C_i:M_i\Rrightarrow M_i'$. This property was established in \ref{zipping commutation} by realizing the zipping modification $Z_3(M_1,M_2)$ as the path integral on a certain 4-cobordism. Since * is strictly unital, unitality just demands that:
    \begin{equation}\label{unitality of chi}
        \chi_{1_{S_1},1_{S_2}}=I^{-1}_{Z_3(\_\bowtie\_)}(S_1,S_2)\circ1_{\chi_{S_1,S_2}}\circ I_{Z_3(\_)*Z_3(\_)}(S_1,S_2)
    \end{equation}
    where we denote by $I_G(S):G(1_S)\Rightarrow1_{G(S)}$ the unit of a pseudofunctor $G$. Both of the units in \ref{unitality of chi} are just co-Yoneda isomorphisms, hence when evaluating on representables this property reduces to the equation $\text{stitch}(1_{F_1},1_{F_2})=1_{F_1\bowtie F_2}$ for all foams $F_i$ on the $S_i$, we already proved. Finally, compositionality demands that the compositors of $Z_3(L,L')$ (given by \ref{1-coend modification}) commute with $\chi_{M_1,M_2}$, which holds follows from the topological realization of $Z_3(M_1,M_2)$ in \ref{zipping commutation}.
    \item \textbf{$\omega,\delta,\gamma$ are modifications}: all three were defined through their components at representables, so it suffices to show that the natural isomorphisms $\omega_{S_1,S_2,S_3}(\mathfrak{f,f'})$ being a modification follows from the fact that its components on representables are all identities. Similarly, if we work in the progressive versions of \ref{memcombagree2func} then the components of the $\gamma_S,\delta_S$ at representables are also identities hence they assemble into a modification. However, if we don't apply this quotient by progressive isotopies, there is a nontrivial axiom to check. Denote the source pseudonatural equivalence of $\delta^{-1}_S$ by $\text{source}_\delta(S):Z_3(S)\to Z_3(S)$ and recall that to an representable $R_\mathfrak{f}$ it assigns the pseudonatural transformation of 2-representations $\text{source}_\delta(S)(R_\mathfrak{f}):Z_3(S,\mathfrak{f},\_)\to Z_3(S,\mathfrak{f},\_)$ whose $\mathfrak{f'}$ component is the functor $\text{source}_\delta(S,\mathfrak{f,f'}):Z_3(S,\mathfrak{f,f'})\to Z_3(S,\mathfrak{f,f'})$ taking foams $F\in\left(Z_3(S,\mathfrak{f,f'})\right)^0$ to $F\bowtie_\text{col}1_\mathfrak{f}$ (and similarly membrane nets $\psi:F_1\to F_2$ to $\psi\bowtie_\text{col}1_{1_\mathfrak{f}}$). Now again restricting to representables, given a 1-morphism $R_F:R_\mathfrak{f_1}\to R_{f_2}$ in $Z_3(L)$, $\text{source}_\delta(S)$ outputs the modification of 2-representation transformations:
    \begin{equation}
        \text{source}_\delta(S)(R_{f_2})\circ Z_3(S)(R_F)\xRrightarrow{\text{source}_\delta(S)(R_F)}Z_3(S)(R_F)\circ\text{source}_\delta(S)(R_\mathfrak{f_1}):Z_3(S)(R_\mathfrak{f_1})\Rightarrow Z_3(S)(R_{\mathfrak{f_2}})
    \end{equation}
    whose $\mathfrak{f'}$ component is the natural transformation:
    \begin{equation}
        \text{source}_\delta(S,\mathfrak{f_2,f'})\circ Z_3(S,F,\mathfrak{f'})\xRightarrow{\text{source}_\delta(S,F,\mathfrak{f'})}Z_3(S,F,\mathfrak{f'})\circ\text{source}_\delta(S,\mathfrak{f_1,f'}):Z_3(S,\mathfrak{f_1,f'})\to Z_3(S,\mathfrak{f_2,f'})
    \end{equation}
    that assigns to a foam $F'\in Z_3(S,\mathfrak{f_1,f'})$ the membrane-net $\psi_{F,F'}:\left(F'\bowtie_\text{col}F\right)\bowtie_\text{col}1_{1_{\mathfrak{f_2}}}\to\left(F'\bowtie_\text{col}1_{1_{\mathfrak{f_1}}}\right)\bowtie_\text{col}F$ that displays some progressive isotopy between the two (and note that the source and target of $\psi_{F,F'}$ indeed differ only in $L$ collar of $S$). Now that we unpacked $\text{source}_\delta$, we can state the condition that $\delta^{-1}_S$ has to satisfy to be a modification: we simply need the $\psi_{F,F'}$s to commute with $\delta^{-1}_S(\mathfrak{f,f'})$. Since both are given by membrane-nets that display a progressive isotopy, the two possible composition orders of $\psi_{F,F'}$ and $\delta^{-1}_S(\mathfrak{f,f'})$ are both membrane-nets that display a progressive isotopies with the same source and target, and since the group of progressive isotopies is contractible the two compositions must be isotopic as foams, hence equal as membrane-nets.
    \item \textbf{The trifunctor axioms} Besides the above coherences which ensure the structure morphisms assemble into pseudofunctors, pseudonatural transformations and modifications, there are two further axioms demanded from a trifunctor, encoding \emph{3-associativity} and \emph{3-unitality}. These are modification of pseudonatural transformations between 2-functors of the form $Z_3(S_1)*\cdots*Z_3(S_n)$ (for $S_i:L_i\to L_{i+1}$), in which case the 2-functors are determined by their evaluation on representables $R_\mathfrak{f_i}$ (and their morphisms) which form 1-categories:
    \begin{equation}
        \left(Z_3(S_1)*\cdots*Z_3(S_n)\right)(\mathfrak{f_1,f}_n)=\int^{\mathfrak{f_2,\dots,f}_{n-1}}\text{sss}(S_1,\mathfrak{f_1,f_2})\boxtimes\cdots\boxtimes\text{sss}(S_n,\mathfrak{f}_{n-1},\mathfrak{f}_n)
    \end{equation}
    (and 1-functors/natural transformations for morphisms between the $\mathfrak{f_i}$, i.e. boundary foams/membrane-nets on cylinders), the pseudonatural transformations between such 2-functors are determined by corresponding endofunctors of these 1-categories (together with a natural transformations encoding categorified commutativity with the actions of morphisms $F:\mathfrak{f}_i\to\mathfrak{f}'_i$ on the above indexed collections of 1-categories, referred to as \emph{naturality (2-)morphisms}) and the modifications between such pseudonatural transformations are determined by natural transformations between the endofunctors making up the pseudonatural transformations which commute with the naturality (2-)morphisms. At this level of representables many non-identity transfors restrict to transfors with identity components, hence disappear from the equations on modifications that the trifunctor axioms will reduce to upon restriction to representables. These include all structure morphisms coming from Kan extensions/co-Yoneda (both the 1-categorical and bicategorical version), and in our particular case also\footnote{In general some of these are nontrivial when evaluated on interesting 3-,4-cobordisms. However, in the particular case of the trifunctor axioms, the only 3-cobordisms that show up are certain mapping cylinders of diffeomorphisms and the only 4-cobordisms that show up are mapping cylinders of isotopies between the diffeomorphisms defining these 3-cobordisms. Note that when a 3-cobordism is a mapping cylinder defining an associator in $\text{Bord}_{4,3,2,1}$, it is completely determined by preservation of the inclusion maps of each piece hence isotopies that respect this property (i.e. pentagonators) are trivial on the nose and so do the corresponding (mapping cylinder) 4-cobordisms, and when a 4-cobordism is a mapping cylinder for a progressive isotopy in a collar or bicollar (which occurs in particular when its source and target 3-cobordisms are by themselves mapping cylinders of progressive isotopies) it is equivalent as a 4-cobordism to an identity 4-cobordism hence equal to the latter in $\text{Bord}_{4,3,2,1}$.}:
    \begin{itemize}
        \item The $a,l,r$ of 3Vect, the compositor of its transversal composition pseudofunctor and its $\pi,\mu$.
        \item The compositors and the unitors of the Hom pseudofunctors $Z_3(L,L')$.
        \item The $\chi_{S_i,S_j}$ components of $\chi$.
        \item The naturality (2-)morphisms of $\chi$ - which are zipping modifications $\chi_{M_1,M_2}$ - when the $M_i$ are mapping cylinders.
        \item The entire unitality pseudonatural equivalence $\iota$.
        \item The associativity modification $\omega$.
        \item $Z_3(\pi)$, i.e. the image of $\text{Bord}_{4,3,2,1}$'s pentagonator under $Z_3$, since the pentagonator is by itself trivial.
    \end{itemize}
    Let us turn now to the trifunctor axioms themselves. The associativity axiom contains only 3-morphisms from the above list, or structure 3-morphisms of 2-morphisms from the above list (or of structure 2-morphisms of 1-morphisms from the above list), hence their components at generators are all identities and the equation of modifications reduces to $1=1$, therefore holds trivially. As for the 3-unitality axiom, again most 2-,3-morphisms involved disappear, but unlike the 3-associativity axiom, some remain. The source of the modifications that we compare in the 3-unitality axiom is the pseudonatural equivalence:

    \begin{equation}
    \begin{split}
        Z_3(S_2)*Z_3(S_1)\xRightarrow{Z_3(r_{S_2})*1_{Z_3(S_1)}}Z_3(S_2\bowtie (L_2\times[0,1]))*Z_3(S_1)\underset{\left(\chi^{-1}_{1_{L_2},S_1}*1\right)\circ\left(1*\chi_{S_2,1_{L_2}}\right)}\cong\\ \underset{\left(\chi^{-1}_{1_{L_2},S_1}*1\right)\circ\left(1*\chi_{S_2,1_{L_2}}\right)}\cong Z_3(S_2)*Z_3(L_2\times[0,1]\bowtie S_1)\xRightarrow{1_{Z_3(S_2)}*Z_3(l^{-1}_{S_1})}Z_3(S_2)*Z_3(S_1)
    \end{split}
    \end{equation}
    where the $\cong$ correspond to intermediate pseudonatural transformations that disappear at the level of representables (and indeed we mentioned them in the above list). The target of the modifications that we compare in the 3-unitality axiom is the identity pseudonatural transformation $1_{Z_3(S_2)*Z_3(S_1)}$. The first modification reduces at the level of representables to $\left(\delta_{S_2}*1_{Z_3(S_1)}\right)\circ\left(1_{S_2}*\gamma^\bullet_{S_1}\right)$ where the $^\bullet$ denotes the version of $\gamma^{-1}$ that creates an inverse/adjoint left unitor rather than a regular one\footnote{Generally these reduce the above to something that requires a $\mu$ of the target tricategory of the trifunctor to trivialize, which disappears at the level of representables in our particular case.}. The second modification reduces to $Z_3(\mu_{S_2,S_1})$. At the level of representables $F_i\in\text{sss}(S_1,\mathfrak{f}_i,\mathfrak{f}_{i+1})$, the components of the above two modifications were defined as membrane-nets displaying certain progressive isotopies of the source/target collars of $S_2\bowtie S_1$ and of its middle bicollar (all three of which are disjoint), and due to the contractibility of progressive isotopy groups the corresponding foams are isotopic rel boundary hence define equal membrane-nets, therefore the full modifications must coincide. In other words, the 3-unitality axiom holds.
\end{enumerate}

\subsubsection{Symmetric monoidality}
In the preceding section, we have constructed a 3-functor:

\begin{equation}
    Z_3:\text{Bord}_{4,3,2,1}\to\text{3Vect}.
\end{equation}
For $Z_3$ to define a TQFT, we also need to demand that it is symmetric monoidal. The monoidal operation on $\text{Bord}_{4,3,2,1}$ is given by disjoint union $\uplus$, while the monoidal operation on the target is given by the tensor product $\boxtimes$ on cocomplete linear 2-categories, and it is easy to check that $Z_3$ indeed satisfies $Z_3(\_\uplus\_)=Z_3(\_)\boxtimes Z_3(\_)$ (i.e. the identification of $\uplus$ and $\boxtimes$ is strict)\footnote{More precisely, the strictness holds on representables, and extends by 2-Yoneda/2-Kan to an equivalence given arbitrary input representations.} using \ref{disjoint1}, \ref{disjoint2}, \ref{disjoint3}, \ref{disjoint4}. This should not come as a surprise, considering our previous 1-functorial and 2-functorial constructions, which enjoyed such strict monoidality as well. However, a general monoidal strutcure on a weak 3-category should have some structure $k$-morphisms controlling associativity and unitality, and a monoidal 3-functor should respect them in an appropriate weak sense. We believe that the identification is strict rather than weak but do not check this, as we do not expect this to add much value - we expect $\uplus,\boxtimes$ to have uninteresting structure $k$-morphisms, perhaps strict ones (depending on the specific presentation). The same holds for the symmetric structure, despite the fact that a symmetric (or even a braided) structure on a tricategory hadn't been written down explicitly yet to the author's knowledge.

\subsection{Digression: a braided monoidal structure on $Z(S^1)$}

In this section, we briefly review relevant background on $\infty$-operads (in particular the $E_n$ operad) and their (higher) algebras, then show that the TQFT induces such a structure on the 2-category $Z_3(S^1)$, which equips it with a canonical braided monoidal structure. In a later paper \cite{ReischV,ReischVI} we will show that $Z_3(S^1)$ is (braided monoidally) equivalent to the Drinfeld 2-center $\mathcal{Z(C)}$ and recover all of the physical data in the TQFT from this braided monoidal 2-category, so this section is also a setup for future work, and will be of use in the formulation of the higher state-operator correspondence. The content of this section is not new, but rather an application of known ideas to our TQFTs.

Note that we will be (safely) cavalier about a certain technical point in this section, allowing cobordisms $C:M_1\to M_2$ between manifolds $M_i$ with diffeomorphic boundaries $\partial M_1\cong\partial M_2$ but without a fixed choice of diffeomorphism, relaxing the previous cobordism-with-corners data:

\begin{equation}\label{special case}
    \partial C=(M_1\uplus M_2)\cup M,\quad \phi:M\xrightarrow{\cong}\partial M_1\times[1,2],\quad M_i\cap M=\phi^{-1}(\partial M_1\times\{i\})
\end{equation}
into:

\begin{equation}
    \partial C=(M_1\uplus M_2)\cup M,\quad \phi:M\xrightarrow{\cong}\partial M_1\times[1,2],\quad M_i\cap M\cong\phi^{-1}(\partial M_1\times\{i\})
\end{equation}
though we can assume WLOG $M_1\cap M=\phi^{-1}(\partial M_1\times\{1\})$. All of our constructions extend in a straightforward manner to this setting (we only need the $\phi$ identification to canonically decorate $M$ with an identity BC/state), with the main advantage being that we can now allow the boundary of a manifold to undergo a nontrivial automorphism under a cobordism, for instance permuting diffeomorphic boundary components. The latter can be reduced to the \ref{special case} convention used throughout the paper by composing with the symmetric structure of $\text{Bord}_{4,3,2,1}$ (specifically the swap cobordism $\text{swap}_{\Sigma,\Sigma'}:\Sigma\uplus \Sigma'\to \Sigma'\uplus \Sigma$, whose underlying manifold is the cylinder $\left(\Sigma\uplus \Sigma'\right)\times[0,1]$, whose source identification is the identity map, and whose target identification is the formal swapping map).

\subsubsection{Brief review of $\infty$-operads and their algebras}\label{operads}

\paragraph{Operads}

Recall that a \emph{$\mathcal{V}$-operad} $\mathcal{O}$ for a symmetric monoidal category $\mathcal{V}$ (typically $\mathcal{V}=\text{Set}$, in which case they are just called operads) is a collection of objects $\mathcal{O}(n)\in \mathcal{V}^0$ for every integer $n$ (to be thought of as a space of $n$-ary operations on something) together with:

\begin{itemize}
    \item An action of the symmetric group $S_n\to\text{Hom}_\mathcal{V}(\mathcal{O}(n),\mathcal{O}(n))$, to be thought of as permuting the inputs of an $n$-ary operation to form a new one.
    \item A "unit" $1\to \mathcal{O}(1)$, to be thought of as picking the identity unary operation.
    \item A composition operation $\circ_{n_1,\dots,n_k}:\mathcal{O}(k)\otimes
    \bigotimes_{i=1}^k\mathcal{O}(n_k)\to \mathcal{O}(\sum_{i=1}^kn_i)$, to be thought of as forming an operation with $\sum_{i=1}^kn_i$ inputs by feeding the first $n_1$ inputs into $\mathcal{O}(n_1)$, the next $n_2$ into $\mathcal{O}(n_2)$ and so on, then, having obtained $k$ outputs, plugging them into $\mathcal{O}(k)$.
\end{itemize}

These satisfy three reasonable conditions, namely an associativity of composition, a triviality of the unit w.r.t to composition, and coincidence of the operations obtained by permuting the $k$ intermediate outputs of a composition and performing a corresponding permutation on the $\sum_{i=1}^kn_i$ inputs of the composed operation.

\begin{figure}[H]
    \includegraphics[width=0.8\textwidth]{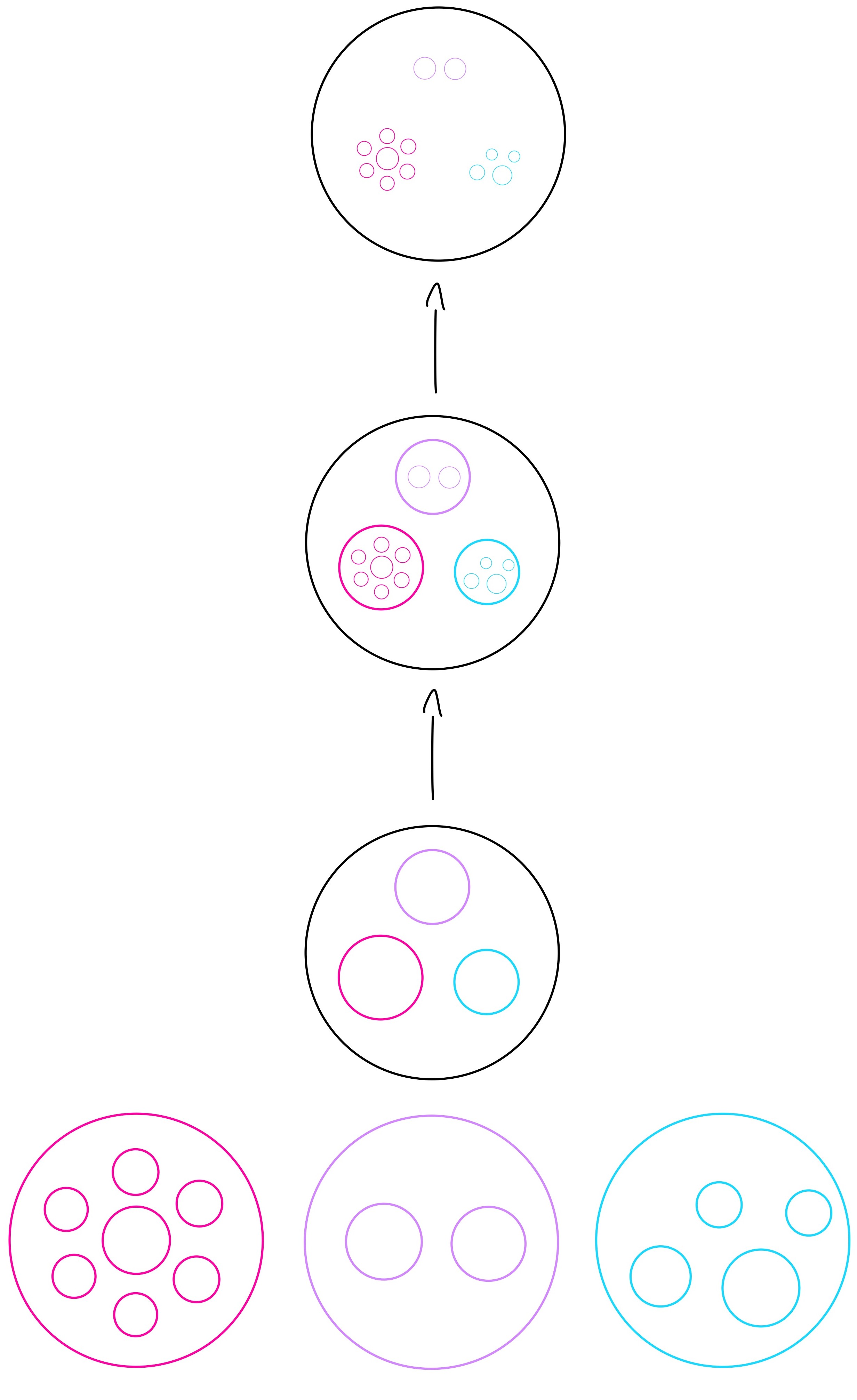}
    \centering{}\caption{An example composition in the $E_2$ operad, shown for the case of $E_2(3)\times{\color{magenta}E_2(7)}\times{\color{Orchid}E_2(2)}\times{\color{SkyBlue}E_2(4)}\to E_2(7+2+4)$. We begin with an element in $E_2(3)$ (black disk with colored little disk trio on the bottom) which represents a kind of trinary operation, together with an element of ${\color{magenta}E_2(7)}$ (magenta disk with 7 little disks), an element of ${\color{Orchid}E_2(2)}$ (orchid disk) and an element of ${\color{SkyBlue}E_2(4)}$ (cyan disk). We then insert each of the colored disks into the black disk through their corresponding rectilinear embedding, which by composing rectilinear embeddings also embeds the corresponding little disks into the black disk (middle row). We then forget the three colored disks, remaining with the black disk and 13 little disks embedded therein (top row).}\label{E_n}
\end{figure}

Our main example of an operad will be the \emph{little $k$-disk operad}, denoted $E_k$, for which $\mathcal{O}(n)$ is the space of ordered rectilinear embeddings $f:\underbrace{D^k\uplus\cdots\uplus D^k}_{n\text{ disjoint disks}}\to D^k$, i.e. maps whose restrictions to a particular unit disk is of the form $x\in\mathbb{R}^k\mapsto ax+b$ for some $a,b\in\mathbb{R}$ (rescaling + translation), s.t. the images of the $n$ unit $k$-disks are pairwise disjoint, and each $k$-disk is given a different integer label from $1$ to $n$. The composition maps are given by embedding tiny disks into little disks as in figure \ref{E_n}, the unit is given by the identity map and the symmetric group action permutes the formal order of the embedded disks (equivalently acts on the set of integer labels).

\paragraph{$\infty$-operads}

The $E_k$ operad is most naturally regarded as a topological operad (i.e. $\mathcal{V}=\text{Top}$), describing $n$-ary operations parametrized by the configuration spaces of $n$ $k$-disks. Topological operads are special\footnote{Due to the homotopy hypothesis} among all choices of $\mathcal{V}$, since they are equivalent to $(\infty,1)$-operads, an $\infty$-categorical version of ordinary (i.e. $\mathcal{V}=\text{Set}$) operads. From this point of view, an \emph{$(\infty,1)$-operad} consists of the data in an ordinary operad (which is 1-categorical in nature), but the sets are replaced by \emph{$\infty$-groupoids} ($\infty$-categories whose $n$-morphisms are isomorphisms/equivalences for all $n$), and the various maps defining the operad are replaced by $\infty$-functors of these $\infty$-groupoids. More concretely, we may truncate this to an $(n,1)$-operad by identifying $n$-morphisms related by an $(n+1)$-morphism, in which case the $\mathcal{O}(k)$s become $n$-categories whose $i$-morphisms are all equivalences for all $1\leq i\leq n$ (with the $n$-morphisms being strictly invertible), and the structure maps in the definition of an ordinary operad are replaced by $n$-functors. To get from the notion of a topological operad to the notion of an $(\infty,1)$-operad (or just its $(n,1)$ part), we let the original topological spaces $\mathcal{O}(k)$ be the sets of objects $\tilde{\mathcal{O}}(k)^0$ for the new $\infty$-groupoids $\tilde{\mathcal{O}}(k)$ (respectively $n$-groupoids), with the 1-morphisms $\tilde{\mathcal{O}}(k)^1_{A,B}$ given by continuous paths $\gamma:[0,1]\to \mathcal{O}(n)$ from $A$ to $B$, 2-morphisms given by homotopies of paths (rel boundary), 3-morphisms by homotopies between homotopies and so on, where in the $(n,1)$ case we regard the $n$-morphisms $\alpha:[0,1]^n\to \mathcal{O}(n)$ up to ($n$-fold) homotopy (in other words, we're forming the fundamental ($\infty-$/$n-$)groupoid of the topological space). For instance, in the case of the $E_n$ operad, the 2-morphisms deform the collection of embedded disks along a path in configuration space.

\paragraph{Algebras over an ($\infty$-)operad}

Finally, we will need the notion of an \emph{algebra over an operad}. Whereas a $\mathcal{V}$-operad encodes abstract spaces of operations and their interaction with one another (via composition), an algebra over an operad gives us a concrete realization of these operations on a set/space in $\mathcal{V}$. Concretely, an algebra over a $\mathcal{V}$-operad is an object $A\in\mathcal{V}^0$ together with morphisms:

\begin{equation}
    \alpha_n:\mathcal{O}(n)\otimes A^{\otimes n}\to A
\end{equation}
to be thought of taking an $n$-ary operation together with $n$ elements of $A$ to the output of the $n$-ary operation when those $n$ elements are plugged in. The $\alpha_n$ are required to commute with the rest of the existing structure, so we require the following two to coincide:

\begin{equation}
    \mathcal{O}(k)\otimes\bigotimes^k_{i=1}\mathcal{O}(n_i)\otimes A^{\otimes\sum_{i=1}^kn_i}\xrightarrow{\circ_{n_1,\dots,n_k\otimes1_{A^{\otimes\sum_{i=1}^kn_i}}}}\mathcal{O}\left(\sum_{i=1}^kn_i\right)\otimes A^{\otimes\sum_{i=1}^kn_i}\xrightarrow{\alpha_{\sum_{i=1}^kn_i}}A
\end{equation}

\begin{equation}
    \mathcal{O}(k)\otimes\bigotimes^k_{i=1}\mathcal{O}(n_i)\otimes A^{\otimes\sum_{i=1}^kn_i}\xrightarrow{1_{\mathcal{O}(k)}\otimes\bigotimes^k_{i=1}\alpha_{n_i}}\mathcal{O}\left(k\right)\otimes A^{\otimes k}\xrightarrow{\alpha_{\sum_{i=1}^kn_i}}A,
\end{equation}
while also demanding that the unit followed by $\alpha_1$ will compose to the identity and demanding that the $\alpha_n$s will intertwine the symmetric group action coming from $\mathcal{O}$ with the one coming from the symmetric monoidal structure. In the case of an $\infty$-operad (or just an $n$-operad), the $\alpha_k$s become functors from product categories as one might expect, possibly relaxing the above conditions into isomorphisms following the philosophy of categorification (though we will not need this feature). Note that while the operads are inherently $(\infty,1)$-categorical, we may consider algebras over such operads in a general symmetric monoidal $(\infty,n)$-categories (with the data defining them involving only the $(\infty,1)$ part of the category), as we shall explore in detail in the case of $E_k$-algebras.

\subsubsection{The $E_k$-algebra structure of $Z(S^n)$}
Our main interest will be in $E_k$-algebras in $n\text{Vect}$. Recall that given a (sufficiently extended) TQFT in $n$ dimensions, we get a canonical $(k-1)$-category $C\in k\text{Vect}$ by plugging $S^{n-k}$ into the TQFT, which describes the $(k-1)$-fold boundary conditions on the sphere (or equivalently encodes the physics of $(k-1)$-dimensional defects/operators in the theory). This $(k-1)$-category admits a canonical $E_{n-k+1}$-algebra structure (in the ambient $k$-category $k$\text{Vect}) induced by the TQFT. To see that, observe that the for every $f\in E_{n-k+1}(m)$ we can view the manifold with boundary $d_f\coloneqq D^{n-k+1}\backslash\text{Im}f$ as an $(n-k+1)$-cobordism $d:(S^{n-k})^{\uplus m}\to S^{n-k}$, hence we get a functor:

\begin{equation}
    \alpha_m(f)\coloneqq Z(D^{n-k+1}\backslash\text{Im}f): C^{\otimes m}\to C.
\end{equation}

Further, this is functorial in $f$: given a homotopy $\gamma:f\to f'$ (i.e. a continuous map $\phi_\gamma:[0,1]\to E_{n-k+1}(m)$ with $\phi_\gamma(0)=f,\ \phi_\gamma(1)=f'$), we can form the cobordism:

\begin{equation}
    D_\gamma\coloneqq\left([0,1]\times D^{n-k+1}\right)\backslash\left(\bigcup_{t\in[0,1]}\{t\}\times \text{Im}\left(\phi_\gamma(t)\right)\right):D^{n-k+1}\backslash\text{Im}f\to D^{n-k+1}\backslash\text{Im}f'
\end{equation}
which induces the natural transformations $Z(D_\gamma):\alpha_m(f)\to\alpha_m(f')$. We can similarly obtain canonical higher transfors for every higher homotopy, and this data satisfies the axioms of an $\infty$-operad ($k$-operad in our case, since we are considering $E_{n-k+1}$-algebras in $k\text{Vect}$).

\subsubsection{$E_2$ algebra in $\text{BiCat}$ $\cong$ braided monoidal $2$-category}

In particular, in the case of $Z(S^1)$ we get an $E_2$-algebra in $(n-1)\text{Vect}$, and this structure has a more explicit description: it's precisely a braided monoidal structure on the $(n-2)$-category. In our particular case ($n=4$), this was proven in \cite{Ste26}, though it should hold for arbitrary $n$ (as suggested by Dunn-Lurie additivity). Focusing on this case, it will be helpful to explicitly identify the specific pieces of data which form the braided monoidal structure on our 2-category $Z_3(S^1)$. We regard the target tricategory $3\text{Vect}$ (which for this section can be exchanged with the cocontinuous subcategory of $\text{BiCat}$) as an $(\infty,1)$-category by ignoring the non-invertible pseudonatural transformations and modifications, since those don't play a role in defining a braided monoidal structure. We equip $3\text{Vect}$ with the symmetric monoidal structure $\boxtimes$ (or equivalently\footnote{Since cocontinuity fixes the extension from cartesian to tensor product} equip $\text{BiCat}$ with its cartesian product), with formal swappings providing the symmetry.

\paragraph{Monoidal structure}

To obtain a monoidal structure, notice that we get a canonical functor $M:Z_3(S^1)\boxtimes Z_3(S^1)\to Z_3(S^1)$ through the canonical embedding of two little 2-disks in the unit 2-disk (with radii $r=\frac{1}{4}$ and centers at $(\pm\frac{1}{2},0)$, which upon removing the two little 2-disks yields a standard presentation for the pair of pants 2-cobordism $\Sigma_2$, and the functor is simply the TQFT evaluation $M\coloneqq Z_3(\Sigma_2)$. We should also specify associators, pentagonators and show that they satisfy the $K_5$ coherence condition. To that end, we shall now show that all natural choices are equivalent (in fact, form a contractible space), so that the entire data defining the monoidal structure is unique up to canonical equivalence. By \cite{Gur06}, we may as well pass to a strictly associative model.

\paragraph{Associativity of the monoidal structure (through nested fibrations)}

\begin{figure}[H]
    \includegraphics[width=0.3\textwidth]{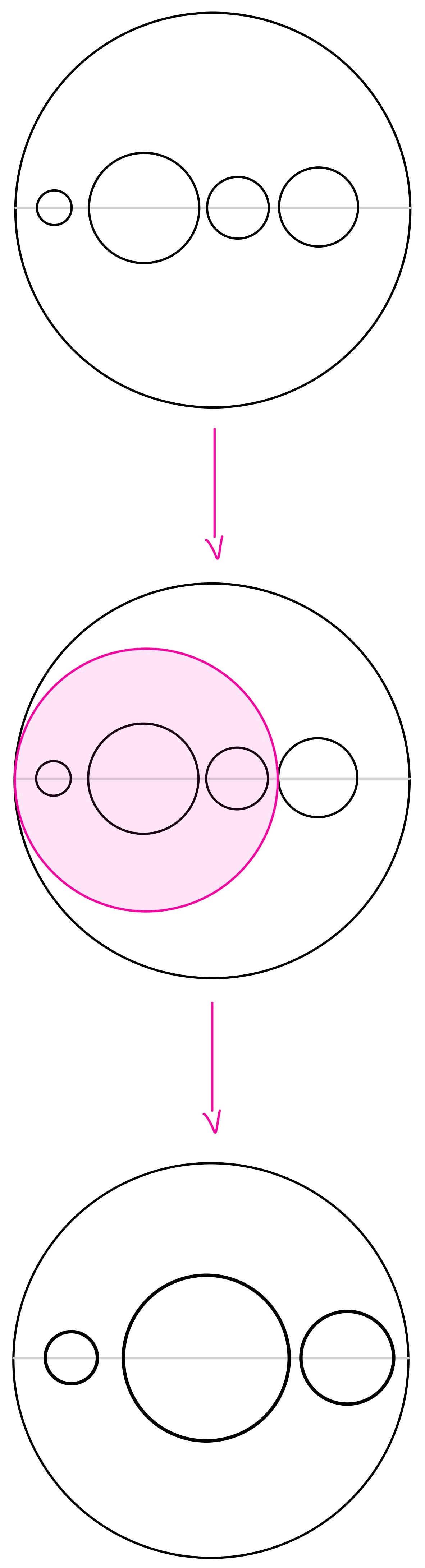}
    \centering{}\caption{The $E^\text{hor}_2(m+1)\to E^\text{hor}_2(m)$ projection, shown for the case $m=3$. We begin with a configuration of $m+1$ disks $f\in E^\text{hor}_2(m+1)$ (top row), then mark the largest disk fitting in $D^2\backslash d$ with center on the $x$ axis, where $d$ is the rightmost little disk in $f$. Identifying this disk with the unit disk rectilinearly, we obtain a configuration of $m$ little disks defining an element of $E_2^\text{hor}(m)$.}\label{fibration}
\end{figure}

For every integer $m\geq 1$, we can consider the space $E_2^\text{hor}(m)$ of all disjoint rectilinear embeddings of $m$ disjoint $2$-disks in the unit 2-disk with their centers along the $x$ axis and with $x$ values increasing with the order of the disks in the disjoint union defining the source of the rectilinear embedding. There is a canonical map $\pi_m:E_2^\text{hor}(m+1)\to E_2^\text{hor}(m)$ whose definition is illustrated in figure \ref{fibration}, and this map exhibits $E_2^\text{hor}(m+1)$ as a fiber bundle over $E_2^\text{hor}(m)$ with fibers $E_2^\text{hor}(1)$. $E_2^\text{hor}(1)$ is homeomorphic to the 2-ball/disk (depending on the convention) hence is contractible\footnote{If we were to relax the "$x$ monotone in the order" condition in the definition of $E_2^\text{hor}(m)$, we would've obtained $m!$ contractible components instead.}, and by induction\footnote{Through the long exact sequence associated with a Serre fibration} we get that $E_2^\text{hor}(m)$ is contractible for all $m$.

To pick associators (and their higher versions) for our monoidal structure, notice that any bracketing of $a_1\otimes a_2\otimes\cdots\otimes a_m$ corresponds to a long consecutive composition of the functor $M$, resulting in a collection of $m$ little 2-disks corresponding to an element of $E_2^\text{hor}(m)$. Any pair of such bracketings can be interpolated by a path in $E_2^\text{hor}(m)$, so in particular we can fix an associator by picking a specific path $\gamma$ in $E_2^\text{hor}(3)$ interpolating between the configuration coming from $M\circ\left(M\times1_{Z_3(S^1)}\right)$ and the one coming from $M\circ\left(1_{Z_3(S^1)}\times M\right)$ then applying the TQFT on the corresponding 3-cobordism with corners. This yields a pseudonatural isomorphism:

\begin{equation}
    \eta:M\circ\left(M\times1_{Z_3(S^1)}\right) \to M\circ\left(1_{Z_3(S^1)}\times M\right)
\end{equation}

We can obtain pentagonators by considering the five bracketings of $a_1\otimes a_2\otimes a_3\otimes a_4$, each of which corresponds to a consecutive composition of three $M$s, and each of the corresponding configurations in $E_2^\text{hor}(4)$ is connected by $\gamma$s to two other bracketings, together forming a pentagon in $E_2^\text{hor}(4)$. We overall get a pair of paths in $E_2^\text{hor}(4)$ corresponding to:

\begin{equation}\label{penta}
    \left(\left(\left(a_1\otimes a_2\right)\otimes a_3\right)\otimes a_4\right)\mapsto\left(\left(a_1\otimes\left(a_2\otimes a_3\right)\right)\otimes a_4\right)\mapsto\left(a_1\otimes\left(\left(a_2\otimes a_3\right)\otimes a_4\right)\right)\mapsto\left(a_1\otimes\left(a_2\otimes \left(a_3\otimes a_4\right)\right)\right)
\end{equation}

\begin{equation}\label{gon}
    \left(\left(\left(a_1\otimes a_2\right)\otimes a_3\right)\otimes a_4\right)\longmapsto\left(\left(a_1\otimes a_2\right)\otimes \left(a_3\otimes a_4\right)\right)\longmapsto\left(a_1\otimes \left(a_2\otimes \left(a_3\otimes a_4\right)\right)\right)
\end{equation}
and we can pick a homotopy $h$ between these two paths (filling the pentagon), then apply the TQFT $Z_3(\_)$ on the corresponding 4-cobordism with (2-fold) corners to get an invertible modification\footnote{With the specific expression on which each $\eta_\gamma$ acts on understood from \ref{penta},\ref{gon}}:

\begin{equation}
    \mu:(1\times\eta)\circ\eta\circ(\eta\times 1)\to \eta\circ\eta.
\end{equation}

Finally, we should verify that the $\mu$s satisfy the $K_5$ equation, which is the coherence condition coming from the different ways of bracketing a five element expression $a_1\otimes\cdots \otimes a_5$. It would also be preferable that the above construction does not depend on the specific choice of embedding of two disks defining $M$, as well as the path $\gamma$ defining $\eta$ and the homotopy $h$, else we would at the very least need to provide an explicit (non-canonical) choice of $\gamma,h$, which is very unnatural. These are both guaranteed by the contractibility of the $E_2^\text{hor}(m)$s.

\paragraph{Braiding}

To get braided structure on our monoidal 2-category, we should first specify a pseudonatural isomorphism $\beta:M\to M\circ S$, where $S$ is the symmetric structure on $\text{BiCat}$ (which simply swaps the two inputs). We can obtain such a pseudonatural isomorphism by considering the isotopy $\varphi$ of rectilinear embeddings $D_1,D_2:D^2\to D^2$ of little 2-disks that acts on their centers by performing a half rotation of the unit 2-disk about its center, extending to an isotopy of rectilinear embeddings by translating each little 2-disk along the path its center takes under the rotation (without rotating the little 2-disks about their centers). While this is well-defined for any element of $E_2(m)$, we focus on the specific element of $E_2(2)$ defining $M$, on which this isotopy of embeddings performs the same action as the a formal swapping of the two embedded disks, so by plugging the corresponding 3-cobordism $X_\text{braid}$ into the TQFT we get a pseudonatural isomorphism $Z_3(X_\text{braid}):M\to M\circ S$ (using the operad axioms to exchange this formal swapping of disks with the ambient symmetric structure $S$). We can thus set $\beta\coloneqq Z_3(X_\text{braid})$.

\begin{figure}[H]
    \includegraphics[width=0.5\textwidth]{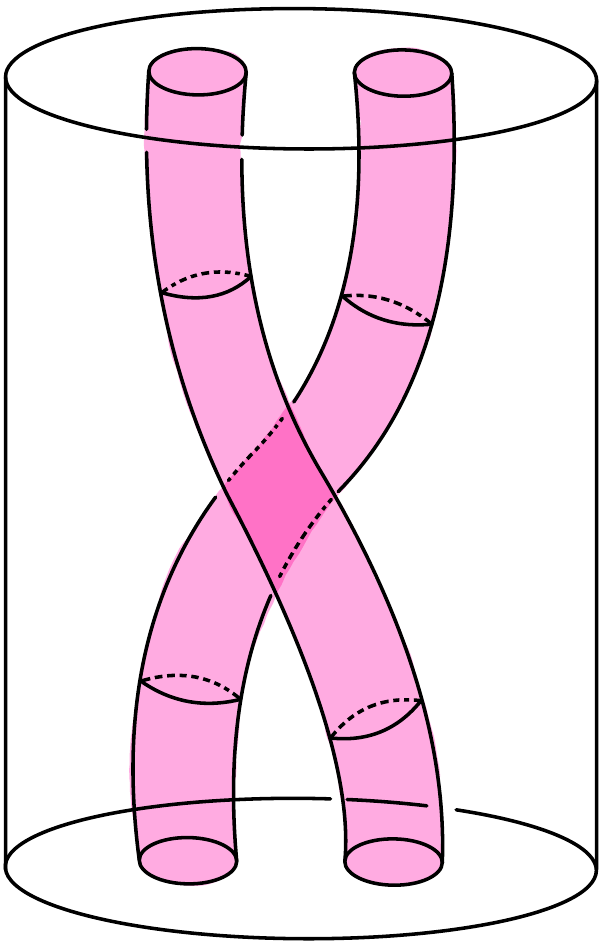}
    \centering{}\caption{The 3-cobordism with corners corresponding to the isotopy $\varphi$ defining the braiding.}\label{braidcob}
\end{figure}

Note that by the isotopy extension theorem, the isotopy of disks defining $\beta$ defines a self-diffeomorphism of $\Sigma_2$ that preserves its boundary pointwise up to the swapping of the two little 2-disks, and this diffeomorphism is unique up to homotopy\footnote{Since every pair of diffeomorphism paths $\phi_1,\phi_2: D^2\times[0,1]\to D^2$ satisfying $\phi_i(x,0)=x,\ \phi_i(x,t)|_{x\in D_j}=\varphi(x,t)$ differ (pointwise in time) by a path of diffeomorphisms $k(\_,t)\coloneqq\phi_1(\_,t)\cdot\phi^{-1}_2(\_,t)$ that fixes the $D_i$ pointwise, and the space of paths $\gamma:[0,1]\to Z$ in any space $Z$ with fixed start point $\gamma(0)$ is always contractible (in this case $Z$ is the space of self-diffeomorphisms of $D^2\backslash\left(\text{Im}(D_1)\uplus\text{Im}(D_2)\right)$ that fix its boundary and $\gamma(0)$ is the identity diffeomorphism.}, so we can consider the braiding $\beta$ as coming from the mapping cylinder of an automorphism of $\Sigma_2$ and need not concern ourselves with the more general cobordisms with corners discussed at the beginning of this digression. However, the latter approach does make the $E_2$-algebra structure more transparent, so we find it worthwhile to mention both approaches.

Finally, to specify a braiding we should also provide \emph{monoidality modifications}:

\begin{equation}
    \tilde{R}_{A|B,C}:M(B,R_{A,C})\cdot M(R_{A,B},C)\to R_{A,M(B,C)}
\end{equation}

\begin{equation}
    \tilde{R}_{A,B|C}:M(R_{A,C},B)\cdot M(A,R_{B,C})\to R_{M(A,B),C}
\end{equation}
and check that they satisfy the coherence laws of a braided 2-category. The corresponding (2-fold) homotopies are straightforward to construct from here, written down explicitly for the little cubes version of this argument in \cite{Gur11}, where the coherence axioms are proven as well.

\section{Discussion, Outlook and sketches of future directions}
\label{Discussion}

In this paper, we have extended our 4-3 TQFTs from earlier papers to twice extended TQFTs $Z:\text{Bord}_{4,3,2,1}\to3\text{Vect}$, describing each component of the corresponding 3-functor explicitly and checking its nontrivial coherences. This proves that the collection of algebraic data that we called a "TQFT" is not just an arbitrary quantum mechanical system on manifolds, but truly something local, and the coherences of the 3-functor together with its various structure morphisms turn this into a concrete collection of statements that provide useful computational tools. In particular, our gluing formulae allow one to compute the physical data on any manifold of dimension 1 through 4 from a small collection of elementary pieces. We expect these theories to be the explicit description of the fully extended TQFTs from spherical fusion 2-categories argued to exist through the cobordism hypothesis by \cite{Dec24}, similarly to the relation of the Turaev-Viro-Barrett-Westbury state sum (the 3D analog of Douglas and Reutter's invariant), the theories abstractly invoked through the cobordism hypothesis by Douglas-Schommer-Pries-Snyder, and the explicit construction(s) of those extensions by Balsam and Kirillov, with our work filling the third gap in dimension 4. Indeed, we encountered here and in other papers in this series many phenomena which can be seen as categorifications of Balsam and Kirillov's approaches.

We gave both a manifestly finite framework (the "combinatorial construction") which to our knowledge is the first of its kind in the twice extended regime, admitting direct computer implementation, and also provided a manifestly topological framework (the "membrane-net construction") inspired by skein theory, then showed that the two yield equivalent physical theories, manifesting mathematically in equivalent 2-categories and transfors assigned to manifolds of dimensions 1 to 4. The latter can roughly be thought of as the analog of Walker's well-known extension method (see \cite{Walker06,Walker21,MW12}, \cite{Wes26}) in the (fully algebraic) setting of traditional higher categories (namely bicategories and tricategories), unlike the hybrid topological-algebraic setting of Disclike $n$-categories. Throughout the process we filled in some missing gaps in higher category theory, differential topology and quantum topology, including 2-coend presentations, contractibility of spaces of embedded graphs respecting a triangulation, a Cerf-theoretic argument linking the 2-coend axioms to gluings of skein categories of surfaces, and more.

As such, we foresee many possible future directions and applications that we describe below, some of purely topological interest, some of purely physical interest, and some which we believe complete important aspects in the general theory of 4D topological quantum field theories.

\subsection{Full extension and domain walls}

The most immediate missing piece suggested by this paper is a full extension of our theories to 4-functors $Z_4:\text{Bord}_{4,3,2,1,0}\to4\text{Vect}$.

\paragraph{Sketch of construction and what's missing}
The method of extension presented in detail in this paper suggests the practical details of how such a full extension should be constructed: in the Morita version, one should assign to the point a \emph{cylinder 3-category}, whose objects should be generic restrictions of foams to 0D manifolds (which are generically empty hence this 3-category should have a single object), 1-morphisms be generic restrictions of foams to an arc $[0,1]$ (which are collections of points on the curve marked by objects of the fusion 2-category $\mathcal{C}$), and similarly 2-,3-morphisms should be boundary foams and foams on $[0,1]^2,\ [0,1]^3$ (respectively). In other words, this should simply be the delooping of $\mathcal{C}$, denoted $B\mathcal{C}$. A 1-manifold $L$ with boundary $\partial L=\{+\}^{\uplus n}\uplus\{-\}^{\uplus m}$ should then be assigned 3-representations of the boundary 3-category $Z_4(L):Z_4(\partial L)=B\mathcal{C}^{\boxtimes n}\boxtimes B\left(\mathcal{C}^\text{op}\right)^{\boxtimes m}\to3\text{Vect}$, which is just the data of a bimodule 2-category $\mathcal{M}(L)$ over $\mathcal{C}^{\boxtimes n}\boxtimes\left(\mathcal{C}^\text{op}\right)^{\boxtimes m}$ (i.e. a pseudofunctor $\mathcal{C}^{\boxtimes n}\boxtimes\mathcal{M}(L)\boxtimes\left(\mathcal{C}^{op}\right)^{\boxtimes m}\to\mathcal{M}(L)$ together with a pseudonatural equivalence exchanging monoidal products in the left and right category with pseudofunctor compositions, as well as some higher structure morphisms). This is a standard notion, see e.g. \cite{Dec24}. To actually define $\mathcal{M}(L)$, we generalize $\text{sss}(L)$ and $\text{ccc}(L)$ to the case of 1-manifolds with boundary, though no boundary conditions need to be introduced in this case. We can then similarly define higher cobordisms following our same method of extension.

However, a couple of related issues arise. First, a good theory of tetracategories and tetrafunctors is yet to be developed, let alone a monoidal or symmetric monoidal version, which is necessary for defining the full tetrafunctor $Z_4:\text{Bord}_{4,3,2,1,0}\to4\text{Vect}$. Even just defining a gluing rule at the new 0-1 layer is tricky: for that we need a notion of a \emph{3-coend}, and we would like to have a good theory of such 3-coends to define \emph{representation 3-categories} and \emph{3-Kan extensions} if we are to apply the methods we used to define $Z_2$ and $Z_3$, in which case $\text{4Vect}$ should consist of \emph{cocomplete 3-categories} and $B\mathcal{C}$ should be replaced by its representation 3-category $\mathcal{R}B\mathcal{C}$. Once such a gluing rule is stated, we might wish to categorify our Cerf-theoretic proof to codimension 3 events to prove this gluing rule. Something does work in our favor here: there are only two 1-manifolds with boundary, namely the arc and the circle, so there are only two 3-coend computations to perform: gluing an arc to an arc along a single endpoint or along both of their endpoints. The former should reduce to a kind of \emph{3-co-Yoneda} lemma, whereas the latter must yield the Drinfeld 2-center of $\mathcal{C}$ due to the result of the next paper in the series \cite{ReischV}. Since we already know the corresponding 2-category of membrane-nets $Z_3(S^1)$ is equivalent to the Drinfeld center, it could be that the Cerf-theoretic argument will be easier, depending on how complicated 3-coends turn out to be.

Either way, we believe these to-be-developed higher categorical notions are within reach of contemporary category theory, and hope to see this carried out by the mathematical community.

\subsubsection{Application 1: closing up the D\'ecoppet to Douglas-Reutter bridge}

Once we do have a full extension at hand, as mentioned above it should assign $\mathcal{R}B\mathcal{C}\in4\text{Vect}$ to the point. The Morita 4-category of fusion 2-categories $2\text{Fus}$ should admit a natural embedding $2\text{Fus}\hookrightarrow4\text{Vect}$ which is an equivalence on the fully dualizable part, and the inverse should send $\mathcal{R}B\mathcal{C}$ to $\mathcal{C}$, hence we would get the fully extended 4D TQFTs of \cite{Dec24}, and in particular find that their truncation to dimensions 4,3,2,1 results in the theories constructed in this paper. This would also provide a fully concrete and explicit description of the theories proven to exist by \cite{Dec24} (assuming the cobordism hypothesis), and show that their top dimensional part is indeed the Douglas-Reutter invariant, completing a conjecture of \cite{Dec24} and \cite{DR18}.

\subsubsection{Application 2: Domain walls, dualities and observables of all codimensions}

One could slightly generalize our construction to allow for a general object of $4\text{Vect}$, i.e. a notion of \emph{semisimple 3-category}. The case of semisimple $n$-categories for $0\leq n\leq2$ (where $n=0$ is a semisimple algebra) suggests that such a 3-category should be the representation 3-category of a direct sum of $B\mathcal{C}_1,\dots,B\mathcal{C}_k$ for some fusion 2-categories $\mathcal{C}_i$. The resulting theory should then be a direct sum of the full extensions of the theories discussed in this paper, with each $\mathcal{C}_i$ interpreted as a kind of "phase" that the theory can be in (for instance, one could consider a direct sum of higher gauge theories for different higher gauge groups). While this is just a formal direct sum, observables change the picture. Through the higher state-operator correspondence (see e.g. \ref{Higher state-operator}), codimension 1 operators should correspond to \emph{domain walls} between a pair $\mathcal{C}_i,\ \mathcal{C}_j$ (interpreted as \emph{phases}), with codimension 0 operators being the $\mathcal{C}_i$ themselves, decorating the regions on either side of the wall. The domain walls should be decorated by bimodule 2-categories $M$ over $(\mathcal{C}_i,\mathcal{C}_j)$. As a special case, for the case with a single codimension 0 operator, these walls implement endomorphisms of $\mathcal{C}_i$. This will complete this paper's construction in the sense that operators of all codimensions can be recovered as well as their correlation functions, completing the description (and computational recipe) of all observables relating different phases or self-dualities of a single phase, not just those internal to a given theory (i.e. those treated in this paper). In particular, this will formalize the new duality phenomenon (absent in lower dimensions) discussed in the introduction, and will provide a systematic framework for studying its implications and applications.

\subsection{Topological invariants}

Through the higher state-operator correspondence of \ref{Higher state-operator}, one obtains a plethora of new invariants of manifolds in dimensions 1 through 4, with the categorical level of the invariant rising as the dimension lowers. These invariants are functorial under cobordisms, and the various layers interact with each other near boundaries. The cut-and-glue formulae discussed in this paper allow one to determine the behavior of these invariants under surgery operations through (categorified) mapping class group representations.

\subsubsection{Invariants of knotted surfaces in 4-manifolds and a Kirby problem}

As a particular application of this paper, one should be able to extract numerical knotted surface invariants in general 4-manifolds, interpreted as a movie of links in 3-manifolds with special events marking topology changes (of both the links and the ambient 3-manifold). A computational recipe was described in \ref{Higher state-operator}. These are naturally defined through handle decompositions of the 4-manifolds, with topology changes of the link invariants occurring between such handle attachment events. Such a description is thus particularly suitable to the banded unlink notation of \cite{HKM20}, and we aim to make this precise in \cite{ReischVI}.

An immediate question that arises - due to the work of \cite{Reu23} - is whether these invariants are sensitive to exotic knotting phenomena (meaning they differ on a pair of embedded surfaces that are topologically but not smoothly isotopic). The precise proof of \cite{Reu23} shows that the resulting invariants are invariant under \emph{external} stabilizations, and it is an open problem whether external stabilization erases all exotic knottings in general (in fact, a Kirby problem, appearing as 4.33 in \cite{K3}). We hope to explore our invariants' sensitivity to this phenomenon in future work. However, without the presence of knotted surfaces, \cite{Reu23}'s result shows that our extended TQFT cannot detect exotic closed 4-manifolds.

\subsubsection{Categorified invariants of links in 3-manifolds functorial under link cobordisms}\label{CatLinkInvs}

Besides numerical invariants assigned to closed 4-manifolds with embedded surfaces, our extension should also assign vector spaces to 3-manifolds with decorated framed links therein, functorial under 4-cobordisms. Such invariants are familiar in the context of knot homology, in which case they have powerful detection properties. It would be interesting for 3D and 4D topological purposes to explore these invariants in detail and establish their sensitivity properties, and to relate them to the well-known skein modules of 3D topology. We hope to see this carried out in the future. A clue to understanding these relations is the grading of \ref{MC2G}, discussed below.

\subsubsection{Mapping class 2-group representations and hidden gradings}\label{MC2G}

To a surface $S$ (possibly with boundary\footnote{In which case we fix the seam conditions/foams at the boundary for this discussion.}), our TQFT assigns a linear category $Z_3(S)$, together with a canonical (smooth) functorial action of the \emph{mapping class 2-group}, denoted $\text{MC2G}(S)$ and defined as the (smooth) fundamental (1-)groupoid\footnote{Note that paths of diffeomorphisms are identified when they are isotopic, or in other words when their mapping classes coincide, categorifying the usual notion of mapping class group (which tracks mapping classes of the diffeomorphisms themselves).} of $\text{Diff}_\partial(S)$ (the group of smooth automorphisms of $S$ rel boundary) with monoidal structure induced from the group structure of $\text{Diff}_\partial(S)$. $\text{MC2G}(S)$ is a smooth 2-group (in the diffeological \cite{IZ13, IZ25} or Frechet \cite{KM97} sense), acting on $Z_3(S)$ by $Z_3(I_\phi)$ of the mapping cylinder $I_\phi:S\to S$ associated to an automorphism $\phi\in\text{Diff}_\partial(S)$. Paths of diffeomorphisms $\gamma:[0,1]\to\text{Diff}_\partial(S)$ act by the $Z_3(\_)$ of the mapping cylinder $\{I_{\gamma(t)}\times\{t\}|t\in[0,1]\}:I_{\gamma(0)}\to I_{\gamma(1)}$, so that $Z_3(S)$ exhibits the structure of a $\text{MC2G}(S)$ representation/module.

The action of the objects of $\text{MC2G}(S)$ is the usual action of diffeomorphisms of the underlying surface on skein 1-categories, though generalized substantially from the setting of skein 1-categories of braided 1-categories (whose objects are points on the surface) to skein 1-categories of general (pre)fusion 2-categories $Z_3(S)$ (whose objects are general boundary foams on the surface, reminiscent of string-nets), which we called \emph{skein selvage 1-categories}. The skein selvage 1-categories are, by themselves, a much richer topological object than the ordinary skein 1-categories even if we ignore the mapping class \emph{2-group} part. However, we also have the action of $\text{End}_{\text{MC2G}(S)}(1_S)$ on $Z_3(S)$, which given a loop of diffeomorphisms $\gamma:[0,1]\times S\to S$ starting at the identity $\gamma(0,\_)=\_$ (i.e. a loop of isotopies) assigns to every object $F$ in the skein selvage 1-category $Z_3(S)$ the invertible endomorphism $\gamma(t,F)\times\{t\}:F\to F$, which is a foam in $S\times[0,1]$ (interpreted as its membrane-net equivalence class), and we wish to discuss this new piece of structure. Due to the naturality of this $\text{End}_{\text{MC2G}(S)}(1_S)$ action (which is an entirely topological fact), this endomorphism commutes with general 1-morphisms in the skein selvage 1-categories, and in particular is a central element in the algebra $\text{End}_{Z_3(S)}(F,F)$. This is the notion of a \emph{projective representation} of the group of isotopies, or in other words $Z_3(S)$ is \emph{projectively equivariant} under isotopies. This resolves the apparent non-invariance under isotopies mentioned in \ref{1-funcs memnets}.

This is an extra structure that one can make use of, but first, what does it look like in practice? Compact surfaces are classified by their genus $g$ and number of boundary circles $n$, and it turns out $\text{End}_{\text{MC2G}(S)}(1_S)$ is trivial except in two cases (see \cite{Sma59,EE67,EE69,EarleSchatz1970,Gramain1973}), namely those with $g=0,1$ and $n=0$, i.e. the 2-sphere and the 2-torus. In the former case $\text{End}_{\text{MC2G}(S)}(1_S)=\mathbb{Z}_2$, and in the latter $\text{End}_{\text{MC2G}(S)}(1_S)=\mathbb{Z}^2$. This means 3 things:

\begin{itemize}
    \item $Z_3(S^2)$ comes with a natural $\mathbb{Z}_2$ grading, and so do its representations; in particular, $Z_3(M)$ inherits a separate $\mathbb{Z}_2$ grading for each 2-sphere in the boundary of the 3-manifold $M$.
    \item $Z_3(\mathbb{T}^2)$ comes with two separate $\mathbb{Z}$ gradings, and so do its representations; in particular, $Z_3(M)$ inherits a pair of separate gradings for each 2-torus in the boundary of the 3-manifold $M$.
    \item We may mod out by isotopies on the objects as well when working with $Z_3(S)$ for any $S$ other than $S^2,\ \mathbb{T}^2$, and we may relax the rigidness of boundary conditions in membrane-net spaces on 3-manifolds with boundary.
\end{itemize}

The first two provide much extra structure that one can keep track of when computing the invariants, possibly making them more powerful, and the gradings raise the question of whether these are related to the gradings of well-known link homologies, see \ref{CatLinkInvs}. The third, however, is of principal conceptual importance: one no longer needs to track "infinite distinct vector spaces" when dealing with the skein modules $Z_3(M)(F,F')$ for $M:S\to S'$ (one vector space for each isotopy of $F,F'$). Even in the case that the boundary of $M$ may contain surfaces diffeomorphic to the 2-sphere or the 2-torus, one may still relax the rigidness of the boundary foams provided they track a finite dimensional piece of information (following almost immediately from the corresponding proofs):

\begin{itemize}
    \item In the 2-sphere case, it suffices to pick a basepoint together with a frame at the point, say the north pole $p_N$ with frame being the unit $x,y$ vectors. For each path of self diffeomorphisms $\gamma:[0,1]\times S^2\to S^2$, the restriction $\gamma(\_,p_N)$ defines a path of framed points on $S^2$, which defines a path in $\text{SO}(3)$. So long as we keep track of this path's homotopy class rel endpoints, we can safely perform isotopies, with the two homotopy classes of paths for given endpoints differing by an application of the corresponding $\mathbb{Z}_2$ action.
    \item A similar story holds in the 2-torus case, except this time we only need to keep track of a single (unframed) basepoint $p_T$. A path of self diffeomorphisms then again defines a path in the torus by tracking the motion of $p_T$, and we can safely perform isotopies so long as we keep track of the winding of this path around the torus.
\end{itemize}

An important caveat regarding the above is that this information suffices only if the boundary foam on the 2-sphere/2-torus has no nontrivial automorphisms (as a decorated graph) that can be realized by an isotopy, else one would have to keep track of them as well. These are unrelated to the $\text{MC2G}$ representation structure.

We hope to understand these extra structures and subtleties better in future work, and expect them to greatly enhance the power of our invariants.

\subsection{Beyond semisimplicity}

The top dimensional part of our theories was constructed by a heavy appeal to semisimplicity (since it extended the \cite{DR18} state-sum formula, which is inherently semisimple), and so the semisimplicity assumption was important in \cite{ReischI,ReischII,ReischIII}. However, the present paper makes little use of semisimplicity. This should not surprise the reader, since the framework of Walker shows that semisimplicity is indeed important mostly for the top dimensional part when dealing with his Disclike $n$-categorical construction, with the present paper demonstrating this in extensive detail in the more traditional setting of tricategories (i.e. the globular setting). For the extension presented in the present paper, the semisimple theories of \cite{ReischII,ReischIII} were mostly a concrete example to work with (though expected to encompass all fully extended theories in dimension 4 as described in the introduction) - in the membrane-net construction of $Z_3$, the semisimplicity assumption was not used at all, hence can be omitted. We explore below some of the implications of such a non-semisimple generalization and possible future directions/applications it enables.

\subsubsection{The combinatorial construction in the non-semisimple setting}

While the semisimplicity assumption was completely absent from the membrane-net construction of the trifunctor $Z_3$, it did feature prominently in the combinatorial construction (ensuring manifest finiteness by labeling simplices only by simple objects and 1-morphisms), as well as in the proof of the latter's equivalence with the former (allowing us to make any foam, boundary foam and seam foam fit any desired triangulation through local relations and their categorifications). We believe these can be lifted, retaining manifest finiteness. This consists of first identifying an alternative characterization of the "generators" of the monoidal 2-category (which here were characterized by simplicity); in non-semisimple generalizations of the 3-dimensional story (non-semisimple TVBW-type theories), one considers compact projective objects or similar variants, and finding the right categorification is an interesting problem. Then, to prove equivalence with the membrane-net description, one must show that a membrane-net (and boundary foams and seam foams) can always be molded by local relations to a form "respecting" a given triangulation, which consists of developing appropriate tools and identities in the non-semisimple graphical calculus. We expect this to be a rich and fruitful research direction.

\subsubsection{Detection of exotic 4-manifolds}

Due to the work of \cite{Reu23}, the invariants assigned by the TQFT of \cite{ReischII,ReischIII} to closed 4-manifolds without defects are of little direct interest to 4D topologists. However, the non-semisimple generalizations considered above may surpass this obstruction, with an important caveat: the corresponding theories cannot be once-extended in the usual sense, and must at most be partially once-extended, as required by \cite{Reu23}'s results. We hope that the methods of this paper will be useful in such partially once-extended (and perhaps partially twice-extended) constructions, and that they will indeed overcome \cite{Reu23}'s obstruction.

\subsubsection{Factorization homology and higher excision}

The various membrane-net constructions - including the state spaces through fabric modules and the skein selvage 1-,2-categories - are very reminiscent of the "beta" version of factorization homology in the sense of \cite{AFR18}. We thus expect the abstract classification of \cite{AF17} to reduce to something equivalent to our membrane-net (and perhaps even the combinatorial) construction in the 4D case.

In the context of braided 1-categories (instead of monoidal 2-categories), the "alpha" version of factorization homology reproduces skein categories, with the proof relying on the key property that uniquely defines alpha factorization homology: excision. This was discussed extensively and explicitly in \cite{Coo19,KT22}, and should correspond to our 1-coend formula when we restrict our input to those coming from braided 1-categories. However, to obtain general\footnote{See the general introduction for why these should describe all 4D TQFTs in an appropriate sense.} 4D theories, one should generalize to the skein selvage categories and fabric modules discussed in this paper instead of skein modules, employing the full strength of monoidal 2-categories instead of just braided 1-categories. This requires passing from the "alpha" to the "beta" version of factorization homology (which to the author's knowledge is yet to be defined in the linear categorical setting), where the corresponding excision property should be our categorified version: the 2-coend formula. Note that even though both braided 1-categories and monoidal 2-categories naturally live in "categorical dimension 3", the gluing formula itself involves a true categorification. We hope to understand this connection better in the future, through both a version of \cite{Coo19,KT22} for the theories discussed in this paper series and through a more developed theory of "beta" factorization homology (including an enriched version and a proper notion of excision, both of which are missing from the literature to the author's knowledge).

Note that in the semisimple case, even though the actual construction and perhaps the resulting invariants are much more general in our setting than in the braided 1-categorical setting, a result of \cite{DHJFNPPRY24} shows that the algebraic input to our construction - namely the fusion 2-categories themselves - admit a classification in terms of braided fusion 1-categories and a package of group cohomological and homotopy-theoretic data. We thus expect the full power of our "categorified excision" (i.e. the 2-coend formula) to shine in the \emph{non-semisimple} setting, though even in the semisimple setting they might provide many new insights and applications that the ribbon fusion 1-categorical constructions don't achieve on their own\footnote{At the very least, the theories constructed in this paper can be non-invertible as TFTs, unlike the Crane-Yetter-Kauffman theories associated to ribbon fusion 1-categories \cite{CY93,CKY97}.}.

\subsection{Examples and computations}

This paper introduces several new invariants of manifolds in dimensions 1 through 4, which can be computed by hand or by computer implementation. We hope to see them computed, say for the following two complementary kinds of input:

\begin{itemize}
    \item The case where $\mathcal{C}$ is $2\text{Vect}^\omega_G$, i.e. $G$-graded vector spaces twisted by a cocycle $\omega$, which should be twisted Dijkgraaf-Witten theories \cite{DW90} (confirmed at the path integral level in \cite{DR18}).
    \item The case where $\mathcal{C}$ is $\text{Mod}(\mathcal{B})$ for a ribbon fusion 1-category $\mathcal{B}$, which should be strongly related to Crane-Yetter-Kauffman theories \cite{CY93,CKY97} (and agree at least at the path integral level as confirmed in \cite{DR18}).
\end{itemize}

Some concrete invariants worth computing are the mapping class 2-group representations $Z_3(S)$, the fabric modules $Z_3(M)$ as well as the action of their boundary 1-categories on them, and the behavior of our various invariants under surgery through the 1-,2-coend formulae, including 3D Dehn surgery about a framed link embedded in a 3-manifold, 4D Dehn surgery about a framed 2-torus link embedded in a 4-manifold, and Gluck twists about knotted 2-spheres in 4-manifolds.

\subsection{Beyond TFTs: (higher, non-abelian,) non-invertible gauge theory from $(\infty,n)$-topos theory}

In the special case $\mathcal{C}=2\text{Vect}^\omega_G$, the top dimensional part of our theories reduces to higher Dijkgraaf-Witten theory, and we expect this to hold for the extended theories as well, which should be a routine check. Dijkgraaf-Witten theory is a general approach to topological gauge theories on manifolds, and besides the usual interpretation of gauge theories (counting bundles/connections with certain weights) they admit both a completely geometric description (in terms of sigma models with target $\text{B}G$) and an equivalent lattice gauge theory description (in the discrete $G$ case) cleverly extracted from the sigma model approach. Yetter-Dijkgraaf-Witten, or higher Dijkgraaf-Witten, is the appropriate generalization to higher gauge theory, which admits a bundle counting description through the higher gauge theory of \cite{BS07}, as well as a sigma model interpretation (with target being a higher notion of $\text{B}G$) and a lattice interpretation (known as the Yetter model \cite{Yet93,FMP07}).

In contemporary theoretical physics, it has proven very fruitful to consider the \emph{generalized symmetries} of a QFT (including both higher and \emph{non-invertible} symmetries), which are an abundant and common phenomenon with rich physical and mathematical implications. A notion of gauging for these theories has proven tremendously important, but a true geometric description for non-invertible gauge symmetries like the one available for usual (abelian and non-abelian) symmetries and for higher symmetries (as described in the previous paragraph) is missing from the literature. At the level of lattice models, the higher invertible case is recovered from our construction by simply restricting to invertible 0-,1-,2-morphisms in the monoidal 2-category (then linearizing and cocompleting), with the role played by cocycles in higher gauge theory replaced by that of the 10j symbols, so the transition to non-invertibility is not particularly dramatic when done correctly. We hope that one can reverse engineer a geometric description by following the higher invertible case, providing a true geometric notion of gauge theories for all generalized symmetries.

One possible approach to this is via $(\infty,n)$-topos theory. Recall the Schreiber \cite{Sch-dcct,Sch13} approach\footnote{Which is done in the $(\infty,1)$-categorical setting, i.e. $(\infty,1)$-topos theory.} to higher gauge theory with gauge $n$-groupoid (or more generally $\infty$-groupoid) $G$ on a space $X$ (where $X$ is viewed as a simplicial presheaf on $\text{Cart}$, the category of Cartesian spaces and smooth maps): given a good\footnote{i.e. with overlaps equivalent to the $n$-ball} cover $\mathcal{U}=\left\{U_i\right\}_{i\in I}$ of $X$, one defines the \emph{\v{C}ech nerve} $\check{C}(\mathcal U)$ of $(X,\mathcal U)$ to be the simplicial presheaf on the category of Cartesian spaces whose $n$th level $\check{C}(\mathcal U)_n$ is the collection of $n+1$-fold intersections $U_{i_1}\times_X\cdots\times_X U_{i_n}$ (with the obvious degeneracy and face maps), and then a principal $k$-bundle field is simply a map $\check{C}(\mathcal U)\to\text{B}G$ (where the target is a corresponding nerve), so that the collection of such maps furnishes an $\infty$-groupoid. This can be related to the lattice model directly in the discrete setting: one considers locally constant examples, i.e. maps into $\text{B}G$ that are constant on each $U_i$, and so a bundle is simply a collection of decorations of the somewhat combinatorial $\check{C}(\mathcal U)$; if $X$ is an ordinary manifold and we choose the $U_i$ to be the open stars of a triangulation, then a bundle is encoded by the kind of decorations that we place on triangulations, up to linearization and cocompletion of the corresponding $\text{B}G$. Schreiber then defines corresponding notions of cocycles and connections, so that one can sum over gauge fields with those cocycles serving as action weights. This formalism is native to the smooth (and even orbifold) setting, and makes sense for a general notion of "cohesive $\infty$-topos" (which is an $(\infty,1)$ notion), generalizing to supermanifolds and more exotic notions of geometry. Since it relates to the triangulation-based lattice approach of the combinatorial construction of this paper so directly, one could hope that this approach also admits a non-invertible generalization, essentially directly replacing $G$ by some well-behaved class of $(\infty,n)$-categories (or just $n$-categories), perhaps with a smooth structure in the sense of \cite{GP21}. This would provide both a geometric picture to non-invertible gauge theory, and generalize this paper's state sum construction to smooth inputs rather than the more discrete notion of a fusion 2-category, so we hope to explore this direction in the future. The natural framework for this part of the program should be a theory of "cohesive $(\infty,n)$-topoi", a notion yet to be developed to the author's knowledge.

\section*{Acknowledgements}
The author of this paper would like to thank several people: Yaron Oz, for his advisorship, for his review of this paper, and for frequent and insightful discussions; Nils Carqueville, for highly useful discussions and for encouraging me to pursue this project; Yael Karshon and Rei Henigman for a detailed discussion on appendix B; Patrick Iglesias-Zemmour for the TAU minicourse on diffeology and for sharing his expert viewpoint on the subject, which inspired the author to expand her diffeological knowledge; Urs Schreiber and the nLab community, for endless contributions to an accessible resource from which this work benefited greatly; Kevin Walker, for his highly inspiring draft notes on TQFT making the categorical machinery and folklore knowledge of the mathematical TQFT community accessible to a curious physicist; and finally, Zamir Heller-Algazi, Nadav Schrayer, Yarden Gonen and Lihie Niv for their immense support during the writing of this paper, and for making the whole experience so much more pleasant.

This work is supported by the Israeli Science Foundation Quantum Science and Technology Grant No.1265/26, the German Israeli Foundation For Scientific Research \& Development (GIF) Grant No. G-3013-303.7/202, and
the US-Israel Binational Science Foundation (BSF) Grant No. 2022110.

\textbf{AI disclosure} Claude opus 5.5 was used to review and look for mistakes in the final draft of this paper, but contributed none to the content, writing or figures of this paper, bar appendix B; in appendix B, Claude helped locate a pair of literature references (namely the \cite{Kih20} paper as well as the partition of unity reference in \cite{KM97}), and brought to my attention a certain analytic issue with the proof sketched following the discussion with Yael Karshon and Rei Henigman (namely that the $\iota\mapsto R_\iota,\ \iota\mapsto\rho_\iota$ maps demand a smoothing argument).

\appendix

\section{Defects/observables and a higher state-operator correspondence}\label{Higher state-operator}
The framework of extended TQFT seems to describe only state spaces, time evolution and (higher) boundary conditions. However, as discussed in the introduction, much of the physics of a QFT is captured not only by this set of information, but also by the (higher) algebra of observables and their correlation functions. These can be neatly integrated into the existing functorial formalism using the notion of a \emph{TQFT with defects}. Both the addition of defects and the extension of a TQFT naturally lead one to consider higher categories, and as it turns out, both lead to the \emph{same} higher categories. This is a particular manifestation - or more accurately, a generalization - of the state-operator correspondence familiar from conformal field theories. Whereas the usual correspondence relates states (which are the top dimensional part of the higher categories of boundary conditions) to local/point operators (which are the top dimensional part of the higher categories of defects/observables), the correspondence we discuss here identifies boundary conditions of various codimensions with operators supported on manifolds of higher dimensions (such as line operators, surface operators, etc.). The purpose of this section is to briefly review the notion of defect TQFTs, then heuristically describe this equivalence\footnote{Though our description contains all of the ingredients to making this argument fully formal and detailed. Since we eventually aim at applying these arguments on our specific constructions (which conjecturally recover all TQFTs in the appropriate sense), we will not need such a full formalization, as many of the technical details disappear in profunctorial settings.}. For a more formal treatment of defect TQFTs and a version of this correspondence, see \cite{Car18,Car24,CRS19,CMS16,CM26,Lur09}. We will mostly specialize to our case of interest (4-3-2-1 theories and defects of codimension $\geq2$), though the ideas presented below should apply generally.

\subsection{Heuristic idea of defect TQFTs}

Suppose we are interested in TQFTs in $(n+1)$D. The main idea of defect TQFTs is to enlarge $\text{Bord}_{n+1,\dots,0}$ to an $(n+1)$-category $\text{Bord}^\mathbb{D}_{n+1,\dots,0}$ whose $k$-morphisms are $k$-cobordism equipped with the extra data of a decorated stratification (where the sets of possible labels and rules determining which decorations are allowed depend on the specific theory at hand), then consider $(n+1)$-functors $\text{Bord}^\mathbb{D}_{n+1,\dots,0}\to (n+1)\text{Vect}$.

The set of labels that can decorate strata of codimension $k$ is denoted by $D_k$\footnote{Note that this convention is opposite to \cite{CRS19}'s, who denote the set of allowed labels on strata of codimension $k$ by $D_{n+1-k}$.}, and given the labels on the strata in the link of a certain stratum (i.e the strata in the neighborhood of a generic point on the stratum) - all of which are of lower codimension - there is a certain subset of $D_k$ which is declared to be "compatible" with this decorated neighborhood. One should think of $D_k$ as the set of possible codimension $k$ operators, or as the set of possible defects of codimension $k$ (which are different perspectives on the same mathematical object). For example, in ordinary gauge theories there is a natural collection of line operators known, namely the Wilson lines, which are labeled by a representation of the gauge group. Wilson lines can meet along vertices labeled by intertwiners between the representations labeling the lines that end on the vertex, hence we get a different set of compatible vertex decorations for each set of decorated lines that end on such a vertex. One can interpret these observables instead as coupling to a charged excitations, which belongs to the defect point of view instead of the observable point of view. The collection of possible labels and decoration rules is sometimes called the \emph{defect data} of the theory, denoted $\mathbb{D}$. We will call a cobordism equipped with such a decorated startification a \emph{defect cobordism} or a \emph{cobordism with defects}, and denote the correpsonding cobordism $(n+1)$-category by $\text{Bord}^\mathbb{D}_{n+1,\dots,0}$.

Now consider such an $(n+1)$-functor $Z:\text{Bord}^\mathbb{D}_{n+1,\dots,0}\to (n+1)\text{Vect}$ and let us interpret its various outputs. Given a closed $(n+1)$-manifold $C$ without defects, recall that we interpret the number $Z(C)$ as the path integral on $C$ without any operator insertions, aka the partition function. Then, given a closed $(n+1)$-manifold \emph{with defects} $C'$, the natural interpretation of the number $Z(C')$ would be the path integral together with the operator insertions specified by the decorated stratification. Moving down a dimension, closed $n$-manifolds without defects $M$ are assigned vector spaces $Z(M)$ that we interpret as the state space for quantum fields on $M$. Closed $n$-manifolds \emph{with defects} then describe fields in the presence of certain sources/singularities. We could incorporate in this way charged branes (which tensor the state spaces with corresponding representations), t'Hooft operators (which allow certain specified singularities around a submanifold) and so on. Further, $(n+1)$-cobordisms between a pair of $n$-manifolds with defects then describe a segment out of spacetime that comes with a certain evolution of those sources/operators, and so the corresponding linear map assigned by $Z$ should indeed be between these more general state spaces. The picture continues to lower dimensions - boundary conditions for instance could incorporate certain singularities by themselves, such as the Nahm pole (or more localized singularities), or they can contain the endpoints of string-like excitations coupled to the TQFT, both of which alter the categories of boundary conditions assigned to an $(n-1)$-manifolds given the location of said disturbance and its type. We see that we can indeed pack all of the physical information efficiently into such an $(n+1)$-functor.

\subsubsection{Local neighborhoods of defects}\label{local neighborhoods}
In formalizing defect TQFTs, one typically limits the kinds of local neighborhoods that a stratum can have in order to eliminate pathologies and control the local structure combinatorially. One such formalization appears in \cite{CRS19}, and we will implicitly use this particular description. Roughly, the idea is to inductively define valid local neighborhoods of strata in $(n+1)$-manifolds as either of the form $X\times[-1,1]$ where $X$ is a valid statified neighborhood in dimension $n$, or a coning $\sigma\times[0,1]/\sigma\times\{0\}$ where $\sigma$ is a valid stratification of the $n$-sphere, and we will call refer to these two cases as \emph{first and second type neighborhoods}, respectively. These two types of local neighborhoods inherit natural stratification from $X,\sigma$: the first type has $(j+1)$-strata corresponding to $j$ strata of $X$ with no $0$-strata, whereas the latter has $(j+1)$-strata corresponding to $j$-strata of $\sigma$ together with a single $0$-stratum at the cone point $[\sigma\times\{0\}]$. The rules dictating which decorations are valid amount to choosing for each codimension $k$ operator $\mathcal{O}\in D_k$ a specific corresponding (isotopy equivalence class of) decorated $(k-1)$-sphere stratification(s) $\Sigma_\mathcal{O}$, so that:
\begin{itemize}
    \item In dimension $k$ the defect label $\mathcal{O}$ can only decorate 0-strata of second type neighborhoods corresponding to decorated sphere stratifications in $\Sigma_\mathcal{O}$.
    \item In dimension $k+1$ $\mathcal{O}$ can only label $1$-strata of first type neighborhoods for which $X$ is of the form described in the previous bullet point.
    \item In dimension $k+2$ $\mathcal{O}$ can only label $2$-strata of first type neighborhoods for which $X$ is of the form described in the previous bullet point.
    \item ...
\end{itemize}
We shall denote the set of codimension $k$ defects with corresponding isotopy class of defect $(k-1)$-spheres $\Sigma$ by $D_k^\Sigma$, and given a defect $(k-1)$-sphere $\sigma\in\Sigma$ and label $\mathcal{O}\in D_k^\Sigma$ we will denote by $\text{Cone}^\mathcal{O}(\sigma)$ the defect $k$-ball obtained by decorating $\text{Cone}(\sigma)$'s 0-stratum by $\mathcal{O}$ and the rest of the strata by the labels inherited from $\sigma$. The collection of labeling sets $D_0,\dots D_{n+1}$, together with the partition of each into $D_k=\biguplus_\Sigma D^\Sigma_k$, define the defect data $\mathbb{D}$. Note that first type neighborhoods are crucial for having identity $j$-morphisms in $\text{Bord}^\mathbb{D}_{n+1,\dots,0}$: given a defect $j$-cobordism (with corners) $N$, its identity $(j+1)$-morphism in $\text{Bord}^\mathbb{D}_{n+1,\dots,0}$ is $N\times[0,1]:N\to N$, inheriting a natural decorated stratification from $N$. The defect TQFT will then have to assign identity transfors to such defect $j+1$-cobordisms.

\subsubsection{Equivalence of defect TQFTs}

To formulate the higher state-operator correspondence, we will need the natural notion of an \emph{equivalence of defect TQFTs} as defined in \cite{CRS19}. Given a pair of defect TQFTs ($Z,\mathbb{D}$), ($Z',\mathbb{D}'$), we say that the two are \emph{equivalent} if there is a collection of isomorphisms $f_k:D_k\to D'_k$ (which induce maps $f^*$ on defect manifolds by applying the $f_i$ on each decoration) such that:
\begin{enumerate}
    \item $\text{Im}f_k|_{D_k^\Sigma}={D'}^{f^*\Sigma}_k$.
    \item $Z(\_)\cong Z'(f^*(\_))$ as $(n+1)$-functors.
\end{enumerate}
More generally, we will call collection of maps $f_k:D_k\to D'_k$ together with a (higher) natural transformation $Z(\_)\to Z'(f^*(\_))$ a \emph{morphism of defect TQFTs}.

\subsection{Higher state-operator correspondence}

\subsubsection{Preliminary remarks}

Consider a sufficiently extended $(n+1)$-dimensional TQFT with defect data $\mathbb{D}=(D_0,D_1,\dots)$. We will show how one can identify codimension $k$-operators with data entirely contained in the extended TQFT together with defects of lower codimension. Our main interest will be in the case $n=3$ with trivial $D_0,D_1$, so let us focus on this specific case. Note that even though $D_0,D_1$ carry trivial defects by themselves, the choice of strata of codimensions 0,1 can still be taken into account, adding a tiny bit of information to the defects of codimension $\geq2$. In particular, one can encode framings in this way. We will thus work with defects of codimension $\geq2$ equipped with a \emph{framing} or more precisely a \emph{marking}. A framing equips the underlying strata with a trivialization of their normal bundle that is compatible with the trivializations of the normal bundles of all lower dimensional strata that they contain, whereas a marking consists of a choice of identification of a local neighborhood of a defect with one of our specific models for valid local neighborhoods (see \ref{local neighborhoods}), again compatible with the framings/markings of lower dimensional strata that they contain. With these definitions, a marking determines a framing, so we will use the two interchangeably and always assume the latter case (which can contain more data). We will change our approach to the higher state-operator correspondence and our specific point of view as we move from the point, line and surface operators cases, with the case of surface operators discussed most systematically, hence generalizes in the most straightforward manner to all dimensions of the theory and codimensions of the operators beyond the specific 4D case with codim $\geq 2$ operators discussed here. For a sketch of the $(\infty,n)$-categorical version of this argument, see \cite{Lur09}.

\subsubsection{Local operators $\longleftrightarrow$ states}

We begin by reducing 4D TQFTs $Z$ with defects of codimensions 4,3 and 2 to 4D TQFTs with defects of codimensions 3,2. Note that since codimension 4 defects appear only in the interior of 4-manifolds, it suffices to treat closed 4-manifolds - our argument will translate directly to 4-manifolds with boundaries and corners since it is entirely local.
\\
\\
\textbf{Point operators $\mapsto$ states}

Let $\alpha\in D_4^\Sigma$ for some defect 3-sphere equivalence class $\Sigma$ and let $\sigma\in\Sigma$ be a representative defect 3-sphere. We can treat $\text{Cone}^\alpha(\sigma)$ as a defect 4-cobordism $\emptyset\xrightarrow{\text{Cone}^\alpha(\sigma)}\sigma$ and apply the defect TQFT functor $Z$ to obtain a state denoted $|\psi_{\alpha,\sigma}\rangle\coloneqq Z(\text{Cone}^\alpha(\sigma))(1)\in Z(\sigma)$, yielding a canonical map $D_4^\Sigma\to Z(\sigma)$. Changing the choice of $\sigma\in\Sigma$ by an isotopy $\varphi_t:[0,1]\times S^3\to S^3$ acts on $|\psi_{\alpha,\sigma}\rangle$ by the isomorphism $Z(I_\varphi):Z(\sigma)\to Z(\varphi_1(\sigma))$ where $I_\varphi$ is $\varphi$'s mapping cylinder (which depends only on the stratified isotopy class of $\varphi_1$), so we get a vector bundle with flat connection (i.e. a local system) over the space $\tilde{\Sigma}\coloneqq\text{Diff}_0(S^3)/\text{Diff}(\sigma)$ of representatives of $\Sigma$ (where $\text{Diff}_0(S^3)$ is the connected component of the identity in $\text{Diff}(S^3)$ and $\text{Diff}(\sigma)$ is the group of decorated stratification-preserving diffeomorphisms $\phi:\sigma\to\sigma$) whose fiber at a point $\sigma'$ is $Z(\sigma')$. Any loop $\gamma\in\pi_1(\tilde{\Sigma},\sigma)$ acts on the fiber $Z(\sigma)$ by $Z(I_{\varphi})$ with $\varphi_1\in\text{Diff}(\sigma)$, so in the special case that $\pi_0\text{Diff}(\sigma)=\left\{1\right\}$ (for instance when $\sigma$ is the trivial stratification, corresponding to bare point operators with no line/surface operators ending on them), the local system is trivial and we can safely collapse the collection $\left\{Z(\sigma')\right\}_{\sigma'\in\Sigma}$ to a single vector space denoted $\mathcal{H}_\Sigma$ and identify the section $|\psi_{\alpha,\sigma}\rangle\in Z(\sigma)$ with a single state $|\psi_\alpha\rangle\in\mathcal{H}_\Sigma$. However, in general this local system can be nontrivial, so fix from now on a particular $\sigma$ for the local model that framings/markings of 0-strata will point to. $\sigma$ serves as a basepoint on $\Sigma$ for the local system and we will denote the corresponding fiber by $\mathcal{H}_\sigma$.
\\
\\
\textbf{States $\mapsto$ point operators}

Conversely, given a state $|\psi\rangle\in\mathcal{H}_\sigma$ (or in $\mathcal{H}_\Sigma$ in the trivial $\pi_0\text{Diff}(\sigma)$ case) we can define defect data $\mathbb{D}_{|\psi\rangle}$ identical to $\mathbb{D}$ except $D_4^\Sigma$ is replaced by $D^\Sigma_4\uplus\left\{\mathcal{O}_{|\psi\rangle}\right\}$, where $\mathcal{O}_{|\psi\rangle}$ is a new formal symbol. We can define a new defect TQFT $Z_{|\psi\rangle}$ with defect data $\mathbb{D}_{|\psi\rangle}$ whose value on a closed 4-manifold $C$ is defined as follows. For each 0-stratum $v$ labeled by $\mathcal{O}_{|\psi\rangle}$, we can pick a small ball $v\in B_v$ s.t. $B_v$ admits a (decorated stratification-respecting) diffeomorphism $\phi_v:B_v\to\text{Cone}^{\mathcal{O}_{|\psi\rangle}}(\sigma_v)$ for some $\sigma_v\in\Sigma$, which induces an isomorphism $Z(\sigma_v)\xrightarrow{\cong}Z(\partial B_v)$. The framing picks out a canonical such $\phi$\footnote{Up to stratified isotopy.}, though in the special $\pi_0\text{Diff}(\sigma)=\left\{1\right\}$ case we can canonically identify $Z(\partial B_v)$ with $\mathcal{H}_\Sigma$ without using the framing. We then remove (the interior of) $B_v$ to get $C\backslash B_v$, which can be regarded as a defect 4-cobordism $\partial B_v\xrightarrow{C\backslash B_v}\emptyset$ as its boundary, which yields a linear functional $Z(C\backslash B_v):\mathcal{H}_\sigma\to\mathbb{C}$ (or $Z(C\backslash B_v):\mathcal{H}_\Sigma\to\mathbb{C}$ in the trivial $\pi_0\text{Diff}(\sigma)$ case). Finally, we plug in $|\psi\rangle$, obtaining a number, and we define $Z_{|\psi\rangle}(C)$ to be this number. The definition generalizes straightforwardly to non-closed 4-manifolds, since the construction is entirely local.

Finally, observe that for each $\alpha\in D_4$ we can define a defect TQFT $\left(Z_{|\psi_\alpha\rangle},\mathbb{D}^{\text{forget}(\alpha)}_{|\psi_\alpha\rangle}\right)$ by taking $\left(Z_{|\psi_\alpha\rangle},\mathbb{D}_{|\psi_\alpha\rangle}\right)$, removing $\alpha$ from $D_4$ and restricting $Z_{|\psi\rangle}$ to defect manifolds that don't contain $\alpha$. By construction, this defect TQFT is equivalent to $(Z,\mathbb{D})$. This is the classic state-operator correspondence: from each operator $\alpha$ we can recover a state $|\psi_\alpha\rangle$ and from each state $|\psi\rangle$ we can define a local operator $\mathcal{O}_{|\psi\rangle}$, s.t. the operator $\mathcal{O}_{|\psi_\alpha\rangle}$ is physically indistinguishable from $\alpha$ and $|\psi\rangle\mapsto|\psi_{\mathcal{O}_{|\psi\rangle}}\rangle$ is the identity map.

In particular, we see that the data of codimension 4 defects is equivalent to merely choosing a subset\footnote{Possibly with multiplicities, since the framework of defect TQFT allows for multiple distinct labels in $D^\Sigma_4$ which yield the same TQFT evaluation, meaning they are physically indistinguishable.} of $\mathcal{H}_\sigma$ for each $\Sigma$, so we might as well consider the maximal case, where the $D_4^\Sigma$ sets are exactly the state spaces $\mathcal{H}_\sigma$, which corresponds to including all local operators that make sense in a theory, considered up to physical equivalence. In that case the defect data adds no new information and we might as well work with a TQFT that only has defects of codimensions 2,3. Note that the special case of TQFTs with unframed/unmarked defects corresponds to those defects whose associated states lie in the subset of $\mathcal{H}_\sigma$ invariant under the action of $\pi_0\text{Diff}(\sigma)$.
\\
\\
\textbf{Remark - algebra of point operators $\longleftrightarrow$ Frobenius algebra structure of $\mathcal{H}(S^3)$}

In the usual state-operator correspondence, one speaks of point operators with no other defect in their local neighborhood, i.e. the case with $\Sigma$ being a 3-sphere without defects\footnote{Note that this is a special case in which $\pi_0\text{Diff}(\sigma)$ is trivial.}. Following the previous paragraphs, the maximal collection of such point operators $D^{S^3}_4$ is simply $\mathcal{H}_\Sigma=Z(S^3)$. The latter vector space has the structure of a Frobenius algebra: we can multiply a pair of elements using map that the TQFT assigns to the "pair of pants" 4-cobordism:

\begin{equation}
    S^3\uplus S^3\xrightarrow{S^4\backslash(D^4\uplus D^4\uplus D^4)}S^3,
\end{equation}
the unit is given by the "vacuum state" (the image of 1 under the map assigned to the 4-cobordism $\emptyset\xrightarrow{D^4}S^3$), the counit is given by the map $Z(S^3)\to\mathbb{C}$ induced by the 4-cobordism $S^3\xrightarrow{D^4}\emptyset$. Under the state-oeprator correspondence, these are mapped precisely to the usual multiplication of local operators, the trivial operator and the correlator $\langle\_\rangle$, respectively.

\subsubsection{Line operators $\longleftrightarrow$ boundary conditions}

Consider now a 4D defect TQFT $(Z,\mathbb{D})$ with defects of codimensions 2,3. We will show that one can associate a boundary condition to every defect label of codimension 3 and vice versa, such that one can entirely recover the evaluation of $Z$ on defect manifolds from evaluations on defect manifolds containing only codimension 2 defects as well as new boundaries labeled by the corresponding boundary conditions.
\\
\\
\textbf{Line operators $\mapsto$ boundary conditions}

Let $f\in D_3^{\Sigma}$ for some (isotopy equivalence class of) defect 2-spheres $\Sigma$ and let $\sigma\in\Sigma$ be representative defect 2-sphere. Denoting by $\text{Cone}^f(\sigma)$ the corresponding defect 3-ball, we can apply the defect TQFT evaluation $Z(\text{Cone}^f(\sigma))$ where we regard $\text{Cone}^f(\sigma)$ as a defect 3-cobordism $\emptyset\xrightarrow{\text{Cone}^f(\sigma)}\sigma$, obtaining a boundary condition denoted $B_{f,\sigma}\in Z(\sigma)$. For each isotopy $\varphi:S^2\times[0,1]\to S^2$ we can form the corresponding mapping cylinder $I_\varphi:\sigma\to\varphi(\sigma,1)$, obtaining an equivalence $Z(I_\varphi):Z(\sigma)\xrightarrow{\cong}Z(\varphi(\sigma,1))$. This allows us to interpolate between different choices of $\sigma$. However, the resulting map depends on the entire path of diffeomorphisms and not just on $\varphi(\_,1)$, so there is no \emph{canonical} equivalence and we must carefully keep track of the choice of $\sigma$. Fix from now on a particular $\sigma\in\Sigma$.
\\
\\
\textbf{Boundary conditions $\mapsto$ line operators, step 1: defect data}

The converse direction is more involved. Let $B\in Z(\sigma)$. We will define a new defect TQFT $(Z_B,\mathbb{D}_B)$ whose defect data is $\mathbb{D}_B$ is identical to $\mathbb{D}$ except $D_3^\Sigma$ is replaced by $D_3^\Sigma\uplus\{\mathcal{O}_B\}$, where $\mathcal{O}_B$ is a new formal symbol. We will define the evaluation of $Z_B$ on closed defect 3-manifolds and defect 4-cobordisms (without corners) containing the new defect $\mathcal{O}_B$, and our description will generalize directly to defect 3-manifolds with boundary (and corners) and defect 4-cobordisms with corners since it will be entirely local (it will not interact with said boundary/corners).
\\
\\
\textbf{Step 2: 3-manifolds}

First consider a defect 3-manifold $M$ with some 0-strata $v_1,\dots,v_n$ labeled by $\mathcal{O}_B$. Let $B_{v_i}$ be a small tubular neighborhood of $v_i$ (i.e. a defect 3-ball) that admits a (decorated stratification-respecting) diffeomorphism $B_{v_i}\xrightarrow{\cong}\text{Cone}^{\mathcal{O}_B}(\sigma)$. The framing of the $v_i$ determines a canonical such $\phi_i:B_{v_i}\xrightarrow{\cong}\text{Cone}^{\mathcal{O}_B}(\sigma)$. The defect 3-manifold with boundary $M\backslash \biguplus_iB_{v_i}$ can be regarded as a 3-cobordism:
\begin{equation}
    \sigma^{\uplus n}\underset{\biguplus_i\phi_i}\cong\biguplus_i \partial B_{v_i}\xrightarrow{M\backslash\biguplus_iB_{v_i}}\emptyset
\end{equation}
which induces a 1-functor\footnote{Note that in this case, the 1-functor is a representation of $Z(\sigma)^{\boxtimes n}$, a kind of categorification of the corresponding functional $\mathcal{H}_\Sigma\to\mathbb{C}$ from the point operator case.} $Z(M\backslash\biguplus_iB_{v_i}):Z(\sigma)^{\boxtimes n}\to\text{Vect}$ (through the identification given by the $\phi_i$). We define the vector space $Z_B(M)$ to be the image of $B^{\boxtimes n}$ under this 1-functor, and this definition extends to 3-manifolds $M$ with boundary once we specify boundary conditions. In particular, if we regard $\text{Cone}^{\mathcal{O}_B}(\sigma)$ as a 3-cobordism $\emptyset\to\sigma$ then functor $\text{Vect}\to Z_B(\sigma)$ assigned to $\text{Cone}^{\mathcal{O}_B}(\sigma)$ by $Z$ is the unique functor that takes $\mathbb{C}$ to $B$, while if we treat $\text{Cone}^{\mathcal{O}_B}(\sigma)$ as a 3-cobordism in the opposite direction then $Z_B$ assigns to it the dual functor $\text{Hom}_{Z(\sigma)}(B,\_)$, and their composition - which is the evaluation of $Z$ on the defect 3-sphere $S^3_{\sigma}$ whose hemispheres are opposite-orientation copies of $\text{Cone}^{\mathcal{O}_B}(\sigma)$) - yields the vector space $\text{Hom}_{Z(\sigma)}(B,B)$.
\\
\\
\textbf{Step 3: first examples of 4-manifolds}

Before we define $Z_B$ on a general 4-cobordisms, let us note two examples that are forced upon us by functoriality and preservation of dualities, and the rest will be determined by those two examples through cuttings and gluings. Firstly, given any 3-manifold with boundary $M$, the natural transformation $Z_B(M)\Rightarrow Z_B(M)$ assigned to the identity 4-cobordism $M\xrightarrow{M\times[0,1]}M$ has to be the identity natural transformation. In particular,
\begin{equation}
    Z_B(\text{Cone}^{\mathcal{O}_B}(\sigma)\times[0,1]):Z_B(\text{Cone}^{\mathcal{O}_B}(\sigma))\Rightarrow Z_B(\text{Cone}^{\mathcal{O}_B}(\sigma)),
\end{equation}
which is a natural transformation of functors of the form $\text{Vect}\to Z(\sigma)$ hence determined by the endomorphism $B\to B$ that it assigns to $\mathbb{C}$, has to pick out the identity endomorphism $1_B$. Secondly, recall that instead of a 4-cobordism with corners, we could also split the boundary of $\text{Cone}^{\mathcal{O}_B}(\sigma)\times[0,1]$ into:
\begin{equation}
    \left(\left(\text{Cone}^{\mathcal{O}_B}(\sigma)\times\{0\}\right)\cup_{\sigma}\left(\sigma\times\left[0,\frac{1}{2}\right]\right)\right)\cup_{\sigma\times\{\frac{1}{2}\}} \left(\left(\sigma\times\left[\frac{1}{2},1\right]\right)\cup_{\sigma}\left(\text{Cone}^{\mathcal{O}_B}(\sigma)\times\{1\}\right)\right)
\end{equation}
which canonically identifies $\text{Cone}^{\mathcal{O}_B}(\sigma)\times[0,1]$ with the coevaluation $i_{\text{Cone}^{\mathcal{O}_B}(\sigma)}:\emptyset\Rightarrow(-\text{Cone}^{\mathcal{O}_B}(\sigma))\circ\text{Cone}^{\mathcal{O}_B}(\sigma)$ in $\text{Bord}^{\mathbb{D}_B}_{4,3,2}$. Applying $Z_B$, $i_{\text{Cone}(\sigma)}$ should be sent to the coevaluation:

\begin{equation}
    i_{Z_B(\text{Cone}^{\mathcal{O}_B}(\sigma))}:1_\text{Vect}\Rightarrow Z_B(\text{Cone}^{\mathcal{O}_B}(\sigma))^\text{dual}\circ Z_B(\text{Cone}^{\mathcal{O}_B}(\sigma))
\end{equation}
in 2Vect. The target of this natural transformation is the functor $\text{Vect}\to\text{Vect}$ that takes $\mathbb{C}$ to $\text{Hom}_{Z(\sigma)}(B,B)$, hence $i_{Z_B(\text{Cone}^{\mathcal{O}_B}(\sigma))}$ simply picks out an endomorphism of $B$. This endomorphism should also be $1_B$. Equivalently said, if we regard $\text{Cone}^{\mathcal{O}_B}(\sigma)\times[0,1]$ as a defect 4-ball $B^4_{\sigma}$ whose boundary $\partial B^4_{\sigma}$ is the defect 3-sphere $S^3_{\sigma}$ (which can be done canonically), then we view $B^4_{\sigma}$ as a 4-cobordism $\emptyset\to S^3_{\sigma}$ and apply $Z_B$, the corresponding map $\mathbb{C}\to Z_B(S^3_{\sigma})=\text{Hom}_{Z(\sigma)}(B,B)$ must pick out the identity state $1_B$.
\\
\\
\textbf{Step 4: Removing loops via Morse function}

Now consider a general defect 4-cobordism $C:\emptyset\to (-M_1)\uplus M_2$ where $C$ contains some 1-strata labeled by $\mathcal{O}_B$ (some of which can end on the $M_i$ and some of which may form closed loops) and let $|\psi_i\rangle\in Z(M_i)$. We wish to describe the matrix element $\langle\psi_2|Z_B(C)|\psi_1\rangle$. To do so, pick a (stratified) Morse function $h:C\to\mathbb[0,1]$ s.t. $h(M_1)=0,\ h(M_2)=1$ and all interior points have $h(\_)\in(0,1)$. For each 1-stratum $\ell$ labeled by $\mathcal{O}_B$, the restriction $h_\ell$ may have some critical points in the interior of $\ell$. The closure of a small tubular neighborhood $T_p$ of such a critical point $p$ can be canonically identified with $\text{Cone}^{\mathcal{O}_B}(\sigma)\times[0,1]$ through the framing of $\ell$, hence can canonically be seen as the 4-cobordism $\emptyset\xrightarrow{B^4_{\sigma}}S^3_{\sigma}$. We should thus be able to compute $\langle\psi_2|Z_B(C)|\psi_1\rangle$ by excising $T_p$, which splits $M_1\xrightarrow{C}M_2$ into $\emptyset\xrightarrow{B^4_{\sigma}\underset{\text{framing}}\cong T_p}S^3_{\sigma}\xrightarrow{C\backslash T_p}(-M_1)\uplus M_2$ from $C$ and placing in $\partial T_p$ the state $|\psi_p\rangle$, then computing the number $Z$ assigns to the 4-manifold $C\backslash T_p$ with boundary components $(-M_1),M_2,S^3_{\sigma}$ carrying the states $|\psi_1\rangle,|\psi_2\rangle,1_B$ respectively. Repeating for all such $\ell,p$, we find that it suffices to define matrix elements for the case where all 1-strata labeled by $\mathcal{O}_B$ have no critical points, which implies each 1-stratum is a line stretching from one connected component of the boundary to a different one and in particular they don't form closed loops.
\\
\\
\textbf{Step 5: defining the path integral}

Finally, following the end of the previous paragraph, consider a general defect 4-manifold $C$ with boundary connected components $M_1,\dots,M_n$ s.t. each of its $\mathcal{O}_B$-labeled 1-strata connects a pair of distinct boundary component, and let $|\psi_a\rangle\in Z_B(M_a)$. We wish to compute a number from this data. Denote by $\ell_1,\dots,\ell_N$ the $\mathcal{O}_B$-labeled 1-strata. The 1-strata come with orientations, hence for each $1\leq i\leq N$ we can define $\text{tail}(i),\text{tip}\in\{1,\dots,n\}$ to be the index such that the tail of $\ell_i$ lies on $M_{\text{tail}(i)}$ and the tip of $\ell_i$ lies on $M_{\text{tip}(i)}$. Let $T_1,\dots,T_N$ denote small tubular neighborhoods of the corresponding $\ell_i$. The framings of the $\ell_i$ determine canonical (decorated stratification-respecting) diffeomorphisms $\phi_i:T_i\to \text{Cone}^{\mathcal{O}_B}\sigma\times[0,1]$, where $0$ corresponds to the tail and $1$ to the tip, and we shall denote $\phi^{-1}(\text{interior}(\sigma)\times[0,1])$ by $\tilde{T}_i$, and note that $T_i\backslash\tilde{T}_i=\sigma\times[0,1]$. Denote by $M'_a$ the 3-manifold with boundary obtained by removing from $M_a$ its intersections with all the $\tilde{T}_i$, which are a collection of small defect 3-balls $B^3_{a,1}\dots,B^3_{a,N_a}$ surrounding the $\mathcal{O}_B$-labeled 0-strata of $M_a$. $M'_a$ has the defect 2-spheres $S^2_{a,b}\coloneqq\partial B^3_{a,b}$ as its new boundary components, and recall that we defined $Z_B(M_a)$ by putting on these new boundary components the boundary conditions obtained by identifying the $S^2_{a,b}$ with $\sigma$ through the framings of the removed 0-strata then pulling back the boundary condition $B$ from $Z(B)$ through these identifications. Since the framings of intersecting strata are compatible, $\phi_i|_{T_i\times\{0,1\}}$ coincides with the diffeomorphisms defining the $Z_B(M_a)$s. This implies that the boundary condition on the $S^2_{a,b}$ used to define the $Z_B(M_a)$ spaces (and in particular to define the $|\psi_a\rangle$) coincides with the one obtained by pulling $B$ back through the $\phi_i|_{\sigma\times\{0,1\}}$.

We can now excise the $\tilde{T}_i$ from $C$, obtaining a 4-manifold $C\backslash\uplus_i \tilde{T}_i$ whose boundary is a defect 3-manifold is of the form $\left(\biguplus_{a}M_a'\right)\cup_{\biguplus_{a,b} S^2_{a,b}}\left(\biguplus T_i\backslash\tilde{T}_i\right)$ and whose interior contains no $\mathcal{O}$-labeled strata, so all we need to compute a number is to specify a state on $\partial\left(C\backslash\uplus_i \tilde{T}_i\right)=\left(\biguplus_{a}M_a'\right)\cup_{\biguplus_{a,b} S^2_{a,b}}\left(\biguplus T_i\backslash\tilde{T}_i\right)$ then apply $Z$. We already have states on the $M'_a$, and the $\phi_i$ determine canonical states on the $T_i\backslash \tilde{T}_i$ by pulling back the identity state $1_B$, and all of the aforementioned states have matching boundary conditions on the $S^2_{a,b}$s, hence we can glue them all together to get a state on $\partial\left(C\backslash\uplus_i \tilde{T}_i\right)$, finishing the description of $Z_B$.
\\
\\
\textbf{Equivalence}

By construction, the defect TQFT $(Z_{B_f},\mathbb{D}_{B_f}^{\text{forget}(f)})$ obtained from $(Z_{B_f},\mathbb{D}_{B_f})$ by forgetting the defect label $f$ and restricting $Z_{B_f}$ to defect manifolds that don't contain $f$-labeled strata is equivalent to $(Z,\mathbb{D})$, analogously to the state-operator correspondence in the point operator case.
 
\subsubsection{Surface operators $\longleftrightarrow$ seam data}

Finally, consider a 4D TQFT $(Z,\mathbb{D})$ with defects of codimension 2, so the defect data consists of a single set $D_2$. We will show that one can associate a seam datum on the circle to every element of $D_2$, such that the evaluation of $Z$ on defect manifolds can be completely recovered from evaluations of $Z$ on manifolds without defects by excising neighborhoods of surface defects and placing certain seam data, boundary conditions and states on the new boundaries, all of which are forced from the axioms of a 4D defect TQFT. The 2-,3-manifold parts will be direct categorifcations of the line operator case, so we will describe them quickly and focus on the new 4-manifold complications. The technical heart of the argument will be a decomposition of certain simple 4-cobordisms into elementary data defining the "duality" structure of $\text{Bord}^\mathbb{D}_{4,3,2,1}$, which required careful 4D visualization to achieve in practice, though most of these complications disappear in our inherently profunctorial constructions of TQFTs, so in a future paper we will use a vastly simpler version of this argument to derive the observables of our TQFTs (and in particular to obtain concrete invariants of knotted surfaces in 4-manifolds).
\\
\\
\textbf{Reminders on the structure of $\text{Bord}^\mathbb{D}_{4,3,2,1}$ as a (monoidal) Gray category with duals}

Recall that we call the composition of 1-,2-,3-morphisms in a 3-category transversal, horizontal and vertical compositions (respectively) and denote them by $\bowtie,\circ,\cdot$\footnote{In other parts of the text, we frequently reserve $\bowtie$ to the stitching of surfaces, in which case we swap the order of the two arguments of the $\bowtie$ operation, so that in other parts of the text $a\xrightarrow{f\bowtie g}c$ is a composition of 1-morphisms $a\xrightarrow{f}b\xrightarrow{g}c$. This convention is often referred to as the "geometric convention".} (respectively), with whiskering (and derived operations) being referred to by the name of the lower composition (for instance, the 2-morphism $f\bowtie g\xRightarrow{\alpha\bowtie\beta}f'\bowtie g'$ obtained from 2-morphisms $f\xRightarrow{\alpha}f',\ g\xRightarrow{\beta}g'$ will be referred to as the transversal composition of $\alpha,\beta$). We will also make extensive use of the fact that $\text{Bord}^\mathbb{D}_{4,3,2,1}$ admits duals at all layers: Each 1-manifold $L$ comes with its "object dual" $L^*$ (which is its orientation reversal), each 2-cobordism $S:L\to L'$ comes with its "1-morphism dual" $\overline S:L'\to L$ whose underlying manifold is the orientation reverse of $S$ (with the boundary components forming source and target formally swapped), and similarly 3-cobordisms $M:S\Rightarrow S':L\to L'$ come with "2-morphism duals" $M^!:S'\Rightarrow S:L\to L'$ and 4-cobordisms $C:M\Rrightarrow M'$ come with a choice of "3-morphism dual" $\underline{C}:M'\to M$. We also have canonical "evaluation and coevluation" morphisms at each layer, denoted:
\begin{equation}
    e_L:L^*\uplus L\to \emptyset,\ i_L:\emptyset\to L\uplus L^*
\end{equation}
\begin{equation}
    e_S:\overline S\bowtie S\Rightarrow1_L,\ i_S:1_{L'}\Rightarrow S\bowtie\overline{S}
\end{equation}
\begin{equation}
    e_M:M^!\circ M\Rrightarrow1_S,\ i_M:1_{S'}\Rrightarrow M\circ M^!,
\end{equation}
and the above are realized topologically by elementry cobordisms (i.e. via handle attachments). The $e,i$ morphisms admit certain structure morphisms and coherence laws controlling various deformations, for instance higher morphism implementing a categorification of the zigzag identity familiar from monoidal 1-categories with duals, and this collection of duality operations ($\_^*,\ \overline{\_},\ \_^!\dots$) together with the various structure morphisms ($e_\_,i_\_,\dots$) will together be referred to as the \emph{duality data} of a 3-category with duals. We also recall that one can use the above data to define "left and right mates" of higher morphisms from lower duality; for instance, given a 1-morphism $S:L\to L'$ we can form its \emph{right mate}\footnote{We warn the reader that in some categorical conventions, the definition of mates for 1-morphisms is the $\overline{\_}$ of ours, i.e. $\overline{S^*}:L'^*\to L^*$.} $S^*:L^*\to L'^*$ by composing $\overline{S}$ with $i_L$ and $e_{L'}$, which corresponds to reversing $S$'s orientation \emph{without} flipping its source and target. We similarly define the left mate $^*S$ by composing $\overline{S}$ with $i_{L^*}$ and $e_{L^*}$. The categorification of the zigzg identity manifests as structure 2-isomorphisms (where $r,l$ denote right and left mates):
\begin{equation}
    \left(1_L\uplus e_L\right)\bowtie\left(i_L\uplus1_L\right)\xRightarrow{\text{zigzag}_L^r}1_L
\end{equation}
\begin{equation}
    \left(e_{L^*}\uplus 1_L\right)\bowtie\left(1_L\uplus i_{L^*}\right)\xRightarrow{\text{zigzag}_L^l}1_L
\end{equation}
and together with $\uplus\longleftrightarrow\bowtie$ interchangers we obtain 2-isomorphisms:
\begin{equation}
    e_{L'}\bowtie\left(1_{L'}\uplus S\right)\xRightarrow{e^{S,r}}e_L\bowtie\left(\overline{S^*}\uplus1_L\right)
\end{equation}
\begin{equation}
    \left(1_{L'}\uplus \overline{S}\right)\bowtie i_{L'}\xRightarrow{i^{\overline{S},r}}\left({S^*}\uplus1_L\right)\bowtie i_L.
\end{equation}
For an optional approach to constructing a certain 4-cobordism later (namely $C_\text{max}$), we will need another ingredient of the duality data which should exist in a monoidal tricategory with duals, though the author is not aware of an extensive treatment of such an algebraic structure in the literature. We include it anyway to highlight the aforementioned alternative approach, and note that our proofs are somewhat agnostic to the chosen model of tetracategories\footnote{Even without relying on a notion of a "tetracategory with duals", the duality data as presented here should appear nevertheless for purely topological reasons, since the corresponding cobordisms can be defined explicitly.}. The typical coherence laws of a monoidal bicategory which are usually enforced on the zigzag 2-morphisms are each categorified into certain 3-isomorphisms, in particular including:
\begin{equation}\label{CuspFlip}
\begin{split}
    \left(1_{1_L\uplus e_L}\bowtie\text{zigzag}^r_L\right)\circ\left(\left(1_{1_L}\uplus i_{i_{L^*}}\right)\bowtie 1_{e_{L^*}}\right)\xRrightarrow[\cong]{\text{CuspFlip}_L}\\
    \xRrightarrow[\cong]{\text{CuspFlip}_L}\left(e_{e_{L^*}}\uplus1_L\bowtie\left(1_{1_L\uplus e_L}\right)\right)\circ\left(\left(1_{e_{L^*}}\uplus1_{1_L}\right)\bowtie\text{zigzag}^l_L\right)
\end{split}
\end{equation}
\begin{equation}\label{zigzagator}
    \left(e_{i_{L^*}}\bowtie1_{e_L}\right)\circ\left(1_{e_L}\bowtie i_{i_{L^*}}\right)\xRrightarrow[\cong]{\text{zigzag}^r_{e_L}}1_{e_L}
\end{equation}
\begin{equation}\label{CuspInversion}
    \text{zigzag}^r_L\circ\left({\text{zigzag}^r_L}\right)^!\xRrightarrow[\cong]{\text{CuspInversion}^r_L}1_L
\end{equation}
For a formal and comprehensive treatment of the various duality components, see \cite{BMS24}\footnote{They only deal with duals of 1-,2-,3-morphisms since their Gray categories don't come with a monoidal structure, but the generalization should be analogous. While monoidal tricategories with duals have yet to appear explicitly in the literature, we shall mainly assume that the typical coherence laws of a monoidal bicategory with duals are each categorified into a structure 3-isomorphism, as should hold in any good definition of a monoidal tricategory with duals - the harder part is figuring out the coherence laws obeyed by these structure 3-isomorphisms, and we will not need those. We will only need these for an optional approach that we sketch later for decomposing a certain 4-cobordism later ($C_\text{max}$). However, even if one doesn't take this optional approach, we will need $e_L,i_L$ morphisms for objects as well as object duals, which should be the starting point for any definition of monoidal tricategories with duals, hence the treatment given in this appendix should work well with any future formalization of such structures.}.
\\
\\
\textbf{Surface operators $\mapsto$ seam data}

Let $A\in D_2$ be a codimension 2-defect and let $B^2_A$ denote the defect 2-manifold obtained by placing a single $A$-decorated 0-stratum at the unit 2-disk's center and no other defects, with the 0-stratum's framing defined by the unit tangent vector pointing in the positive $x$ direction. We can then view this as a defect 2-cobordism $\emptyset\xrightarrow{B^2_A}S^1$ and apply $Z$, obtaining a seam datum $\gamma_A\in Z(S^1)^0$.
\\
\\
\textbf{Seam data $\mapsto$ surface operators, step 1: 2-manifolds}

Conversely, let $\gamma\in Z(S^1)^0$ be a seam datum on the unit circle. We will define a new defect TQFT $(Z_\gamma,\mathbb{D}_\gamma)$ whose defect data is identical except we introduce a new codimension 2 defect, meaning we replace $D_2$ by $D_2\uplus\{\mathcal{O}_\gamma\}$ where $\mathcal{O}_\gamma$ is a new formal symbol. Analogously to the point and line operator case, we will define $Z_\gamma$ on a defect 2-manifold $S$ containing $\mathcal{O}_\gamma$-labeled 0-strata $v_1,\dots,v_n$ by picking some small balls $v_i\in B_i\subseteq S$, identifying the $B_i$ with $B^2_A$ using the framings (which determine framed stratificaiton-preserving diffeomorphisms $\phi_i:B_i\to B^2_A$) and defining $Z_\gamma(S)$ by removing the $B_i$ from $S$ and placing the $\phi_i^{-1}$ images of $\gamma$ on the newly created created boundary circles (formally plugging $\gamma$ into the 2-functor assigned by $Z$ to the 2-cobordism $(S^1)^{\uplus n}\xrightarrow{S\backslash\biguplus_i B_i}\emptyset$ in the closed $S$ case). In particular, the defect 2-cobordisms $\emptyset\xrightarrow{B^2_A}S^1$ and $S^1\xrightarrow{\overline{B^2_A}}\emptyset$ are sent by $Z_\gamma$ to the unique (cocontinuous linear) 2-functor that takes $\text{Vect}\in2\text{Vect}^0=Z(\emptyset)^0$ to $\gamma\in Z(S^1)^0$ and to its dual 2-functor $\text{Hom}_{Z(S^1)}(\gamma,\_)$, respectively, and the composition of those defect 2-cobordisms (which is the unit 2-sphere with its north and south poles hosting opposite-orientation copies of $\mathcal{O}_\gamma$) is therefore sent by $Z_\gamma$ to the 1-category $\text{Hom}_{Z(S^1)}(\gamma,\gamma)$.
\\
\\
\textbf{Step 2: reducing 3-manifolds to elementary processes}
Now consider a defect 3-manifold with boundary $M$, containing some $\mathcal{O}_\gamma$-labeled 1-strata (which may end on $M$'s boundary and may form closed loops inside $M$). Let $h:M\to\mathbb{R}$ be a (stratified) Morse function. This decomposes $M$ into a composition of defect 3-cobordisms $S_1\xRightarrow{M_1}\cdots\xRightarrow{M_n}S_{n+1}$, each of which is of one of three forms:

\begin{enumerate}
    \item $M_i:S_i\Rightarrow S_{i+1}$ is a defect 3-cobordism whose $\mathcal{O}_\gamma$-labeled 1-strata contain no critical points of $h$, hence each such 1-stratum $\ell$ admits a tubular small neighborhood $T_\ell$ together with a canonical identification $T_\ell\cong B^2_A\times[0,1]$, where $T_\ell\cap S_i,\ T_\ell\cap S_{i+1}$ are identified with $B^2_A\times\{0\},\ B^2_A\times\{1\}$ (respectively) and $h|_{T_\ell}$ is identified with a function on $B_A^2\times[0,1]$ of the form $h(x,t)=f(t)$ where $f:[0,1]\to\mathbb{R}$ is monotone in $t$. In other words, each such 1-stratum decomposes $M_i$ into the transversal composition of $1_{B^2_A}\coloneqq B^2_A\times[0,1]:B^2_A\Rightarrow B^2_A$ (i.e. the identity cobordism of $B^2_A$) and $M_i\backslash1_{B^2_A}:S_i\backslash B^2_A\Rightarrow S_{i+1}\backslash B^2_A$.
    \item $M_i:S_i\Rightarrow S_{i+1}$ is a defect 3-cobordism that admits a transversal decomposition into (a defect 3-cobordism equivalent to) $N:B^2_{\bar AA}\Rightarrow D^2$ (where $B^2_{\bar AA}$ is the unit 2-ball with a pair of opposite-orientation $\mathcal{O}_\gamma$-labeled 0-strata at $(\pm\frac{1}{2},0)$ with framings facing the $x$ direction) and $M_i\backslash N:S_i\backslash B^2_{\bar AA}\Rightarrow S_{i+1}\backslash D^2$, where $M_i\backslash N$ is equivalent to an identity 3-cobordism $1_S$ for some defect 2-manifold $S$ and $N$ is the 3-cobordism defined by the 2D movie in which the two $\mathcal{O}_\gamma$ defects of $B^2_{\bar A A}$ approach each other and annihilate (equivalently, $N$ is a solid cylinder with a $\mathcal{O}_\gamma$-labeled arc in its interior with boundaries on the source disk). While there are multiple non-equivalent ways of identifying the corresponding submanifold of $M_i$ with $N$, the framing of the $\mathcal{O}_\gamma$-labeled arc determines a canonical equivalence class, and similarly for the $M_i\backslash N\cong 1_S$ identification.
    \item $M_i:S_i\Rightarrow S_{i+1}$ is a defect 3-cobordism admitting a transversal decomposition into (a defect 3-cobordism equivalent to) $N^!:D^2\Rightarrow B^2_{\bar AA}$ (which is the reflection of $N$ about the horizontal direction, or equivalently the time-reversal of the movie defining $N$) and $M_i\backslash N^!:S_i\backslash D^2\Rightarrow S_{i+1}\backslash B^2_{\bar AA}$, where the latter is of the form $1_S$ for some defect 2-manifold $S$. Once again, the identification of the submanifold of $M_i$ with $N^!$ uses the framings, and similarly for the $M_i\backslash N^!\cong 1_S$ identification.
\end{enumerate}
We thus see that it suffices to specify the $Z_\gamma$ evaluation of three elementary examples of defect 3-cobordisms, namely $1_{B_A}$, $N$ and $N^!$. The first must be sent to the identity pseudonatural transformation of $Z_\gamma(B^2_A):\text{2Vect}\to Z(S^1)$ and the third must be sent to the dual of the second, hence it suffices to specify $Z_\gamma(N)$. The result of this evaluation is forced upon us by preservation of duality data due to a decomposition that we describe below.
\\
\\
\textbf{step 3: obtaining $N$ from duality data}

First, notice that the source $N$, i.e. the 2-cobordism $\emptyset\xrightarrow{B^2_{\bar AA}}S^1$, can be (transversally) decomposed into $\text{Pants}\bowtie\left((B^2_A)^*\uplus B^2_A\right)$, where $\text{Pants}:(S^1)^*\uplus S^1\to S^1$ is the pair of pants 2-cobordism, whose underlying manifold is defined by removing from $D^2$ a pair of small disks whose centers lie at $(\pm\frac{1}{2},0)$. Viewing $N$ as a movie of defect points on the disk $D_2$ (so that the underling manifold of $N$ is $D^2\times[0,1]$ with the second factor being the "time" coordinate), we can assume that for $t\in[0,\frac{1}{2}]$ the movie is stationary (the two defect points remain at $(\pm\frac{1}{2},0)$ with constant framing) while the annihilation occurs at $t=\frac{3}{4}$. We will denote by $N_t$ the $t$th frame of the movie as a defect surface (whose underlying surface is $D^2\times\{t\}$) and by $N_{I}$ the segment $\bigcup_{t\in I}N_t$. Consider a tubular neighborhood $T$ of $\mathcal{O}_\gamma$-labeled arc s.t. for all $t\in[0,\frac{1}{2}]$ the restriction $T\cap N_t$ coincides with $(B^2_A)^*\uplus B^2_A$ under the transversal decomposition of each fixed $t$ frame into $\text{Pants}\bowtie\left((B^2_A)^*\uplus B^2_A\right)$. This horizontally decomposes $N:B^2_{\bar AA}\Rightarrow D^2$ into $B^2_{\bar AA}\xRightarrow{N_1}J\xRightarrow{N_2}D^2$, where:
\begin{itemize}
    \item $J\subseteq N$ is the union of the $t=\frac{1}{2}$ frame's $\text{Pants}$ and the cylinder $\partial\left(T\cap N_{(\frac{1}{2},1]}\right)$. Note that this cylinder is precisely $i_{(S^1)^*}$, so that $J:\emptyset\to S^1$ is the transversal composition $\emptyset\xrightarrow{i_{(S^1)^*}}(S^1)^*\uplus S^1\xrightarrow{\text{Pants}}S^1$.
    \item $N_1:B^2_{\bar AA}\to J$ is $N_{[0,\frac{1}{2}]}\cup T$, which is precisely the transversal composition of $T:(B^2_A)^*\uplus B^2_A\Rightarrow i_{(S^1)^*}$ and $1_\text{Pants}$ (equivalently said, the whiskering of $T$ by $\text{Pants}$). By substituting the definition of $(B^2_A)^*$ in terms of duality data, the source of $T$ can be rewritten as $\left(1_{(S^1)^*}\uplus\left(B^2_A\circ\overline{B^2_A}\right)\right)\bowtie i_{(S^1)^*}$, and we see that (up to a unitor that we suppress) $T$ is then precisely $\left(1_{1_{(S^1)^*}}\uplus e_{\overline{B^2_A}}\right)\bowtie 1_{i_{(S^1)^*}}$.
    \item $N_2:J\Rightarrow D^2$ is $N_{[\frac{1}{2},1]}\backslash T$, which is a 3-cobordism without defects.
\end{itemize}
This shows that $Z_\gamma(N)$ can be decomposed into evaluations of $Z$ and evaluations of $Z_\gamma$ on duality data of $B^2_A$. Since we already fixed $Z_\gamma(B^2_A)$ and $Z_\gamma$ must take duality data in $\text{Bord}^\mathbb{D}_{4,3,2,1}$ to the corresponding duality data in $3\text{Vect}$, we see that there is only one way to define $Z_\gamma$ consistently on $N$, hence on any 3-cobordism with $\mathcal{O}_\gamma$-labeled defects.
\\
\\
\textbf{Step 4: reducing 4-manifolds to elementary processes}

We can apply a similar trick to define the $Z_\gamma$ evaluations of 4-manifold. Let $C$ be a defect 4-manifold (with boundary, and possibly corners and 2-fold corners), and suppose some of its 2-strata are labeled by $\mathcal{O}_\gamma$. Let $h:C\to\mathbb{R}$ be a (stratified) Morse function. This decomposes $M$ into a composition of defect 4-cobordisms $M_1\xRrightarrow{C_1}\cdots\xRrightarrow{C_n}M_{n+1}$, each of which is of one four forms:

\begin{enumerate}
    \item $C_i:M_i\Rrightarrow M_{i+1}$ is (equivalent to a 4-cobordism) of the form $\left(C_i\backslash 1_M\right)\circ1_M$ where $M$ is a defect 3-manifold and $C_i\backslash 1_M:M_i\backslash M\Rrightarrow M_{i+1}\backslash M$ contains no $\mathcal{O}_\gamma$-labeled 2-strata. The equivalence identifying a submanifold of $C_i$ as $1_M$ uses the framing, similarly to the 3-manifold description in the previous step.
    \item $C_i:M_i\Rrightarrow M_{i+1}$ decomposes transversally into (a 4-cobordism equivalent to) $C_\text{max}:B^3_{\circlearrowleft}\Rrightarrow D^3:S^2\Rightarrow S^2$ (where $B^3_\circlearrowleft$ is the unit 3-ball $D^3$ with the standard unknotted embedding of $S^1\hookrightarrow D^3$ colored by $\mathcal{O}_\gamma$) and $C_i\backslash C_\text{max}:M_i\backslash B^3_\circlearrowleft\Rrightarrow M_{i+1}\backslash D^3$, where $C_\text{max}$ can be seen as the 3D movie in which the $\mathcal{O}_\gamma$ circle shrinks towards its center and disappears (so that $C_\text{max}$ has underlying manifold $D^3\times[0,1]$ with the second factor thought of as a "time" coordinate for the movie), which is the standard local model for the maximum of a surface in a 4-manifold w.r.t to a (stratified) Morse function, and $C_i\backslash C_\text{max}$ is equivalent to a 4-cobordism of the form $1_M$ for some defect 3-manifold $M$. The identification of $C_i$'s submanifold with $C_\text{max}$ makes use of the framing, similarly to the 3-manifold description in the previous step.
    \item $C_i:M_i:\Rrightarrow M_{i+1}$ decomposes transversally as in the second form, but with $C_\text{max}$ replaced by $C_\text{min}$, which is the 3-morphism dual $\underline{C_\text{max}}$, or equivalently the result of time-reversing the movie defining $C_\text{max}$, i.e. the standard local model for the minimum of a surface in a 4-manifold w.r.t a (stratified) Morse function.
    \item $C_i:M_i\Rrightarrow M_{i+1}$ decomposes transversally into (a 4-cobordism equivalent to) $C_\text{saddle}:B^3_\asymp\Rrightarrow B^3_\asymptwo:S^2_{4\gamma}\Rightarrow\emptyset$ and $Ci\backslash C_\text{saddle}:M_i\backslash B^3_\asymp\Rrightarrow M_{i+1}\backslash B^3_\asymptwo$, where the latter is a 4-cobordism equivalent to $1_M$ for some defect 3-manifold $M$, $S^2_{4\gamma}$ is the unit 2-sphere with four $\mathcal{O}_\gamma$-labeled points distributed at equal distances along the equator with alternating orientations (equivalently, $S^2_{4\gamma}=\overline{B^2_{\overline AA}}\bowtie B^2_{\overline AA}$ where $B^2_{\overline AA}$ is the 2-cobordism from the 3-manifold construction), $B^3_\asymp,\ B^3_\asymptwo$ are 3-balls with a pair of $\mathcal{O}_\gamma$ arcs in the horizontal plane that contains the equator that are blackboard framed w.r.t this plane (note that there are two such non-isotopic decorated stratifications of $B^3$ up to a contractible space of choices, and we define the $B^3_\asymp,\ B^3_\asymptwo$ to be some arbitrary representatives of each equivalence class), and finally $C_\text{saddle}$ is the defect 4-cobordism given by the movie inside the unit 3-ball (so that the underlying 4-manifold is $D^3\times[0,1]$ with the $[0,1]$ being the "time" coordinate) in which the two arcs of $B^3_\asymp$ join at the center of the unit 3-ball then immediately split to form $B^3_\asymptwo$ (i.e. the standard local model for the saddle of a surface in a 4-manifold). As usual, identifying a submanifold of $C_i$ with $C_\text{saddle}$ crucially uses the framing.
\end{enumerate}
We thus see that it suffices to specify the $Z_\gamma$ evaluations of four elementary examples (namely $1_M,C_\text{max},C_\text{min},C_\text{saddle}$), analogously to the 3-manifold case, and as in that lower dimensional case they are will completely specified by the requirement that duality data maps to duality data under $Z_\gamma$. Identities must be sent to identities under $Z_\gamma$ and 3-morphism duals to 3-morphism duals, so it suffices to consider $C_\text{max}$ and $C_\text{saddle}$. We will show that they can be decomposed into duality data of defect 3-manifolds (whose evaluations we have already specified), hence finishing the description of $Z_\gamma$. We will describe a pair of distinct approaches to doing so, using one of them in the $C_\text{max}$ case and the other in the $C_\text{saddle}$ case, though each approach can be straightforwardly adapted to the other case. The latter approach will be much shorter while the former will follow the same ideas as in the 3-manifold definition.
\\
\\
\textbf{Step 5: obtaining $C_\text{max}$ from duality data}

\emph{\color{BlueGreen}Remark: the long horizontal composition in \ref{SolTor} (which expresses $\text{SolTor}_\gamma$ in terms of duality data), as well as the vertical decomposition of $T$ into five 4-cobordisms interpolating between analogous long horizontal compositions (that we introduce in the next paragraph, see \ref{prior to T2}, \ref{prior to T3}, \ref{prior to T4}, \ref{prior to T5}), were obtained through careful mental visualization of 4-manifolds and stratified Morse functions therein\footnote{Initially obtained during a lucid dream, which the author finds to be quite a convenient tool for visualizations of such manifolds and for 4D/5D Morse theoretic decompositions.}. We thus urge to reader to draw pictures as they read this proof, using whichever method of visualization they find most illuminating. Note that this can be done more systematically by working with the fully extended (symmetric monoidal) tetracategory $\text{Bord}^D_{4,3,2,1,0}$ (with duals), within which the circle $S^1$ splits into a composition of two intervals, since this induces a splitting of each component of $S^1$'s duality data into pairs. In particular, the defect 3-,4-cobordisms appearing in the explicit vertical decomposition of $T$ (all of which are pure duality data) split into pairs of handle attachments. The author's chosen method of visualization implicitly used this extra structure, before extracting a description that does not rely on it.}

Suppose that the movie of defect lines defining $C_\text{max}$ is completely stationary for $t\in[0,\frac{1}{2}]$ and that the vanishing moment occurs at $t=\frac{3}{4}$. Denote by $C^t_\text{max}$ the restriction of $C_\text{max}$ to the $t$th frame and denote by $C^{[a,b]}_\text{max}$ the segment $C^{[a,b]}_\text{max}\coloneqq\bigcup_{t\in[a,b]}C^t_\text{max}$. Let $T$ be a small tubular neighborhood of the $\mathcal{O}_\gamma$-labeled cap whose restriction to $C^t_\text{max}$ is the standard solid torus with a $\mathcal{O}_\gamma$ circle wrapping its core for all $t\in[0,\frac{1}{2}]$, and note that this defect solid torus (denoted $\text{SolTor}_\gamma$) can be identified with the horizontal composition:
\begin{equation}\label{SolTor}
\begin{split}
    \emptyset\xRightarrow{i_{\overline{B^2_A}}} \overline{B^2_A}\bowtie B^2_A\xRightarrow{e^{\overline{B^2_A},r}\bowtie i^{B^2_A,r}}e_{S^1}\bowtie\left(\left(B^2_A\right)^*\uplus1_{S^1}\right)\bowtie\left(\overline{\left(B^2_A\right)^*}\uplus1_{S^1}\right)\bowtie i_{S^1}=\\
    =e_{S^1}\bowtie\left(\left(\left(\overline{B^2_A}\uplus1_{(S^1)^*}\right)\bowtie i_{(S^1)^*}\right)\uplus1_{S^1}\right)\bowtie\left(\left(e_{(S^1)^*}\bowtie(B^2_A\uplus 1_{(S^1)^*})\right)\uplus1_{S^1}\right)\bowtie i_{S^1}=\\
    =e_{S^1}\bowtie\left(\left(\left(\overline{B^2_A}\uplus1_{(S^1)^*}\right)\bowtie i_{(S^1)^*}\bowtie e_{(S^1)^*}\bowtie(B^2_A\uplus 1_{(S^1)^*})\right)\uplus1_{S^1}\right)\bowtie i_{S^1}\xRightarrow{\cdots\bowtie e_{e_{(S^1)^*}}\bowtie\cdots}\\
    \xRightarrow{\cdots\bowtie e_{e_{(S^1)^*}}\bowtie\cdots}e_{S^1}\bowtie\left(\left(\left(\overline{B^2_A}\uplus1_{(S^1)^*}\right)\bowtie(B^2_A\uplus 1_{(S^1)^*})\right)\uplus1_{S^1}\right)\bowtie i_{S^1}=\\
    =\left(\overline{B^2_A}\bowtie B^2_A\right)\uplus\left(e_{S^1}\bowtie i_{S^1}\right)\xRightarrow{e_{B^2_A}\uplus 1_{\left(e_{S^1}\bowtie i_{S^1}\right)}}e_{S^1}\bowtie i_{S^1}
\end{split}
\end{equation}
where the first equality uses the definition of right mates, whereas the second and third equality are suppressed unitors/$\uplus\longleftrightarrow\bowtie$ interchangers. Now notice that for all $t\in[0,\frac{1}{2}]$ the tubular neighborhood $T$ defines a horizontal decomposition of $C^t_\text{max}$ into $T\cap C^t_\text{max}=
\text{SolTor}_\gamma$ and $B^3\backslash\text{SolTor}_\gamma$, and this horizontal decomposition induces a decomposition of the 3-cobordism:
\begin{equation}\label{first half}
    C^{[0,\frac{1}{2}]}_\text{max}\cup T:\overbrace{C^0_\text{max}}^{\cong B^3_\circlearrowleft}\Rrightarrow\overbrace{\left(C^\frac{1}{2}_\text{max}\backslash T\right)}^{\cong B^3_\circlearrowleft\backslash\text{SolTor}_\gamma}\cup_{\underbrace{C^\frac{1}{2}\cap \partial T}_{\cong\partial\text{SolTor}_\gamma=e_{S^1}\bowtie i_{S^1}}}\overbrace{\left(\partial T\cap C^{[\frac{1}{2},1]}_\text{max}\right)}^{\cong i_{\overline{i_{S^1}}}}
\end{equation}
into the horizontal composition of $1_{B^3_\circlearrowleft\backslash\text{SolTor}_\gamma}$ (which is a 4-cobordism without defects) and $T:\text{SolTor}_\gamma\Rrightarrow i_{\overline{i_{S^1}}}$. The full 4-cobordism $C_\text{max}$ is then the vertical composition of \ref{first half} and:
\begin{equation}
    C^{[\frac{1}{2},1]}_\text{max}\backslash\text{interior}(T):\overbrace{\left(C^\frac{1}{2}_\text{max}\backslash T\right)}^{\cong B^3_\circlearrowleft\backslash\text{SolTor}_\gamma}\cup_{\underbrace{C^\frac{1}{2}\cap \partial T}_{\cong\partial\text{SolTor}_\gamma=e_{S^1}\bowtie i_{S^1}}}\overbrace{\left(\partial T\cap C^{[\frac{1}{2},1]}_\text{max}\right)}^{\cong i_{\overline{i_{S^1}}}}\Rrightarrow B^3,
\end{equation}
which is also a 4-cobordism without defects. It thus suffices to understand the $Z_\gamma$ evaluation of the defect 4-cobordism $T:\text{SolTor}_\gamma\Rrightarrow i_{\overline{i_{S^1}}}:\emptyset\Rightarrow e_{S^1}\bowtie i_{S^1}$. To do so, we will provide a description of $T$ entirely in terms of duality data of defect 3-cobordisms, and since we already specified the $Z_\gamma$ evaluations of defect 3-cobordisms this will also specify the $Z_\gamma$ evaluation of $T$, since duality data must be preserved under $Z_\gamma$.

We will define $T:\text{SolTor}_\gamma\Rrightarrow i_{\overline{i_{S^1}}}:\emptyset\Rightarrow e_{S^1}\bowtie i_{S^1}$ as a vertical composition of five 4-cobordisms $T=T_5\cdot T_4\cdot T_3\cdot T_2\cdot T_1$, the first of which will be defined as:
\begin{equation}
    i_{i_{\overline{i_{S^1}}}}\circ 1_{\text{SolTor}_\gamma}:\text{SolTor}_\gamma\Rrightarrow i_{\overline{i_{S^1}}}\circ e_{i_{S^1}}\circ \text{SolTor}_\gamma.
\end{equation}
Recalling the definition of $\text{SolTor}_\gamma$ from \ref{SolTor} as a long horizontal composition, we can write it without sources and targets:
\begin{equation}
    \left(e_{B^2_A}\uplus 1_{e_{S^1}\bowtie i_{S^1}}\right)\circ\left(\cdots\bowtie e_{e_{(S^1)^*}}\bowtie\cdots\right)\circ\left(e^{\overline{B^2_A},r}\bowtie i^{B^2_A,r}\right)\circ i_{\overline{B^2_A}}
\end{equation}
or using zigzag 2-isomorphisms (that is, suppresing interchangers):
\begin{equation}
    \left(e_{B^2_A}\uplus 1_{e_{S^1}\bowtie i_{S^1}}\right)\circ\left(\cdots\bowtie e_{e_{(S^1)^*}}\bowtie\cdots\right)\circ\left(\text{zigzag}^r_{S^1}\bowtie\text{zigzag}^l_{S^1}\right)\circ i_{\overline{B^2_A}}
\end{equation}
so that the target 3-cobordism of $T_1$ is:
\begin{equation}
    i_{\overline{i_{S^1}}}\circ e_{i_{S^1}}\circ \left(e_{B^2_A}\uplus 1_{e_{S^1}\bowtie i_{S^1}}\right)\circ\left(\cdots\bowtie e_{e_{(S^1)^*}}\bowtie\cdots\right)\circ\left(\text{zigzag}^r_{S^1}\bowtie\text{zigzag}^l_{S^1}\right)\circ i_{\overline{B^2_A}}
\end{equation}
which by applying a higher interchanger becomes:
\begin{equation}\label{prior to T2}
    i_{\overline{i_{S^1}}}\circ e_{B^2_A}\circ \left(e_{i_{S^1}}\uplus 1_{e_{S^1}\bowtie i_{S^1}}\right)\circ\left(\cdots\bowtie e_{e_{(S^1)^*}}\bowtie\cdots\right)\circ\left(\text{zigzag}^r_{S^1}\bowtie\text{zigzag}^l_{S^1}\right)\circ i_{\overline{B^2_A}}
\end{equation}
$T^{-1}_2,T_3,T_4$ will then be applications of \ref{CuspFlip}, \ref{zigzagator}, and the $l$ version of \ref{CuspInversion} (respectively). Applying the inverse $\text{CuspFlip}_{S^1}$ that we denote by $T_2$ takes \ref{prior to T2} to something of the form:
\begin{equation}\label{prior to T3}
    i_{\overline{i_{S^1}}}\circ e_{B^2_A}\circ \left(e_{i_{S^1}}\uplus 1_{e_{S^1}\bowtie i_{S^1}}\right)\circ\left(\cdots\bowtie(\text{zigzag}^l_{S^1})^!\right)\circ\left(\cdots\bowtie i_{i_{(S^1)^*}}\bowtie\cdots\right)\circ\left(\cdots\bowtie\text{zigzag}^l_{S^1}\right)\circ i_{\overline{B^2_A}}
\end{equation}
then applying the $\text{zigzag}^r_{S^1}$ that we denote by $T_3$ (together with a suppressed higher interchanger) takes \ref{prior to T3} to something of the form:
\begin{equation}\label{prior to T4}
    i_{\overline{i_{S^1}}}\circ e_{B^2_A}\circ\left(\cdots\bowtie(\text{zigzag}^l_{S^1})^!\right)\circ\left(\cdots\bowtie\text{zigzag}^l_{S^1}\right)\circ i_{\overline{B^2_A}}
\end{equation}
then applying $T_4$ we get:
\begin{equation}\label{prior to T5}
    i_{\overline{i_{S^1}}}\circ e_{B^2_A}\circ i_{\overline{B^2_A}}.
\end{equation}
Finally, we define $T_5$ to be $1_{i_{\overline{i_{S^1}}}}\circ e_{i_{\overline{B^2_A}}}$, which takes \ref{prior to T5} to $i_{\overline{i_{S^1}}}$. Overall, we indeed see that $T_5\circ\cdots\circ T_1$ is a 4-cobordism from $\text{SolTor}_\gamma$ to $i_{\overline{i_{S^1}}}$ as we claimed.
\\
\\
\textbf{Step 6: obtaining $C_\text{saddle}$ from duality data}

First, notice that $B^3_\asymp:S^2_{4\gamma}\Rightarrow\emptyset$ admits a decomposition into:
\begin{equation}
    \emptyset\xRightarrow{i_{\overline{B^2_{\overline AA}}}}\overline{B^2_{\overline AA}}\bowtie B^2_{\overline AA}\xRightarrow{\left(\overline{N}^!\circ \overline{N}\right)\bowtie1_{B^2_{\bar AA}}}\overline{B^2_{\overline AA}}\bowtie B^2_{\overline AA}=S^2_{4\gamma}
\end{equation}
where $B^2_{\overline AA}$ and $N:B^2_{\overline AA}\Rightarrow D^2:\emptyset\to S^1$ are as in the 3-manifold construction from before, and $\overline{N}:\overline{B^2_{\overline AA}}\Rightarrow \overline{D^2}:S^1\to\emptyset$ is $N$'s mate w.r.t the $\overline{\_}$ operation on 1-morphisms. On the other hand, $B^3_\asymptwo$ admits a decomposition into:
\begin{equation}
    \emptyset\xRightarrow{i_{\overline{B^2_{\overline AA}}}}\overline{B^2_{\overline AA}}\bowtie B^2_{\overline AA}\xRightarrow{1_{\overline{B^2_{\overline AA}}}\bowtie1_{B^2_{\bar AA}}}\overline{B^2_{\overline AA}}\bowtie B^2_{\overline AA}=S^2_{4\gamma}
\end{equation}
and so the two are related by the 4-cobordism:
\begin{equation}
    \left(e_{\overline{N}}\bowtie1_{1_{B^2_{\bar AA}}}\right)\circ 1_{i_{\overline{B^2_{\overline AA}}}}:\overbrace{\left(\left(\overline{N}^!\circ \overline{N}\right)\bowtie1_{B^2_{\bar AA}}\right)\circ i_{\overline{B^2_{\overline AA}}}}^{B^3_\asymp}\Rrightarrow\overbrace{\left(1_{\overline{B^2_{\overline AA}}}\bowtie1_{B^2_{\bar AA}}\right)\circ i_{\overline{B^2_{\overline AA}}}}^{B^3_\asymptwo}.
\end{equation}
This 4-cobordism is precisely $C_\text{saddle}$.

\subsubsection{Concluding remark on independence of Morse function choices}
In this appendix, we have shown that the evaluation of the defect TQFT on cobordisms with defects can be computed from its evaluation on cobordisms with defects of lower codimension, by associating to every defect a corresponding object in one of the (higher) categories assigned to spheres. Specifically, we showed that \emph{given} a TQFT with defects, one can recover an equivalent TQFT with defects using those associated objects and the extended TQFT's evaluations on cobordisms without defects, with the original TQFT with defects' axioms required for the latter to be well defined (i.e. independent of the choice of decompositions/Morse functions used in the process). In principle, one should be able to show this without using the original defect TQFT's properties, allowing one to construct a defect TQFT from any extended TQFT without defect + sets of distinguished objects in the corresponding sphere categories. We will not show this in general (most prominently in the surface operator case) - this requires a heavy Cerf-theoretic argument\footnote{In the particular case of surface operators in 4D TQFT, this amounts to showing invariance under the Carter-Saito moves.}, closely related to the cobordism hypothesis with defects/singularities. \cite{Lur09} covers this in the $(\infty,n)$-categorical setting, and \cite{SP09}'s approach should be the relevant one for our explicit, $(n,n)$-categorical setting. However, since we constructed everything explicitly in this paper series, we could just directly construct the corresponding defect TQFTs without invoking the various generalizations of the cobordism hypothesis; the top dimensional part is covered in \cite{ReischI}, and the extension of these path integrals with defects to a twice extended TQFT with defects will be covered in \cite{ReischVI}.

\section{The space of embedded graphs dual to a given triangulation is contractible}\label{contract}

In this section we prove that the space of graphs embedded into a surface that are dual to a (fixed) triangulation is smoothly contractible in the weak sense (i.e. all smooth homotopy groups vanish). We do so by constructing an explicit (strong) deformation retraction to a certain nested fiber bundle, then show that its fibers and base are smoothly contractible. We expect that the proof can be upgraded to a strong deformation contraction, a fact we will not need for the paper.

\subsection{Preliminary notions and definitions}

\subsubsection{Quick review of diffeological spaces}

In this paper we often encountered spaces which seem to have a natural geometric or smooth structure, yet don't fit into the (highly restrictive) definition of an ordinary manifold, most frequently due to infinite dimensionality. To generalize manifolds to infinite dimensions, a natural and minimally-seeming solution would be to replace the local model that defines manifolds from $\mathbb{R}^n$ to some well behaved notion of "$\mathbb{R}^\infty$". While the usual topological version $\mathbb{R}^\infty\coloneqq\text{Colim}_{n\to\infty}(\mathbb{R}^n)$ has the right topology, to do differential geometry we need more structure, and the popular candidate is to use \emph{Frechet spaces}, i.e. (locally convex) metrizable topological vector spaces that are complete in a metric-independent way, and the corresponding manifold generalization is known as a \emph{Frechet manifold}. This is essentially the most restrictive notion of an infinite dimenisonal manifold, and while all spaces considered in this paper are Frechet manifolds (or their higher categorical versions), it will be much more convenient practically to actually generalize further from "topological spaces with infinite dimensional vector spaces as local models", since the highly restrictive notion of a Frechet manifold (or any of its other variations, say replacing Frechet spaces with Banach or Hilbert spaces) is inherently functional-analytic, making proofs quite technical. Instead, we will use the notion of a \emph{diffeological space}, or more generally a \emph{smooth $\infty$-groupoid}.

\paragraph{Diffeology}

The essential idea behind a diffeological space is to axiomatize the notion that a "smooth" space is something that can be probed by $\mathbb{R}^n$ for all $n$ in a compatible manner, with the choice of smooth structure on a space being a choice of which such probing maps are declared smooth and which aren't. Formally (see e.g. \cite{IZ13}), a \emph{diffeology} on a set, or a \emph{diffeological space}, is a set $X$ together with a distinguished subset $\text{Map}(U,X)\subseteq\text{Hom}_\text{set}(U,X)$ (where $\text{Hom}_\text{set}(U,X)$ is the collection of set theoretical maps $U\to X$) for each open $U\in\mathbb{R}^n$ and $n\in\mathbb{N}$ called the \emph{plots} or \emph{parametrizations} of $X$, satisfying the following axioms:

\begin{itemize}
    \item \textbf{Covering}: Constant maps are plots.
    \item \textbf{Locality/Gluing}: If a map $p:U\to X$ has the property that every point in $U$ has a neighborhood $V\subseteq U$ s.t. $p|_V:V\to X$ is a plot, then $p$ is a plot.
    \item \textbf{Compatibility/naturality} If $p:U\to X$ is a plot and $\phi:U\to U'$ is smooth for $U\subseteq\mathbb{R}^n,\ U'\subseteq\mathbb{R}^m$, then $p\circ\phi:U'\to X$ is a plot.
\end{itemize}
The above definition is the one that we truly make use of in the paper (rather than the extra structure in a Frechet manifold), and the one most relevant for infinite dimensional manifolds arising for instance from any variation and reasonable subspace/quotient of mapping spaces of finite dimensional manifolds (and indeed these are all the cases of interest in this paper). Due to this simple, concrete definition, diffeological spaces are quite easy to work with. Note that diffeological spaces form a natural category, with a map $f:X\to X'$ of diffeological spaces considered \emph{smooth} iff for each plot $p:U\to X$ the map $f\circ p:U\to X'$ is a plot.

\paragraph{A more general setting}

While diffeological spaces may sound like a rather wide generalization, their definition still includes a few unnecessary restrictions. More generally, any sheaf $F$ on $\text{Cart}$, the category whose objects are the euclidean/cartesian spaces $\mathbb{R}^n$ and whose morphisms are smooth maps (with the standard Groethendieck topology\footnote{So that a sheaf on $\text{Cart}$ is a presheaf $F\in\text{Func}(\text{Cart}^\text{op},\text{Set})$ such that for each (good) open cover $\left\{U_\alpha\hookrightarrow\mathbb{R}^n\right\}$ the set $F(\mathbb{R}^n)$ is naturally isomorphic to the equalizer $\text{Eq}\left(\prod_\alpha F(U_\alpha) \mathrel{\substack{\xrightarrow{\;\;\;\;} \\[-0.4ex] \xrightarrow[\;\;\;\;]{}}}\prod_{\alpha,\beta}F(U_\alpha\cap U_\beta)\right)$.}) can be regarded as a \emph{smooth space/set}, even without an underlying object $X$ for which $F(\mathbb{R}^n)$ is a subset of $\text{Hom}_\text{set}(\mathbb{R}^n,X)$, with the latter concrete case embedding the diffeology category in $\text{Sh}(\text{Cart})$. Similarly, one can define diffeological/smooth $\infty$-groupoid by considering those simplicial objects $\Delta^\text{op}\to\text{Diffeology},\ \Delta^\text{op}\to\text{Sh}(\text{Cart})$ (with $\Delta$ the category of simplices with their canonical inclusions as morphisms) that form Kan complexes, with notable special cases including the diffeological higher groups considered in this paper (say $\text{Diff}(S)$ for a surface $S$, which we considered as a diffeological 2-group, or equivalently a diffeological 2-groupoid with one object), (higher) orbifolds and most moduli stacks encountered in physics. Together, diffeological $\infty$-groupoids furnish the $(\infty,1)$-category $\text{Sh}_{(\infty,1)}(\text{Cart})$. Following Schreiber (see \cite{Sch-dcct}), essentially all that one needs to do geometry is the adjoint pair $\text{Disc}\dashv\Gamma$ defining the underlying $\infty$-groupoid of points of a smooth $\infty$-groupoid and the discrete smooth $\infty$-groupoid realizing a given $\infty$-groupoid:

\begin{equation}
    \text{Sh}_{(\infty,1)}(\text{Cart})\underset{\text{Disc}}{\overset{\Gamma}{\rightleftarrows}}\infty\text{Grpd}
\end{equation}
together with their left and right adjoints $\Pi\dashv\text{Disc}\dashv\Gamma\dashv\text{CoDisc}$ (with $\Pi$ extracting the "fundamental $\infty$-groupoid" and $\text{CoDisc}$ returning the "maximally glued together" smooth $\infty$-groupoid realizing a given $\infty$-groupoid). The above only make use of the $\infty$-topos structure of $\text{Sh}_{(\infty,1)}(\text{Cart})$, hence it be replaced by any $\infty$-topos admitting such adjoints, obtaining the very general notion of a \emph{cohesive $\infty$-topos}, one of the most general settings in which to do geometry.

While we will only need the rather concrete notion of a diffeological space/$n$-groupoid, it is useful to keep the above in mind, remembering that we only need few pieces of the involved structures.

\subsubsection{Setup}

\paragraph{Tripods and foams}

Let $I\coloneqq[0,1]$ be the unit interval with its two canonical pointings $p_i:\{i\}\hookrightarrow I$ for $i=0,1$ and with its canonical orientation. We can consider the standard abstract tripod $\text{Trip}$, which is the pushout of the triple span:

\begin{equation}
    \begin{tikzcd}[column sep=small]
      & I & \\
      & \left\{0\right\} \arrow[u, "p^1_0"'] \arrow[dl, "p^2_0"'] \arrow[dr, "p^3_0"] & \\
      I & & I
    \end{tikzcd}
\end{equation}
or in other words the coequalizer:
\begin{equation}
    \text{Trip}\coloneqq \text{Coeq}(p_0\uplus p_0\uplus p_0).
\end{equation}
$\text{Trip}$ admits a canonical pointing $P_0:\{0\}\to\text{Trip}$, which we call the \emph{Tripod nexus}, as well as three embeddings $J^i:I\to\text{Trip}$ and three \emph{endpoints} $P_1^i\coloneqq J\circ p_0:\{0\}\hookrightarrow\text{Trip}$. More generally, let $S$ be a compact oriented surface (possibly with boundary) and let $\Delta$ be an ordered triangulation on $S$, with sets of $k$-simplices denoted by $\Delta^k$. These admit face maps induced by the order on the vertices:

\begin{equation}
    \partial_{01},\ \partial_{12},\ \partial_{02}:\Delta^2\to\Delta^1,\quad \partial_0,\ \partial_1:\Delta^1\to\Delta^0.
\end{equation}
Now consider the \emph{abstract Poincare dual} of $\Delta$, denoted $F_\Delta$, which we define as the colimit of a certain diagram in the $\text{Diffeology}$ category. For each $s\in \Delta^2$ consider a distinct copy of $\text{Trip}$ denoted $\text{Trip}_s$, and for each edge $e\in\Delta^1$ consider a distinct copy of the interval $I_e$. For each such edge $e\in\Delta^1$, there are unique $s_e^\pm\in\Delta^2$ that admit $e$ as one of their faces, with orientation agreeing with the induced by the order in the $s_e^+$ case and disagreeing with it in the $s_e^-$ case. This induces a pair of smooth injections $\text{Leg}^\pm_e:I_e\to \text{Trip}_{s_e^\pm}$, with the $+$ case mapping $I_e$ to the corresponding tripod leg through the identity map $\text{id}_I$ and the $-$ case maps $I_e$ to the same leg through the flip map $1-\text{id}_I$. Overall, $\text{Leg}_e^+$ maps the $0$ of $I_e$ to the tripod nexus and $\text{Leg}^-_e$ maps the $1$ of $I_e$ to the tripod nexus. We then define:

\begin{equation}
    F_\Delta \coloneqq \text{Colim}\left(\coprod_{e}I_e \mathrel{\substack{\xrightarrow{\;\;\text{Leg}^+\;\;} \\[-0.4ex] \xrightarrow[\;\;\text{Leg}^-\;\;]{}}} \coprod_s \text{Trip}_s\right)=\text{Coeq}\left(\coprod_e\text{Leg}^+_e,\coprod_e\text{Leg}^-_e\right).
\end{equation}

We will work with the closed $S$ case, but the proof generalizes directly to the case of $S$ with boundary.

\paragraph{spaces of embeddings and $\text{GL}^+_2(\mathbb{R})$ orbits}

The manifold structure of $I$ induces a diffeological structure on $\text{Trip}$ and $F_\Delta$ (Since the $\text{Diffeology}$ category is a cosmos), hence also on corresponding mapping spaces of the two into manifolds. However, this is not the diffeology that we need for foam spaces. Instead, we will consider spaces of embeddings of the two into manifolds, where an embedding will be defined as a map $\iota:F_\Delta\to S$ (or $\iota:\text{Trip}\to D^2$) such that the restriction to each leg $\iota\circ\text{Leg}^\pm_e$ (or $\iota\circ J^i$) is a smooth embedding of the corresponding arc, so that the various arc embeddings are pairwise disjoint away from the nexuses. We will put on such spaces the diffeology whose plots are multiparameter isotopies of such embeddings. In particular, let $X$ be the subspace of the space of embeddings $\iota:F_\Delta\to S$ for which:

\begin{itemize}
    \item $\text{Im}\iota\cap\Delta^0=\emptyset$
    \item $\iota$ takes every tripod leg to an arc disjoint from $\Delta^0$ that intersects only its corresponding edge, transversally, and at a single point.
    \item $\iota$ sends every tripod nexus to the interior of its corresponding $s\in\Delta^2$.
    \item The germ of tripods at the nexus lies in the Y-shaped orbit of ray triples.
\end{itemize}
Regarding the last condition\footnote{A complication that the author learned of from Yael Karshon.}, recall that the moduli spacef\footnote{It should truly be considered as a moduli stack since we will take $\text{GL}_2^+(\mathbb{R})$ quotients, but we describe below only the underlying spaces.} $\text{Rays}_\mathbb{R}$ of ray triples starting at the origin admits a canonical action of $\text{GL}^+_2(\mathbb{R})$ which stratifies it into the following orbits:

\begin{enumerate}
    \item The maximally degenerate orbit, for which all rays coincide. The underlying space $O_\text{max}$ of this orbit is a 1D stratum of $\text{Rays}_\mathbb{R}$ diffeomorphic to $S^1$.
    \item The three disjoint orbits consisting of pairs of coincident rays together with a single ray in the opposite direction, whose underlying spaces $O_1,O_2,O_3$ form 1D strata of $\text{Rays}_\mathbb{R}$ each diffeomorphic to the circle.
    \item The half-plane orbits, consisting of pairs of rays in opposite directions with a third ray in one of the two open half planes that they divide the plane into, whose disjoint underlying spaces $O^{1,\pm}_\text{half},O^{2,\pm}_\text{half},O^{3,\pm}_\text{half}$ form 2D strata of $\text{Ray}_\mathbb{R}$ diffeomorphic to the open annulus, with the $\pm$ corresponding to the choice of half plane for the third ray.
    \item The coincident pair orbits, consisting of triples with a coincident pair and a third ray that does not lie on the line they span, whose disjoint underyling spaces $O^{1,\pm}_\text{pair},O^{2,\pm}_\text{pair},O^{3,\pm}_\text{pair}$ form 2D strata of $\text{Ray}_\mathbb{R}$ diffeomorphic to the open annulus, with the $\pm$ corresponding to the choice of half plane for the third ray.
    \item The convex orbits, consisting of those triples that are entirely disjoint and lie in a single positive cone, whose underlying spaces $O^{1,\pm}_\text{generic},O^{2,\pm}_\text{generic},O^{3,\pm}_\text{generic}$ are 3D strata diffeomorphic to the open solid torus, indexed by which ray is the middle ray and what order do the other two rays lie in.
    \item The $Y$-shaped orbits, consisting of those triple that don't fit into a single half plane, whose underlying spaces $O^\pm_Y$ are the 3D stratum of interest, indexed by choice of cyclic order.
\end{enumerate}
Each tripod embedding picks out an element of this space by looking at the nexus germ, and the last condition in $X$'s definition demands this element lies in $O^+_Y$. The choice of orbit to land in is invariant under isotopies\footnote{Since the germ only sees the $\text{GL}^+_2(\mathbb{R})$ action induced by an isotopy}, hence this condition simply picks out a collection of connected components from the space of embeddings (and we will see that indeed it picks out a single component). Note that this condition is indeed guaranteed by our definition of foams, since they come with a diffeomorphism to the unit 2-disk which takes them to progressive diagrams\footnote{More precisely, we should work not with general progresive diagrams, but a specific standard model, since progressive diagram may in general fit into some of the degenerate cases. This is a technicality that we assume in our definition of foams.} of 1-morphisms $f:A\Box B\to C$ in the sense \cite{BMS24}.

\subsubsection{Goal and conventions}

Our goal will be to show that $X$ is deformation contractible in the diffeological sense. We will do so in a collection of steps, each time reducing $X$ to a simpler space. Note that while $X$ consists of spaces of embeddings, the paper uses a space of subsets, so they differ by the tracking of parametrization. The space of parametrizations for a fixed arc image is the space of oriented self diffeomorphisms rel boundary of $I$, which is smoothly deformation contractible by the standard linear deformation contraction, and the quotient map that forgets parametrizations is a diffeological fiber bundle $X\to X/\text{parametrization}$, so the two results are equivalent. The same holds for all spaces of arc and tripod embeddings considered below, so we can freely interpolate between the parametrized and unparametrized pictures.

For later use, fix a bump function $\phi:B^2\to\mathbb{R}$ satisfying $\phi(x)=1$ for all $|x|<\frac{1}{2}$ and $\phi(x)=0$ for all $|x|>\frac{3}{4}$ with monotone radial decay. Whenever we refer to a bump function in a ball, we will use $\phi(\lambda x)$ as a model, where $\lambda=\frac{1}{r}$ and $r$ is the radius of the ball. We will also fix diffeomorphisms\footnote{More precisely, the $s\rightarrow D^2$ is a homeomorphism that restricts to a diffeomorphism outside $\Delta^0$.} $s\xrightarrow{\cong}D^2,\ e\xrightarrow{\cong}I$ for each $s\in\Delta^2,\ e\in\Delta^1$, so that we can freely use the canonical Riemanian metrics on subspaces of $\mathbb{R}^n$ when dealing with velocity fields supported on a single simplex, and we will choose a small collar $\text{int}e\subseteq U_e\subseteq S$ of the interior of each $e\in\Delta^1$ together with an identification $U_e\cong \text{int}e\times[-1,1]$ compatible with the above diffeomorphisms, so that Riemannian geometry can also be done at the interface of a pair of 2-simplices. In particular, this picks out a distinguished germ of arcs intersecting each point in the interior of an edge $e$, mainly those that are "straight" w.r.t the pulled back Riemannian metric.

\subsection{Step 1 - straightening and centralizing near the edges}\label{straightening}

Let $e\in\Delta^1\mapsto p_e\in e$ be an arbitrary choice of point in the interior of each edge of $\Delta$ that we think of as the "center" of the edge. Recall that we chose a collar neighborhood of the interior of $e$, which fixed a distinguished germ of arcs intersecting $p_e$ that we think of as "straight". Consider $X_\text{straight}$, the subspace of $X$ consisting of foams intersecting each $e$ in $p_e$ whose germs are straight w.r.t these choices. Our first step will be to define a smooth deformation retraction $X\to X_\text{straight}$.

To do so, first note that to each $\iota:F_\Delta\to S$ we can assign a collection of small balls $B^\iota_e$ with origin at $\text{Im}\iota\cap e$ and radius $r_e$ sufficiently small so that $B^\iota_e$ intersects $\Delta$ only through the pair of 2-simplices containing $e$ (not including $\partial_0e,\partial_1e$) and such that its intersection with $\text{Im}\iota$ pulls back under $\iota$ to a small neighborhood of the point $\iota^{-1}\left(\text{Im}\iota\cap e\right)$. Note that $e\mapsto r_e$ can be chosen so as to be a smooth map $X\to\mathbb{R}^{|\Delta^1|}$, and we assume this in all that follows. Then, we can push each $F_\Delta$ along a certain velocity field supported in $B^\iota_e$ to make it intersect $e$ at $p_e$, and note that $B^\iota_e$ moves with the foam; to construct this velocity field, parallel transport $\text{Im}\iota\cap e$ to the entirety of $B^\iota_e$ using the Riemannian metric pulled back from our chosen diffeomorphisms, then weigh by our chosen (rescaled) bump function to cut it off outside $B^\iota_e$. Overall, we obtain a smooth path of automorphisms $\gamma:X\times[0,1]\to X$ (starting at the identity) that takes every embedded foam to one intersecting each $e$ at $p_e$.

To straighten the germs at the $p_e$, recall that the foam intersects $e$ transversally, hence our choices of collars and fixed diffeomorphisms give us a description of $\text{Im}\iota$ in the collar $U_e$ as a graph $f(x)$, where $f$ is valued in the coordinate of $e$ (pulled back from the diffeomorphism $e\xrightarrow{\cong}$) and $x$ is the fiber coordinate of the collar. We can then consider the smooth deformation retraction of $\gamma(X,1)$ onto $X_\text{straight}$ by applying the isotopy $f(x)\mapsto f(x)+t\left(\frac{1}{2}-f(x)\right)$ in $B^\iota_e$ then weighing the velocity field by our (rescaled) bump function, where $f=\frac{1}{2}$ corresponds to the location of $p_e$, as we chose it to be the center of $e$ w.r.t to our fixed $e\xrightarrow{\cong}I$ identification.

\subsection{Step 2 - barycenter normalization}

Our fixed $s\xrightarrow{\cong}D^2$ identifications give us a description of $X_\text{straight}$ as a product $\prod_s T_\text{large}$, where $T_\text{large}$ is the space of $\text{Trip}\to D^2$ embeddings with endpoints sent to the three third roots of unity, with radial germs at those endpoints and with nexus lying in the (positively ordered) $Y$-shaped orbit. It thus suffices to show that $T_\text{large}$ is deformation contractible.

\subsubsection{Dragging the nexus and fractional winding number}\label{winding}

To that end, first note that $T_\text{Large}$ deformation retracts onto $T_\text{big}$, the subspace with nexus at the origin. Indeed, we can consider the constant velocity field pointing from the nexus to the origin, weigh it by our bump function for the ball with half the largest radius such that its intersection with $\text{Im}\iota$ is a tripod, and flow along this vector field, updating the ball's origin and radius as it approaches the origin. Now, consider the three smooth functions $\omega^i: T_\text{big}\to\mathbb{R}$ which return the \emph{fractional winding number} of the $i$th leg, defined by starting from a point on the $i$th leg at distance $t$ from the nexus (measured along the leg, not by radial distance) and moving along the leg up to its endpoint, measuring the total angle change w.r.t starting angle (by one of the standard integral formulas for accumulated angles), then taking the $t\to0$ limit. For the standard tripod embedding, all the $\omega^i$ vanish, and clearly isotopies that preserve the nexus gem (and $\partial D^2$) preserve the $\omega^i$. Further, the $\omega^i$ must have the same floor value.

Our strategy will now be to first deform the nexus germ to the standard tripod while annihilating the $\omega^i$, then argue that the remaining subspace is smoothly deformation contractible.

\subsubsection{Modifying the nexus germ and undoing the winding}

Let $\gamma:[0,1]\to\text{GL}_2^+(\mathbb{R})$ be a path of linear transformations starting at the identity. We can define a corresponding path of smooth maps $\varphi_\gamma:T_\text{big}\times[0,1]\to T_\text{big}$ by viewing $\gamma$ as a path of (linear) diffeomorphisms of the plane $\mathbb{R}^2$, i.e. a linear isotopy, and weighing the corresponding (time dependent) vector field by our (rescaled) bump function, in a ball about the origin with half the largest radius for which that ball's intersection with $\text{Im}\iota$ is a tripod (note that this radius changes as $\iota$ drifts along the vector field). More generally, given a smooth map $\Gamma:T_\text{big}\to\text{Map}([0,1],\text{GL}^+_2(\mathbb{R}))$, there is a corresponding path of smooth maps $\Phi_\Gamma:T_\text{big}\times[0,1]\to T_\text{big}$ defined by $\Phi_\Gamma(\_,t)=\varphi_{\Gamma(\_)}(\_,t)$. Even more generally, for any subspace $T_\text{subspace}\subseteq T_\text{big}$ preserved by a Lie subgroup $G\subseteq\text{GL}_2^+(\mathbb{R})$ and a smooth map $\Gamma:T_\text{subspace}\to\text{Map}([0,1],G)$, there is a corresponding path of smooth maps $\Phi_\Gamma:T_\text{subspace}\times[0,1]\to T_\text{subspace}$.

Now note that for each (positively) $Y$-shaped triple of rays $\ell_1,\ell_2,\ell_3$ (so that they are ordered counterclockwise), we can take a pair of vectors $v_1,v_2$ parallel to $\ell_1,\ell_2$, and then there's a unique linear map $g\in\text{GL}_2^+(\mathbb{R})$ preserving $v_1$ and taking $v_2$ to the vector at a $120^\circ$ counterclockwise angle to $v_1$ with length $L$. This preserves $\ell_1$ and takes $\ell_2$ to the ray at a $120^\circ$ counterclockwise angle to $\ell_1$, and we can choose $L$ to be the unique value for which $\ell_3$ is at equal angular distance from both. This is a linear transformation smoothly depending on the $\ell_i$, hence we get a smooth map $g:T_\text{big}\to\text{GL}_2^+(\mathbb{R})$ (sensitive only to the nexus germ), which is moreover diagonalizable with positive spectrum, hence there is a
the canonical smooth collection of paths $\Gamma^\text{positive}(\_)\coloneqq\left\{e^{t\text{log}g(\_)}\right\}_{t\in[0,1]}:T_\text{big}\to\text{Map}\left([0,1],\text{GL}_2^+(\mathbb{R})\right)$. Acting with the corresponding $\Phi_{\Gamma^\text{positive}}$, we overall get a smooth deformation retraction of $T_\text{big}$ onto the subspace $T_\text{small}$ with nexus germ rays that are angularly equidistant, and by a straightening argument entirely analogous to \ref{straightening} (i.e. transversality followed by graph description followed by linear deformation contraction) we can fix the nexus germ to be the standard one up to an overall rotation.

Finally, on each element of $T_\text{small}$ the three fractional windings $\omega^i$ are equal, so we can consider the smooth map $\Gamma^\text{rot}:T_\text{small}\to\text{Map}(I,\text{SO}_2(\mathbb{R}))$ that takes each embedded tripod to the unique constant angular frequency path that undoes its fractional winding. We thus obtain a smooth map $\Phi_{\Gamma^\text{positive}}:T_\text{small}\times[0,1]\to T_\text{small}$ forming a smooth deformation contraction of $T_\text{small}$ onto the subspace $T$ characterized by having the standard nexus germ as well as 0 fractional winding number.

\subsection{Step 3 - Nested fibrations}

We now remain with the problem of deformation contracting $T$. First, note that by restriction to the first two arcs and then to the first arc we get a smooth nested fibration $T\xrightarrow{\pi} T'\xrightarrow{\pi'} T''$. Further, this smooth fibration is locally trivial. We present a brief proof below, but similar ideas are ubiquitous in the literature for roughly similar problems, see e.g. \cite{Pal60} for a Frechet version in a conceptually close setting.

\paragraph{Local triviality}

We turn to showing that the $T\xrightarrow{\pi}T'\xrightarrow{\pi'}T''$ fibration is locally trivial, and to that end we will work in the unparametrized setting\footnote{Note that the quotient by parametrizations indeed commutes with the projection maps $\pi,\pi'$.}. Let $T''\ni\iota_1:[0,1]\to D^2$ be an embedding of the first leg with the corresponding germ conditions at the start and endpoint, and let $U_{\iota_1}$ be a small tubular neighborhood of $\text{Im}\iota_1$. Using the tubular neighborhood structure of $U_{\iota_1}$ (which by definition includes the information of an identification $U_{\iota_1}\cong\text{Im}\iota_1\times[-1,1]$), for each function $f:[0,1]\to(-1,1)$ satisfying $f=0$ in a neighborhood of $0,1$ we can obtain a unique element $\iota_f\in T''$ by pushing $\iota_1:[0,1]\to U_{\iota_1}$ (which is the zero section of the tubular neighborhood) to the corresponding section of the tubular neighborhood, i.e. $\iota_1(t)$ is pushed a (signed) distance of $f(t)$ along the corresponding fiber. Denote by $\text{Map}_\partial(I,(-1,1))\subseteq\text{Map}(I,(-1,1))$ the subspace of such $f$s (i.e. those $f:I\to(-1,1)$ that vanish in a neighborhood of $0,1$). This defines a subset $N\coloneqq\{\iota_f\}_{f\in\text{Map}_\partial(I,(-1,1))}\subseteq T''$ canonically diffeologically equivalent to $\text{Map}_\partial(I,(-1,1))$ which is a neighborhood of $\iota_1$ in $T''$. Now, consider $\pi'^{-1}N$. We claim that this space is smoothly equivalent to $\pi'^{-1}\iota_1\times N$, which would finish the proof of local triviality. To define this equivalence, let $\varphi:\text{Map}_\partial(I,(-1,1))\times[0,1]\to\text{Map}_\partial(I,(-1,1))$ be the canonical linear deformation contraction onto the zero section, which defines a similar deformation contraction $\varphi:N\times[0,1]\to N$ onto $\iota_1$. This extends to a path of maps $\Phi:\pi'^{-1}N\times[0,1]\to T'$ by extending the vector field on each $\iota_f$ that defines $\varphi$ (which is parallel to the fibers of $U_{\iota_1}$) to a vector field on $D^2$ parallel to the fibers in $U_{\iota_1}$ and entirely supported in $U_{\iota_1}$, which can be easily be done smoothly in $T''$. The map $\Phi(\_,1):\pi'^{-1}N\to T'$ is smooth and restricts to a diffeological isomorphism $\Phi(\_,1)|_{\pi'^{-1}\iota_f}:\pi'^{-1}\iota_f\xrightarrow{\cong}\pi'^{-1}\iota_1\subseteq T'$ for each $f$. Thus, the map $\tilde\Phi:\pi'^{-1}N\to \pi'^{-1}\iota_1\times N$ defined on each $\pi'^{-1}\iota_f\subseteq \pi'^{-1}N$ by the formula $\tilde{\Phi}|_{\pi'^{-1}\iota_f}\coloneqq\Phi(\_,1)|_{\pi'^{-1}\iota_f}\times\{\iota_f\}$ is a diffeological equivalence, finishing the proof of local triviality for $T'\to T''$. The local triviality of $T\to T'$ is almost identical.

\paragraph{Smooth homotopy theory of nested fibrations}

Now that we have the smooth nested fiber bundle $T\xrightarrow{\pi} T'\xrightarrow{\pi'} T''$, we can apply the results of \cite{IZ13,PIZ85}, which tell us that it suffices to show that the fibers of $\pi,\pi'$ together with $T''$ are all contractible. 

Beginning with $T''$, note that due to the germ condition at the origin each element of $T''$ is an arc embedding that is exactly radial in some ball about the origin, and in some larger ball $B_R$ about the origin is a graph $(x,f(x))$ with $f(0)=0,\ |f|+|f'|<\frac{1}{10}$ lying entirely in the right half of that ball. Let $\iota\mapsto R_\iota$ be the $T''\to\mathbb{R}_+$ map taking each arc embedding to the maximal radius for which such a ball $B_R$ exists, and let $0<\varepsilon<\frac{1}{10}$ be some small positive number. While $\iota\mapsto R_\iota$ is not smooth as  a map $T''\to\mathbb{R}_+$, it bounds a smooth map $\iota\mapsto r_\iota<R_\iota/2$\footnote{To see this, one can either use the fact that $R_\iota$ is lower semicontinuous then use a smooth partition of unity argument on Frechet spaces to glue local lower bounds into a smooth function on $T''$, or one can approach this by constructing an explicit $\iota\mapsto r_\iota$, in which case $r$ should be smoothly suppressed as a "fold" is about to appear during an isotopy.}. Then, we can consider the smooth map $\phi:T''\times[0,1]\to T''$ which at time $t$ applies the map $\phi(\_,t):T''\to T''$ taking an input $\iota$ (with corresponding graph $f_\iota$) to the $t$ seconds flow along a certain vector field $v_\iota$. The vector field $v_\iota$ is defined inside $B_{2r_\iota}$ by the flow $-f_\iota(x)\hat y$ (where $\hat y$ is unit vector in the $y$ direction and $f(x\leq 0)$ defined to be 0), weighed by our (rescaled) bump function in $B_{2r_\iota}$. 

We thus get a smooth deformation retraction of $T''$ onto its subspace $T''_\text{radial}$ with exactly horizontal arc in $B_{r_\iota}$. By weighing the velocity field of the standard linear radial rescaling $(x,y)\to((1+(a(r_\iota)-1)t)x,1+(1+(a(r_\iota)-1)t)y)$ by our rescaled bump function in the ball $B_{4\varepsilon}$ with $a:\mathbb{R}_+\to\mathbb{R}_+$ a smooth function for which $a|_{[0,4\varepsilon]}(x)=1/x,\ a|_{[5\varepsilon,\infty)}=1$, we obtain a smooth $T''\times[0,1]\to T''$ that forms a deformation retraction of $T''$ onto its subspace consisting of arc embeddings for which the arc embedding is exactly horizontal in $B_{2\varepsilon}$. This subspace is diffeologically equivalent to the space of arc embeddings into the closed annulus $A\coloneqq B^2_1\backslash B^2_\varepsilon$ with both boundaries of the arc fixed on distinct boundary circles of the closed annulus with fixed germs and with winding 0 (by the original definition of $T$), denoted $T_\text{annulus}$ which has a canonical inclusion $T_\text{annulus}\hookrightarrow T_\text{variation}$ into the space of such embeddings with boundary conditions demanding only a transverse intersection and fixed endpoints (rather than a fully fixed germ). By (appendix B of) \cite{Hat11}, and its $C^\infty$ upgrade in \cite{Kih20}, the variation of this annulus space with only fixed transversal endpoints (not with fixed germs) $T_\text{variation}$ is smoothly contractible in the weak sense (i.e. all its smooth homotopy groups vanish)\footnote{\cite{Hat11} only shows that each connected component is contractible, but our fractional winding 0 condition ensures connectedness since $\pi_1(A)=\mathbb{Z}$, we restricted to the winding 0 component, and arc homotopy is equivalent to arc isotopy in dimension 2 \cite{Eps66}.}. To see that $T_\text{annulus}$ is also smoothly contractible in the weak sense, we need only show that $T_\text{annulus}\hookrightarrow T_\text{variation}$ is a smooth homotopy equivalence, which follows from a straightening argument described in \ref{straightening 2}.

As for the fibers of $\pi,\pi'$, note that those are diffeologically equivalent to the space of arc embeddings in the unit square and in $D^2$ with an arc from the origin to $\partial D^2$ removed (respectively), restricting to those embedded arcs with one fixed boundary germ at the boundary and with the other fixed boundary germ at another boundary of unit square (in the former case) or at the origin (in the latter case). The connected components of both spaces are smoothly contractible in the weak sense by a similar argument, and connectedness follows from the simple connectedness of the disk together with \cite{Eps66}. While one can upgrade this to a smooth contraction in the strong sense, we will not need it for this paper's uses.

\paragraph{$T_\text{annulus}\hookrightarrow T_\text{variation}$ is a smooth homotopy equivalence}\label{straightening 2}

To see that $T_\text{annulus}\hookrightarrow T_\text{variation}$ is a weak smooth homotopy equivalence, we shall show that $T_\text{variation}$ smoothly deformation retracts to $T_\text{annulus}$ in the parametrized setting. To that end, let $\iota\mapsto\rho_\iota$ be the $T_\text{variation}\to\mathbb{R}_+$ map defined analogously to the $\iota\mapsto r_\iota$ map from before, namely assigning to each arc embedding $\iota:I\to A$ the supremum of all $\rho>0$ s.t. inside the $\rho$ ball about the inner endpoint $(\varepsilon,0)$ the embedding $\iota$ is a polar graph $(r,\theta_\iota(r))$ with $\theta_\iota(\varepsilon)=0$ and $|\theta_\iota|+|\theta_\iota'|<\frac{1}{10}$. As before, this is only lower semicontinuous, but bounds a positive smooth function $\iota\mapsto\overline\rho_\iota\leq\rho_\iota$\footnote{As before, $\overline\rho$ can be obtained by using the smooth partitions of unity of \cite{KM97} together with $\iota\mapsto\rho_\iota$'s lower semicontinuity.}. Then, we can consider the smooth map $\phi:T_\text{variation}\times[0,1]\to T_\text{variation}$ which at time $t$ applies the map $\phi(\_,t):T_\text{variation}\to T_\text{variation}$ taking an input $\iota$ (with corresponding polar graph $\theta_\iota$) to the $t$ seconds flow along a certain vector field $v_\iota$. The vector field $v_\iota$ is defined inside the $\overline\rho_\iota$ ball about the inner endpoint by the flow $-\theta_\iota(r)r\hat\theta$ (where $\hat\theta$ is unit vector in the angular direction), weighed by our (rescaled) bump function in the $\overline \rho_\iota$ ball. The map $\phi(\_,t)$ then lands in the subspace of $T_\text{variation}$ with radial germ at the inner endpoint (specifically, using the neighborhood with radius $\frac{\overline\rho_\iota}{2}$), and applying a similar flow to the outer endpoints yields a smooth deformation retraction onto $T_\text{annulus}$.

\section{2-Coends}\label{2-coends}
In this section, we review background on 2-coends of strictly compositional 2-functors between strictly associative 2-categories (in other words, all the 2-categorical structure is strict except the unital structure). These are the kind of 2-categorical structures we encounter when trying to (twice) extend our TQFT, and in this stricter setting the notion of a 2-coend (and all related notions) simplify conveniently. We review the known definitions but cast them in this simpler setting, then we provide an explicit description of 2-coends that to the author's knowledge does not exist in the literature\footnote{More accurately, a somewhat similar description appears in \cite{Walker06}, but in the setting of disclike 2-categories. More importantly, \cite{Walker06} does not mention one of the 2-coend axioms that are present in the globular/traditional setting, so in particular it doesn't show that the explicit construction satisfies them, which is crucial for the uniqueness of the 2-coend in the setting of traditional/globular categories.}. This section does not assume familiarity with (higher) colimits hence much of it discusses their intuition. A reader comfortable with the notion of a 2-colimit and their explicit descriptions may prefer to skip this section and jump to \ref{explicit}.

\subsection{Extrapseudonaturality}

\subsubsection{$P:\mathcal{D}^\text{op}\times\mathcal{D}\to\text{2Vect}$ pseudofunctors}
Let $P:\mathcal{D}^\text{op}\times\mathcal{D}\to\text{2Vect}$ be a (linear) pseudofunctor, also known as a 2-representation of $\mathcal{D}^\text{op}\times\mathcal{D}$. Explicitly, $P$ assigns to every pair of object $d,d'\in\mathcal{D}^0$ a linear 1-category $P(d,d')\in\text{2Vect}^0$ and this collection of 1-categories admits both a left and right action of $\mathcal{D}$, meaning that for every $f:d\to d'$ we get a pair of linear 1-functors:

\begin{equation}
P(d,d)\xleftarrow{P(f,d)}P(d',d)\xrightarrow{P(d',f)}P(d',d'),
\end{equation}
and for every $\alpha:f\Rightarrow f':d\to d'$ we get a pair of natural transformations:
\begin{equation}
P(d',f)\xRightarrow{P(d',\alpha)}P(d',f'),\quad P(f,d)\xRightarrow{P(\alpha,d)}P(f',d).
\end{equation}
These left and right actions are required to commute (possibly up to isomorphism) and they are (pseudo)functorial, meaning they preserve units (possibly up to isomorphism), preserve horizontal composition (possibly up to isomorphism), and preserve vertical compositions and identity 2-morphisms. Explicitly, this means that for every $d_i\xrightarrow[]{f_i}d'_i\xrightarrow[]{g_i}d''_i$ the data in $P$ includes 2-isomorphisms:

\begin{equation}
    P(d'_1,f_2)\circ P(f_1,d_2)\xRightarrow{P(f_1,f_2)}P(f_1,d'_2)\circ P(d_1,f_2)
\end{equation}

\begin{equation}
    P(f_2,d_1)\circ P(g_2,d_1)\xRightarrow{P(f_2,g_2;d_1)}P(g_2\circ f_2,d_1),\quad P(d_2,g_1)\circ P(d_2,f_1)\xRightarrow{P(d_2;g_1,f_1)}P(d_2,g_1\circ f_1)
\end{equation}

\begin{equation}
    P(1_{d'},d)\xRightarrow{P_\rho(d',d)}1_{P(d',d)}\xLeftarrow{P_\lambda(d',d)}P(d',1_d)
\end{equation}

We will often shorten notations by writing the inputs of $P$ as subscripts (e.g. $P(f,d)$ will be shortened to $P_{fd}$, $P(f,g;d)$ to $P_{fg;d}$ and $P_\lambda(d,d')$ to $P_{\lambda|dd'}$).

\subsubsection{Reminder: the main example for such a $P$}
The main example for a $P$ to keep in mind is the one that for a fixed pair of surfaces $S,S'$ with boundaries $\partial S=L=-\partial S'$ assigns the following data:

\begin{itemize}
    \item For every pair of classical field configurations/seam foams/seam data $\mathfrak{f',f}$ (for concreteness we shall refer to them as seam foams), the linear 1-category $P(\mathfrak{f',f})$ has as its objects $P(\mathfrak{f',f})^0$ classical field configurations/boundary foams/BCs (for concreteness boundary foams) on $S\uplus S'$ that restrict to $\mathfrak{f',f}$ on $\partial S',\partial S$ (respectively) and as its 1-morphisms $P(\mathfrak{f',f})^1_{F_1F_2}$ skeins/membrane-nets/states (membrane-nets for concreteness) on the cylinder $(S\uplus S')\times[0,1]$ that interpolate between $F_1,F_2$ (meaning their boundary restrictions are the $F_i$).
    \item A boundary foam $F:\mathfrak{f}\to\mathfrak{f'}$ on a cylinder $L\times[0,1]$ acts on $P(\mathfrak{f',f})$ by stitching it to $\partial S$ or $\partial S'$\footnote{We technically also need to rescale things near the stitched boundary to identify the surface with an added cylinder with the original surface, as formalized in the 3-functorial section.} (corresponding to the two functorial actions on $P$).
    \item A membrane-net $\psi$ interpolating between boundary foams $F,F'$ on an $L\times[0,1]$ cylinder acts by a natural transformation on the above functors by stitching $\psi$ horizontally to the identity membrane-net of some boundary foam on $S\uplus S'$.
\end{itemize}
In this particular class of examples, $\mathcal{D}$ is the cylinder 2-category of $L$, whose objects are seam foams on $L$, 1-morphisms are boundary foams on $L\times[0,1]$ and 2-moprhisms are membrane-nets $\psi$ on $L\times[0,1]^2$. Note that in all such gluing examples the commutation 2-isomorphisms $P_{f_1f_2}$ are trivial, and the compositors $P_{f_2g_2;\mathfrak{f}},\ P_{\mathfrak{f};g_1f_1}$ can be easily strictified away by quotienting by certain contractible 2-groups (which we refer to in the main text as "progressive isotopies").

\subsubsection{extrapseudonatural transformations}
Now, let $X\in\text{2Vect}^0$ be a linear 1-category. Recall that an \emph{extrapseudonatural transformation} $\beta: P\ddot{\Rightarrow} X$ is defined\footnote{An extrapseudonatural transformation is truly a much more general notion, defined in general between any pair of functors $P:\mathcal{A}\times\mathcal{D}^\text{op}\times\mathcal{D}\to\mathcal{E},\ P':\mathcal{A}'\times\mathcal{D}'^{\text{op}}\times\mathcal{D}'\to\mathcal{E}'$ for any $\mathcal{V}$-enriched weak 2-categories $\mathcal{A,A',D,D',E,E'}$ for any $\mathcal{V}$. However, only the particular case presented here will concern us, which is the natural setting for linear 2-coends.} as a collection of linear 1-functors $\beta_d:P_{dd}\to X$ (indexed by objects $d\in\mathcal{D}^0$) and a collection of natural isomorphisms $\beta_f:\beta_{b}\circ P_{fd}\Rightarrow\beta_{d'}\circ P_{d'f}$ (indexed by 1-morphisms $f:d\to d'$, satisfying three\footnote{In practice sometimes just two since the third one is often rather trivial} coherence laws which we together refer to as \emph{extra(pseudo)naturality}. Explicitly, for any $d\xrightarrow{g} d'\xrightarrow{f} d''$ and $\alpha:h\Rightarrow h':d\to d'$

\begin{equation}
    (1_{\beta_{d''}}\circ P_{d'';fg})^{-1}\cdot\beta_{g\circ f}\cdot(1_{\beta_d}\circ P_{gf;d})=(\beta_f\circ 1_{P_{d''g}})\cdot(1_{\beta_{d'}}\circ P_{fg})\cdot(\beta_g\circ 1_{P_{fd}})
\end{equation}

\begin{equation}
    \beta_{h'}\cdot(1_{\beta_d}\circ P_{\alpha d})=(1_{\beta_{d'}}\circ P_{d'\alpha})\cdot\beta_h
\end{equation}

\begin{equation}
    \beta_{1_{d}}=P^{-1}_{\rho|dd}\cdot P_{\lambda|dd}
\end{equation}

We refer to the first axiom as the \emph{compositionality of $\beta$}, to the second as the \emph{naturality of $\beta$} and to the third as the \emph{unitality of $\beta$}.

In the particular example we're interested in, $X$ will be the linear 1-category assigned to the surface $S\bowtie S'$ (which is the result of stitching $S,S'$ along their boundary), $\beta_{\mathfrak{f}}:P(\mathfrak{f,f})\to X$ will be the stitching functor (which we denoted in the 3-functoriality section by $\_\bowtie\_$ or $\text{stitch}(\_,\_)$, which indeed makes sense on $P(\mathfrak{f,f'})$ only when $\mathfrak{f}=\mathfrak{f'}$), and $\beta_f$ is illustrated in figure \ref{second type}. In that case extrapseudonaturality follows immediately from drawing the relevant compositions by performing straightforward isotopies, and this example captures the core essence of extrapseudonaturality, so we recommend to always keep it in mind.

\subsection{2-coends - general abstract nonsense}\label{universal}

\subsubsection{2-coends as universal extrapseudonatural transformations}
The notion of an extrapseudonatural transformation is far from unique for a given $P$. Among extrapseudonatural transformations $P\ddot\Rightarrow X$, there is a single distinguished one known as the \emph{2-coend} of $P$ and denoted $P\ddot\Rightarrow \int P$ (with components denoted by $\beta_d,\beta_f$), which is universal in the sense that all other extrapseudonatural transformations $(\beta', X')$ should either be thought of as "quotients" of the 2-coend or as containing extra information unrelated to $P$'s structure (or both). We will later claim (and prove) that the specific stitching example we focus on is a 2-coend, so a more refined intuition for general extrapseudonatural transformations is as "representations" of the 1-category assigned to the stitched surface $S\bowtie S'$ that respect the $\text{stitch}(\_,\_)$ structure but may not be "faithful" (in the sense that they quotient out some information from the 1-category assigned to $S\bowtie S'$ beyond what the topology forces) nor "surjective/full" (so in general they correspond to embeddings of such quotients in possibly larger 1-categories where the data beyond the embedded structure has nothing to do with the original surfaces or their stitching). This intuition will also be how we will later construct the 2-coend explicitly - we will first "lay down all of the structure relevant for the stitching", then "quotient out only what we are forced to".

In this 2-categorical setting, there are two axioms that together distinguish the 2-coend as universal. An extrapseudonatural transformation $P\ddot\Rightarrow X$ will be called a \emph{2-coend} (and we will denote $X$ by $\int^{d} P(d,d)$ or $\int P$ in that case) if it obeys the following two properties:

\begin{enumerate}
    \item For every other extrapseudonatural transformation $P\ddot\Rightarrow X'$ with components $\beta'_\_$, there is a functor $j:\int P\to X'$ and a collection of natural isomorphisms $J_d:j\circ \beta_d\Rightarrow\beta'_d$ (indexed by objects $d\in\mathcal{D}^0$) that satisfy:
        \begin{equation}
            \beta'_f\cdot(J_d\circ 1_{P_{fd}})=(J_{d'}\circ 1_{P_{d'f}})\cdot(1_j\circ\beta_f).
        \end{equation}
    \item For every pair of (linear) functors $h,k:\int P\to X'$ (where $X'$ is an arbitrary 1-category) and a collection of natural transformations $\Gamma_d:h\circ\beta_d\Rightarrow k\circ\beta_d$ that satisfy:
        \begin{equation}
            (1_{k}\circ\beta_f)\cdot(\Gamma_d\circ 1_{P_{fd}})=(\Gamma_{d'}\circ1_{P_{d'f}})\cdot(1_{h}\circ\beta_f)
        \end{equation}
    there is a unique natural transformation $\gamma: h\to k$ s.t. $\Gamma_d=\gamma\circ1_{\beta_d}$ for all $d$.
\end{enumerate}
let us expand a bit on why these specific axioms provide a natural notion of "universality" in this context. The first condition tells us that any other extrapseudonatural transformation $P\ddot\Rightarrow X'$ "factors through" $\int P$, meaning the former's "stitching" functor $\beta'$ can be obtained by applying the 2-coend's "stitching" functor $\beta_\_:P(\_,\_)\to \int P$ followed by some other functor $j:\int P\to X'$, as we expect from the 1-categorical notion of universality. Since it is not natural to compare functors up to equality but rather only up to natural isomorphism, we only demand that $j\circ\beta_\_$ is naturally isomorphic to $\beta'_\_$, and that the natural isomorphism $J_\_$ respects the involved structure (namely the $\beta_f$s) as typical when working with any kind of algebraic structure. Note that this condition does not require the \emph{uniqueness} of the $J_\_$s themselves, which we should expect from the 1-categorical notion of universality, so this first condition only tells us that $(\beta_\_,\int P)$ is "large/comprehensive" enough to capture all other extrapseudonatural transformations as kind of "substructures/quotients" of it, but doesn't tell us that it is in any sense the "minimal" among such "comprehensive" extrapseudonatural transformations. The second condition will take care of this minimality as a special case.

The second condition may seem more mysterious. We can think of $h,k$ as sort of "representations" (or more accurately "homomorphisms") of the 1-category $\int P$, in that they are 1-functors of $\int P$ into some linear 1-category $X'$ (so they capture some of $\int P$'s structure as a 1-category and quotient out the rest), and as such also automatically provide $X'$ with the structure of an extrapseudonatural transformation $P\ddot\Rightarrow X'$ with components $h\circ \beta_d,1_h\circ\beta_f$ (or $k\circ \beta_d,1_k\circ\beta_f$ in the case of $k$). $\Gamma_\_$ should then be thought of as a kind of "morphism of stitching data", and indeed the equation that the $\Gamma_\_$ obey is precisely the demand that they interwine the two "stitching" structures induced by $h$ and $k$. Then, given such $h,k$ and $\Gamma_\_$, the second condition defining a 2-coend demands that the $\Gamma\_$s will be of the form $\gamma\circ1_{\beta\_}$, meaning that no "substructures/quotients" of the stitching data $\beta_d,\beta_f$ (captured by $h\circ\beta_\_,\ k\circ\beta_\_$) have nontrivial "automoprhisms" (in the case $h=k$) or even nontrivial "homomorphisms" (in the general $h\neq k$), and all such "homomorphisms of substructures" $\Gamma\_$ have to arise solely from the structure of $h,k$ as 1-functors. This second condition exactly captures the idea we mentioned at the end of the last paragraph that $(\beta,\int P)$ should be the \emph{minimal} extrapseudonatural transformation among all of those that obey the first condition - $(\beta_\_\int P)$ has precisely enough detail to describe all extrapseudonatural transformations, and nothing more than that (doesn't contain any extra copies of anything).

\subsubsection{Uniqueness of the 2-coend}
To illustrate the last point regarding the second condition, notice that in the $h=k$ case the second condition reduces to the \emph{uniqueness} of the isomorphism provided in the first paragraph. Indeed, let $P\ddot\Rightarrow X'$ be a natural transformation with components $\beta'_\_$, let $(\beta,\int P)$ be a 2-coend and let $j_1,j_2:\int P\to X',\ $ be two functors together with natural isomorphisms $J^\alpha_d:j_\alpha\circ\beta_d\Rightarrow\beta'_d$ that respect the $\beta_f,\beta'_f$s as in condition 1:

\begin{equation}
            \beta'_f\cdot(J^\alpha_d\circ 1_{P_{fd}})=(J^\alpha_{d'}\circ 1_{P_{d'f}})\cdot(1_{j_\alpha}\circ\beta_f).
\end{equation}
Then, we find that $j_1,j_2$ play the roles of $h,k$ in condition 2 with $\Gamma_\_\coloneqq (J^2_\_)^{-1}\circ J^1_\_:j_1\circ\beta_d\Rightarrow j_2\circ\beta_d$ indeed satisfying the equation in condition 2, so there is a unique natural transformation $\gamma:j_1\to j_2$ s.t. $\Gamma_d=\gamma\circ 1_{\beta_d}$. The $\Gamma_\_$s are invertible, so we see that the $j$ from condition 1 is unique up to a unique natural \emph{isomorphism}.

As an immediate corollary of this uniqueness of the $j$s, we get that the 2-coend itself - that is, the data of a 1-category $\int P$ together with the functors $\beta_d$ and natural isomorphisms $\beta_f$ - are themselves unique, meaning they are completely fixed by conditions 1,2 up to equivalence. To see that, consider a pair of 2-coends $(X,\beta_\_),\ (X',\beta')$. Applying condition 1 twice, we get a pair of functors $j:X\to X',\ j':X'\to X$ together with natural isomorphisms $J_d:j\circ \beta_d\Rightarrow\beta'_d,\ J'_d:j'\circ \beta'_d\Rightarrow\beta_d$ satisfying the equation in condition 1. In particular, we get a functor $\tilde{j}\coloneqq j'\circ j:X\to X$ and natural isomorphisms $\tilde{J}_d\coloneqq J'_d\cdot (1_{j'}\circ J_d):\tilde{j}\circ\beta_d\to\beta_d$, and the pair $(\tilde{j},\tilde{J}_\_)$ together satisfy the equation in condition 1. However, $(1_X,1_{\beta_d})$ also (trivially) satisfy this equation, so by the uniqueness of the data in condition 1 we see that $j'\circ j=\tilde{j}$ is naturally isomorphic to $1_X$. Repeating an identical proof for $j\circ j'$, we see that it is naturally isomorphic to $1_{X'}$, thus the conditions for an equivalence $X\cong X'$ hold. The equivalence also interpolates between the components $\beta_\_,\beta'_\_$, showing that the 2-coend is unique up to the strongest notion of equivalence that is natural for such a categorified structure.

\subsubsection{The category of extrapseudonatural transformations: another view on the 2-coend axioms}
Let $P:\mathcal{D}^\text{op}\times\mathcal{D}\to\text{2Vect}$ be a pseudofunctor. Given a pair of extrapseudonatural transformations $\beta,\beta':P\ddot\Rightarrow X$, we define a \emph{morphism of extrapseudonatural transformations} or \emph{extramodification} $\Gamma:\beta\Rrightarrow\beta'$ to be a collection of natural transformation $\Gamma_d:\beta_d\Rightarrow\beta'_d:P_{dd}\to X$ (indexed by objects $d\in\mathcal{D}$) that respect the extrapseudonatrual structure, meaning:

\begin{equation}
    (\Gamma_{d'}\circ1_{P_{d'f}})\cdot\beta_f=\beta'_f\cdot(\Gamma_d\circ1_{P_{fd}}).
\end{equation}
The compositions of extramodifications are then defined componentwise, furnishing a linear 1-category $\text{PsNat}^e(P,X)$ whose objects are extrapseudonatural transformations $\beta: P\ddot\Rightarrow X$ and whose morphisms are extramodifications between them.

Now, notice that every extrapseudonatural transformation $\beta:P\ddot\Rightarrow X$ defines a canonical familiy of 1-functors $\text{2Vect}^{1,2}_{X,X'}\hookrightarrow\text{PsNat}^e(P,X')$ (indexed by 1-categories $X'\in \text{2Vect}^0$), taking a 1-functor $k\in\text{2Vect}^1_{X,X'}$ to the extrapseudonatural transformation $P\ddot\Rightarrow X'$ with components $k\circ \beta_d,\ 1_k\circ \beta_f$ and taking a natural transformation $\gamma\in\text{2Vect}^2_{k,h}$ to the extramodification $\Gamma_\_=\gamma\circ 1_{\beta_\_}$. Our intuition for 2-coends tells us that choosing $(X,\beta)$ to be a 2-coend $\int P$ should precisely turn $\text{2Vect}^{1,2}_{\int P,X'}\hookrightarrow\text{PsNat}^e(P,X')$ into an equivalence for all $X'$ - the 2-coend has exactly enough structure to capture all extrapseudonatural transformations and nothing more than that. The conditions for being an equivalence split into essential surjectivity (every extrapseudonatural transformation should be equivalent to the image of some $k\in\text{2Vect}^1_{X,X'}$) and full faithfulness ($\gamma\to\gamma\circ 1_{\beta_\_}$ should be a linear isomorphism between Hom spaces), and indeed these are equivalent to conditions 1,2 in the definition of a 2-coend (respectively).

\subsubsection{2-co-Yoneda}
Recall that in the (linear) 1-categorical setting, we had a canonical embedding of a 1-category $\mathcal{D}$ into its representation 1-category $\mathcal{RD}\coloneqq\text{Func}(\mathcal{D}^\text{op},\text{Vect})$ known as the \emph{Yoneda embedding} $\mathcal{D}\hookrightarrow \mathcal{RD}$, taking an object $d\in \mathcal{D}^0$ to the \emph{representable functor} (or \emph{Hom functor}) $R_d(\_)\to\text{Hom}_\mathcal{D}(\_,d)$, which indeed depends covariantly on $d$ and contravariantly on the first argument. We then have the \emph{Yoneda lemma} which tells us that this is indeed an embedding (in the sense that it is fully faithful) and the \emph{co-Yoneda lemma} which tells us that \emph{any} representation $R:\mathcal{D}^\text{op}\to\text{Vect}$ is a 1-coend of representables:

\begin{equation}
    R(\_)=\int^d R(d)\otimes R_d(\_).
\end{equation}
This conceptually tells us that all representations $R(\_)$ are "(categorified) linear combinations" of representables, with "coefficients" determined by the values of $R(\_)$. The co-Yoneda lemma then justifies the other common name of $\mathcal{RD}$ - the \emph{free cocompletion of $\mathcal{D}$} - since it just adds by hand all "formal superpositions" (as we discuss in context during the construction of our once-extended TQFT).

In the 2-categorical setting a similar thing holds. Given a (linear) 2-category $\mathcal{D}$, we define its representation 2-category to be $\mathcal{RD}\coloneqq\text{Func}(\mathcal{D}^\text{op},2\text{Vect})$ and the (2-)Yoneda embedding $\mathcal{D}\hookrightarrow \mathcal{RD}$ by the Hom 2-functor $d\to R_d(\_)\coloneqq\text{Hom}_\mathcal{D}(\_,d)$, which indeed depends (2-)covariantly on $d$ and (2-)contravariantly on the first argument. We then have the (2-)Yoneda lemma which tells us that this is a 2-categorical embedding (meaning it reduces to a 1-categorical equivalence on Hom 1-categories) and the (2-)co-Yoneda lemma which tells us that every 2-representation $R:\mathcal{D}^\text{op}\to2\text{Vect}$ is a 2-coend of representables:

\begin{equation}
    R(\_)\cong\int^dR(d)\boxtimes R_d(\_)
\end{equation}
where $\boxtimes$ is the \emph{tensor product of cocomplete linear 1-categories}, the natural categorification of the tensor product of vector spaces/algebras to the setting of linear 1-categories.

\subsection{Explicit description and computation}\label{explicit}
Given a (pseudo/2-)functor $P:\mathcal{D}^\text{op}\times\mathcal{D}\to\text{2Vect}$, we would like to have an explicit description of $\int^d P$ and its gluing data $\beta\_$. We will first propose such a description in a generators-and-relations fashion, then show that it satisfies the 2-coend axioms.

In the 1-categorical picture the 1-coend had a convenient description as a quotient of a large vector space formed by "laying down all of the relevant structure" $\bigoplus_dP(d,d)$ (with the obvious $P(d,d)\to\bigoplus_dP(d,d)$ maps) then modding out by the minimal relations generated by extranaturality, as typical in any situation involving colimits. We will thus approach the 2-coend description by trying to categorify this method, adding the extrapseudonatality as a certain set of canonical isomorphisms. Our construction happens to be very similar to \cite{Walker06}'s, though he works in the hybrid setting of disclike 2-categories and doesn't include the second 2-coend axiom, nor discusses the latter's uniqueness (which even in his setting should follow from an analogous version of this second axiom).

\subsubsection{Generators-and-relations proposal $P^*$}
Let $P:\mathcal{D}^\text{op}\times\mathcal{D}\to\text{2Vect}$ be a (pseudo/2-)functor. We first define a linear 1-category $P^*$ as follows. The set of objects of $P^*$ is $P^{*0}\coloneqq\bigcup_dP(d,d)^0$. The 1-morphism spaces of $P^*$ are freely generated by 1-morphisms of the form $\psi\in P(d,d)^1_{BB'}$ (whose source and target in $P^*$ remain $B,B'$) together with a pair of generating 1-morphisms:

\begin{equation}
    \beta_{f}(B):P(f,d)(B)\rightleftarrows P(d',f)(B):\beta^{-1}_f(B)
\end{equation}
for every $f:d\to d',\ B\in P(d',d)$. By "freely generated" we mean that the space of 1-morphisms between an object $B\in P(d,d)$ and an object $B'\in P(d',d')$ is formed by taking the free span on all formal compositions of the 3 types of symbols $\psi,\ \beta_f(B),\ \beta_f(B)^{-1}$ (for example for every $B\in P(d',d)^0,\ f:d\to d',\ \psi\in P^1_{B'B''}$ we get a basis element that is a formal composition of the form $\beta^{-1}_f(B)\circ \psi \circ\beta_f(B)$ for $B\in P(d',d)^0,\ f:d\to d',\ \psi\in P^1_{B'B''}$, but not for instance $\beta_f(B)\circ \psi \circ\beta_f(B)^{-1}$ since the sources and targets of these generating 1-morphisms don't allow for their formal compositiion), then quotienting out by relations enforcing the linearity of $\circ$ (for instance $(2\psi_1)\circ(2\psi_2)$ should be identified with $4(\psi_1\circ\psi_2)$ for any composable $\psi_1,\psi_2$).

Now, we quotient out by the following relations:
\begin{enumerate}
    \item For every $B,B',B''\in P(d,d)^0$ and $B\xrightarrow{\psi_1}B'\xrightarrow{\psi_2} B'',\ B\xrightarrow{\psi_3}B''$ obeying $\psi_2\circ\psi_1=\psi_3$ in $P(d,d)$, we demand $\psi_2\circ\psi_1=\psi_3$ in $P^*$ as well.
    \item For every $f:d\to d',\ B\in P(d',d)^0$ we demand $\beta^{-1}_{f}(B)\circ\beta_f(B)=1_{P(f,d)(B)}$ and $\beta_{f}(B)\circ\beta^{-1}_f(B)=1_{P(d',f)(B)}$.
    \item For every $f:d\to d'$ and $\psi\in P(d',d)^1_{B,B'}$ we demand $\beta_f(B')\circ P(f,d)(\psi)=P(d',f)(\psi)\circ\beta_f(B)$.
    \item For every $\alpha:f\Rightarrow f':d\to d'$ and $B\in P(d,d')^0$ we demand $\beta_{f'}(B)\circ P(\alpha,d)(B)=P(d',\alpha)(B)\circ\beta_f(B)$.
    \item For every $d\xrightarrow{g}d'\xrightarrow{f}d''$ and $B\in P(d,d')^0$ we demand:
        \begin{equation}
            (P_{d';fg}(B))^{-1}\cdot\beta_{g\circ f}(B)\cdot P_{gf;d}(B)=\beta_f(P_{d'g}(B))\cdot P_{fg}(B)\cdot\beta_g(P_{fd'}(B)).
        \end{equation}
    \item For every $d\in\mathcal{D}^0$ and $B\in P(d,d)^0$ we demand $\beta_{1_d}(B)=P^{-1}_\rho(d,d)(B)\cdot P_\lambda(d,d)(B)$.
\end{enumerate}
The stitching data $(\overline{\beta}_d,\overline{\beta}_f)$ defining $P\ddot\Rightarrow P^*$ is then the obvious one, namely $\overline{\beta}_d(\_)=\_$ and $\overline{\beta}_f(\_)=\beta_f(\_)$. The above 6 relations correspond precisely to the extrapseudonaturality axioms, and since we are looking at the structure freely generated under these relations (and only these relations), we expect it to be the universal extrapseudonatural transformation of $P$, id est the 2-coend.

\subsubsection{Proof that $P^*$ satisfies the 2-coend axioms}
We now show that $P^*$ indeed satisfies the 2-coend axioms, beginning with the first one.

Let $\beta':P\ddot\Rightarrow X'$ be an extrapseudonatural transformations. We can define a linear functor $j:P^*\to X'$ as follows. First, $j$ takes objects $B\in P(d,d)$ to $\beta'_d(B)$, takes generating 1-morphisms of the form $\psi\in P(d,d)^1_{BB'}$ to $\beta'_d(\psi)$ and generating 1-morphisms of the form $\beta^{\pm1}_f(B)$ to $(\beta'_f(B))^{\pm1}$. For more general 1-morphisms, $j$'s output is completely fixed by linearity and functoriality. To see that $j$ is well defined, note that all nontrivial equations among 1-morphisms in $P^*$ come from extrapseudonaturality, so $j$ is well defined iff $(\beta'_d,\beta'_f)$ define a genuine extrapseudonatural transformation $P\ddot\Rightarrow X'$, and they do. By construction, $j\circ\overline{\beta}_d=\beta'_d$, so we can choose the $J_\_$s from condition 1 of the 2-coend to be the identity natural transformations, in which case they indeed satisfy the equation in condition 1. Note that this also shows that the $J_\_$ data in a 2-coend can always be strictified away, though at the price of $\int P$ having many redundant copies in each isomorphism class of objects (as in our specific $P^*$ construction).

Moving on to the second 2-coend axiom, let $h,k: P^*\to X'$ be linear 1-functors into some linear category $X'$ and let $\Gamma_d:h\circ\overline\beta_d\Rightarrow k\circ \overline\beta_d$ be a natural transformation commuting with $P^*$'s stitching data, that is:

\begin{equation}
            (1_{k}\circ\beta_f)\cdot(\Gamma_d\circ 1_{P_{fd}})=(\Gamma_{d'}\circ1_{P_{d'f}})\cdot(1_{h}\circ\beta_f).
\end{equation}
In components, this means we have for every $B\in P(d,d)$ a 1-morphism $\Gamma_d(B):h(B)\to k(B)$ (since $\overline{\beta}_d(\_)=\_$), or in other words $\Gamma_d$ automatically is of the form $\Gamma_d=\gamma\circ 1_{1_d}$ for some collection of 1-morphisms $\gamma(B):h(B)\to k(B)$ uniquely determined by $\{\Gamma_d\}_{d\in\mathcal{D}^0}$. We wish to show that these 1-morphisms assemble into a natural transformation of functors $h,k:P^*\to X'$, for which it suffices to show that $\gamma$ commutes with generating 1-morphism, so for every $\psi\in P(d,d)^1_{BB'}$, $f:d\to d'$ and $B''\in P(d',d)$ we have to show that:

\begin{equation}
    \gamma(B')\circ h(\psi)=k(\psi)\circ\gamma(B),\quad \gamma(P_{d'f}(B''))\circ h(\beta_f(B''))=k(\beta_f(B''))\circ \gamma(P_{fd}(B'')).
\end{equation}
The former is equivalent to the naturality of the $\Gamma_d$s and the latter is equivalent to the condition that the $\Gamma_d$ commute with the stitching structure, so $\gamma$ is indeed a natural transformation. Thus, $(\overline{\beta}_\_,P^*)$ also satisfy the second 2-coend condition.

\bibliographystyle{JHEP}
\bibliography{ref}

\end{document}